\documentclass[a4paper,oneside,12pt]{ociamthesis}

\usepackage{etoolbox}

\AtBeginEnvironment{subappendices}{%
  \addtocontents{toc}{\protect\addvspace{10pt}Chapter Appendices}
}
\makeatletter
\patchcmd{\@chapter}{\protect\numberline{\thechapter}#1}
{\@chapapp~\thechapter: #1}{}{}
\usepackage[
    style=numeric-comp,   % gives [1,2,3] compressed
    backend=biber,        % or bibtex if you must
    sorting=none,         % keeps refs in citation order
    doi=false,
    isbn=false,
    url=false,
]{biblatex}

\DeclareFieldFormat{citehyperref}{%
  \DeclareFieldAlias{bibhyperref}{noformat}% Avoid nested links
  \bibhyperref{#1}}

\DeclareFieldFormat{textcitehyperref}{%
  \DeclareFieldAlias{bibhyperref}{noformat}% Avoid nested links
  \bibhyperref{%
    #1%
    \ifbool{cbx:parens}
      {\bibcloseparen\global\boolfalse{cbx:parens}}
      {}}}

\savebibmacro{cite}
\savebibmacro{textcite}

\renewbibmacro*{cite}{%
  \printtext[citehyperref]{%
    \restorebibmacro{cite}%
    \usebibmacro{cite}}}

\renewbibmacro*{textcite}{%
  \ifboolexpr{
    ( not test {\iffieldundef{prenote}} and
      test {\ifnumequal{\value{citecount}}{1}} )
    or
    ( not test {\iffieldundef{postnote}} and
      test {\ifnumequal{\value{citecount}}{\value{citetotal}}} )
  }
    {\DeclareFieldAlias{textcitehyperref}{noformat}}
    {}%
  \printtext[textcitehyperref]{%
    \restorebibmacro{textcite}%
    \usebibmacro{textcite}}}

\newcommand{\sou}[1]{#1} % revision highlight disabled for final version

\renewcommand*{\bibfont}{\raggedright\small}
\title{\LARGE \sc Probing Neutrino Physics and Gravity \\ \vspace{0.4cm} with Large-Scale Structure and Beyond}
\author{Sourav Pal}

\degree{Doctor of Philosophy (Science) in Physics (Theoretical)}
\degreedate{ 2026}

\usepackage{amsfonts}
\usepackage{amsmath}
\usepackage{amssymb}
\usepackage{amsthm}
\usepackage{mathrsfs} %%% for script lettering \mathscr
\usepackage{appendix} % for subappendix within chapters
\usepackage{booktabs}
\usepackage{bm}
\usepackage{caption}
\usepackage{color}
\usepackage{enumitem}
\usepackage{graphicx}
\graphicspath{ {figures/} } %for figures
\usepackage{float}
\usepackage{subcaption}
\usepackage{physics}
\usepackage{tikz}
\usepackage{tkz-euclide}
\usepackage[table]{xcolor}
\usepackage{color,soul} 
\usepackage{multirow}
\usepackage{comment}
\usepackage{tabularx}
\usepackage{mathtools}
\usepackage{booktabs}

\usepackage{cancel}

\definecolor{darkcyan}{rgb}{0,0.6,0.6}

\makeatletter
\newcommand*{\defeq}{\mathrel{\rlap{%
                     \raisebox{0.3ex}{$\m@th\cdot$}}%
                     \raisebox{-0.3ex}{$\m@th\cdot$}}%
                     =}
\makeatother %definition colon
\renewcommand{\leq}{\leqslant}
\makeatletter
\DeclareRobustCommand{\cev}[1]{%
  \mathpalette\do@cev{#1}%
}
\newcommand{\do@cev}[2]{%
  \fix@cev{#1}{+}%
  \reflectbox{$\m@th#1\vec{\reflectbox{$\fix@cev{#1}{-}\m@th#1#2\fix@cev{#1}{+}$}}$}%
  \fix@cev{#1}{-}%
}
\newcommand{\fix@cev}[2]{%
  \ifx#1\displaystyle
    \mkern#23mu
  \else
    \ifx#1\textstyle
      \mkern#23mu
    \else
      \ifx#1\scriptstyle
        \mkern#22mu
      \else
        \mkern#22mu
      \fi
    \fi
  \fi
}

\makeatother

\renewcommand{\arraystretch}{1.2}

\usepackage{titlesec}
\titlespacing*{\section}{0pt}{1.5ex}{1ex}

\definecolor{blue}{HTML}{284FAF}
\definecolor{mygrey}{HTML}{AAAAAA}

\usepackage{hyperref}
\hypersetup{
colorlinks=true,
linkcolor=blue,
filecolor=red,
citecolor=blue,
urlcolor=blue
}

\begin{document}

%%% my personal spacing
\setlength{\textbaselineskip}{15pt plus1pt minus1pt}

% You can set the spacing here for the roman-numbered pages
\setlength{\frontmatterbaselineskip}{15pt plus1pt minus1pt}

% Leave this line alone; it gets things started for the real document.
\setlength{\baselineskip}{\textbaselineskip}

\setlength\abovedisplayskip{5pt}
\setlength\belowdisplayskip{5pt}

%%%%% CHOOSE YOUR SECTION NUMBERING DEPTH HERE
% The level that gets a number:
\setcounter{secnumdepth}{3}
% The level that shows up in the ToC:
\setcounter{tocdepth}{3}

\begin{romanpages}

% Title page is created here
\maketitle

%%%%%% ABSTRACT 
\begin{abstract}
    The large-scale structure of the Universe provides a powerful cosmological laboratory for testing fundamental physics. This thesis investigates two major phenomena that govern cosmic structure formation: the suppression of growth by massive and interacting neutrinos, and the potential enhancement of structure driven by modifications to General Relativity, specifically $f(R)$ gravity. By leveraging higher-order clustering statistics—namely, the redshift-space bispectrum—and multi-tracer cross-correlations at intermediate and high redshifts, this work demonstrates how we can robustly extract the distinct physical signatures of both neutrino physics and the nature of gravity.

Spanning the linear to mildly non-linear regimes, this research advances theoretical modeling across multiple observational frontiers. 
Moving beyond the standard model, the thesis employs the Effective Field Theory of Large-Scale Structure (EFT of LSS) to investigate non-standard neutrino interactions using BOSS DR12 full-shape data. This analysis significantly tightens lower bounds on the onset of neutrino free-streaming, effectively ruling out moderately interacting modes with current data and projecting precision constraints of $\sigma(\sum m_\nu) \approx 0.02\text{ eV}$ for future Euclid and CMB-S4 joint analyses.

To probe smaller scales and higher redshifts beyond the reach of traditional galaxy surveys, this research develops a novel theoretical model for the Lyman-$\alpha$ and 21-cm cross-correlation power spectrum. Forecasts reveal that this multi-tracer approach substantially improves baseline parameter constraints, offering up significant improvement over CMB-S4 alone for constraining moderately interacting neutrino modes.

The central focus of this thesis lies in the rigorous application of the redshift-space bispectrum. By explicitly modifying Eulerian perturbation theory kernels to account for Redshift-Space Distortions (RSD) and the scale-dependent effects of Hu-Sawicki $f(R)$ gravity, a full spherical harmonic decomposition of the bispectrum is performed. Extensive forecasting demonstrates that RSD substantially amplifies the physical signatures of both massive neutrinos and modified gravity. Exploiting the  multipole hierarchy—particularly the monopole and quadrupole from folded and squeezed triangle configurations—delivers robust signal-to-noise ratios (e.g., SNR $\sim 30$ and $15$ for an $f(R)$ gravity parameter of $|f_{R0}| = 10^{-5}$). Ultimately, this thesis proves that the redshift-space bispectrum yields high-precision, independent constraints on cosmic structure dynamics, achieving a level of sensitivity fundamentally inaccessible to power-spectrum-only analyses.
\end{abstract}

%%%% STATEMENT OF PUBLICATIONS
% \section*{Statement of Publications}
\section*{\underline{List of publications}}

The research presented in this thesis is founded upon a specific subset of my broader body of work, encompassing investigations into large-scale structure, redshift-space clustering statistics, massive neutrinos, and extended gravitational frameworks. Below is a comprehensive list of my publications and preprint manuscripts. The papers that form the primary basis of this thesis are marked with an asterisk (\textbf{*}).

\begin{enumerate}[label={[}\arabic*{]}]

\item \textbf{*} \textbf{Sourav Pal}, Rickmoy Samanta, and Supratik Pal, ``Revisiting coupled CDM--massive neutrino perturbations in diverse cosmological backgrounds'', \href{https://arxiv.org/pdf/2305.12830}{\emph{arXiv:} 2305.12830}, \href{https://iopscience.iop.org/article/10.1088/1475-7516/2023/12/004}{\emph{JCAP} 12 (2023) 004}.

\item \textbf{*} \textbf{Sourav Pal}, Rickmoy Samanta, and Supratik Pal, ``Exploring neutrino interactions in light of present and upcoming galaxy surveys'', \href{https://arxiv.org/pdf/2409.03712}{\emph{arXiv:} 2409.03712}, \href{https://iopscience.iop.org/article/10.1088/1475-7516/2025/03/047}{\emph{JCAP} 03 (2025) 047}.

\item \textbf{*} \textbf{Sourav Pal}, Debanjan Sarkar, Rickmoy Samanta, and Supratik Pal, ``Redshift-space galaxy bispectrum in presence of massive neutrinos: a multipole expansion approach for Euclid'',\href{https://arxiv.org/pdf/2505.01270}{\emph{arXiv:} 2505.01270}, \href{https://academic.oup.com/mnras/article/542/1/223/8211809?login=false}{\emph{Mon. Not. Roy. Astron. Soc.}, 542, 223--239, 2025}.  

\item Md Riajul Haque, \textbf{Sourav Pal}, and Debarun Paul, ``ACT DR6 Insights on the Inflationary Attractor models and Reheating'', \href{https://arxiv.org/pdf/2505.01517}{\emph{arXiv:} 2505.01517}, Communicated to PRD.

\item Md Riajul Haque, \textbf{Sourav Pal}, and Debarun Paul, ``Improved Predictions on Higgs-Starobinsky Inflation and Reheating with ACT DR6 and Primordial Gravitational Waves'', \href{https://arxiv.org/pdf/2505.04615}{\emph{arXiv:} 2505.04615}, \href{https://www.sciencedirect.com/science/article/pii/S0370269325006124?via%3Dihub}{\emph{Phys. Lett. B} 869 (2025) 139852}.

\item \textbf{*} \textbf{Sourav Pal}, Debanjan Sarkar, and Alejandro Avil'es, ``Tracing Signatures of Modified Gravity in Redshift-Space Galaxy Bispectrum Multipoles: Prospects for Euclid'', \href{https://arxiv.org/pdf/2508.19106}{\emph{arXiv:} 2508.19106}, \href{https://journals.aps.org/prd/abstract/10.1103/gzk3-t6zw}{    \emph{Phys.Rev.D} 113 (2026) 10, 103505}. 

\item Debarun Paul, \textbf{Sourav Pal}, Deepthi Moorkanat, Antara Dey, Amit Dutta Banik, and Rajesh Mondal, ``Exploring the Co-SIMP dark matter model using the 21-cm signal from dark ages'', \href{https://arxiv.org/pdf/2510.21633}{\emph{arXiv:} 2510.21633}, \href{https://academic.oup.com/mnras/article/548/1/stag581/8540251?login=true}{\emph{Mon. Not. Roy. Astron. Soc.}, 548, May 2026, stag581}.

\item \textbf{*} \textbf{Sourav Pal} and Debanjan Sarkar, ``Redshift-space 21-cm bispectrum multipoles as an SKA-era gravity test in the post-reionization Universe'', \href{https://arxiv.org/pdf/2601.18862}{\emph{arXiv:} 2601.18862}, Communicated to PRD. 

\item Arko Bhaumik, \textbf{Sourav Pal}, and Supratik Pal, ``Primordial magnetic fields in the light of upcoming post-EoR Lyman-$\alpha$ and 21-cm observations'', \href{https://arxiv.org/abs/2604.07327}{\emph{arXiv:} 2604.07327}, Communicated to JCAP.

\item \textbf{*} \textbf{Sourav Pal} and Supratik Pal, ``Neutrino self-interactions in post-reionization era: Lyman-$\alpha$, 21-cm and cross-spectra'', \href{https://arxiv.org/abs/2604.15287}{\emph{arXiv:} 2604.15287}, Communicated to JCAP. 

\end{enumerate}

% Unless explicitly stated otherwise, the theoretical formulations, numerical analyses, and resulting interpretations presented in this thesis represent my own original work. Where figures from previous publications have been reproduced, they are duly cited in the respective captions.

% \vspace{2cm}
% \noindent
% \begin{minipage}{0.5\textwidth}
% \textbf{Date:} April 28, 2026 \\
% \textbf{Place:} Kolkata, West Bengal, India
% \end{minipage}%
% \begin{minipage}{0.5\textwidth}
% \raggedleft
% \rule{6cm}{0.4pt} \\
% \vspace{0.2cm}
% \textbf{Sourav Pal}
% \end{minipage}

%%%%%% ACKNOWLEDGEMENTS 
\begin{alwayssingle}
\begin{savequote}[8cm]
\textit{In the vastness of space and immensity of time, it is my joy to share a planet and an epoch with you.}
  \qauthor{--- Carl Sagan}
\end{savequote}

\chapter*{Acknowledgements}
First and foremost, I would like to express my deepest gratitude to Prof. Supratik Pal, for his unwavering support and guidance throughout my research. I want to extend my special and profound thanks to Debanjan Sarkar for our wonderful collaboration; working alongside him has been an absolute privilege and has deeply enriched my research experience. I am equally indebted to Rickmoy Samanta, from whom I have learned a tremendous amount during my early PhD years and whose insights have been invaluable to my growth. Furthermore, words fall short to express how grateful I am to my lab partners Debarun Paul and Arko Bhaumik—having them not just as collaborators, but as friends and sounding boards for countless discussions, has been a true delight of this journey. And to Suddhaswatta Brahma, Rajibul Shaikh and Amit Dutta Banik thanks to all of you for the great chats, whether we were talking about physics or just life in general.

I must acknowledge that I wouldn't have survived my PhD days without the jokes, the teas, and the many academic discussions with my lab partners Tanima Duary, Debarun Paul, Arko Bhaumik, Setabuddin, Biswajit Das, Ankit Mondal, Bhaswati Mondal, Antara Dey, Purba Mukherjee, Riajul Haque and Nilanjandev Bhaumik. Everyday lab life simply wouldn't have been the same without our much-needed tea breaks and your great company. I am also thankful to previous lab members Arnab Paul and Avisek Naskar for your advice in the early days. I am grateful to have had past PAMU members Subhendu Bikash Ghosh, Sayeed Anwar, Gourab Kumar Sar, Mir Alimuddin, Suparna Sarkar, Naresh Saha, Joydeep Majhi, Tamal Guha, Tathagata Gupta, Arnab Roy, Arpita Koley, Anandamay Das Bhowmik and others for making my early days here memorable. I will always be indebted to my friends from B.Sc. and M.Sc. for still being the same as we were in those days.

To my labmates and everyone at PAMU, thank you for making the lab such a fun and welcoming place. Suvam Pal and Samali Ghosh thanks for all the jokes and laughs that kept me sane throughout the journey. Big thanks to Rahul Shah, Raj Kumar Das, Mosedul Sarkar and Snehasis Roy Choudhury for making my time here so memorable. Antara Dey, thank you for helping me find my footing when I first started out. Purba Mukherjee, your advice and help have been lifesavers, and Riajul Haque, thanks for showing me the ropes of surviving academia.

On a practical note, I want to thank the amazing folks at the ISI canteen for literally keeping me fed all these years. Sahadev da, thanks to you I never had to stress about morning tea and breakfast, and Basu da, thank you for always keeping us fueled up with lunch. Special thanks to Didi at the back gate of ISI for the afternoon Maggi and for serving us tea until 9 PM. 

I dedicate this thesis to my partner Bithika Halder: thank you for standing by me through all the ups and downs. Your love and encouragement seriously mean everything to me. I will always be indebted to my Father, Mother and Brother. None of this would have happened without your love, sacrifices, and endless support. Last but not the least, I’m very grateful to the Council of Scientific \& Industrial Research (CSIR) for the funding that helped me to continue my work in the first place.

\end{alwayssingle}

%%%%% MINI TABLES
\dominitoc % include a mini table of contents
\flushbottom

%% This is where the whole-document ToC appears:
\tableofcontents

\listoffigures
    \mtcaddchapter

% Uncomment to generate a list of tables:
\listoftables
    \mtcaddchapter

\end{romanpages}

%%%%% CHAPTERS

\flushbottom

%%% make chapters start with less white space
\renewcommand{\chapterheadstartvskip}{\vspace*{-60pt}}
\renewcommand{\chapterheadendvskip}{\vspace{10pt}}

% Introduction sits outside the parts to set the stage
%%%%%%%%%%%%%%%%%%%%%%%%%%%%%%%%%%%%%%%%%%%%%%%%%%%%%%%%%
%% CHAPTER 1: INTRODUCTION
%%%%%%%%%%%%%%%%%%%%%%%%%%%%%%%%%%%%%%%%%%%%%%%%%%%%%%%%%
\begin{savequote}[8cm]
  The Universe is under no obligation to make sense to you.
  \qauthor{--- Neil deGrasse Tyson}
\end{savequote}

\chapter{Introduction} \label{chap:intro}
\minitoc
%%%%%%%%%%%%%%%%%%%%%%%%%%%%%%%%%%%%%%%%%%%%%%%%%%%%%%%%%%%%%%%%%%%%%%%%%%%%%
%%%%%%%%%%%%%%%%%%%%%%%%%%%%%%%%%%%%%%%%%%%%%%%%%%%%%%%%%%%%%%%%%%%%%%%%%%%%%
%%%%%%%%%%%%%%%%%%%%%%%%%%%%%%%%%%%%%%%%%%%%%%%%%%%%%%%%%%%%%%%%%%%%%%%%%%%%%
\section{The Homogeneous Background}
\label{sec:background_perturbations}
%%%%%%%%%%%%%%%%%%%%%%%%%%%%%%%%%%%%%%%%%%%%%%%%%%%%%%%%%%%%%%%%%%%%%%%%%%%%%
%%%%%%%%%%%%%%%%%%%%%%%%%%%%%%%%%%%%%%%%%%%%%%%%%%%%%%%%%%%%%%%%%%%%%%%%%%%%%
%%%%%%%%%%%%%%%%%%%%%%%%%%%%%%%%%%%%%%%%%%%%%%%%%%%%%%%%%%%%%%%%%%%%%%%%%%%%%
 The foundational paradigm of modern cosmology rests upon the Cosmological Principle~\cite{Maartens:2011yx,Aluri:2022hzs,Adam:2025zxh,Adam:2024kgs}, which postulates that the Universe exhibits spatial homogeneity and isotropy on macroscopic observational scales.
% ($\gtrsim 100 \, h^{-1} \text{Mpc}$).
Physically, this implies that all fundamental comoving observers\footnote{A comoving observer is defined as one at rest with respect to the expansion of the Universe (the Hubble flow). Such an observer maintains constant spatial coordinates and measures a proper time that corresponds exactly to the cosmic time.} measure the same cosmic history and perceive no preferred direction in space. Far from being a mere assumption, this principle is supported by a wealth of observational evidence: the Cosmic Microwave Background (CMB) temperature at the level of one part in $10^5$, the statistical homogeneity of galaxy catalogues on large scales, and the convergence of independent distance measurements across the sky. 
The spacetime geometry that satisfies these continuous spatial symmetries is described by the Friedmann--Lema\^{i}tre--Robertson--Walker (FLRW) metric~\cite{Friedmann:1924bb,Lemaitre:1927zz,Robertson:1935zz,Walker:1937qxv}. Expressed in terms of the  cosmic time $t$ and spherical spatial coordinates $(r, \theta, \phi)$, the invariant line element takes the form:
\begin{equation}
ds^2 = -dt^2 + a^2(t) \left[ \frac{dr^2}{1-\kappa r^2} + r^2 (d\theta^2 + \sin^2\theta \, d\phi^2) \right],
\end{equation}
where $a(t)$ is the dimensionless scale factor of our Universe, normalized to $a_0 = 1$ today. The parameter $\kappa$ determines the spatial curvature: $\kappa = +1$ for a positively curved (spherical) geometry, $\kappa = -1$ for a negatively curved (hyperbolic) geometry, and $\kappa = 0$ for a spatially flat universe. Precise measurements of the CMB temperature anisotropies, most notably by the \textit{Planck} satellite~\cite{Planck:2018vyg}, place tight constraints on this parameter, strongly favouring a spatially flat cosmology ($\kappa = 0$)~\cite{Planck:2018vyg,Efstathiou:2020wem,DiValentino:2019qzk,Chen:2025mlf}.

The dynamical evolution of the scale factor is coupled to the energy content of the Universe through the Einstein field equations of General Relativity (GR)~\cite{Einstein:1916vd,Dodelson:2003ft,Turner:2022gvw,Schmitz:2022hsz,1993ppc..book.....P}:
\begin{equation}
    G_{\mu\nu} + \Lambda g_{\mu\nu} = 8\pi G \, T_{\mu\nu} \, ,
\end{equation}
where $G_{\mu\nu} = R_{\mu\nu} - \frac{1}{2}g_{\mu\nu}R$ is the Einstein tensor encoding the curvature of spacetime, $T_{\mu\nu}$ is the energy-momentum tensor of the matter-energy fields, $\Lambda$ is the cosmological constant, and $G$ is Newton's gravitational constant. At the background level, the spatial symmetries of the FLRW metric restrict the macroscopic matter content to behave as a perfect fluid. In the rest frame of such a fluid, the energy-momentum tensor is entirely diagonal:
\begin{equation}
    T^\mu{}_\nu = \mathrm{diag}\bigl(-\rho(t),\; p(t),\; p(t),\; p(t)\bigr),
\end{equation}
characterized solely by its total energy density $\rho$ and isotropic pressure $p$. No off-diagonal (anisotropic stress) components are allowed at the background level by symmetry.

Decomposing the Einstein field equations into their temporal ($\mu\nu = 00$) and spatial ($\mu\nu = ii$) components yields the two foundational equations of background cosmology—the Friedmann and Raychaudhuri equations\cite{Friedmann:1924bb,Raychaudhuri:1953yv,dodelson2024modern,Peebles:1980yev,Weinberg:2008zzc}:
\begin{align}
    H^2 \equiv \left(\frac{\dot{a}}{a}\right)^2
        &= \frac{8\pi G}{3}\,\rho_{\rm tot} - \frac{\kappa}{a^2} + \frac{\Lambda}{3},
        \label{eq:friedmann} \\
    \frac{\ddot{a}}{a}
        &= -\frac{4\pi G}{3}\bigl(\rho_{\rm tot} + 3p_{\rm tot}\bigr) + \frac{\Lambda}{3},
        \label{eq:raychaudhuri}
\end{align}
where $H \equiv \dot{a}/a$ is the Hubble parameter quantifying the expansion rate of our Universe. The total energy density $\rho_{\rm tot}$ and pressure $p_{\rm tot}$ receive contributions from all constituent species: photons, neutrinos, baryonic matter, cold dark matter (CDM), and dark energy. The Friedmann equation~\eqref{eq:friedmann} constrains the geometry through the energy content, while the Raychaudhuri equation~\eqref{eq:raychaudhuri} governs the acceleration of the expansion. The Universe decelerates whenever $\rho + 3p > 0$ (the strong energy condition), and accelerates when this condition is violated, as is the case for a cosmological constant ($p_\Lambda = -\rho_\Lambda$).

The two Friedmann equations are not independent; their consistency is guaranteed by the Bianchi identity, $\nabla_\mu G^{\mu\nu} = 0$, which enforces the covariant conservation of energy-momentum, $\nabla_\mu T^{\mu\nu} = 0$. For each individual uncoupled fluid species $i$ in an FLRW background, this reduces to the continuity equation:
\begin{equation}
    \dot{\rho}_i + 3H\bigl(\rho_i + p_i\bigr) = 0.
    \label{eq:continuity_bg}
\end{equation}
\begin{figure}[htbp]
    \centering
    \includegraphics[width=1.0\linewidth]{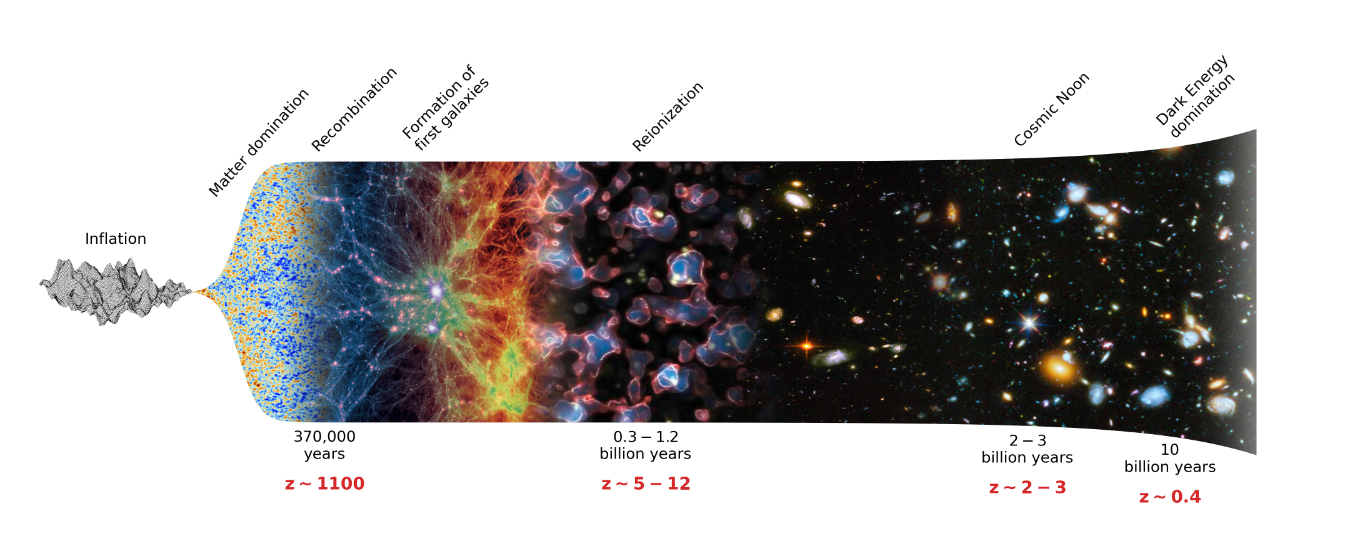}
    \caption[Epochs of the cosmic timeline]{A visual representation mapping the distinct physical epochs of the cosmic timeline: \textbf{Inflation \& The Primordial Universe:} An initial epoch of quasi-exponential expansion generates the primordial scalar and tensor perturbations. Subsequent reheating transitions the Universe into a hot, dense, radiation-dominated thermal bath. \textbf{Recombination \& Photon Decoupling:} Following matter-radiation equality, adiabatic cooling allows protons and electrons to bind into neutral hydrogen ($z \sim 1100$). The resulting plummet in the Thomson scattering rate causes photons to decouple and free-stream, forming the relic Cosmic Microwave Background. \textbf{Structure Formation \& Reionization:} Following the Dark Ages, the hierarchical collapse of dark matter halos seeds the first luminous sources. Their ultraviolet flux permeates and reionizes the neutral intergalactic medium (IGM). \textbf{Cosmic Noon \& Late-Time Acceleration:} Following the peak of the cosmic star formation history ($z \sim 2$), the continued dilution of the matter density ($\rho_m \propto a^{-3}$) allows dark energy to dominate the cosmic energy budget, driving the contemporary epoch of accelerated expansion. \textit{Graphic is taken from~\cite{BastosdeSennaNascimento:2025agi}, created by John Franklin Crenshaw using refs~\cite{Alvarez:2008qu,2006AJ....132.1729B,Planck:2018yye,Vogelsberger:2014dza}.}}
    \label{fig:cosmic_evolution}
\end{figure}
This equation, together with an equation of state $w_i \equiv p_i / \rho_i$, governs the independent evolution of each species as the Universe expands. For pressureless cold dark matter ($w = 0$), one can obtain $\rho_m \propto a^{-3}$, reflecting the dilution of a fixed number of particles in a growing volume. For radiation ($w = 1/3$), $\rho_r \propto a^{-4}$, with the extra factor of $a^{-1}$ arising from cosmological redshifting of photon momenta. For a cosmological constant ($w = -1$), $\rho_\Lambda = \text{const}$, driving the present accelerated expansion. Given these scalings, it is clear that the different components dominate the energy content of the Universe at different points in time. At early times, during the radiation domination era, the scale factor is small and radiation comprises the dominant energy density of the Universe. Since radiation dilutes faster than matter when the Universe expands, there is a point at which the radiation and matter energy densities are equal. This is known as \textit{matter-radiation equality} (\textbf{MRE}). After a subsequent era of matter domination, dark energy takes over at some point and becomes the dominant component. This crossover can be referred to as \textit{matter-dark energy equality} (\textbf{MDE}). The evolution of our Universe is schematically shown in Fig.~\ref{fig:cosmic_evolution}. To quantify the relative contributions of these various components, it is customary to introduce the dimensionless density parameter, $\Omega_i$. This is defined as the ratio of a species' energy density to the critical density, $\rho_c \equiv 3H^2 / (8\pi G)$, which represents the exact total energy density required for a spatially flat universe ($\kappa = 0$):
\begin{equation}
    \Omega_i \equiv \frac{\rho_i}{\rho_c} = \frac{8\pi G \rho_i}{3H^2}.
    \label{eq:density_parameter}
\end{equation}
By dividing the Friedmann equation~\eqref{eq:friedmann} by $H^2$, the geometry and energy content of the Universe can be elegantly related through the equation:
\begin{equation}
    \sum_i \Omega_i + \Omega_k = 1,
    \label{eq:cosmic_sum_rule}
\end{equation}
where $\Omega_k \equiv -\frac{\kappa}{(aH)^2}$ encapsulates the effective fractional energy density of spatial curvature.

Currently the most accepted cosmological paradigm is the $\Lambda$CDM model, a six-parameter framework that exhibits remarkable consistency across diverse observational probes. This model describes a spatially flat universe composed of baryons, cold dark matter, photons, standard neutrinos (typically bounded by a minimal mass sum $\sum m_\nu=0.06\text{ eV}$), and a vacuum-energy cosmological constant. 

The most precise constraints on this framework are derived from the \textit{Planck} satellite measurements of the CMB anisotropies~\cite{Planck:2018vyg}, which establish that the contemporary cosmic energy budget is overwhelmingly dominated by the dark sector: Cold Dark Matter ($\Omega_{\text{cdm}}^0=0.2660\pm0.0074$), Baryonic Matter ($\Omega_{\text{b}}^0=0.0493\pm0.0009$), and Dark Energy ($\Omega_{\Lambda}^0=0.6847\pm0.0073$).
%%%%%%%%%%%%%%%%%%%%%%%%%%%%%%%%%%%%%%%%%%%%%%%%%%%%%%%%%%%%%%%%%%%%%%%%%%%%%
%%%%%%%%%%%%%%%%%%%%%%%%%%%%%%%%%%%%%%%%%%%%%%%%%%%%%%%%%%%%%%%%%%%%%%%%%%%%%
%%%%%%%%%%%%%%%%%%%%%%%%%%%%%%%%%%%%%%%%%%%%%%%%%%%%%%%%%%%%%%%%%%%%%%%%%%%%%
\section{Cosmological Perturbation Theory: CMB \& Matter Power Spectrum}
\label{sec:cmb_perturbations}
%%%%%%%%%%%%%%%%%%%%%%%%%%%%%%%%%%%%%%%%%%%%%%%%%%%%%%%%%%%%%%%%%%%%%%%%%%%%%
%%%%%%%%%%%%%%%%%%%%%%%%%%%%%%%%%%%%%%%%%%%%%%%%%%%%%%%%%%%%%%%%%%%%%%%%%%%%%
%%%%%%%%%%%%%%%%%%%%%%%%%%%%%%%%%%%%%%%%%%%%%%%%%%%%%%%%%%%%%%%%%%%%%%%%%%%%%
Although the FLRW framework successfully captures the global expansion history and thermal evolution of the Universe (as illustrated in Fig.~\ref{fig:cosmic_evolution}), it remains an idealized background approximation. The inhomogeneous cosmic web observed today cannot dynamically emerge from a purely homogeneous model. To describe structure formation, we must introduce perturbations to the background metric and matter fields. 

The most general linearized perturbations of the FLRW metric are analyzed using the scalar-vector-tensor (SVT) decomposition, a mathematical framework pioneered by E. M. Lifshitz in 1946~\cite{1946ZhETF..16..587L,Bertschinger:2001is,Will:2016sgx}. Analogous to Helmholtz's theorem~\cite{2005mmp..book.....A}, this decomposition resolves metric perturbations according to their transformation properties under spatial rotations. A general metric perturbation contains ten degrees of freedom, which the SVT theorem~\cite{Bardeen:1980kt,Kodama:1984ziu,1992PhR...215..203M} elegantly decouples into four scalars, two divergence-free spatial vectors, and a traceless, transverse symmetric spatial tensor. By exploiting gauge invariance, four of these components (two scalars and one vector) can be eliminated as unphysical coordinate artifacts. This leaves exactly six physical degrees of freedom evolving in the Universe: two scalars, two vectors (which rapidly decay as cosmic vorticity), and two tensors (primordial gravitational waves) modes. 

Of these, the scalar perturbations are the most important for observational cosmology, as they are the modes that couple directly to matter density fluctuations and experience gravitational instability. In the conformal Newtonian gauge, utilizing conformal time $\eta$ (where $d\eta = dt/a$), the linearly perturbed metric is given by:
\begin{equation}
    ds^2 = a^2(\eta) \left[ -(1 + 2\Psi)\,d\eta^2 + (1 - 2\Phi)\,\delta_{ij}\,dx^i\,dx^j \right],
    \label{eq:perturbed_metric}
\end{equation}
where $\Psi(\mathbf{x}, \eta)$ represents the Newtonian gravitational potential and $\Phi(\mathbf{x}, \eta)$ is the spatial curvature perturbation. 
% In General Relativity, in the absence of anisotropic stress, these potentials are equivalent ($\Phi = \Psi$).

The prevailing paradigm for the origin of these primordial fluctuations is inflation: an epoch of accelerated, quasi-de Sitter expansion in the very early Universe. During inflation, microscopic quantum vacuum fluctuations are stretched to macroscopic, superhorizon scales. The statistical properties of these primordial seeds are encapsulated by the dimensionless primordial power spectrum of the comoving curvature perturbation $\zeta$~\cite{Mukhanov:1981xt,1983PhRvD..28..679B,Baumann:2009ds}:
\begin{equation}
    \mathcal{P}_\zeta(k) = A_s \left(\frac{k}{k_\star}\right)^{n_s - 1},
    \label{eq:primordial_ps}
\end{equation}
where $A_s$ denotes the scalar amplitude, $n_s$ is the scalar spectral index (tilt), and $k_\star$ is an arbitrary pivot scale. As of the current state of observations, the combined constraints from the \textit{Planck} legacy data and the Atacama Cosmology Telescope (ACT DR6) tightly bound these parameters~\cite{AtacamaCosmologyTelescope:2025nti,AtacamaCosmologyTelescope:2025blo}. The primordial amplitude is measured by \textit{Planck} to be $\ln(10^{10}A_s) = 3.044 \pm 0.014$ at 68\% confidence level (C.L.), which corresponds to $A_s \approx 2.1 \times 10^{-9}$. The scalar spectral tilt is determined to be $n_s = 0.9649 \pm 0.0042$ (68\% C.L.) from \textit{Planck} alone, strongly ruling out the scale-invariant Harrison-Zel'dovich spectrum ($n_s = 1$)~\cite{Planck:2018vyg}. When combined with ACT DR6 and recent DESI BAO data, the central value exhibits a slight upward shift, yielding $n_s = 0.9690 \pm 0.0035$ (68\% C.L.), but remains robustly red-tilted~\cite{AtacamaCosmologyTelescope:2025nti,AtacamaCosmologyTelescope:2025blo}.

As these modes re-enter the Hubble horizon during the post-inflationary evolution, their dynamics are governed by the coupled Einstein-Boltzmann equations. Shortly after the epoch of recombination, as adiabatic cooling allowed protons and electrons to bind into neutral hydrogen, the drastically reduced number density of free electrons caused the Thomson scattering rate to plummet. Consequently, photons decoupled from the baryonic plasma and began to free-stream through the Universe, forming the relic Cosmic Microwave Background we observe today. At the time of photon decoupling, the Universe was exceedingly homogeneous and isotropic, with fractional density inhomogeneities on the order of $10^{-5}$. Nevertheless, these tiny fluctuations resulted in the temperature anisotropies in the CMB, have been observationally mapped first by the COBE satellite~\cite{1992ApJ...396L...1S} in the 1990s, and subsequently with high precision by WMAP~\cite{2013ApJS..208...19H,2013ApJS..208...20B} and Planck.

Consider the temperature of CMB photons reaching us from a given observation direction $\hat{n}$, denoted as $T(\hat{n})$. We can define the dimensionless temperature fluctuation as:
\begin{equation}
    \Theta(\hat{n}) = \frac{T(\hat{n}) - T_0}{T_0},
    \label{eq:cmb_fluctuation}
\end{equation}
where $T_0 = 2.7255 \pm 0.0006 \text{ K}$ is the mean CMB monopole temperature~\cite{2009ApJ...707..916F}. Because these anisotropies form a two-dimensional map defined on the surface of a sphere, it is mathematically convenient to expand the temperature field in a basis of spherical harmonics:
\begin{equation}
    \Theta(\hat{n}) = \sum_{\ell,m} a_{\ell m} Y_{\ell m}(\hat{n}),
    \label{eq:spherical_harmonics}
\end{equation}
with complex expansion coefficients $a_{\ell m}$. As physical cosmology can only predict the statistical properties of these fluctuations, we rely on the assumption of statistical isotropy, which implies that different $m$ modes are equivalent (i.e., there is no preferred direction in the Universe). Assuming Gaussian initial conditions, the statistical properties of the CMB map are entirely described by the two point correlation:
\begin{equation}
    \langle a_{\ell m} a^*_{\ell' m'} \rangle = \delta_{\ell \ell'} \delta_{m m'} C_\ell,
    \label{eq:alm_variance}
\end{equation}
where $\delta$ is the Kronecker delta function. Here $C_\ell$ denotes the angular power spectrum determined by the expansion coefficients $a_{\ell m}$ at each multipole $\ell$, encodes the statistical properties of temperature fluctuations as a function of angular scale on the sky.
% The variance $C_\ell$ is the angular power spectrum, which serves as the two-dimensional, spherical equivalent to the three-dimensional spatial power spectrum. 
\begin{figure}[htbp]
    \centering
    \includegraphics[width=1.0\linewidth]{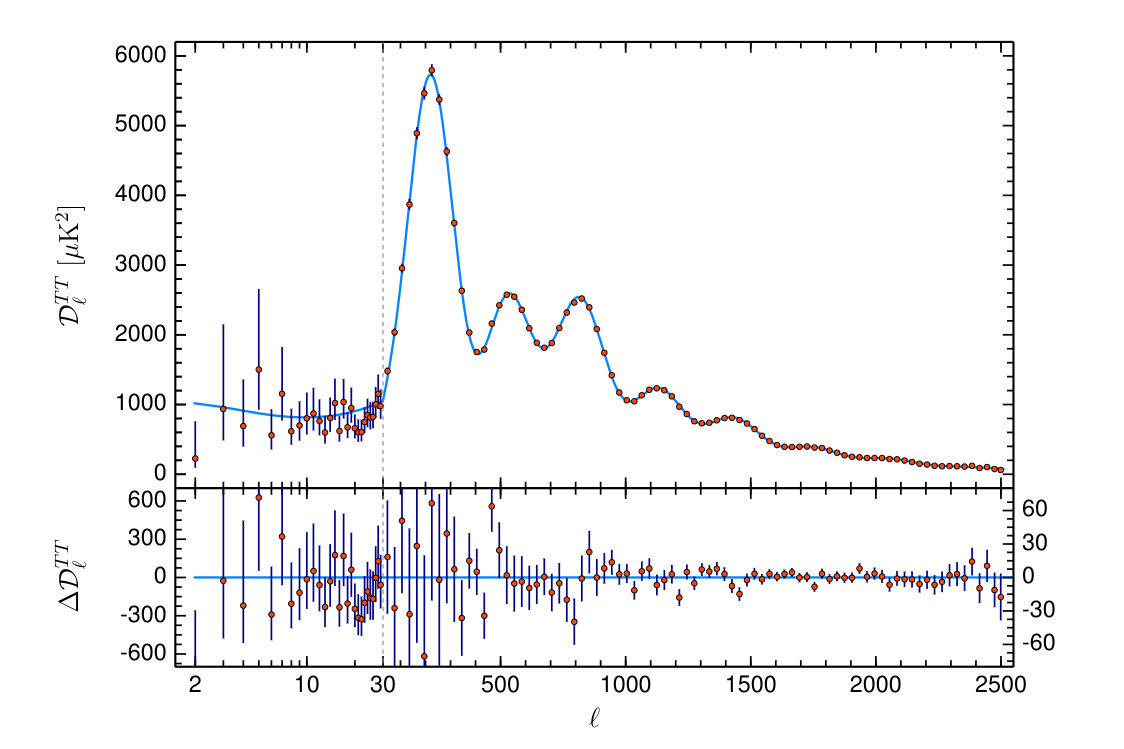}
    \caption[The angular power spectrum of the CMB temperature anisotropies]{The angular power spectrum of the CMB temperature anisotropies, scaled as $\mathcal{D}_\ell = \ell(\ell + 1)C_\ell / (2\pi)$, as measured by Planck. The distinct acoustic peaks are a signature of Baryon Acoustic Oscillations in the primordial plasma, while the exponential suppression at high multipoles ($\ell \gtrsim 1000$) is driven by Silk damping during recombination~\cite{1968ApJ...151..459S}. Figure is extracted from Ref.~\cite{Planck:2018vyg}.}
    \label{fig:cmb_ps}
\end{figure}

The temperature anisotropies of the CMB are profoundly sensitive to the entire cosmological evolution. They are primarily shaped by the acoustic oscillations of the photon fluid in the early Universe prior to recombination---driven by the gravitational collapse of dark matter overdensities and the outward radiation pressure of the photons. However, they are also influenced by various integrated effects between recombination and today, most notably the optical depth to reionization, $\tau_{reio}$. The baseline \textit{Planck} measurements constrain this to $\tau_{reio} = 0.054 \pm 0.007$, while recent cross-spectra analyses incorporating ACT DR6 polarization data refine this constraint to approximately $\tau_{reio} \approx 0.057$. By fitting the theoretical $C_\ell$ spectrum to the observed data (as shown in Fig.~\ref{fig:cmb_ps}), such analyses currently provide the tightest constraints on the standard $\Lambda$CDM model.

Looking forward, future CMB Stage-IV experiments such as the Simons Observatory~\cite{SimonsObservatory:2018koc}, LiteBIRD~\cite{LiteBIRD:2022cnt}, CMB-S4~\cite{CMB-S4:2016ple,Abazajian:2019eic,} and PICO~\cite{NASAPICO:2019thw,Alvarez:2019rhd} are expected to yield significant improvements. These observatories will measure small-scale temperature anisotropies in unprecedented detail and map the polarization of CMB photons with substantially improved precision over Planck and current ground-based observations.

\begin{figure}[htbp]
    \centering
    \includegraphics[width=1.0\linewidth]{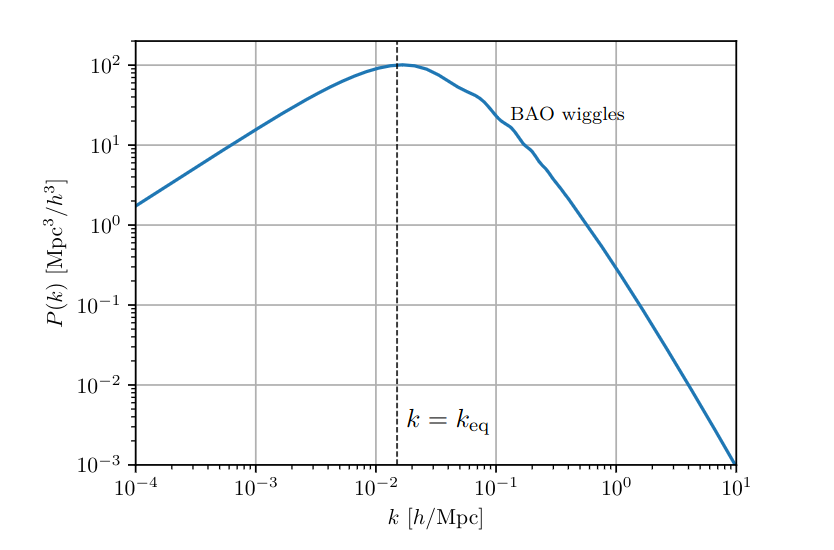}
    \caption[The late-time linear matter power spectrum, $P(k)$]{The late-time linear matter power spectrum, $P(k)$ at $z=0$. The spectral turnover corresponds to the comoving horizon scale at matter-radiation equality. The oscillatory features at $k \approx 0.1\, h\,{\rm Mpc}^{-1}$ represent Baryon Acoustic Oscillations, connecting the late-time matter distribution to the acoustic physics of the primordial photon-baryon plasma. The figure has been reproduced from~\cite{Taule:2022izu}.}
    \label{fig:matter_ps}
\end{figure}

As the Universe continued to expand and cool, it transitioned from the radiation-dominated regime into the epoch of matter domination, the hierarchical formation of large-scale structure begins. For the dominant pressureless components — cold dark matter and baryons at late times — the full kinetic Boltzmann hierarchy reduces to a more tractable Eulerian fluid description~\cite{Bernardeau:2001qr,Peebles:1980yev}. Defining the comoving Hubble parameter $\mathcal{H} \equiv aH$, the fractional density contrast $\delta(\mathbf{x},\eta) \equiv \rho/\bar{\rho} - 1$, and the peculiar velocity field $\mathbf{v}(\mathbf{x},\eta)$, the sub-horizon fluid equations of motion (continuity, Euler, and Poisson) are given by~\cite{Bernardeau:2001qr,Peebles:1980yev,1993sfu..book.....P,lesgourgues_mangano_miele_pastor_2013}:
\begin{align}
    \frac{\partial \delta}{\partial \eta} + \nabla \cdot \bigl[(1+\delta)\mathbf{v}\bigr] &= 0, \label{eq:continuity_fluid} \\
    \frac{\partial \mathbf{v}}{\partial \eta} + \mathcal{H}\mathbf{v} + (\mathbf{v}\cdot\nabla)\mathbf{v} &= -\nabla\Phi, \label{eq:euler_fluid} \\
    \nabla^2 \Phi &= \frac{3}{2}\mathcal{H}^2\Omega_m\,\delta. \label{eq:poisson}
\end{align}

% \sout{In the linear regime ($|\delta| \ll 1$), combining these equations yields a second-order ordinary differential equation governing the evolution of the matter overdensity on sub-Hubble scales:
% \begin{equation}
%     \ddot{\delta}_m + 2H\dot{\delta}_m - \frac{3}{2}H^2\Omega_m\,\delta_m = 0.
%     \label{eq:growth_ode}
% \end{equation}}
\sou{In the linear regime ($|\delta|\ll1$), combining these equations yields a second-order ordinary differential equation governing the evolution of the matter overdensity on sub-Hubble scales. In terms of the conformal time used in Eqs.~\eqref{eq:continuity_fluid}-\eqref{eq:poisson} it reads
\begin{equation}
    \delta_m'' + \mathcal{H}\,\delta_m' - \frac{3}{2}\,\mathcal{H}^2\,\Omega_m(a)\,\delta_m = 0 ,
    \label{eq:growth_ode}
\end{equation}
where a prime denotes $\partial/\partial\eta$. Equivalently, in cosmic time $t$ (with $dt = a\,d\eta$ and an overdot
denoting $d/dt$),
\begin{equation}
    \ddot{\delta}_m + 2H\dot{\delta}_m - \tfrac{3}{2}H^2\,\Omega_m(a)\,\delta_m = 0 .
\end{equation}}

The growing mode of this solution defines the linear growth factor $D(a)$. Its logarithmic derivative defines the linear growth rate, $f(a) \equiv d\ln D / d\ln a \approx \Omega_m(a)^\gamma$, which dictates how rapidly gravitational instability amplifies cosmic structures against the background Hubble expansion.

The primary observable characterizing the late-time, three-dimensional distribution of matter is the linear matter power spectrum, $P(k)$, defined as the Fourier transform of the two-point density correlation function:
\begin{equation}
    \langle \delta(\mathbf{k})\,\delta(\mathbf{k}') \rangle = (2\pi)^3\,\delta_D(\mathbf{k} + \mathbf{k}')\,P(k).
    \label{eq:matter_ps_def}
\end{equation}
To compute this present-day distribution, the primordial power spectrum is evolved using a transfer function,$T(k)$. This function encapsulates the scale-dependent microphysics of the pre-recombination epoch, accounting for the horizon entry of distinct modes and the suppression of dark matter perturbation growth during the radiation-dominated era. 
% \sout{Consequently, the late-time linear matter power spectrum is formally related to the dimensionless primordial spectrum as~\cite{Hu:1995en,SDSS:2005xqv,Eisenstein:1997ik,Lewis:1999bs,Blas:2011rf},
% \begin{equation}
%     P(k,a) = \frac{2\pi^2}{k^3} D^2(a)\,T^2(k)\,\mathcal{P}_\zeta(k).
% \end{equation}
% One can obtain the matter power spectrum today from the standard Einstein-Boltzmann Solvers like \texttt{CAMB}, \texttt{CLASS}~\cite{Lewis:1999bs,Blas:2011rf}.}
\sou{On super-horizon scales in the matter era the Newtonian potential is related to the conserved curvature perturbation by $|\Phi| = \tfrac{3}{5}|\zeta|$, and the Poisson equation converts the potential into a density contrast, $\delta_m = \frac{2k^2 a}{3\,\Omega_{m,0}H_0^2}\,\Phi$. Consequently, the late-time linear matter power spectrum is related to the dimensionless primordial spectrum as~\cite{Hu:1995en,SDSS:2005xqv,Eisenstein:1997ik,Lewis:1999bs,Blas:2011rf},
\begin{equation}
 P(k,a) \;=\; \frac{2\pi^2}{k^3}\,\mathcal{P}_\zeta(k)\left[\frac{2}{5}\,\frac{k^2}{\Omega_{m,0}H_0^2}\,T(k)\,D(a)\right]^2
 \;=\; \frac{8\pi^2}{25}\,\frac{k}{\Omega_{m,0}^2H_0^4}\,T^2(k)\,D^2(a)\,\mathcal{P}_\zeta(k),
\end{equation}
(in units $c=1$), where the transfer function is normalised such that $T(k)\to1$ for $k\to0$ and the growth factor such that $D(a)=a$ during matter domination. The factor $k^4$ arises from the curvature-to-density conversion, so that $P(k)\propto k^{n_s}$ on large scales and $P(k)\propto k^{n_s-4}\ln^2 k$ on small scales. Einstein--Boltzmann solvers such as \texttt{CAMB} and \texttt{CLASS}~\cite{Lewis:1999bs,Blas:2011rf} use the equivalent form $P(k,a)=\frac{2\pi^2}{k^3}\,\mathcal{P}_\zeta(k)\,\mathcal{T}_m^2(k,a)$, in which
$\mathcal{T}_m(k,a)\equiv\delta_m(k,a)/\zeta(k)$ is the full density transfer function, which already contains the factor $k^2$ and the time dependence.}
The Fig.~\ref{fig:matter_ps} shows the present day matter power spectrum in units of ${\rm Mpc}^3/h^3$ with the six cosmological parameters fixed to Planck best-fit values~\cite{Planck:2018vyg}.
%%%%%%%%%%%%%%%%%%%%%%%%%%%%%%%%%%%%%%%%%%%%%%%%%%%%%%%%%%%%%%%%%%%%%%%%%%%%%
%%%%%%%%%%%%%%%%%%%%%%%%%%%%%%%%%%%%%%%%%%%%%%%%%%%%%%%%%%%%%%%%%%%%%%%%%%%%%
%%%%%%%%%%%%%%%%%%%%%%%%%%%%%%%%%%%%%%%%%%%%%%%%%%%%%%%%%%%%%%%%%%%%%%%%%%%%%
\section{Breakdown of Linear Perturbation Theory}
\label{sec:nonlinear}
%%%%%%%%%%%%%%%%%%%%%%%%%%%%%%%%%%%%%%%%%%%%%%%%%%%%%%%%%%%%%%%%%%%%%%%%%%%%%
%%%%%%%%%%%%%%%%%%%%%%%%%%%%%%%%%%%%%%%%%%%%%%%%%%%%%%%%%%%%%%%%%%%%%%%%%%%%%
%%%%%%%%%%%%%%%%%%%%%%%%%%%%%%%%%%%%%%%%%%%%%%%%%%%%%%%%%%%%%%%%%%%%%%%%%%%%%
The linear fluid equations provide an excellent description of the matter distribution on large scales and at early times, when the density contrast is small ($|\delta| \ll 1$). However, on
scales $k \gtrsim 0.1\,h\,\mathrm{Mpc}^{-1}$ at low redshifts, gravitational evolution drives
density fluctuations to order unity and beyond, and the linearization is no longer valid~\cite{2010MNRAS.406.1014S,Jeong:2006xd,2009PhRvD..80d3531C}. The
non-linear terms in the fluid equations---the advective term $\nabla\cdot(\delta\mathbf{v})$ in
the continuity equation (Eq.~\ref{eq:continuity_fluid}) and the convective term $(\mathbf{v}\cdot\nabla)\mathbf{v}$ in the Euler
equation (Eq.~\ref{eq:euler_fluid})---become dominant at late times. These terms couple Fourier modes of different wavenumbers together and generates higher-order correlations and non-Gaussianity from the initially
Gaussian primordial fields~\cite{1983ApJ...274..152V,1986ApJ...311....6G,1996ApJS..105...37S,Scoccimarro:1995if}.

Standard Perturbation Theory (SPT) provides a systematic framework for extending the linear
calculation into the weakly non-linear regime. This is done by expanding the density and velocity divergence
fields in perturbative series in powers of the linear field:
\begin{equation}
    \delta(\mathbf{k},\eta) = \sum_{n=1}^{\infty} \delta^{(n)}(\mathbf{k},\eta) = \delta^{(1)}(\mathbf{k}) + \delta^{(2)}(\mathbf{k},\eta) + \delta^{(3)}(\mathbf{k},\eta) + \cdots
\end{equation}

\begin{equation}
    \theta(\mathbf{k},\eta) = \sum_{n=1}^{\infty} \theta^{(n)}(\mathbf{k},\eta) = \theta^{(1)}(\mathbf{k}) + \theta^{(2)}(\mathbf{k},\eta) + \theta^{(3)}(\mathbf{k},\eta) + \cdots
\end{equation}
where each order $n$ is $n$-th order in the linear field. Substituting these expansions into the non-linear fluid equations and solving order-by-order, one can derive explicit integral expressions for the higher-order fields in terms of the linear field and obtain the  coupling kernels.
Before solving for these higher-order terms, it is useful to express the exact fluid equations in Fourier space. They take the compact form:
\begin{equation}
    \frac{\partial \delta(\mathbf{k})}{\partial\eta} + \theta(\mathbf{k}) = -\int \frac{d^3q}{(2\pi)^3}\,\alpha(\mathbf{q},\mathbf{k}-\mathbf{q})\,\theta(\mathbf{q})\,\delta(\mathbf{k}-\mathbf{q}),
\end{equation}
\begin{equation}
    \frac{\partial \theta(\mathbf{k})}{\partial\eta} + \mathcal{H}\theta(\mathbf{k}) + \frac{3}{2}\Omega_m \mathcal{H}^2 \delta(\mathbf{k}) = -\int \frac{d^3q}{(2\pi)^3}\,\beta(\mathbf{q},\mathbf{k}-\mathbf{q})\,\theta(\mathbf{q})\,\theta(\mathbf{k}-\mathbf{q}),
\end{equation}
where the fundamental mode-coupling functions are defined as:
\begin{equation}
    \alpha(\mathbf{k}_1,\mathbf{k}_2) = \frac{(\mathbf{k}_1+\mathbf{k}_2)\cdot\mathbf{k}_1}{k_1^2}, \qquad \beta(\mathbf{k}_1,\mathbf{k}_2) = \frac{|\mathbf{k}_1+\mathbf{k}_2|^2\,(\mathbf{k}_1\cdot\mathbf{k}_2)}{2k_1^2 k_2^2}.
\end{equation}
Note that $\alpha$ is asymmetric, while $\beta$ is symmetric under the exchange $\mathbf{k}_1 \leftrightarrow \mathbf{k}_2$.
Substituting the perturbative expansions into the continuity and Euler equations, and collecting terms at the second order in $\delta^{(1)}$, yields a linear system of equations sourced by quadratic combinations of the linear fields. In the growing-mode approximation---where we retain only the fastest-growing solution and treat the growth factor $D(\eta)$ as the time variable---we can derive explicit integral expressions for the higher-order fields.

The second-order density field $\delta^{(2)}$ and velocity divergence field $\theta^{(2)}$ are given by the convolutions:
\begin{equation}
    \delta^{(2)}(\mathbf{k},\eta) = D^2(\eta)\int \frac{d^3q}{(2\pi)^3}\,F_2(\mathbf{q}, \mathbf{k}-\mathbf{q})\,\delta^{(1)}_0(\mathbf{q})\,\delta^{(1)}_0(\mathbf{k}-\mathbf{q}),
\end{equation}
\begin{equation}
    \theta^{(2)}(\mathbf{k},\eta) = -f\mathcal{H}D^2(\eta)\int \frac{d^3q}{(2\pi)^3}\,G_2(\mathbf{q}, \mathbf{k}-\mathbf{q})\,\delta^{(1)}_0(\mathbf{q})\,\delta^{(1)}_0(\mathbf{k}-\mathbf{q}),
\end{equation}
where $\delta^{(1)}_0(\mathbf{k})$ is the linear density field extrapolated to today, and $f = d\ln D/d\ln a$ is the linear growth rate. The dimensionless second-order coupling kernels in an Einstein-De Sitter (EdS) universe are given by~\cite{Scoccimarro:1999ed,Bernardeau:2001qr}:
\begin{equation}
    F_2(\mathbf{k}_1, \mathbf{k}_2) = \frac{5}{7} + \frac{1}{2} \frac{\mathbf{k}_1\cdot\mathbf{k}_2}{k_1 k_2} \left(\frac{k_1}{k_2} + \frac{k_2}{k_1}\right) + \frac{2}{7}\frac{(\mathbf{k}_1\cdot\mathbf{k}_2)^2}{k_1^2 k_2^2},
\end{equation}
\begin{equation}
    G_2(\mathbf{k}_1, \mathbf{k}_2) = \frac{3}{7} + \frac{1}{2} \frac{\mathbf{k}_1\cdot\mathbf{k}_2}{k_1 k_2} \left(\frac{k_1}{k_2} + \frac{k_2}{k_1}\right) + \frac{4}{7}\frac{(\mathbf{k}_1\cdot\mathbf{k}_2)^2}{k_1^2 k_2^2}.
\end{equation}

Moving beyond the fields themselves to their statistical observables, SPT allows us to compute the non-linear power spectrum $P(k)$. Taking the two-point correlation of the expanded density field to the fourth order in the linear field yields the ``1-loop'' power spectrum is given by:
\begin{equation}
    P(k) = P_{11}(k) + P_{22}(k) + P_{13}(k).
\end{equation}

Here, $P_{11}(k)$ is the standard linear power spectrum. The next-to-leading order corrections consist of the $P_{22}$ term (arising from the auto-correlation of the second-order field $\langle\delta^{(2)}\delta^{(2)}\rangle$) and the $P_{13}$ term (arising from the cross-correlation of the first and third-order fields $\langle\delta^{(1)}\delta^{(3)}\rangle$):
\begin{equation}
    P_{22}(k) = 2 \int \frac{d^3q}{(2\pi)^3} \left[ F_2(\mathbf{q}, \mathbf{k}-\mathbf{q}) \right]^2 P_{11}(q) P_{11}(|\mathbf{k}-\mathbf{q}|),
\end{equation}
\begin{equation}
    P_{13}(k) = 6 P_{11}(k) \int \frac{d^3q}{(2\pi)^3} F_3(\mathbf{k}, \mathbf{q}, -\mathbf{q}) P_{11}(q).
\end{equation}

While these 1-loop integrals successfully capture the onset of non-linear mode coupling, SPT framework suffers from fundamental breakdown due to divergent behaviors at the limits of integration. Assuming a scale-free linear power spectrum $P_{11}(k) \propto k^n$, these integrals are highly sensitive to two distinct regimes:
\begin{itemize}
    \item \textbf{Ultraviolet (UV) Divergences:} As loop momentum $q \to \infty$, the $F_3$ kernel scales such that the $P_{13}$ integral is proportional to $k^2 \int dq \, P_{11}(q)$. If $n \geq -1$, this integral exhibits a formal UV divergence. Even for a realistic $\Lambda\text{CDM}$ power spectrum where $n \approx -3$ on small scales (meaning the integrals remain strictly finite), SPT still falsely assumes that highly non-linear, small-scale physics (like shell-crossing and virialized halos) can be modeled as a perfect fluid. The 1-loop terms accumulate unphysical contributions from these non-perturbative small scales, causing the SPT predictions to diverge from N-body simulations at high $k$.
    \item \textbf{Infrared (IR) Divergences:} As loop momentum $q \to 0$, the $1/q$ poles in the $F_2$ and $F_3$ kernels cause the individual $P_{22}$ and $P_{13}$ integrals to diverge for $n \leq -1$. While the leading-order IR divergences perfectly cancel each other out when summed ($P_{22} + P_{13}$) due to the equivalence principle, the large equal-and-opposite magnitudes make numerical integration highly unstable. Furthermore, this IR sensitivity physically signifies that large bulk flows are entirely shifting the phases of smaller-scale modes, degrading the convergence of the perturbative series and smearing out features like the Baryon Acoustic Oscillations (BAO).
\end{itemize}
Because of these UV and IR breakdowns, bare SPT can only be trusted on relatively large scales. To address these limitations, Renormalized Perturbation Theory (RPT)~\cite{Crocce:2005xy,Rampf:2022eiu} resums the perturbative expansion to properly capture the IR-driven damping of BAO features. Meanwhile, the Effective Field Theory of Large-Scale Structure (EFTofLSS)~\cite{Baumann:2010tm,Senatore:2014eva,Carrasco:2012cv} introduces counterterms to absorb the UV dependencies, mathematically isolating the large-scale predictions from complex small-scale physics. See Sec.~\ref{subsec:ch3_eft_lss} for more details.
%%%%%%%%%%%%%%%%%%%%%%%%%%%%%%%%%%%%%%%%%%%%%%%%%%%%%%%%%%%%%%%%%%%%%%%%%%%%%
%%%%%%%%%%%%%%%%%%%%%%%%%%%%%%%%%%%%%%%%%%%%%%%%%%%%%%%%%%%%%%%%%%%%%%%%%%%%%
%%%%%%%%%%%%%%%%%%%%%%%%%%%%%%%%%%%%%%%%%%%%%%%%%%%%%%%%%%%%%%%%%%%%%%%%%%%%%
\section{The Bispectrum and Its Redshift-Space Multipoles}
\label{sec:bispectrum}
%%%%%%%%%%%%%%%%%%%%%%%%%%%%%%%%%%%%%%%%%%%%%%%%%%%%%%%%%%%%%%%%%%%%%%%%%%%%%
%%%%%%%%%%%%%%%%%%%%%%%%%%%%%%%%%%%%%%%%%%%%%%%%%%%%%%%%%%%%%%%%%%%%%%%%%%%%%
%%%%%%%%%%%%%%%%%%%%%%%%%%%%%%%%%%%%%%%%%%%%%%%%%%%%%%%%%%%%%%%%%%%%%%%%%%%%%
While the two-point power spectrum $P(k)$ encodes the complete statistical information of a purely Gaussian random field, non-linear gravitational evolution and primordial processes inevitably generate higher-order correlations in the cosmic density field. The leading-order non-Gaussian statistic is the bispectrum $B(\mathbf{k}_1, \mathbf{k}_2, \mathbf{k}_3)$, defined through the connected three-point correlation function in Fourier space:
\begin{equation}
\langle \delta(\mathbf{k}_1), \delta(\mathbf{k}_2), \delta(\mathbf{k}_3) \rangle_c = (2\pi)^3 \delta_D(\mathbf{k}_1 + \mathbf{k}_2 + \mathbf{k}_3) B(\mathbf{k}_1, \mathbf{k}_2, \mathbf{k}_3).
\label{eq:bispectrum_def}
\end{equation}
The Dirac delta function enforces the closure condition $\mathbf{k}_1 + \mathbf{k}_2 + \mathbf{k}_3 = 0$, requiring the three wavevectors to form a closed triangle — a direct consequence of statistical homogeneity. In real space, statistical isotropy guarantees that the real-space bispectrum $B^r(k_1, k_2, k_3)$ is independent of the triangle's spatial orientation, depending solely on its intrinsic shape and size. At tree level in Standard Perturbation Theory, the gravitationally induced matter bispectrum takes the form~\cite{Bharadwaj:2020wkc,Mazumdar:2020bkm,Mazumdar:2022ynd,Bernardeau:2001qr}:
\begin{equation}
B^r(k_1, k_2, k_3) = 2 F_2(\mathbf{k}_1, \mathbf{k}_2) P_L(k_1) P_L(k_2) + \text{2 cyclic permutations},
\label{eq:tree_bispectrum}
\end{equation}
where $F_2$ is the second-order SPT mode-coupling kernel and $P_L(k)$ is the linear matter power spectrum. Since the tree-level bispectrum scales as $B \propto b_1^3\sigma_8^4$, whereas the power spectrum scales as $P \propto b_1^2\sigma_8^2$, a joint analysis of these two statistics breaks the well-known bias-amplitude degeneracy that afflicts power spectrum analyses alone~\cite{Scoccimarro:1997st,Sefusatti:2006pa,Scoccimarro:2000sn}.

The true three-dimensional distribution of galaxies in spectroscopic surveys, however, cannot be mapped directly in real space; it is inferred from observed redshifts, which are displaced from their true values by the line-of-sight  components of the galaxies' peculiar velocities. This distortion is known as Redshift-Space Distortions (RSD), which modifies both the amplitude and the angular structure of all clustering statistics. In redshift space, adopting the plane-parallel approximation with the line-of-sight (LoS) along $\hat{\mathbf{z}}$, the bispectrum $B^s(\mathbf{k}_1, \mathbf{k}_2, \mathbf{k}_3)$ acquires an explicit dependence on the orientation of each wavevector with respect to the LoS through the direction cosines $\mu_a = \hat{\mathbf{z}} \cdot \mathbf{k}_a/k_a$ for $a = 1, 2, 3$. These three cosines are not independent — for a triangle of fixed shape and size, they are entirely determined by the orientation angles and the intrinsic shape parameters, as detailed below. 

Within the framework of Eulerian perturbation theory, the redshift space bispectrum is calculated by replacing the real-space density kernels with their redshift-space counterparts. At linear order, the redshift-space galaxy density contrast is governed by the Kaiser factor, encoded in the first-order kernel~\cite{Kaiser:1984sw}:
\begin{equation}
Z_1(\mathbf{k}_i) = b_1 + f\mu_i^2,
\label{eq:Z1_kernel}
\end{equation}
where $b_1$ is the linear galaxy bias, $f$ is the logarithmic growth rate of structure, and $\mu_i = \hat{\mathbf{k}}_i \cdot \hat{\mathbf{z}}$. At second order, the non-linear coupling of the density and velocity fields is described by the full second-order redshift-space kernel:
\begin{equation}
\begin{aligned}
Z_2(\mathbf{k}_1, \mathbf{k}_2) &= b_1 F_2(\mathbf{k}_1, \mathbf{k}_2) + f\mu_{12}^2 G_2(\mathbf{k}_1, \mathbf{k}_2) + \frac{b_2}{2} + b_{s^2} S_2(\hat{\mathbf{k}}_1,\hat{\mathbf{k}}_2) \\
&\quad + \frac{f\mu_{12} k_{12}}{2} \left(\frac{\mu_1}{k_1} + \frac{\mu_2}{k_2}\right)\left(b_1 + f\mu_3^2\right),
\end{aligned}
\label{eq:Z2_kernel}
\end{equation}
where $\mathbf{k}_{12} = \mathbf{k}_1 + \mathbf{k}_2$, $k_{12} = |\mathbf{k}_{12}|$, and $\mu_{12} = (\mathbf{k}_{12} \cdot \hat{\mathbf{z}})/k_{12}$. Here $b_2$ is the second-order local density bias and $b_{s^2}$ is the tidal bias, with $S_2(\hat{\mathbf{k}}_1, \hat{\mathbf{k}}_2)$ the tidal tensor kernel~\cite{Desjacques:2016bnm}. The explicit dependence of $Z_2$ on the growth rate $f$,  both through the velocity divergence kernel $G_2$ and the density-velocity terms, provides the bispectrum with additional information to constrain the dynamics of structure formation beyond what the power spectrum alone can access. The tree-level redshift-space bispectrum is then constructed by symmetrically summing over the cyclic permutations of the three triangle sides~\cite{Sefusatti:2006pa,Bernardeau:2001qr}:
\begin{equation}
B^s(\mathbf{k}_1, \mathbf{k}_2, \mathbf{k}_3) = 2 Z_1(\mathbf{k}_1) Z_1(\mathbf{k}_2) Z_2(\mathbf{k}_1, \mathbf{k}_2) P_L(k_1) P_L(k_2) + \text{2 cyclic permutations}.
\label{eq:RSD_bispectrum}
\end{equation}

To systematically evaluate $B^s$ over all possible triangle configurations, it is necessary to parameterize the triangle geometry incorporating its shape, size and orientation in the sky.
Following Bharadwaj et al.~\cite{Bharadwaj:2020wkc}, we consider the size of the triangle such that $k_1 \ge k_2 \ge k_3$, where $k_i = |\mathbf{k}_i|$, and define a reference triangle in the $x$-$z$ plane with the primary vector aligned along the $z$-axis, $\tilde{\mathbf{k}}_1 = k_1\hat{\mathbf{z}}$. The triangle geometry is then fully determined by two dimensionless shape parameters: the side-length ratio $t \equiv k_2/k_1$ and the directional cosine $\mu \equiv -\tilde{\mathbf{k}}_1 \cdot \tilde{\mathbf{k}}_2/(k_1 k_2)$, with the second reference vector expressed as:
\begin{equation}
\tilde{\mathbf{k}}_2 = t k_1 \left(-\mu \hat{\mathbf{z}} + \sqrt{1-\mu^2} \hat{\mathbf{x}}\right),
\end{equation}
and the third determined by closure, $\tilde{\mathbf{k}}_3 = -\tilde{\mathbf{k}}_1 - \tilde{\mathbf{k}}_2$. The closure condition combined with the length ordering condition restricts the shape parameters to the domain:
\begin{equation}
0.5 \le t \le 1, \quad 0.5 \le \mu \le 1,  \quad 2 \mu t\ge 1.
\end{equation}
The real-space bispectrum, being orientation-independent, is therefore expressed as $B^r(k_1, \mu, t)$, depending only on the size $k_1$ and the shape parameters $(t, \mu)$.

An arbitrary three-dimensional triangle $(\mathbf{k}_1, \mathbf{k}_2, \mathbf{k}_3)$ of the same shape and size but with a different spatial orientation is obtained by applying a rigid body rotation $\mathcal{R}_{\alpha\beta\gamma} \in SO(3)$ to the reference triangle:
\begin{equation}
\mathbf{k}_1 = k_1 \mathcal{R}_{\alpha\beta\gamma}\hat{\mathbf{z}}, \qquad \mathbf{k}_2 = tk_1\left(-\mu \mathcal{R}_{\alpha\beta\gamma}\hat{\mathbf{z}} + \sqrt{1-\mu^2} \mathcal{R}_{\alpha\beta\gamma}\hat{\mathbf{x}}\right), \qquad \mathbf{k}_3 = -\mathbf{k}_1 - \mathbf{k}_2,
\end{equation}
where the rotation is parameterized by an angle $\alpha$ about a unit axis $\hat{\mathbf{n}}$ defined by polar angles $(\beta, \gamma)$. The rotation acts on an arbitrary reference vector $\tilde{\mathbf{V}}$ as:
\begin{equation}
\mathbf{V} = \cos\alpha \tilde{\mathbf{V}} - \sin\alpha (\hat{\mathbf{n}} \times \tilde{\mathbf{V}}) + (1-\cos\alpha)(\tilde{\mathbf{V}} \cdot \hat{\mathbf{n}})\hat{\mathbf{n}}.
\end{equation}
This formulation replaces the six Cartesian components of $(\mathbf{k}_1, \mathbf{k}_2)$ with the complete parameter set $\{k_1, t, \mu, \alpha, \beta, \gamma\}$, in which $(k_1, t, \mu)$ fix the shape and size while $(\alpha, \beta, \gamma)$ vary the orientation independently. The range $0 \le \alpha \le \pi$, $0 \le \beta \le \pi$, $0 \le \gamma \le 2\pi$ covers all possible orientations. Integration over all triangle orientations $\mathcal{O}$ employs the $SO(3)$ volume element:
\begin{equation}
d^3\mathcal{R}_{\alpha\beta\gamma} = \frac{1}{2}\sin^2\left(\frac{\alpha}{2}\right)\sin\beta \, d\alpha \, d\beta \, d\gamma,
\end{equation}
yielding a total orientational volume $\int_{\mathcal{O}} d^3\mathcal{R}_{\alpha\beta\gamma} = \pi^2$. The redshift-space bispectrum is therefore expressed as $B^s(\alpha, \beta, \gamma, k_1, \mu, t)$, with the three LoS direction cosines $\mu_a$ determined entirely by $(\alpha, \beta, \gamma)$ and $(t, \mu)$ for a triangle of fixed shape and size.

To extract cosmological information from this orientation-dependent signal, $B^s$ is expanded into multipole moments over the $SO(3)$ orientation space. 
For the bispectrum, the simultaneous dependence on $(\mu_1, \mu_2, \mu_3)$ — constrained by the triangle geometry — necessitates a decomposition over the full orientation space. Unlike the power spectrum, which at leading order is described by its monopole, quadrupole, and hexadecapole, the spherical harmonic decomposition of the redshift-space bispectrum generates non-vanishing multipoles up to $L = 8$, including components with $m \neq 0$ depending on the chosen angular parameterization. This rotational framework provides the exact mathematical foundation required to isolate these anisotropic signatures.
\begin{figure}[!h]
\centering
\subfloat{\includegraphics[width=0.5\textwidth]{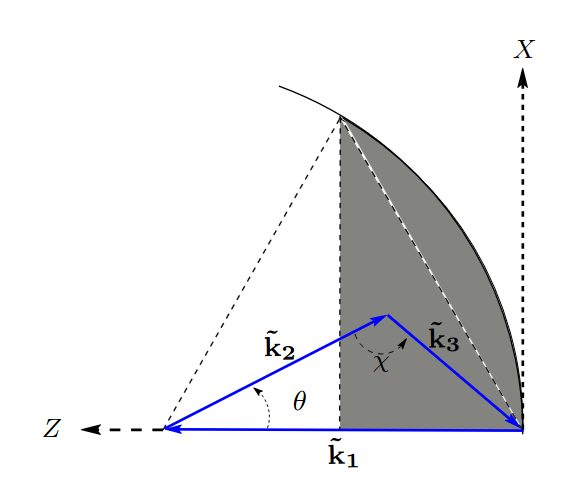}}
\subfloat{\includegraphics[width=0.5\textwidth]{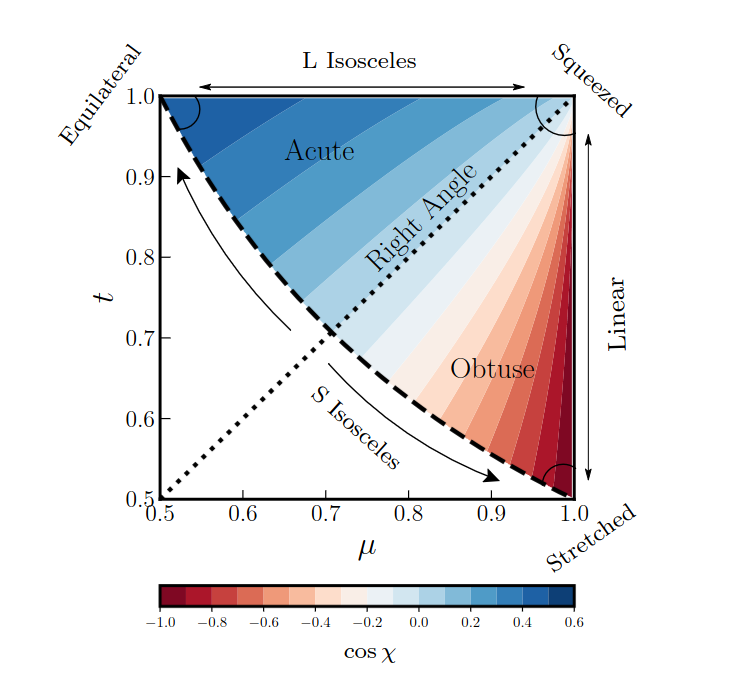}}
\caption[Triangular configuration for bispectrum]{\it \textit{Left:} The two-dimensional reference triangle restricted to the $x$-$z$ plane, with the primary wavevector $\tilde{\mathbf{k}}_1$ aligned along the $z$-axis and $\tilde{\mathbf{k}}_2$ determined by the shape parameters $(\mu, t)$. \textit{Right:} The physical $(t, \mu)$ parameter space encapsulating all admissible closed-triangle geometries, with boundaries and interior regions corresponding to collinear, isosceles, equilateral, and right-angled configurations. Contours of constant $\cos\chi$ are shown for reference. The figure has been reproduced from~\cite{Bharadwaj:2020wkc}.}
\label{fig:triangle_configs}
\end{figure}

The two-dimensional parameter space $(\mu, t)$ uniquely characterizes every possible triangle shape, with distinct boundaries and interior regions corresponding to physically relevant configurations:
\begin{itemize}
\item \textbf{Collinear Triangles ($\mu = 1$):} The boundary $\mu = 1$ defines configurations in which all three wavevectors are collinear ($\chi = 180^\circ$), interpolating between two physically distinct limits: 
\begin{itemize}
\item \textbf{Squeezed Limit ($\mu \to 1, t \to 1$):} Here $k_3 \to 0$ and $\mathbf{k}_1 \approx -\mathbf{k}_2$, describing the coupling between a long-wavelength background mode and small-scale fluctuations. 
\item \textbf{Folded/Stretched Limit ($\mu \to 1, t \to 0.5$):} Here $\tilde{\mathbf{k}}_2 = \tilde{\mathbf{k}}_3 = -\tilde{\mathbf{k}}_1/2$. This configuration is particularly sensitive to the velocity divergence field sourcing the $G_2$ kernel, making it an effective probe of the linear growth rate $f$ through RSD.
\end{itemize}
\item \textbf{Isosceles Boundaries:} The parameter space is bounded by two classes of isosceles configurations. The upper boundary $t = 1$ corresponds to L-isosceles triangles where the two largest sides are equal ($k_1 = k_2$). The lower curved boundary $2\mu t = 1$ corresponds to S-isosceles triangles where the two smaller sides are equal ($k_2 = k_3$).
\item \textbf{Equilateral Limit ($\mu \to 0.5, t \to 1$):} This limit lies at the intersection of the L-isosceles and S-isosceles boundaries, where $k_1 = k_2 = k_3$. 
\item \textbf{Right-Angled and General Triangles:} Configurations satisfying $\mu = t$ correspond to right-angled triangles ($\cos\chi = 0$). Within the interior, the domain $\mu > t$ contains obtuse triangles, while $\mu < t$ encompasses acute triangles.
\end{itemize}

The higher-order multipoles of $B^s$, evaluated across the full configuration space of triangle shapes, constitute the primary observables explored in Chapters~\ref{chap:bispectrum_multipoles} and~\ref{chap:21cm_bispectrum_gravity}. Exploiting this  multipole hierarchy enables the simultaneous constraint of the growth rate $f$, the galaxy bias parameters $(b_1, b_2, b_{s^2})$, the neutrino mass fraction $f_\nu$, and the modified gravity parameter $|f_{R0}|$ — achieving a degree of parameter degeneracy breaking that is inaccessible to power-spectrum-only analyses.
%%%%%%%%%%%%%%%%%%%%%%%%%%%%%%%%%%%%%%%%%%%%%%%%%%%%%%%%%%%%%%%%%%%%%%%%%%%%%
%%%%%%%%%%%%%%%%%%%%%%%%%%%%%%%%%%%%%%%%%%%%%%%%%%%%%%%%%%%%%%%%%%%%%%%%%%%%%
%%%%%%%%%%%%%%%%%%%%%%%%%%%%%%%%%%%%%%%%%%%%%%%%%%%%%%%%%%%%%%%%%%%%%%%%%%%%%
\section{Observational Probes of the Large-Scale Structure}
\label{sec:lss_probes}
%%%%%%%%%%%%%%%%%%%%%%%%%%%%%%%%%%%%%%%%%%%%%%%%%%%%%%%%%%%%%%%%%%%%%%%%%%%%%
%%%%%%%%%%%%%%%%%%%%%%%%%%%%%%%%%%%%%%%%%%%%%%%%%%%%%%%%%%%%%%%%%%%%%%%%%%%%%
%%%%%%%%%%%%%%%%%%%%%%%%%%%%%%%%%%%%%%%%%%%%%%%%%%%%%%%%%%%%%%%%%%%%%%%%%%%%%
%%%%%%%%%%%%%%%%%%%%%%%%%%%%%%%%%%%%%%%%%%%%%%%%%%%%%%%%%%%%%%%%%%%%%%%%%%%%%
%%%%%%%%%%%%%%%%%%%%%%%%%%%%%%%%%%%%%%%%%%%%%%%%%%%%%%%%%%%%%%%%%%%%%%%%%%%%%
\subsection{Galaxy Surveys}
%%%%%%%%%%%%%%%%%%%%%%%%%%%%%%%%%%%%%%%%%%%%%%%%%%%%%%%%%%%%%%%%%%%%%%%%%%%%%
%%%%%%%%%%%%%%%%%%%%%%%%%%%%%%%%%%%%%%%%%%%%%%%%%%%%%%%%%%%%%%%%%%%%%%%%%%%%%
%%%%%%%%%%%%%%%%%%%%%%%%%%%%%%%%%%%%%%%%%%%%%%%%%%%%%%%%%%%%%%%%%%%%%%%%%%%%%
Galaxies form and reside within the potential wells of dark matter halos, making them biased tracers of the underlying matter density field. At leading order, the galaxy overdensity in Fourier space is related to the matter overdensity by:
\begin{equation}
    \delta_g(\mathbf{k}, \eta) = b_1 \,\delta_m(\mathbf{k},\eta) + \cdots,
    \label{eq:bias}
\end{equation}
where $b_1$ is the linear bias parameter, and the ellipsis denotes higher-order bias terms (non-linear bias $b_2$, tidal bias $b_{s^2}$, etc.) that become relevant in the mildly non-linear regime and are the subject of active theoretical development within the Effective Field Theory of Large-Scale Structure and beyond~\cite{Desjacques:2016bnm,Assassi:2014fva,Senatore:2014eva}. Spectroscopic galaxy surveys---such as the completed Baryon Oscillation Spectroscopic Survey (BOSS)~\cite{BOSS:2016hvq}, the ongoing Dark Energy Spectroscopic Instrument (DESI)~\cite{DESI:2016}, and the forthcoming Euclid mission~\cite{Euclid:2011}---measure galaxy redshifts with sufficient precision to reconstruct the three-dimensional distribution of matter over cosmological volumes, spanning billions of light-years.

These surveys yield two foundational cosmological observables. First, the Baryon Acoustic Oscillation feature: the characteristic scale $r_s \approx 147$ Mpc imprinted on the matter power spectrum and correlation function by sound waves propagating in the pre-recombination photon-baryon plasma acts as a standard ruler. By measuring the BAO scale both along and perpendicular to the line of sight, one can simultaneously constrain the angular diameter distance $D_A(z)$ and the Hubble parameter $H(z)$, providing tight geometric constraints on the dark energy equation of state and spatial curvature~\cite{eisenstein2011sdss,Ferreira:2024oph,Miao:2023umi,Bayer:2026zcr,DESI:2024mwx,eBOSS:2020yzd}.

Second, Redshift-Space Distortions: because spectroscopic surveys measure redshifts rather than physical distances, the radial positions of galaxies are modified by Doppler shifts from their peculiar velocities. This introduces a well-characterized anisotropy in the observed clustering pattern. On large, quasi-linear scales, coherent bulk infall of matter into overdensities enhances the clustering amplitude along the line of sight---the Kaiser effect~\cite{Kaiser:1984sw}. In the plane-parallel approximation, the redshift-space galaxy overdensity becomes:
\begin{equation}
    \delta_g^s(\mathbf{k}) = \bigl(b_1 + f\mu^2\bigr)\delta_m(\mathbf{k}),
    \label{eq:rsd_linear}
\end{equation}
where $\mu = \hat{k}\cdot\hat{z}$ is the cosine of the angle between the wavevector and the line of sight, and $f$ is the linear growth rate. On small, highly non-linear scales, virialized random motions within collapsed structures elongate the apparent distribution along the line of sight, producing the characteristic Fingers-of-God effect~\cite{Jackson:1971sky}. The angle-dependent structure of $\delta_g^s$ means that the power spectrum and bispectrum in redshift space has non-zero even multipoles, which contain rich informations to constrain cosmological parameters.
%%%%%%%%%%%%%%%%%%%%%%%%%%%%%%%%%%%%%%%%%%%%%%%%%%%%%%%%%%%%%%%%%%%%%%%%%%%%%
%%%%%%%%%%%%%%%%%%%%%%%%%%%%%%%%%%%%%%%%%%%%%%%%%%%%%%%%%%%%%%%%%%%%%%%%%%%%%
%%%%%%%%%%%%%%%%%%%%%%%%%%%%%%%%%%%%%%%%%%%%%%%%%%%%%%%%%%%%%%%%%%%%%%%%%%%%%
\subsection{Line Intensity Mapping}
%%%%%%%%%%%%%%%%%%%%%%%%%%%%%%%%%%%%%%%%%%%%%%%%%%%%%%%%%%%%%%%%%%%%%%%%%%%%%
%%%%%%%%%%%%%%%%%%%%%%%%%%%%%%%%%%%%%%%%%%%%%%%%%%%%%%%%%%%%%%%%%%%%%%%%%%%%%
%%%%%%%%%%%%%%%%%%%%%%%%%%%%%%%%%%%%%%%%%%%%%%%%%%%%%%%%%%%%%%%%%%%%%%%%%%%%%
Rather than resolving individual sources, Line Intensity Mapping (LIM) measures the aggregate spectral line emission from all sources within a continuous three-dimensional voxel of the observed volume. Because the emission wavelength is known precisely, the observed frequency of a spectral line provides redshift analysis for each voxel, enabling a direct tomographic reconstruction of the cosmic density field over a wide range of redshifts.

The most cosmologically important LIM signal for large-scale structure studies is the 21-cm hyperfine transition of neutral hydrogen (HI), corresponding to the spin-flip of the electron in the ground state~\cite{Bharadwaj:2000av,Pritchard:2008da,pritchard201221,Furlanetto:2009qk,Liu:2012xy,Munoz:2020itp,Furlanetto:2006jb}. In the post-reionization universe ($z \lesssim 6$), the bulk of the neutral hydrogen has been expelled from the IGM and resides in self-shielded damped Lyman-$\alpha$ systems (DLAs) and sub-DLAs within and around galaxies. The 21-cm signal in this regime traces the large-scale distribution of these HI-rich halos and is characterized by a mean brightness temperature~\cite{Camera:2015yqa,Padmanabhan:2023hfr,Padmanabhan:2014zma,Castorina:2016bfm,Berti:2022ilk}:
\begin{equation}
    \bar{T}_b(z) = 189\,h\,\frac{(1+z)^2}{E(z)}\,\Omega_{\rm HI}(z) \; \mathrm{mK},
    \label{eq:Tb_21cm}
\end{equation}
where $E(z) = H(z)/H_0$ and $\Omega_{\rm HI}(z)$ is the comoving HI density parameter, observed to be approximately $\Omega_{\rm HI} \approx 4 \times 10^{-4}$ over the redshift range $0 < z < 6$ from DLA surveys~\cite{Padmanabhan:2023hfr,Castorina:2016bfm,Villaescusa-Navarro:2014cma}. Overdense regions contain more HI-hosting halos and therefore emit more 21-cm radiation; the fluctuations in the brightness temperature thus directly trace the underlying matter density field:
\begin{equation}
    \delta T_b(\mathbf{x},z) = \bar{T}_b(z)\bigl[b_{\rm HI}(z)\,\delta_m(\mathbf{x},z)
    + f\mu^2\delta_m(\mathbf{x},z)\bigr],
\end{equation}
where $b_{\rm HI}$ is the HI bias parameter, calibrated against hydrodynamical simulations and observations of the HI column density distribution. The 21-cm signal at these redshifts is accessible to single-dish and interferometric radio arrays: current instruments include MeerKAT~\cite{MeerKLASS:2017vgf,MeerKLASS:2024ypg}, CHIME~\cite{CHIME:2022kvg,CHIME:2023til,CHIME:2025cee}, and HIRAX~\cite{Newburgh:2016mwi,Crichton:2021hlc,2020SPIE11445E..5OS}, while the Square Kilometre Array (SKA-Mid)~\cite{CosmicVisions21cm:2018rfq,SKA:2018ckk,2015aska.confE..86N} and the proposed Packed Ultra-wideband Mapping Array (PUMA)~\cite{PUMA:2019jwd,Castorina:2020zhz} will dramatically extend the redshift coverage and sensitivity.
Of direct relevance to this thesis, the broad redshift coverage of 21-cm surveys enables sensitivity to the evolving scale-dependent signatures of neutrino free-streaming and modified gravity across a range of cosmic epochs, including intermediate redshifts $1 \lesssim z \lesssim 3$ where galaxy surveys are limited by number density. Chapters~\ref{chap:lya_21cm} and~\ref{chap:21cm_bispectrum_gravity} exploit the 21-cm signal from planned SKA-Mid and PUMA configurations to constrain neutrino properties and modified gravity.
%%%%%%%%%%%%%%%%%%%%%%%%%%%%%%%%%%%%%%%%%%%%%%%%%%%%%%%%%%%%%%%%%%%%%%%%%%%%%
%%%%%%%%%%%%%%%%%%%%%%%%%%%%%%%%%%%%%%%%%%%%%%%%%%%%%%%%%%%%%%%%%%%%%%%%%%%%%
%%%%%%%%%%%%%%%%%%%%%%%%%%%%%%%%%%%%%%%%%%%%%%%%%%%%%%%%%%%%%%%%%%%%%%%%%%%%%
\subsection{The Lyman-$\alpha$ Forest}
%%%%%%%%%%%%%%%%%%%%%%%%%%%%%%%%%%%%%%%%%%%%%%%%%%%%%%%%%%%%%%%%%%%%%%%%%%%%%
%%%%%%%%%%%%%%%%%%%%%%%%%%%%%%%%%%%%%%%%%%%%%%%%%%%%%%%%%%%%%%%%%%%%%%%%%%%%%
%%%%%%%%%%%%%%%%%%%%%%%%%%%%%%%%%%%%%%%%%%%%%%%%%%%%%%%%%%%%%%%%%%%%%%%%%%%%%
The Lyman-$\alpha$ (Ly$\alpha$) forest is one of the most powerful small-scale probes of the matter power spectrum. As light from a background quasar (or bright galaxy) propagates toward the observer, it passes through the diffuse neutral hydrogen content of the intergalactic medium. Neutral hydrogen atoms absorb photons whose rest-frame wavelength corresponds to the Ly$\alpha$ transition at $\lambda = 1216$ \AA; since the IGM is continuously distributed in redshift, the absorption occurs at a series of redshifted wavelengths, producing the characteristic dense thicket of absorption lines in the quasar spectrum known as the Ly$\alpha$ forest, spanning the observed redshift range $z \sim 2$--$5$.

In the fluctuating Gunn-Peterson approximation~\cite{1965ApJ...142.1633G,Weinberg:1998ys,Giallongo:1994ss,Kooistra:2022hzw}, the transmitted flux fraction $\mathcal{F} = e^{-\tau}$ is related to the Ly$\alpha$ optical depth $\tau \propto \rho_{\rm HI} \propto \Delta_b^{2 - 0.7(\gamma-1)}$, where $\Delta_b = \rho_b/\bar{\rho}_b$ is the baryon overdensity and $\gamma$ is the slope of the IGM temperature-density relation. On large scales, the transmitted flux power spectrum is a biased tracer of the matter power spectrum, with the flux bias $b_F$ and the growth rate $f$ encoding the RSD signature. Crucially, the one-dimensional flux power spectrum $P_{1D}(k_\parallel)$, measured along individual quasar sightlines, and the three-dimensional flux power spectrum $P_{3D}(k)$, reconstructed from wide-field surveys of thousands of quasar sightlines (as in BOSS~\cite{BOSS:2016xri} and DESI~\cite{Chaussidon:2022pqg}), probe matter clustering at comoving scales $0.1 \lesssim k \lesssim 10\,h\,\mathrm{Mpc}^{-1}$---an order of magnitude smaller than those accessible to galaxy surveys. This makes the Ly$\alpha$ forest uniquely sensitive to the suppression of the matter power spectrum by neutrino free-streaming.
%%%%%%%%%%%%%%%%%%%%%%%%%%%%%%%%%%%%%%%%%%%%%%%%%%%%%%%%%%%%%%%%%%%%%%%%%%%%%%%%%%%
\subsection{Cross-Correlations as a Multi-Tracer Strategy}
%%%%%%%%%%%%%%%%%%%%%%%%%%%%%%%%%%%%%%%%%%%%%%%%%%%%%%%%%%%%%%%%%%%%%%%%%%%%%%%%%%%
While each observational probe carries its own systematic uncertainties and parameter degeneracies, their cross-correlations provide a powerful complementary strategy that exploits the statistical independence of different tracers. The cross-power spectrum between two observational fields $A$ and $B$:
\begin{equation}
    \langle \tilde{A}(\mathbf{k})\,\tilde{B}^*(\mathbf{k}') \rangle
    = (2\pi)^3\,\delta_D(\mathbf{k} - \mathbf{k}')\,P_{AB}(k)
    \label{eq:cross_ps}
\end{equation}
is free from the independent noise and uncorrelated systematic effects that contaminate the individual auto-spectra. Instrument noise, foreground residuals, and selection function uncertainties that are statistically independent between the two surveys contribute incoherently and vanish in the cross-correlation, while the cosmological signal---common to both tracers---is preserved. Furthermore, the multi-tracer technique~\cite{Seljak:2000jg,Alonso:2015sfa} exploits the fact that two tracers with different bias parameters $b_1^A \neq b_1^B$ share the same underlying matter field, allowing the construction of estimators that cancel cosmic variance on large scales and disentangle bias from growth-rate measurements with precision that cannot be achieved from a single tracer. This strategy is exploited extensively in Chapter~\ref{chap:lya_21cm}, where the Ly$\alpha$--21cm cross-correlation is shown to break degeneracies between the effective interaction coupling in neutrino sector, the spectral amplitude, and the tilt that are unavoidable in single-tracer analyses.
%%%%%%%%%%%%%%%%%%%%%%%%%%%%%%%%%%%%%%%%%%%%%%%%%%%%%%%%%%%%%%%%%%%%%%%%%%%%%
%%%%%%%%%%%%%%%%%%%%%%%%%%%%%%%%%%%%%%%%%%%%%%%%%%%%%%%%%%%%%%%%%%%%%%%%%%%%%
%%%%%%%%%%%%%%%%%%%%%%%%%%%%%%%%%%%%%%%%%%%%%%%%%%%%%%%%%%%%%%%%%%%%%%%%%%%%%
\section{Neutrinos in Cosmological Perturbation Theory}
\label{sec:neutrino_boltzmann}
%%%%%%%%%%%%%%%%%%%%%%%%%%%%%%%%%%%%%%%%%%%%%%%%%%%%%%%%%%%%%%%%%%%%%%%%%%%%%
%%%%%%%%%%%%%%%%%%%%%%%%%%%%%%%%%%%%%%%%%%%%%%%%%%%%%%%%%%%%%%%%%%%%%%%%%%%%%
%%%%%%%%%%%%%%%%%%%%%%%%%%%%%%%%%%%%%%%%%%%%%%%%%%%%%%%%%%%%%%%%%%%%%%%%%%%%%
In Cosmological Perturbation Theory (CPT), neutrinos being massive, plays an important, distinctive role. Because they decoupled while still relativistic at $T_{\nu} \sim 1.5$ MeV, relic neutrinos have large thermal velocities even after Big Bang Nucleosynthesis (BNN). Depending on their mass scale, they become non-relativistic and behaves like a matter component with non-zero anisotropic stress, that necessitates to solve the full Boltzmann hierarchy for entire evolution history of neutrinos. The full perturbation framework is well described in terms of their phase-space distribution function~\cite{dodelson2024modern,Lesgourgues:2006nd,lesgourgues_mangano_miele_pastor_2013}.  
Motivated by the isotropy of the background, we can write the perturbed distribution function as:
\begin{equation}
    f(\mathbf{x}, \hat{p}, p, \eta) = f_0(p)\bigl[1 + \Psi(\mathbf{x}, \hat{p}, p, \eta)\bigr],
\end{equation}
where $f_0(p) = [e^{p/T_\nu} + 1]^{-1}$ is the background Fermi-Dirac distribution and $\Psi$ is the perturbation. Expanding $\Psi$ in a Legendre series, $\Psi = \sum_\ell (-i)^\ell (2\ell+1) \Psi_\ell(\mathbf{k},\eta) \mathcal{L}_\ell(\hat{k}\cdot\hat{p})$, the linearized collisionless Boltzmann (Vlasov) equation in Fourier space yields an infinite hierarchy of coupled multipole equations~\cite{Ma:1995ey,dodelson2024modern,Lesgourgues:2006nd}:
\begin{equation}
    \dot{\Psi}_\ell + \frac{qk}{\epsilon}
    \left[\frac{(\ell+1)\Psi_{\ell+1} - \ell\Psi_{\ell-1}}{2\ell+1}\right]
    = -\dot{\Phi}\,\delta_{\ell 0} - \frac{qk}{\epsilon}\Psi\,\delta_{\ell 1}
    + \frac{1}{6}\frac{d\ln f_0}{d\ln q}\frac{\epsilon}{q}(\dot{h} + 6\dot{\eta})\,\delta_{\ell 2},
    \label{eq:boltzmann_hierarchy}
\end{equation}
where $q = ap$ is the comoving momentum, $\epsilon = (q^2 + a^2 m_\nu^2)^{1/2}$ is the comoving energy, and $m_\nu$ is the neutrino mass. The $\ell = 0$ and $\ell = 1$ confirms that the energy-momentum conservation is respected. 
The quadrupole $\Psi_2$ is of particular physical significance, as it directly sources the neutrino anisotropic stress $\sigma_\nu \propto \int dp\,p^2 f_0 (q/\epsilon)^2 \Psi_2$. This anisotropic stress enters as a source term in the Einstein equations and generates a non-zero difference between the two scalar gravitational potentials~\cite{Bashinsky:2003tk,Follin:2015hya,Baumann:2015rya}:
\begin{equation}
    k^2(\Phi - \Psi) = 12\pi G a^2 \bar{\rho}_\nu \sigma_\nu.
    \label{eq:anisotropic_stress}
\end{equation}
In the $\Lambda$CDM model, this potential difference damps the amplitude of both $\Phi$ and $\Psi$ on sub-horizon scales during radiation domination, and imprints a characteristic phase shift on the CMB acoustic peaks~\cite{Bashinsky:2003tk}. This effect has been recently detected observationally~\cite{Follin:2015hya,Baumann:2015rya}, which provides model-independent evidence for free-streaming radiation in the early universe.

At late times, the most important cosmological effect of massive neutrinos is their thermal free-streaming. Because neutrinos possess large thermal velocities $v_{\rm th} \sim T_\nu / m_\nu$, they cannot be gravitationally confined within potential wells on scales smaller than a characteristic free-streaming length~\cite{1980PhRvL..45.1980B,Lesgourgues:2006nd,lesgourgues_mangano_miele_pastor_2013}. The comoving free-streaming wavenumber, below which neutrino perturbations are suppressed, is given by~\cite{Shoji:2010hm,Levi16}:
\begin{equation}
    k_{\rm FS}(a) = \sqrt{\frac{3}{2}}\frac{\mathcal{H}}{v_{\rm th}}
    \approx 0.82 \left(\frac{m_\nu}{1\,\mathrm{eV}}\right)
    \sqrt{\frac{\Omega_m}{0.3}}\,\frac{H(a)}{H_0}\,h\,\mathrm{Mpc}^{-1}.
    \label{eq:kfs}
\end{equation}
This scale evolves with redshift: at early times when neutrinos are still relativistic, $k_{\rm FS}$ is small (all modes are sub-streaming), while as they become non-relativistic and cool, $k_{\rm FS}$ grows and they begin to cluster on progressively smaller scales.

The neutrino mass density after the non-relativistic transition can be written as $\Omega_\nu h^2 = \sum_{i} m_{\nu,i}/{93.14\,\,{\rm eV}}.$~\cite{Shoji:2010hm,Lesgourgues:2006nd,lesgourgues_mangano_miele_pastor_2013}. The total matter overdensity entering the Poisson equation is now a mass-weighted sum over all species: $\Omega_m\delta_m = \Omega_{cb}\delta_{cb} + \Omega_\nu\delta_\nu$, where the subscript ``$cb$'' denotes the cold (CDM + baryon) component. On scales $k \gg k_{\rm FS}$, the neutrino overdensity $\delta_\nu$ is strongly suppressed relative to the cold component, $|\delta_\nu| \ll |\delta_{cb}|$, because neutrinos have streamed out of the overdensities. The Poisson equation therefore becomes:
\begin{equation}
    k^2\Phi = -\frac{3}{2}\mathcal{H}^2\Omega_m
    \bigl[(1 - f_\nu)\delta_{cb} + f_\nu\delta_\nu\bigr],
    \label{eq:poisson_nu}
\end{equation}
where $f_\nu \equiv \Omega_\nu/\Omega_m$ is the neutrino mass fraction. 
The resulting suppression of the total matter power spectrum on small scales is well approximated by~\cite{Hu:1997mj,Lesgourgues:2006nd,lesgourgues_mangano_miele_pastor_2013}:
\begin{equation}
    \frac{\Delta P(k)}{P(k)}\bigg|_{k \gg k_{\rm FS}} \approx -8\,f_\nu
    = -8\,\frac{\Omega_\nu}{\Omega_m},
    \label{eq:ps_suppression}
\end{equation}
valid to first order in $f_\nu$. For neutrino masses near the current cosmological upper bound of $\sum m_\nu \lesssim 0.12$ eV~\cite{Planck:2018vyg}, this suppression is at the percent level, making precision observations imperative. 
Chapter~\ref{chap:two_fluid_neutrinos} of this thesis is dedicated to a rigorous analytic treatment of these effects within a two-fluid framework for the CDM-baryon and neutrino components, extending prior work to dynamical dark energy backgrounds and deriving closed-form expressions for the growth suppression.
%%%%%%%%%%%%%%%%%%%%%%%%%%%%%%%%%%%%%%%%%%%%%%%%%%%%%%%%%%%%%%%%%%%%%%%%%%%%%
%%%%%%%%%%%%%%%%%%%%%%%%%%%%%%%%%%%%%%%%%%%%%%%%%%%%%%%%%%%%%%%%%%%%%%%%%%%%%
%%%%%%%%%%%%%%%%%%%%%%%%%%%%%%%%%%%%%%%%%%%%%%%%%%%%%%%%%%%%%%%%%%%%%%%%%%%%%
\section{Search for Beyond-Standard-Model Neutrino Interactions}
\label{sec:nu_interactions}
%%%%%%%%%%%%%%%%%%%%%%%%%%%%%%%%%%%%%%%%%%%%%%%%%%%%%%%%%%%%%%%%%%%%%%%%%%%%%
%%%%%%%%%%%%%%%%%%%%%%%%%%%%%%%%%%%%%%%%%%%%%%%%%%%%%%%%%%%%%%%%%%%%%%%%%%%%%
%%%%%%%%%%%%%%%%%%%%%%%%%%%%%%%%%%%%%%%%%%%%%%%%%%%%%%%%%%%%%%%%%%%%%%%%%%%%%
Within the Standard Model, neutrinos are non-interacting and freely streaming after thermal decoupling. However, many well-motivated extensions of the Standard Model predict neutrino self-interactions ($\nu$SI) mediated by light scalar or vector bosons beyond those of the weak force. Such interactions arise naturally in models incorporating a gauged lepton number symmetry ($L_\mu - L_\tau$), Majoron models of neutrino mass generation, or dark sector models where neutrinos couple to a new mediator~\cite{Oldengott:2014qra,Oldengott:2017fhy}.

\sou{From the particle-physics perspective, the motivation for non-standard neutrino interactions is closely tied to the origin of neutrino mass. Neutrino oscillations establish that neutrinos are massive~\cite{Super-Kamiokande:1998kpq,SNO:2002tuh,KamLAND:2004mhv,Capozzi:2021fjo}, which already requires physics beyond the Standard Model. In many mass-generation mechanisms the new sector couples directly to neutrinos: if lepton number is a global symmetry that is broken spontaneously, the associated (pseudo-)Goldstone boson, the Majoron, couples to neutrinos with a strength proportional to their mass~\cite{Chikashige:1980ui,Gelmini:1980re}; if a lepton-flavour symmetry such as $L_\mu - L_\tau$ is gauged, a new vector boson mediates neutrino--neutrino scattering~\cite{He:1990pn}; and neutrinophilic scalars arise generically in models in which neutrinos act as a portal to a dark sector~\cite{Berryman:2022hds}. At energies well below the mediator mass $m_\phi$, all such models reduce to an effective four-neutrino contact interaction of strength $G_{\rm eff} = g_\nu^2/m_\phi^2$~\cite{Cyr-Racine:2013jua,Oldengott:2014qra,Oldengott:2017fhy,Kreisch:2019yzn}, in exact analogy with the Fermi theory of the weak interaction, where $G_F/\sqrt{2} = g^2/8M_W^2$. Crucially, neutrino self-interactions are among the most weakly constrained interactions in particle physics: laboratory bounds from meson and $\tau$ decays, the invisible width of the $Z$ boson and neutrinoless double-beta decay still allow couplings many orders of magnitude stronger than $G_F$, particularly for the $\tau$ flavour~\cite{Blinov:2019gcj,Lyu:2020lps,Berryman:2022hds}. The early Universe, in which neutrinos constitute about $41\%$ of the radiation energy density and their free-streaming directly shapes the gravitational potentials~\cite{Bashinsky:2003tk,Lesgourgues:2006nd}, is therefore a uniquely sensitive laboratory for such interactions, complementary to terrestrial and astrophysical probes such as SN~1987A~\cite{Kolb:1987qy} and high-energy astrophysical neutrinos at IceCube~\cite{Ng:2014pca}. 
% An additional phenomenological motivation is that a delayed onset of neutrino free-streaming has been proposed as a way to alleviate the $H_0$ and $S_8$ tensions~\cite{Kreisch:2019yzn,Lancaster:2017ksf,Das:2020xke,Abdalla:2022yfr}.
}
\begin{figure}[ht!]
\centering
\includegraphics[width= 1.0\textwidth]{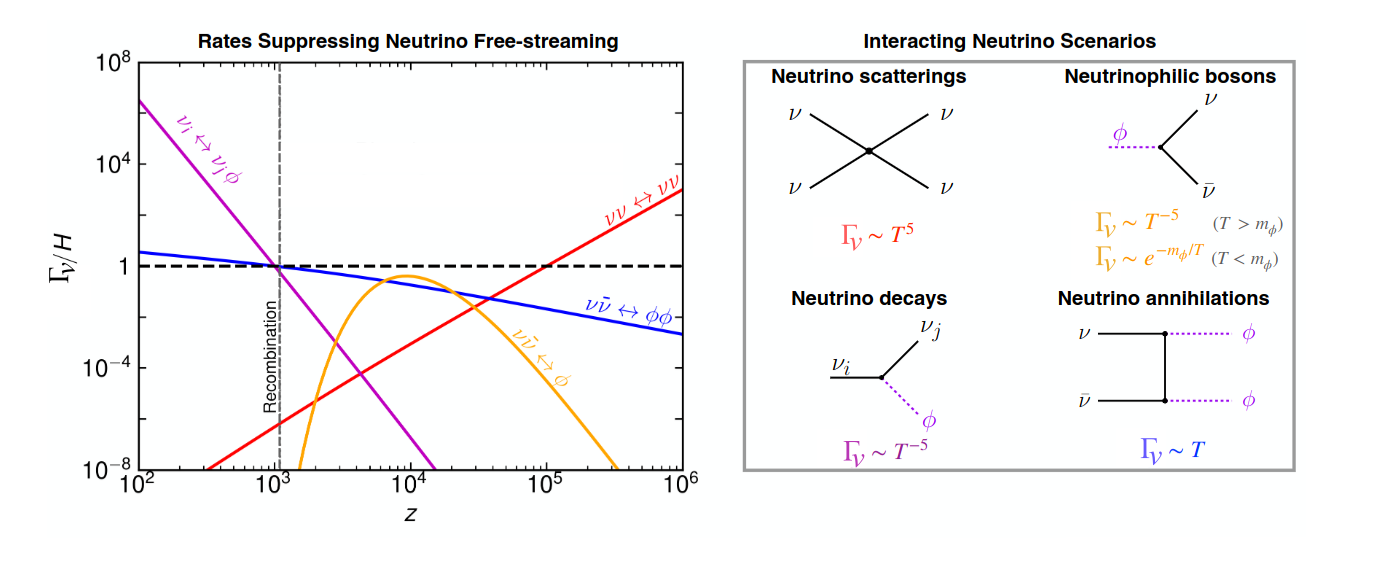}
\caption[The interaction rate as a function of redshift for various BSM neutrino interaction scenarios]{\it The interaction rate $\Gamma_\nu/H$ as a function of redshift for various BSM neutrino interaction scenarios is shown in the \textbf{left panel}, with the corresponding temperature dependence of each interaction illustrated in the \textbf{right panel}. The epoch during which these interactions are active is primarily determined by the ratio $\Gamma_\nu/H$. The figure is adopted from Ref.~\cite{Taule:2022jrz} and edited further by Suvam Pal.}
\label{fig:bsm_int}
\end{figure}

In cosmological studies of these beyond-Standard-Model (BSM) interactions, the rate at which the neutrino anisotropic stress is damped, is typically parameterized as a power law in the neutrino temperature, taking the form $\Gamma_{\nu} \propto T_\nu^{n_{\rm int}} \propto (\frac{1+z}{1+z_{\rm int}})^{n_{\rm int}}$. The temperature exponent, $n_{\rm int}$, is fundamentally determined by the underlying particle physics model, specifically the mass and spin of the mediator and the structure of the interaction vertices. As the Universe expands and $T_\nu$ falls, the interaction rate decreases and eventually becomes subdominant to the Hubble rate; this transition, occurring at an interaction redshift $z_{\rm int}$, sets the onset of free-streaming.

Models characterized by a positive exponent ($n_{\rm int} > 0$) describe interactions where the rate decreases faster than the Hubble expansion. In such scenarios, neutrinos are strongly coupled in the early Universe but start to free-stream prior to or around the epoch of recombination. The canonical scenario of $n_{\rm int} = 5$ arises from neutrino-neutrino scattering ($\nu\nu \leftrightarrow \nu\nu$) mediated by a heavy scalar mediator $\phi$ of mass $m_{\phi} \sim \mathcal{O}(\text{MeV})$. In this regime, the damping rate scales analogously to the weak interaction as $\Gamma_{\nu} \simeq G_{\rm eff}^2 T_\nu^5$. Since this rate decreases rapidly with expansion, decoupling occurs at very high redshifts ($z \gtrsim 10^4$), and its imprints are left on perturbation modes entering the horizon deep within the radiation era~\cite{Kreisch:2019yzn,Kreisch:2022zxp,RoyChoudhury:2020dmd,Das:2020xke,Das:2023npl}.

Other positive exponents correspond to different mediator properties. Interactions mediated by a light scalar often yield an effective $n_{\rm int} = 2$ scaling in the relevant cosmological window, before the temperature drops significantly below the mediator mass. Alternatively, $n_{\rm int} = 1$ models describe neutrino annihilations into massless scalars ($\nu\nu \leftrightarrow \phi\phi$)~\cite{Forastieri:2015paa,Forastieri:2019cuf,Venzor:2022hql}. If one considers Majorana neutrinos coupled to a light pseudoscalar $\phi$ via an interaction Lagrangian $\mathcal{L}_{\rm int} \supset \frac{\lambda}{2} \bar{\nu} \gamma_5 \nu \phi$, the annihilation cross-section scales inversely with the center-of-mass energy squared, leading to a damping rate $\Gamma_{\nu} \simeq 10^{-3} \lambda^4 T_\nu$. Because this rate falls linearly with temperature, these interactions can persist until much closer to recombination ($z_{\rm int} \sim 1800$), leaving distinct phase shifts in the CMB acoustic peaks alongside the characteristic power spectrum suppression~\cite{Taule:2022jrz}.

Models with a negative exponent ($n_{\rm int} < 0$) describe scenarios where the interaction rate grows relative to the Hubble rate as the Universe expands. In these frameworks, neutrinos initially free-stream but become interacting at late times. A primary physical realization of this behavior is neutrino decay ($\nu_i \leftrightarrow \nu_j \phi$), where heavy mass eigenstates decay into lighter eigenstates and a light or massless scalar~\cite{Hannestad:2005ex,Escudero:2019gfk,Chacko:2019nej,Chacko:2020hmh,Barenboim:2020vrr,Chen:2022idm,FrancoAbellan:2021hdb}. For neutrino masses $m_\nu \lesssim 0.1$ eV, the effective rate suppressing free-streaming scales approximately as $\Gamma_{\nu} \propto (1/\tau_\nu) (m_\nu/T_\nu)^5 (\Delta m_\nu^2 / m_\nu^2)^2$, where $1/\tau_\nu$ is the neutrino decay rate. This behavior is accurately captured by the $n_{\rm int} = -5$ parameterization. Since these interactions peak at late times ($z < z_{\rm eq}$), they alter the anisotropic stress at low redshifts, directly impacting the non-linear matter power spectrum and the late-Integrated Sachs-Wolfe (ISW) effect~\cite{Taule:2022jrz}.

Certain BSM frameworks do not follow a simple power law, giving rise to transient interaction regimes. The decays and inverse decays of an eV-scale neutrinophilic boson ($\phi \leftrightarrow \bar{\nu} \nu$)~\cite{Chacko:2003dt,Hannestad:2005ex,Barenboim:2020vrr,Chen:2022idm} introduce a specific temperature-dependent window of interaction. In this scenario, the damping rate scales as $(m_\phi/T_\nu)^5$ at temperatures well above the mediator mass ($m_\phi$), before transitioning to an exponential suppression $e^{-m_\phi/T}$ at lower temperatures. This produces a localized epoch during which neutrinos temporarily cease free-streaming, leaving imprints on specific $k$-modes in the matter power spectrum.

The observational signatures of these diverse $\nu$SI scenarios are encoded in both the CMB and the matter power spectrum. In the CMB temperature and polarization power spectra, the suppression of neutrino anisotropic stress at $z > z_{\rm int}$ modifies the gravitational potential difference $\Phi - \Psi$ and alters the phase and amplitude of the acoustic peaks~\cite{Bashinsky:2003tk, Baumann:2015rya}. In the matter power spectrum, the delayed onset of free-streaming shifts the characteristic suppression~\eqref{eq:ps_suppression} towards smaller scales. Consequently, the power spectrum suppression sets in at higher $k$ compared to the standard free-streaming case, and can be partially degenerate with a change in the neutrino mass sum $\sum m_\nu$ or a tilt in the primordial spectral index.

Disentangling the interaction strength from the sum of neutrino mass requires observational probes sensitive to both the scale and amplitude of the suppression, with access to small scales ($k \gtrsim 0.5\,h\,\text{Mpc}^{-1}$) and high redshifts where the signatures are less affected by non-linear effects and astrophysical uncertainties. Chapters~\ref{chap:neutrino_interactions} and~\ref{chap:lya_21cm} of this thesis address this challenge using galaxy clustering data and novel multi-tracer cross-correlation techniques respectively.

The challenge of disentangling neutrino mass from BSM interactions highlights a broader limitation in large-scale structure cosmology: the problem of parameter degeneracy. This issue becomes even more severe when we consider extensions not just to the particle sector, but to the gravitational sector itself. Just as anomalous neutrino physics can alter the suppression of matter clustering, modifications to General Relativity can actively enhance it. To build a robust cosmological model, it is therefore imperative to understand how theories of modified gravity exhibit degeneracies with neutrino kinematics on the matter power spectrum.
%%%%%%%%%%%%%%%%%%%%%%%%%%%%%%%%%%%%%%%%%%%%%%%%%%%%%%%%%%%%%%%%%%%%%%%%%%%%%
%%%%%%%%%%%%%%%%%%%%%%%%%%%%%%%%%%%%%%%%%%%%%%%%%%%%%%%%%%%%%%%%%%%%%%%%%%%%%
%%%%%%%%%%%%%%%%%%%%%%%%%%%%%%%%%%%%%%%%%%%%%%%%%%%%%%%%%%%%%%%%%%%%%%%%%%%%%
\section{Modified Gravity: The Hu-Sawicki $f(R)$ Model}
\label{sec:modified_gravity}
%%%%%%%%%%%%%%%%%%%%%%%%%%%%%%%%%%%%%%%%%%%%%%%%%%%%%%%%%%%%%%%%%%%%%%%%%%%%%
%%%%%%%%%%%%%%%%%%%%%%%%%%%%%%%%%%%%%%%%%%%%%%%%%%%%%%%%%%%%%%%%%%%%%%%%%%%%%
%%%%%%%%%%%%%%%%%%%%%%%%%%%%%%%%%%%%%%%%%%%%%%%%%%%%%%%%%%%%%%%%%%%%%%%%%%%%%
The late-time accelerated expansion of the Universe, first discovered from observations of Type Ia
supernovae~\cite{SupernovaCosmologyProject:1997zqe,SupernovaCosmologyProject:1998vns,Schmidt:2012xxa,Weinberg:1988cp,Peebles:2002gy}, is the most profound observational puzzle in modern
cosmology. Thus far, the theoretical framework developed, has rested on two foundational assumptions: that General Relativity correctly describes gravity on all cosmological scales, and that the observed late-time accelerated expansion is sourced by a cosmological constant $\Lambda$ with equation of state $w = -1$. While $\Lambda$ provides an excellent fit to current data, its interpretation as the
energy density of the quantum vacuum is plagued by a fine-tuning problem of many orders of
magnitude~\cite{Weinberg:1988cp,Scali:2025keu,Carroll:2000fy,Peebles:2002gy}.
On the observational side, emerging tensions between early- and late-Universe measurements of $H_0$ and $S_8 \equiv \sigma_8\sqrt{\Omega_m/0.3}$ hint at the possibility that the standard cosmological model may require extension beyond a simple cosmological constant~\cite{Verde:2019ivm,Riess:2021jrx,Abdalla:2022yfr,Planck:2018vyg}. Together, these considerations have motivated a broad class of modified gravity theories, in which the accelerated expansion and the growth of large-scale structure both emerge from a modification of the gravitational action itself, rather than from the introduction of a new dark 
energy fluid.

A widely studied class of such theories replaces the Ricci scalar $R$ in the Einstein-Hilbert
action with a general function $R + f(R)$:
\begin{equation}
    S = \int d^4x \sqrt{-g}\,\left[\frac{M_{\rm Pl}^2}{2}\bigl(R + f(R)\bigr)
    + \mathcal{L}_{\rm matter}\right].
    \label{eq:fR_action}
\end{equation}
Varying this action with respect to the metric yields fourth-order field equations, which can be recast as GR plus a new scalar degree of freedom: the scalaron $\phi \equiv f_R \equiv df/dR$, which mediates a long-range fifth force. The Compton wavelength of the scalaron determines the range of this fifth force, and the effective gravitational constant is enhanced to $G_{N, \rm eff} = (4/3)G$ on scales smaller than the Compton wavelength.

The Hu-Sawicki model~\cite{Hu:2007nk} specifies a functional form for $f(R)$ constructed to satisfy several key observational requirements simultaneously: it reproduces a $\Lambda$CDM-like background expansion history, satisfies Solar System constraints through the chameleon screening mechanism, and produces a detectable enhancement of structure growth on cosmological scales. The model takes the form:
\begin{equation}
    f(R) = -m^2\,\frac{c_1\,(R/m^2)^n}{c_2\,(R/m^2)^n + 1},
    \label{eq:hs_fR}
\end{equation}
where $m^2 = H_0^2\Omega_m$ sets the mass scale, $c_1$ and $c_2$ are dimensionless parameters, and $n$ is a positive integer (typically $n=1$). In the cosmologically relevant limit $R \gg m^2$, this reduces to an effective cosmological constant $\Lambda_{\rm eff} = m^2 c_1 /(2c_2)$ plus a small running correction. The free parameter of the model is conventionally taken to be the present-day background value of the scalaron: $f_{R0}\equiv f_R(R_0)$, with current observational constraints placing $|f_{R0}| \lesssim 10^{-5}$ from CMB and large-scale structure data~\cite{Hu:2007nk,DeFelice:2010aj,Sotiriou:2008rp,Vogt:2024pws,Sotiriou:2006hs}.

The chameleon screening mechanism~\cite{Khoury:2003aq,Cautun:2017tkc,Bose:2016wms,Capozziello:2007eu,Khoury:2003rn,Khoury:2003aq,} is the key feature that allows this model to satisfy stringent Solar System tests of gravity. The effective mass of the scalaron depends on the local matter density:
\begin{equation}
    m_{\rm eff}^2 = \frac{1}{3 f_{RR}(R)} \approx \frac{R}{3 f_{RR}},
\end{equation}
where $f_{RR} \equiv d^2f/dR^2$. In high-density environments, such as within the Solar System or in the vicinity of collapsed objects, the background curvature $R$ is large, $m_{\rm eff}$ is correspondingly large, and the Compton wavelength of the scalaron is negligibly small--the fifth force is screened and General Relativity is recovered. Conversely, in low-density environments such as cosmic voids and large-scale filaments, the curvature is low, $m_{\rm eff}$ is small, and the fifth force operates over cosmological distances, enhancing the effective gravitational constant by the factor $4/3$.

The cosmological signature of the Hu-Sawicki model on the matter power spectrum and growth rate is a scale-dependent enhancement: on scales larger than the present-day Compton wavelength $\lambda_C = 32\sqrt{|f_{R0}|/10^{-4}}\,h^{-1}$ Mpc, gravity is well approximated by General Relativity; on smaller scales, the fifth force amplifies the power spectrum amplitude and increases the growth rate above its General Relativity prediction. This gives rise to one of the most significant parameter degeneracies in large-scale structure cosmology: massive neutrinos suppress the matter power spectrum and growth rate, while $f(R)$ gravity enhances
them. A cosmological model incorporating both effects can mimic a standard $\Lambda$CDM power spectrum across a wide range of scales, rendering independent constraints on $\sum m_\nu$ and $|f_{R0}|$ from the two-point power spectrum alone extremely challenging~\cite{2010PThPh.124..541M,Li:2015poa,Baldi:2013iza}. 

The bispectrum provides a means to break this degeneracy.  The scale-dependent $G_{N,\rm eff}$ of the Hu-Sawicki model modifies the SPT kernels $F_2$ and $G_2$ into explicitly scale-dependent functions, $F_2 \to F_2^{\rm HS}(\mathbf{k}_1, \mathbf{k}_2, k_1, k_2, \lambda_C)$ and similarly for $G_2$. Since the bispectrum is sensitive to the full triangle dependence of these modified mode-coupling kernels, it can distinguish the linear, scale-independent suppression induced by neutrino free-streaming from the configuration-dependent, scale-dependent enhancement arising from the fifth force. The characteristic triangle configurations and multipoles where this discrimination is most powerful are identified and quantified in Chapters~\ref{chap:bispectrum_multipoles} and~\ref{chap:21cm_bispectrum_gravity}.

Ultimately, the interplay between massive neutrinos, beyond-Standard-Model interactions, and $f(R)$ gravity presents one of the most complex balancing acts in modern cosmology. Standard massive neutrinos dampen structure growth; neutrino self-interactions delay and reshape this damping; and modified gravity actively counteracts it by amplifying structure formation. Because the linear matter power spectrum cannot uniquely separate these overlapping effects, breaking this three-way degeneracy requires pushing beyond linear, two-point statistics. As explored in the subsequent chapters, harnessing higher-order statistics like the bispectrum, alongside novel multi-tracer techniques, provides the necessary leverage to isolate these competing fundamental forces.
%%%%%%%%%%%%%%%%%%%%%%%%%%%%%%%%%%%%%%%%%%%%%%%%%%%%%%%%%%%%%%%%%%%%%%%%%%%%%
%%%%%%%%%%%%%%%%%%%%%%%%%%%%%%%%%%%%%%%%%%%%%%%%%%%%%%%%%%%%%%%%%%%%%%%%%%%%%
%%%%%%%%%%%%%%%%%%%%%%%%%%%%%%%%%%%%%%%%%%%%%%%%%%%%%%%%%%%%%%%%%%%%%%%%%%%%%
\section{Statistical Framework: Bayesian Inference and Forecasting}
\label{sec:bayesian_fisher}
%%%%%%%%%%%%%%%%%%%%%%%%%%%%%%%%%%%%%%%%%%%%%%%%%%%%%%%%%%%%%%%%%%%%%%%%%%%%%
%%%%%%%%%%%%%%%%%%%%%%%%%%%%%%%%%%%%%%%%%%%%%%%%%%%%%%%%%%%%%%%%%%%%%%%%%%%%%
%%%%%%%%%%%%%%%%%%%%%%%%%%%%%%%%%%%%%%%%%%%%%%%%%%%%%%%%%%%%%%%%%%%%%%%%%%%%%
To rigorously confront the theoretical predictions of large-scale structure--from the clustering of massive neutrinos to the scale-dependent enhancements of modified gravity---with observational data, modern cosmology relies largely on Bayesian statistics. Unlike frequentist approaches, Bayesian inference provides a mathematically consistent framework to update our knowledge of cosmological parameters as new data becomes available, explicitly incorporating prior theoretical bounds or constraints from independent experiments.

The foundation of this framework is Bayes' theorem, which relates the posterior probability distribution of a set of model parameters $\boldsymbol{\theta}$ given the observed data $\mathbf{D}$ and an underlying theoretical model $\mathcal{M}$:
\begin{equation}
    P(\boldsymbol{\theta}|\mathbf{D}, \mathcal{M}) = \frac{\mathcal{L}(\mathbf{D}|\boldsymbol{\theta}, \mathcal{M}) \pi(\boldsymbol{\theta}|\mathcal{M})}{\mathcal{E}(\mathbf{D}|\mathcal{M})}.
\end{equation}
Here, $\mathcal{L}(\mathbf{D}|\boldsymbol{\theta}, \mathcal{M})$  is the likelihood function, quantifying the probability of observing the data given the model parameters. $\pi(\boldsymbol{\theta}|\mathcal{M})$  is the prior probability distribution encoding theoretical expectations or constraints from independent measurements; and $\mathcal{E}(\mathbf{D}|\mathcal{M})$ is the Bayesian evidence, which serves primarily as a normalisation constant for parameter estimation and as the central quantity in model comparison.

For CMB and large-scale structure analyses, under the assumption of Gaussian initial fluctuations, the likelihood is typically constructed as a multivariate Gaussian:
\begin{equation}
    -2 \ln \mathcal{L} = \sum_{i,j} \bigl[ \mathbf{D}_i - \mathbf{T}_i(\boldsymbol{\theta}) \bigr] \mathbf{C}^{-1}_{ij} \bigl[ \mathbf{D}_j - \mathbf{T}_j(\boldsymbol{\theta}) \bigr] + \ln |\mathbf{C}| + \text{const},
\end{equation}
where $\mathbf{T}(\boldsymbol{\theta})$ represents the theoretical prediction (such as the non-linear matter power spectrum or the redshift-space bispectrum multipoles), and $\mathbf{C}$ is the data covariance matrix, which encapsulates statistical uncertainties, cosmic variance, and instrumental noise.

The posterior probability distribution over the higher dimensional parameter spaces (like six standard $\Lambda$CDM parameters supplemented by extensions such as the neutrino mass sum $\sum m_\nu$, the interaction redshift $z_{\rm int}$) is sampled Markov Chain Monte Carlo (MCMC) methods~\cite{Lewis:2002ah,2010LNP...800..147V,2013PASP..125..306F}. MCMC algorithms, including the Metropolis--Hastings algorithm and modern affine-invariant ensemble samplers, generate a stochastic exploration of the parameter space whose stationary distribution converges to the target posterior. Marginalisation over nuisance parameters — such as stochastic galaxy bias contributions or shot noise amplitudes — is performed directly from the resulting chain samples, yielding robust credible intervals on the fundamental physical quantities governing cosmic expansion and structure growth.

While MCMC is the standard tool for parameter extraction from existing datasets, the optimisation of future survey configurations --such as SKA1-Mid, Euclid, or CMB-S4 --requires a complementary forecasting approach. The Fisher information matrix formalism~\cite{Tegmark:1996bz} provides a means to predict the ultimate parameter precision attainable by a given survey under the assumption that the fiducial model is correct. It is defined as the expectation value of the second derivative of the log-likelihood: 
\begin{equation}
    F_{ij} = - \left\langle \frac{\partial^2 \ln \mathcal{L}}{\partial \theta_i \partial \theta_j} \right\rangle.
\end{equation}

By the Cram\'{e}r-Rao bound, the inverse of the Fisher matrix provides a lower bound on the parameter covariance, such that the marginalized $1\sigma$ uncertainty on parameter $\theta_i$ satisfies $\sigma(\theta_i) \ge \sqrt{(\mathbf{F}^{-1})_{ii}}$. For Gaussian-distributed observables, such as the galaxy power spectrum or bispectrum evaluated on large to intermediate scales, the Fisher matrix reduces to a sum over the derivatives of the theoretical signal weighted by the inverse covariance. 

This forecasting formalism is uniquely powerful for assessing how novel statistical tools can break parameter degeneracies. 
By computing the Fisher matrix for the full redshift-space bispectrum multipole hierarchy, one can quantitatively demonstrate how the inclusion of configuration-dependent non-linear mode coupling breaks these degeneracies. Crucially, to ensure these statistical forecasts provide an observable robust against instrumental systematics. Keeping in mind that one must simultaneously include and marginalize over complex astrophysical uncertainties, isolating the pure cosmological signal from local observational artifacts.
%%%%%%%%%%%%%%%%%%%%%%%%%%%%%%%%%%%%%%%%%%%%%%%%%%%%%%%%%%%%%%%%%%%%%%%%%%%%%
%%%%%%%%%%%%%%%%%%%%%%%%%%%%%%%%%%%%%%%%%%%%%%%%%%%%%%%%%%%%%%%%%%%%%%%%%%%%%
%%%%%%%%%%%%%%%%%%%%%%%%%%%%%%%%%%%%%%%%%%%%%%%%%%%%%%%%%%%%%%%%%%%%%%%%%%%%%
\section{Motivation and Organization of the Thesis}
\label{sec:thesis_outline}
%%%%%%%%%%%%%%%%%%%%%%%%%%%%%%%%%%%%%%%%%%%%%%%%%%%%%%%%%%%%%%%%%%%%%%%%%%%%%
%%%%%%%%%%%%%%%%%%%%%%%%%%%%%%%%%%%%%%%%%%%%%%%%%%%%%%%%%%%%%%%%%%%%%%%%%%%%%
%%%%%%%%%%%%%%%%%%%%%%%%%%%%%%%%%%%%%%%%%%%%%%%%%%%%%%%%%%%%%%%%%%%%%%%%%%%%%
The overarching theme of this thesis is a rigorous study of competing physical effects in the large-scale structure of the Universe: the suppression of structure growth by massive and interacting neutrinos, and its potential enhancement by modifications of gravity. Both effects leave imprints on the statistical properties of the matter distribution, but these imprints are partially degenerate in the two-point power spectrum.
% ---the workhorse of current and past large-scale structure analyses. 
Higher-order statistics (the bispectrum) and multi-tracer cross-correlations at intermediate and high redshifts provide the observational leverage required to break these degeneracies and simultaneously constrain neutrino physics and the nature of gravity.

This thesis approaches the problem on multiple fronts: from the linear to the mildly non-linear regime; from standard free-streaming neutrinos to BSM interacting scenarios; from low-redshift galaxy surveys to the intermediate-redshift Ly$\alpha$ forest and 21-cm intensity mapping; and from the power spectrum to the full bispectrum multipole hierarchy. The remainder of the thesis is organized as follows:

\begin{itemize}
    \item \textbf{Chapter~\ref{chap:two_fluid_neutrinos}: Analytic Two-fluid Analysis with Massive Neutrinos.}
    This chapter is based on the paper listed as item [1] in the List of Publications: Sourav Pal, Rickmoy Samanta and Supratik Pal, ``Revisiting coupled CDM--massive neutrino perturbations in diverse cosmological backgrounds'', JCAP 12 (2023) 004, arXiv:2305.12830.
    This chapter establishes the linear perturbation framework for a coupled two-fluid system: the cold (CDM +
    baryon) component and the massive neutrino component.
    Working perturbatively in the small parameter
    $f_\nu \ll 1$, we derive analytic and semi-analytic solutions for the growth factor, the
    linear growth rate $f(k,a)$, and the resulting suppression of the total matter power spectrum
    $\Delta P(k)/P(k)$. A key result is a closed-form expression for the scale-dependent
    suppression as a function of $f_\nu$, $\Omega_m$, and the dark energy equation of state,
    validated against full numerical Boltzmann codes (\texttt{CLASS}). We extend this framework
    beyond $\Lambda$CDM to dynamical dark energy backgrounds parametrized by both the
    constant $w$ and the time-evolving Chevallier-Polarski-Linder (CPL) form $w(a) = w_0 + w_a(1-a)$,
    demonstrating how the interplay between the background expansion history and neutrino
    free-streaming modifies the suppression amplitude in a characteristic, model-dependent way.

    \item \textbf{Chapter~\ref{chap:neutrino_interactions}: Neutrino Interactions in Galaxy Clustering.}
    This chapter is based on the paper listed as item [2] in the List of Publications: Sourav Pal, Rickmoy Samanta and Supratik Pal, ``Exploring neutrino interactions in light of present and upcoming galaxy surveys'', JCAP 03 (2025) 047, arXiv:2409.03712.
    Moving into the mildly non-linear regime and the observational arena of spectroscopic galaxy
    surveys, this chapter investigates the imprint of BSM early-universe neutrino self-interactions
    on the observed galaxy clustering signal. We parametrize the interaction by a
    temperature-dependent collision rate $\Gamma_\nu \propto T_\nu^{n_{\rm int}}$, where the
    exponent $n_{\rm int}$ encodes the nature of interaction.
    To model the power spectrum at the mildly non-linear scales probed by BOSS,
    we employ the EFT of LSS framework, which systematically marginalizes over the effects of
    small-scale modes via counterterms and stochastic noise parameters, ensuring robust inference
    from the full shape of the power spectrum multipoles.
    We present joint constraints on $z_{\rm int}$, $\sum m_\nu$, and the standard
    $\Lambda$CDM parameters from the BOSS DR12 galaxy power spectrum monopole ($\ell=0$) and
    quadrupole ($\ell=2$), and quantify the degeneracies between the interaction redshift and the sum of 
    neutrino mass. We also present the Fisher matrix forecasts analysis combining the Euclid spectroscopic
    galaxy survey with the CMB-S4 experiment, quantifying the expected improvements in
    $\sigma(z_{\rm int})$ and $\sigma(\sum m_\nu)$ that will be achievable in the coming decade.

    \item \textbf{Chapter~\ref{chap:lya_21cm}: Neutrino Interactions from the
    Ly$\alpha$--21cm Cross-Correlation.}
    This chapter is based on the paper listed as item [10] in the List of Publications: Sourav Pal and Supratik Pal, ``Neutrino self-interactions in post-reionization era: Lyman-$\alpha$, 21-cm and cross-spectra'', arXiv:2604.15287.
    The strongly interacting (SI$_\nu$) and moderately interacting (MI$_\nu$) neutrino scenarios of
    Chapter~\ref{chap:lya_21cm} predict signatures on scales $k \gtrsim 0.5\,h\,\text{Mpc}^{-1}$
    at $z \sim 2$--$4$ that fall beyond the perturbative reach and redshift range of galaxy
    surveys. This chapter pushes the observational frontier to these smaller scales and higher
    redshifts by exploiting the cross-correlation power spectrum between the Ly$\alpha$ forest
    flux and the post-reionization 21-cm brightness temperature. We develop a self-consistent
    theoretical model for $P_{\rm Ly\alpha \times 21cm}(k, z)$, incorporating the respective
    effective biases and RSD kernels of each tracer, and assess the covariance structure of the
    cross-spectrum estimator. A central demonstration of this chapter is that the Ly$\alpha$--21cm
    cross-correlation breaks the parameter degeneracy between the effective 
    coupling strength $G_{\rm eff}$, the primordial amplitude $A_s$, and the spectral tilt $n_s$,
    We conduct a full Fisher matrix forecast for a reference survey configuration
    combining SKA1-Mid (21-cm), DESI-like (Ly$\alpha$), and CMB-S4 (CMB priors), and demonstrate
    that the multi-tracer cross-correlation can discriminate the SI$_\nu$ and MI$_\nu$ models while
    simultaneously providing competitive constraints on $\sum m_\nu$.

    \item \textbf{Chapter~\ref{chap:bispectrum_multipoles}: Neutrinos and Modified Gravity in Galaxy
    Bispectrum Multipoles.} This chapter is based on the papers listed as items [3] and [6] in the List of Publications: (i) Sourav Pal, Debanjan Sarkar, Rickmoy Samanta and Supratik Pal, ``Redshift-space galaxy bispectrum in presence of massive neutrinos: a multipole expansion approach for Euclid'', Mon.\ Not.\ Roy.\ Astron.\ Soc.\ 542, 223--239(2025), arXiv:2505.01270; and (ii) Sourav Pal, Debanjan Sarkar and Alejandro Avil\'es, ``Tracing Signatures of Modified Gravity in Redshift-Space Galaxy Bispectrum Multipoles: Prospects for Euclid'', Phys.\ Rev.\ D 113 (2026) 103505, arXiv:2508.19106.
    
    This chapter directly confronts another important facet of the thesis, namely degeneracy between massive neutrino suppression and $f(R)$ modified gravity enhancement in
    the matter power spectrum. We approach this through the galaxy bispectrum in redshift space.
    Working at tree level in SPT, we construct the full redshift-space galaxy bispectrum
    incorporating the scale-dependent modifications to the $F_2$ and $G_2$ kernels induced by the
    Hu-Sawicki $f(R)$ model, and implement the suppression of the growth factor and Poisson
    equation sourcing due to massive neutrinos. We perform a complete spherical harmonic
    decomposition of the anisotropic redshift-space bispectrum, computing all non-vanishing
    multipoles $B_L^m(k_1, k_2, k_3)$ up to hexadecapole order as functions of the triangle configurations. Through a systematic analysis of the signal-to-noise ratio per
    multipole and the Fisher information matrix, we identify the triangle shapes (particularly
    the folded and squeezed configurations) and the multipole orders sensitive to neutrino mass fraction and $|f_{R0}|$.
    We forecast the constraints on the joint parameter space $\{\sum m_\nu, |f_{R0}|, b_1\}$
    achievable with the Euclid spectroscopic survey, quantifying the  detectable region
    from including bispectrum multipoles beyond the monopole.

    \item \textbf{Chapter~\ref{chap:21cm_bispectrum_gravity}: Bispectrum Multipoles in the Post-reionization
    Epoch.}
    This chapter is based on the paper listed as item [8] in the List of Publications: Sourav Pal and Debanjan Sarkar, ``Redshift-space 21-cm bispectrum multipoles as an SKA-era gravity test in the post-reionization Universe'', arXiv:2601.18862.
    The final chapter extends the bispectrum formalism and modified gravity analysis of
    Chapter~\ref{chap:21cm_bispectrum_gravity} to the 21-cm intensity mapping field in the post-reionization
    universe at $z \lesssim 6$. We construct a tree-level perturbation theory model for the
    21-cm bispectrum that consistently incorporates: (i) local Eulerian HI bias up to second
    order, including the quadratic density bias $b_2$ and tidal bias $b_{s^2}$; (ii) large-scale
    Kaiser-type RSD enhancements; (iii) small-scale Fingers-of-God damping of the velocity
    dispersion; and (iv) the scale-dependent modifications to the non-linear kernels from the
    Hu-Sawicki $f(R)$ model. We perform the full spherical harmonic decomposition of the
    redshift-space 21-cm bispectrum multipoles and develop a comprehensive signal-to-noise
    forecast for an SKA-Mid-like survey as a function of redshift bin, triangle configuration,
    and multipole order. We demonstrate that the 21-cm bispectrum quadrupole ($L=2$) from
    folded and near-squeezed triangle configurations provides particularly strong sensitivity to
    departures from GR, complementing and extending the constraints from the galaxy bispectrum of
    Chapter~\ref{chap:bispectrum_multipoles} to higher redshifts where non-linear effects are reduced
    and the modified gravity signal is distinct.
\end{itemize}

\part{Two-Point Statistics as Probes of Neutrino Cosmology}\label{part:two-point}
%%%%%%%%%%%%%%%%%%%%%%%%%%%%%%%%%%%%%%%%%%%%%%%%%%%%%%%%%
%% CHAPTER 2: ANALYTIC TWO-FLUID ANALYSIS WITH MASSIVE NEUTRINOS
%%%%%%%%%%%%%%%%%%%%%%%%%%%%%%%%%%%%%%%%%%%%%%%%%%%%%%%%%
\begin{savequote}[8cm]
  Everything should be made as simple as possible, but not simpler.
  \qauthor{--- Albert Einstein}
\end{savequote}

% --- Optional Thesis Preamble Additions ---
% \usepackage{mathpazo} % For Palatino fonts
% \usepackage{xcolor}
% \definecolor{thesisMaroon}{RGB}{128,0,0}
% \definecolor{thesisTeal}{RGB}{0,128,128}
% \usepackage{graphicx}
% \usepackage{amsmath, mathtools}
% ------------------------------------------

% \chapter{ANALYTIC TWO-FLUID ANALYSIS WITH MASSIVE NEUTRINOS}
\chapter{Analytic Two-fluid Analysis with massive neutrinos}
\label{chap:two_fluid_neutrinos}
\minitoc

\section{Introduction}
\label{sec:intro}

Over the last few decades, the $\Lambda$CDM model has established itself as the standard framework of modern cosmology. With only six parameters, it can explain a broad range of observational data remarkably well, from the temperature anisotropies of the cosmic microwave background to the clustering of galaxies on large scales \cite{Planck:2018vyg,BOSS:2016wmc,BOSS:2016hvq,BOSS:2016psr,eBOSS:2020fvk,eBOSS:2020tmo,eBOSS:2020yzd,AtacamaCosmologyTelescope:2025blo,AtacamaCosmologyTelescope:2025nti}. At its core, the model posits a cosmological constant $\Lambda$ responsible for the observed accelerated expansion, with cold dark matter and baryons treated together as the dominant gravitating fluid. Despite its success, this minimal picture is manifestly incomplete. Cosmic constituents beyond $\Lambda$ and CDM are known to leave measurable imprints on both the background expansion and the growth of perturbations, and as cosmological surveys grow ever more precise, these contributions can no longer be safely ignored.

Among such extensions, massive neutrinos stand out as arguably the most theoretically motivated. Neutrino oscillation experiments have established a strong lower bound on the sum of neutrino masses: $\sum m_\nu \gtrsim 0.06$ eV  and $\sum m_\nu \gtrsim 0.10$ eV, for the normal ordering (NO) and inverted ordering (IO) respectively~\cite{LSND:2001aii,LSND:1995lje}. On the other hand, combined analyses of CMB and BAO data constrain this sum to $\sum m_\nu \lesssim 0.15$ eV (for NO) and $\sum m_\nu \lesssim 0.17$ eV (for IO)~\cite{Planck:2018vyg,BOSS:2016wmc,Tanseri:2022zfe,RoyChoudhury:2019hls}, a bound complemented by direct laboratory measurements from $\beta$-decay experiments \cite{KATRIN:2021uub}. This  narrow allowed window makes the neutrino mass one of the most sought-after targets for upcoming large-scale structure surveys, including Euclid \cite{Euclid:2011} and LSST \cite{LSST:2017ags}. From a cosmological perspective, accounting for massive neutrinos is critical for two main reasons. First, the sum of the neutrino masses, $\sum m_\nu$, is largely degenerate with parameters like $H_0$ and $\sigma_8$. If the neutrino sector isn't modeled accurately, this can introduce systematic biases into our estimates of other cosmological quantities \cite{Bernal:2016gxb}. Second, the free-streaming behavior of neutrinos suppresses small-scale matter clustering. This leaves a distinct, time- and scale-dependent signature on the matter power spectrum---a signal that next-generation surveys are explicitly designed to capture.

While the cosmological constant remains the simplest  explanation for the observed late-time acceleration, it carries well-known theoretical challenges~\cite{Perivolaropoulos:2021jda} as well. The coincidence problem and the discrepancy between the observed and theoretically expected values of vacuum energy have long troubled physicists, and these difficulties have naturally spurred interest in dynamical dark energy models and various phenomenological parametrizations. Given that dark energy begins to dominate the energy budget only at relatively recent epochs, around $z \sim 0.4$, its influence on structure formation is largely confined to late times. 
% — but this is precisely the regime probed by galaxy surveys, making a careful treatment indispensable.

Properly accounting for these interplay between neutrino free-streaming, CDM clustering, and dark energy dynamics, is therefore essential if we are to extract unbiased cosmological information from the next generation of surveys. On the methodological side, the community has developed a range of tools to tackle neutrino effects on large-scale structure, and the choice of approach inevitably involves trading off accuracy against computational cost and physical insight. N-body simulations \cite{Ruggeri:2017dda,Bayer:2020tko} are the most comprehensive in principle, capturing the full nonlinear dynamics of the system, but the computational resources they demand make systematic exploration of parameter space a serious challenge. Numerical Boltzmann codes such as \texttt{CLASS}~\cite{2011JCAP...09..032L}, when coupled to samplers like \texttt{MontePython} \cite{Montepython}, achieve high precision and have become workhorses of modern parameter estimation — yet they involve extensive computational cost.
% function largely as black boxes, offering little in the way of intuitive physical understanding. 
There is therefore considerable value in complementary analytic approaches. Treating massive neutrinos as a fluid with an effective, time-dependent sound speed provides a description that is both physically transparent and, as has been demonstrated, accurate enough to reproduce full Boltzmann results to a satisfying degree \cite{Shoji:2010hm}. This fluid picture integrates naturally with perturbation theory — whether in standard perturbation theory~\cite{Bernardeau:2001qr,Blas:2013aba}, renormalised pertubation theory (RPT)~\cite{Somogyi:2009mh,2014PhRvD..89b3502B}, or effective field theory of LSS~\cite{Carrasco:2012cv,Carrasco:2013mua,McQuinn:2015tva} formulations. Hybrid schemes considering Boltzmann treatment at early times with a fluid description at late times have also been developed \cite{Blas:2014hya}, offering a pragmatic ground between the two cases.

In this chapter, we work within a two-fluid framework in which CDM and massive neutrinos evolve as coupled perturbations in an expanding background, interacting solely through gravity. Our analysis is restricted to the linear regime $k_{\rm NR} < k < k_{\rm NL}$ (with $k_{\rm NL} \sim 0.1\, h\,{\rm Mpc}^{-1}$), which is analytically tractable and furnishes the perturbation kernels required for mildly nonlinear extensions \cite{Blas:2014hya,Saito:2008bp,Wong:2008ws,Garny:2020ilv,Garny:2022fsh,Senatore:2017hyk}. A central ingredient of our treatment is the use of a physically realistic, time-dependent neutrino free-streaming scale $k_{\rm FS}$, in keeping with earlier works \cite{Shoji:2010hm,Wong:2008ws,2009ApJ...700..705S}. Treating the neutrino mass fraction $f_\nu$ as a small expansion parameter \cite{Kamalinejad:2022yyl}, we develop solutions to the coupled fluid equations — both through numerical integration and a fully analytic perturbative scheme — and validate these against \texttt{CLASS} outputs, achieving agreement at better than $95\%$ depending on the sum of neutrino mass. We then extend this analysis to dynamical dark energy backgrounds, examining how the characteristic suppression of the matter and velocity power spectra varies across different DE parametrizations.
% A key finding is that for the Planck+BAO upper bound $\sum m_\nu = 0.12$ eV ($f_\nu = 0.009$), the variation in the suppression across different DE backgrounds lies within the $1\sigma$ error bar of a BOSS-like survey — a result that underscores the relevance of this work for the next generation of LSS, CMB, and 21-cm observations.

The remainder of the chapter is structured as follows. Sec.~\ref{sec:role_of_Massive_Neutrinos_in_LSS} reviews the role of massive neutrinos in the growth of large-scale structure. Sec.~\ref{sec:Two-fluid_equations} lays out the two-fluid equations with time-dependent free-streaming, derives perturbative solutions in a $\Lambda$CDM background, and presents the resulting power spectrum suppression. Sec.~\ref{sec:Two-fluid_equations_in_Different_DE_Universe} extends these results to dynamical DE backgrounds. Chapter summary and outlook are discussed in Sec.~\ref{sec:Discussions_and_Outlooks}.
% Observational implications are discussed in Sec.~\ref{sec:Making_Contact_With_Observations}, and Section~\ref{sec:Discussions_and_Outlooks} offers a summary and outlook.

%%%%%%%%%%%%%%%%%%%%%%%%%%%%%%%%%%%%%%%%%%%%%%%%%%%%%%%%%%%%%%%%%%%%%%%%%%%%%%%%%%%%%%%%%%%%%%
\section{Free-streaming of massive neutrinos and role in LSS}
\label{sec:role_of_Massive_Neutrinos_in_LSS}
%%%%%%%%%%%%%%%%%%%%%%%%%%%%%%%%%%%%%%%%%%%%%%%%%%%%%%%%%%%%%%%%%%%%%%%%%%%%%%%%%%%%%%%%%%%%%%
For the sake of completeness, let us begin with a brief review of some important aspects of massive neutrinos and their role in cosmology with possible constraints from different observations. This will help in developing the rest of the chapter consistently. Details about neutrino cosmology can be found in some excellent reviews \cite{lesgourgues_mangano_miele_pastor_2013,Lesgourgues:2006nd}. Solar and Atmospheric neutrino oscillation experiments \cite{2012JHEP...12..123G} constrain the neutrino mass squared differences to be:
\begin{align}
    \Delta m_{21}^2 = (7.50^{+0.18}_{-0.19})\times 10^{-5}\; {\rm{eV}}^2, \;\;\vert\Delta m_{31}^2 \vert=(2.473^{+0.042}_{-0.065})\times 10^{-3}\; \rm{eV}^2.
\end{align}
Along with that, cosmological constraints on neutrinos primarily come from two observations: CMB \cite{Planck:2018vyg} and large scale structure (LSS) data \cite{BOSS:2016wmc}. Considering degenerate mass state, together they constrain the sum of neutrino masses to be: 
\begin{align}
    0.06\, \rm{eV} \lesssim \sum_{i} m_{\nu,i} \lesssim 0.12\,\rm{eV}.
\label{eq:massrange}
\end{align}
As far as current observational probes are concerned, cosmological large scale structure formation is insensitive to the neutrino mass hierarchy \cite{archidiacono2020will}. Thus it is sufficient to consider the effects of sum of neutrino mass with degenerate mass states. Neutrinos contribute as a radiation component in the early universe while they behave like matter in the late universe. In the early universe, neutrinos decouple from the primordial plasma when the temperature of the universe is $T \approx 1.5\; \rm{MeV}$ and thereafter free-stream as a massless relic. With the expansion of the universe the momentum of the neutrinos falls as $1/a$ where $a$ is the scale factor and hence they become non-relativistic at a certain redshift. The comoving energy, $\epsilon_i$, of the $i^{th}$ neutrino mass state is related to the comoving momentum ($q$) and rest mass of the neutrinos through the relation $\epsilon_i = \sqrt{q_i^2+a^2m_{\nu,i}^2}$. In the relativistic limit, the average momentum of the neutrinos can be obtained from the Fermi-Dirac distribution \cite{Shoji:2010hm,Blas:2014hya,Levi2016tlf} as:
\begin{eqnarray}
    \left<p\right>&=&\frac{\int d^3\mathbf{p}\;p\, \left[e^{\left(p/T_{\nu}\right)}+1\right]^{-1}}{\int d^3\mathbf{p}\, \left[e^{\left(p/T_{\nu}\right)}+1\right]^{-1}}=3.15\; T_{\nu,0}\;(1+z),
\label{eq:mean_momentum}
\end{eqnarray}
where $T_{\nu,0} \left[= \left(4/11 \right)^{1/3}T_{\rm CMB}\right]$ is the neutrino temperature at present and $T_{\rm CMB}$ is the CMB temperature. Therefore the redshift of non-relativistic transition of the $i^{th}$ neutrino mass state, $z_{\mathrm{NR},i}$, can be obtained from the relation~\cite{Lesgourgues:2006nd,lesgourgues_mangano_miele_pastor_2013,Shoji:2010hm,Levi2016tlf}:
\begin{align}
    1+z_{\mathrm{NR},i} = 1890 \left(\frac{m_{\nu,i}}{1\;\rm{eV}}\right).
\label{eq:transition_redshift}
\end{align}
Once the neutrinos are non-relativistic, the ratio of the neutrino mass density to the total matter density $(\frac{\Omega_\nu}{\Omega_{\rm m}})$ denoted by $f_\nu$ becomes constant where the mass density in the neutrino sector can be obtained from:
\begin{align}
    \Omega_\nu h^2 = \frac{\sum_{i} m_{\nu,i}}{93.14\,eV}.
\end{align}

Neutrino density fluctuations cannot grow within the horizon until the non-relativistic transition, as large thermal velocity of neutrinos impedes the gravitational instability to grow. Thus non-relativistic transition imprints a characteristic scale to the evolution of neutrino density fluctuations. 
% \sout{The scale above which density fluctuations in neutrino sector begins to grow is commonly referred as the free-streaming length.}
\sou{The length scale above which density fluctuations in the neutrino sector begin to grow is commonly referred to as the free-streaming length, $\lambda_{\rm FS}$, with the corresponding comoving free-streaming wavenumber $k_{\rm FS}\equiv 2\pi a/\lambda_{\rm FS}$.}
The evolution of velocity dispersion with redshift can be obtained from the phase space distribution function of neutrinos following:
\begin{eqnarray}
    {\sigma^2_{\nu,i}}(z) \equiv\frac{\int d^3\mathbf{p}\;\frac{p^2}{m^2_{\nu,i}}\, \left[e^{\left(p/T_{\nu}\right)}+1\right]^{-1}}{\int d^3\mathbf{p}\, \left[e^{\left(p/T_{\nu}\right)}+1\right]^{-1}}
    = \frac{15\;\zeta(5)}{\zeta(3)}\;\frac{T^2_{\nu,0}\;(1+z)^2}{m^2_\nu,i}.
\label{eq:velocity_dispersion}
\end{eqnarray}
On the other hand the free-streaming \sou{wavenumber} can be defined in terms of neutrino sound speed $c^2_{\mathrm{s}}(z)$ \footnote{The sound speed can be obtained from the relation $ c^2_{\mathrm{s}}(z)\equiv \frac{\delta P}{\delta \rho} $, starting from neutrino phase space distribution. Here we have used the approximation $c^2_{\mathrm{s}}=\frac{5}{9}\sigma^2_{\nu,i}$ following~\cite{Shoji:2010hm}} as:
\begin{align}
    {{ k^2_{\rm FS}}(z)} \equiv \frac{3}{2}\Omega_{\rm m}(z) \frac{\mathcal{H}^2(z)}{ c^2_{\mathrm{s}}(z)} = \frac{27}{10}\Omega_{\rm m}(z) \frac{\mathcal{H}^2(z)}{{{ \sigma^2_{\nu}}}(z)},
\label{eq:kfs}
\end{align}
where $\Omega_{\rm m}(z)$ is the fractional matter density at redshift $z$. 
% \sout{As mentioned earlier, due to large thermal velocity, neutrinos do not cluster on scales smaller than $k_{\rm FS}$, while on larger scales they behave like CDM~\cite{Levi2016tlf}. So one can approximate the sound speed of the neutrino fluid and hence the free-streaming length in terms of the velocity dispersion of the non-relativistic neutrinos \cite{Shoji:2010hm}. Combining Eqs.~\ref{eq:velocity_dispersion} and \ref{eq:kfs}, the free-streaming length $(k_{\rm FS})$ at sufficiently late time $a \gg a_{\mathrm{NR}}$ \cite{Slepian_2018_neutrino, Shoji:2010hm} can be approximated as:}
\sou{As mentioned earlier, due to their large thermal velocities, neutrinos do not cluster efficiently on scales smaller than the free-streaming length $\lambda_{\rm FS}$, or equivalently for wavenumbers $k\gtrsim k_{\rm FS}$, while on larger scales ($k\ll k_{\rm FS}$) they behave like CDM~\cite{Levi2016tlf}. So one can approximate the sound speed of the neutrino fluid, and hence the free-streaming scale, in terms of the velocity dispersion of the non-relativistic neutrinos~\cite{Shoji:2010hm}. Combining Eqs.~\ref{eq:velocity_dispersion} and \ref{eq:kfs}, the free-streaming wavenumber $k_{\rm FS}$ at sufficiently late times, $a\gg a_{\rm NR}$~\cite{Slepian_2018_neutrino, Shoji:2010hm}, can be approximated as: }
\begin{align}
    {k^2_{\rm FS}}(z) = {k^2_0} \;a(z) ,
\label{eq:kfree}
\end{align}
where $a_{\mathrm{NR}}$ is the scale factor at the time of non-relativistic transition and $k_0$ is the neutrino free-streaming \sou{wavenumber} today:
\begin{align}
    k_0 = \left(\frac{9\:\zeta(3)}{50\;\zeta(5)}\frac{\;H_0^2\;\Omega_{{\rm m}, 0}\;m^2_{\nu,i}}{{T^2_{\nu,0}}}\right)^{\frac{1}{2}}. 
\label{eq:kfree0}
\end{align}
The free-streaming scale $k_{\rm FS}$ first decreases with time and reaches a minimum around the non-relativistic transition epoch defined as $k_{\rm NR}$ after that it increases with time like Eq.~\ref{eq:kfree}. The validity of the approximation has been explored in detail in~\cite{Shoji:2010hm,Kamalinejad:2022yyl} at late time, particularly in matter dominated era. Here we have analysed the validity of the approximation in generalised background cosmology in a perturbative framework in the followed sections.
%%%%%%%%%%%%%%%%%%%%%%%%%%%%%%%%%%%%%%%%%%%%%%%%%%%%%%%%%%%%%%%%%%%%%%%%%%%%%%%%%%%%%%%%%%%%%%
\section{Coupled CDM-massive neutrino perturbations in $\Lambda$CDM background}
\label{sec:Two-fluid_equations}
%%%%%%%%%%%%%%%%%%%%%%%%%%%%%%%%%%%%%%%%%%%%%%%%%%%%%%%%%%%%%%%%%%%%%%%%%%%%%%%%%%%%%%%%%%%%%%
In this section, we build up all the necessary equations and definitions needed for our theoretical framework in the conformal-Newtonian gauge. The equations for the two-fluid model of CDM and massive neutrinos are obtained by taking moments of the Boltzmann equation with the perturbed phase space distribution function. 
The perturbed phase space distribution for neutrinos up to linear order is defined as:
\begin{align}
    f(\mathbf{k}\cdot\mathbf{\hat{n}},q,\eta)\;=\;f_0(q,\eta)\;[1\;+\;\Psi(\mathbf{k}\cdot\mathbf{\hat{n}},q,\eta)],
\end{align}
where $\Psi(\mathbf{k}\cdot\mathbf{\hat{n}},q,\eta)$ is the linear order perturbation, $ q \equiv \vert q \vert$ is the magnitude of the comoving momentum and $\hat{n} \equiv \mathbf{q}/q$.
$f_0(q,\eta)$ is the relativistic Fermi-Dirac distribution given by:
\begin{align}
    f_0(q)\;=\;\frac{g_s}{(2\pi)^3}\frac{1}{e^{(q/T_{\nu,0})}+1}
\end{align}
where $T_{\nu,0} \approx 1.95 \mathrm{K} \approx 1.7 \times 10^{-4}\;eV$ is the neutrino temperature today and $g_s$ is the degeneracy factor of neutrinos.

Following \cite{Ma:1995ey,Shoji:2010hm} the evolution of linear order perturbation for collision-less massive neutrinos is given by the Boltzmann equation:
\begin{eqnarray}
\frac{\partial\Psi(\mathbf{k}\cdot\mathbf{\hat{n}},q,\eta)}
{\partial\eta}+i\frac{q}{\epsilon(q,\eta)}
\mu\Psi(\mathbf{k}\cdot\mathbf{\hat{n}},q,\eta)+\frac{d\ln f_0(q)}{d\ln q}\left(
\dot{\phi}(k,\eta)-i\frac{\epsilon(q,\eta)}{q} \mu \psi(k,\eta)
\right)=0, 
\end{eqnarray}   
where $\mathbf{k}\cdot\mathbf{\hat{n}} = k \mu$ is the angle between the wavenumber and the comoving momentum, $\epsilon(q,\eta)$ is the comoving energy, $\psi(k,\eta)$ and $\phi(k,\eta)$ are the gravitational potentials in conformal-Newtonian gauge.

The standard procedure to deal with the equation is to expand $\Psi(\mathbf{k}\cdot\mathbf{\hat{n}},q,\eta)$ in multipoles and we get an infinite hierarchy of equations for multipoles. When considering the non-relativistic limit, the resulting hierarchy of equations can be truncated at $\ell=1$, which results in a set of coupled differential equations that describes the evolution of the density contrast $\delta$ and velocity divergence $\theta$. This two-fluid treatment introduces a distinct free-streaming length scale, similar to the Jeans scale, into the fluid equations due to the presence of massive neutrinos. The validity of the fluid approximation including massive neutrinos has been extensively studied in \cite{Shoji:2010hm,Blas:2014hya}, and recently in \cite{Nascimento:2023psl}. In the non-relativistic limit, the coupled fluid equations are given as follows (ignoring vorticity and nonlinear terms):
\begin{align}
    &\dot{\delta}_{\rm cb}+\theta_{\rm cb}-3\dot{\phi}(k,\eta)=0,\label{eq:dcb}\\
    &\dot{\theta}_{\rm cb}+\mathcal{H}\theta_{\rm cb}+\frac{3}{2}\mathcal{H}^{2}\Omega_{\rm m}(\eta)\left( f_{\nu}\delta_{\nu}+(1-f_{\nu})\delta_{\rm cb} \right) = 0,\label{eq:tcb}\\
    &\dot{\delta}_{\nu}+\theta_{\nu} -3\dot{\phi}(k,\eta)= 0,\label{eq:dnu}\\
    &\dot{\theta}_{\nu}+\mathcal{H}\theta_{\nu}+\frac{3}{2}\mathcal{H}^{2}\Omega_{\rm m}(\eta)\left(f_{\nu}\delta_{\nu}+(1-f_{\nu})\delta_{\rm cb} \right) -k^2 {c_s}^2 \delta_{\nu} = 0,
    \label{eq:tnu}
\end{align}
where $\mathcal{H}$ is the Hubble parameter in terms of conformal time $\eta$ with $d\eta \equiv dt/a(t)$ and the derivatives are also with respect to conformal time. Also, the suffix ``${\rm cb}$'' represents combined CDM+baryon, considered as a single fluid in the present analysis and identified as ``CDM'' henceforth in the present chapter, and ``$\nu$'' represents massive neutrinos. $\phi(k,\eta)$ appearing in the above set of equations is the gravitational potential in Newtonian gauge \cite{Shoji:2010hm,Ma:1995ey} and is coupled to the total matter density perturbations via the Poisson equation:
\begin{align}
    k^2 \phi(k,\eta) = \frac{3}{2}\mathcal{H}^2(\eta)~\Omega_{\rm m}(\eta)~\delta_{\rm{m}}(k,\eta).
    \label{eq:Poisson}
\end{align}
where $\delta_{\rm{m}}(k,\eta)$ \footnote{$\eta$ represents conformal time whereas $\tau$ denotes $\ln(a)$ throughout the chapter.} is the total matter overdensity defined as:
\begin{eqnarray}
    \delta_{\rm{m}}(k,\eta) = f_{\nu} \delta_{\nu}(k,\eta) + \left(1-f_{\nu}\right) \delta_{\rm{cb}}(k,\eta).
\label{eq:matterDP}
\end{eqnarray} 

Having the stage set up, we proceed with our analysis to solve the coupled fluid equations in $\Lambda$CDM universe in the following subsection. The evolution of neutrino overdensity and velocity divergence in matter-only Einstein-de Sitter universe has been explored to a considerable extent in \cite{Kamalinejad:2022yyl, lesgourgues_mangano_miele_pastor_2013}. However, in order to corroborate with observations, one needs to go beyond a matter-only Universe and develop a consistent framework in background $\Lambda$CDM (and possibly, evolving DE) cosmology.

Specifically, our primary target is to obtain a consistent set of solutions of the coupled two fluid system considering the Hubble parameter $\mathcal{H}$ appropriate for $\Lambda$CDM evolution. Combining Eqs.~\ref{eq:dcb}-\ref{eq:tnu}, we obtain the following two coupled second-order differential equations for CDM and neutrino fluids:
\begin{eqnarray}
    &{\delta}_{\rm{cb}}^{''}+\left(1+\frac{{\mathcal{H}}^{'}}{\mathcal{H}}\right){\delta}_{\rm{cb}}^{'} = 3 \phi^{''}+3 \left(1+\frac{{\mathcal{H}}^{'}}{\mathcal{H}}\right) \phi^{'} +\frac{3}{2}\Omega_{\rm{m}}\left( f_{\nu}\delta_{\nu}+(1-f_{\nu}){\delta}_{\rm{cb}} \right),\label{eq:dcb''}\\
    & \delta_{\nu}^{''}+\left(1+\frac{{\mathcal{H}}^{'}}{\mathcal{H}}\right)\delta_{\nu}^{'} = 3 \phi^{''}+3 \left(1+\frac{{\mathcal{H}}^{'}}{\mathcal{H}}\right) \phi^{'} +\frac{3}{2}\Omega_{\rm{m}}\left(f_{\nu}  \delta_{\nu}+(1-f_{\nu}) {\delta}_{\rm{cb}}-\left(\frac{k}{k_{\rm{FS}}}\right)^{2} \delta_{\nu} \right), \label{eq:dnu''}
\end{eqnarray}
where the derivatives are with respect to $\tau \equiv \ln{a}$. Since we are primarily interested in an epoch where neutrinos have long become non-relativistic, we have considered $f_\nu$ to be time independent~\cite{Shoji:2010hm}. However the free-streaming scale is time-dependent through Eq.~\ref{eq:kfree}. 
Note that in $\Lambda$CDM background we have:
\begin{align}
1+\frac{\mathcal{H}^{'}}{\mathcal{H}} = 2-\frac{3}{2(1+\tilde{\Lambda}  e^{3 \tau})}, ~\Omega_m(\tau) =\frac{1}{(1+\tilde{\Lambda}  e^{3 \tau})}
\end{align}
where $\tilde{\Lambda}= \frac{\Omega_{\Lambda,0}}{\Omega_{\rm m,0}}$, where $\Omega_{\Lambda,0}$ and $\Omega_{\rm m,0}$ are respectively DE and matter density today. We will further keep in mind, that unlike EDS, $\Omega_{\rm m,0} \sim 0.3$ and $\Omega_{\Lambda,0} \sim 0.7$ for $\Lambda$CDM.

One can readily identify that the above set of equations can in principle represent both EDS and $\Lambda$CDM universe, for particular values of the parameter $\tilde{\Lambda}$. However, due to time-evolution associated with this parameter, the background evolution and hence the above set of perturbation equations are significantly different from EDS. 
% Our analysis thus extends the work done in~\cite{Kamalinejad:2022yyl} from theoretical perspectives with distinctive features of the realistic observable universe. 
As remarked earlier, we will mostly focus on the $\Lambda$CDM (and beyond) case in the subsequent analysis.
%%%%%%%%%%%%%%%%%%%%%%%%%%%%%%%%%%%%%%%%%%%%%%%%%%%%%%%%%%%%%%%%%%%%%%%
\subsection{Perturbative expansion in $f_\nu$}
\label{sec:Perturbative_expansion}
%%%%%%%%%%%%%%%%%%%%%%%%%%%%%%%%%%%%%%%%%%%%%%%%%%%%%%%%%%%%%%%%%%%%%%%
We now engage ourselves in finding a consistent set of solutions to Eqs.~\ref{eq:dcb''} and \ref{eq:dnu''}. To this end, we will do a perturbative expansion of the above set of equations up to first order in $f_\nu$ in the $\Lambda$CDM background. Following standard prescription, the CDM and neutrino density constrasts can be expressed in a perturbative series as:
\begin{eqnarray}
    \delta_{\rm{cb}} &= \delta_{\rm{cb}}^{(0)}+\delta_{\rm{cb}}^{(1)}+\cdots,\\
\label{eq:dcbexpand}
    \delta_{\nu} &= \delta_{\nu}^{(0)}+\delta_{\nu}^{(1)}+\cdots,
\label{eq:dnuexpand}
\end{eqnarray}
where $\delta_i^{(n)}$ is the $n^{th}$ order perturbation in $f_\nu$ of the $i^{th}$ species. Also it is evident from Eq.~\ref{eq:Poisson} that at late times, the gravitational potential $\phi$ decays as $\frac{1}{k^2}$ compared to other terms, hence we neglect any contribution from $\phi$ in Eqs.~\ref{eq:dcb''} and \ref{eq:dnu''} for simplicity. As a result, for $a\gg a_{\mathrm{NR}}$, the zeroth-order density perturbation equations for CDM and neutrino sectors take the form:
\begin{eqnarray}
    & {\delta_{\rm cb}^{(0)}}^{\prime\prime}+\left(2-\frac{3}{2(1+\tilde{\Lambda} e^{3\tau})}\right){\delta_{\rm cb}^{(0)}}^{\prime} -\frac{3}{2(1+\tilde{\Lambda} e^{3\tau})}\delta_{\rm cb}^{(0)}=0 \label{eq:dcb0order},\\
\nonumber\\
    &{\delta_{\nu}^{(0)}}^{\prime\prime} +\left(2-\frac{3}{2(1+\tilde{\Lambda}e^{3\tau})}\right){\delta_{\nu}^{(0)}}^{\prime} +\frac{3}{2}\tilde{q}^2\frac{e^{-\tau}}{(1+\tilde{\Lambda} e^{3\tau})}\delta_{\nu}^{(0)}-\frac{3}{2(1+\tilde{\Lambda} e^{3\tau})}\delta_{cb}^{(0)}=0,
\label{eq:dnu0order}
\end{eqnarray}
where $\tilde{q} \equiv k/k_0$ ($k_0$ is defined in Eq.~\ref{eq:kfree0}). 
% We remind the reader that throughout this chapter we consider CDM+baryon as single fluid ``cb'' and call it ``CDM'' for brevity.
Likewise, the first-order density perturbation equations for CDM and neutrinos turn out to be:
\begin{eqnarray}
    {\delta_{\rm cb}^{(1)}}^{\prime\prime} +\left(2-\frac{3}{2(1+\tilde{\Lambda} e^{3\tau})}\right){\delta_{\rm cb}^{(1)}}^{\prime} -\frac{3}{2(1+\tilde{\Lambda} e^{3\tau})}\delta_{\rm cb}^{(1)}+\frac{3}{2(1+\tilde{\Lambda}e^{3\tau})}f_{\nu}({\delta_{\rm cb}^{(0)}}-{\delta_{\nu}^{(0)}})=0,
    \label{eq:dcb1order}
\end{eqnarray}
\begin{align}
    &{\delta_{\nu}^{(1)}}^{\prime\prime}+\left(2-\frac{3}{2(1+\tilde{\Lambda} e^{3\tau})}\right){\delta_{\rm cb}^{(1)}}^{\prime}+\frac{3}{2}\tilde{q}^2\frac{e^{-\tau}}{(1+\tilde{\Lambda} e^{3\tau})}\delta_{\nu}^{(1)}  -\frac{3}{2(1+\tilde{\Lambda} e^{3\tau})}\delta_{\rm cb}^{(1)}\nonumber \\&+\frac{3}{2(1+\tilde{\Lambda}e^{3\tau})}f_{\nu}{\delta_{\rm cb}^{(0)}}=0.
\label{eq:dnu1order}
\end{align}
% Here $\tilde{q}\equiv k/k_0$, where $k_0$ is the neutrino free-streaming length today defined in Eq.~\ref{eq:kfree0}.
The Eqs.~\ref{eq:dcb0order}-\ref{eq:dcb1order} show that the CDM perturbations of zeroth order will source the neutrino perturbations of zeroth order, which in turn sources the CDM perturbations at first order as indicated in Eq.~\ref{eq:dcb1order}. Since our focus is on getting the solutions at the lowest order in $f_{\nu}$, we only need to solve the zeroth-order equations for each species and then solve the first-order equation for CDM. We will present the solutions of the above equations in the next subsections following two different methods. In the first approach, we find exact solutions to the perturbation Eqs.~\ref{eq:dcb0order}-\ref{eq:dcb1order} in terms of numerical integrals. In the second approach, we first solve for the growth factor $\ln D(a)$ of the CDM incorporating the effects of the background in the absence of neutrinos and then solve the perturbative equations following ``EDS approximation''. Further, in Section~\ref{sec:Two-fluid_equations_in_Different_DE_Universe}, we will expand the scope of this framework to investigate the impact of neutrino perturbations on the matter power spectrum in various DE models.
%%%%%%%%%%%%%%%%%%%%%%%%%%%%%%%%%%%%%%%%%%%%%%%%%%%%%%%%%%%%%%%%%%%%%%%%%%%%%%%%%%%%%%%
\subsection{Exact solution to perturbation equations in $\Lambda$CDM universe}
\label{sec:solutions}
%%%%%%%%%%%%%%%%%%%%%%%%%%%%%%%%%%%%%%%%%%%%%%%%%%%%%%%%%%%%%%%%%%%%%%%%%%%%%%%%%%%%%%%
In order to find out a consistent set of solutions to the above set of perturbation equations we will first exploit the zeroth order Eq.~\ref{eq:dcb0order} for CDM density contrast. Ignoring the decaying mode, the physically relevant solution for $\delta_{\rm{cb}}^{(0)}$ is given by:
\begin{align}
\delta_{\rm cb}^{(0)}(\tilde{q},\tau)= c_0(\tilde{q}) e^{\tau}\sqrt{1+\tilde{\Lambda} e^{3\tau}}\;{}_2F_1 \left(\frac{5}{6},\frac{3}{2},\frac{11}{6},-\tilde{\Lambda} e^{3\tau}\right) ,
\label{eq:0orderdcb}
\end{align}
where ${}_2F_1$ denotes the Gauss-Hypergeometric function and the integration constant $c_0(\tilde{q})$ can be redefined either in terms of $\delta_{\rm{cb}}(\tilde{q},0)$ which is the CDM density contrast today in absence of neutrinos or in terms of CDM density contrast at the time of neutrino non-relativistic transition. 

Next we will explore the zeroth order neutrino density perturbation Eq.~\ref{eq:dnu0order}. As can be seen, this equation contains inputs from zeroth order CDM perturbations, the solution of which is given by Eq.~\ref{eq:0orderdcb}. Inserting this CDM density contrast into Eq.~\ref{eq:dnu0order}, the zeroth order neutrino density contrast turns out to be:
\begin{align} 
 & \delta_{\nu}^{(0)}(\tilde{q},\tau)= c_1 (\tilde{q})\cos \left[\sqrt{6}\tilde{q} e^{-{\frac{\tau}{2}}}{}_2F_1^1(\tau)\right]-c_2(\tilde{q})\sin \left[\sqrt{6}\tilde{q} e^{-{\frac{\tau}{2}}}{}_2F_1^1(\tau)\right]+ \nonumber \\& \cos \left[\sqrt{6}\tilde{q} e^{-{\frac{\tau}{2}}}{}_2F_1^1(\tau)\right] \int_{1}^{\tau} \frac{1}{\tilde{q}}\sqrt{\frac{3}{2}}e^{\frac{3\tau^{\prime}}{2}}{}_2F_1^2(\tau^\prime) c_0 (\tilde{q})\sin \left[\sqrt{6}\tilde{q} e^{-{\frac{\tau^{\prime}}{2}}}{}_2F_1^1(\tau^{\prime})\right] \,d\tau^{\prime}- \nonumber \\& \sin \left[\sqrt{6}\tilde{q} e^{-{\frac{\tau}{2}}}{}_2F_1^1(\tau)\right] \int_{1}^{\tau} \frac{1}{\tilde{q}}\sqrt{\frac{3}{2}}e^{\frac{3\tau^{\prime}}{2}}{}_2F_1^2(\tau^\prime) c_0 (q) \cos \left[\sqrt{6}\tilde{q} e^{-{\frac{\tau^{\prime}}{2}}}{}_2F_1^1(\tau^{\prime})\right]\,d\tau^{\prime},
 \label{eq:dnu00order}
 \end{align}
where $c_1(\tilde{q})$ and $c_2(\tilde{q})$ can be related to any suitable initial condition for the neutrino perturbation at the transition redshift. For brevity here, and throughout the rest of the chapter, we will denote by ${}_2F_1^1(\tau)$ and ${}_2F_1^2(\tau)$ respectively, the following two specific Gauss-Hypergeometric functions:
\begin{align}
    {}_2F_1^1(\tau) \equiv {}_2F_1\left(-\frac{1}{6},\frac{1}{2},\frac{5}{6},-\tilde{\Lambda}\, e^{3\tau}\right) \nonumber \\
    {}_2F_1^2(\tau) \equiv {}_2F_1\left (\frac{5}{6},\frac{3}{2},\frac{11}{6},-\tilde{\Lambda} \,e^{3\tau}\right).
    \label{eq:hypergnota}
\end{align}

Finally, we need to find out the solution for Eq.~\ref{eq:dcb1order} in order to compute the matter power spectrum up to first order in $f_\nu$. Using the solution of $\delta_{\rm{cb}}^{(0)}$ and $\delta_{\nu}^{(0)}$ from Eqs.~\ref{eq:0orderdcb} and \ref{eq:dnu00order} we obtain the following solution for the first order CDM density contrast:
\begin{align}
&\delta_{\rm{cb}}^{(1)}(\tilde{q},\tau) =  c_4(\tilde{q})\,e^{\tau}\sqrt{1+\tilde{\Lambda}e^{3\tau}}\,{}_2F_1^2(\tau) \int_{0}^{\tau}  \frac{18}{25}\,f_{\nu}\, e^{\frac{3}{2}\tau^{\prime}}{}_2F_1^1(\tau^{\prime}) \left(\delta_{\rm cb}^{(0)}(\tilde{q},\tau^{\prime})-\delta_{\nu}^{(0)}(\tilde{q},\tau^{\prime})\right)\,d\tau^{\prime}+ \nonumber \\&   c_3(\tilde{q})\,e^{\frac{-3\tau}{2}}\sqrt{1+\tilde{\Lambda}\;e^{3\tau}} + e^{\tau}\sqrt{1+\tilde{\Lambda}\;e^{3\tau}}\,{}_2F_1^1(\tau) \int_{0}^{\tau}\frac{3}{5}f_{\nu}e^{-\tau^{\prime}} \left(\delta_{\nu}^{(0)}(\tilde{q},\tau^{\prime})-\delta_{\rm cb}^{(0)}(\tilde{q},\tau^{\prime})\right) \,d\tau^{\prime}.
\label{eq:dcbwi1}
\end{align}
We will utilize the above solutions with reasonable initial conditions to compute the power spectrum correct up to first order in $f_\nu$ in Section~\ref{sec:suppression_in_the_power_spectra}.
%%%%%%%%%%%%%%%%%%%%%%%%%%%%%%%%%%%%%%%%%%%%%%%%%%%%%%%%%%%%%%%%%%%%%%%%%%%%%%%%%%%%%%%%%%%%%%%%%%%%%%%%%
\subsection{Approximate solution to perturbation equations in $\Lambda$CDM universe: Alternate approach}
\label{sec:method2}
%%%%%%%%%%%%%%%%%%%%%%%%%%%%%%%%%%%%%%%%%%%%%%%%%%%%%%%%%%%%%%%%%%%%%%%%%%%%%%%%%%%%%%%%%%%%%%%%%%%%%%%%%
In this section we present an alternate approach to arrive at an approximate but fully analytic (\textit{i.e.} without involving numerical integrals) solution of the coupled two fluid system. We first rewrite Eqs.~\ref{eq:dcb''} and \ref{eq:dnu''} in terms of a new variable $s=\ln(D(a))$ where $D(a)$ is the growth factor in the absence of neutrinos. Upon ignoring terms involving $\phi^\prime$'s at late times as explained earlier, we arrive at the following equations:
\begin{eqnarray}
   &\delta_\mathrm{cb}^{\prime \prime}(s)+ \left(\frac{3}{2}\;\frac{\Omega_{\mathrm{m}}}{f^2}-1\right)\delta_\mathrm{cb}^{\prime}(s) - \frac{3}{2}\; \frac{\Omega_{\mathrm{m}}}{f^2}\;\left(f_\nu \delta_\nu(s) +(1-f_\nu)\delta_{\mathrm{cb}}(s)\right)=0, 
   \label{eq:dcb2''}
   \\
   &\delta_\nu^{\prime \prime}(s)+ \left(\frac{3}{2}\;\frac{\Omega_{\mathrm{m}}}{f^2}-1\right)\delta_\nu^{\prime}(s) -\frac{3}{2}\; \frac{\Omega_{\mathrm{m}}}{f^2}\;\left(f_\nu \delta_\nu(s) +(1-f_\nu)\delta_{\mathrm{cb}}(s)-\frac{k^2}{k^2_{\mathrm{FS}}}\delta_\nu(s) \right)=0, 
   \label{eq:dnu2''}
\end{eqnarray}
where the derivatives are w.r.t. the new variable s. $\Omega_{\rm{m}}$ is the fractional matter density as before and $f$ is the growth rate \footnote{The growth rate is defined as $f = \frac{d\ln(D(a))}{d\ln(a)}$ where $D(a)$ is the growth factor as mentioned.} which is not to be confused with the neutrino mass fraction $f_\nu$. The term $\frac{\Omega_{\rm{m}}}{f^2}$ encapsulates the effect of $\Lambda$ in $\Lambda$CDM cosmology in the above set of equations. To leading order we can approximate the ratio to be $1$ \cite{Bernardeau:2001qr, Garny:2020ilv}, which is different from setting $\Omega_{\rm{m}}=1$ and $f=1$ individually as is usually done in EDS universe. The effect of $\Lambda$ in this approach resides in the growth factor $D(a)$. The key advantage of using this approximation is that now the perturbation equations obtained from Eqs.~(\ref{eq:dcb2''}) and (\ref{eq:dnu2''}) are identical to the equations relevant for EDS universe \cite{Kamalinejad:2022yyl}, except that now the new time variable $s$ incorporates the effects from $\Lambda$. To solve for $\delta_{\nu}^{(0)}$ and $\delta_{\rm{cb}}^{(1)}$ in Eqs.~\ref{eq:dcb2''} and \ref{eq:dnu2''} (following the perturbative prescription as before), we simply recast the solutions of \cite{Kamalinejad:2022yyl} in terms of the growth factor $s(\tau)=\ln(D(\tau))=\ln \left[e^{\tau}\sqrt{1+\tilde{\Lambda} \,e^{3\tau}}\;{}_2F_1 (\frac{5}{6},\frac{3}{2},\frac{11}{6},-\tilde{\Lambda}\, e^{3\tau}) \right]$. In this way we get a full scale dependent solution for $\delta_{\nu}^{(0)}$ in terms of $\tau$ and nonzero $\Lambda$ as presented below:
\begin{align}
&\delta_{\nu}^{(0)}(\tilde{q},\tau) = c_0(\tilde{q})\, e^{\tau } \sqrt{1+\tilde{\Lambda} \, e^{3 \tau }} \, {}_2F_1\left (\frac{5}{6},\frac{3}{2},\frac{11}{6},-\tilde{\Lambda} \,e^{3\tau}\right)\nonumber \\& + c_1(\tilde{q})\, \cos \left[\sqrt{6} \tilde{q} {\left(e^{\tau } \sqrt{1+\tilde{\Lambda} \, e^{3 \tau }} \, {}_2F_1^2(\tau)\right)}^{-\frac{1}{2}}\right]-c_2(\tilde{q})\, \sin \left[\sqrt{6} \tilde{q} \left(e^{\tau } \sqrt{1+\tilde{\Lambda}\, e^{3 \tau }} \, {}_2F_1^2(\tau)\right){}^{-\frac{1}{2}}\right]\nonumber \\& +  c_0(\tilde{q})\, 6 \tilde{q}^2 \,\cos \left[\sqrt{6} \tilde{q} {\left(e^{\tau } \sqrt{1+\tilde{\Lambda} \, e^{3 \tau }} \, {}_2F_1^2(\tau)\right)}^{-\frac{1}{2}}\right] \text{Ci}\left[\sqrt{6} \tilde{q} {\left(e^{\tau } \sqrt{1+\tilde{\Lambda} \, e^{3 \tau }} \, {}_2F_1^2(\tau)\right)}^{-\frac{1}{2}}\right] \nonumber \\& +c_0(\tilde{q}) \, 6 \tilde{q}^2 \,\sin \left[\sqrt{6} \tilde{q} {\left(e^{\tau } \sqrt{1+\tilde{\Lambda}\, e^{3 \tau }} \, {}_2F_1^2(\tau)\right)}^{-\frac{1}{2}}\right] \text{Si}\left[\sqrt{6} \tilde{q} {\left(e^{\tau } \sqrt{1+\tilde{\Lambda}\, e^{3 \tau }} \, {}_2F_1^2(\tau)\right)}^{-\frac{1}{2}}\right],
\label{eq:deltanu0}
\end{align}
where $\text{Si}$ and $\text{Ci}$ respectively denote the Sin and Cosine integral functions. As before, the initial conditions are set in such a way that the neutrino perturbation traces CDM in large scale and vanishes at small scales. We have exploited the role of initial conditions in the following subsection \ref{sec:transferfunction}. Also the equation for $\delta_{\rm{cb}}^{(1)}$ in Eq.~\ref{eq:dcb2''} is sourced by the neutrino perturbation and gives the solution in terms of a time integral. It takes the following form:
\begin{align}
  &\delta_{cb}^{(1)}(\tilde{q},\tau) = c_3(\tilde{q})\, e^{\tau } \sqrt{1+\tilde{\Lambda} \,e^{3 \tau }} \, {}_2F_1^2(\tau) + c_4(\tilde{q})\, {\left(e^{\tau } \sqrt{1+\tilde{\Lambda} \,e^{3 \tau }} \, {}_2F_1^2(\tau)\right)}^{-\frac{3}{2}} \nonumber \\& {\left(e^{\tau } \sqrt{1+\tilde{\Lambda} \,e^{3 \tau }} \, {}_2F_1^2(\tau)\right)}^{-\frac{3}{2}} \int _1^{\ln \left(e^{\tau } \sqrt{1+\tilde{\Lambda} \, e^{3 \tau }} \, {}_2F_1^2(\tau)\right)}\frac{3}{5}f_{\nu} e^{\frac{3}{2}\tau^{\prime}}{}_2F_1^1(\tau^{\prime}) \left(\delta_{\rm cb}^{(0)}(\tilde{q},\tau^{\prime})-\delta_{\nu}^{(0)}(\tilde{q},\tau^{\prime})\right)\,d\tau^{\prime} \nonumber \\& +e^{\tau } \sqrt{1+\tilde{\Lambda} \, e^{3 \tau }} \, {}_2F_1^2(\tau) \int _1^{\ln \left(e^{\tau } \sqrt{1+\tilde{\Lambda} \, e^{3 \tau }} \, {}_2F_1^2(\tau)\right)}\frac{3}{5}f_{\nu}e^{-\tau^{\prime}} \left(\delta_{\nu}^{(0)}(\tilde{q},\tau^{\prime})-\delta_{\rm cb}^{(0)}(\tilde{q},\tau^{\prime})\right) \,d\tau^{\prime}.
  \label{eq:deltacb1order}
\end{align}
Combining the Eqs.~\ref{eq:0orderdcb}, \ref{eq:deltanu0} and \ref{eq:deltacb1order}, we obtain a fully analytic, scale- and time-dependent solution, from which we extract the suppression of the matter power spectra as before.
% This will be presented in Fig.~\ref{fig:analytical}. 

In the following subsections, we have performed a detailed comparison of the analytical solutions with the numerical solutions of the two fluid systems both for $\Lambda$CDM and $w$CDM cosmologies. Note that we will refer to the exact solution to the perturbation equations as ``Method 1'' and the approximate fully analytic solution as ``Method 2'' in the following subsections.
%%%%%%%%%%%%%%%%%%%%%%%%%%%%%%%%%%%%%%%%%%%%%%%%%%%%%%%%%%%%%%%%%%%%%%%%%%%%%
\subsection{Transfer functions and role of initial conditions}
\label{sec:transferfunction}
%%%%%%%%%%%%%%%%%%%%%%%%%%%%%%%%%%%%%%%%%%%%%%%%%%%%%%%%%%%%%%%%%%%%%%%%%%%%%
We now proceed to analyse the behaviour of the evolution of neutrino perturbation in $\Lambda$CDM background corroborating the simple assumption for $k_{\mathrm{FS}}$ with physically relevant initial conditions.  
We are primarily concerned with the post-transition epoch when neutrinos behave like matter. In order to verify the validity of the fluid approximation, we first consider the exact solution (Method 1) for neutrino perturbations as described in Eq.~\ref{eq:dnu00order}, supplemented by suitable initial conditions. As mentioned earlier, we choose two different sets of initial conditions for the fluid equations. The first set utilizes the full $k$-dependent neutrino profile at the transition redshift extracted from \texttt{CLASS}~\cite{blas2011cosmic}, denoted as ``CLASS IC''. The second set employs an approximation of the same profile through a smoothed Heaviside step function at the transition time, denoted as ``Heaviside IC'', in accordance with the fact that the neutrino perturbations are essentially negligible at and after the transition due to oscillations and traces the CDM at large scales. The ``Heaviside IC'' is constructed as $\delta_{\nu}(k,\tau_{i})= \delta_{\nu}^{\mathrm{CLASS}}(k_{\text{NR}},\tau_{i}) \Theta(k-k_{\mathrm{NR}})$ where $\delta_{\nu}^{\mathrm{CLASS}}(k_{\text{NR}},\tau_{i})$ is extracted from \texttt{CLASS} and $\Theta$ is a smoothed Heaviside function. We aim to investigate the impact of these two different initial conditions (CLASS IC and Heaviside IC) on the neutrino transfer function as a function of wavenumber. In Fig.~\ref{fig:neutrino_transfer_1}, we present the over-density and velocity divergence of non-relativistic neutrinos for a set of modes ($k = 0.01,\, 0.1,\, 1 \, \text{Mpc}^{-1}$). The figure makes a thorough comparison among four curves (a-d):
\begin{figure}[ht!]
    \centering
    \subfloat{\includegraphics[width= 0.33\textwidth]{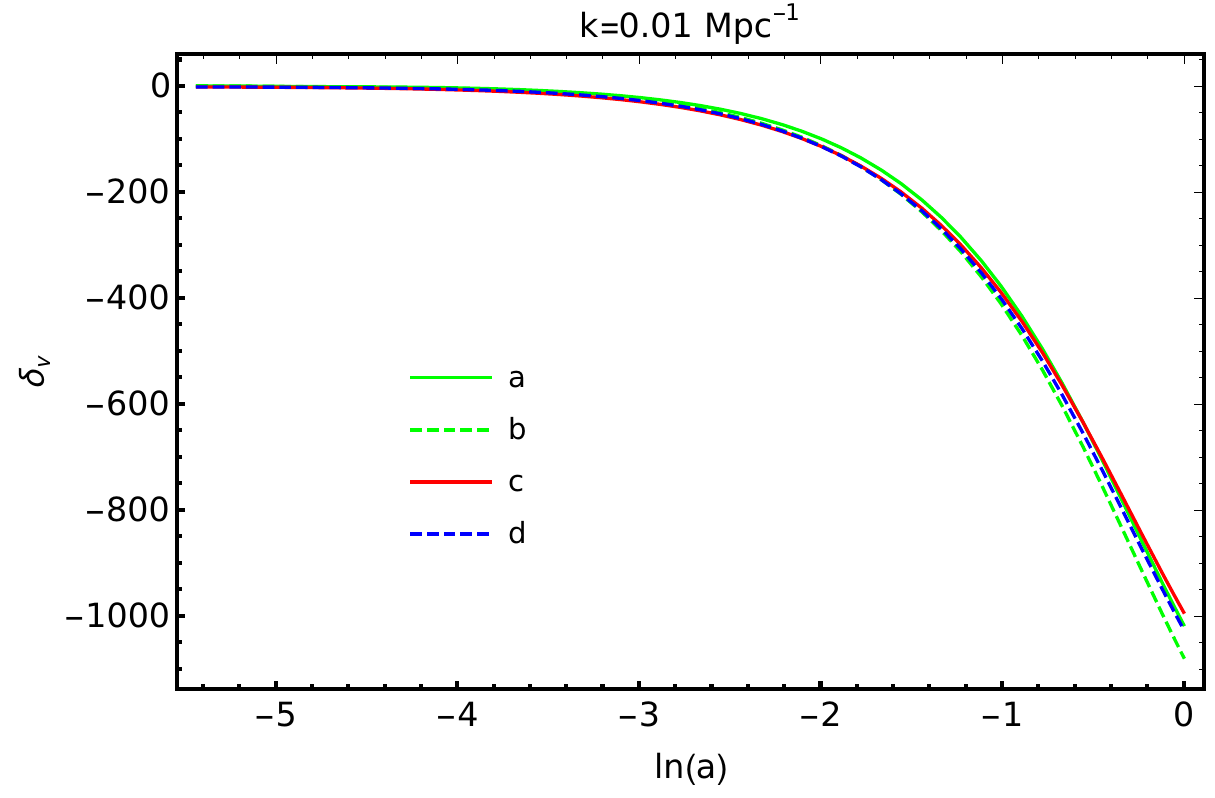} }
    \subfloat{\includegraphics[width=0.33\textwidth]{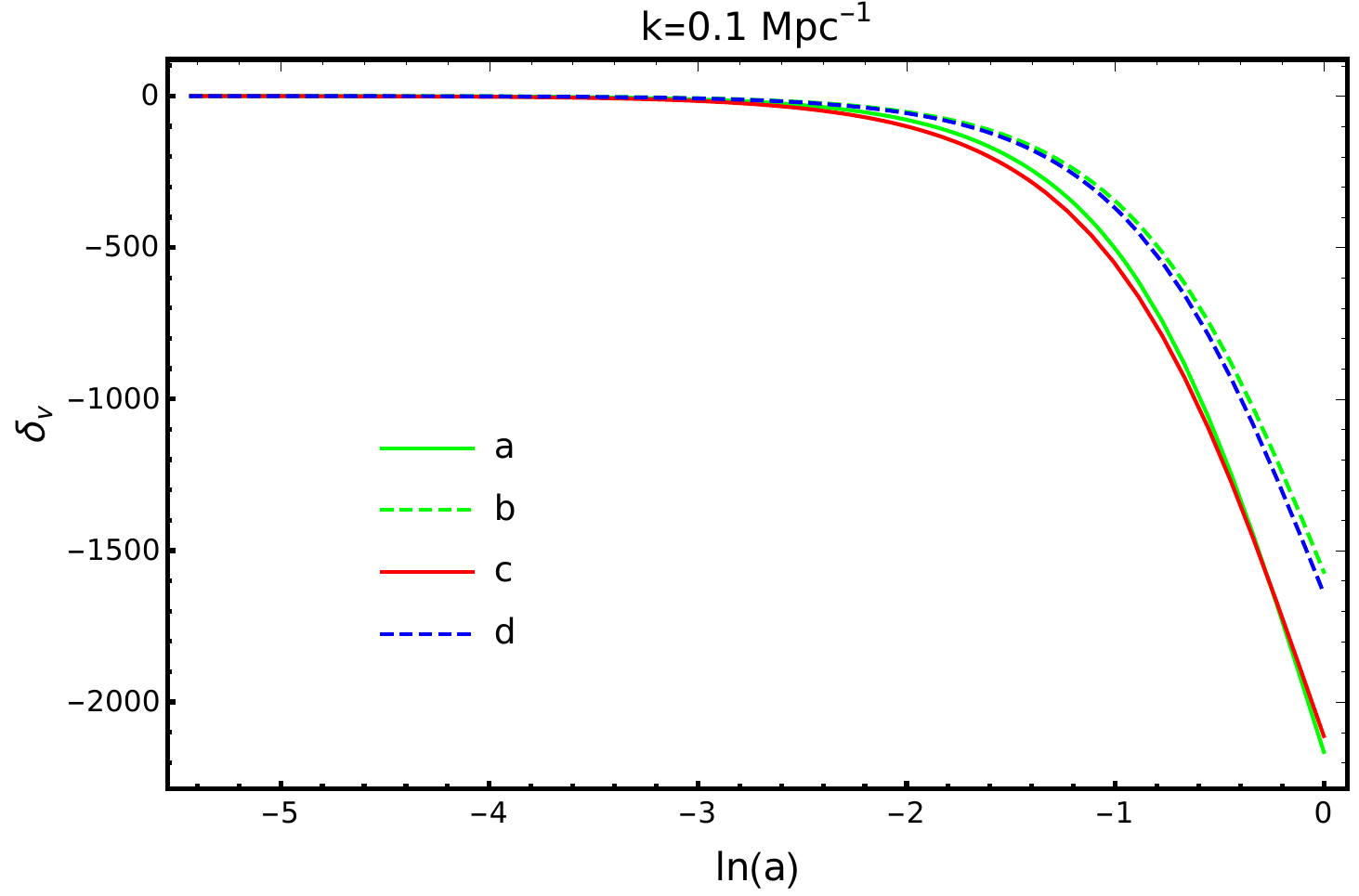} }
    \subfloat{\includegraphics[width=0.33\textwidth]{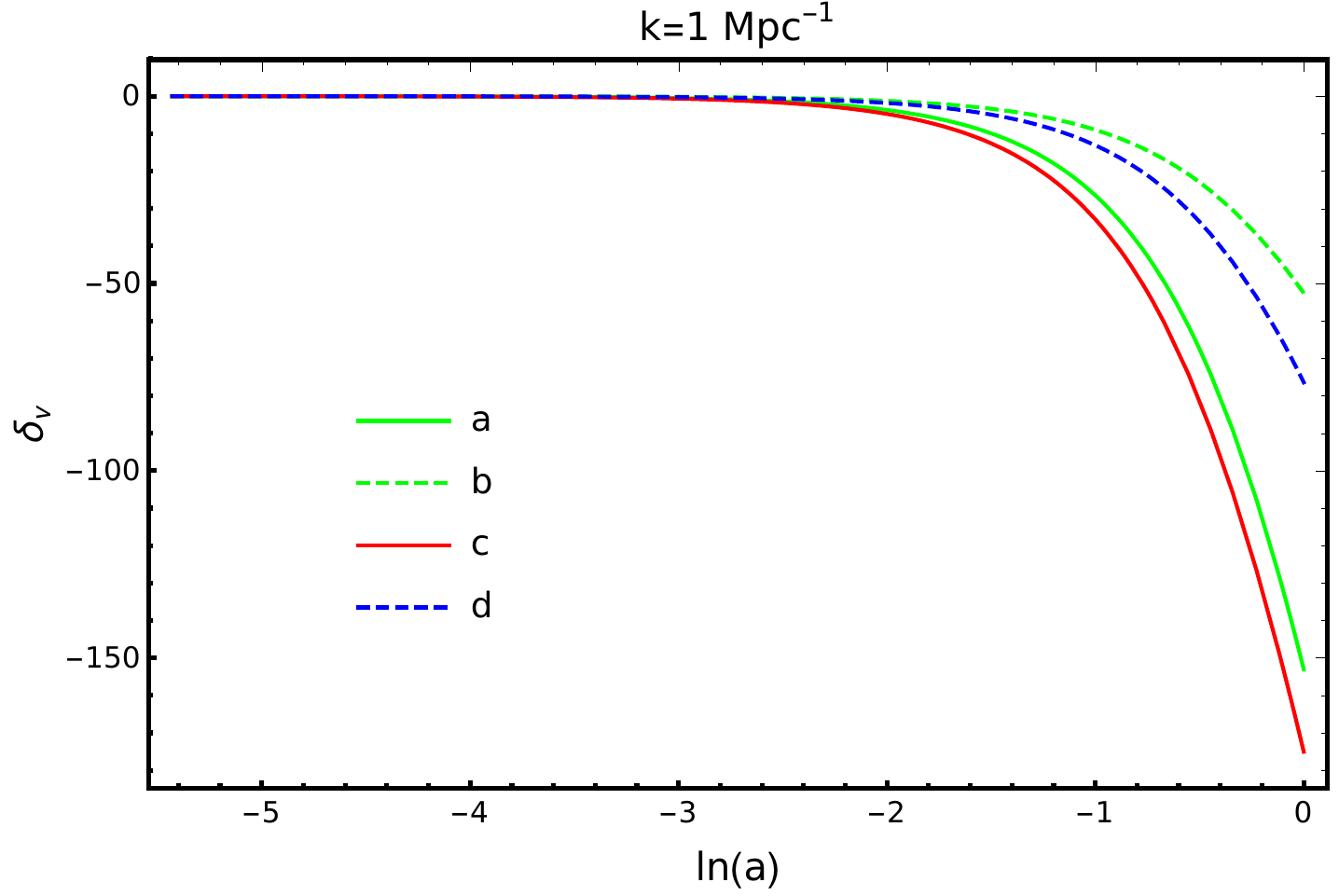} }
    \qquad
    \subfloat{\includegraphics[width= 0.33\textwidth]{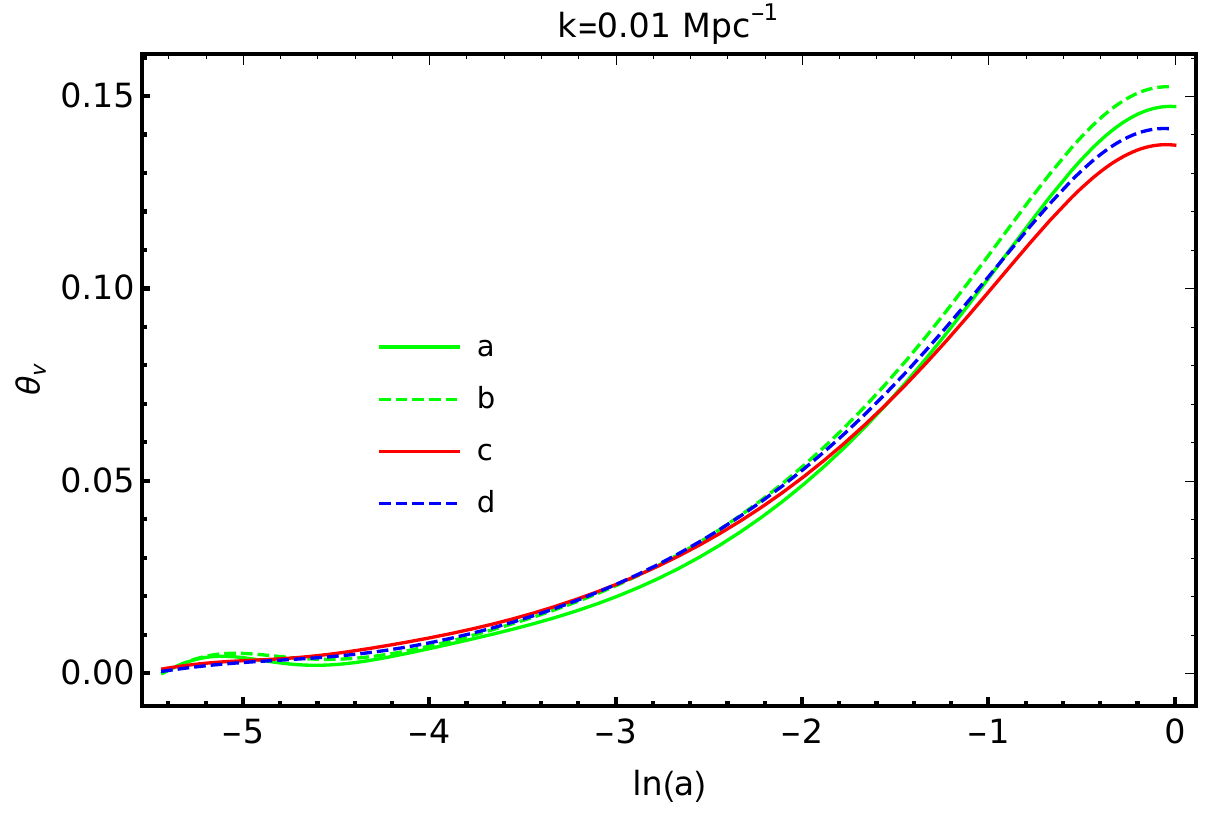} }
    \subfloat{\includegraphics[width=0.33\textwidth]{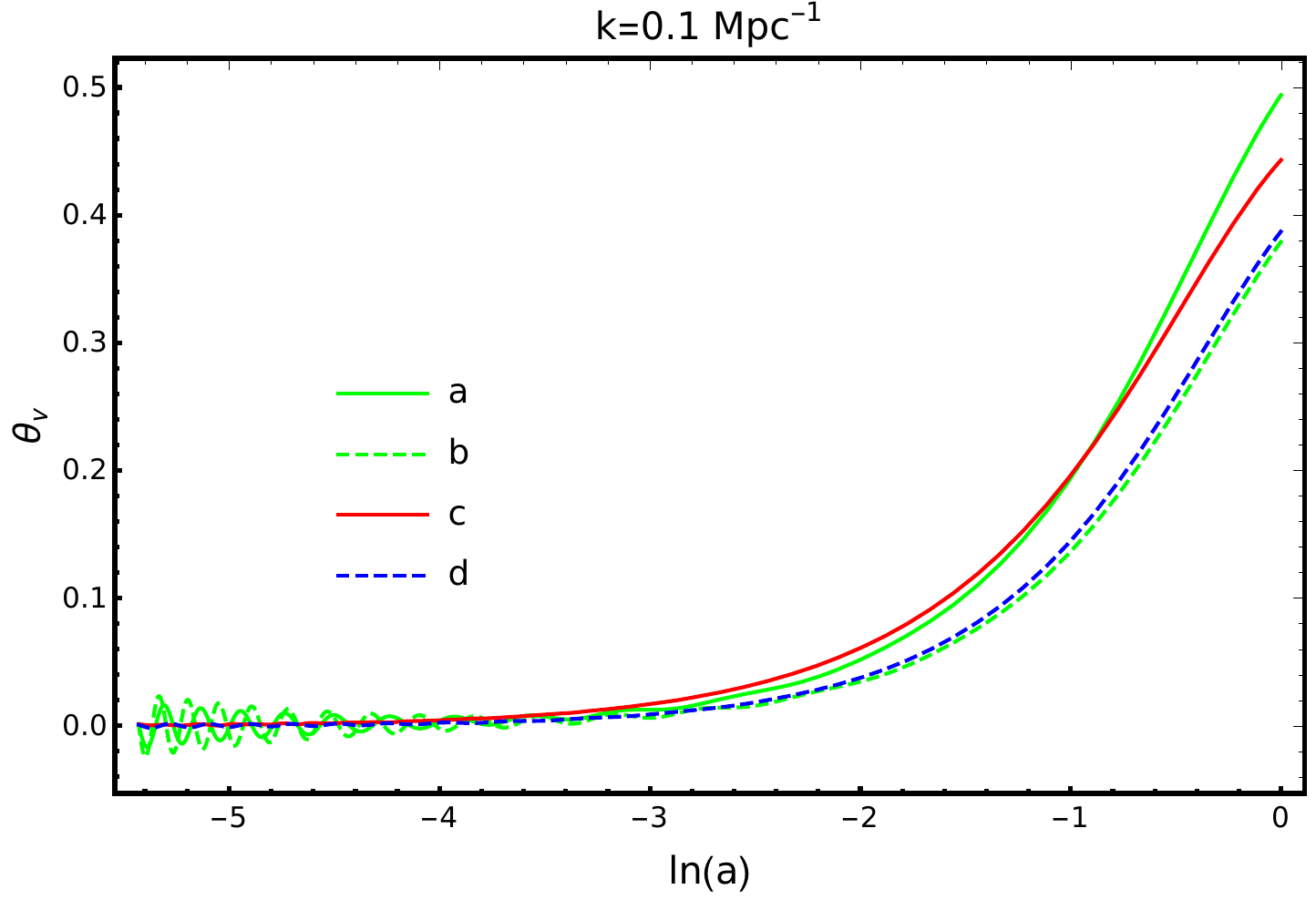} }
    \subfloat{\includegraphics[width=0.33\textwidth]{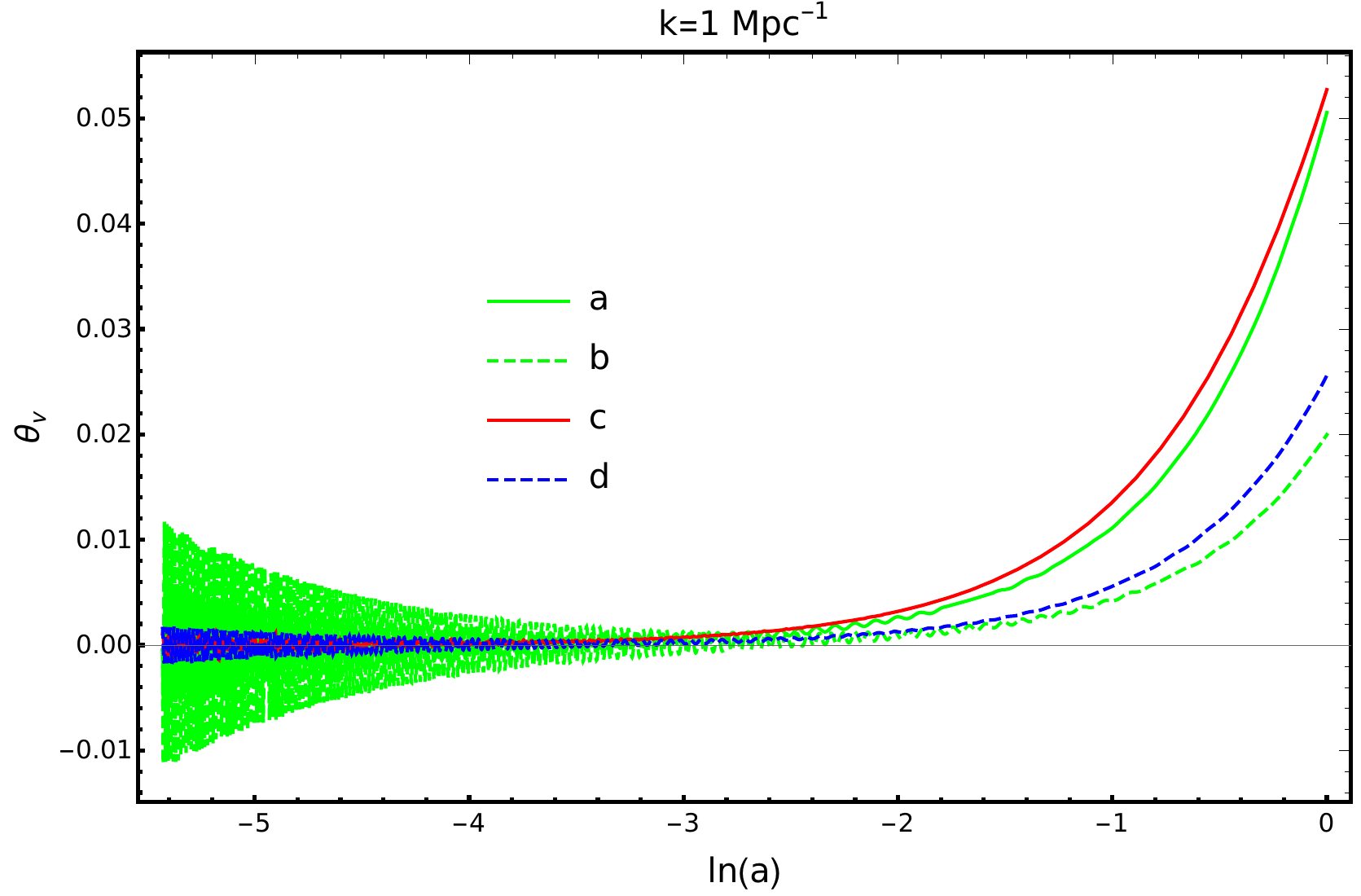} }
    \caption[Neutrino density contrast and velocity divergence evolution as a function of scale factor]{\it Neutrino density contrast and velocity divergence as a function of scale factor (starting from non-relativistic transition) for a set of modes ($k = 0.01,\, 0.1,\, 1 \, \text{Mpc}^{-1}$) with neutrino mass $0.12 \;\text{eV}$. Here curves (a) and (b) in solid and dotted green are plotted with $k_0$ values extracted from \texttt{CLASS} full Boltzmann hierarchy and from Eq.~\ref{eq:kfree0} respectively, as explained in the main text. Whereas curves (c) and (d) in solid red and dotted blue represents \texttt{CLASS} results using full hierarchy and fluid approximation respectively.}
    \label{fig:neutrino_transfer_1}
\end{figure}

(a) The exact solution Eq.~\ref{eq:dnu00order} of the neutrino perturbation, supplemented by the CLASS IC which includes a $k_0$, obtained with the high-precision settings of \texttt{CLASS} (taking into account the scale dependence of the neutrino sound speed).

(b) The exact solution Eq.~\ref{eq:dnu00order} of the neutrino perturbation, supplemented by the CLASS IC and $k_0$ given by Eq.~\ref{eq:kfree0} \textit{i.e.} without incorporating scale dependence of neutrino sound speed. 

(c) Results obtained using \texttt{CLASS} with the full Boltzmann hierarchy extended down to redshift zero.

(d) Results from \texttt{CLASS} using the default switch to the fluid approximation at low redshift. 

We have used the cosmological parameters, $\Omega_{\mathrm{m,0}} = 0.3111,\; \Omega_{\Lambda,0}= 0.6889,\; \Omega_{\mathrm{b,0}} = 0.04$ for all the plots and \texttt{CLASS} settings for neutrinos are mentioned in the footnote\footnote{These are the high precision settings we employed in \texttt{CLASS}: $\mathbf{ncdm\_fluid\_approximation} = 3 $ (to switch off the CLASS default fluid approximation), $\mathbf{l\_max\_ncdm} = 30 $.} . It follows from the analysis of a range of modes in Fig.~\ref{fig:neutrino_transfer_1} that the neutrino density and velocity perturbations, as adapted in our fluid model, \textit{i.e.} curve (a) closely match the results derived from \texttt{CLASS} when employing the full Boltzmann hierarchy \textit{i.e.} curve (c). Also let us note that the curve (b) generated with $k_0$ value as derived from Eq.~\ref{eq:kfree0} closely traces the curve (d) generated by \texttt{CLASS} fluid approximation rather than curve (c) that utilizes the full Boltzmann hierarchy.

\begin{figure}[ht!]
    \centering
    \includegraphics[width=0.65\textwidth]{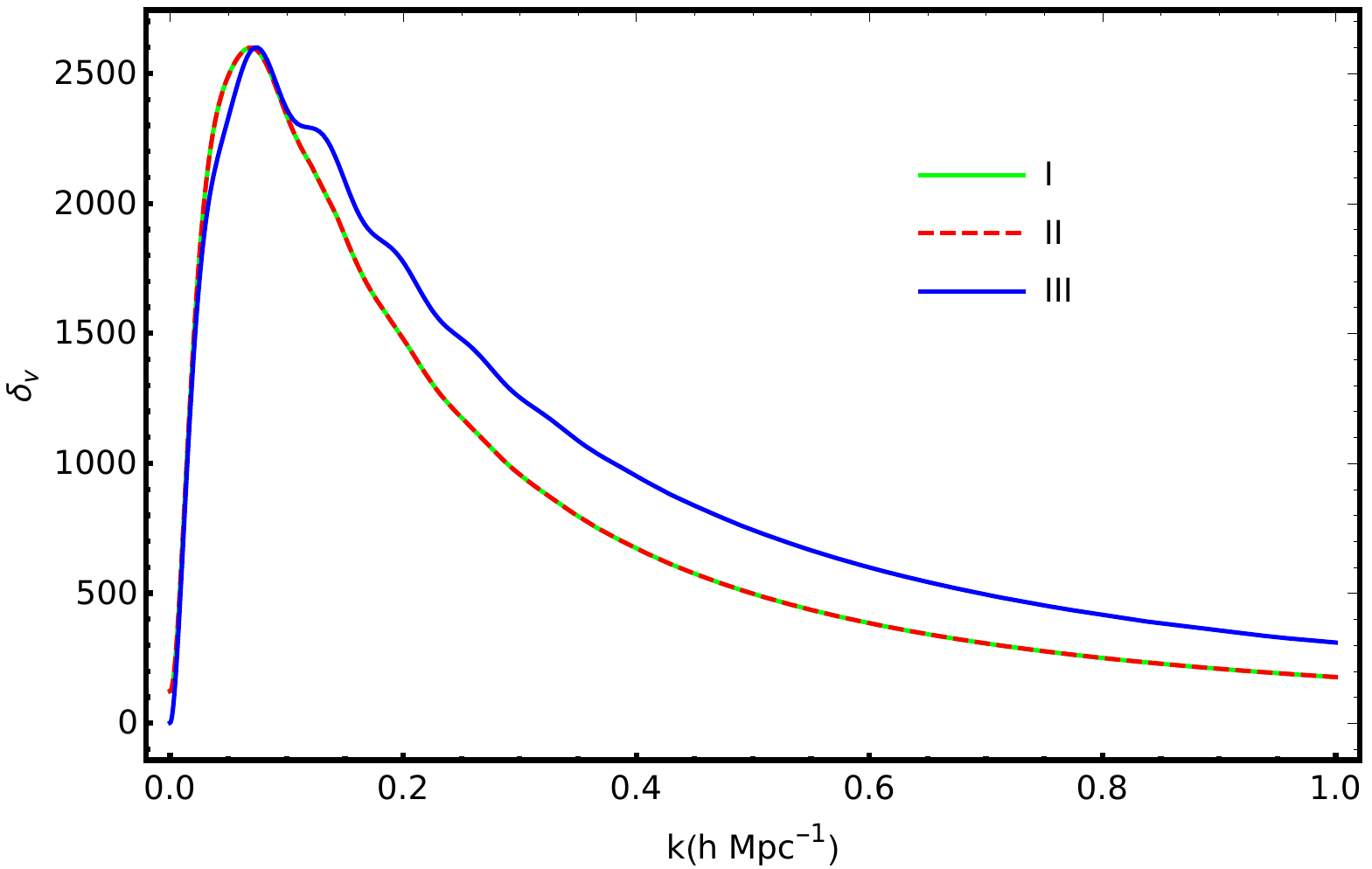} 
    \caption[Neutrino density contrast as a function of $k$]{\it Absolute value of neutrino density contrast as a function of $k$ with initial condition extracted from \texttt{CLASS} denoted as CLASS IC (curve I) and with smoothed Heaviside step function denoted as Heaviside IC (curve II). The blue solid curve (curve III ) represents the exact solutions from \texttt{CLASS} in high precision settings in $\Lambda$CDM background.}
    \label{fig:neutrino_transfer_2}
\end{figure}

We have assessed the influence of the two different initial conditions in Fig.~\ref{fig:neutrino_transfer_2}, \textit{i.e.} ``CLASS IC'' and ``Heaviside IC''. Here the 3 different curves arise in Fig.~\ref{fig:neutrino_transfer_2} from the following considerations:

(i) represents neutrino density contrast evaluated from the exact solution Eq.~\ref{eq:dnu00order} (Method 1) using CLASS IC \textit{i.e.} the full k dependent profile of both CDM and neutrino imported from CLASS at the transition redshift as initial conditions.

(ii) represents the same profile with CLASS IC for CDM perturbation and Heaviside IC for the neutrino solution Eq.~\ref{eq:dnu00order}.

(iii) represents CLASS results using full Boltzmann hierarchy down to redshift zero.

It is important to note that, at small scales, the fluid approximation exhibits notable deviations from the solutions provided by \texttt{CLASS} using the full Boltzmann hierarchy. This difference is anticipated since for this plot we have chosen to ignore the scale dependence of the free-streaming length entering via the neutrino sound speed.

\vspace{-0.7cm}
%%%%%%%%%%%%%%%%%%%%%%%%%%%%%%%%%%%%%%%%%%%%%%%%%%%%%%%%%%%%%%%%%%%%%%%%%%%%%
\subsection{Impacts on matter power spectrum}
\label{sec:suppression_in_the_power_spectra}
\begin{figure}[!h]
    \centering
    \subfloat{\includegraphics[width= 0.45\textwidth]{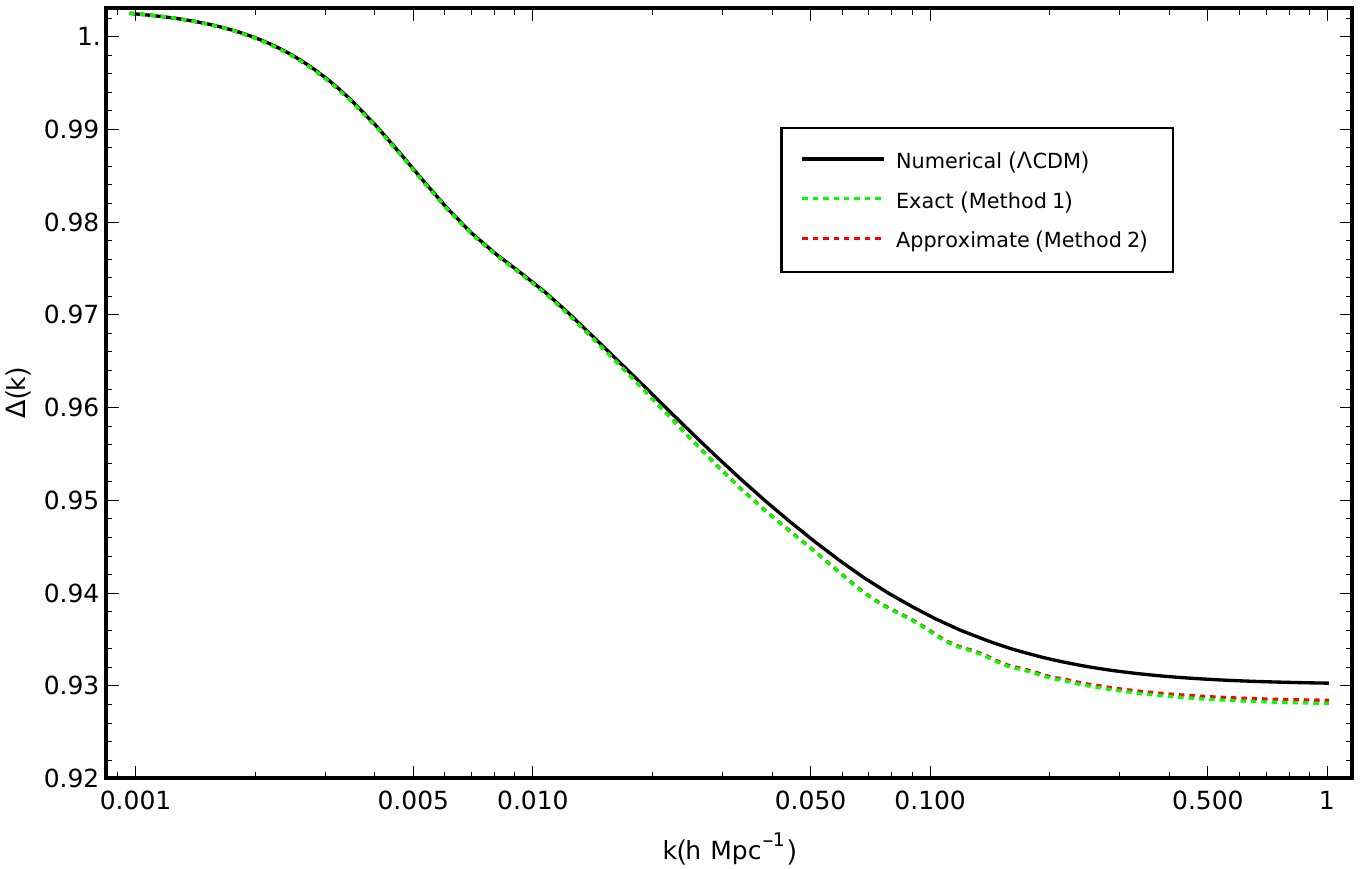} }
    \qquad
    \subfloat{\includegraphics[width= 0.45\textwidth]{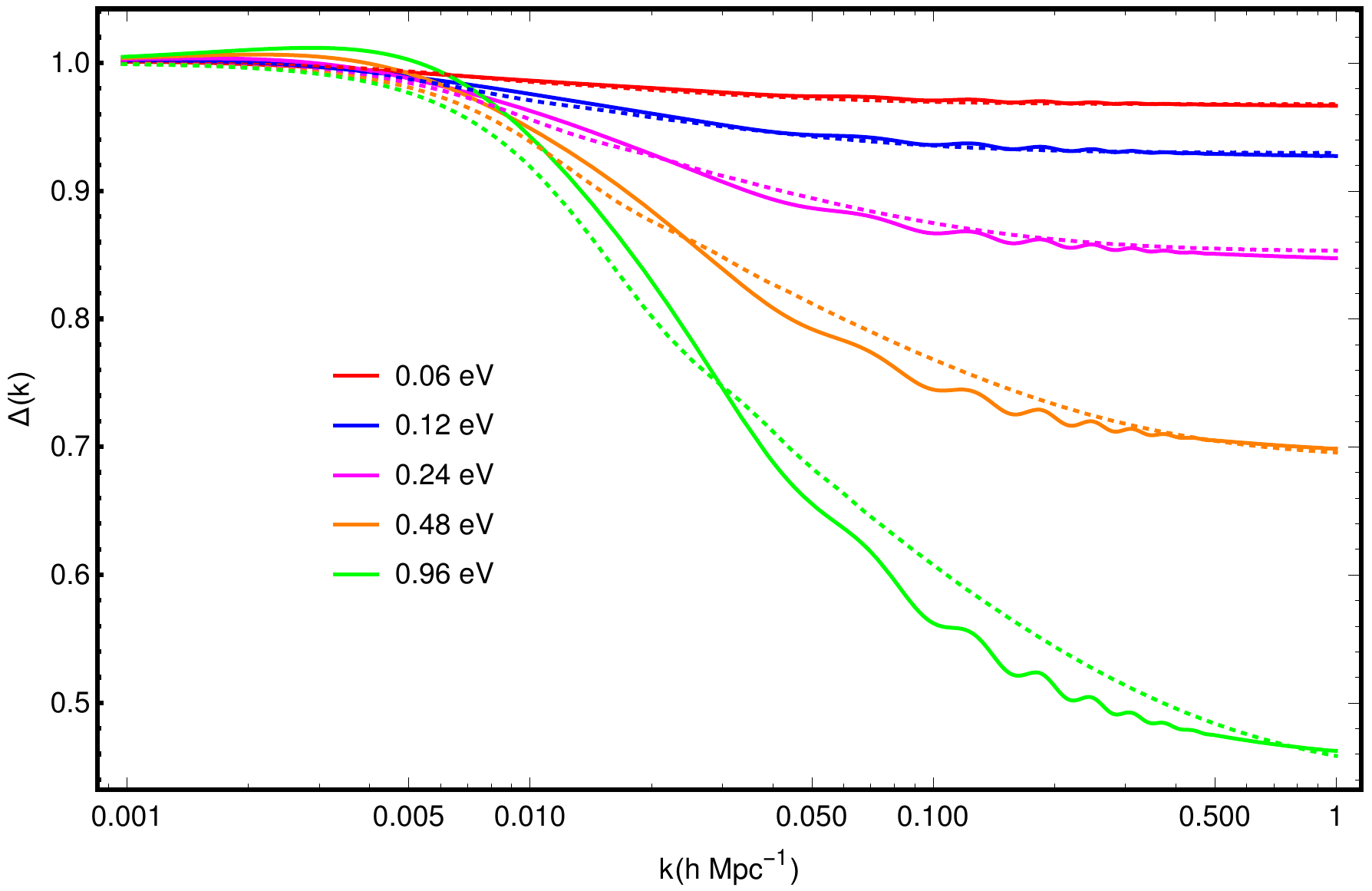} }
    \caption[Effect of massive neutrinos on the matter power spectrum with analytical solutions]{\it \textbf{Left Panel:} We have shown the ratio of the matter power spectrum in presence of massive neutrinos with $\sum{m_{\nu}}=0.12$ eV (corresponding $f_\nu = 0.009$) to the power spectrum with $f_\nu=0$. Here the dotted and solid curves are respectively the analytic solutions (following two different methods) and numerical results of the coupled two fluid equations in $\Lambda$CDM background. \textbf{Right Panel:} Here the solid curves are plotted using \texttt{CLASS} high precision settings and the dotted curves represent the numerical solutions for different $\sum m_{\nu}$ in $\Lambda$CDM background.}
    \label{fig:analytical}
\end{figure}

%%%%%%%%%%%%%%%%%%%%%%%%%%%%%%%%%%%%%%%%%%%%%%%%%%%%%%%%%%%%%%%%%%%%%%%%%%%%%
As usual, the total matter power spectrum in the Fourier space is defined as:
\begin{align}
    \left<\delta_{\rm{m}}(\vec{k}_1,\tau)\delta_{\rm{m}}(\vec{k}_2,\tau) \right> = (2\pi)^3 \delta_{\rm D}^{[3]}(\vec{k}_1-\vec{k_2})P(k,\tau),
\label{eq:PS}
\end{align}
where $\delta_{\rm D}^{[3]}$ is the 3D Dirac delta function. The matter power spectrum on large scales is unaffected since the neutrino perturbations behave like CDM in this limit. However, on small scales the power spectrum is modified according to the definition of $\delta_{\rm m}(k,\tau)$ in Eq.~\ref{eq:matterDP}. Therefore the matter power spectrum at any time $\tau$ can be expressed as:
\begin{align}
    P(k,\tau) = &\left(f_\nu \delta_{\nu}^{(0)}(k,\tau)+(1-f_\nu)(\delta_{\rm cb}^{(0)}(k,\tau)+\delta_{\rm cb}^{(1)}(k,\tau))\right)^2.
\label{eq:powerlo}
\end{align}
where $\delta_{\rm{cb}}^{(0)}$ is given by Eq.~\ref{eq:0orderdcb} and $\delta_{\nu}^{(0)}$ and $\delta_{\rm{cb}}^{(1)}$ are presented in Eqs.~\ref{eq:dnu00order} and \ref{eq:dcbwi1} for Method 1 and Eqs.~\ref{eq:deltanu0} and \ref{eq:deltacb1order} for Method 2. For the purpose of the present study, we choose the initial condition for neutrino perturbation to be full k-dependent profile of neutrinos at the transition redshift extracted from \texttt{CLASS}.
For the CDM sector the initial condition considered is the full k-dependent CDM profile at the transition redshift. On very large scale as one should recover $P(k,\tau) = P_{f_{\nu}=0}(k,\tau)$ where $P_{f_{\nu}=0}(k,\tau)$ is the power spectrum in the absence of neutrino perturbation, so any non-trivial effect of neutrino perturbations on matter power spectrum can be identified by a quantity $\Delta(k,\tau)$ defined as follows:
\begin{align}
   \Delta(k,\tau) \equiv \frac{P_{f_{\nu}\neq 0}(k,\tau)}{P_{f_{\nu}=0}(k,\tau)} .
\label{eq:RPS}
\end{align}
In what follows, we will be primarily interested in computing $\Delta(k,\tau)$ at present time $\tau=0$.  
We have examined the validity of the analytical Eqs.~\ref{eq:dnu00order} and \ref{eq:dcbwi1} obtained via Method 1 and also the corrsponding ones Eqs.~\ref{eq:deltanu0} and \ref{eq:deltacb1order} obtained via Method 2.
For further comparison, we have also solved the coupled two fluid equations (\ref{eq:dcb''}) and (\ref{eq:dnu''}) numerically, to all orders in $f_{\nu}$. Subsequently, we compared these numerical results with the analytical results, which are valid up to the first order in $f_{\nu}$ for $\Lambda$CDM. In the left panel of Fig.~\ref{fig:analytical}, we have compared the numerical solutions to the two fluid system with the exact solution (Method 1) and approximate analytic solution (Method 2) in $\Lambda$CDM background considering $k_0$ as indicated by Eq.~\ref{eq:kfree0}. Also we have considered the full k-dependent profile of both CDM and neutrinos at the transition redshift as the initial condition (CLASS IC). 
The left panel of Fig.~\ref{fig:analytical} shows that the analytical solutions following Method 1 and Method 2 for the matter power spectrum are in remarkable agreement for a wide range of k values in the linear regime.
In the right panel of Fig.~\ref{fig:analytical}, we have shown the suppression of matter power spectra for different neutrino masses resulting from the numerical solutions (correct to all orders in the neutrino fraction) and \texttt{CLASS} full Boltzmann hierarchy solutions. The comparison reveals a significant level of agreement between our results and those from \texttt{CLASS} up to a specific critical value of neutrino mass, well within the current experimental limits. However, as we increased the neutrino mass parameter to higher values, our results and those from \texttt{CLASS} start to exhibit slight to moderate inconsistencies. This happens because the perturbative framework starts to break down as we increase the sum of neutrino mass.

To summarize, the exact solution (Method 1) Eqs.~(\ref{eq:0orderdcb} - \ref{eq:dcbwi1}) in subsection \ref{sec:solutions} and the approximate solution (Method 2) Eqs.~\ref{eq:deltanu0} and \ref{eq:deltacb1order} in subsection \ref{sec:method2} allow us to construct the suppression of total matter power spectrum in presence of massive neutrinos in $\Lambda$CDM universe and beyond. Our results may be looked upon as a building block to incorporate the effects of DE at mildly nonlinear regime which is also important for momentum conservation, see \cite{Blas:2014hya,Garny:2022fsh} for detailed study. We also expect that our analytical result will lead to improvements in the transfer function in the mildly nonlinear regime as opposed to invoking halofit model in the simulation. In the nonlinear description of fluid models with massive neutrino, the nonlinear density contrast of neutrino sector is often approximated through
$\delta_{\rm{\nu}}\sim \delta_{\rm{cb}} \times  \frac{\delta_{\nu}^{\rm {lin}}}{\delta_{\rm{cb}}^ {\rm {lin}}}$ as mentioned in \cite{Blas:2014hya,Garny:2020ilv}. We expect that the analytical results of neutrino and CDM perturbations as obtained above will help to better approximate the nonlinear density contrast in this two fluid model scenario. Moreover, a combination of analytic approach together with halofit (or any such simulation) has great potential to yield a more accurate power spectrum at yet unexplored length scales. This is expected to leave some imprints on the future LSS missions and would be an interesting aspect to explore in the era of precision cosmology.   
%%%%%%%%%%%%%%%%%%%%%%%%%%%%%%%%%%%%%%%%%%%%%%%%%%%%%%%%%%%%%%%%%%%%%%%%%%%%%
\subsection{Discussions on velocity spectrum}
%%%%%%%%%%%%%%%%%%%%%%%%%%%%%%%%%%%%%%%%%%%%%%%%%%%%%%%%%%%%%%%%%%%%%%%%%%%%%
The velocity divergence of the CDM (+ baryon ) sector is related to the corresponding density profile by a factor of $\mathcal{H}f$, where $f$ is the growth rate of the CDM sector. However, in the presence of massive neutrinos coupled with CDM perturbations, the growth rate exhibits a non-trivial dependence on wave number resulting in a suppression of the velocity divergence spectrum, even in the linear regime. The velocity divergence spectrum of CDM in Fourier space is defined as:
\begin{align}
    \left<\theta_{\rm m}(\vec{k}_1,\tau)\theta_{\rm m}(\vec{k}_2,\tau) \right> = (2\pi)^3 \delta_{\rm D}^{[3]}(\vec{k}_1-\vec{k_2})P^{\theta\theta}(k,\tau)
\label{eq:VS}
\end{align}
where $\delta_{\rm D}^{[3]}$ is the 3D Dirac delta function.
To explore this above-mentioned feature, we have plotted the velocity spectrum of the CDM sector in the presence of massive neutrinos using a two-fluid scenario and found good agreement with the results obtained from the \texttt{CLASS} code, as long as $f_{\nu} \ll1$ (satisfying the neutrino mass limit).

\begin{figure}[ht!]
 \centering
 \includegraphics[width= 0.45\textwidth]{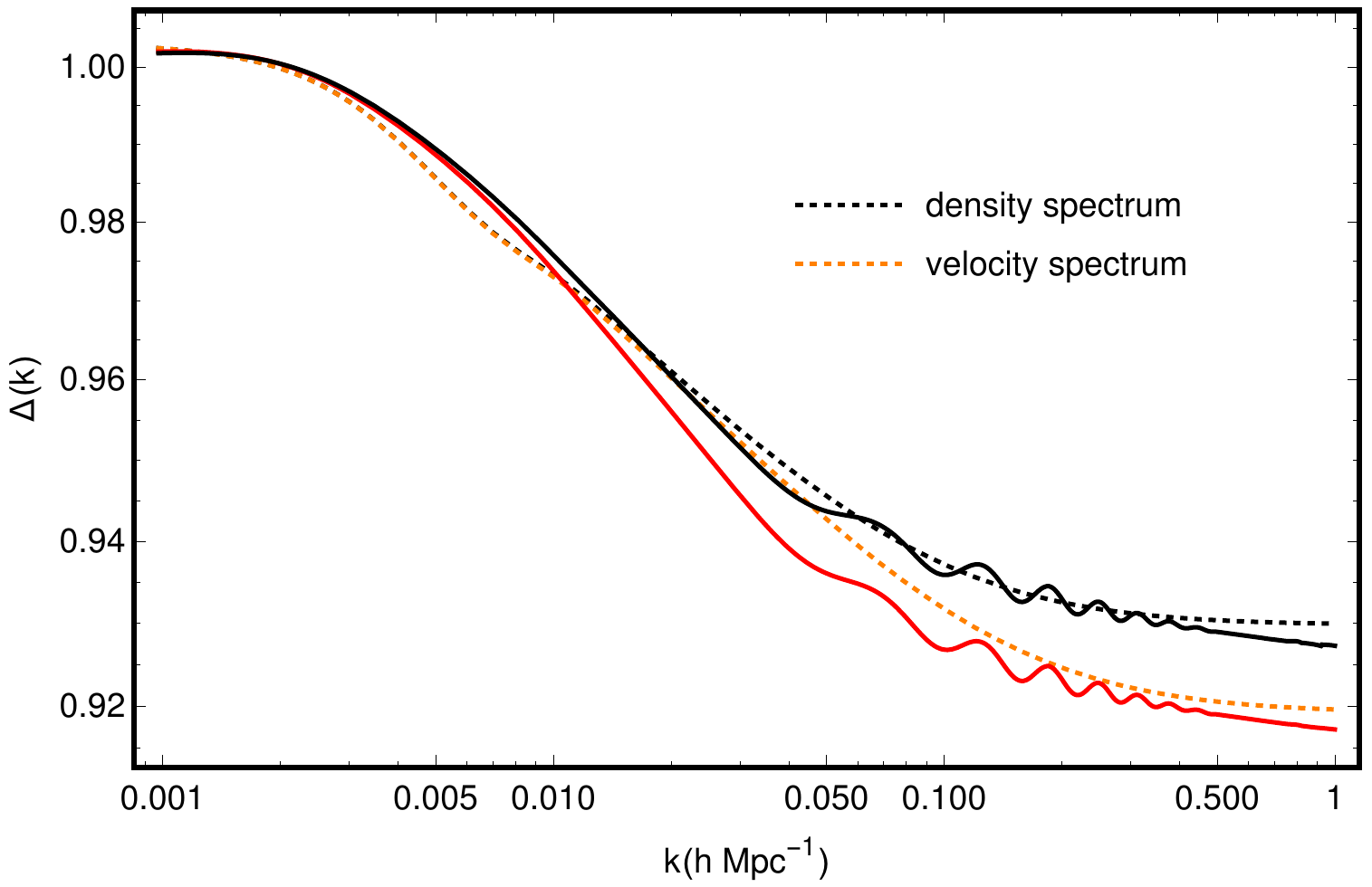}
 \caption[Comparison of analytical solutions for density and velocity power spectrum with \texttt{CLASS}]{\it Comparison of analytical solutions for density and velocity power spectrum with \texttt{CLASS} in $\Lambda$CDM background for $\sum{m_{\nu}}=0.12$ eV. Here the orange curves represent the suppression of the velocity spectrum and the black curves represent the suppression of the density power spectrum.}
   \label{fig:numerical}
\end{figure}

The suppression ratio of the velocity divergence spectrum is defined just like the density profile as follows:
\begin{align}
   \Delta(k, \tau) \equiv \frac{P^{\theta\theta}_{f_{\nu}\neq 0}(k, \tau)}{P^{\theta\theta}_{f_{\nu}=0}(k, \tau)} .
\label{eq:VPS}
\end{align}

Fig.~\ref{fig:numerical} presents a comparison of the two-fluid velocity spectrum with the \texttt{CLASS} result alongside the suppression of the density power spectrum. The figure again validates both the analytical (Eqs~\ref{eq:0orderdcb} - \ref{eq:dcbwi1}) and numerical solutions of the two-fluid model. Further, probing velocity spectrum with upcoming surveys may lead to new insights into structure formation with massive neutrinos as reported in some recent N-body simulation results \cite{Zhou:2021sgl}. We leave such detailed investigations for future works.
%%%%%%%%%%%%%%%%%%%%%%%%%%%%%%%%%%%%%%%%%%%%%%%%%%%%%%%%%%%%%%%%%%%%%%%%%%%%%
\section{CDM-massive neutrino perturbations in beyond-$\Lambda$CDM backgrounds}
\label{sec:Two-fluid_equations_in_Different_DE_Universe}
%%%%%%%%%%%%%%%%%%%%%%%%%%%%%%%%%%%%%%%%%%%%%%%%%%%%%%%%%%%%%%%%%%%%%%%%%%%%%
As we mentioned earlier, effects of massive neutrinos on matter power spectrum in $\Lambda$CDM background and beyond come through scale- and time-dependent sound speed of neutrinos, which make the system more interesting than vanilla $\Lambda$CDM scenario with CDM perturbations only. A detailed analysis of the two-fluid perturbations in dynamical DE background will help us to enrich our understanding of the interplay between CDM and neutrino perturbations at different scales. This will further help in a better understanding of the transfer function with more theoretical inputs and could also help in numerical simulations. This is expected to have yet unexplored far-reaching consequences on nonlinear evolution too. 

Let us briefly review the dynamics of a few DE backgrounds that we will make use of in this section. As is well-known, apart from $\Lambda$CDM, there have been several attempts to describe the DE component via phenomenologically motivated models. This is particularly important today since the baseline $\Lambda$CDM model has been found to suffer from a few tensions at varied extent, like the $H_0$ and $\sigma_8$ tensions. As recently been studied in a series of papers (see, for example, \cite{RoyChoudhury:2018gay, DiValentino:2021izs}), different DE parametrizations to some extent can potentially shed light on tensions involving cosmological parameters. Thus, any non-trivial effects of neutrino perturbations on CDM in these backgrounds need to be well-studied both analytically and with quantitative estimates in order to have a better understanding of perturbations as well as specific DE models/parametrizations in the background. Even though the effects turn out to be small, this is a very crucial aspect, especially in the era of precision cosmology. 

The (time-varying) equation of state of the DE component is defined as $w(z)\equiv \frac{p_{\rm DE}}{\rho_{\rm DE}}$, which reflects on the Friedmann equation in the following way:
\begin{align}
    {\mathrm{H^2}}/{\mathrm{H}_{0}^2}= \Omega_{\rm m,0}(1+z)^3 +\Omega_{{\rm DE},0} ~f(z),
\end{align} 
where the effects of the Equation of State (EoS) of DE is encapsulated in the function:
\begin{align}
    f(z)=e^{ \left[3\int_{0}^{\ln(1+z)}(1+w(z^{\prime}) \, d\ \ln(1+z^{\prime})\right]}.
    \label{eq:fz}
\end{align}
Here $\Omega_{\rm m,0}$ and $\Omega_{\rm DE,0}$ are the present day matter (cold dark matter+baryons+massive neutrinos) and DE density respectively, satisfying $\Omega_{\rm m,0}+\Omega_{\rm DE,0}=1$.
We now proceed to investigate the two fluid model in different DE backgrounds and illustrate the effects of massive neutrinos on the total matter power spectrum.
%%%%%%%%%%%%%%%%%%%%%%%%%%%%%%%%%%%%%%%%%%%%%%%%%%%%%%%%%%%%%%%%%%%%%%%%%%%%%
\subsection{DE with constant EoS: $w$CDM background}
%%%%%%%%%%%%%%%%%%%%%%%%%%%%%%%%%%%%%%%%%%%%%%%%%%%%%%%%%%%%%%%%%%%%%%%%%%%%% 
Perhaps the simplest possible scenario beyond $\Lambda$CDM is to consider a $w$CDM model where the DE equation of state $w$ is redshift-independent. Here, for the case of any constant $w$, Eq.~\ref{eq:fz} simply turns out to be:
 \begin{align}
     f(z)=(1+z)^{3(1+w)}.
 \end{align}
where $w=-1$ case behaves like a cosmological constant for which the solution is given by Eqs.~(\ref{eq:0orderdcb} - \ref{eq:dcbwi1}). For other values of $w$, one can obtain an exact solution similar to Eqs.~(\ref{eq:0orderdcb} - \ref{eq:dcbwi1}) \textit{i.e.} Method 1. However, for brevity, we only present the approximate solution in $w$CDM universe analytically following Method 2 as mentioned in subsection \ref{sec:method2}, without providing the rather lengthy expressions. These results are presented in Fig.~\ref{fig:Figure5} where we compare the suppression of matter power spectrum obtained via Method 2 with a numerical solution for $w = -1.1$ with the ``CLASS IC'' and $k_0$ obtained from Eq.~\ref{eq:kfree0} in the left panel of Fig.~\ref{fig:Figure5}. 
We further compare these results with that obtained from \texttt{CLASS} in the right panel of Fig.~\ref{fig:Figure5} alongwith other DE backgrounds as well.
%%%%%%%%%%%%%%%%%%%%%%%%%%%%%%%%%%%%%%%%%%%%%%%%%%%%%%%%%%%%%%%%%%%%%%%%%%%%%
\subsection{DE with evolving EoS in the background}
%%%%%%%%%%%%%%%%%%%%%%%%%%%%%%%%%%%%%%%%%%%%%%%%%%%%%%%%%%%%%%%%%%%%%%%%%%%%%
There is a plethora of DE models with variable EoS, either motivated from a pure phenomenological point of view or emerging from relatively fundamental perspectives, or even from the mere goal of addressing the Hubble tension in recent times. All of them essentially deals with a functional form of the EoS evolving with redshift $w(z)$, called the EoS parametrization. In what follows, we will hand pick two well-known parametrizations as the background and explore the nature of perturbations in those backgrounds.
%%%%%%%%%%%%%%%%%%%%%%%%%%%%%%%%%%%%%%%%%%%%%%%%%%%%%%%%%%%%%%%%%%%%%%%%%%%%%
\subsubsection{CPL parametrization}
%%%%%%%%%%%%%%%%%%%%%%%%%%%%%%%%%%%%%%%%%%%%%%%%%%%%%%%%%%%%%%%%%%%%%%%%%%%%%
Perhaps the most popular DE model after $\Lambda$CDM is the Chevallier-Polarski-Linder (CPL) parameterization \cite{Linder:2002et, Chevallier:2000qy} also known as $w_{0}w_{a}$CDM parametrization. It is a two-parameter extension to $\Lambda$CDM with a redshift dependent equation of state given by:
\begin{align}
    w(z)=w_0 +w_a\frac{z}{1+z}.
\end{align}
Planck 2018~\cite{Planck:2018vyg} constrains the parameters $w_0$ and $w_a$ in the CPL parameterization to be $w_0={-1.21}^{+0.33}_{-0.60} $ and $w_a < -0.85$ at $68\%$ C.L. \cite{Planck:2018vyg}, where $w_0$ represents the equation of state today and $w_a$ describes its time evolution. 
%%%%%%%%%%%%%%%%%%%%%%%%%%%%%%%%%%%%%%%%%%%%%%%%%%%%%%%%%%%%%%%%%%%%%%%%%%%%%
\subsubsection{JBP parametrization}
%%%%%%%%%%%%%%%%%%%%%%%%%%%%%%%%%%%%%%%%%%%%%%%%%%%%%%%%%%%%%%%%%%%%%%%%%%%%%
More generically one can proceed to construct a class of CPL-like parametrization where the redshift-dependent part scales as $\frac{z}{(1+z)^p}$, with $p$ being a natural number. 
The Jassal-Bagla-Padmanabhan (JBP) parametrization \cite{Jassal:2005qc} is one such example in this family with $p = 2$, \textit{i.e.} it proposes a DE equation of state of the following form:
\begin{align}
    w(a)=w_0 +w_a\frac{z}{(1+z)^2}.
    \end{align}   
In redshift-dependent DE backgrounds like CPL and JBP as described above, the factor $(1+\frac{{\mathcal{H}}^{'}}{\mathcal{H}})$ and fractional matter density $\Omega_{\rm m}(\tau)$ in Eqs.~\ref{eq:dcb''} and \ref{eq:dnu''} respectively take the form:
\begin{eqnarray}
   1+\frac{{\mathcal{H}}^{'}}{\mathcal{H}}=2-\frac{3}{2}\frac{1+\frac{Q}{3}e^{3\tau}\frac{df}{d\tau}}{1+Q e^{3\tau}f(\tau)}, ~\Omega_m(\tau)= \frac{1}{1+Q e^{3\tau}f(\tau)},
\end{eqnarray}
where $Q$ is defined as $\frac{\Omega_{\rm DE}}{\Omega_{\rm m}}$. It can be readily checked that both of them boil down to constant $w$CDM results for $w_0 = w, ~ w_a =0$ and further to $\Lambda$CDM results for $w_0 =-1, ~ w_a =0$.

\begin{figure}[ht!]
    \centering
    \subfloat{\includegraphics[width= 0.45\textwidth]{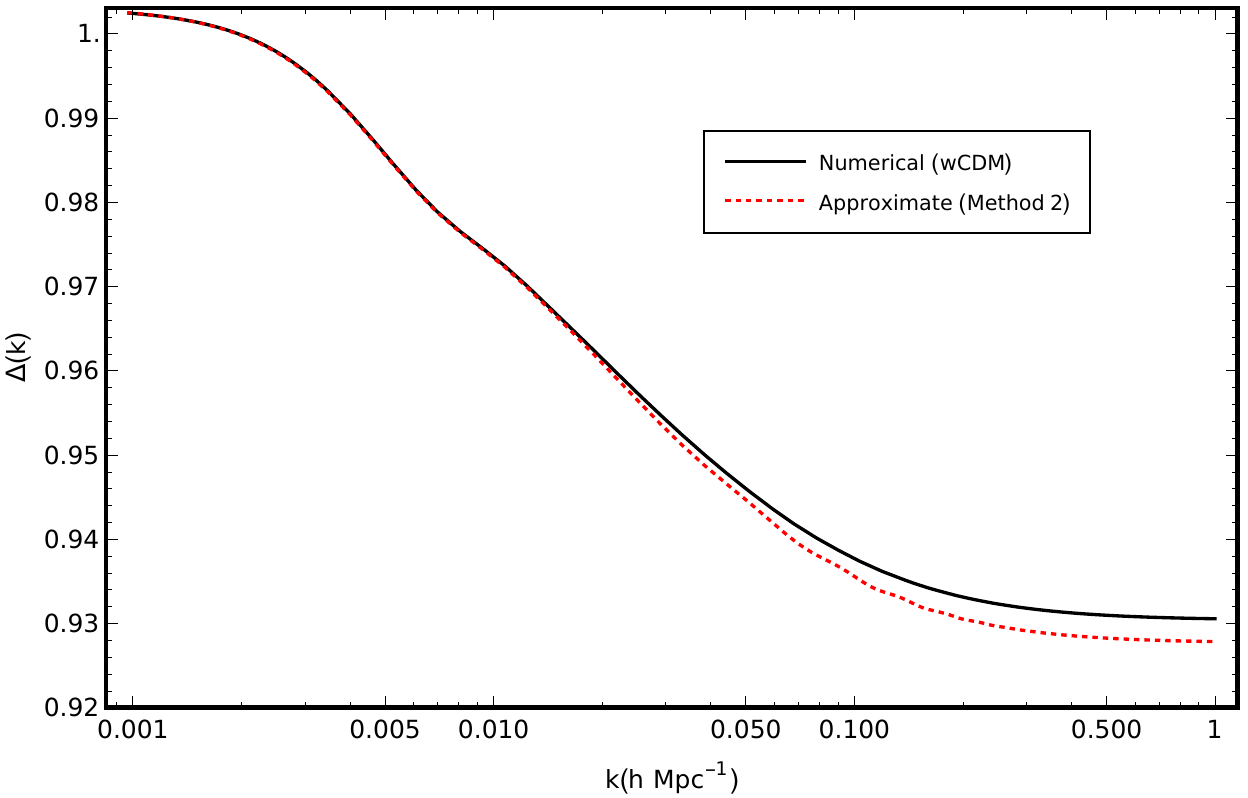} }
    \qquad
    \subfloat{\includegraphics[width=0.45\textwidth]{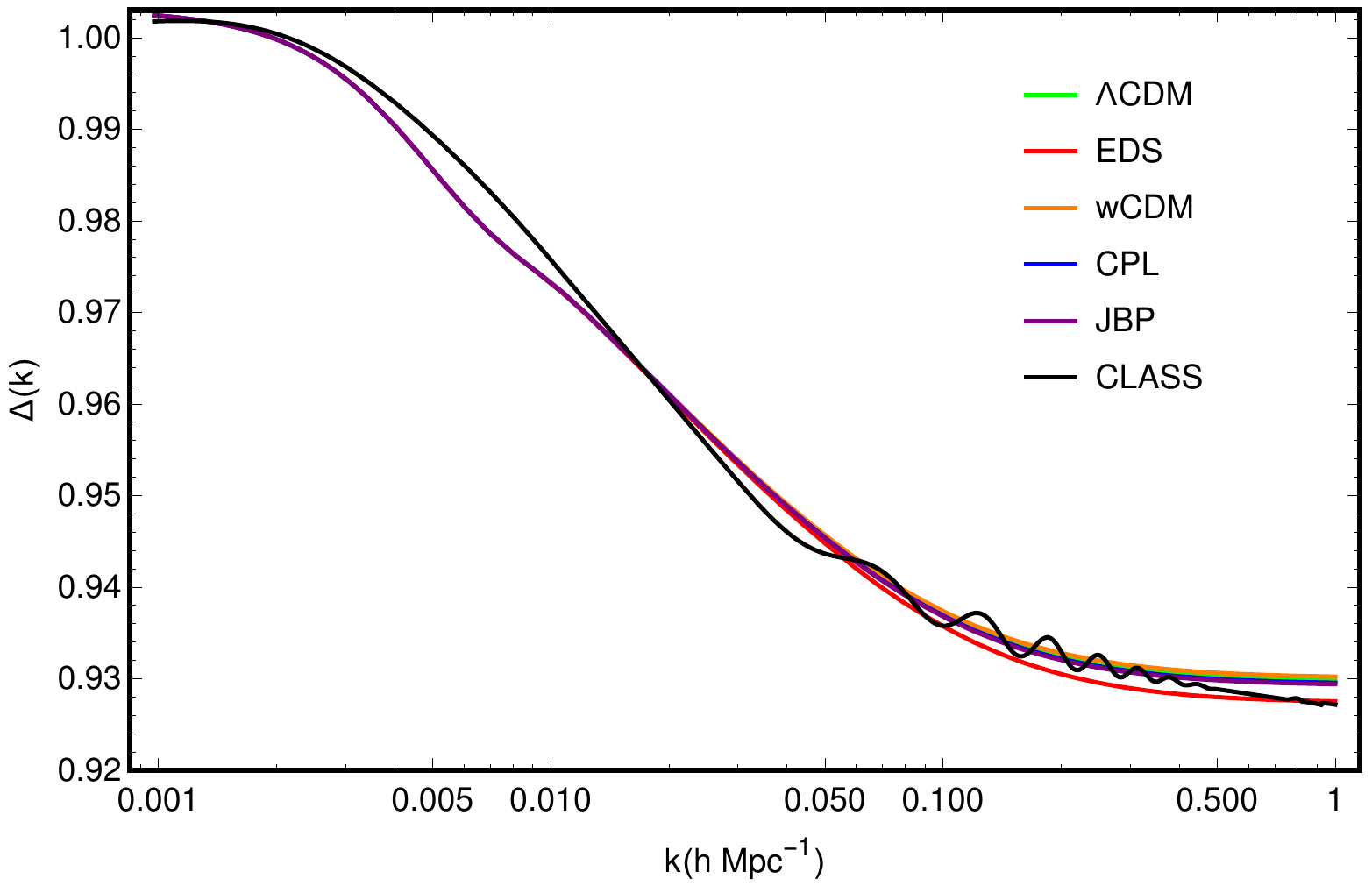} }
    \caption[Suppression of matter power spectrum in different DE backgrounds]{\it Suppression of matter power spectrum in different DE backgrounds. The \textbf{Left Panel} indicates a comparison of the matter power spectra between numerical and analytical solution (via Method 2) in $w$CDM cosmology and the \textbf{Right Panel} shows a comparison between \texttt{CLASS} solution and numerical solutions in different DE backgrounds.}
    \label{fig:Figure5}
\end{figure}

We can now solve the coupled two fluid equations for CDM and massive neutrinos considering these different DE backgrounds. The results have been plotted in the form of suppression of power spectrum in Fig.~\ref{fig:Figure5} and also compared with that obtained from \texttt{CLASS}. 

Fig.~\ref{fig:Figure5} summarizes the results for all the cosmological models under consideration in the present chapter alongside EDS. As evident from the left panel of Fig.~\ref{fig:Figure5}, there is $\sim 0.2\%$ difference in suppression between analytical and numerical results in $w$CDM universe, whereas the difference between dynamical DE models is negligible in linear regime even with the most optimistic deviation from $\Lambda$CDM (all computations are performed for sum of neutrino mass 0.12 eV which corresponds to $f_\nu =0.009$). Thus, different DE models are expected to remain indistinguishable even after the inclusion of the effects of neutrino perturbations on CDM, so far as the linear scales are concerned. Nevertheless, the fact that the inclusion of neutrino perturbations indeed affects the CDM perturbations, as being reflected on $\Lambda$CDM case is an interesting outcome of the plots and hence of the present analysis. In addition, as argued earlier, the results from the linear scales are going to affect the (mildly) non-linear scales and transfer function, which has the potential to provide useful information for future missions. 
\section{Chapter Summary and outlook}
\label{sec:Discussions_and_Outlooks}
%%%%%%%%%%%%%%%%%%%%%%%%%%%%%%%%%%%%%%%%%%%%%%%%%%%%%%%%%%%%%%%%%%%%%%%%%%%%%
In this chapter, we have considered coupled two-fluid perturbation equations of CDM (where CDM essentially denotes CDM + baryon sector) and massive neutrinos in different cosmological backgrounds with redshift-dependent neutrino free-streaming length, and investigated possible effects on CDM perturbations in each cases. For the vanilla $\Lambda$CDM model, we have obtained solutions to the coupled two fluid perturbation equations following two separate approaches and subsequently found out the total matter power spectrum to first order in $f_{\nu}$. While the solution arising via Method 1 is exact to leading order in the neutrino mass fraction, it involves numerical integrals, the solution arising from Method 2 is an approximate but fully analytic solution. The neutrino-mediated suppression of matter power spectrum obtained from the analytical solution has been found to be in good agreement with numerical solutions to all orders in $f_\nu$. Further, both the analytical and numerical results for the two-fluid framework in $\Lambda$CDM background have been found to be in good agreement with the results obtained from Boltzmann solver code {\texttt {CLASS}} \cite{2011JCAP...09..032L} by over $95\%$ accuracy depending on the neutrino mass fraction. We have then considered several DE backgrounds beyond-$\Lambda$CDM, in particular the $w$CDM and some well-known DE parametrizations like CPL and JBP; and investigated the effects of massive neutrinos on CDM perturbations for each model under consideration. We have also found approximate analytical results in $w$CDM background following the second approach \textit{\textit{i.e.}} Method 2 mentioned in subsection~\ref{sec:method2} and presented the results in Fig.~\ref{fig:Figure5}. We have noticed that within the linear regime, the suppression in matter power spectra obtained using analytical results in both $\Lambda$CDM and $w$CDM universes are consistent with numerical results and the outputs from \texttt{CLASS}. 
We further noticed that for the sum of neutrino mass 0.12 eV, the suppression saturates to the well known result $\sim 8 f_{\nu}$ at a scale $k_{\rm NL}\sim 0.1\rm h \:\rm Mpc^{-1}$ \cite{lesgourgues_mangano_miele_pastor_2013}. The neutrino-mediated suppression of total matter power spectrum in $w$CDM, CPL and JBP-like DE backgrounds differs from $\Lambda$CDM universe by sub-percent level. 
% We further validate our analysis by searching for the prospects in observations and found that the inclusion of massive neutrinos in fluid models in various background cosmology is within the $1 \sigma$ uncertainty of the BOSS-like galaxy survey noise for $\sum{m_{\nu}}=0.12$ eV set by current observations. 
  
% The present analysis can be extended in several directions. First, we approximated the sound speed of the neutrino fluid in terms of the velocity dispersion of the non-relativistic neutrinos \cite{Shoji:2010hm}. It will be interesting to improve this approximation, as has been proposed in a recent study \cite{Nascimento:2023psl}, and study the effects on the matter power spectrum. We also plan to extend the current study to the mildly nonlinear regime in a perturbative scheme, utilizing the linear kernels derived in this work. As argued in the present article, the results are expected to improve upon the current results due to more accurate analytical inputs from the linear regime. The two-fluid framework can be further generalized by including DE perturbations and constructing a coupled three-fluid system. This might be a bit tricky and would presumably lead to degeneracies, however it would be interesting to study such scenarios at least from a theoretical perspective as of now. 
The present analysis can be extended in several directions.. From a phenomenological perspective, it will be interesting to consider neutrino self-interaction \cite{RoyChoudhury:2020dmd, Venzor:2022hql, Taule:2022jrz} as well as dark matter-neutrino interactions \cite{Paul:2021ewd, Mosbech:2020ahp} in the fluid approximation framework. Further, all the results obtained from the theoretical analysis and the corresponding nonlinear corrections can be subjected to experimental tests in the upcoming missions, by doing a forecast analysis on CMB (eg, LiteBIRD \cite{Smith:2016lnt}, PICO \cite{Alvarez:2019rhd} etc), LSS (like EUCLID \cite{Euclid:2011}, LSST \cite{LSST:2017ags} etc.) and 21-cm missions (like SKA \cite{Weltman:2018zrl}), either by exploring individual missions or by investigating combined constraints. This may in turn impose further constraints on some of the properties of neutrinos, like the total neutrino mass, DM-neutrino interaction strength, effects on CDM power spectrum at nonlinear scales, and possible impact on other cosmological parameters.
% However, a detailed investigation in this direction is required before we make any concrete comments on this. We plan to report on some of these analyses in future.

The discussion above naturally raises a broader question: the fluid approximation framework considered throughout this chapter assumes that neutrinos free-stream unimpeded after their standard weak decoupling. However, if neutrinos participate in interactions beyond the Standard Model---whether through self-interactions or couplings to light scalars---the onset of free-streaming is delayed, and the suppression of small-scale power is modified in a characteristic, interaction-dependent manner. Such scenarios, motivated both by BSM physics and by persistent tensions in cosmological data, call for a more general treatment that moves beyond the assumption of free-streaming neutrinos. This is precisely the focus of the next chapter, where we investigate early-universe neutrino interactions and their imprints on the large-scale structure, employing the EFT of LSS to probe the free-streaming window of neutrinos through current and forthcoming galaxy surveys.
%%%%%%%%%%%%%%%%%%%%%%%%%%%%%%%%%%%%%%%%%%%%%%%%%%%%%%%%%
%% CHAPTER 3: NEUTRINO INTERACTIONS IN GALAXY CLUSTERING
%%%%%%%%%%%%%%%%%%%%%%%%%%%%%%%%%%%%%%%%%%%%%%%%%%%%%%%%%
\begin{savequote}[8cm]
  Somewhere, something incredible is waiting to be known.
  \qauthor{--- Carl Sagan}
\end{savequote}

%%%%%%%%%%%%%%%%%%%%%%%%%%%%%%%%%%%%%%%%%%%%%%%%%%%%%%%%%%%%%%%%%%%%%%%%%
\chapter{Neutrino Interactions in Galaxy Clustering}
\label{chap:neutrino_interactions}
\minitoc
%%%%%%%%%%%%%%%%%%%%%%%%%%%%%%%%%%%%%%%%%%%%%%%%%%%%%%%%%%%%%%%%%%%%%%%%%

%%%%%%%%%%%%%%%%%%%%%%%%%%%%%%%%%%%%%%%%%%%%%%%%%%%%%%%%%%%%%%%%%%%%%%%%%
\section{Introduction}
\label{sec:ch3_introduction}
%%%%%%%%%%%%%%%%%%%%%%%%%%%%%%%%%%%%%%%%%%%%%%%%%%%%%%%%%%%%%%%%%%%%%%%%%

The previous chapter established that massive neutrinos leave a distinct imprint on the matter power spectrum, even within the standard free-streaming paradigm. However, this raises a more fundamental question: do neutrinos actually free-stream unimpeded in the first place? While oscillation experiments \cite{LSND:1995lje,Super-Kamiokande:1998kpq, Super-Kamiokande:2001bfk,
Super-Kamiokande:2002ujc, Super-Kamiokande:2005mbp, SNO:2002tuh, SNO:2002hgz,KamLAND:2004mhv,2003NuPhS:118146D} have definitively shown that at least two neutrino flavor eigenstates possess mass, neither these experiments nor the Standard Model tell us whether neutrinos experience any interactions beyond the weak force~\cite{MINOS:2020llm,IceCubeCollaboration:2023wtb, NOvA:2023uxq}. If such beyond Standard Model (BSM) interactions do exist, they would delay the onset of free-streaming. This delay would alter the evolution of neutrino perturbations in a scale-dependent way, leaving measurable, interaction-specific signatures on both CMB maps  and LSS observables.

In the  standard cosmological paradigm, neutrinos thermally decouple from the primordial plasma at a temperature of $T \sim 1.5 \, \mathrm{MeV}$. 
% \sout{This transition occurs when the rate of weak interactions, $\Gamma \sim G_F^2 T^5$ (governed by the Fermi constant $G_F \approx 1.166 \times 10^{-11} \, \mathrm{MeV}^{-2}$), drops below the Hubble expansion rate, $H(T)$.}
\sou{
This transition occurs when the rate of weak interactions, $\Gamma \sim G_F^2 T^5$, drops below the Hubble expansion rate, $H(T)$~\cite{Dolgov:2002wy,Lesgourgues:2006nd,lesgourgues_mangano_miele_pastor_2013}. Here $G_F$ is the Fermi constant, which in the Standard Model arises from integrating out the $W$ boson at energies $E \ll M_W$~\cite{PhysRevD.110.030001}:
\begin{equation}
    \frac{G_F}{\sqrt{2}} = \frac{g^2}{8 M_W^2} = \frac{1}{2v^2},
    \label{eq:GF_MW}
\end{equation}
where $g \simeq 0.65$ is the $SU(2)_L$ gauge coupling, $M_W \simeq 80.4\,\mathrm{GeV}$ is the $W$-boson mass and $v \simeq 246\,\mathrm{GeV}$ is the Higgs vacuum expectation value, giving $G_F \simeq 1.166\times10^{-5}\,\mathrm{GeV}^{-2} = 1.166\times10^{-11}\,\mathrm{MeV}^{-2}$~\cite{PhysRevD.110.030001}. The Fermi theory~\cite{Fermi:1934hr} is thus the low-energy effective description of the electroweak interaction, with $G_F^{-1/2} \simeq 293\,\mathrm{GeV}$ setting the scale of the underlying physics. In direct analogy, the effective neutrino self-coupling used in this thesis, $G_{\rm eff} \equiv g_\nu^2/m_\phi^2$, is the low-energy remnant of a new mediator of mass $m_\phi$ and coupling $g_\nu$, valid for $T_\nu \ll m_\phi$~\cite{Cyr-Racine:2013jua,Oldengott:2017fhy,Kreisch:2019yzn}; the interaction strengths of cosmological interest, $G_{\rm eff} \sim 10^{-5}$--$10^{-1.5}\,\mathrm{MeV}^{-2}$, correspond to $G_{\rm eff} \sim 10^{6}$--$10^{9.5}\,G_F$, i.e.\ to a new physics scale $G_{\rm eff}^{-1/2} \sim \mathcal{O}(10$--$300)\,\mathrm{MeV}$, far below the electroweak scale~\cite{Kreisch:2019yzn,Lancaster:2017ksf,Berryman:2022hds}.
}
After the decoupling from weak interactions, the temperature of the cosmic neutrino background redshifts, dropping inversely with the scale factor ($T_\nu \propto a^{-1}$). 
As they free-stream relativistically, neutrinos shape the evolution of cosmic structure by damping small-scale gravitational potentials and sourcing a significant anisotropic stress. Observationally, these dynamical effects leave distinct imprints: a characteristic suppression of the acoustic peaks in the CMB~\cite{Lesgourgues:2006nd,Bashinsky:2003tk,Lesgourgues:2013sjj,Dolgov:2002wy} and phase shift modification of the BAO signatures within the late-time LSS \cite{Follin:2015hya,Peloso:2015jua,Baumann:2019keh}. Leveraging these precise signatures, the synergy of CMB and BAO measurements has emerged as a rich laboratory for testing neutrino free-streaming and non-standard interactions \cite{Baumann:2019keh,Couchot:2017pvz,Tanseri:2022zfe}, recently driving the tightest upper limit on the total neutrino mass to $\sum m_\nu < 0.072 \, \mathrm{eV}$ \cite{ AtacamaCosmologyTelescope:2025nti,DESI:2024mwx, Allali:2024aiv, DESI:2025zgx, Elbers:2025vlz}.

A variety of BSM neutrino interactions have been proposed and studied over the past few decades, spanning both the early and late universe. In the early universe, neutrino self-interactions of the four-Fermi type---with an interaction rate scaling as $\Gamma_\nu \sim G_{\rm eff}^2\,T_\nu^5$---delay free-streaming and leave distinctive signatures in the CMB power spectra and BAO \cite{Cyr-Racine:2013jua,Oldengott:2014qra,Lancaster:2017ksf,Kreisch:2019yzn,Park:2019ibn,RoyChoudhury:2020dmd,Das:2020xke,Choudhury:2021dsc,Das:2021guu,Das:2023npl,Berger:2022cab}. Other BSM scenarios include neutrino annihilation into massless scalars \cite{Bell:2005dr,Hannestad:2004qu,Venzor:2022hql,Archidiacono:2013dua,Forastieri:2019cuf,Venzor:2023aka} and decay or inverse decay via eV-scale neutrinophilic scalars \cite{Escudero:2019gvw,Escudero:2019gfk,Chacko:2019nej,Chacko:2020hmh}. The latter interactions, being dominant at low temperatures, primarily affect large-scale modes, whereas self-interactions active at high temperatures imprint predominantly on small scales. Interactions active at late times, or transient interactions, open a free-streaming window in the range $2000 < z < 10^5$ and mainly influence large-scale modes \cite{Taule:2022jrz}.

Most studies of interacting neutrino models have focused on the CMB. More recently, LSS data---particularly from the mildly nonlinear regime---have been used to probe strongly interacting (SI$_\nu$) and moderately interacting (MI$_\nu$) neutrino modes in the $T_\nu^5$ self-interaction scenario \cite{Camarena:2023cku,He:2023oke,Camarena:2024zck}. However, the breakdown of standard perturbation theory beyond the linear regime remains a significant challenge, typically necessitating simulation-based approaches \cite{Smith:2002dz,bird2012massive,Takahashi:2012em}. The Effective Field Theory (EFT) of LSS offers a promising alternative, providing a systematic framework for extracting cosmological information up to the mildly nonlinear regime without resorting to simulations.

In this chapter, we investigate early-universe neutrino interactions and their effects on the LSS within the EFT of LSS framework, and derive constraints on the interaction parameters from current and upcoming galaxy surveys in combination with CMB data. Rather than restricting ourselves to a specific particle physics model, we adopt the general temperature-dependent parameterization of \cite{Taule:2022jrz}, where the neutrino interaction rate follows a power law in the neutrino temperature,
\begin{equation}
    \Gamma_\nu \propto T_\nu^{n_{\rm int}},
\end{equation}
with $n_{\rm int}$ being a power-law index that encompasses a broad class of neutrino interactions. We consider $n_{\rm int} = 3,\,4,\,5$ in our analysis, where $n_{\rm int} = 5$ corresponds to the four-Fermi self-interaction and admits a concrete particle physics interpretation \cite{Kreisch:2019yzn,Kreisch:2022zxp,RoyChoudhury:2019hls,RoyChoudhury:2020dmd,Das:2020xke}. A key quantity in our analysis is the interaction redshift $z_{\rm int}$, defined as the redshift at which neutrinos transition from being interaction-dominated to free-streaming.\footnote{For interactions active at low redshifts, neutrinos may recouple to an unknown scalar field, as in eV-scale neutrinophilic models; such scenarios are not considered here.} Our primary objective is to constrain $z_{\rm int}$ and $\sum m_\nu$ jointly, alongside the standard $\Lambda$CDM parameters.

A central distinction of our work from previous analyses \cite{Taule:2022jrz} is the use of full-shape (FS) galaxy power spectrum data. Specifically, we employ the multipoles of the galaxy power spectrum from the Baryonic Oscillation Spectroscopic Survey (BOSS) Data Release 12 (DR12), incorporated via the full-shape likelihood of \cite{Philcox:2020vbm,Philcox:2020vvt,Philcox:2021kcw}. As we demonstrate, early-universe neutrino interactions affect the galaxy power spectrum multipoles in a manner that depends sensitively on $z_{\rm int}$, and the inclusion of FS data yields improved bounds on $z_{\rm int}$ over Planck+BAO-only analyses \cite{Kreisch:2019yzn,Kreisch:2022zxp,Taule:2022jrz} for all values of $n_{\rm int}$ considered. For the $n_{\rm int} = 5$ model, this further translates into improved constraints on the effective coupling $G_{\rm eff}$. We also present forecast results for the Euclid survey \cite{Euclid:2011} in combination with CMB-S4 and Planck, which demonstrate significant further improvements. The detailed results are presented in Sec.~\ref{sec:ch3_results_analysis} and \ref{sec:ch3_forecast}.

The chapter is organized as follows. In Sec.~\ref{sec:ch3_theoretical_framework}, we outline the theoretical framework for interacting neutrinos adopted in this work. In Sec.~\ref{sec:ch3_observational_signatures}, we demonstrate the EFT of LSS framework briefly and present the signature of neutrino interactions on the galaxy full shaper power spectrum. The datasets and methodology are described in Sec.~\ref{sec:ch3_data_methodology}. Results and their analysis are presented in Sec.~\ref{sec:ch3_results_analysis}, followed by forecast analysis in Sec.~\ref{sec:ch3_forecast}. We conclude with a summary and outlook in Sec.~\ref{sec:ch3_summary}.

% ----------------------------------------------------------------------------------------
% -----------------------------------------------------------------------------------------
%%%%%%%%%%%%%%%%%%%%%%%%%%%%%%%%%%%%%%%%%%%%%%%%%%%%%%%%%%%%%%%%%%%%%%%%%%%%%%%%%%%%%%%
\section{Theoretical Framework: Neutrino Interactions in the Early Universe}
\label{sec:ch3_theoretical_framework}
%%%%%%%%%%%%%%%%%%%%%%%%%%%%%%%%%%%%%%%%%%%%%%%%%%%%%%%%%%%%%%%%%%%%%%%%%%%%%%%%%%%%%%%
%%%%%%%%%%%%%%%%%%%%%%%%%%%%%%%%%%%%%%%%%%%%%%%%%%%%%%%%%%%%%%%%%%%%%%%%%%%%%%%%%%%%%%%
\subsection{The Modified Boltzmann Hierarchy}
\label{subsec:ch3_modified_boltzmann}
In the primordial universe, neutrinos, as relativistic entities, generate anisotropic stress within the perturbed Einstein metric. This anisotropy arises from the velocity perturbations in the fluid equations of free-streaming neutrinos and plays a pivotal role in shaping the CMB spectrum. Such anisotropic stress drives the metric perturbation that suppresses the CMB angular power spectra. Additionally, the rapid free-streaming of neutrinos at nearly the speed of light during this epoch introduces a phase shift in BAO. 

On the other hand, the presence of interactions among neutrinos can delay the onset of free-streaming by dampening the anisotropic stress, thereby altering the dynamics. This modification is formally introduced at the fundamental level of the phase space distribution function:
\begin{equation}
    f(\mathbf{x}, \mathbf{q}, \eta) = f_0(q)[1 + \Psi(\mathbf{x}, \mathbf{q}, \eta)],
\end{equation}
where $f_0$ is the background Fermi-Dirac distribution and $q$ is the comoving momentum. In Fourier space and the synchronous gauge, the evolution of the linear perturbation $\Psi(k, q, \mu, \eta)$ is governed by the collisional Boltzmann equation~\cite{Oldengott:2014qra,Noriega:2025ulc,Poudou:2025qcx,Montefalcone:2025unv,Venzor:2023aka,Perez-Castro:2026muj,Ovchynnikov:2024xyd,RoyChoudhury:2018gay}:
% This modification is formally introduced at the fundamental level of the phase space distribution function, $f(\mathbf{x}, \mathbf{q}, \eta) = f_0(q)[1 + \Psi(\mathbf{x}, \mathbf{q}, \eta)]$, where $f_0$ is the background Fermi-Dirac distribution. In Fourier space and the synchronous gauge, the evolution of the linear perturbation $\Psi(k, q, \mu, \eta)$ is governed by the collisional Boltzmann equation~\cite{Oldengott:2014qra,Noriega:2025ulc,Poudou:2025qcx,Montefalcone:2025unv,Venzor:2023aka,Perez-Castro:2026muj,Ovchynnikov:2024xyd,RoyChoudhury:2018gay}:
%
\begin{equation}
\label{eq:ch3_phase_space}
\frac{\partial \Psi}{\partial \eta} + i \frac{q k}{\epsilon} \mu \Psi + \frac{d \ln f_0}{d \ln q} \left[ \dot{\eta} - \frac{\dot{h} + 6 \dot{\eta}}{2} \mu^2 \right] = \mathcal{C}[\Psi],
\end{equation}
where $\mu = \hat{k} \cdot \hat{q}$ is the direction cosine, the dot denotes the derivative with respect to conformal time $\eta$, and $\mathcal{C}[\Psi]$ represents the collision integral encapsulating the beyond Standard Model interactions. Within the standard relaxation time approximation, these interactions drive the distribution toward isotropy; they strictly conserve particle number and momentum while suppressing higher-order angular multipoles.

To track the angular dependence of the perturbation, it is standard practice to decompose the angular dependence of $\Psi$ by expanding it in a basis of Legendre polynomials $\mathcal{L}_\ell(\mu)$:
\begin{equation}
\label{eq:ch3_legendre_expansion}
    \Psi(k, q, \mu, \eta) = \sum_{\ell=0}^{\infty} (-i)^\ell (2\ell + 1) \Psi_\ell(k, q, \eta) \mathcal{L}_\ell(\mu),
\end{equation}
where $\Psi_\ell(k, q, \eta)$ represent the multipole moments of the perturbed distribution hierarchy.
% By expanding the angular dependence of the perturbation into Legendre polynomials, $\Psi(k, q, \mu, \eta) = \sum_{l=0}^\infty (-i)^l (2l+1) \Psi_l(k, q, \eta) P_l(\mu)$, the phase space equation translates into a coupled infinite system.
The resulting modified Boltzmann hierarchy equations, explicitly accounting for the neutrino interaction rate $\Gamma_{\nu}$ at order $\ell \geq 2$, can be expressed as follows \cite{Ma:1995ey, Kreisch:2019yzn}:

\begin{subequations}
\label{eq:ch3_Boltzmannhierarchy}
\begin{align}
     \frac{d\Psi_0}{d\eta} &= -{qk\over \epsilon}\Psi_1+{1\over 6}\dot{h} {d\ln f_0\over d\ln q}\,, \label{eq:ch3_psi0} \\
     \frac{d\Psi_1}{d\eta}  &= {qk\over 3\epsilon} \left(\Psi_0- 2 \Psi_2 \right) \,, \label{eq:ch3_psi1} \\
     \frac{d\Psi_2}{d\eta}  &= {qk\over 5\epsilon} \left(2\Psi_1 - 3\Psi_3 \right) - \left( {1\over15}\dot{h} + {2\over5} \dot{\eta} \right)
    {d\ln f_0\over d\ln q} - a \,\Gamma_{\nu} \,\Psi_2\,,   \label{eq:ch3_psi2}\\
    \frac{d\Psi_\ell}{d\eta} &= {qk \over (2\ell+1)\epsilon} \left[ l\Psi_{\ell-1} - (\ell+1)\Psi_{\ell+1} \right]- a \,\Gamma_{\nu}\, \Psi_\ell   \,, \quad \ell \geq 3 \,. \label{eq:ch3_psil}
\end{align}
\end{subequations}

Here, $\Psi_\ell(k,q,\eta)$ denotes the $\ell^{\rm th}$  order perturbation to the distribution function in Fourier space. The comoving energy density of relativistic neutrinos is given by $\epsilon = \sqrt{q^2+a^2 m_\nu^2}$, where $q$ is the corresponding amplitude of the comoving momentum, and $h$ and $\eta$ represent the standard metric perturbations in the synchronous gauge. 

Additionally, $\Gamma_{\nu}$ signifies the macroscopic neutrino interaction rate in the early universe, with the parameterization of this interaction rate detailed in the subsequent section. Because the collision term $\mathcal{C}[\Psi]$ respects the conservation of mass and momentum, the evolution equations for the monopole ($\Psi_0$) and dipole ($\Psi_1$) remain unaffected by the interaction terms, while neutrino interactions actively damp the hierarchy starting from the quadrupole ($\ell = 2$).

We have implemented Eqs.~(\ref{eq:ch3_psi0}-\ref{eq:ch3_psil}) in the cosmological code \texttt{CLASS-PT}~\cite {Chudaykin:2020aoj}\footnote{\href{https://github.com/Michalychforever/CLASS-PT}{https://github.com/Michalychforever/CLASS-PT}} which is an extension to the Boltzmann solver code \texttt{CLASS}~\cite{lesgourgues2011cosmic,blas2011cosmic}\footnote{\href{https://github.com/lesgourg/class-public}{https://github.com/lesgourg/class-public}}.
The code outputs are based on the EFT of LSS~\cite{Baumann:2010tm,Carrasco:2012cv,Carrasco:2013mua,Senatore:2014via,Vlah:2015zda,Senatore:2017pbn,Ivanov:2018gjr,Senatore:2014eva,Senatore:2014vja,Cabass:2022avo} as detailed in Sec.~\ref{sec:ch3_observational_signatures}. Within \texttt{CLASS-PT}, the Boltzmann hierarchy equations have been computed in synchronous gauge following~\cite{Taule:2022jrz} as usually done in standard \texttt{CLASS} code~\cite{lesgourgues2011cosmic,blas2011cosmic}. For implementing the interaction scenario, we use the standard relaxation time approximation. We assume that the interaction rate $\Gamma_\nu$ only depends on the neutrino temperature and independent of the internal momenta and cosmological scales. Although the effects of including the momentum dependency of the interaction rate has been studied before in~\cite{Oldengott:2014qra,Chen:2022idm}, as long as neutrino mass is negligible and we consider $\Gamma_\nu$ to be the average rate at which the neutrino free-streaming is damped, this is a good approximation to proceed. The approximations used for the neutrino Boltzmann hierarchy is mentioned in the footnote \footnote{We have used the default fluid approximation for non-cold relics \textit{i.e.} \texttt{CLASS-FA} following~\cite{blas2011cosmic,lesgourgues2011cosmic}. Full Boltzmann hierarchy is employed until default value of $k\eta$. Also truncation of the full Boltzmann hierarchy has been done at $l_{\rm max}=17$. Additionally we consider three degenerate neutrinos and solve the hierarchy for one neutrino species.}.
%%%%%%%%%%%%%%%%%%%%%%%%%%%%%%%%%%%%%%%%%%%%%%%%%%%%%%%%%%%%%%%%%%%%%%%%%
\subsection{Parameterizing Non-Standard Interaction Rates}
\label{subsec:ch3_early_universe_int}
%%%%%%%%%%%%%%%%%%%%%%%%%%%%%%%%%%%%%%%%%%%%%%%%%%%%%%%%%%%%%%%%%%%%%%%%%
Neutrino interactions across the evolutionary timeline of our universe can be depicted through a generic, model-independent framework. The interaction rates within this paradigm can be articulated in terms of the Hubble parameter, with a dependency on both the interaction redshift and the neutrino temperature index. 

Neutrino interactions can be broadly categorized into those occurring in the early universe and those in the late universe. In the early universe, neutrinos are coupled through four-Fermi weak interactions up to a certain redshift, beyond which they decouple from the primordial plasma. Although even after weak interaction domination phase, they can remain coupled through self-interactions motivated from BSM physics. Conversely, in the late universe, interactions may arise from various mechanisms, including neutrino decay, self-interactions mediated by light particles, and neutrinophilic interactions. More details can be found in Sec.~\ref{sec:nu_interactions}.

In this model-independent framework, these interactions can be parameterized as \cite{Taule:2022jrz}:
\begin{align}\label{eq:ch3_Gamma_powerlaw}
\Gamma_{\nu}(z,z_{\rm int}) = H(z_{\rm int}) \left(\frac{1+z}{1+z_{\rm int}} \right)^{n_{\rm int}}.
\end{align}

Here, $z_{\rm int}$ represents the redshift at which the Hubble parameter equals the interaction rate, \textit{i.e.}, $\Gamma_{\nu}(z_{\rm int})= H(z_{\rm int})$. The interaction types are characterized by the power-law index $n_{\rm int}$, with $n_{\rm int} = [3,\,4,\,5]$ in the early universe and $n_{\rm int} = [-5,\,-3,\,-1,\,1]$ in the late universe. Apart from that, there are interactions which are transient in nature characterized by a free-streaming window $2000<z_{\rm int}<10^5$ (see \cite{Taule:2022jrz} for more details). A majority of such interactions are phenomenological in nature. For example, $n_{\rm int}=-5$ corresponds to the neutrino decay scenario \cite{Barenboim:2020vrr,Chen:2022idm} and $n_{\rm int}=1 $ corresponds to the case where neutrinos and anti-neutrinos annihilate to massless bosons \cite{Oldengott:2014qra, Forastieri:2019cuf}.

On the other hand, $n_{\rm int}=5$ case represents a well-known particle physics scenario that can be easily mapped to neutrino self-interactions mediated by a heavy scalar mediator. There are a plethora of studies in the literature on neutrino self-interactions, both in the context of CMB \cite{Kreisch:2019yzn, Park:2019ibn, Das:2020xke, Brinckmann:2020bcn} and LSS \cite{Camarena:2023cku, Camarena:2024zck, He:2023oke}. In particular, in our parameterization, $n_{\rm int}=5$ corresponds to the moderately interacting mode in the self-interaction models \cite{Kreisch:2019yzn, Park:2019ibn, Das:2020xke, Brinckmann:2020bcn,Camarena:2023cku, Camarena:2024zck, He:2023oke}. It can be identified whether the interactions are active at early epoch or late universe through the Hubble parameter. In the radiation domination epoch $H(z) \propto T^2$ and in the matter domination epoch $H(z) \propto T^{3/2}$, where $T$ is the background temperature. This suggests that interactions with $n_{\rm int} =4$ and 5 are dominant in the early universe. On the other hand, for $n_{\rm int}=3$, the term $\Gamma_\nu/H(z)$ is almost constant throughout the evolution history. As of now, the literature is insufficient to demonstrate if there is any obvious mapping to any specific particle physics model for $n_{\rm int} = 3$ and $4$ cases. However, they are interesting cases to explore in a model-independent framework, given their prospects in the early universe scenario.

In this chapter, we primarily focus on the early universe neutrino interactions, \textit{i.e.} $n_{\rm int} \in [3, \, 4, \, 5] $. As pointed out in \cite{Taule:2022jrz}, interactions at low temperature as well as those that are transient in nature do not affect the matter power spectra in mildly non-linear regime. As mentioned earlier, even in absence of particle physics mapping of $n_{\rm int} =3 , 4$, these kinds of interactions do have significant effects on matter power spectra in mildly non-linear regime and hence in galaxy power spectra. Before we compute the effects of these interactions in the galaxy power spectrum, let us briefly discuss the loop corrected galaxy power spectrum within the EFT of LSS framework in the following section.

% ------------------------------------------------------------------
%%%%%%%%%%%%%%%%%%%%%%%%%%%%%%%%%%%%%%%%%%%%%%%%%%%%%%%%%%%%%%%%%%%%%%%%%
\section{Observational Signatures in LSS}
\label{sec:ch3_observational_signatures}
%%%%%%%%%%%%%%%%%%%%%%%%%%%%%%%%%%%%%%%%%%%%%%%%%%%%%%%%%%%%%%%%%%%%%%%%%
%%%%%%%%%%%%%%%%%%%%%%%%%%%%%%%%%%%%%%%%%%%%%%%%%%%%%%%%%%%%%%%%%%%%%%%%%
\subsection{Loop-corrections in  Effective Field Theory of LSS }
\label{subsec:ch3_eft_lss}
%%%%%%%%%%%%%%%%%%%%%%%%%%%%%%%%%%%%%%%%%%%%%%%%%%%%%%%%%%%%%%%%%%%%%%%%%
While linear perturbation theory successfully captures the broadband shape of the matter power spectrum at large scales ($k \lesssim 0.1 \, h/\text{Mpc}$), ongoing and forthcoming galaxy surveys derive their strongest statistical power from the mildly non-linear regime ($0.1 \lesssim k \lesssim 0.25 \, h/\text{Mpc}$). In this regime, standard perturbation theory inevitably breaks down. To robustly extract cosmological parameters---including the neutrino interaction redshift $z_{\rm int}$---without relying strictly on computationally expensive N-body simulations, we employ the EFT of LSS~\cite{Baumann:2010tm, Carrasco:2012cv,Senatore:2014eva,Senatore:2014via,Lewandowski:2014rca,Braganca:2020nhv,Senatore:2014vja,Senatore:2017hyk,Senatore:2017pbn,Cabass:2022avo,Carrasco:2013mua,Carrasco:2012cv}. Specifically, we follow the Eulerian framework and parameterization implemented in the \texttt{CLASS-PT} code~\cite{Chudaykin:2020aoj}.
%
%%%%%%%%%%%%%%%%%%%%%%%%%%%%%%%%%%%%%%%%%%%%%%%%%%%%%%%%%%%%%%%%%%%%%%%%%
%%%%%%%%%%%%%%%%%%%%%%%%%%%%%%%%%%%%%%%%%%%%%%%%%%%%%%%%%%%%%%%%%%%%%%%%%
\subsubsection{Dark Matter Sector and UV Counterterms}
%%%%%%%%%%%%%%%%%%%%%%%%%%%%%%%%%%%%%%%%%%%%%%%%%%%%%%%%%%%%%%%%%%%%%%%%%
%%%%%%%%%%%%%%%%%%%%%%%%%%%%%%%%%%%%%%%%%%%%%%%%%%%%%%%%%%%%%%%%%%%%%%%%%
Within SPT, the matter density contrast $\delta(\mathbf{k}, \eta)$ is expanded perturbatively as $\delta = \delta^{(1)} + \delta^{(2)} + \delta^{(3)} + \dots$. The resulting 1-loop matter power spectrum consists of the linear tree-level term and two 1-loop mode-coupling integrals:
\begin{equation}
    P_{\rm 1-loop}^{\rm SPT}(k) = P_{\rm lin}(k) + P_{22}(k) + 2 P_{13}(k)\, ,
\end{equation}
where $P_{22} \propto \langle \delta^{(2)} \delta^{(2)} \rangle$ describes the growth of power on small scales due to mode coupling, and $P_{13} \propto \langle \delta^{(1)} \delta^{(3)} \rangle$ acts as a propagator correction. However, SPT inherently assumes that the perfect pressureless fluid approximation holds down to arbitrarily small scales ($k \to \infty$). Consequently, the $P_{13}$ integral is sensitive to unknown ultraviolet (UV) physics---such as baryonic feedback, virialized halo formation, and multi-streaming---leading to theoretical inaccuracies.

The EFT of LSS resolves this by systematically coarse-graining the short-distance dynamics, introducing an effective stress tensor into the Euler equation. This yields an EFT counterterm governed by an effective sound speed $c_s^2$, which absorbs the UV divergences:
\begin{equation}
    P_{mm}(k) = P_{\rm lin}(k) + P_{\rm 1-loop}^{\rm SPT}(k) - 2 c_s^2 k^2 P_{\rm lin}(k)
\end{equation}
%%%%%%%%%%%%%%%%%%%%%%%%%%%%%%%%%%%%%%%%%%%%%%%%%%%%%%%%%%%%%%%%%%%%%%%%%
%%%%%%%%%%%%%%%%%%%%%%%%%%%%%%%%%%%%%%%%%%%%%%%%%%%%%%%%%%%%%%%%%%%%%%%%%
\subsubsection{Galaxy Bias Expansion in Real Space}
%%%%%%%%%%%%%%%%%%%%%%%%%%%%%%%%%%%%%%%%%%%%%%%%%%%%%%%%%%%%%%%%%%%%%%%%%
%%%%%%%%%%%%%%%%%%%%%%%%%%%%%%%%%%%%%%%%%%%%%%%%%%%%%%%%%%%%%%%%%%%%%%%%%
To connect the underlying dark matter field to the observed discrete galaxy field, the galaxy density contrast $\delta_g$ is parameterized via a complete, symmetry-based Eulerian bias expansion \cite{McDonald:2009dh,Vlah:2016bcl,Desjacques:2010gz,Assassi:2014fva}. At the 1-loop level, following the \texttt{CLASS-PT} formalism \cite{Chudaykin:2020aoj}, the bias expansion up to third order in the density and tidal fields is given by:
\begin{equation}
    \delta_g(\mathbf{x}) = b_1 \delta(\mathbf{x}) + \frac{b_2}{2} \left[ \delta^2(\mathbf{x}) - \langle \delta^2 \rangle \right] + b_{\mathcal{G}_2} \mathcal{G}_2(\mathbf{x}) + b_{\Gamma_3} \Gamma_3(\mathbf{x}) + R_*^2 \nabla^2 \delta(\mathbf{x}) + \epsilon(\mathbf{x})
\end{equation}
where $b_1$ and $b_2$ are the linear and local quadratic biases. The non-local tidal operators are defined as $\mathcal{G}_2(\mathbf{x}) = (\partial_i \partial_j \Phi_v)^2 - (\nabla^2 \Phi_v)^2$ (the Galileon operator of the velocity potential $\Phi_v$) and $\Gamma_3(\mathbf{x}) = \mathcal{G}_2(\Phi_v) - \mathcal{G}_2(\Phi_v, \Phi)$. The term $R_*^2 \nabla^2 \delta$ is a higher-derivative bias counterterm accounting for the finite spatial extent of galaxy formation, and $\epsilon(\mathbf{x})$ denotes the stochastic noise.
%%%%%%%%%%%%%%%%%%%%%%%%%%%%%%%%%%%%%%%%%%%%%%%%%%%%%%%%%%%%%%%%%%%%%%%%%
%%%%%%%%%%%%%%%%%%%%%%%%%%%%%%%%%%%%%%%%%%%%%%%%%%%%%%%%%%%%%%%%%%%%%%%%%
\subsubsection{Redshift Space Distortions (RSD) and the Full 1-Loop Spectrum}
%%%%%%%%%%%%%%%%%%%%%%%%%%%%%%%%%%%%%%%%%%%%%%%%%%%%%%%%%%%%%%%%%%%%%%%%%
%%%%%%%%%%%%%%%%%%%%%%%%%%%%%%%%%%%%%%%%%%%%%%%%%%%%%%%%%%%%%%%%%%%%%%%%%
Observations are conducted in redshift space rather than real space, requiring a mapping modulated by the line-of-sight peculiar velocities: $\mathbf{s} = \mathbf{x} + (\hat{z} \cdot \mathbf{v}/ \mathcal{H}) \hat{z}$. In the EFT of LSS framework, the complete redshift-space galaxy power spectrum $P_g(k, \mu)$ (where $\mu = \hat{k} \cdot \hat{z}$) is systematically constructed as:
\begin{equation}
    P_g(k, \mu) = Z_1(\mathbf{k})^2 P_{\rm lin}(k) + P_{\rm 1-loop}(k, \mu) + P_{\rm ctr}(k, \mu) + P_{\rm stoch}(k, \mu)
\end{equation}
Here, $Z_1(\mathbf{k}) = b_1 + f \mu^2$ is the standard linear Kaiser kernel, where $f$ is the logarithmic growth rate. The term $P_{\rm 1-loop}(k, \mu)$ encompasses all non-linear density-velocity mode couplings and bias interactions computed via the higher-order redshift-space kernels $Z_2$ and $Z_3$ (see~\cite{Chudaykin:2020aoj} and Refs therein for more details).

The non-linear bulk flows (the ``Fingers-of-God" effect) and UV bias uncertainties are systematically absorbed by the redshift-space counterterms. In the specific implementation of \cite{Chudaykin:2020aoj}, these are parameterized as:
\begin{equation}
    P_{\rm ctr}(k, \mu) = - 2 k^2 P_{\rm lin}(k) \left( \tilde{c}_0 + \tilde{c}_2 \mu^2 + \tilde{c}_4 \mu^4 \right)
\end{equation}
where $\tilde{c}_0, \tilde{c}_2$, and $\tilde{c}_4$ are free coefficients mapped to the monopole, quadrupole, and hexadecapole moments of the galaxy spectrum. 

Additionally, the departure from standard Poisson shot noise and scale-dependent stochasticity is governed by:
\begin{equation}
    P_{\rm stoch}(k, \mu) = \frac{1}{\bar{n}} \left( 1 + a_0 k^2 + a_2 \mu^2 k^2 \right)
\end{equation}
where $1/\bar{n}$ is the constant white noise ($P_{\rm shot}$), and $a_0, a_2$ capture the $k$-dependent stochastic contributions arising from small-scale physics.
%%%%%%%%%%%%%%%%%%%%%%%%%%%%%%%%%%%%%%%%%%%%%%%%%%%%%%%%%%%%%%%%%%%%%%%%%
%%%%%%%%%%%%%%%%%%%%%%%%%%%%%%%%%%%%%%%%%%%%%%%%%%%%%%%%%%%%%%%%%%%%%%%%%
\subsubsection{Infrared (IR) Resummation}
%%%%%%%%%%%%%%%%%%%%%%%%%%%%%%%%%%%%%%%%%%%%%%%%%%%%%%%%%%%%%%%%%%%%%%%%%
%%%%%%%%%%%%%%%%%%%%%%%%%%%%%%%%%%%%%%%%%%%%%%%%%%%%%%%%%%%%%%%%%%%%%%%%%
While UV effects are absorbed by counterterms, the large-scale bulk flows cause a significant damping of the BAO feature. Because these displacements are large ($\sim 10 \, \text{Mpc}$), their effect cannot be captured by a strict perturbative expansion in small $k$. Instead, the EFT of LSS employs IR resummation to resum the long-wavelength velocity modes \cite{Baumann:2010tm,Carrasco:2012cv,Carrasco:2013mua,Senatore:2014vja, Senatore:2014eva,Vlah:2015zda,Senatore:2017pbn,Ivanov:2018gjr}.

The linear power spectrum is split into a broadband (no-wiggle) part and a BAO (wiggle) part: $P_{\rm lin}(k) = P_{\rm nw}(k) + P_{\rm w}(k)$. The leading-order resummed spectrum applies a Gaussian damping to the oscillatory component:
\begin{equation}
    P_{\rm LO}(k, \mu) = P_{\rm nw}(k) + e^{-k^2 \Sigma_{\rm tot}^2(k, \mu)} P_{\rm w}(k)
\end{equation}
where $\Sigma_{\rm tot}^2(k, \mu) = [1 + f\mu^2(2+f)]\Sigma^2 + f^2\mu^2(\mu^2-1)\delta\Sigma^2$ captures both the isotropic damping and the line-of-sight enhancement due to redshift space distortions. To avoid double counting when evaluating the 1-loop corrections, the theoretical template subtracts the perturbative expansion of the damping factor, such that the full resummed 1-loop spectrum takes the form:
\begin{equation}
    P_g^{\rm resum}(k, \mu) = P_{\rm nw}^{\rm \text{1-loop}}(k, \mu) + e^{-k^2 \Sigma_{\rm tot}^2} P_{\rm w}^{\rm \text{1-loop}}(k, \mu) \left[ 1 + k^2 \Sigma_{\rm tot}^2(k, \mu) \right] + P_{\rm ctr}(k, \mu) + P_{\rm stoch}(k, \mu)
\end{equation}

By projecting $P_g^{\rm resum}(k, \mu)$ onto Legendre polynomials, we obtain the theoretical multipoles $P_\ell(k)$. Using the EDS (Einstein-de Sitter) approximation for the convolution kernels---which remains highly accurate even in the presence of neutrino interactions, as massive neutrinos primarily free-stream during the matter-dominated epoch \cite{Camarena:2023cku,He:2023oke}---this precise theoretical framework allows for a rigorous comparison against the BOSS DR12 full-shape likelihood up to $k_{\rm max} \approx 0.2 \, h/\text{Mpc}$.
%
%%%%%%%%%%%%%%%%%%%%%%%%%%%%%%%%%%%%%%%%%%%%%%%%%%%%%%%%%%%%%%%%%%%%%%%%%
\subsection{Imprints on Gravitational Potentials and Linear Spectra}
\label{subsec:ch3_potentials}
%%%%%%%%%%%%%%%%%%%%%%%%%%%%%%%%%%%%%%%%%%%%%%%%%%%%%%%%%%%%%%%%%%%%%%%%%
The linear matter power spectrum, $P_{\rm lin}(k)$, serves as the fundamental input for the EFT of LSS pipeline described in Section \ref{subsec:ch3_eft_lss}. To understand the non-linear signatures observed in galaxy surveys, we must first examine how neutrino interactions modify this linear input by altering the background gravitational potentials.

Within the standard cosmological framework, neutrino anisotropic stress is the primary source of the difference between the Newtonian gravitational potentials, $\phi$ and $\psi$. This relationship is governed by the perturbed Einstein equations, yielding:
\begin{equation}
k^2 (\phi - \psi) = 16 \pi G a^2 \rho_{\rm tot} R_\nu \sigma_\nu,
\end{equation}
where $\rho_{\rm tot}$ represents the total radiation energy density, and $R_\nu \approx 0.41$ is the fractional energy density of free-streaming neutrinos in the standard $\Lambda$CDM model \cite{Lesgourgues:2013sjj,Bashinsky:2003tk,Dolgov:2002wy}. The anisotropic stress term, $\sigma_\nu$, is directly proportional to the neutrino quadrupole moment $\Psi_2$.

When BSM neutrino interactions are present, the collision term $-a\Gamma_\nu \Psi_2$ in the modified Boltzmann hierarchy (Eq. \ref{eq:ch3_psi2}) suppresses the quadrupole moment. This forces the anisotropic stress toward zero ($\sigma_\nu \to 0$), which in turn drives the gravitational potentials to become equal ($\phi - \psi \approx 0$). This modification fundamentally alters the growth of dark matter fluctuations.
The delay in the onset of neutrino free-streaming, induced by non-standard self-interactions, imprints distinctive, scale-dependent signatures on both the CMB anisotropies and the matter power spectrum~\cite{Cyr-Racine:2013jua, Kreisch:2019yzn}. The underlying physical mechanism is best elucidated by classifying Fourier modes according to their horizon-entry epoch relative to the era of neutrino self-decoupling, defined by the condition $\Gamma_{\nu} \sim H$. Three qualitatively distinct regimes emerge, parameterized by the effective coupling strength in the model with $n_{\rm int}=5$:

\begin{itemize}
    \item \textbf{$k_{h}^{\mathrm{tc}}$}: Modes that cross the Hubble horizon while neutrinos remain tightly coupled (prior to self-decoupling).
    \item \textbf{$k_{h}^{\mathrm{fs}}$}: Modes entering the horizon near the onset of free-streaming (coincident with self-decoupling).
    \item \textbf{$k_{h}$}: Large-scale modes crossing the horizon well after the self-decoupling epoch has concluded.
\end{itemize}
\vspace{0.2em}
\noindent \textbf{Tightly coupled modes ($k_{h}^{\mathrm{tc}}$):} These modes enter the horizon during the strongly interacting phase. Consequently, the collision term effectively suppresses all higher-order multipoles ($\ell \geq 2$), forcing the gravitational potentials to satisfy $\psi \approx \phi$. The absence of neutrino anisotropic stress enhances the initial amplitude of the metric potential $\psi$ at horizon crossing. However, this missing anisotropic stress also amplifies the oscillatory envelope of $\psi$, driving a slower decay of the gravitational potential. This ultimately results in a net suppression of dark matter perturbation growth on these scales relative to the standard $\Lambda$CDM paradigm (a beautiful demonstration is provided in~\cite{Cyr-Racine:2013jua,Camarena:2023cku}).

\vspace{0.2em}
\noindent \textbf{Free-streaming onset modes ($k_{h}^{\mathrm{fs}}$):} Modes entering the horizon proximate to the self-decoupling epoch experience the initially enhanced $\psi$, but subsequently undergo the more rapid potential decay characteristic of free-streaming neutrinos once $\Gamma_{\nu} \lesssim H$. The dynamical interplay between these competing effects generates a net enhancement in dark matter clustering, manifesting as a localized excess in the matter power spectrum near $k_{h}^{\mathrm{fs}}$. Depending on the magnitude of the interaction strength, this amplification can reach 10--15\%~\cite{Kreisch:2019yzn, Camarena:2023cku}.

\vspace{0.2em}
\noindent \textbf{Post-decoupling modes ($k_{h}$):} Large-scale modes that cross the horizon well after the conclusion of the self-interactions are effectively oblivious to the modified neutrino dynamics, recovering standard $\Lambda$CDM predictions.

% Modes that enter the horizon well after the decoupling of neutrino interactions ($k \ll k_{\rm FS}$) remain unaffected and evolve according to the standard $\Lambda$CDM paradigm. Conversely, smaller-scale modes ($k \sim 10 \, h/{\rm Mpc}$) that enter the horizon while neutrinos are tightly coupled experience an initial amplitude enhancement due to the amplified gravitational potential. However, the absence of anisotropic stress also amplifies the magnitude of acoustic oscillations in the potential. Consequently, $\psi$ decays more slowly for these modes than in standard $\Lambda$CDM, ultimately over-damping dark matter fluctuations and suppressing the linear power spectrum at highly non-linear scales.

Therefore, the most phenomenologically interesting modes for galaxy surveys are those in the mildly non-linear regime ($k \sim 0.2 \, h/{\rm Mpc}$), which enter the horizon exactly as neutrinos transition to free-streaming. For these modes, the gravitational potential experiences the initial enhancement but rapidly decays to the $\Lambda$CDM baseline, resulting in a net enhancement of the matter power spectrum. This interplay produces a characteristic, scale-dependent ``bump" in the linear matter power spectrum.

\begin{figure}[ht!]
\centering
\subfloat{\includegraphics[width=0.48\textwidth]{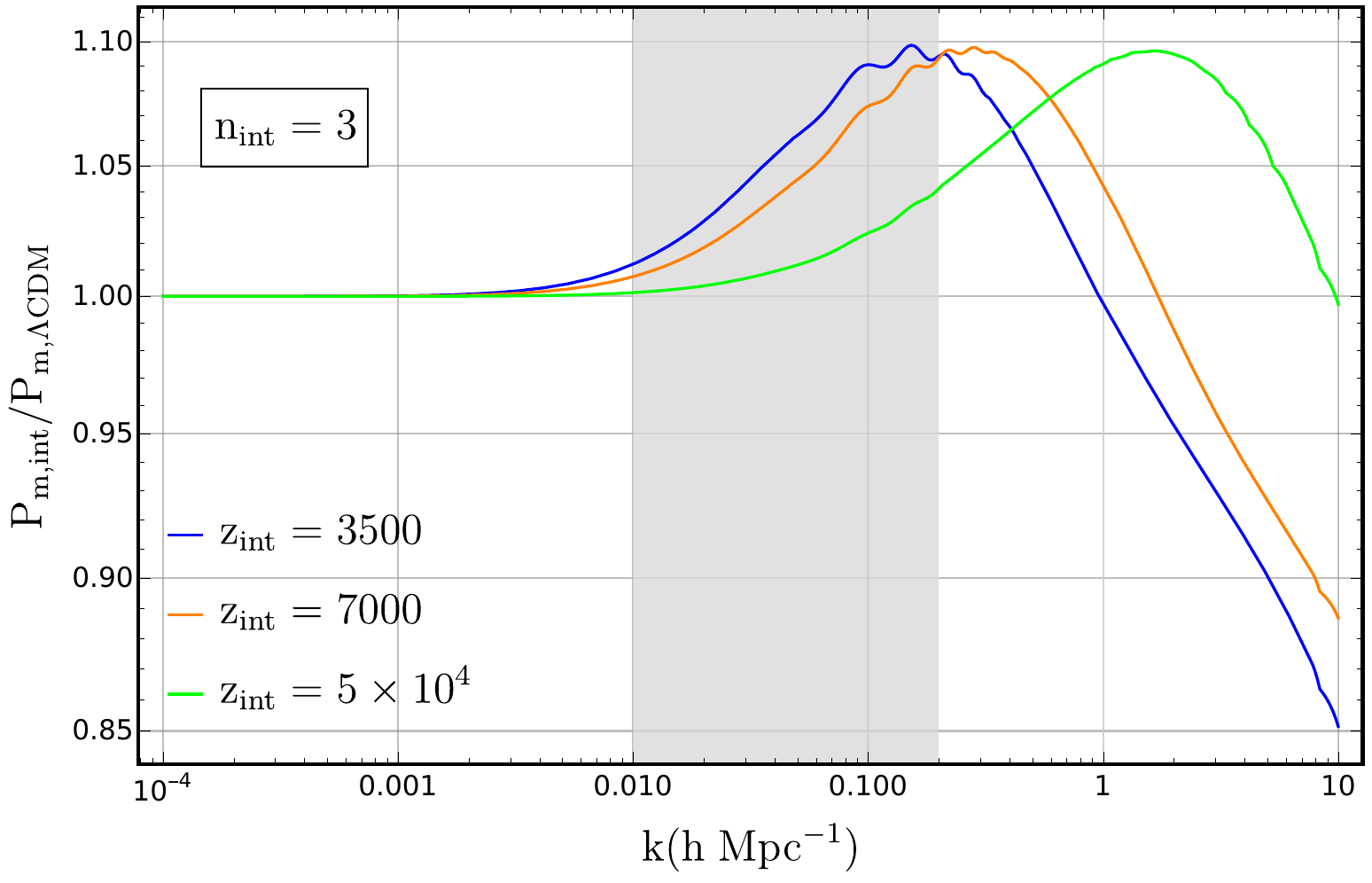} }
\subfloat{\includegraphics[width=0.48\textwidth]{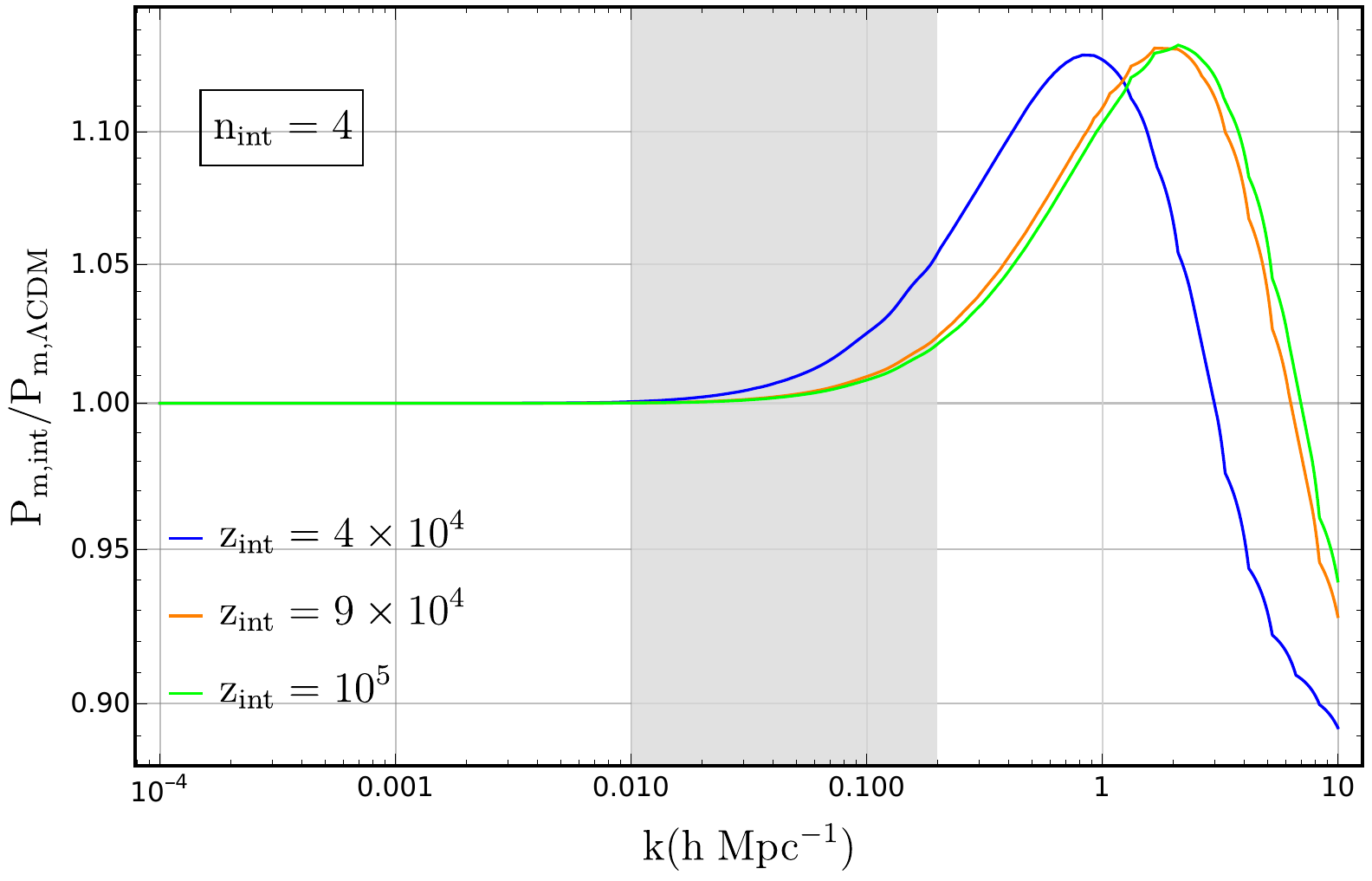} }
\qquad
\subfloat{\includegraphics[width= 0.5\textwidth]{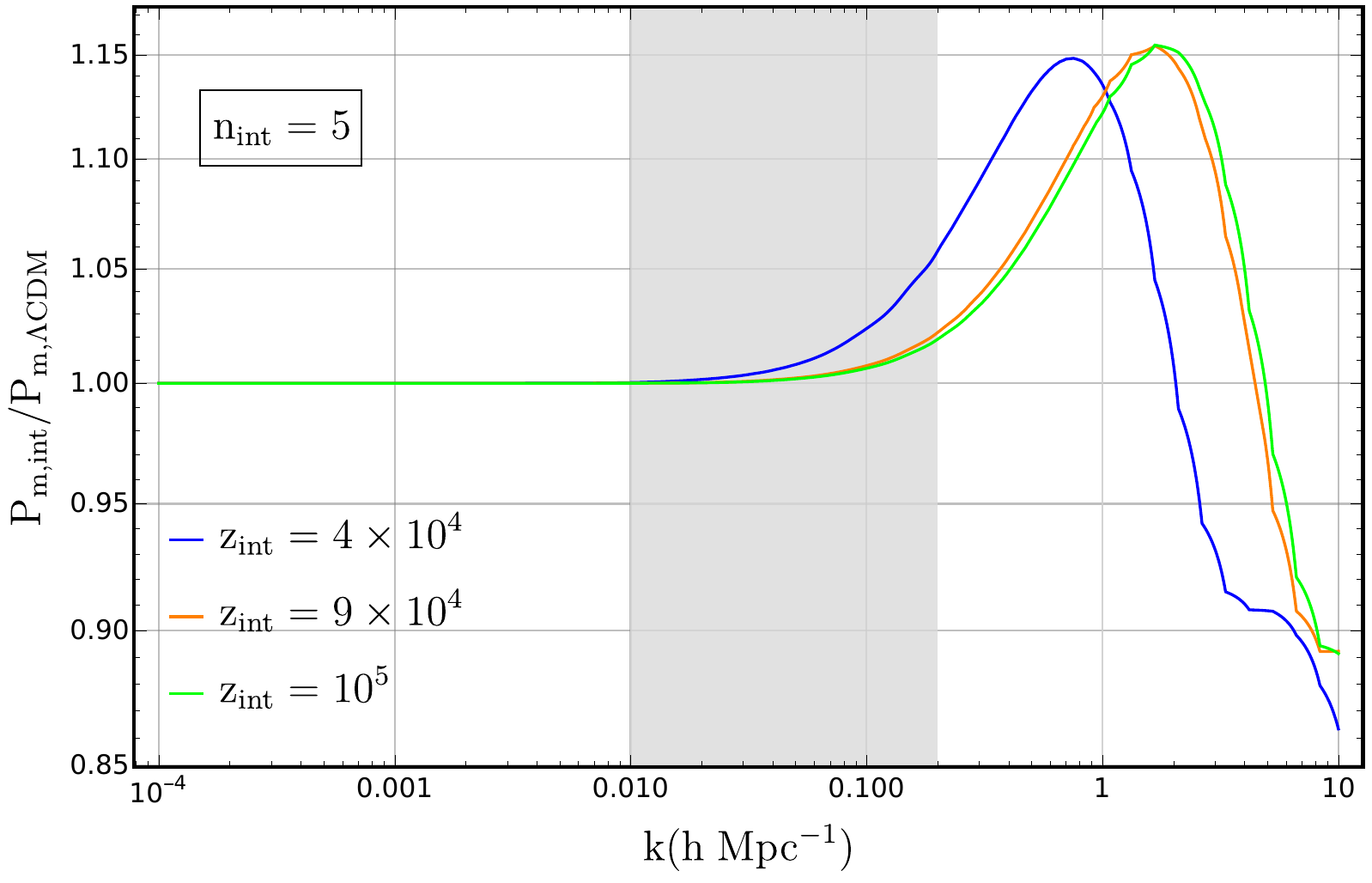} }
\caption[Ratio of the linear matter power spectrum for interacting neutrino models relative to $\Lambda$CDM]{\it Ratio of the linear matter power spectrum, $P_{\rm lin}(k)$, for interacting neutrino models relative to the standard $\Lambda$CDM + $\sum m_\nu$ baseline. The panels correspond to interaction temperature dependencies of $n_{\rm int} = 3, 4$, and $5$. The curves demonstrate the characteristic scale-dependent enhancement (``bump'') resulting from the suppression of neutrino anisotropic stress and the delayed onset of free-streaming. As the interaction redshift $z_{\rm int}$ increases, the peak of this enhancement shifts toward smaller scales (higher $k$), reaching amplitudes up to $\sim 15\%$ for modes probed by galaxy surveys.}
\label{fig:ch3_suppresion}
\end{figure}

As illustrated in Fig.~\ref{fig:ch3_suppresion}, the interaction redshift $z_{\rm int}$ dictates the physical scale of this enhancement. The bump-like feature shifts toward smaller scales (higher $k$) as $z_{\rm int}$ increases, reflecting an earlier transition to free-streaming. For interactions where $\Gamma_\nu \propto T_\nu^4$ and $T_\nu^5$, the enhancement in the matter power spectrum is particularly pronounced, reaching up to $14-15\%$ for interaction redshifts in the $10^4 - 10^5$ range at scales critical to BOSS and Euclid. This scale-dependent linear enhancement is precisely the signature that feeds into the $P_{\rm lin}(k)$ term of the EFT of LSS 1-loop expansion.
%%%%%%%%%%%%%%%%%%%%%%%%%%%%%%%%%%%%%%%%%%%%%%%%%%%%%%%%%%%%%%%%%%%%%%%%%
\subsection{Impact on Galaxy Multipoles}
\label{subsec:ch3_galaxy_multipoles}
%%%%%%%%%%%%%%%%%%%%%%%%%%%%%%%%%%%%%%%%%%%%%%%%%%%%%%%%%%%%%%%%%%%%%%%%%
Having mapped the linear imprints and established the 1-loop EFT of LSS expansion, we are now in a position to connect the theoretical framework with the observables. The redshift-space galaxy power spectrum $P_g^{\rm resum}(k, \mu)$ computed via \texttt{CLASS-PT} is projected onto Legendre polynomials $\mathcal{L}_\ell(\mu)$ to yield the multipole moments:
\begin{equation}
P_\ell(k) = \frac{2\ell+1}{2} \int_{-1}^1 d\mu \, P_g^{\rm resum}(k, \mu) \mathcal{L}_\ell(\mu).
\end{equation}
For our analysis, we focus on the monopole ($\ell=0$), quadrupole ($\ell=2$), and hexadecapole ($\ell=4$).

\begin{figure}[ht!]
\centering
\subfloat[]{\includegraphics[width=0.48\textwidth]{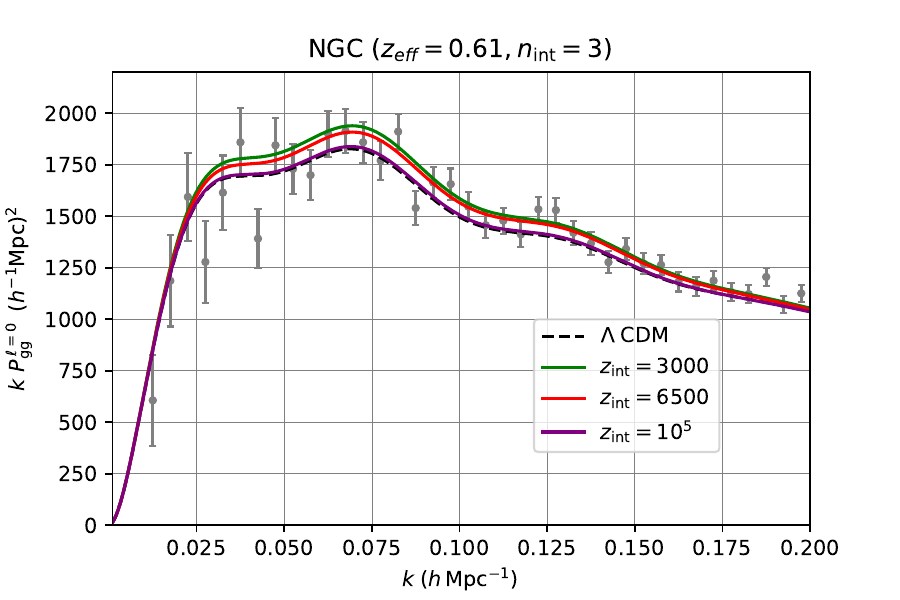} }
\subfloat[]{\includegraphics[width=0.48\textwidth]{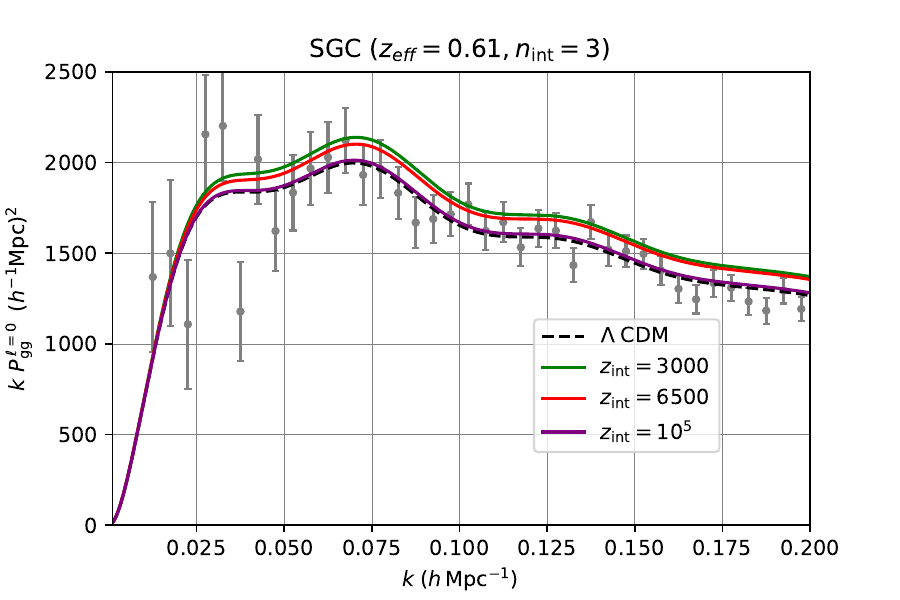} }
\qquad
\subfloat[]{\includegraphics[width= 0.48\textwidth]{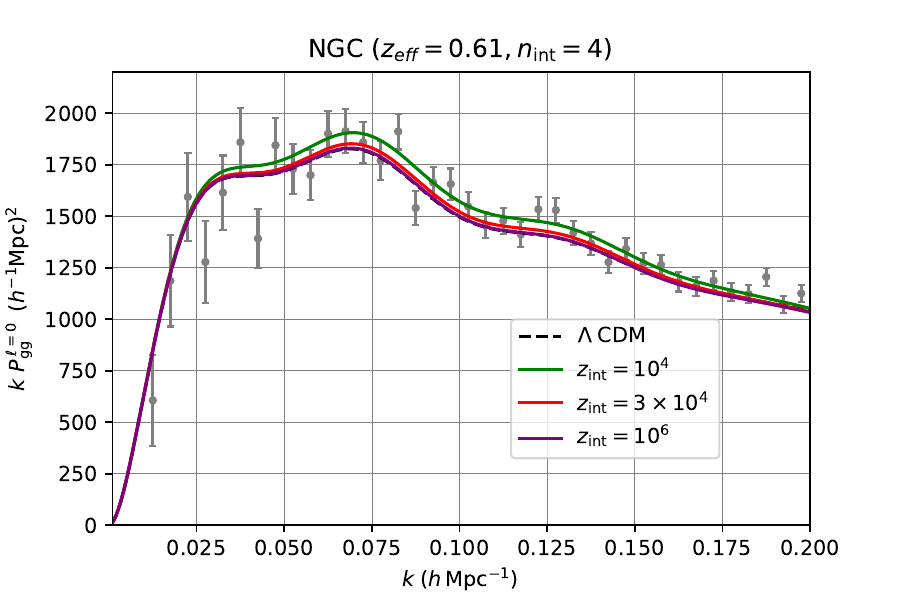} }
\subfloat[]{\includegraphics[width=0.48\textwidth]{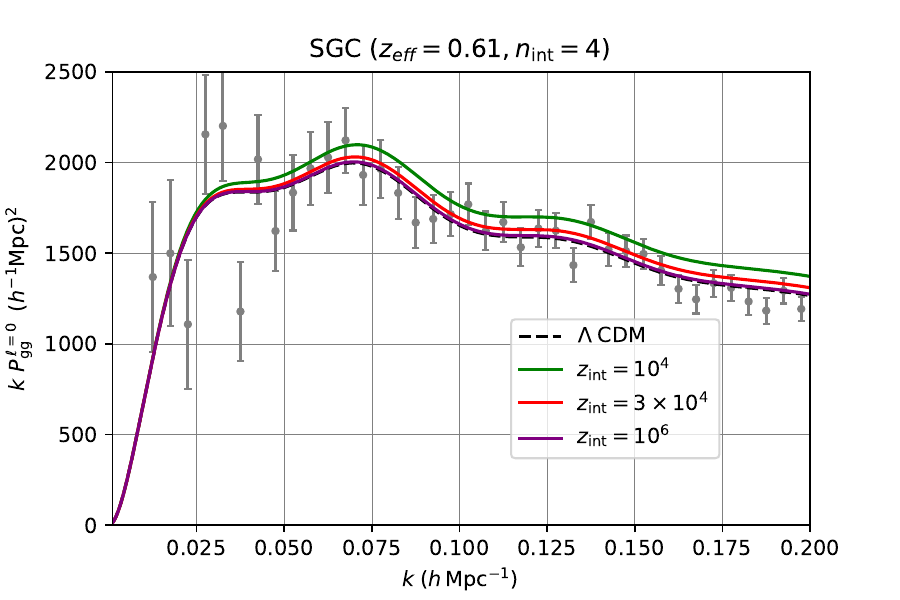} }
\qquad
\subfloat[]{\includegraphics[width= 0.48\textwidth]{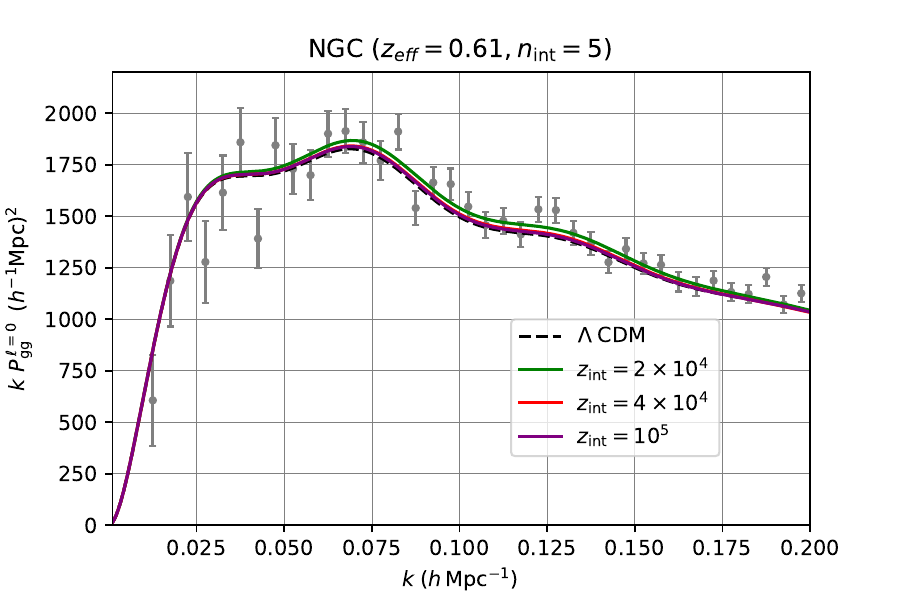} }
\subfloat[]{\includegraphics[width=0.48\textwidth]{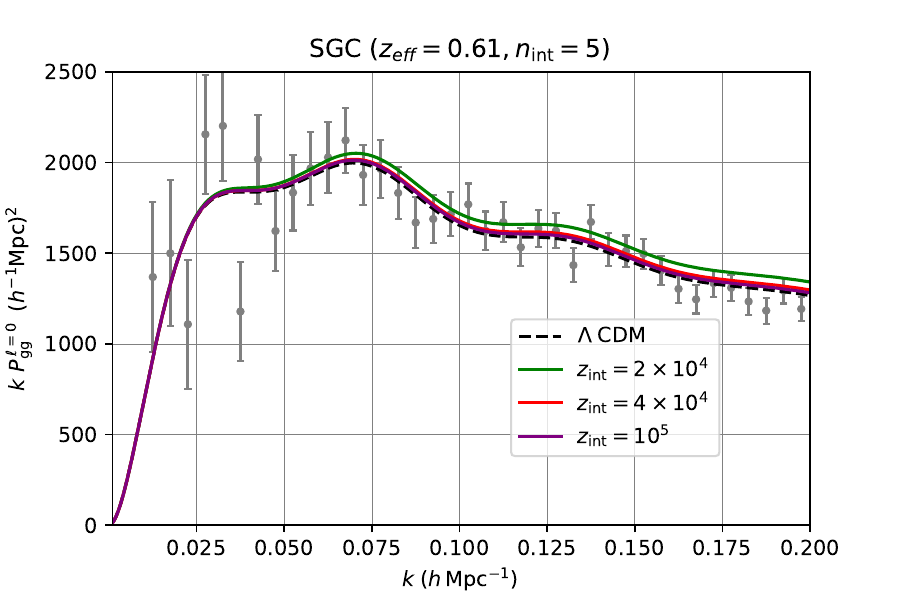} }
\caption[Galaxy monopole power spectra for interacting neutrino models compared to BOSS DR12 data]{\it The plots depict the galaxy monopole spectra for $\Lambda$CDM and interacting neutrino models. Here dotted black curve represents $\Lambda$CDM best fit model and the others correspond to the effects of different interaction redshift. The \textbf{left panel} shows the effect of varying $z_{\rm int}$ on \textbf{NGC CMASS} galaxy samples with effective redshift $z_{\rm eff}=0.61$ for different $n_{\rm int}$ cases. In the \textbf{right panel} the same effects are shown for \textbf{SGC CMASS} galaxy samples for varying $n_{\rm int}$. The error bar shown here are generated with publicly available \textbf{BOSS DR12} full shape spectra likelihood following \cite{Philcox:2021kcw}.}
\label{fig:ch3_galaxy_multipoles}
\end{figure}

Figure \ref{fig:ch3_galaxy_multipoles} isolates the effect of the interaction redshift $z_{\rm int}$ on the galaxy monopoles. The data points and associated covariance matrices are derived from the BOSS DR12 full-shape likelihood~\cite{Philcox:2021kcw}\footnote{\href{https://github.com/oliverphilcox/full_shape_likelihoods}{https://github.com/oliverphilcox/full-shape-likelihoods}}, split into the North Galactic Cap (NGC) and South Galactic Cap (SGC) at an effective redshift of $z_{\rm eff}=0.61$. The black dotted line represents the best-fit $\Lambda$CDM cosmology.

The varying interaction models ($n_{\rm int}=3, 4, 5$) affect the amplitude and phase of the BAO wiggles, as well as the broadband shape of the monopole. Notably, because the EFT of LSS systematically marginalizes over the nuisance parameters (the counterterms $\tilde{c}_l$, biases $b_i$, and stochastic terms $a_i$) at the likelihood level, the purely cosmological signature of $z_{\rm int}$ is robustly isolated from astrophysical uncertainties. The earlier the decoupling (higher $z_{\rm int}$), the closer the multipoles mimic the $\Lambda$CDM baseline, while lower $z_{\rm int}$ values induce significant deviations in the $0.1 \lesssim k \lesssim 0.2 \, h/{\rm Mpc}$ range, allowing the full-shape data to powerfully constrain the onset of neutrino free-streaming.

% ------------------------------------------------------------------
%%%%%%%%%%%%%%%%%%%%%%%%%%%%%%%%%%%%%%%%%%%%%%%%%%%%%%%%%%%%%%%%%%%%%%%%%
\section{Data and Methodology}
\label{sec:ch3_data_methodology}
%%%%%%%%%%%%%%%%%%%%%%%%%%%%%%%%%%%%%%%%%%%%%%%%%%%%%%%%%%%%%%%%%%%%%%%%%
%%%%%%%%%%%%%%%%%%%%%%%%%%%%%%%%%%%%%%%%%%%%%%%%%%%%%%%%%%%%%%%%%%%%%%%%%
\subsection{Likelihoods and Datasets}
\label{subsec:ch3_datasets}
%%%%%%%%%%%%%%%%%%%%%%%%%%%%%%%%%%%%%%%%%%%%%%%%%%%%%%%%%%%%%%%%%%%%%%%%%
As previously mentioned, we utilize a modified version of \texttt{CLASS-PT}~\cite{Chudaykin:2020aoj} to perform the Bayesian analysis of the model in constraining the model parameters $z_{\rm int}$ and $\sum m_\nu$, as well as the standard cosmological parameters, using the latest version of the Markov Chain Monte Carlo (MCMC) sampler, \texttt{MontePython}\footnote{\href{https://github.com/brinckmann/montepython_public}{https://github.com/brinckmann/montepython-public}} \cite{audren2013conservative,Brinckmann:2018cvx}. For our analysis, we consider the combinations of the following currently available datasets:

\begin{enumerate}[]
    \item \textit{CMB:} low-$\ell$ and high-$\ell$ CMB temperature power spectrum and low-$\ell$ and high-$\ell$ CMB E mode polarization and their temperature cross correlation from Planck~\cite{Planck:2018vyg}.
    
    \item \textit{BAO:} On top of Baryonic Oscillation Spectroscopic Survey (BOSS) DR12 BAO, we used BAO data from Lyman-$\alpha$ (Ly$\alpha$) absorption and quasars at an effective redshift, $z_{\rm eff} = 2.33 $ from DR16 extended BOSS (eBOSS) survey~\cite{eBOSS:2019dcv,eBOSS:2020tmo}, which we denote as \underline{BAO} throughout our analysis in this chapter.
    
    \item \textit{Galaxy Full Shape Spectra:} We utilize the dataset from the 12th data release of BOSS DR12 \cite{eisenstein2011sdss, dawson2012baryon, BOSS:2016wmc} and its corresponding window-free galaxy power spectrum \cite{Philcox:2020vbm, Philcox:2021kcw} to investigate potential new interactions in the neutrino sector. Since eBOSS DR16 datasets have yet not been combined into a full shape likelihood, we have considered the latest full shape power spectra, {\it i.e}., DR12 for our analysis.  The BOSS DR12 galaxies are divided into four subsets, corresponding to two redshift slices $0.2 < z < 0.5$ from the LOWZ sample (effective redshift, $z_{\rm eff} = 0.38$) and $0.5 < z < 0.75$ from the CMASS sample ($z_{\rm eff} = 0.61$) and two sky cuts in the North and South Galactic Caps (NGC and SGC). The galaxy power spectrum data is provided for each subset. We denote the combined dataset as \underline{Full Shape (FS)} throughout the analysis of this chapter.
    
    To explore a possible delay in the onset of neutrino free-streaming, we analyze the multipoles of the galaxy power spectrum $P_\ell(k, z)$ ($\ell = 0, 2, 4$)~\cite{Philcox:2021kcw} along with the $Q_0(k, z)$ estimator~\cite{Ivanov:2021fbu}, which is closely related to the real-space power spectrum and derived using a linear combination of the first few power spectrum multipoles. For the reason mentioned earlier, our primary analysis conservatively uses the multipoles within the wavenumber range $k_{\rm min} = 0.01$ $h/{\rm Mpc}$ to $k_{\rm max} = 0.2$ $h/{\rm Mpc}$ for redshift-space. Since real-space perturbation theory is applicable to smaller scales, we also consider measurements of the $Q_0$ estimator in the range $k_{\rm min} = 0.2$ $h/{\rm Mpc}$ to $k_{\rm max} = 0.4$ $h/{\rm Mpc}$. In both cases, we use a bin width of $\Delta k = 0.005$ $h/{\rm Mpc}$. Additionally, we utilize the reconstructed power spectrum to provide constraints on the Alcock-Paczynski (AP) parameters~\cite{Philcox:2020vvt}.

    Our analysis employs the BOSS likelihood~\cite{Philcox:2021kcw}, which analytically marginalizes over the nuisance parameters that enter linearly into the power spectrum, such as the counterterms (monopole $c_0$, quadrupole $c_2$, hexadecapole $c_4$, and fingers-of-God $\tilde{c}$), the third order galaxy bias $b_{\Gamma_3}$, and the stochastic contributions ($P_{\rm shot}$, $a_0$, and $a_1$). The covariance matrix used for this likelihood is computed using MultiDark-Patchy 2048 simulations~\cite{Kitaura:2015uqa, Rodriguez-Torres:2015vqa}.
\end{enumerate}
%%%%%%%%%%%%%%%%%%%%%%%%%%%%%%%%%%%%%%%%%%%%%%%%%%%%%%%%%%%%%%%%%%%%%%%%%
\subsection{Bayesian Framework and Parameter Space}
\label{subsec:ch3_bayesian}
%%%%%%%%%%%%%%%%%%%%%%%%%%%%%%%%%%%%%%%%%%%%%%%%%%%%%%%%%%%%%%%%%%%%%%%%%
With these datasets, we run MCMC code \texttt{MontePython} with the following free parameters: the 6 standard cosmological parameters for $\Lambda$CDM, namely: CDM density $\omega_{\rm cdm}$, baryon density $\omega_{\rm b}$, angular scale of the sound horizon at recombination $\theta_{s}$, the amplitude $A_s$, spectral index of the primordial spectra $n_{s}$ and finally, the optical depth to reionization $\tau_{ reio}$. Additionally, our model parameters include the interaction redshift $z_{\rm int}$ and the sum of neutrino mass $\sum m_\nu$\footnote{We have fixed the value of $N_{\rm eff}$ to 3.044 \cite{Bennett:2020zkv,Drewes:2024wbw}} in our analysis.
In Table~\ref{tab:ch3_prior}, prior ranges of the cosmological and model parameters, used for the present analysis are listed.  

\begin{table}[!ht]
    \centering
    \begin{tabular}{|c|c|}
    \hline 
    \hline
        Parameter & Prior \\
        \hline
        $100~\omega{}_{\rm b }$ & Flat, unbounded\\ 
        $\omega{}_{\rm cdm }$ & Flat, unbounded\\ 
        $100~\theta{}_{\rm s }$ & Flat, unbounded\\ 
        ${\rm ln}(10^{10}A_{\rm s })$ & Flat, unbounded\\ 
        $n_{s }$ & Flat, unbounded\\ 
        $\tau{}_{\rm reio }$ & Flat, $\tau_{\rm reio } \geq 0.004$ \\ 
        $\log_{10}z_{\rm int}$ & \,Flat,\,\,$[3,6]$\\ 
        $\sum m_\nu[{\rm eV}]$ &\,Flat,\,\,$[0.001,1.0]$\\ 
        \hline
        \hline
    \end{tabular}
    \caption{\it MCMC parameters and priors} 
    \label{tab:ch3_prior}
\end{table}

% ------------------------------------------------------------------
%%%%%%%%%%%%%%%%%%%%%%%%%%%%%%%%%%%%%%%%%%%%%%%%%%%%%%%%%%%%%%%%%%%%%%%%%
\section{Constraints from Present Cosmological Data}
\label{sec:ch3_results_analysis}
%%%%%%%%%%%%%%%%%%%%%%%%%%%%%%%%%%%%%%%%%%%%%%%%%%%%%%%%%%%%%%%%%%%%%%%%%
%%%%%%%%%%%%%%%%%%%%%%%%%%%%%%%%%%%%%%%%%%%%%%%%%%%%%%%%%%%%%%%%%%%%%%%%%
\subsection{Full-Shape Data and Cosmological Parameter Degeneracies}
\label{subsec:ch3_fs_degeneracies}
%%%%%%%%%%%%%%%%%%%%%%%%%%%%%%%%%%%%%%%%%%%%%%%%%%%%%%%%%%%%%%%%%%%%%%%%%
In this section, we present the results obtained from the above methodology using combinations of various datasets. First, let us present the constraints on the $(6+2)$ parameters using Planck TT, TE, EE + BAO datasets as well as Planck TT, TE, EE + BAO + FS datasets. In our analysis, we focus exclusively on interactions within the neutrino sector, ensuring that the equivalence principle remains valid in the dark matter sector. The FS measurements incorporate both the non-wiggle part of the power spectra $P(k)$ and the geometrical information from the wiggle part of $P(k)$ (\textit{i.e.} BAO). Including the shape information from $P(k)$, along with the geometrical feature in the BAO data, results in tighter constraints on the cosmological as well as model parameters. 

\begin{figure}[hbt!]
    \centering
    \subfloat[]{\includegraphics[width=0.48\textwidth]{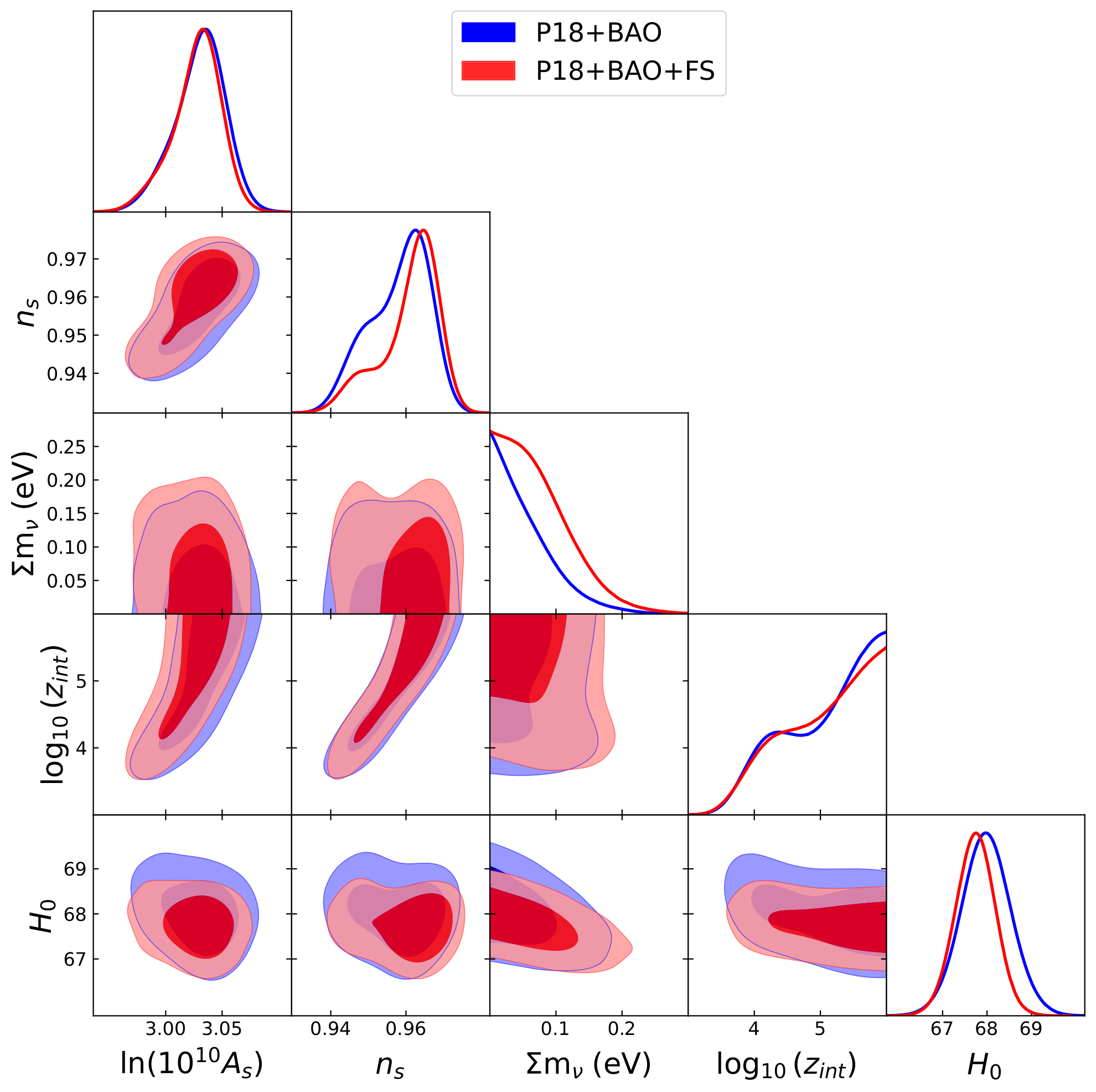} }
    \subfloat[]{\includegraphics[width=0.48\textwidth]{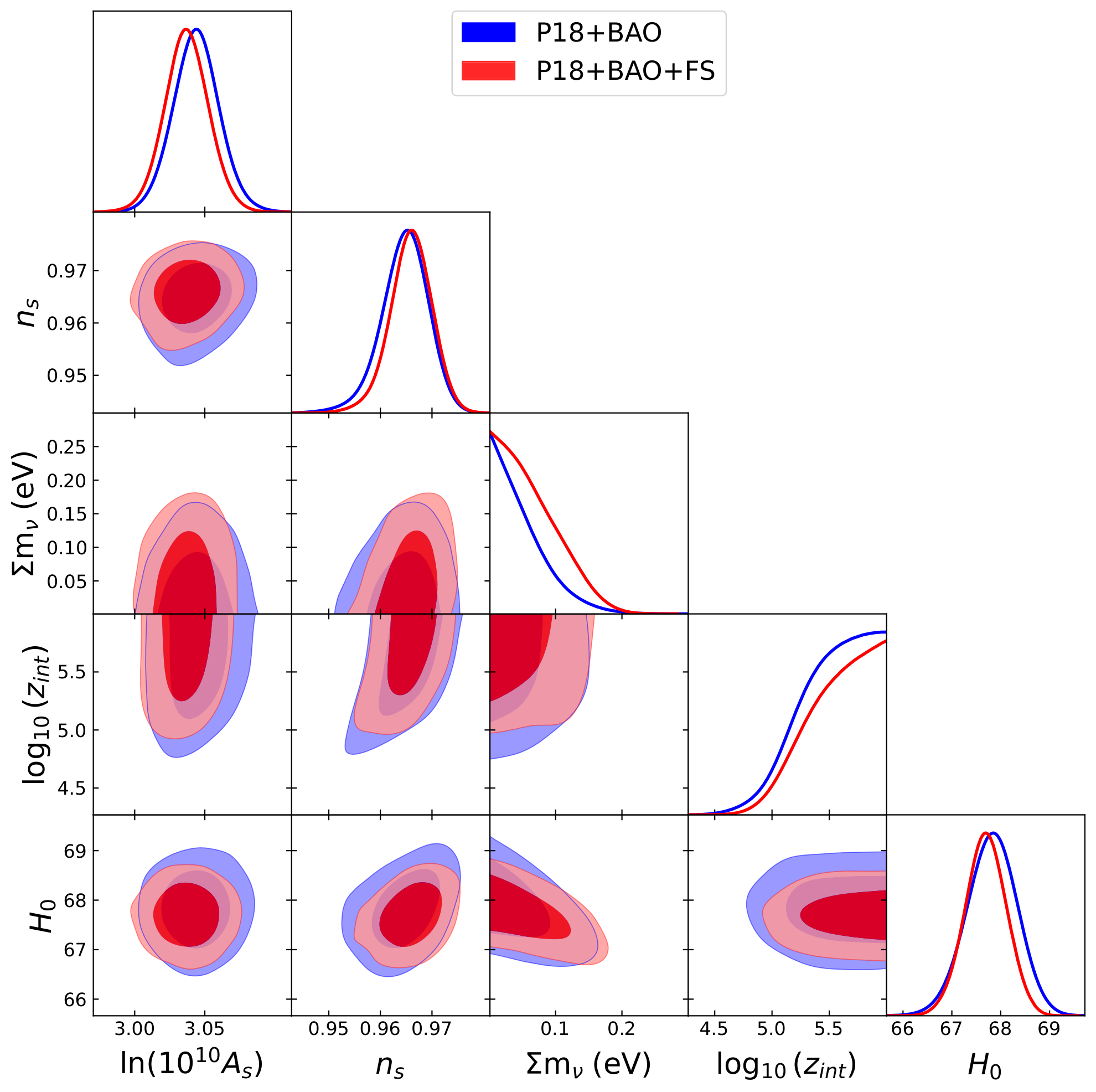} }
    \qquad
    \subfloat[]{\includegraphics[width= 0.55\textwidth]{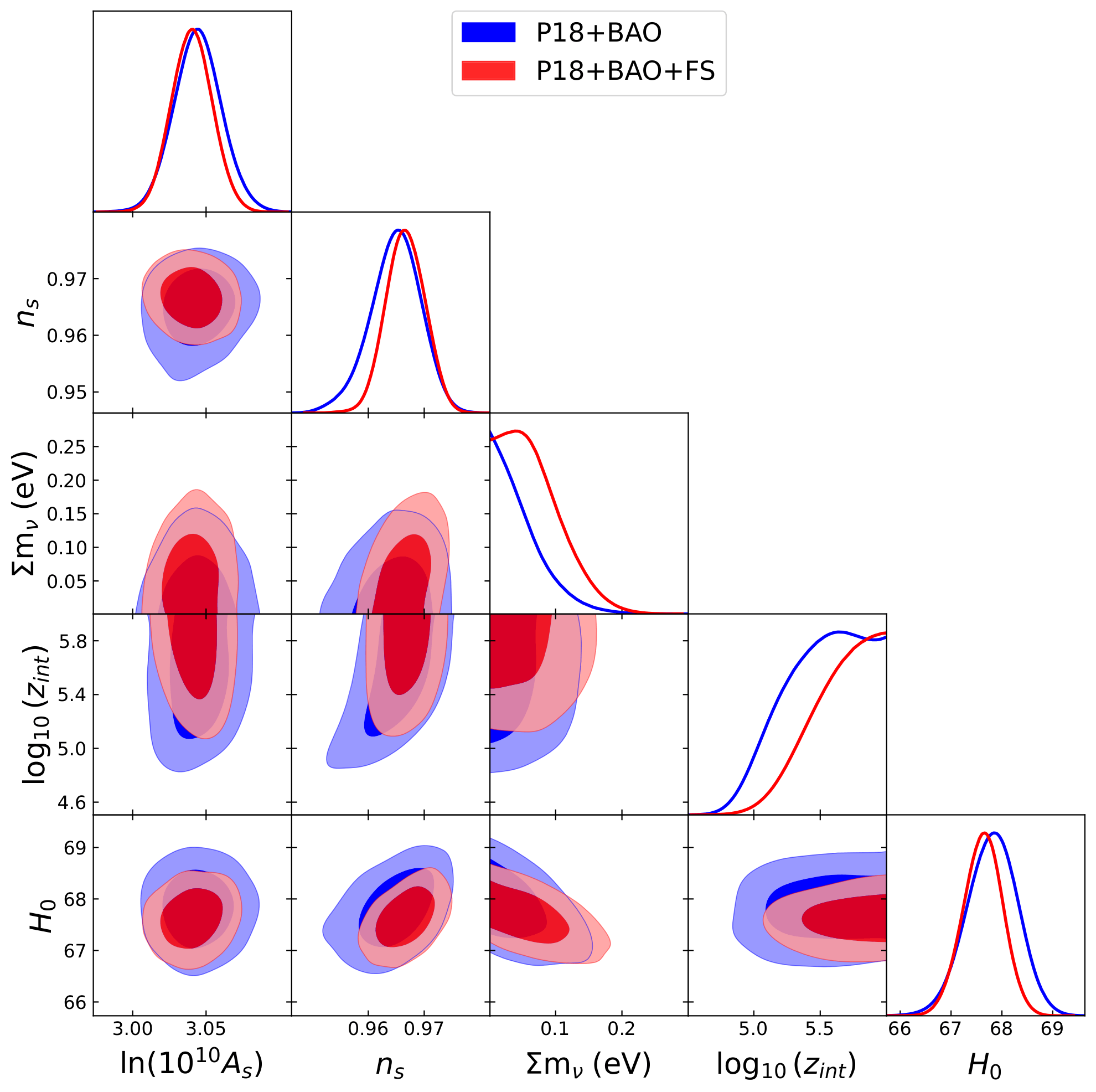} }
    \caption[Marginalized posterior distributions of key parameters using Planck+BAO and Full-Shape data]{\it Triangular plots representing the 2D and 1D marginalized posterior distributions for $A_s, \,n_s,\,H_0,\,\sum m_\nu$ and $z_{\rm int}$ as obtained from the \textbf{Planck+BAO} (blue) and \textbf{Planck+BAO+FS} (red) datasets. Here the figures (a), (b) and (c) represent the $n_{\rm int}=3,\, 4$ and $5$ cases, respectively. Detailed triangular plots for each individual case have been listed in Appendix~\ref{app:chap3_neutrino_interactions}.}
    \label{fig:ch3_combined_analysis}
\end{figure}

Fig.~\ref{fig:ch3_combined_analysis} illustrates the triangular plots with $1\sigma$ and $2\sigma$ confidence contours of major parameters for the three different cases ($n_{\rm int}=3$, 4 and 5) (while the posterior distributions for all the parameters for all the three cases are individually displayed in Figs.~\ref{fig:2d_posterior_nint3}, \ref{fig:2d_posterior_nint4} and \ref{fig:2d_posterior_nint5} in Appendix~\ref{app:chap3_neutrino_interactions}). The corresponding parameter values are listed in Tables \ref{tab:ch3_nint3}, \ref{tab:ch3_nint4} and \ref{tab:ch3_nint5}. In Fig.~\ref{fig:ch3_combined_analysis}, the constraints on different interaction scenarios for the combined Planck TT, TE, EE + BAO dataset as well as for the Planck TT, TE, EE + BAO + FS dataset are shown in blue and red respectively. The Planck + BAO dataset (blue) yields constraints on all standard cosmological parameters for $n_{\rm int }= 4, 5$ cases, which fall within the $1\sigma$ bounds of vanilla $\Lambda$CDM cosmology, except for the $n_{\rm int}=3$ case, where strong degeneracies between $A_s$, $n_s$ and $z_{\rm int}$ are observed, consistent with the previous analyses \cite{Taule:2022jrz}.

% \FloatBarrier

The inclusion of the galaxy full shape dataset slightly modifies these constraints, though they remain more or less within the $1\sigma$ uncertainty of the former dataset. However, there are certain characteristic changes upon inclusion of the FS data, that need to be pointed out. 

As pointed out in previous studies \cite{Kreisch:2019yzn,Kreisch:2022zxp,Camarena:2023cku,He:2023oke}, in the strongly interacting (SI$_\nu$) mode of self-interacting model, the changes in the CMB anisotropy and galaxy power spectra can be absorbed into modifications of the primordial scalar power spectra, specifically a decrease in the amplitude $A_s$ and the spectral index $n_s$~\cite{Kreisch:2019yzn,Kreisch:2022zxp,Camarena:2023cku}. These strong degeneracies are absent in our analysis for $n_{\rm int}=4$ and $5$ respectively due to the modeling of the interactions, as we did not consider the explicit momentum dependencies of the interaction cross section in the Boltzmann hierarchy equations. Essentially our model corresponds to the moderately interacting (MI$_\nu$) mode in the self-interacting neutrino models. The error from this assumption is negligible for the purposes of our analysis, as noted in~\cite{Oldengott:2017fhy}. Although for $n_{\rm int}=3$ model, $\Gamma_\nu/H(z)$ is almost constant throughout the evolution and as a result neutrinos decouple comparatively at late time modifying $A_s, \, n_s$ which implies the degeneracy as obtained in Fig~\ref{fig:ch3_combined_analysis}.

\begin{table}[h!]
\centering
\renewcommand{\arraystretch}{1.5}
\begin{tabularx}{\textwidth}{|>{\centering\arraybackslash}p{2.2cm}|X|X|X|X|}
\hline
\multirow{2}{*}{\textbf{Parameters}} & \multicolumn{2}{c|}{Planck+BAO} & \multicolumn{2}{c|}{Planck+BAO+FS} \\
\cline{2-5}
& \textbf{Mean} $\bm{\pm \; 1 \sigma} $ & \textbf{Mean} $\bm{\pm \; 2 \sigma }$ & \textbf{Mean} $\bm{\pm \; 1 \sigma} $ & \textbf{Mean} $\bm{\pm \; 2 \sigma}$ \\
\hline
\rowcolor{gray!10}
$100~\omega_{\rm b}$ & $2.242^{+0.014}_{-0.014}$ & $2.242^{+0.027}_{-0.026}$ & $2.240^{+0.013}_{-0.013}$ & $2.240^{+0.025}_{-0.026}$ \\
$\omega_{\rm cdm}$ & $0.1197^{+0.0011}_{-0.0011}$ & $0.1197^{+0.0021}_{-0.0022}$ & $0.1194^{+0.0010}_{-0.0010}$ & $0.1194^{+0.0020}_{-0.0019}$ \\
\rowcolor{gray!10}
$100~\theta_{s}$ & $1.042^{+0.001}_{-0.001}$ & $1.042^{+0.004}_{-0.001}$ & $1.042^{+0.0012}_{-0.0004}$ & $1.042^{+0.0033}_{-0.0007}$ \\
${\rm ln}(10^{10}A_{\rm s })$ & $3.032^{+0.019}_{-0.025}$ & $3.032^{+0.038}_{-0.052}$ & $3.030^{+0.018}_{-0.024}$ & $3.030^{+0.034}_{-0.053}$ \\
\rowcolor{gray!10}
$n_{s}$ & $0.9598^{+0.0062}_{-0.0111}$ & $0.9598^{+0.0107}_{-0.0183}$ & $0.9631^{+0.0049}_{-0.0109}$ & $0.9631^{+0.0090}_{-0.0204}$ \\
$\tau_{\rm reio}$ & $0.0547^{+0.0077}_{-0.0070}$ & $0.0547^{+0.01599}_{-0.01363}$ & $0.0515^{+0.0075}_{-0.0074}$ & $0.0515^{+0.0158}_{-0.0150}$ \\
\rowcolor{gray!10}
$\log_{10}z_{\rm int}$ & $>4.23$ & $>3.77$ & $>4.50$ & $>3.90$ \\
$\sum m_\nu[{\rm eV}]$ & $<0.10$ & $<0.17$ & $<0.12$ & $<0.19$ \\
\rowcolor{gray!10}
$H_0$ & $67.98^{+0.54}_{-0.54}$ & $67.98^{+1.11}_{-1.10}$ & $67.74^{+0.43}_{-0.45}$ & $67.74^{+0.85}_{-0.89}$ \\
\hline
\end{tabularx}
\caption[Cosmological and model parameter constraints with mean values and 68\% and 95\% C.L. for $n_{\rm int}=3$ model. The limits are shown with Planck+BAO and Planck+BAO+FS datasets]{\it Cosmological and model parameter constraints with mean values and \textbf{68\% and 95\% C.L.} for $n_{\rm int}=3$ model. The limits are shown with \textbf{Planck+BAO} and \textbf{Planck+BAO+FS} datasets.}
\label{tab:ch3_nint3}
\end{table}

\begin{table}[h!]
\centering
\renewcommand{\arraystretch}{1.5} 
\resizebox{\linewidth}{!}{ 
\begin{tabularx}{\textwidth}{|>{\centering\arraybackslash}p{2.2cm}|X|X|X|X|}
\hline
\multirow{2}{*}{\textbf{Parameters}} & \multicolumn{2}{c|}{Planck+BAO} & \multicolumn{2}{c|}{Planck+BAO+FS} \\
\cline{2-5}
& \textbf{Mean} $\bm{\pm \; 1 \sigma} $ & \textbf{Mean} $\bm{\pm \; 2 \sigma }$ & \textbf{Mean} $\bm{\pm \; 1 \sigma} $ & \textbf{Mean} $\bm{\pm \; 2 \sigma}$ \\
\hline
\rowcolor{gray!10}
$100~\omega_{\rm b}$ & $2.241^{+0.013}_{-0.013}$ & $2.241^{+0.027}_{-0.026}$ & $2.239^{+0.013}_{-0.012}$ & $2.239^{+0.026}_{-0.025}$ \\
$\omega_{\rm cdm}$ & $0.1194^{+0.0010}_{-0.0010}$ & $0.1194^{+0.0020}_{-0.0020}$ & $0.1193^{+0.0009}_{-0.0009}$ & $0.1193^{+0.0018}_{-0.0019}$ \\
\rowcolor{gray!10}
$100~\theta_{s}$ & $1.042^{+0.0003}_{-0.0003}$ & $1.042^{+0.0006}_{-0.0006}$ & $1.042^{+0.0003}_{-0.0003}$ & $1.042^{+0.0006}_{-0.0005}$ \\
${\rm ln}(10^{10}A_{\rm s })$ & $3.044^{+0.016}_{-0.016}$ & $3.044^{+0.033}_{-0.032}$ & $3.037^{+0.016}_{-0.015}$ & $3.037^{+0.031}_{-0.031}$ \\
\rowcolor{gray!10}
$n_{s}$ & $0.9650^{+0.0041}_{-0.0045}$ & $0.9650^{+0.0079}_{-0.0103}$ & $0.9660^{+0.0039}_{-0.0040}$ & $0.9660^{+0.0076}_{-0.0090}$ \\
$\tau_{\rm  reio}$ & $0.0551^{+0.0076}_{-0.0074}$ & $0.0551^{+0.0159}_{-0.0148}$ & $0.0520^{+0.0074}_{-0.0071}$ & $0.0520^{+0.0150}_{-0.0149}$ \\
\rowcolor{gray!10}
$\log_{10}z_{\rm int}$ & $>5.22$ & $>4.89$ & $>5.49$ & $>5.11$ \\
$\sum m_\nu[{\rm eV}]$ & $<0.09$ & $<0.15$ & $<0.11$ & $<0.16$ \\
\rowcolor{gray!10}
$H_0$ & $67.83^{+0.50}_{-0.52}$ & $67.83^{+0.97}_{-1.06}$ & $67.69^{+0.42}_{-0.42}$ & $67.69^{+0.82}_{-0.85}$ \\
\hline
\end{tabularx}
}
\caption[Cosmological and model parameter constraints with mean values and 68\% and 95\% C.L. for $n_{\rm int}=4$ model. The limits are shown with Planck+BAO and Planck+BAO+FS datasets]{\it Cosmological and model parameter constraints with mean values and \textbf{68\% and 95\% C.L.} for $n_{\rm int}=4$ model. The limits are shown with \textbf{Planck+BAO} and \textbf{Planck+BAO+FS} datasets.}
\label{tab:ch3_nint4}
\end{table}
\begin{figure}[ht!]
    \centering
    \includegraphics[width=\textwidth]{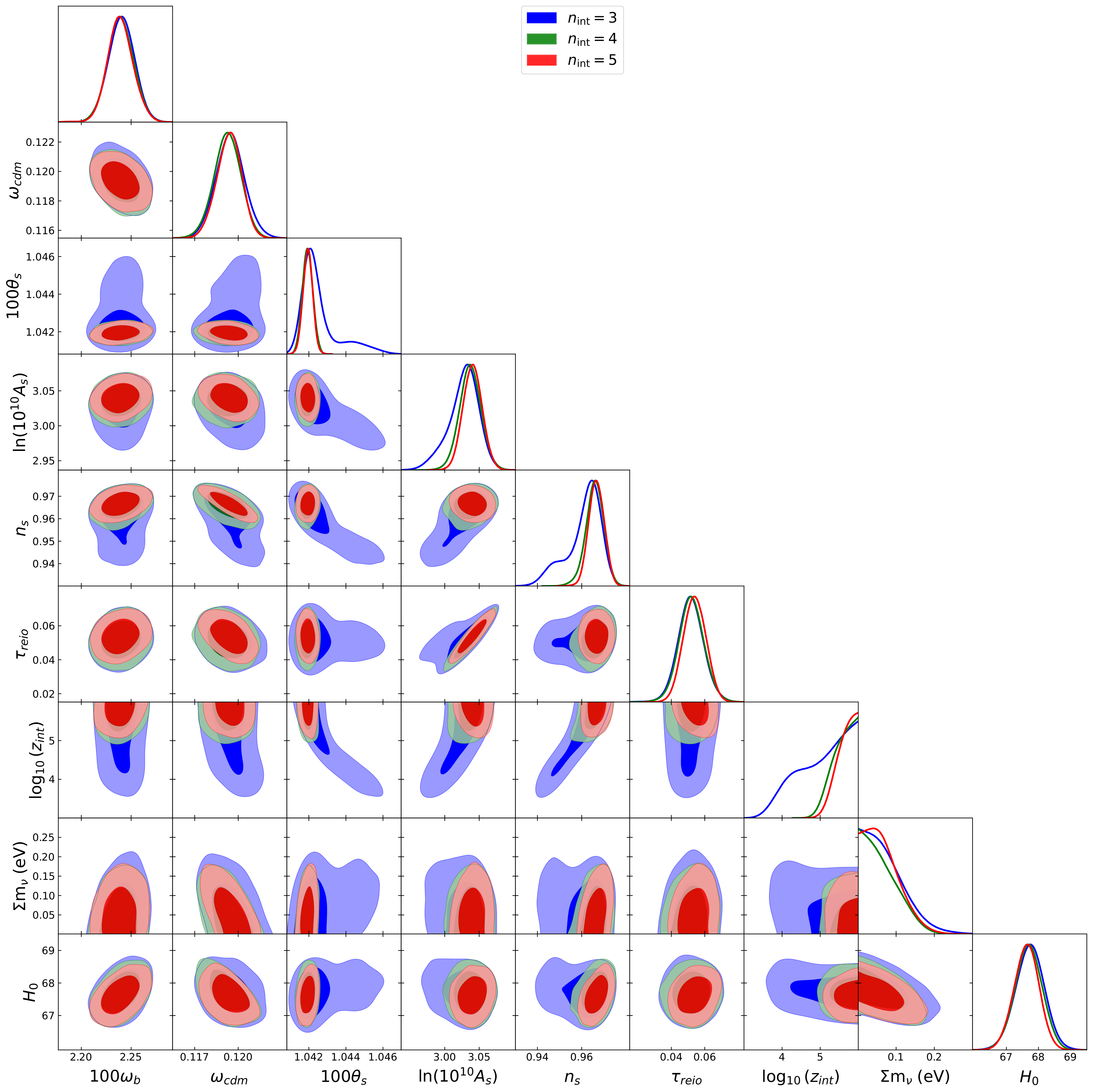}
    \caption[Comparison of posterior distributions for all interacting neutrino models using Planck+BAO+FS datasets]{\it Comparative analysis of triangular plots for all the cosmological and model parameters with mean values and \textbf{68\% and 95\% C.L.} for $n_{\rm int}=3,4$ and $5$ cases (blue, green and red respectively) with \textbf{Planck+BAO+FS} datasets.}
    \label{fig:ch3_2d_posterior_all_nint}
\end{figure}

\begin{table}[h!]
\centering
\renewcommand{\arraystretch}{1.5} 
\resizebox{\linewidth}{!}{ 
\begin{tabularx}{\textwidth}{|>{\centering\arraybackslash}p{2.2cm}|X|X|X|X|}
\hline
\multirow{2}{*}{\textbf{Parameters}} & \multicolumn{2}{c|}{Planck+BAO} & \multicolumn{2}{c|}{Planck+BAO+FS} \\
\cline{2-5}
& \textbf{Mean} $\bm{\pm \; 1 \sigma} $ & \textbf{Mean} $\bm{\pm \; 2 \sigma }$ & \textbf{Mean} $\bm{\pm \; 1 \sigma} $ & \textbf{Mean} $\bm{\pm \; 2 \sigma}$ \\
\hline
\rowcolor{gray!10}
$100~\omega_{\rm b}$ & $2.241^{+0.013}_{-0.014}$ & $2.241^{+0.027}_{-0.026}$ & $2.239^{+0.013}_{-0.012}$ & $2.239^{+0.026}_{-0.024}$ \\
$\omega_{\rm cdm}$ & $0.1195^{+0.0010}_{-0.0010}$ & $0.1195^{+0.0020}_{-0.0020}$ & $0.1194^{+0.0008}_{-0.0009}$ & $0.1194^{+0.0015}_{-0.0018}$ \\
\rowcolor{gray!10}
$100~\theta_{s}$ & $1.042^{+0.0003}_{-0.0003}$ & $1.042^{+0.0005}_{-0.0005}$ & $1.042^{+0.0002}_{-0.0003}$ & $1.042^{+0.0005}_{-0.0005}$ \\
${\rm ln}(10^{10}A_{\rm s })$ & $3.044^{+0.016}_{-0.016}$ & $3.044^{+0.033}_{-0.032}$ & $3.040^{+0.013}_{-0.014}$ & $3.040^{+0.027}_{-0.027}$ \\
\rowcolor{gray!10}
$n_{s}$ & $0.9651^{+0.0042}_{-0.0047}$ & $0.9651^{+0.0080}_{-0.0102}$ & $0.9666^{+0.0036}_{-0.0034}$ & $0.9666^{+0.0067}_{-0.0066}$ \\
$\tau_{\rm reio}$ & $0.0549^{+0.0079}_{-0.0072}$ & $0.0549^{+0.0161}_{-0.0152}$ & $0.0538^{+0.0068}_{-0.0067}$ & $0.0538^{+0.0129}_{-0.0128}$ \\
\rowcolor{gray!10}
$\log_{10}z_{int}$ & $>5.19$ & $>4.94$ & $>5.60$ & $>5.23$ \\
$\sum m_\nu[{\rm eV}]$ & $<0.08$ & $<0.14$ & $<0.11$ & $<0.17$ \\
\rowcolor{gray!10}
$H_0$ & $67.82^{+0.48}_{-0.51}$ & $67.82^{+0.94}_{-1.02}$ & $67.64^{+0.37}_{-0.40}$ & $67.64^{+0.74}_{-0.80}$ \\
\hline
\end{tabularx}
}
\caption[Cosmological and model parameter constraints with mean values and 68\% and 95\% C.L. for $n_{\rm int}=5$ model. The limits are shown with Planck+BAO and Planck+BAO+FS datasets]{\it Cosmological and model parameter constraints with mean values and \textbf{68\% and 95\% C.L.} for $n_{\rm int}=5$ model. The limits are shown with \textbf{Planck+BAO} and \textbf{Planck+BAO+FS} datasets.}
\label{tab:ch3_nint5}
\end{table}

Furthermore, Fig.~\ref{fig:ch3_2d_posterior_all_nint} shows a comparison of the full posterior probability distribution with $1\sigma$ and $2\sigma$ uncertainty of all the parameters under consideration, for three different cases of interaction under consideration, using Planck + BAO +FS dataset. The contours in blue, green and red respectively represent the models with $n_{\rm int} =3,\, 4$ and $5$. As mentioned earlier, it is important to note that the $n_{\rm int}=5$ model effectively maps to the moderately interacting (MI$_\nu$) mode studied in~\cite{Camarena:2023cku,Camarena:2024zck}\footnote{The interaction strength obtained in our analysis closely lies within the range obtained in~\cite{Camarena:2023cku}. That's why we are referring it as moderately interacting mode.}.

It is crucial to investigate the impact on cosmological parameters other than the interaction redshift, $z_{\rm int}$, when incorporating full shape data. As demonstrated in~\cite{Ivanov:2019hqk}, the geometrical measurements of BAO provide nearly equivalent information to the broadband shape data in the context of BOSS DR12 dataset. Consequently, we obtain comparable constraints on the cosmological parameters with including shape information from FS data. Important point to notice in all of these cases is that, since FS data is insensitive to the optical depth and sum of neutrino mass, including this dataset on top of BAO loosens the constraint on $\tau_{\rm reio}$ slightly (within $1\sigma$) and for sum of neutrino mass (within $2\sigma$). Although for $n_{\rm int}=3$ model, the degeneracies between the parameters have already been identified in \cite{Taule:2022jrz}, here our analysis with FS data show identical degeneracies with slight improvements.

%%%%%%%%%%%%%%%%%%%%%%%%%%%%%%%%%%%%%%%%%%%%%%%%%%%%%%%%%%%%%%%%%%%%%%%%%
\subsection{Bounds on the Interaction Redshift and Neutrino Mass}
\label{subsec:ch3_bounds}
%%%%%%%%%%%%%%%%%%%%%%%%%%%%%%%%%%%%%%%%%%%%%%%%%%%%%%%%%%%%%%%%%%%%%%%%%
The key constraint of interest, the interaction redshift, is provided separately in Eq.~\ref{eq:ch3_bounds_fs}. The constraints on $z_{\rm int}$ from Planck+BAO+FS dataset at 95\% C.L., are as follows:
\begin{subequations}
\label{eq:ch3_bounds_fs}
\begin{align}
   n_{\rm int} &= 3: \,\,\, z_{\rm int} >7.93 \times 10^3 \, , \\
   n_{\rm int} &= 4: \,\,\, z_{\rm int} >1.28 \times 10^5 \, , \\
   n_{\rm int} &= 5: \,\,\, z_{\rm int} >1.7 \times 10^5 \, .
\end{align}
\end{subequations}

Further, it is important to note that the inclusion of FS datasets leads to a relaxation in the bounds on the sum of neutrino masses, consistent with the findings in \cite{Philcox:2020vvt,Philcox:2021kcw}. With Planck +BAO +FS dataset, we obtain the bounds on sum of neutrino mass as $\sum m_\nu< 0.19\,{\rm eV}$ and $\sum m_\nu< 0.16\,{\rm eV}$ for $n_{\rm int}=3$ and $4$ cases respectively. For $n_{\rm int}=5$ case we obtain $\sum m_\nu< 0.16\,{\rm eV}$ at 95\% C.L. As noted in \cite{Philcox:2020vvt,Philcox:2021kcw}, including FS data with Planck and BAO slightly loosens the bounds on $\sum m_\nu$ as opposed to Planck + BAO analysis for $\Lambda$CDM +$\sum m_\nu$ model. This adjustment slightly alters the onset of neutrino free-streaming across all cases.

For $n_{\rm int}=5$ model, using dimensional analysis, the neutrino interaction rate can be expressed as $\Gamma_\nu \simeq G_{\rm eff}^2 T_\nu^5$, where $\Gamma_\nu = H(z_{\rm int})$. This relationship allows us to infer the neutrino interaction strength based on the Hubble parameter at the interaction redshift. Analysis combining Planck and BAO data yields a 95\% C.L. constraint of $z_{\rm int} > 8.7 \times 10^4$, which corresponds to an upper limit on the interaction strength parameter: $G_{\rm eff} < 3.9 \times 10^{-4} \, {\rm MeV}^{-2}$. Including the BOSS DR12 Full Shape galaxy power spectra further tightens this constraint to $z_{\rm int} > 1.7 \times 10^5$ and $G_{\rm eff} < 1.59 \times 10^{-4} \, {\rm MeV}^{-2}$. Given the insufficiency in the literature of obvious mapping to any specific particle physics model for $n_{\rm int} = 3$ and 4 cases, our analysis for these two cases focuses mostly on determining constraints on the interaction redshift along with standard cosmological parameters. As presented in Tables~\ref{tab:ch3_nint3} and \ref{tab:ch3_nint4}, we find that $z_{\rm int} > 7.93 \times 10^3$ for $n_{\rm int} = 3$ and $z_{\rm int} > 1.28 \times 10^5$ for $n_{\rm int} = 4$ at a 95\% C.L.

% ------------------------------------------------------------------
%%%%%%%%%%%%%%%%%%%%%%%%%%%%%%%%%%%%%%%%%%%%%%%%%%%%%%%%%%%%%%%%%%%%%%%%%
\section{Forecast Analysis with Future CMB and LSS Missions}
\label{sec:ch3_forecast}
%%%%%%%%%%%%%%%%%%%%%%%%%%%%%%%%%%%%%%%%%%%%%%%%%%%%%%%%%%%%%%%%%%%%%%%%%
%%%%%%%%%%%%%%%%%%%%%%%%%%%%%%%%%%%%%%%%%%%%%%%%%%%%%%%%%%%%%%%%%%%%%%%%%
\subsection{Survey Specifications: Euclid and CMB-S4}
\label{subsec:ch3_survey_specs}
%%%%%%%%%%%%%%%%%%%%%%%%%%%%%%%%%%%%%%%%%%%%%%%%%%%%%%%%%%%%%%%%%%%%%%%%%
Future CMB experiments such as CMB-S4 \cite{CMB-S4:2016ple,abitbol2017cmb}, PICO \cite{Sutin:2018onu,young2018optical} and LiteBIRD \cite{Matsumura:2013aja,suzuki2018litebird}, along with future LSS experiment like Euclid \cite{EuclidTheoryWorkingGroup:2012gxx,Amendola:2016saw} for galaxy redshift surveys, are expected to provide crucial insights into constraining various cosmological parameters. The combination of both future CMB and LSS missions will help in probing the mildly non-linear regime and the dynamics on very small scales with unprecedented sensitivity. Keeping this in mind, we proceed to perform a forecast analysis of the early universe neutrino interaction scenarios as discussed in the present article, in the context of the upcoming data from CMB-S4 and Euclid. We choose CMB-S4 and Euclid as both of these missions are aimed to probe sum of neutrino mass with an unprecedented accuracy. 

For the forecast analysis with Euclid galaxy clustering we compute the galaxy power spectra from the matter power spectra using the simple relation,
\begin{equation}
\label{eq:ch3_galaxy_ps_halofit}
P_g(k,\mu,z) =  f_{\text{AP}}(z) \times f_{\text{res}}(k,\mu,z) \times f_{\text{RSD}}(\hat{k},\hat{\mu},z) \times b^2(z) \times P_m(\hat{k},z) \ .
\end{equation}
where $\mu$ is the angle between the wave vector and the observer's line of sight vector and the computation is performed under the flat-sky approximation. The $f_i$ terms in the above equation are described as follows:

\begin{enumerate}[]
    \item \textit{Alcock-Paczynski Effect:} The term $f_{\text{AP}}(z) = D_A^2 \hat{H}/{\hat{D}_A^2 H}$ accounts for the difference between the true cosmology and fiducial cosmology. Here $D_A$ and $H$ are the angular diameter distance and Hubble parameter respectively. Here wherever there is a `hat', it represents the true cosmology and `A' denotes assumed (fiducial) cosmology.
    \item \textit{Instrument Resolution Effect:} Due to the limited resolution of instruments, small scale perturbations are suppressed. Assuming Gaussian errors for the coordinate parallel ($\sigma_{\shortparallel}$) and perpendicular ($\sigma_{\perp}$) to the line of sight at redshift z, the suppression factor is:
    \begin{equation}
    f_{\text{res}}(k,\mu,z) = \exp\left(-k^2\left[\mu^2\cdot\left(\sigma_{\shortparallel}^2(z)-\sigma_{\perp}^2(z)\right)+\sigma_{\perp}^2(z)\right]\right) \ .
    \end{equation}
    Here, the parallel positional uncertainty is given by $\sigma_{\shortparallel} = \frac{c}{H} \sigma_z $, where $\sigma_z$ is the uncertainty in redshift. The effect of angular resolution uncertainty is neglected, allowing us to set $\sigma_{\perp}$ zero following \cite{audren2013neutrino}.
    
    \item \textit{RSD:} On large scales within the linear regime, an apparent anisotropy is induced in redshift space because of the classical Doppler effect. This is known as the Kaiser formula \cite{Kaiser:1987qv} that is described by the first term here. On top of this large scale effect, peculiar velocities of galaxies further distorts the appearance in redshift space along the line of sight on small scales. This feature is called fingers of God \cite{Jackson:1971sky}. Following \cite{Bull:2014rha}, we can describe this additional suppression with an exponential factor. Including both the large and small scale effects, the RSD correction can be expressed as,  $f_{\text{RSD}}(\hat{k},\hat{\mu},z) = \left( 1+\beta(\hat{k},z) \, {\hat{\mu}}^2 \right)^2 e^{-{\hat{k}}^2{\hat{\mu}}^2\sigma_{\text{NL}}^2}$.   
\end{enumerate}

Given that let us now focus on the noise spectra for Euclid.
We divide the surveys into bins of width $\Delta z = 0.1$ with mean redshift $\bar{z}$. Correlation functions are defined inside the bin's data and are approximated to probe the power spectrum at a fixed redshift $\bar{z}$. The volume of one redshift bin can be computed via:
\begin{equation}
V_r(\bar{z}) = 4\pi f_{\text{sky}}\cdot\int_{\Delta r(\bar{z})}r^2 { dr} = \frac{4\pi}{3} f_{\text{sky}} \cdot\left[r^3\left(\bar{z}+\frac{\Delta z}{2}\right)-r^3\left(\bar{z}-\frac{\Delta z}{2}\right)\right] \ ,
\label{eq:ch3_Vr}
\end{equation}
where $f_{\text{sky}}$ is the fraction of the sky covered by the survey.
The distribution of galaxies is discrete, rather than continuous like the density field $\delta_g$.
Thus we have to take into account the experimental shot noise in each redshift bin. 
\begin{equation}
P_{N}(\bar{z}) = \frac{1}{\bar{n}(\bar{z})} = \frac{V_r(\bar{z})}{N(\bar{z})} \ ,
\end{equation}
where $N(\bar{z})$ is the number of galaxies in the bin, $V_r(\bar{z})$ the volume of the bin and $\bar{n}(\bar{z})$ the galaxy number density. 

Taking this shot noise into account, the observed power spectra in each bin is actually the sum of the theoretical galaxy power and the shot noise:
\begin{equation}
P_{\mathrm{obs}}(k,\mu,\Bar{z}) = P_g(k,\mu,\Bar{z}) + P_{N}(\Bar{z})
\end{equation}

\begin{table}[ht!]
\label{ch3_EuclidSpec}
\begin{center}
\begin{tabular}{c|ccccc} 
 \toprule 
parameter & $z_{\text{min}}$ & $z_{\text{max}}$ & $f_{\text{sky}}$ & $\sigma_{z}$ &$\sigma_{\theta}$ [$''$]\\
\midrule 
Euclid & 0.7 & 2.0 & 0.3636 & $0.001(1+z)$ & 0 \\
\bottomrule 
\end{tabular}
\caption{\it Euclid specifications.}
\label{ch3_EuclidSpec}
\end{center}
\end{table}

Euclid satellite promises to measure galaxy clustering and weak gravitational lensing with better than 1\% accuracy enabling more precise measurement of cosmological parameters \cite{EuclidTheoryWorkingGroup:2012gxx,Amendola:2016saw}. This will significantly enhance our understanding of dark matter distribution, dark energy as well as their interplay with other cosmic species. By performing a spectroscopic measurement, Euclid aims to gather data from approximately $10^{7}$ galaxies across a redshift range of $0.7-2.0$. It should be noted here that in the present analysis, we have used only the spectroscopic measurements. The photometric probes of Euclid mission are not considered here.
The error in spectroscopic measurements for this survey can be described by $\sigma_{\rm z} = 0.001(1+z)$ from which we calculate the parallel positional uncertainty, while angular resolution errors have been neglected \cite{EuclidTheoryWorkingGroup:2012gxx,audren2013neutrino}. Detailed specifications of Euclid are listed in Table \ref{ch3_EuclidSpec}. Euclid will detect galaxies over a sky fraction $f_{\rm sky}=0.3636$, within redshift bins of width $\Delta z$ centered around $\Bar{z}$, as described by,

\begin{equation}
 N(\Bar{z}) = 41253 f_{\rm sky} ~\rm deg^{2} \int_{\Bar{z}-\rm \Delta z/2}^{\Bar{z}+\rm \Delta z/2} \frac{dN(z)/dz}{1~\rm deg^{2}} dz.  
\end{equation}
Once obtained the number of galaxies within a redshift bin from the above equation the shot noise is calculated using the relation $\frac{1}{\bar{n}(\bar{z})} = \frac{V_r(\bar{z})}{N(\bar{z})}$, where $V_r(\bar{z})$ is calculated from the Eq.~\ref{eq:ch3_Vr}. Since the galaxy bias is redshift dependent, following \cite{audren2013conservative}, we modeled the bias by the simple relation $b(z)=\sqrt{1+z}$. To account the uncertainty in assuming the simple relation two additional nuisance parameters $\beta_{\rm 0}^{\rm Euclid}$ and $ \beta_{\rm 1}^{\rm Euclid}$, have been introduced in modeling the galaxy bias factor detected by Euclid \cite{audren2013neutrino}, expressed as,

\begin{equation}
    b_{z} = \beta_{\rm 0}^{\rm Euclid}(1+z)^{0.5 \beta_1^{\rm Euclid}}.
\end{equation}
As a prior we have chosen Gaussian priors with $\sigma=2.5\%$ for these $\beta$ parameters.

In our forecast analysis, we also include CMB-S4 as the future CMB mission.
CMB-S4 is the first ground based stage-IV CMB project with the primary goal to search for inflationary B modes. Along with that it will also be able to measure the sum of neutrino mass with a target threshold of $2\sigma$ and $3\sigma$ detection to $0.03{\rm eV}$ and $0.02{\rm eV}$ respectively \cite{CMB-S4:2016ple,abitbol2017cmb}. In the CMB maps, multipole moments receive contributions primarily from the CMB signal $s_{\ell m}$ and the experimental noise $n_{\ell m}$, which can be written as,

\begin{equation}
    a_{\ell m}^P = s_{\ell m}^P + n_{\rm \ell m}^P.
\end{equation}

Here $P$ stands for temperature and E and B polarization modes respectively. The noise spectrum for CMB-S4 can be modeled as following \cite{Perotto:2006rj,Brinckmann:2018owf},

\begin{equation}
N_\ell^{PP'} \equiv \langle n_{\ell m}^{P*} n_{\ell m}^{P'} \rangle =
\delta_{P P'} \
\theta_{\rm{FWHM}}^2 \
\sigma_P^2 \ \exp\left[\ell(\ell+1) \ \frac{\theta_{\rm{FWHM}}^2}{8 \ln 2}\right],
\end{equation}
where $\theta_{\rm FWHM}$ and $\sigma_P$ represent the full width at half maximum of the Gaussian beam and root mean square of the instrumental noise. 
CMB-S4 is designed to probe at a target frequency 150 GHz with a beam width 3.0 arcmin and temperature and polarization sensitivity 1.0 and 1.41 $\mu$K arcmin respectively \cite{Perotto:2006rj,Brinckmann:2018owf}.

%%%%%%%%%%%%%%%%%%%%%%%%%%%%%%%%%%%%%%%%%%%%%%%%%%%%%%%%%%%%%%%%%%%%%%%%%
\subsection{Fisher Matrix and MCMC Analysis}
\label{subsec:ch3_fisher_mcmc}
%%%%%%%%%%%%%%%%%%%%%%%%%%%%%%%%%%%%%%%%%%%%%%%%%%%%%%%%%%%%%%%%%%%%%%%%%
The focus of our study is to include the non-linear corrections to the matter power spectrum in our forecast analysis. There has been a handful of studies to search for possible constraints on the sum of neutrino mass based on the sensitivity of Euclid, incorporating these non-linear corrections \cite{Hamann:2012fe,audren2013neutrino,Chudaykin:2019ock,Euclid:2024imf}. Our analysis may be considered as a complimentary to that, where possible neutrino interactions have also been taken into account in a model-independent way.  Unlike the approach in \cite{Chudaykin:2019ock}, which employs the EFT of LSS for Euclid specifications, we apply the standard \textit{Halofit} \cite{Smith:2002dz,bird2012massive,Takahashi:2012em} corrections to the matter power spectrum and the corresponding Euclid sensitivity model as previously described. This choice is made primarily to minimize the number of nuisance parameters in the analysis. We caution the reader to refrain from making any comparison between the investigations carried out in Sec.~\ref{sec:ch3_results_analysis}, where we used EFT of LSS framework for the non-linear modeling and the analysis carried out in this section where we make use the \textit{Halofit} for modeling non-linear regime.
Within the \texttt{CLASS-PT} we use the non-linear flag set to \textit{Halofit} and restrict the $k_{\rm max}$ to a conservative limit to $0.2\, h/{\rm Mpc}$ to minimize error (since the error is found to increase with further increase of $k_{\rm max}$ value \cite{Sprenger:2018tdb}.) The Fisher matrix and MCMC formalism used for the present analysis are described in detail in Sec.~\ref{sec:bayesian_fisher}.

% Let us now turn to briefly discuss about the Fisher matrix method and Markov Chain Monte Carlo (MCMC) analysis for the future experiments taken into our analysis. Fisher matrix is an efficient tool to constrain cosmological parameters as well as model parameters with improved accuracy for an upcoming experiment \cite{verde2010statistical}. The Fisher matrix is essentially defined as the second derivative of the log likelihood with respect to the parameters of our interest, evaluated at their best-fit fiducial values.

% \begin{equation}\label{eq:ch3_Fij}
%     F_{ ij}=-\left\langle \dfrac{\partial^{2}\ln\mathcal{L}}{\partial q_{i} \partial q_{j}} \right\rangle = - \dfrac{\partial^{2}\ln\mathcal{L}}{\partial q_{i} \partial q_{j}}~\Bigg|_{q_{0}}.
%     \end{equation}

% It basically approximates the logarithm of the likelihood function as a multivariate Gaussian function of the parameters $q$ at their fiducial values $q_{0}$. The inverse of the Fisher matrix,  ${\rm Cov}(q_{i},q_{j}) \geq [F^{-1}]_{ij} $ is the covariance matrix. The diagonal elements of this covariance matrix provides the error on the corresponding parameters of our interest. 
   
% \begin{equation}
%  \sigma(\alpha_{i})=\sqrt{[F^{-1}]_{ii} }   
% \end{equation}

Based on the above-mentioned instrumental specifications and possible sources of error, we first compute the covariance matrix with the fiducial values of the cosmological parameters set as mentioned in the footnote. We then perform Bayesian MCMC analysis with the updated covariance matrix for our $6+2$ parameters of out model for CMB-S4 and Euclid surveys. We generate the CMB temperature and polarization spectra data considering the fake Planck Gaussian likelihood with $f_{\rm sky} =0.57$ for $2<\ell<50$ and CMB-S4 for $f_{\rm sky} =0.4$ for $51<\ell<3000$. For the power spectrum data generation we adopt the conservative approach as in \cite{Sprenger:2018tdb} considering redshift dependent non-linear cut-off $k_{\rm NL}(z)=k_{\rm NL}(0)(1+z)^{2/(2+n_{s})}$ modeling, where $k_{\rm NL(0)}$ is the non-linear cut-off scale today and $n_s$ is the scalar spectral index. In our analysis, we consider $k_{\rm NL}(0)$ to be $0.2 \, h/{\rm Mpc}$ for Euclid.
The relevant parameters are the standard 6 parameters \{$\omega_b, \, \omega_{\rm cdm},\, 100 \theta_{s},$ $ \ln(10^{10}A_s),\, n_{s},\, \eta_{\rm reio} \}$ along with the interaction redshift, $z_{\rm int}$ and sum of neutrino mass, $\sum m_\nu$\footnote{The fiducial parameter values are taken to be: $\omega_b=0.022377,\, \omega_{\rm cdm}=0.1201, \, 100 \theta_{s}=1.0411,\,\ln(10^{10}A_s)=3.0447,\, n_{s}=0.9659,\,\eta_{ reio}=0.543$ and $\sum m_{\nu}=0.06 \;{\rm eV}$}. 

\begin{figure}[ht!]
    \centering
    \includegraphics[width= 0.65 \textwidth]{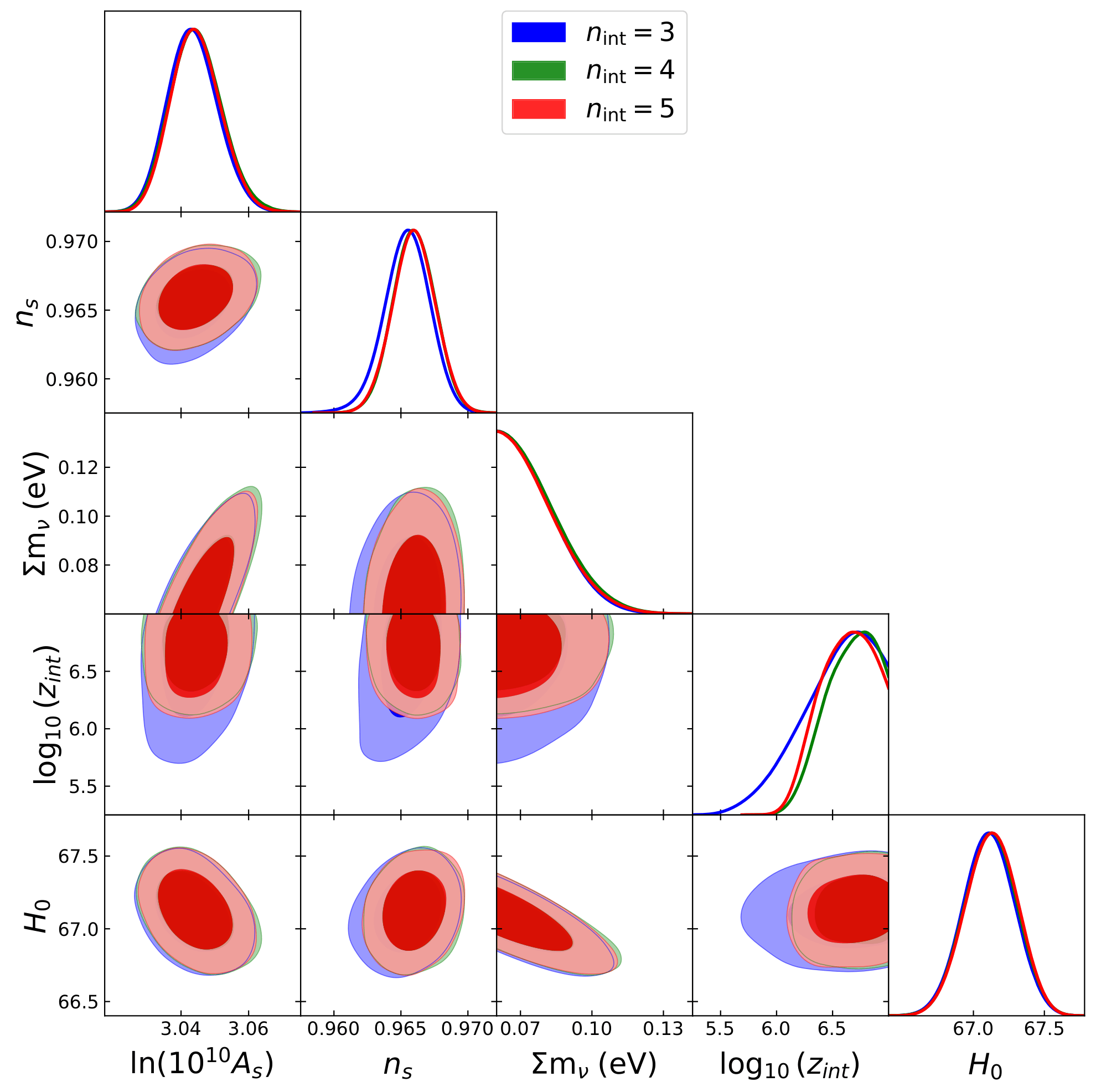}
    \caption[Forecasted posterior distributions for key parameters using Planck, CMB-S4, and Euclid]{\it Triangular plots representing the 2D and 1D marginalized posterior distributions for $A_s, n_s,H_0,\sum m_\nu$ and $z_{\rm int}$ from \textbf{Planck+CMB-S4+Euclid} forecast analysis for $n_{\rm int}=3,4$ and $5$ models (blue, green and red respectively). Detailed triangular plots for each individual case have been shown in Appendix~\ref{app:chap3_neutrino_interactions}.}
    \label{fig:ch3_euclid_analysis}
\end{figure}

Let us now briefly discuss the major results of our forecast analysis as presented in Fig.~\ref{fig:ch3_euclid_analysis} (while the constraints on whole set of parameters are presented in Fig.~\ref{fig:ch3_forecast_euclid} in Appendix~\ref{app:chap3_neutrino_interactions}) as well as in Tables~\ref{tab:ch3_euclid_forecast_1} and \ref{tab:ch3_euclid_forecast_2}. It has been investigated earlier in \cite{Taule:2022jrz} that CMB-S4 in combination with Planck Baseline, have the potential to constrain the onset of neutrino free-streaming to $z_{\rm int}>2.4 \times 10^5$ for $n_{\rm int} =3$ and $z_{\rm int}>2.8 \times 10^5$ for $n_{\rm int} =5$ at 95\% C.L. CMB-S4 will also be able to break the degeneracy of $z_{\rm int}$ with $A_s,\,n_s$ and $H_0$ for $n_{\rm int}=3$ case. With the inclusion of Euclid, our analysis goes over the previous literature. Since increasing the value of $z_{\rm int}$ essentially affects the small scales in the matter power spectra, we obtain a tighter constraint for all the three cases with the combination of CMB-S4 and Euclid. For $n_{\rm int}=5$ case, our analysis implies earlier decoupling obtaining, $z_{\rm int}>1.78 \times 10^6$ which constrains $G_{\rm eff}<4.3 \times 10^{-6}\, {\rm MeV}^{-2}$. Our analysis thus infers that combining Euclid with Planck Baseline and CMB-S4 will be able to constrain the neutrino interactions up to redshift,
\begin{subequations}
\label{eq:ch3_bounds_forecast}
\begin{align}
   n_{\rm int} &= 3 \,\,\Longrightarrow  \,\,\, z_{\rm int} >6.31 \times 10^5 \,\,\,,\\
   n_{\rm int} &= 4\,\,\,\,\Longrightarrow  \,\,\, z_{\rm int} >1.78 \times 10^6 \,\,,\\
    n_{\rm int} &= 5\,\,\,\,\Longrightarrow  \,\,\, z_{\rm int} >1.78 \times 10^6 \,\,.
\end{align}
\end{subequations}

Additionally, 95\% C.L. bounds for Planck Baseline + CMB-S4 + Euclid improves over the previous forecasts with CMB-S4 alone. Our investigation suggests a joint analysis of CMB-S4 with Euclid would be able to constrain the onset of neutrino free-streaming up to redshift $z \sim 10^6$, implying earlier decoupling even in $\Gamma_\nu \propto T_\nu^3$ model. Forecast analysis with Euclid and CMB-S4 (considering all interaction models considered in this work) will be able to put constraints $\sum m_\nu<0.10\, {\rm eV} $ (at 95 \% C.L.).
From Table~\ref{tab:ch3_euclid_forecast_1} and \ref{tab:ch3_euclid_forecast_2} we see that $1\sigma$ uncertainties of all cosmological parameters in our neutrino interaction models, with the inclusion of Euclid Galaxy Clustering, remain close to the values predicted as in $\Lambda$CDM + $\sum m_\nu$ model forecast analysis in \cite{Sprenger:2018tdb}. It is important to highlight that our analysis examines different combinations of future experiments compared to \cite{Sprenger:2018tdb}, and therefore, a direct one-to-one comparison is not appropriate. Thus, a joint analysis of Planck, CMB-S4 and Euclid will be able to probe neutrino interactions up to redshift $z \sim 10^6$ and can also put tighter bound on the sum of neutrino mass.

\begin{table}[h!]
\centering
\renewcommand{\arraystretch}{1.5}
\begin{tabularx}{\textwidth}{|>{\centering\arraybackslash}p{2.5cm}|>{\centering\arraybackslash}X|>{\centering\arraybackslash}X|}
\hline
\textbf{Parameters} & \multicolumn{2}{c|}{\textbf{Planck+CMB-S4+Euclid ($n_{\rm int}=3$)}} \\
\hline
& \textbf{Mean} $\bm{\pm \; 1\sigma}$ & \textbf{Mean} $\bm{\pm \; 2\sigma}$ \\
\hline
\rowcolor{gray!10}
$100~\omega_{\rm b}$ & $2.236^{+0.003}_{-0.003}$ & $2.236^{+0.006}_{-0.006}$ \\
$\omega_{\rm cdm}$ & $0.1202^{+0.0003}_{-0.0003}$ & $0.1202^{+0.0006}_{-0.0006}$ \\
\rowcolor{gray!10}
$100~\theta_{s}$ & $1.041^{+0.0001}_{-0.0001}$ & $1.041^{+0.0002}_{-0.0002}$ \\
${\rm ln}(10^{10}A_{\rm s})$ & $3.043^{+0.007}_{-0.007}$ & $3.043^{+0.015}_{-0.013}$ \\
\rowcolor{gray!10}
$n_{s}$ & $0.9655^{+0.0016}_{-0.0017}$ & $0.9655^{+0.0032}_{-0.0036}$ \\
$\tau_{\rm reio}$ & $0.0539^{+0.0041}_{-0.0038}$ & $0.0539^{+0.0082}_{-0.0072}$ \\
\rowcolor{gray!10}
$\log_{10}z_{\rm int}$ & $>6.18$ & $>5.80$ \\
$\sum m_\nu[{\rm eV}]$ & $<0.079$ & $<0.099$ \\
\rowcolor{gray!10}
$H_0$ & $67.11^{+0.18}_{-0.18}$ & $67.11^{+0.35}_{-0.35}$ \\
\hline
\end{tabularx}
\caption[Cosmological and model parameter constraints with mean values and 68\% and 95\% C.L. for $n_{\rm int}=3$ model with Planck+CMB-S4+Euclid forecast analysis]{\it Cosmological and model parameter constraints with mean values and \textbf{68\% and 95\% C.L.} for $n_{\rm int}=3$ model with \textbf{Planck+CMB-S4+Euclid} forecast analysis.}
\label{tab:ch3_euclid_forecast_1}
\end{table}

\begin{table}[h!]
\centering
\renewcommand{\arraystretch}{1.5}
\resizebox{\linewidth}{!}{
\begin{tabularx}{\textwidth}{|>{\centering\arraybackslash}p{2.2cm}|X|X|X|X|}
\hline
\multirow{2}{*}{\textbf{Parameters}} & \multicolumn{2}{c|}{ $n_{\rm int}=4$} & \multicolumn{2}{c|}{$n_{\rm int}=5$} \\
\cline{2-5}
& \textbf{Mean} $\bm{\pm \; 1 \sigma} $ & \textbf{Mean} $\bm{\pm \; 2 \sigma }$ & \textbf{Mean} $\bm{\pm \; 1 \sigma} $ & \textbf{Mean} $\bm{\pm \; 2 \sigma}$ \\
\hline
\rowcolor{gray!10}
$100~\omega_{\rm b}$ & $2.237^{+0.003}_{-0.003}$ & $2.237^{+0.006}_{-0.006}$ & $2.237^{+0.003}_{-0.003}$ & $2.237^{+0.006}_{-0.006}$ \\
$\omega_{\rm cdm}$ &$0.1202^{+0.0003}_{-0.0003}$ & $0.1202^{+0.0006}_{-0.0006}$ & $0.1201^{+0.0003}_{-0.0003}$ & $0.1201^{+0.0006}_{-0.0006}$ \\
\rowcolor{gray!10}
$100~\theta_{s}$ & $1.041^{+0.000085 }_{-0.000085 }$ & $1.041^{+0.000163 }_{-0.000163 }$ & $1.041^{+0.00008 }_{-0.00008}$ & $1.041^{+0.00016 }_{-0.00016}$ \\
${\rm ln}(10^{10}A_{\rm s })$ & $3.044^{+0.008}_{-0.007}$ & $3.044^{+0.016}_{-0.013}$ & $3.044^{+0.007}_{-0.007}$ & $3.044^{+0.015}_{-0.013}$ \\
\rowcolor{gray!10}
$n_{s}$ & $0.9660^{+0.0031}_{-0.0030}$ & $0.9666^{+0.0067}_{-0.0066}$ & $0.9660^{+0.0016}_{-0.0015}$ & $0.9660^{+0.0031}_{-0.0031}$ \\
$\tau_{\rm reio}$ & $0.0540^{+0.0042}_{-0.0040}$ & $0.0540^{+0.0087}_{-0.0075}$ & $0.05401^{+0.0042}_{-0.0039}$ & $0.0540^{+0.0083}_{-0.0074}$ \\
\rowcolor{gray!10}
$\log_{10}z_{\rm int}$ & $>6.45$ & $>6.20$ & $>6.41$ & $>6.20$ \\
$\sum m_\nu[{\rm eV}]$ &$<0.082$ & $<0.10$ & $<0.08$ & $<0.10$ \\
\rowcolor{gray!10}
$H_0$ & $67.12^{+0.18}_{-0.19}$ & $67.12^{+0.35}_{-0.36}$ & $67.13^{+0.18}_{-0.18}$ & $67.13^{+0.34}_{-0.36}$ \\
\hline
\end{tabularx}
}
\caption[Cosmological and model parameter constraints with mean values and 68\% and 95\% C.L. for $n_{\rm int}=4$ and 5 models with Planck+CMB-S4+Euclid forecast analysis]{\it Cosmological and model parameter constraints with mean values and \textbf{68\% and 95\% C.L.} for $n_{\rm int}=4$ and 5 models with \textbf{Planck+CMB-S4+Euclid} forecast analysis.}
\label{tab:ch3_euclid_forecast_2}
\end{table}

% ------------------------------------------------------------------
%%%%%%%%%%%%%%%%%%%%%%%%%%%%%%%%%%%%%%%%%%%%%%%%%%%%%%%%%%%%%%%%%%%%%%%%%
\section{Chapter Summary and Outlook}
\label{sec:ch3_summary}
%%%%%%%%%%%%%%%%%%%%%%%%%%%%%%%%%%%%%%%%%%%%%%%%%%%%%%%%%%%%%%%%%%%%%%%%%
% Cosmology has entered a precision era, enabling us to probe particle physics interactions throughout the universe with unprecedented accuracy. In conjunction with CMB observations, large-scale structure experiments provide insights into various particle physics models, including neutrino interactions in the early universe. Over the past decade, several studies have suggested that neutrino interactions in the early universe might have been delayed due to yet-to-be-discovered models of neutrino self-interactions, which subsequently affect the evolution of gravitational potentials, leaving detectable imprints on CMB anisotropy and matter power spectra in both linear and mildly non-linear regimes.
% In the present analysis, we investigated whether LSS data is sensitive to these changes. 
In the present analysis, we investigated whether LSS data is sensitive to imprints of neutrino interactions in the early universe.
To do this, we made use of a fairly generic parameterization of neutrino interaction rates, focusing on interactions in the early universe, and searched for possible constraints on the $(6+2)$ model parameters using the combined dataset from Planck TT, TE, EE + BAO, along with the full-shape galaxy power spectra data.

% Analyses using the Planck and BAO dataset have placed constraints on the interaction redshifts for neutrino interactions in the early universe, finding $z_{\rm int} > 6 \times 10^3$, $7.8 \times 10^4$, and $8.4 \times 10^4$ for models with $n_{\rm int} = 3$, $4$, and $5$, respectively, at 95\% C.L., consistent with earlier studies~\cite{Taule:2022jrz}. Further, since these interactions impact the matter power spectra in the mildly non-linear regime, which is probed by the galaxy full-shape power spectra, we included the BOSS DR12 full-shape spectra data in our analysis. 
The inclusion of full-shape data tightened the constraints on the interaction redshifts to $z_{\rm int} > 7.93 \times 10^3$, $1.28 \times 10^5$, and $1.7 \times 10^5$ for the $n_{\rm int} = 3$, $4$, and $5$ models respectively at 95\% C.L. While the inclusion of FS data slightly reduces the degeneracies of $z_{\rm int}$ with cosmological parameters for the $n_{\rm int} = 3$ case, it relaxes the bounds on the sum of neutrino mass. We obtained $\sum m_\nu < 0.19\,\mathrm{eV}$ for the $n_{\rm int} = 3$ model including the FS data at 95\% C.L., whereas Planck + BAO data provides a tighter constraint of $\sum m_\nu < 0.17\,\mathrm{eV}$. Similar trends in the constraints on the sum of neutrino mass persist for the $n_{\rm int} = 4$ and $5$ models.
% Furthermore, recent findings suggest that the moderately interacting mode of neutrino self-interactions mediated by heavy scalars in the early universe, which corresponds to $n_{\rm int} = 5$ in our parameterization, shows a lack of concordance when considering both Planck and LSS data jointly. Our analysis with galaxy power spectra reveals that an even earlier onset of free-streaming is permitted for this moderately interacting mode.

Having investigated the effects of present LSS data, we then examined the sensitivity of future LSS surveys to the onset of neutrino free-streaming. Using CMB alone, previous studies found that the upcoming CMB-S4 experiment has the potential to constrain the lower bound of the free-streaming redshift to $z_{\rm int} \sim 3 \times 10^5$. Our findings suggest that the Euclid galaxy clustering survey, covering the redshift range $0.7 < z < 2.0$, when combined with Planck and CMB-S4, would be able to constrain the interaction strength up to $z_{\rm int} \sim 10^6$, probing interaction epochs deep into the radiation-dominated era. It will further lower the uncertainty on $\sum m_\nu$, leading to $\sigma(\sum m_\nu) \approx 0.02\,\mathrm{eV}$ with $\sum m_\nu < 0.10\,\mathrm{eV}$ at 68\% C.L. for nearly all cases considered. Additionally, the joint forecast with Planck + CMB-S4 + Euclid would help break the parameter degeneracy for the $n_{\rm int} = 3$ model, which persists even in the present Planck + BAO + FS dataset analysis. In a nutshell, present and future galaxy surveys, combined with CMB missions, play a significant role in shedding light on possible neutrino interactions in the early universe, the sum of the neutrino mass, and major cosmological parameters, taking a step forward in our understanding of the universe and its interplay with this essential particle physics sector.

% The results presented in this chapter point to several directions that warrant further investigation. Since our analysis was conducted using the BOSS DR12 full-shape datasets, it would be intriguing to extend it to the BOSS DR16 full-shape galaxy power spectra, as and when that becomes publicly available. A detailed forecast analysis involving both spectroscopic and photometric galaxy clustering measurements, somewhat in the spirit of~\cite{Baumann:2017gkg}, would be an interesting way forward. Additionally, the study of neutrino interactions requires a robust consideration of all cosmological parameters, particularly the sum of neutrino mass, which remains poorly constrained in the context of the EFT of LSS analysis. While current DESI data releases and the future Euclid survey are expected to provide more precise measurements, they have not yet been analyzed within the EFT of LSS framework, and a comprehensive study of these surveys in conjunction with CMB anisotropy datasets will be crucial for unraveling the full complexity of neutrino interactions.

The constraining power of galaxy redshift surveys is bounded by limitations that are intrinsic to the EFT of LSS approach. The first is the perturbative validity of the one-loop expansion, which breaks down beyond $k_{\rm max} \approx 0.2\,h\,\mathrm{Mpc}^{-1}$. The second is the proliferation of bias and counterterm nuisance parameters that absorb a non-negligible fraction of the cosmological information at precisely the scales where neutrino interaction signatures are most pronounced. The scale-dependent enhancement in the matter power spectrum characteristic of moderately interacting neutrinos peaks at $k \sim 1\text{--}10\,h\,\mathrm{Mpc}^{-1}$, well beyond the perturbative reach of galaxy clustering analyses, while the strongly interacting mode induces correlated shifts in $A_s$ and $n_s$ that are difficult to disentangle from bias degeneracies in spectroscopic surveys alone. Probing these regimes directly requires complementary tracers of post-reionization large-scale structure that are sensitive to smaller scales and higher redshifts than those accessible to galaxy redshift surveys. The Lyman-$\alpha$ forest and 21-cm intensity mapping are natural candidates in this regard, each probing the matter power spectrum across scales $k \sim 0.1\text{--}10\,h\,\mathrm{Mpc}^{-1}$ at redshifts $z \sim 2\text{--}6$, and their cross-correlation further suppresses the dominant systematics of each individual tracer while isolating the shared cosmological signal. It is this observational program that we develop and forecast in the following chapter.

% % ------------------------------------------------------------------

%%%%%%%%%%%%%%%%%%%%%%%%%%%%%%%%%%%%%%%%%%%%%%%%%%%%%%%%%
%% CHAPTER 4: NEUTRINO INTERACTIONS FROM THE LYMAN-ALPHA AND 21-CM CROSS-CORRELATION
%%%%%%%%%%%%%%%%%%%%%%%%%%%%%%%%%%%%%%%%%%%%%%%%%%%%%%%%%
\begin{savequote}[8cm]
  To look out into the universe is to look back into time.
  \qauthor{--- Carl Sagan}
\end{savequote}

\chapter{Neutrino Interactions from the Lyman-$\alpha$- 21-cm Cross-Correlation} \label{chap:lya_21cm}
\minitoc

% %%%%%%%%%%%%%%%%%%%%%%%%%%%%%%%%%%%%%%%%%%%%%%%%%%%%%%%
\section{Introduction}
\label{sec:introduction}
% %%%%%%%%%%%%%%%%%%%%%%%%%%%%%%%%%%%%%%%%%%%%%%%%%%%%%%%%

In the preceding chapter, we demonstrated that galaxy clustering in the mildly non-linear regime, analyzed within the EFT of LSS framework, carries measurable imprints of early-universe neutrino interactions and yields constraints on the onset of neutrino free-streaming. Yet the most distinctive signatures of these interactions, notably the scale-dependent enhancements and suppressions of matter clustering at $k \gtrsim 0.5\,h\,\mathrm{Mpc}^{-1}$, lie beyond the perturbative reach of galaxy redshift surveys. Accessing this regime requires tracers of the matter distribution that are sensitive to smaller scales and higher redshifts than those probed by spectroscopic galaxy catalogs. In this chapter, we establish that the Lyman-$\alpha$ (Ly$\alpha$) forest and 21-cm intensity mapping, individually and in cross-correlation, carry sufficient statistical power to discriminate between qualitatively distinct neutrino interaction scenarios.
As mentioned before, non-standard neutrino self-interactions can dramatically alter the free-streaming behaviour in the early universe.
Typically parameterized by an effective four-fermion operator with a Fermi-like coupling constant $G_{\mathrm{eff}} = g_\nu^2 / m_\phi^2$ (arising from a massive scalar mediator $\phi$), the resulting self-interaction rate scales as $\Gamma_\nu \propto G_{\mathrm{eff}}^2 T_\nu^5$. If these interactions are sufficiently strong, they delay the onset of free-streaming until $\Gamma_\nu \sim H$, suppressing the anisotropic stress. Consequently, matter perturbation growth is enhanced on scales that enter the horizon while neutrinos remain tightly coupled, leaving a distinctive, scale-dependent imprint on cosmological observations~\cite{Cyr-Racine:2013jua, Oldengott:2017fhy, Kreisch:2019yzn,RoyChoudhury:2020dmd, Das:2020xke, Brinckmann:2020bcn, Das:2023npl,Camarena:2023cku}.

Searches for these interaction signatures in CMB anisotropies have revealed a persistent and intriguing bimodality in the posterior of the self-coupling $G_{\mathrm{eff}}$~\cite{Cyr-Racine:2013jua,Kreisch:2019yzn, Das:2020xke,Das:2023npl}. Current data support both a moderately interacting (MI$_\nu$) mode, which largely resembles the Standard Model, and a strongly interacting (SI$_\nu$) mode, where free-streaming is delayed until near matter-radiation equality~\cite{Cyr-Racine:2013jua,Kreisch:2019yzn, Das:2020xke,Das:2023npl}. 
This bimodality persists across the CMB missions, namely, Planck and ACT analyses~\cite{Planck:2018vyg, Das:2023npl}. 
Evidence for the SI$_\nu$ mode was further established when a consistent preference at $\log_{10}(G_{\mathrm{eff}}/\mathrm{MeV}^{-2}) \approx -1.3$ was found in the Baryon Oscillation Spectroscopic Survey (BOSS) DR12 full-shape galaxy power spectrum. This independent detection strongly suggests that the SI$_\nu$ signature is not merely a statistical anomaly within CMB datasets, a conclusion further corroborated by recent Lyman-$\alpha$ and LSS analyses~\cite{Camarena:2023cku, He:2025jwp,Poudou:2025qcx,He:2023oke}.  
Despite these subtle hints, usual joint analyses combining CMB temperature, polarization, and galaxy power spectra disfavor the SI$_\nu$ mode compared to $\Lambda\mathrm{CDM}$, with Bayes factor at odds of $7:10000$~\cite{Camarena:2024daj}. This happens primarily because of the fact that Planck polarization data tightly constrains the primordial amplitude $A_s$, effectively excluding the low values required to accommodate the SI$_\nu$ in cosmology.

The above facts highlights a fundamental observational barrier: suppressed at small scales by Silk damping~\cite{1968ApJ...151..459S}, stand-alone CMB measurements lack sufficient resolving power needed to  constrain neutrino interactions conclusively. Overcoming this requires observational strategies that probe the matter power spectrum at the mildly non-linear regime  directly. 
Neutrino self-interaction signatures are particularly pronounced at galactic and sub-galactic scales: the SI$_\nu$ mode predicts a $30\text{--}40\%$ suppression of matter clustering driven by reduced $A_s$ and $n_s$~\cite{Camarena:2023cku, Camarena:2024daj}, whereas the MI$_\nu$ mode predicts a $10\text{--}15\%$ enhancement at $k \sim 1\text{--}10~h\,\mathrm{Mpc}^{-1}$ due to modes entering the horizon near neutrino self-decoupling~\cite{Camarena:2023cku, He:2023oke}. These features lie precisely in the regime accessible to complementary post-reionization probes, most notably 21-cm intensity mapping and the Lyman-$\alpha$ forest.

As individual probes, both 21-cm and Lyman-$\alpha$ observations hold immense potential to constrain cosmological parameters. The 21-cm hyperfine transition of neutral hydrogen provides a three-dimensional, wide-field map of the matter distribution in the post-reionization intergalactic medium at $z \lesssim 6$~\cite{Pritchard:2008da,Bull:2014rha,Liu:2019jiy,Bharadwaj:2000av,Camera:2015yqa,Villaescusa-Navarro:2014cma}. The integrated 21-cm emission from large cosmological volumes is measured without resolving individual galaxies, enabling efficient wide-field surveys of the matter power spectrum across a broad range of scales and redshifts~\cite{Modi:2019hnu,Sarkar:2016lvb,Libanore:2022ntl,Chakraborty:2020zmx}. Upcoming facilities like the Square Kilometre Array (SKA)~\cite{2015aska.confE..86N,SKA:2018ckk,Weltman:2018zrl} and the proposed Packed Ultrawideband Mapping Array (PUMA)~\cite{CosmicVisions21cm:2018rfq,PUMA:2019jwd,Castorina:2020zhz} aim to map this signal across broad scales and redshifts. The theoretical framework for observing neutrino-induced phase shifts in the 21-cm power spectrum, specifically isolating the contributions from BAO and velocity acoustic oscillations (VAO), has recently been established for the cosmic dawn epoch~\cite{Montefalcone:2025mbg}.  Recent forecasts already show that the Hydrogen Epoch of Reionization Array (HERA)~\cite{DeBoer:2016tnn}, combined with representative future CMB mission like CMB-S4, can break  degeneracies among different parameters for moderate interaction strengths~\cite{Libanore:2025ack}. Complementing this wide-field view, the Lyman-$\alpha$ forest captures small-scale density fluctuations ($k \sim 0.1\text{--}10~h\,\mathrm{Mpc}^{-1}$) via resonant photon absorption by neutral hydrogen along quasar sightlines~\cite{McDonald:2006qs,BOSS:2013rpr,Arinyo-i-Prats:2015vqa,deBelsunce:2024knf}. Indeed, recent analyses of the Lyman-$\alpha$ power spectrum from BOSS DR14 and extended BOSS (eBOSS) quasars have already indicated a $\sim 5\sigma$ preference for delayed neutrino free-streaming~\cite{He:2023oke,He:2025jwp,Baumann:2019keh}.

Despite a certain amount of promise shown by these individual measurements, their full observational potential is yet to be explored in a methodical way. Along with Lyman-$\alpha$ and 21-cm auto-correlations, cross-correlation of these two observations may turn out to be a treasure trove in this direction~\cite{Carucci:2016yzq,CHIME:2023til,Montero-Camacho:2024xvf}. 
% Because 21-cm intensity mapping relies on radio interferometry and the Lyman-$\alpha$ forest on optical spectroscopy, their respective instrumental noises and foreground contaminations are completely statistically independent~\cite{Sarkar:2019yea,Dash:2020yuq,Dash:2020yfq}. Consequently, the cross-power spectrum cleanly isolates the shared cosmological signal while heavily suppressing individual systematic effects. In the context of interacting neutrinos, this cross-correlation retains the distinctive, scale-dependent morphological imprint of delayed free-streaming. Crucially, this imprint differs qualitatively between the SI$_\nu$ and MI$_\nu$ regimes, providing a robust, direct mechanism to distinguish the two modes and break the $G_{\mathrm{eff}}$, $A_s$, and $n_s$ degeneracies that currently limit CMB-only analyses. Notably, these parameter degeneracies have been shown to persist even when galaxy full-shape power spectrum data is included in the analysis, as has been investigated by the present authors~\cite{Pal:2024yom} as well as by some others~\cite{Camarena:2023cku}. In this context, post-Epoch of Reionization (post-EoR) multi-tracer observables emerge as effective probes of the neutrino interaction model. Serving as a comprehensive follow-up to our earlier investigation using CMB and galaxy full-shape  data~\cite{Pal:2024yom}, the present study methodically explores this observational potential of the post-reionization era.
Motivated by these prospects, this work investigates the signatures of early-universe neutrino self-interactions  on post-reionization 21-cm and Lyman-$\alpha$ tracers, forecasting the constraints achievable with next-generation surveys. Modeling the interactions via the standard effective four-fermion parameterization~\cite{Cyr-Racine:2013jua,Kreisch:2019yzn}, we compute the resulting modifications to the auto- and cross-power spectra in the mildly nonlinear regime. We then perform comprehensive Fisher matrix forecasts for SKA1-Mid, PUMA, and a representative future CMB mission based on CMB-S4 specifications~\cite{CMB-S4:2016ple,2017arXiv170602464A}. A central result of our analysis is that the 21-cm--Lyman-$\alpha$ cross-correlation acts as an incredibly robust observable: it decisively breaks the parameter degeneracies that have obscured the nature of BSM neutrino interactions in the CMB only analyses. 
% We demonstrate that for the strongly interacting mode, the inclusion of 21-cm intensity mapping data effectively constrains the interaction coupling strength, tightening marginalized limits by a factor of 12 relative to the CMB-only baseline.  Furthermore, the interaction signature for the moderately interacting mode is shown to be strictly confined to high wave-numbers ($k \gtrsim 1 \, h \, {\rm Mpc}^{-1}$), yielding no observable imprint on primary CMB anisotropies.  High-resolution radio interferometric surveys, particularly PUMA, are thus established as uniquely capable of probing this regime, recovering the underlying cosmological signal and achieving an  enhancement in precision by nearly two orders of magnitude relative to the CMB baseline.  

The chapter is organized as follows. In Sec.~\ref{sec:neutrinos_CPT}, we review the effective four-fermion model for neutrino self-interactions and the modified Boltzmann hierarchy governing their cosmological evolution, including their scale-dependent imprints on the matter power spectrum and CMB anisotropies. In Sec.~\ref{sec:sinu_ly_21}, we describe the theoretical modeling of the Lyman-$\alpha$ and 21-cm auto-power spectra and their cross-correlation as biased tracers of the matter field in redshift space. Sec.~\ref{sec:Noise-modeling} details the instrumental noise models for DESI-like Lyman-$\alpha$ spectroscopy, SKA1-MID in single-dish mode, PUMA in interferometer mode, and CMB-S4. In Sec.~\ref{sec:snr-fisher}, we introduce the signal-to-noise (SNR) ratio framework and Fisher matrix methodology used to forecast joint parameter constraints, present the forecasted constraints for both the $\text{SI}_\nu$ and $\text{MI}_\nu$ scenarios, and provide a comprehensive sensitivity analysis across the full coupling parameter space. We summarize our conclusions in Sec.~\ref{sec:summary}. All Fisher contours derived from standalone radio telescope surveys as well as joint CMB and radio telescope observations are provided in the Appendix~\ref{app:chap4_lya_21cm}.

%%%%%%%%%%%%%%%%%%%%%%%%%%%%%%%%%%%%%%%%%%%%%%%%%%%%%%%%%%%%
\section{Neutrino Self-Interactions in Cosmological Perturbations}
\label{sec:neutrinos_CPT}
%%%%%%%%%%%%%%%%%%%%%%%%%%%%%%%%%%%%%%%%%%%%%%%%%%%%%%%%%%%%
\subsection{Self-Interacting Neutrino Model and Boltzmann Hierarchy}
\label{subsec:sinu_model}
%%%%%%%%%%%%%%%%%%%%%%%%%%%%%%%%%%%%%%%%%%%%%%%%%%%%%%%%%%%%
The impact of delayed neutrino free-streaming is efficiently captured using an effective four-fermion description~\cite{Bialynicka-Birula:1964ddi,Kreisch:2019yzn,Cyr-Racine:2013jua,Camarena:2023cku,Camarena:2024daj,Choudhury:2021dsc,Barenboim:2019tux,RoyChoudhury:2022rva}, in which neutrinos interact universally through a Fermi-like effective coupling constant $G_{\mathrm{eff}}$, leading to an interaction rate, $\Gamma_{\nu} \equiv a G_{\mathrm{eff}}^2 T_{\nu}^5\, ,$\footnote{Note that, this interaction is a particular case of the more generic parameterization used in the previous chapter.}
% \begin{equation}\label{eq:Gamma_nu}
% \Gamma_{\nu} \equiv a G_{\mathrm{eff}}^2 T_{\nu}^5\, ,
% \end{equation}
where $a$ is the  scale factor and $T_{\nu}$ is the background neutrino temperature. The $T_{\nu}^5$ scaling reflects the dimensional structure of the four-fermion operator arising from phase-space factors governing $2 \to 2$ neutrino scattering at finite temperature. This representation can be thought of as arising from a Yukawa-type interaction between neutrinos and a scalar mediator $\phi$ of mass $m_{\phi} \sim \mathcal{O}(\text{MeV})$, through the relation $G_{\mathrm{eff}} = g_{\nu}^2 / m_{\phi}^2$, where $g_{\nu}$ is the neutrino--scalar coupling strength. Since $T_{\nu} \propto a^{-1}$ as the Universe expands, the interaction rate decreases as $\Gamma_{\nu} \propto a^{-4}$, ensuring that neutrino self-decoupling is inevitable for any finite $G_{\mathrm{eff}}$. 

The self-decoupling epoch is defined by $\Gamma_{\nu} \sim H$, which yields a characteristic decoupling temperature $T_{\mathrm{dec}} \sim \left[H(T_{\mathrm{dec}})/G_{\mathrm{eff}}^2\right]^{1/5}$. For the SI$_{\nu}$ mode with $\log_{10}(G_{\mathrm{eff}}/\mathrm{MeV}^{-2}) \approx -1.3$ to $-1.8$, as preferred by CMB and galaxy clustering data~\cite{Das:2023npl,Camarena:2023cku,Camarena:2024daj}, this corresponds to self-decoupling near the matter--radiation equality, eventually delaying free streaming relative to the $\Lambda$CDM predictions, whereas for the MI$_\nu$ mode, relatively weaker coupling results in an earlier self-decoupling deep within the radiation-dominated epoch.  Throughout this work, $G_{\mathrm{eff}}$ is expressed in units of $\mathrm{MeV}^{-2}$, with the standard weak Fermi constant corresponding to $G_{\mathrm{eff}} \sim \mathcal{O}(10^{-11}) \, \mathrm{MeV}^{-2}$. Following previous analyses~\cite{Cyr-Racine:2013jua,He:2023oke,RoyChoudhury:2020dmd,Camarena:2023cku}, we classify the parameter space into two distinct modes:
\begin{equation}
\mathrm{MI}_{\nu}: \quad -5.5 \leq \log_{10}\left(\frac{G_{\mathrm{eff}}}{\mathrm{MeV}^{-2}}\right) \leq -2.5 \, , \quad  \mathrm{SI}_{\nu}: \quad -2.5 < \log_{10}\left(\frac{G_{\mathrm{eff}}}{\mathrm{MeV}^{-2}}\right) \leq 0.5\, ,
\end{equation}
% \begin{equation}
% -2.5 < \log_{10}\left(\frac{G_{\mathrm{eff}}}{\mathrm{MeV}^{-2}}\right) \leq 0.5 \qquad (\mathrm{SI}_{\nu})
% \end{equation}
where the MI$_{\nu}$ mode produces modifications to nonlinear scales $k \gtrsim 0.5 \, h \, \mathrm{Mpc}^{-1}$, while the SI$_{\nu}$ regime induces substantial scale-dependent modifications at both linear and mildly nonlinear scales. We note that while this effective description accurately captures the leading-order effects of delayed free-streaming on cosmological observables, flavor-universal interactions of this form face tight constraints from Big Bang Nucleosynthesis (BBN), supernova cooling, and CMB polarization data~\cite{Das:2020xke}, implying that viable ultraviolet completions likely require non-trivial flavor structures. Nevertheless, we adopt this parameterization as a practical route enabling direct comparison with the existing literature. 

The evolution of neutrino perturbations in the presence of self-interactions is governed by a modified Boltzmann hierarchy incorporating the $\nu\nu \to \nu\nu$ collision term. We expand the neutrino temperature fluctuation in Legendre polynomials as~\cite{Kreisch:2019yzn,Das:2020xke,Camarena:2023cku,Berryman:2022hds,Perez-Castro:2026muj,Whitford:2025dmq}\footnote{The notation is slightly different than the previous description: instead of $\Psi_\ell$, the perturbation to the phase space distribution is defined in terms of a rescaled variable $\nu_\ell$.}:
\begin{equation}
\frac{\delta T_{\nu}}{T_{\nu}}(\mathbf{k}, p, \tau) = \frac{1}{4}\sum_{\ell=0}^{\infty}(-i)^\ell(2\ell+1)\nu_{\ell}(k,p,\tau)\mathcal{L}_{\ell}(\mu)  \, ,
\end{equation}
where $p = |\mathbf{p}|$, $k = |\mathbf{k}|$, and $\mu$ is the cosine of the angle between $\mathbf{k}$ and $\mathbf{p}$. Under the thermal approximation, the collision term at first order for the $\nu\nu \to \nu\nu$ process is:
\begin{equation}\label{eq:collision_term}
C_{\nu}[p] = \frac{G_{\mathrm{eff}}^2 T_{\nu}^6}{4} \frac{\partial \ln f^{(0)}_{\nu}}{\partial \ln p} \sum_{\ell=0}^{\infty}(-i)^\ell(2\ell+1)\nu_{\ell} P_{\ell}(\mu) \left[A\left(\frac{q}{T_{\nu,0}}\right) + B_{\ell}\left(\frac{q}{T_{\nu,0}}\right) - 2D_{\ell}\left(\frac{q}{T_{\nu,0}}\right)\right] \, ,
\end{equation}
where $f^{(0)}_{\nu}$ is the background Fermi--Dirac distribution, $q = ap$ is the comoving momentum, $T_{\nu,0}$ is the present-day neutrino temperature, and $A(x)$, $B_{\ell}(x)$, $D_{\ell}(x)$ encode the angular structure of the collision integrals arising from the matrix element $|\mathcal{M}|^2 = 2G_{\mathrm{eff}}^2(s^2 + t^2 + u^2)$. Here $s,\,t,$ and $u$ are standard Mandelstam variables (see Refs.~\cite{Kreisch:2019yzn,Cyr-Racine:2013jua,RoyChoudhury:2020dmd,Das:2020xke,Camarena:2023cku} for more details). 

Adopting the conformal Newtonian gauge, the Boltzmann hierarchy for massive neutrinos reads:
\begin{align}\label{eq:boltzmann_hierarchy}
\frac{\partial \nu_{\ell}}{\partial \tau} &= -\frac{kq}{\epsilon}\left(\frac{\ell+1}{2\ell+1}\nu_{\ell+1} - \frac{\ell}{2\ell+1}\nu_{\ell-1}\right) + 4\left(\dot{\phi}\delta_{\ell 0} + \frac{k}{3}\frac{\epsilon}{q}\psi\delta_{\ell 1}\right) \nonumber \\
&\quad - \Gamma_{\nu}\frac{f^{(0)}_{\nu}(T_{\nu,0})}{q}\left[A \left(\frac{q}{T_{\nu,0}}\right) + B_{\ell}\left(\frac{q}{T_{\nu,0}}\right) - 2D_{\ell}\left(\frac{q}{T_{\nu,0}}\right)\right]\nu_{\ell}\, ,
\end{align}
where $\phi$ and $\psi$ are the scalar metric perturbations, and the comoving energy is $\epsilon = \sqrt{q^2 + a^2 m_{\nu}^2}$, with $m_{\nu}$ the neutrino mass.\textit{ While we approximated the collision term in the previous chapter by neglecting its full momentum dependence, this analysis incorporates the complete momentum dependency into the collision term in Eq.~\ref{eq:collision_term}.}
% The above hierarchy satisfies both energy and momentum conservation exactly, since the collision terms vanish for $\ell \in \{0, 1\}$ moments. 
% When $\Gamma_{\nu} \gg H$, frequent scatterings damp all multipoles with $\ell \geq 2$, driving $\nu_{\ell \geq 2} \to 0$ so that neutrinos behave as a perfect fluid with vanishing anisotropic stress. This profoundly alters the evolution of the gravitational potentials $\phi$ and $\psi$ and thereby modifies the growth of both photon and dark matter perturbations in a scale-dependent manner.
Eq.~\ref{eq:boltzmann_hierarchy} is implemented in a modified version\footnote{\href{https://github.com/davidcato/class-interacting-neutrinos-PT}{https://github.com/davidcato/class-interacting-neutrinos-PT}} of the Boltzmann solver \texttt{CLASS}~\cite{blas2011cosmic,lesgourgues2011cosmic}, with a tight-coupling approximation employed at early times when $\Gamma_{\nu} > 10^3 H$ to avoid numerical stiffness, matching smoothly onto the full Boltzmann evolution as self-decoupling proceeds.
%%%%%%%%%%%%%%%%%%%%%%%%%%%%%%%%%%%%%%%%%%%%%%%%%%%%%%%%
\subsection{Effects on Cosmological Observables}
\label{subsec:cosmo_observables}

\begin{figure}[t]
\centering
\includegraphics[width=1.0\textwidth]{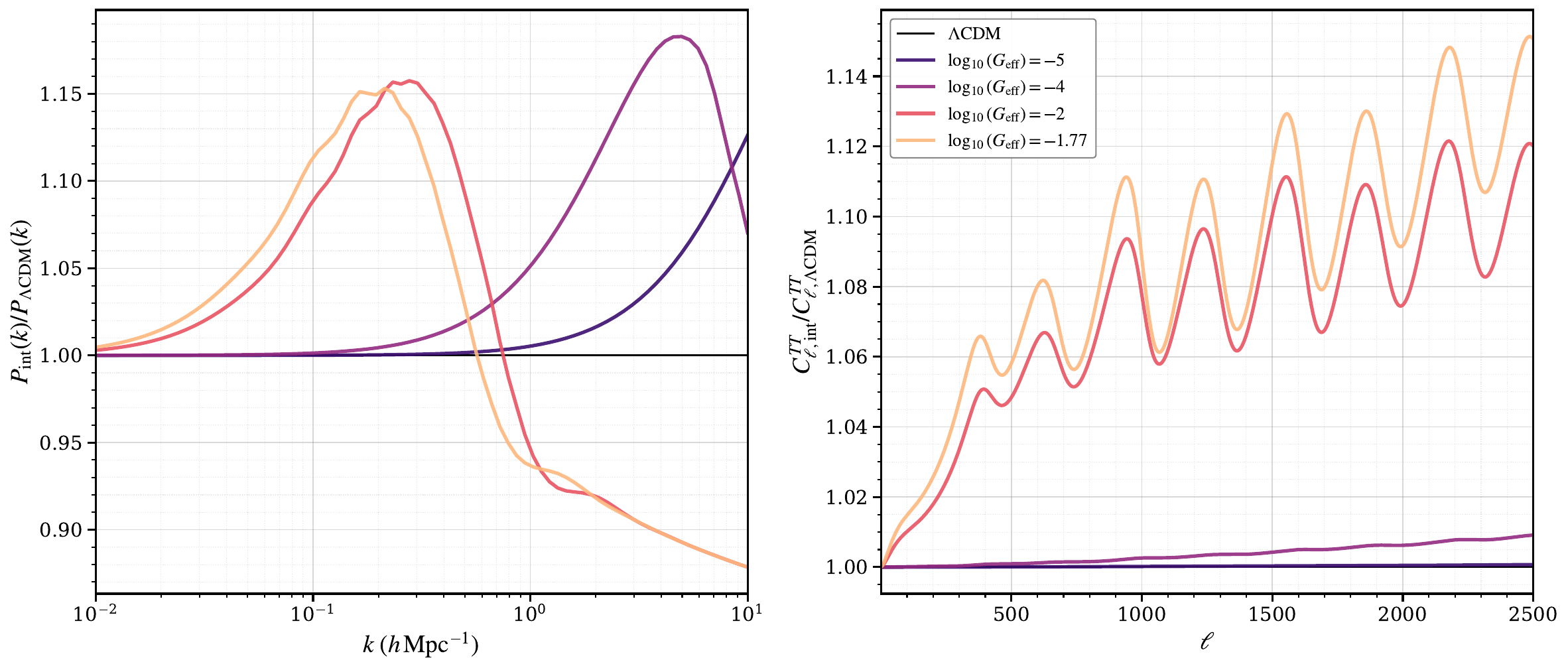}
\caption[Ratio of the self-interacting neutrino model to the standard $\Lambda$CDM baseline for the linear matter power spectrum (\textit{left panel}) and the CMB temperature power spectrum (\textit{right panel})]{\it Ratio of the self-interacting neutrino model to the standard $\Lambda$CDM baseline for the linear matter power spectrum (\textit{left panel}) and the CMB temperature power spectrum (\textit{right panel}). The curves highlight the scale-dependent impact of the effective coupling strength, $G_{\mathrm{eff}}$. Stronger couplings ($\log_{10}(G_{\mathrm{eff}}/\mathrm{MeV}^{-2}) = -1.77, -2$) induce large oscillatory deviations in the CMB and shift the matter power spectrum enhancement to linear/mildly non-linear scales ($k \sim 0.1$--$0.3 \, h \, \mathrm{Mpc}^{-1}$). Conversely, moderate couplings ($\log_{10}(G_{\mathrm{eff}}/\mathrm{MeV}^{-2}) = -4, -5$) leave the CMB spectrum essentially unperturbed while generating a distinct $15$--$18\%$ enhancement at small scales ($k \gtrsim 1 \, h \, \mathrm{Mpc}^{-1}$).}
\label{fig:ratio_ps}
\end{figure}

\subsubsection{Effects on the CMB power spectra}
% \vspace{0.2em}
% \noindent \textbf{Effects on the CMB power spectra}.
In the standard $\Lambda$CDM paradigm, free-streaming neutrinos propagate supersonically following weak-interaction decoupling. This kinematics induces a gravitational drag on the photon–baryon plasma, generating a phase shift in the CMB acoustic peaks toward lower multipoles, $\ell$, a reduction in peak amplitude~\cite{Bashinsky:2003tk}. However, if neutrino free-streaming is delayed via the collisional suppression of higher-order multipoles ($\nu_{\ell \geq 2}$) during the tightly coupled phase, this gravitational drag is effectively nullified for modes entering the horizon prior to neutrino self-decoupling. Consequently, this dynamic results in amplified acoustic peak amplitudes and a compensatory phase shift toward higher $\ell$~\cite{Cyr-Racine:2013jua}.

Phenomenologically, this effect manifests as a diverging oscillatory envelope for stronger coupling regimes ($\log_{10}(G_{\mathrm{eff}}/\mathrm{MeV}^{-2}) \geq -2$), as illustrated in the right panel of Fig.~\ref{fig:ratio_ps}. Additionally, the delayed free-streaming induces a fractional reduction in the photon sound horizon scale, a feature that can theoretically accommodate higher inferred values of the Hubble constant, $H_0$~\cite{Kreisch:2019yzn}. Conversely, for weaker couplings characteristic of the MI$_\nu$ regime ($\log_{10}(G_{\mathrm{eff}}/\mathrm{MeV}^{-2}) \leq -4$), the resulting CMB temperature spectra remain virtually indistinguishable from the baseline $\Lambda$CDM predictions. Despite its potential to alleviate the $H_0$ tension, high-precision CMB polarization data severely restrict this theoretical parameter space. Specifically, the strongly interacting (SI$_\nu$) mode necessitates anomalously low values for the primordial scalar amplitude, $\ln(10^{10}A_s)$. Such suppressed values are heavily disfavored by Planck limits ($10^9 A_s e^{-2\tau} \lesssim 1.85$). This stringent parameter requirement constitutes the primary observational tension currently challenging the viability of the SI$_\nu$ model~\cite{Planck:2018vyg, Camarena:2024daj}.

% \vspace{0.2em}
\subsubsection{Effects on the matter power spectrum}
% \noindent \textbf{Effects on the matter power spectrum}.
The SI$_{\nu}$ mode, constrained by the necessary reductions in $\ln(10^{10}A_{s})$ and the scalar spectral index $n_{s}$, yields a matter power spectrum that is suppressed by over 30\% at galactic scales ($k \sim 1 \, h \, \mathrm{Mpc}^{-1}$) and by more than 40\% at sub-galactic scales ($k \gtrsim 10 \, h \, \mathrm{Mpc}^{-1}$), while retaining a marginal enhancement bump near $k \approx 0.1 \, h \, \mathrm{Mpc}^{-1}$~\cite{Camarena:2023cku}. This overall morphological structure exhibits remarkable consistency across both CMB-based fits and independent galaxy power spectrum analyses, suggesting a self-consistent cosmological picture~\cite{Camarena:2023cku, Camarena:2024daj}. 

In contrast, the MI$_\nu$ mode predicts a 10--15\% enhancement in the matter power spectrum at intermediate scales ($k \sim 1\text{--}10 \, \mathrm{Mpc}^{-1}$) without necessitating any shifts in $\ln(10^{10}A_{\mathrm{s}})$ or $n_{\mathrm{s}}$~\cite{He:2023oke}. As shown in Fig.~\ref{fig:ratio_ps}, these moderate couplings completely decouple the small-scale matter enhancement from the CMB, evading the stringent Planck polarization constraints that plague the SI$_\nu$ model. This provides a qualitatively distinct and readily detectable signal for surveys targeting small-scale structure, notably post-reionization 21-cm and Lyman-$\alpha$ observations. Crucially, accurately modeling these scales requires a robust treatment of massive neutrinos. The finite neutrino mass ($\sum m_{\nu} = 0.06 \, eV$) introduces an independent scale-dependent suppression of approximately $8 \, \Omega_{\nu}/\Omega_{m}$ for $k \gtrsim k_{\mathrm{fs}}^{\nu}$~\cite{Lesgourgues:2006nd, Planck:2018vyg}, where $\Omega_{\nu}$ is the neutrino energy density. Disentangling the signatures of finite mass from those of self-interactions
% necessitates solving the full momentum-dependent Boltzmann hierarchy rather than relying on the massless limit approximations. This 
highlights the need of small-scale tracers like 21-cm intensity mapping and the Lyman-$\alpha$ forest, which distinctly probe the high-k domain~\cite{He:2023oke, He:2025jwp,Parashari:2026dxo}

%%%%%%%%%%%%%%%%%%%%%%%%%%%%%%%%%%%%%%%%%%%%%%%%%%%%%%%%%%%%%%%%%%%
\section{Modeling the Lyman-$\alpha$ and 21-cm Power Spectra}
\label{sec:sinu_ly_21}
%%%%%%%%%%%%%%%%%%%%%%%%%%%%%%%%%%%%%%%%%%%%%%%%%%%%%%%%%%%%%%%%%%%

In this section, we outline the theoretical modeling of the Lyman-$\alpha$ and 21-cm power spectra utilized in our forecast analysis. The presence of neutrino self-interactions in the early universe alters the neutrino decoupling and consequently inhibit scale-dependent matter power spectrum~\cite{Kreisch:2019yzn, Cyr-Racine:2013jua}. 
In the post-reionization epoch (\textit{i.e.} $z \lesssim 6$), these scale-dependent modifications can be robustly probed using the Lyman-$\alpha$ forest and 21-cm intensity mapping, modeled as biased tracers of the underlying dark matter field in redshift space.
\vspace{-0.3cm}
%%%%%%%%%%%%%%%%%%%%%%%%%%%%%%%%%%%%%%%%%%%%%%%%%%%%%%%%%%%%%%%%%%%
\subsection{Lyman-$\alpha$ Power Spectrum}
\label{subsec:ly}
%%%%%%%%%%%%%%%%%%%%%%%%%%%%%%%%%%%%%%%%%%%%%%%%%%%%%%%%%%%%%%%%%%%

The 3D Lyman-$\alpha$ flux power spectrum is a biased tracer of the underlying total matter power spectrum. In the mildly non-linear regime, it can be modeled using the Kaiser approximation for linear redshift space distortions~\cite{Kaiser:1987qv}, supplemented by a phenomenological damping factor to account for the Finger-of-God effect~\cite{Peebles:1980yev,Hikage:2015wfa,BaleatoLizancos:2025wdg}. 

The FoG effect arises from the random, non-linear peculiar velocity dispersion of intergalactic medium gas inside virialized structures. This thermal and virial motion kinematically smears the clustering signal along the line of sight, leading to a suppression of power at small scales~\cite{Jackson:1971sky}. As neutrino self-interactions predominantly modify the power spectrum at higher wavenumbers ($k \gtrsim 0.1 \, h \, \mathrm{Mpc}^{-1}$), accurately modeling the FoG damping is crucial to avoid degeneracies between the cosmological signal and non-linear astrophysical velocity effects. Incorporating both the linear RSD and the non-linear FoG damping, the 3D flux power spectrum is expressed as:
\begin{equation}
    P_F^{\mathrm{3D}}(\boldsymbol{k},z) = b_F^2\left(1+\beta_F\mu^2\right)^2 P_{\mathrm{m}}(k,z) e^{-k^2 \mu^2 \sigma_{v,F}^2}\, ,
\end{equation}
where $\mu \equiv k_{\parallel}/k$, $\sigma_{v,F}$ characterizes the non-linear velocity dispersion along the line of sight, and we utilize the approximate fitting forms for the flux bias, $b_F$, the linear RSD parameter, $\beta_F$, and FoG damping parameter $\sigma_{v,F}$ from \cite{Arinyo-i-Prats:2015vqa}, alongside the redshift extension factor provided in \cite{BOSS:2013rpr}. This term will essentially represent the contribution from cosmic variance--the two-point correlator of the Lyman-$\alpha$ flux fluctuations $\langle\delta_F\delta_F^*\rangle$ in Fourier space in the covariance matrix. 

The total observed power spectrum, $P_F^{\mathrm{T}}(\boldsymbol{k},z)$, is decomposed into the sum of three distinct components~\cite{McDonald:2006qs}:
\begin{equation}
    P_F^{\mathrm{T}}(\boldsymbol{k},z) = P_F^{\mathrm{3D}}(\boldsymbol{k},z) + P_F^{\mathrm{1D}}(k_{\parallel},z)P_w^{\mathrm{2D}}(z) + P_N^{\mathrm{eff}}(z)\, .
\end{equation}
The second term encapsulates the aliasing noise originating from the sparse sampling of quasars, where $P_F^{\mathrm{1D}}(k_{\parallel},z)$ is the 1D flux power spectrum measured along the line of sight, and $P_w^{\mathrm{2D}}(z)$ accounts for the spatial weights in the transverse direction, computed according to the analytic pipeline in \cite{McDonald:2006qs}. The third term, $P_N^{\mathrm{eff}}(z)$, represents the effective spectrographic instrumental noise. We have discussed in detail about the noise modeling in Sec.~\ref{subsec:lyman-alpha-noise}.
\vspace{-0.3cm}
%%%%%%%%%%%%%%%%%%%%%%%%%%%%%%%%%%%%%%%%%%%%%%%%%%%%%%%%%%%%%%%%%%%
\subsection{21-cm Power Spectrum}
\label{subsec:21}
%%%%%%%%%%%%%%%%%%%%%%%%%%%%%%%%%%%%%%%%%%%%%%%%%%%%%%%%%%%%%%%%%%%
In the post-EoR, the 3D power spectrum of the 21-cm fluctuations traces the aggregate neutral hydrogen emission. Including the aforementioned Kaiser RSD and FoG effects, it is expressed as:
\begin{equation}
    P_{21}^{\mathrm{3D}}(\boldsymbol{k},z) = \bar{T}(z)^2 b_{\mathrm{HI}}^2(k,z) \left(1+\beta_{\mathrm{HI}}\mu^2\right)^2 P_{\mathrm{m}}(k,z) D_{\mathrm{FoG}}(k_{\parallel}, \sigma_{v,21})\, ,
\end{equation}
with the global 21-cm brightness temperature, $\bar{T}(z)$, given by:
\begin{equation}\label{eq:Tbar}
    \bar{T}(z) = 188\,\frac{h}{E(z)}\,\Omega_{\rm HI}(z)\,(1+z)^2\;\rm mK \, ,
\end{equation}
where $E(z) = H(z)/H_0$ and $\Omega_{\rm HI}(z) = 4\times 10^{-4}(1+z)^{0.6}$ is the HI density parameter. 

At mildly non-linear scales, the spatial distribution of HI is governed by a scale-dependent, complex bias. We approximate the non-linear HI bias function analytically as a mixed polynomial following~\cite{Sarkar:2016lvb}:
\begin{equation}
    b_{\mathrm{HI}}(k,z) = \sum_{m=0}^4\sum_{n=0}^2 c(m,n)k^mz^n\, .
\end{equation}
Regarding its domain of validity, the coefficients $c(m,n)$ derived from baseline hydrodynamical simulations~\cite{Sarkar:2016lvb} yield a $b_{\mathrm{HI}}(k,z)$ that is robustly scale-independent at linear scales ($k \lesssim 0.1 \, \mathrm{Mpc}^{-1}$), but exhibits significant complex stochasticity at highly non-linear scales. The underlying simulations assume a minimum halo mass of $10^9 M_{\odot}$, which accurately captures the HI distribution at $z \leq 3.5$ but may slightly underestimate low-mass halo contributions at higher redshifts. The best-fit values of the polynomial coefficients are listed below, as obtained by \cite{Sarkar:2016lvb}:
\begin{equation}
    c(m,n)\times10^{-2}=\begin{pmatrix} $65.31$ & $25.19$ & $1.963$ \\ $-60.74$ & $18.56$ & $1.806$ \\ $33.54$ & $-17.38$ & $1.618$ \\ $-5.129$ & $3.247$ & $-0.3803$ \\ $0.2773$ & $-0.1899$ & $0.02435$ \end{pmatrix}\:,
\end{equation}
where the rows correspond to $0<m<4$ and the columns correspond to $0<n<2$, and the associated $1\sigma$ errors are $\lesssim10\%$. These fitting forms hold for $k\lesssim20\:h/\textrm{Mpc}$ across the redshift range $z\sim2-6$.

For the RSD, N-body simulations indicate that a Lorentzian damping profile, $D_{\mathrm{FoG}} = (1 + k_{\parallel}^2 \sigma_{v,21}^2 / 2)^{-1}$, provides a statistically superior fit compared to a standard Gaussian. The pairwise velocity dispersion, $\sigma_{v,21}$, must incorporate intra-halo kinematics to accurately capture FoG suppression at $z \lesssim 6$. Its redshift evolution is well-described by the empirical fitting function~\cite{Sarkar:2018gcb}:
\begin{equation}
    \sigma_{v,21}(z) = \sigma_{v,0} (1 + z)^{-m} \exp\left[ - \left( \frac{z}{z_p} \right)^2 \right]
\end{equation}
where $\sigma_{v,0}=11\,{\rm Mpc}$, $m=-1.9$, and $z_p=11$ are fitting parameters dependent on the specific HI mass assignment scheme.

%%%%%%%%%%%%%%%%%%%%%%%%%%%%%%%%%%%%%%%%%%%%%%%%%%%%%%%%%%%%%%%%%%%
\subsection{Lyman-$\alpha$--21-cm Cross-Power Spectrum}
\label{subsec:cross}
%%%%%%%%%%%%%%%%%%%%%%%%%%%%%%%%%%%%%%%%%%%%%%%%%%%%%%%%%%%%%%%%%%%
Extracting robust cosmological constraints from high-redshift auto-spectra often requires marginalizing over complex astrophysical biases and tracer-specific foregrounds. Cross-correlating the Lyman-$\alpha$ forest with 21-cm intensity mapping inherently mitigates both issues. Because the signals are acquired through completely independent observational channels, their instrumental systematics and primary foregrounds are statistically uncorrelated~\cite{Sarkar:2019yea, Dash:2020yuq,Sarkar:2018vyh,Pal:2016icc,2011MNRAS.410.1130G}
Furthermore, because these two observables trace the underlying dark matter distribution through different physical environments and bias mechanisms, their cross-spectrum helps break degeneracies between astrophysical effects and the amplitude of matter fluctuations. This makes the cross-correlation an exceptionally clean probe for isolating the pristine cosmological signal.

The cross-spectrum of Lyman-$\alpha$ and 21-cm, in the post-EoR, is given by:
\begin{equation}\label{eq:cross_spectra}
    P_{21,F}(\boldsymbol{k},z) = \bar{T}(z) b_F b_{\mathrm{HI}} \left(1+\beta_F\mu^2\right) \left(1+\beta_{\mathrm{HI}}\mu^2\right) P_{\mathrm{m}}(k,z) e^{-k^2 \mu^2 {\sigma_{v,F}^2}}\, .
\end{equation}
Since we are unaware of any FoG modeling for the cross-spectrum, we consider the FoG parameters to be the same as the one considered for Lyman-$\alpha$ auto-spectrum.

% As illustrated in Fig.~\ref{fig:ratio_ps},
The ratio of the self-interacting neutrino model to the standard $\Lambda$CDM model for the matter power spectra, the cross-spectrum reveals distinct, scale-dependent enhancements. For models within the SI$_\nu$ regime, the cross-spectrum exhibits a pronounced clustering enhancement at $k \sim 0.2-1.0 \ h \, \mathrm{Mpc}^{-1}$, followed by a sharp suppression at highly non-linear scales. In contrast, the MI$_\nu$ regime broadens and suppresses this signature. Because the specific shape and scale of these features are exquisitely sensitive to $G_{\rm eff}$, the cross-spectrum serves as a powerful tool to break parameter degeneracies between neutrino interactions and standard cosmic structure growth.

%%%%%%%%%%%%%%%%%%%%%%%%%%%%%%%%%%%%%%%%%%%%%%%%%%%%%%%%%%%%
\section{Survey Specifications and Noise Modeling}
\label{sec:Noise-modeling}
%%%%%%%%%%%%%%%%%%%%%%%%%%%%%%%%%%%%%%%%%%%%%%%%%%%%%%%%%%%%

Accurate forecasts of the statistical power of future surveys require careful treatment of the noise contributions to each power spectrum measurement. In this work, we consider three observables: the Lyman-$\alpha$ forest auto-power spectrum, the 21\,cm intensity mapping auto-power spectrum, and their cross-power spectrum. Each observable has a distinct noise budget, arising from the different physical and instrumental properties of the corresponding survey. Below we describe the noise model adopted for each, and specify the instrumental configurations assumed for the DESI-like spectroscopic survey, the PUMA interferometer, and the SKA-Mid single-dish telescope as well as noise configuration for CMB-S4.

%%%%%%%%%%%%%%%%%%%%%%%%%%%%%%%%%%%%%%%%%%%%%%%%%%%%%%%%%%%%
\subsection{Radio Interferometry: SKA1-Mid and PUMA}
\label{subsec:21cm-noise}
%%%%%%%%%%%%%%%%%%%%%%%%%%%%%%%%%%%%%%%%%%%%%%%%%%%%%%%%%%%%
% The 21\,cm intensity mapping signal is the brightness temperature fluctuation of neutral hydrogen emission integrated along the line of sight within a voxel of the sky map. 
The total noise in the 21\,cm auto-power spectrum receives contributions from both thermal noise in the receiver and Poisson shot noise arising from the discrete nature of the HI source distribution. The total noise power spectrum is~\cite{Bull:2014rha,Castorina:2016bfm,Karagiannis:2020dpq,Jolicoeur:2020eup,Aharonian:2013av,Bonaldi:2025gpa}
\begin{equation}
    N_{21}(k, \mu, z) = N_{\rm thermal}(k, \mu, z) + \bar{T}^2(z)\,P_{\rm shot}(z),
\end{equation}
where $\bar{T}(z)$ is the sky-averaged HI brightness temperature defined in Eq.~\ref{eq:Tbar} and $P_{\rm shot}(z)$ is the Poisson shot noise in $({\rm Mpc}/h)^3$. 
Both $P_{\rm shot}(z)$ and the HI bias $b_{\rm HI}(z, k)$ are taken from the tabulation ~\cite{Castorina:2016bfm}, interpolated as smooth functions of redshift. The two-dimensional nature of the noise, however, depends on whether the instrument operates in interferometer mode or single-dish mode, and these two cases are treated separately below.
%%%%%%%%%%%%%%%%%%%%%%%%%%%%%%%%%%%%%%%%%%%%%%%%%%%%%%%%%%%%
\subsubsection{PUMA (Interferometer Mode)}
%%%%%%%%%%%%%%%%%%%%%%%%%%%%%%%%%%%%%%%%%%%%%%%%%%%%%%%%%%%%
The proposed design for PUMA utilizes a densely packed hexagonal grid of dishes, operating across a frequency band of 200–1100 MHz. This configuration allows PUMA to map the Universe over a redshift window of approximately $0.3<z<6$~\cite{CosmicVisions21cm:2018rfq}.
In interferometer mode, the instrument records the complex visibilities by cross-correlating pairs of antenna elements. The resulting thermal noise in the reconstructed power spectrum is dictated by the array's baseline density distribution, which governs the number of independent measurements contributing to each transverse Fourier mode. For a baseline $\mathbf{u}$ in the image plane, the effective number density of baselines is $n(u)$, where $u = |\mathbf{u}|$. For a specific transverse wavenumber $k_\perp$, the corresponding baseline length is $u = k_\perp \chi(z)/(2\pi)$, where $\chi(z)$ is the comoving angular diameter distance. The thermal noise power spectrum in the interferometer mode is given by~\cite{Karagiannis:2020dpq,Jolicoeur:2020eup}
\begin{equation}
    N_{\rm thermal}^{\rm IF}(k_\perp, z) = T_{\rm sys}^2(z)\,\frac{\chi^2(z)\,y(z)}{t_{\rm int}} \cdot \frac{\lambda^4(z)}{A_e^2} \cdot \frac{1}{2\,n(u, z)} \cdot \frac{S_{\rm area}}{\theta_{\rm FOV}(z)^2},
\end{equation}
where $\lambda(z) = 0.21(1+z)\,\rm m$ is the observed wavelength of the 21-cm line, $A_e = (\pi/4)D^2\eta$ is the effective collecting area of a single dish of physical diameter $D$ and aperture efficiency $\eta$, $t_{\rm int}$ is the total on-sky integration time, $S_{\rm area}$ is the survey solid angle, and $\theta_{\rm FOV}(z) = 1.22 \,\lambda(z)/D_{\rm Dish}$ is the primary beam's field of view. The cosmological conversion factor $y(z) = c(1+z)^2/(\nu_{21}H(z))$ translates a frequency bandwidth into a comoving line-of-sight depth. Additionally, the factor of 2 in the denominator accounts for the two polarization channels measured by each antenna element.

The baseline density $n(u, z)$ captures the specific array layout and determines the noise dependence on transverse scales. For a hexagonally close-packed array with $N_{\rm side}$ dishes per side, each of diameter $D$, the baseline density is well described by the empirical fitting function~\cite{CosmicVisions21cm:2018rfq,PUMA:2019jwd}
\begin{equation}
    n(u) = n_0\,\frac{a + b\,\tilde{u}}{1 + B\,\tilde{u}^{\,C}} \exp\!\left(-\tilde{u}^{\,D}\right), \qquad \tilde{u} = \frac{u}{N_{\rm side}\,D}, \qquad n_0 = \left(\frac{N_{\rm side}}{D}\right)^2,
\end{equation}
where the coefficients $(a, b, B, C, D)$ take different values for square-packed and hexagonally close-packed layouts. For PUMA's hexagonal packing, we adopt the fitted values $a = 0.5698$, $b = -0.5274$, $B = 0.8358$, $C = 1.6635$, $D = 7.3178$.

The system temperature entering the noise expression is
\begin{equation}
    T_{\rm sys}(z) = T_{\rm sky}(\nu) + T_{\rm scope},
\end{equation}
where the sky temperature is dominated by Galactic synchrotron emission, modeled by the power-law relation $T_{\rm sky}(\nu) = 25(\nu/400\,{\rm MHz})^{-2.75} + 2.75\,\rm K$. The receiver contribution, $T_{\rm scope} = T_{\rm ampl}/\eta_{\rm feed}^2 + T_{\rm ground}(1 - \eta_{\rm feed})/\eta_{\rm feed}$, incorporates both the amplifier noise temperature $T_{\rm ampl}$ and the ground spillover, which is defined by the feed efficiency $\eta_{\rm feed}$.

In interferometer mode, only a finite range of transverse wavenumbers is accessible, set by the minimum and maximum baselines of the array. Modes outside the range $k_{\min} = 0.01\,h\,{\rm Mpc}^{-1}$ and $k_{\max} = 2\,h\,{\rm Mpc}^{-1}$ are excluded from the Fisher analysis.
The instrumental specifications adopted for PUMA in this work are summarized in Table~\ref{tab:puma_specs}.

\begin{table}[h]
    \centering
    \renewcommand{\arraystretch}{1.3}
    \begin{tabular}{lc}
        \hline\hline
        Parameter & Value \\
        \hline
        Operating mode & Interferometer (hexagonal close-pack) \\
        Number of dishes per side, $N_{\rm side}$ & 256 \\
        Dish diameter, $D$ & 6\,m \\
        Aperture efficiency, $\eta$ & 0.7 \\
        Integration time, $t_{\rm int}$ & 5\,yr \\
        Sky fraction, $f_{\rm sky}$ & 0.5 \\
        Amplifier temperature, $T_{\rm ampl}$ & 50\,K \\
        Ground temperature, $T_{\rm ground}$ & 300\,K \\
        \hline\hline
    \end{tabular}
    \caption{\it Instrumental specifications for the PUMA interferometer configuration adopted in this work.}
    \label{tab:puma_specs}
\end{table}
\vspace{-0.3cm}
%%%%%%%%%%%%%%%%%%%%%%%%%%%%%%%%%%%%%%%%%%%%%%%%%%%%%%%%%%%%
\subsubsection{SKA1-Mid (Single-Dish Mode)}
%%%%%%%%%%%%%%%%%%%%%%%%%%%%%%%%%%%%%%%%%%%%%%%%%%%%%%%%%%%%
The SKA1-Mid survey is intended to operate in single-dish (SD) mode across two primary frequency bands: Band 1 spanning $0.35<z<3.05$, and Band 2 spanning $0.10<z<0.49$ \cite{SKA:2018ckk,Jolicoeur:2020eup}. In single-dish mode, each dish operates independently as a total-power radiometer, mapping the sky by scanning across it. The individual maps from all dishes are subsequently co-added, reducing the thermal noise by a factor $\sqrt{N_{\rm dish}}$ relative to a single dish. Unlike the interferometer case, the thermal noise in single-dish mode is approximately isotropic in Fourier space to leading order, since there is no baseline density weighting by transverse scale. The thermal noise power spectrum is~\cite{Bull:2014rha,Karagiannis:2020dpq}
\begin{equation}
    N_{\rm thermal}^{\rm SD}(z) = \frac{T_{\rm sys}^2(z)\,\chi^2(z)\,y(z)\,S_{\rm area}}{2\,N_{\rm dish}\,t_{\rm int}},
\end{equation}
where $N_{\rm dish}$ is the total number of dishes, $t_{\rm int}$ is the total survey integration time, and the factor of 2 again accounts for dual-polarization measurements. The system temperature retains the same form as in the interferometer case, with $T_{\rm sys} = T_{\rm sky}(\nu) + T_{\rm rx}$, where $T_{\rm rx}$ is the receiver noise temperature of each dish.

The angular resolution of a single dish sets an upper limit on the accessible transverse wavenumbers. Modes with $k_\perp$ beyond the beam scale are exponentially suppressed in sensitivity. Rather than multiplying the noise expression by an explicit beam window function, we follow the approach of imposing sharp cuts on the accessible transverse scale range~\cite{Bull:2014rha}, where we set $k_{\rm min}=0.01 \, h\,{\rm Mpc}^{-1}$ and $k_{\rm max}= 2 \, h\, {\rm Mpc}^{-1}$ as like PUMA.
All modes with $k_\perp$ outside this range are excluded from the Fisher analysis. The SKA-Mid Band~1 specifications adopted in this work are given in Table~\ref{tab:ska_specs}.

\begin{table}[h]
    \centering
    \renewcommand{\arraystretch}{1.3}
    \begin{tabular}{lc}
        \hline\hline
        Parameter & Value \\
        \hline
        Operating mode & Single dish \\
        Number of dishes, $N_{\rm dish}$ & 197 \\
        Dish diameter, $D_{\rm dish}$ & 15\,m \\
        Survey area, $S_{\rm area}$ & 20\,000\,deg$^2$ \\
        Total integration time, $t_{\rm int}$ & 10\,000\,hr \\
        Receiver temperature, $T_{\rm rx}$ & 20\,K \\
        Aperture efficiency, $\eta$ & 1.0 \\
        \hline\hline
    \end{tabular}
    \caption{\it Instrumental specifications for the SKA-Mid Band~1 single-dish configuration adopted in this work.}
    \label{tab:ska_specs}
\end{table}
\vspace{-0.3cm}
%%%%%%%%%%%%%%%%%%%%%%%%%%%%%%%%%%%%%%%%%%%%%%%%%%%%%%%%%%%%
\subsection{Optical Surveys: Desi-like Ly\texorpdfstring{$\alpha$}{alpha} Noise}
\label{subsec:lyman-alpha-noise}
%%%%%%%%%%%%%%%%%%%%%%%%%%%%%%%%%%%%%%%%%%%%%%%%%%%%%%%%%%%%
The noise in the Lyman-$\alpha$ forest three-dimensional power spectrum arises from two physically distinct sources. The first is the finite signal-to-noise ratio of individual quasar spectra, which sets a per-pixel noise floor that depends on the apparent magnitude of the background quasar, the spectrograph resolution, and the pixel width. The second is the discrete sampling of the flux field along lines of sight, which introduces an aliasing contribution whose amplitude is set by the one-dimensional power spectrum and the effective surface density of quasar lines of sight.

Following the optimal weighting framework of \cite{McDonald:2006qs,DESI:2024lzq,DESI:2024lzq,DESI:2023pir}, the total observed power in a given Fourier mode $(k, \mu)$ can be written as
\begin{equation}
    P_{\rm obs}(k, \mu) = P_F(k, \mu)\,W^2(k_\parallel) + P_{\rm alias}(k, \mu) + P_N(k, \mu),
\end{equation}
where $P_F(k,\mu)$ is the underlying Lyman-$\alpha$ flux power spectrum, $W(k_\parallel)$ is the spectral smoothing kernel, $P_{\rm alias}$ captures the aliasing contribution from the discrete line-of-sight distribution, and $P_N$ is the effective three-dimensional noise power arising from photon noise in the quasar spectra.

The smoothing kernel encodes both the pixelization of the spectrum and the finite spectral resolution of the spectrograph. For a pixel of width $\Delta v$ in km\,s$^{-1}$ and a Gaussian resolution kernel with one-dimensional width $\sigma_r$, the combined kernel takes the form
\begin{equation}
    W(k_\parallel) = \frac{\sin(k_\parallel \Delta v / 2)}{k_\parallel \Delta v / 2} \exp\!\left(-\frac{k_\parallel^2 \sigma_r^2}{2}\right),
\end{equation}
where the sinc factor arises from the finite pixel width and the Gaussian factor suppresses power on scales smaller than the resolution element. Both $\Delta v$ and $\sigma_r$ are specified in velocity units and depend on the observed wavelength and the spectrograph configuration.

The aliasing term arises because the three-dimensional Lyman-$\alpha$ flux field is only sampled along discrete quasar lines of sight. A mode with non-zero transverse wavenumber $k_\perp$ receives a spurious contribution from the one-dimensional power spectrum $P_{\rm 1D}(k_\parallel)$ along each line of sight. In the language of \cite{McDonald:2006qs}, this aliasing power is
\begin{equation}
    P_{\rm alias}(k, \mu) = \frac{\mathcal{I}_2}{\mathcal{I}_1^2\, L_F}\, P_{\rm 1D}(k_\parallel),
\end{equation}
where $L_F$ is the comoving length of the Lyman-$\alpha$ forest along the line of sight, and the integrals $\mathcal{I}_1$ and $\mathcal{I}_2$ over the quasar luminosity function are
\begin{align}
    \mathcal{I}_1 &= \int dm\, \frac{dn}{dm}(z)\, w(m), \\
    \mathcal{I}_2 &= \int dm\, \frac{dn}{dm}(z)\, w^2(m).
\end{align}
Here $dn/(dm)$(z) is the quasar number density per unit apparent magnitude, and $w(m)$ is the optimal weight assigned to quasars of apparent magnitude $m$. These weights balance the signal contribution against the noise variance and are determined iteratively, converging after a small number of iterations.

The effective three-dimensional noise power associated with photon noise in the spectra is
\begin{equation}
    P_N(k_\parallel) = \frac{\Delta v\,\mathcal{I}_3}{\mathcal{I}_1^2\, L_F},
\end{equation}
where the third luminosity-function integral is
\begin{equation}
    \mathcal{I}_3 = \int dm\, \frac{dn}{dm}(z)\, w^2(m)\, \sigma_N^2(m),
\end{equation}
and $\sigma_N^2(m)$ is the dimensionless pixel noise variance for a quasar of apparent magnitude $m$. This quantity is obtained from pre-computed signal-to-noise tables generated using the DESI instrument model. For a quasar of $r$-band magnitude $m$ observed at wavelength $\lambda_{\rm obs}$ with redshift $z_q$, the noise RMS per pixel of width $\Delta\lambda$ is
\begin{equation}
    \sigma_N(m, z_q, \lambda_{\rm obs}) = \frac{1}{(S/N)_{\rm pix}(m, z_q, \lambda_{\rm obs})},
\end{equation}
where the per-pixel signal-to-noise is related to the tabulated value via
\begin{equation}
    (S/N)_{\rm pix} = (S/N)_{\rm file} \cdot \sqrt{\Delta\lambda} \cdot \sqrt{\frac{N_{\rm exp}}{N_{\rm exp,\,file}}},
\end{equation}
with $(S/N)_{\rm file}$ computed for $N_{\rm exp,\,file} = 4$ exposures of $t_{\rm exp} = 4000\,\rm s$ each\footnote{The noise spectra for the Lyman-$\alpha$ auto and cross spectrum have been calculated using \href{https://github.com/igmhub/lyaforecast}{https://github.com/igmhub/lyaforecast}.}. If the quasar is brighter than the faintest magnitude tabulated in the files, the noise is evaluated at the file minimum; if it lies outside the tabulated redshift range, a large noise value is returned, effectively removing that quasar from the analysis. The total observed power entering the variance calculation is therefore
\begin{equation}
    P_{\rm tot}(k, \mu) = P_F(k, \mu)\,W^2(k_\parallel) + \frac{\mathcal{I}_2}{\mathcal{I}_1^2 L_F}\,P_{\rm 1D}(k_\parallel) + \frac{\Delta v\,\mathcal{I}_3}{\mathcal{I}_1^2 L_F}.
\end{equation}
Under the Gaussian approximation, the variance of the three-dimensional power spectrum estimator in a mode volume element $\Delta k\,\Delta\mu$ within a survey of comoving volume $V$ is
\begin{equation}
    \sigma^2_P(k, \mu) = \frac{2\,P_{\rm tot}^2(k, \mu)}{N_{\rm modes}}, \qquad N_{\rm modes} = \frac{V\,k^2\,\Delta k\,\Delta\mu}{2\pi^2}.
\end{equation}
The total Lyman-$\alpha$ power entering the cross-variance is expressed in comoving units via the Jacobian relation
\begin{equation}
    P_{\rm tot}^F(k,\mu)\bigl[({\rm Mpc}/h)^3\bigr] = P_{\rm tot}^F(k,\mu)\bigl[{\rm deg}^2\,{\rm km\,s}^{-1}\bigr] \cdot \frac{d_H^2(z)}{d_\parallel(z)},
\end{equation}
where $d_H(z)$ is the comoving angular diameter distance per degree in units of $h^{-1}$\,Mpc and $d_\parallel(z)$ is the comoving distance per unit velocity in $(h^{-1}\,{\rm Mpc})\,(\rm km\,s^{-1})^{-1}$. In the present study, we consider a next-generation DESI-like spectroscopic survey mission designed to achieve $\frac{dn}{dmdz}\sim100$, where $n$ is the number density of detected Lyman-$\alpha$ QSO samples, $m$ is the apparent magnitude. The expected number density of QSO samples is determined by the quasar luminosity function (QLF) \cite{Hopkins:2005ca,2013A&A...551A..29P,Yeche:2017upn,2023ApJ...949L..42M}.
%%%%%%%%%%%%%%%%%%%%%%%%%%%%%%%%%%%%%%%%%%%%%%%%%%%%%%%%%%%%%%%%%%%%%%%%%%%%%%%%%%%%%%%%%%%%%%
\subsubsection{Ly\texorpdfstring{$\alpha$}{alpha}--21\,cm Cross-Power Spectrum Noise}
%%%%%%%%%%%%%%%%%%%%%%%%%%%%%%%%%%%%%%%%%%%%%%%%%%%%%%%%%%%%%%%%%%%%%%%%%%%%%%%%%%%%%%%%%%%%%%
The cross-power spectrum between the Lyman-$\alpha$ forest and the 21-cm intensity field offers a complementary probe of large-scale structure, combining the high spectral resolution of optical spectroscopy with the wide-field survey capabilities and broad redshift reach of radio intensity mapping. Under the Gaussian approximation, the variance of the cross-power spectrum estimator is
\begin{equation}
    \sigma^2_{P_{\rm cross}}(k,\mu) = \frac{1}{2}[P_{\rm cross}^2(k,\mu) + P_{\rm tot}^F(k,\mu)\, \bigl[P_{21}(k,\mu) + N_{21}(k,\mu)\bigr]]\, ,
\end{equation}
where $P_{\rm cross}(k,\mu)$ is the Lyman-$\alpha$--21-cm cross-power spectrum, $P_{\rm tot}^F(k,\mu)$ is the total observed Lyman-$\alpha$ power including signal, aliasing, and spectroscopic noise, and $P_{21} + N_{21}$ is the total 21-cm power including both signal and thermal noise.

A key asymmetry in the cross-spectrum noise estimation is that only the Lyman-$\alpha$ spectrum is subject to spectral smoothing, since the 21-cm signal is not smoothed at the scales of interest by the radio telescope. Consequently, the cross-power is smoothed by a single power of the kernel $W(k_\parallel)$ rather than $W^2$ as in the Lyman-$\alpha$ auto-spectrum:
\begin{equation}
    P_{\rm cross}^{\rm obs}(k,\mu) = P_{\rm cross}(k,\mu)\,W(k_\parallel),
\end{equation}
which must be taken into account when computing the signal-to-noise ratio of the cross-correlation. The cross-power itself is modeled as define in Eq.~\ref{eq:cross_spectra}.  
The combined variance of the cross-power estimator then follows directly from substituting the above into the Gaussian error expression and dividing by the number of independent Fourier modes in each bin.

%%%%%%%%%%%%%%%%%%%%%%%%%%%%%%%%%%%%%%%%%%%%%%%%%%%%%%%%%%%%
\subsection{CMB-S4 Noise}
\label{subsec:CMB-S4 noise}
%%%%%%%%%%%%%%%%%%%%%%%%%%%%%%%%%%%%%%%%%%%%%%%%%%%%%%%%%%%%

The noise properties of a CMB experiment are set by the map-level sensitivity and the angular resolution of the telescope~\cite{Wu:2014hta,Galli:2014kla,Allison:2015qca,Baumann:2017gkg}. For a single effective frequency channel with beam full width at half maximum (FWHM) $\theta_b$ and map sensitivity $\Delta X$---where $\Delta T$ and $\Delta P$ denote temperature and polarization sensitivities respectively---the noise power spectrum takes a Gaussian beam form:
\begin{equation}
    N_\ell^X = (\Delta X)^2 \exp\!\left\{ \frac{\ell(\ell+1)\,\theta_b^2}{8\ln 2} \right\}.
\end{equation}
This expression reflects the exponential suppression of sensitivity on angular scales finer than the beam. 

Next-generation CMB experiments like CMB-S4 are parameterized compactly in terms of a single effective frequency channel, described by three quantities: the noise level $\Delta T$, the beam width $\theta_b$, and the sky fraction $f_{\rm sky}$. Following the CMB-S4 Science Book~\cite{CMB-S4:2016ple}, the adopted values are $\theta_b = 2'$, $\Delta T = 1\,\mu{\rm K\,arcmin}$, and $f_{\rm sky} = 0.4$.

For CMB-S4, the high-$\ell$ likelihood uses unlensed temperature and polarization spectra over the range $\ell_{\min} = 30$, $\ell_{\max}^T = 3000$, and $\ell_{\max}^P = 5000$.
% A Gaussian prior of $\sigma(\tau) = 0.01$ is imposed on the optical depth to reionization.
The Fisher matrix for the CMB-S4 configuration is calculated directly over these multipole ranges.

%%%%%%%%%%%%%%%%%%%%%%%%%%%%%%%%%%%%%%%%%%%%%%%%%%%%%%%%%%%%
\section{SNR Analysis and Fisher Forecast}
\label{sec:snr-fisher}
%%%%%%%%%%%%%%%%%%%%%%%%%%%%%%%%%%%%%%%%%%%%%%%%%%%%%%%%%%%%
%%%%%%%%%%%%%%%%%%%%%%%%%%%%%%%%%%%%%%%%%%%%%%%%%%%%%%%%
\subsection{Signal-to-Noise Ratio}
\label{subsec:snr}
%%%%%%%%%%%%%%%%%%%%%%%%%%%%%%%%%%%%%%%%%%%%%%%%%%%%%%%%
\begin{figure}[t]
\centering
\includegraphics[width=1.0\textwidth]{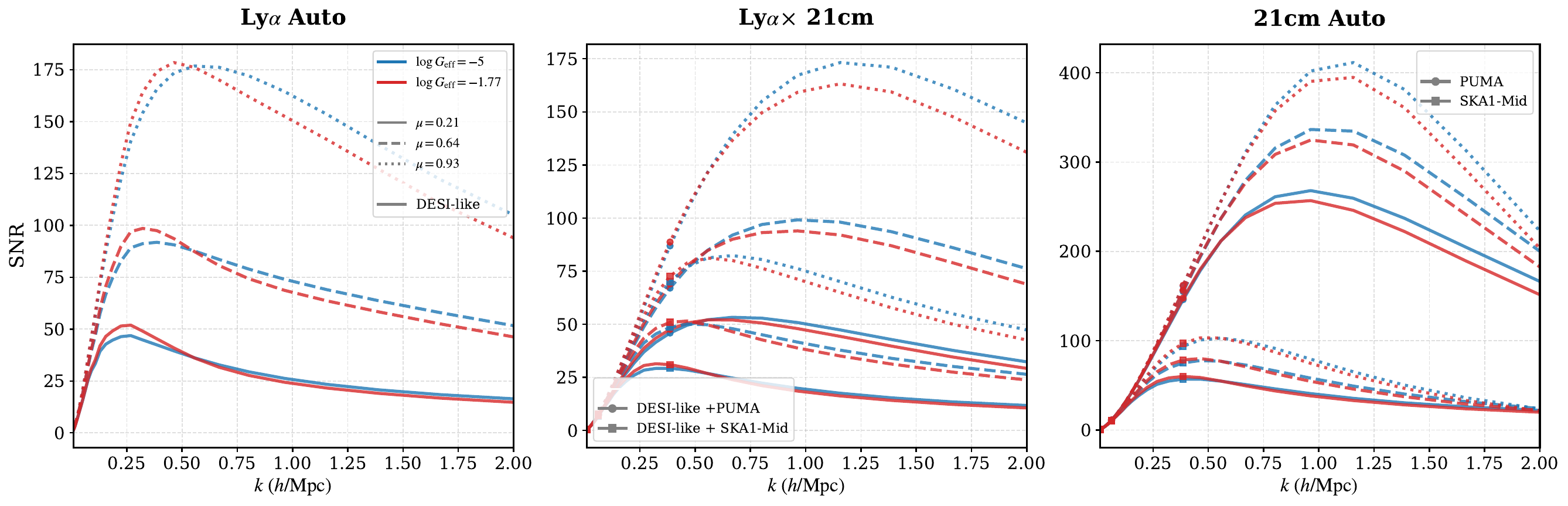}
\caption[Signal-to-noise ratio for the Lyman-$\alpha$ auto, the Ly$\alpha - 21$-cm cross, and the 21-cm auto spectra shown as a function of scale]{\it Signal-to-noise ratio for the Lyman-$\alpha$ auto, the Ly$\alpha - 21$-cm cross, and the 21-cm auto spectra shown as a function of scale, in the presence of neutrino self-interactions for the MI$_\nu$ ($\log_{10} G_{\mathrm{eff}} = -5$, blue) and SI$_\nu$ ($\log_{10} G_{\mathrm{eff}} = -1.77$, red) modes. The results are shown at a fixed redshift $z = 2.33$ for a few fixed values of the line-of-sight angle $\mu$. The middle and right panels show the cross- and auto-spectra for both the \textbf{DESI-like+SKA1-Mid} (\textbf{dashed lines}) and \textbf{DESI-like+PUMA} (\textbf{dotted lines}) configurations.}
\label{fig:snr_vs_k}
\end{figure}
To systematically evaluate the detectability of the delayed free-streaming signatures induced by neutrino self-interactions parameterized by $G_{\text{eff}}$, we compute the expected signal-to-noise ratio for the mentioned three observables. Given a tracer power spectrum $P_i(k,z)$ and its associated variance $\sigma^2[P_i(k,z)]$, the SNR in a given redshift bin is expressed as:
$$
\text{SNR}_i^2 = \frac{V_{\text{survey}}(z_c) k^3 \epsilon \, d\mu}{4\pi^2} \frac{P_i(k,z)^2}{\sigma^2[P_i(k,z)]}
$$ \, ,
where $\epsilon \equiv dk/k$ is the logarithmic width of the $k$-bin, and $V_{\text{survey}}(z_c)$ is the comoving  survey volume for a redshift bin centered at $z_c$. This volume is defined by the instrument's sky coverage and frequency bandwidth $\Delta\nu$ as:
$$
V_{\text{survey}}(z_c) = \frac{4\pi}{3} f_{\text{sky}} \left[ \chi(z_{\text{max}})^3 - \chi(z_{\text{min}})^3 \right] \, ,
$$
where $z_{\rm min}$ and $z_{\rm max}$ are the two redshift boundaries for the $z_c$-centered bin, determined by the frequency bandwidth of the instrument, $\Delta\nu$.
We anchor our forecast in realistic specifications for next-generation detectors. For the spectroscopic optical tracer, we utilize a DESI-like instrument mapping the Lyman-$\alpha$ forest over a sky area of 15,000~deg$^2$. For the radio emission, we consider two 21-cm intensity mapping arrays: SKA1-Mid, operating in single-dish mode over 20,000~deg$^2$ with a 10,000-hour total integration time, and PUMA, operating as a hexagonal close-pack interferometer over a sky fraction of $f_{\text{sky}} = 0.5$ with a 5-year integration time. Because the detectability of the Ly$\alpha - \text{21-cm}$ cross-correlation is fundamentally limited by their overlapping sky coverage, we restrict the cross-spectrum volume to a conservative overlap area of 2000~deg$^2$. Our purpose in this study is to demonstrate how these instrumental choices for next-generation detectors lead to considerably tight constraints on the neutrino interaction sector in the light of post-reionization observables. In particular, we analyze the SNR sensitivity as a function of both wavenumber and redshift, contrasting SI$_\nu$ (with $G_{\rm eff}=-1.77$) and  MI$_\nu$ (with $G_{\rm eff}=-5$) modes.

Fig.~\ref{fig:snr_vs_k} illustrates the forecasted SNR as a function of k at a representative redshift of $z = 2.33$ for the Lyman-$\alpha$ auto-spectrum, the Ly$\alpha - 21$-cm cross-spectrum, and the 21-cm auto-spectrum. Modes more closely aligned with the line of sight yield a substantially higher SNR, highlighting a strong and universally observed dependence on the line-of-sight angle ($\mu$).
The observed amplification is largely attributable to linear redshift-space distortions; however, this enhancement is progressively attenuated at high k due to non-linear FoG effects. Assuming an optimistic, foreground-free scenario, the overall SNR values for the three signals exhibit the following trend\footnote{We note that the 21 cm auto-spectrum currently outperforms the Lyman-$\alpha$-21 cm cross-spectrum in SNR strictly due to our simplified, foreground-free noise modeling and broad sky coverage. Future data will be the true test of this feature; once realistic foregrounds are factored into the analysis, the current inequalities may no longer hold.}:
\begin{equation}
    \textrm{SNR}_{{\rm Ly}\alpha -{\rm auto}}<\textrm{SNR}_{{{\rm Ly}\alpha}-21cm}<\textrm{SNR}_{\rm 21cm-auto}\:.
\end{equation}

As can be found from Fig.~\ref{fig:snr_vs_k}, the delayed free-streaming induced by neutrino self-interactions leads to scale-dependent modifications in the SNR for all three observables. The SI$_\nu$ mode with $\log_{10} G_{\mathrm{eff}} = -1.77$ (while other parameters are fixed to Planck18 baseline values~\cite{Planck:2018vyg}) typically dominates the SNR at intermediate scales ($k \sim 0.2$ to $0.5\,h\,\text{Mpc}^{-1}$) due to its characteristic enhancement bump, whereas at larger scales, the SNR curves converge to a common ($\Lambda$CDM) baseline as expected. In contrast, the MI$_\nu$ mode with $\log_{10} G_{\mathrm{eff}} = -5$ overtly surpasses the SI$_\nu$ mode in all three observables at smaller scales (typically $k \sim 0.5$ to $2\,h\,\text{Mpc}^{-1}$). This happens because the MI$_\nu$ mode mainly enhances small-scale power, whereas the SI$_\nu$ mode severely suppresses it. Therefore, precise measurements of high-$k$ modes are crucial for distinguishing between these two neutrino interaction regimes. 
Further, at $k \approx 1.0\,h\,\text{Mpc}^{-1}$ evaluated at a line-of-sight cosine $\mu=0.93$, PUMA provides an SNR approaching 400 for the 21-cm auto-spectrum, whereas SKA1-Mid gives SNR $\sim 100$.
Thus, the cross-power spectrum and the 21-cm auto-power spectrum underscore an instrumental sensitivity of the PUMA interferometric array at  a relatively higher level than SKA1-Mid.  

\begin{figure}[t]
\centering
\includegraphics[width=1.0\textwidth]{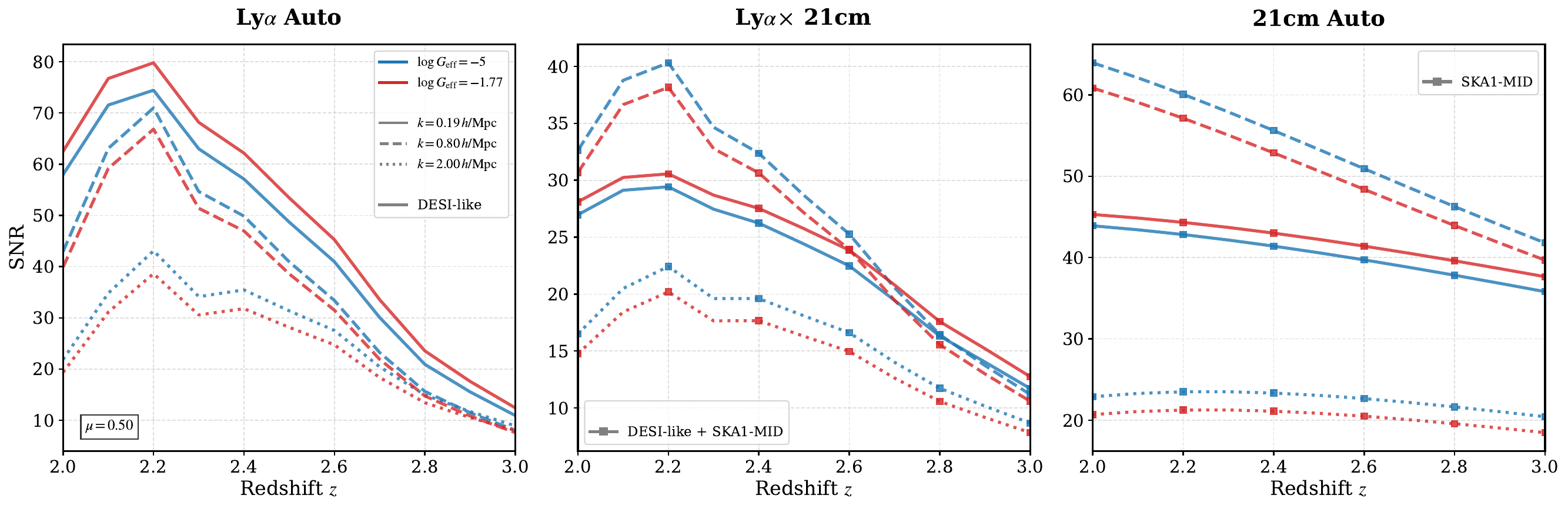}
\caption[Signal-to-noise ratio for the Lyman-$\alpha$ auto, the Ly$\alpha - 21$-cm cross, and the 21-cm auto spectra shown as a function of redshift for SKA1-Mid]{\it Signal-to-noise ratio for the Lyman-$\alpha$ auto, the Lyman-$\alpha - 21$-cm cross, and the 21-cm auto spectra shown as a function of redshift, in the presence of neutrino self-interactions for the MI$_\nu$ ($\log_{10} G_{\mathrm{eff}} = -5$, blue) and SI$_\nu$ ($\log_{10} G_{\mathrm{eff}} = -1.77$, red) modes. The different curves correspond to a few benchmark values of the scale $k \in \{0.19, 0.80, 2.00\} \, h/\mathrm{Mpc}$, and $\mu = 0.50$ has been fixed for the purpose of illustration. For the instruments, we assume the \textbf{DESI-like} spectroscopic detector (for Lyman-$\alpha$) and the \textbf{SKA1-Mid} configuration (for 21-cm).}
\label{fig:snr_vs_z_ska}
\end{figure}

\begin{figure}[t]
\centering
\includegraphics[width=1.0\textwidth]{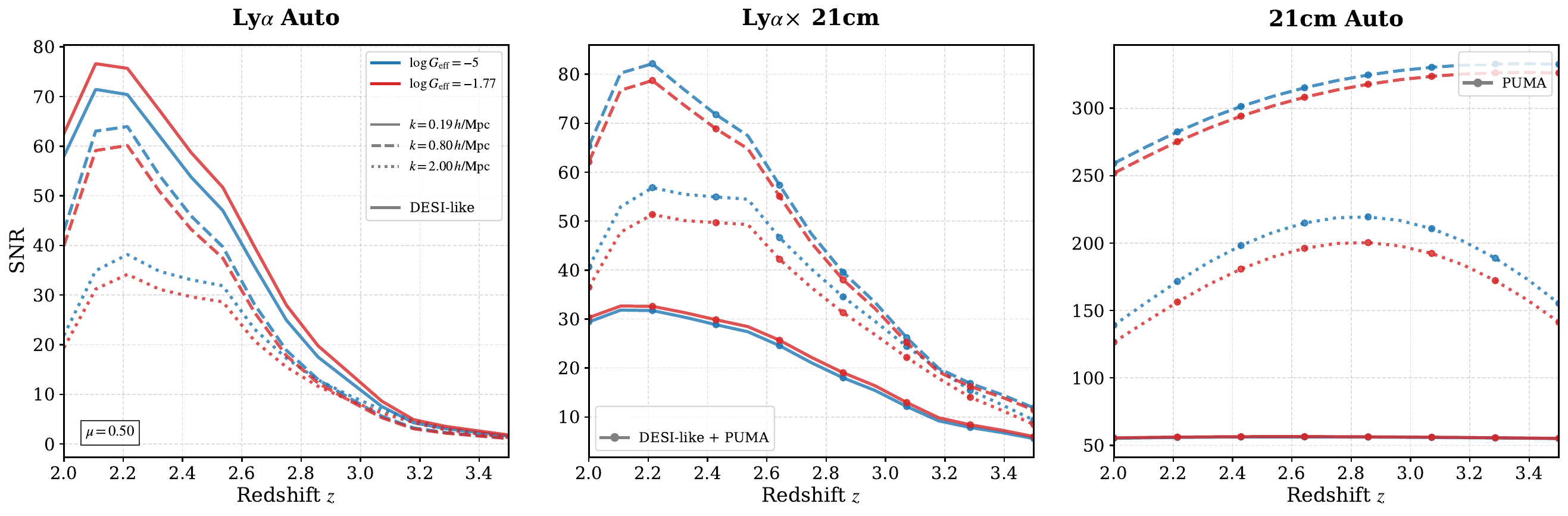}
\caption[Signal-to-noise ratio for the Lyman-$\alpha$ auto, the Ly$\alpha - 21$-cm cross, and the 21-cm auto spectra shown as a function of redshift for PUMA]{\it Redshift evolution of the SNR at a fixed angle ($\mu=0.50$), analogous to Fig.~\ref{fig:snr_vs_z_ska}, but utilizing PUMA for the 21-cm observations. The panels show the DESI-like Lyman-$\alpha$ auto-spectrum (\textbf{left panel}), the DESI-like+PUMA cross-spectrum (\textit{middle panel}), and PUMA 21-cm auto-spectrum (\textbf{right panel}).}
\label{fig:snr_vs_z_puma}
\end{figure}

On the other hand, the variation of the SNR with redshift  reveals distinct observational windows for these surveys, as shown in Figs.~\ref{fig:snr_vs_z_ska} and \ref{fig:snr_vs_z_puma} for a fixed orientation of $\mu=0.50$. In both the figures, the SNR for both the Lyman-$\alpha$ auto and the Ly$\alpha-$ 21-cm  cross spectra are seen to peak across the intermediate redshift range 2.1 to 2.4, falling off towards higher values of $z$ due to increasingly sparse sampling of quasars and instrumental noise. 
The SNR for the 21-cm power spectrum, on the other hand, exhibits differing behaviors depending on the instrument. For SKA1-Mid (Fig.~\ref{fig:snr_vs_z_ska}), the SNR declines towards higher redshifts. However, for the interferometric sensitivity of PUMA (Fig.~\ref{fig:snr_vs_z_puma}), the SNR rises monotonically towards the higher end of the observable redshift range ($z \sim 2.8$ to $3.0$). However, the 21-cm auto-spectrum
is expected to be severely affected by atmospheric and extraterrestrial foregrounds, which may
reduce the optimistic SNR by several orders of magnitude~\cite{Wolz:2015sqa,Zuo:2022wra,Diao:2024dmu}. While the Lyman-$\alpha$ auto-spectrum avoids foreground contamination, its SNR is inherently much lower than that of the 21-cm auto-spectrum or the cross-spectrum. The Ly$\alpha-21$-cm  cross-correlation offers an ideal compromise, providing an intermediate SNR that is largely unaffected by foregrounds \cite{Carucci:2016yzq}. This stability makes the cross-spectrum a  unique late-time tool for probing neutrino self-interactions.
%%%%%%%%%%%%%%%%%%%%%%%%%%%%%%%%%%%%%%%%%%%%%%%%%%%%%%%%%%%%%%%%%%%%%%%%
\subsection{Fisher Matrix Methodology}
\label{subsec:fisher}
%%%%%%%%%%%%%%%%%%%%%%%%%%%%%%%%%%%%%%%%%%%%%%%%%%%%%%%%%%%%%%%%%%%%%%%%
We employ the Fisher information matrix formalism~\cite{Tegmark:1996bz,2009arXiv0906.0664H,Bharadwaj:2015vwa} to forecast the precision with which the joint combination of CMB-S4 and the LSS tracer observables can constrain the interacting neutrino parameter space. 
% For a Gaussian likelihood $\mathcal{L}$, the Fisher matrix elements are given by the expectation value of the log-likelihood:
% %
% \begin{equation}
%     F_{\alpha\beta} = -\left\langle \frac{\partial^2 \ln \mathcal{L}}{\partial \theta_\alpha \, \partial \theta_\beta} \right\rangle.
% \end{equation}
In the present scenario, for a set of $n$ fiducial parameters encoded in the parameter vector $\boldsymbol{\Theta}$, the $(n\times n)$-dimensional Fisher matrix corresponding to the $i$-th observable can be expressed as
\begin{equation}
    F_{\alpha\beta}^{(i)}(\boldsymbol{\Theta})=\sum\limits_{m}^{\rm k-bins}\sum\limits_{n}^{\rm z-bins}\sum_{p}^{\mu{\rm -bins}}\:\dfrac{1}{\sigma^2\left[P_i\left(k_m,z_n,\mu_p\right)\right]}\dfrac{\partial P_i\left(k_m,z_n,\mu_p\right)}{\partial\Theta_\alpha}\dfrac{\partial P_i\left(k_m,z_n,\mu_p\right)}{\partial\Theta_\beta}\:,
\end{equation}
where $\alpha$ and $\beta$ run from $1$ to $n$. The inverse of the Fisher matrix then gives the covariance matrix, whose diagonal elements correspond to the projected $1\sigma$ errors for the parameters, and off-diagonal elements correspond to the correlation among different parameters.

To fully capture the physical degeneracies between the neutrino interaction strength and standard cosmological parameters, we take our full parameter vector $\boldsymbol{\theta}$ as:
\begin{equation}
    \boldsymbol{\theta} = \left\{ \omega_b, \omega_c, h, \tau, \ln(10^{10}A_s), n_s, \log_{10}\!\left(\frac{G_{\rm eff}}{{\rm MeV}^{-2}}\right), M_\nu, N_{\rm eff} \right\},
\end{equation}

For the CMB-S4 experiment, the information is contained in the angular power spectra $C_\ell^X$ (where $X \in \{TT, TE, EE\}$). The CMB Fisher matrix is~\cite{CMB-S4:2016ple,Wu:2014hta,Galli:2014kla,Allison:2015qca,Baumann:2017gkg}:
\begin{equation}
    F_{\alpha\beta}^{\rm CMB} = \sum_{X,Y} \sum_{\ell=\ell_{\min}}^{\ell_{\max}} \frac{\partial C_\ell^X}{\partial \theta_\alpha} \left[\mathbf{C}_\ell^{XY}\right]^{-1} \frac{\partial C_\ell^Y}{\partial \theta_\beta},
\end{equation}
where $\mathbf{C}_\ell^{XY}$ is the analytic covariance matrix incorporating both cosmic variance and the CMB-S4 instrumental noise spectra defined in Sec.~\ref{subsec:CMB-S4 noise}. Specifically, for each multipole $\ell$ and combinations $X=ab$, $Y=cd$ (with $a,b,c,d \in \{T,E\}$), the elements of this covariance matrix are given by:
\begin{equation}
\mathbf{C}_\ell^{(ab)(cd)} = \frac{1}{(2\ell + 1)f_{\mathrm{sky}}} \left[ \left(C_\ell^{ac} + N_\ell^{ac}\right)\left(C_\ell^{bd} + N_\ell^{bd}\right) + \left(C_\ell^{ad} + N_\ell^{ad}\right)\left(C_\ell^{bc} + N_\ell^{bc}\right) \right],
\end{equation}
where $C_\ell^{xy}$ are the theoretical CMB power spectra, $N_\ell^{xy}$ are the (Gaussian) CMB-S4 noise spectra defined in Sec.~\ref{subsec:CMB-S4 noise}, and $f_{\mathrm{sky}}$ is the effective sky fraction used in the cosmological analysis.

Because the CMB and post-reionization LSS measurements probe independent volumes and linear/mildly non-linear regimes respectively, their datasets are statistically independent. The final forecasted parameter covariance matrix is therefore the inverse of the sum of the individual Fisher matrices:
\begin{equation}
    \mathbf{C}_{\alpha\beta} = \left( F^{\rm LSS} + F^{\rm CMB} \right)^{-1}_{\alpha\beta}.
\end{equation}
The marginalized $1\sigma$ uncertainty on any parameter $\theta_\alpha$, including our primary target $\log_{10}(G_{\rm eff}/{\rm MeV}^{-2})$, is simply given by $\sqrt{\mathbf{C}_{\alpha\alpha}}$.
%%%%%%%%%%%%%%%%%%%%%%%%%%%%%%%%%%%%%%%%%%%%%%%%%%%%%%%%%%%%%%%%%%%%%%%%
\subsection{Results}
\label{subsec:results}
%%%%%%%%%%%%%%%%%%%%%%%%%%%%%%%%%%%%%%%%%%%%%%%%%%%%%%%%%%%%%%%%%%%%%%%%
The fiducial cosmologies adopted for each interaction regime for the forecast analysis have been summarized in Table~\ref{tab:fiducial_params}. The SI$_\nu$ fiducial is fixed at $\log_{10}(G_{\rm eff}/{\rm MeV}^{-2}) = -1.77$, consistent with the phenomenologically preferred region identified in combined CMB and galaxy power spectrum analyses~\cite{Camarena:2023cku, Das:2023npl}. To remain consistent with CMB observations, this SI$_\nu$ configuration requires correspondingly lower values for the primordial amplitude ($10^9 A_s = 1.959$) and spectral index ($n_s = 0.9298$). The MI$_\nu$ fiducials, by contrast, are chosen from a value consistent with $\Lambda$CDM,
%$A_s$ and $n_s$, 
since the matter power spectrum enhancements in those regimes arise purely from the modified neutrino dynamics rather than from any shift in the primordial sector.

\begin{table}[h]
\centering
\renewcommand{\arraystretch}{1.3}
\begin{tabular}{lccc}
\hline\hline
Parameter & $\Lambda$CDM & SI$_\nu$ & MI$_\nu$ \\
\hline
$\log_{10}(G_{\rm eff}/{\rm MeV}^{-2})$ & --- & $-1.77$  & $-5$ \\
$h$ & $0.673$ & $0.670$  & $0.673$ \\
$\omega_b$ & $0.022329$ & $0.022355$  & $0.022329$ \\
$\omega_c$ & $0.118305$ & $0.116490$  & $0.118305$ \\
$\ln(10^{10}A_s)$ & $3.0412$ & $2.9750$  & $3.0412$ \\
$n_s$ & $0.9637$ & $0.9298$  & $0.9637$ \\
$N_{\rm eff}$ & $3.01$ & $2.82$ & $3.01$ \\
$M_\nu\,[\rm eV]$ & $0.06$ & $0.080$  & $0.06$ \\
$\tau$ & $0.052$ & $0.045$  & $0.053$ \\
\hline\hline
\end{tabular}
\caption[Fiducial cosmological parameters adopted for the Fisher matrix forecasts in each neutrino interaction scenario.]{\it Fiducial cosmological parameters adopted for the Fisher matrix forecasts in each neutrino interaction scenario. The SI$_\nu$ fiducial follows the best-fit region preferred by combined CMB and galaxy power spectrum analyses~\cite{Camarena:2023cku, Das:2023npl}, which requires reduced values of $A_s$ and $n_s$ relative to $\Lambda$CDM. The MI$_\nu$ fiducial retain standard primordial parameters, since the matter power spectrum enhancement in these regimes arises purely from the modified neutrino dynamics.}
\label{tab:fiducial_params}
\end{table}
%%%%%%%%%%%%%%%%%%%%%%%%%%%%%%%%%%%%%%%%%%%%%%%%%%%
\subsubsection{SI$_\nu$ Mode}
\label{subsubsec:SI_results}
%%%%%%%%%%%%%%%%%%%%%%%%%%%%%%%%%%%%%%%%%%%%%%%%%%%
\begin{figure}[ht!]
    \centering
    \subfloat{\includegraphics[width=0.48\textwidth]{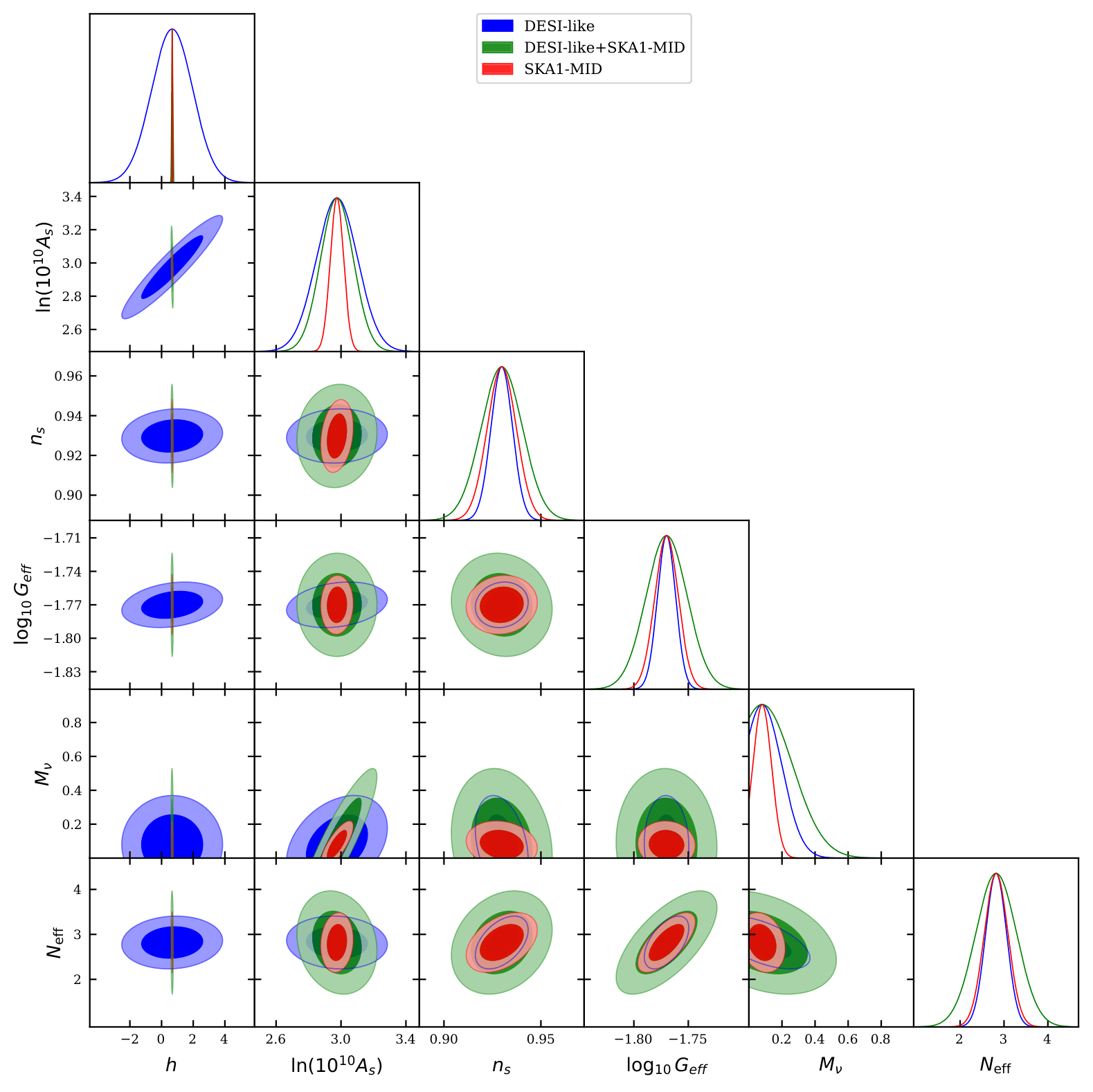}}
    \subfloat{\includegraphics[width=0.48\textwidth]{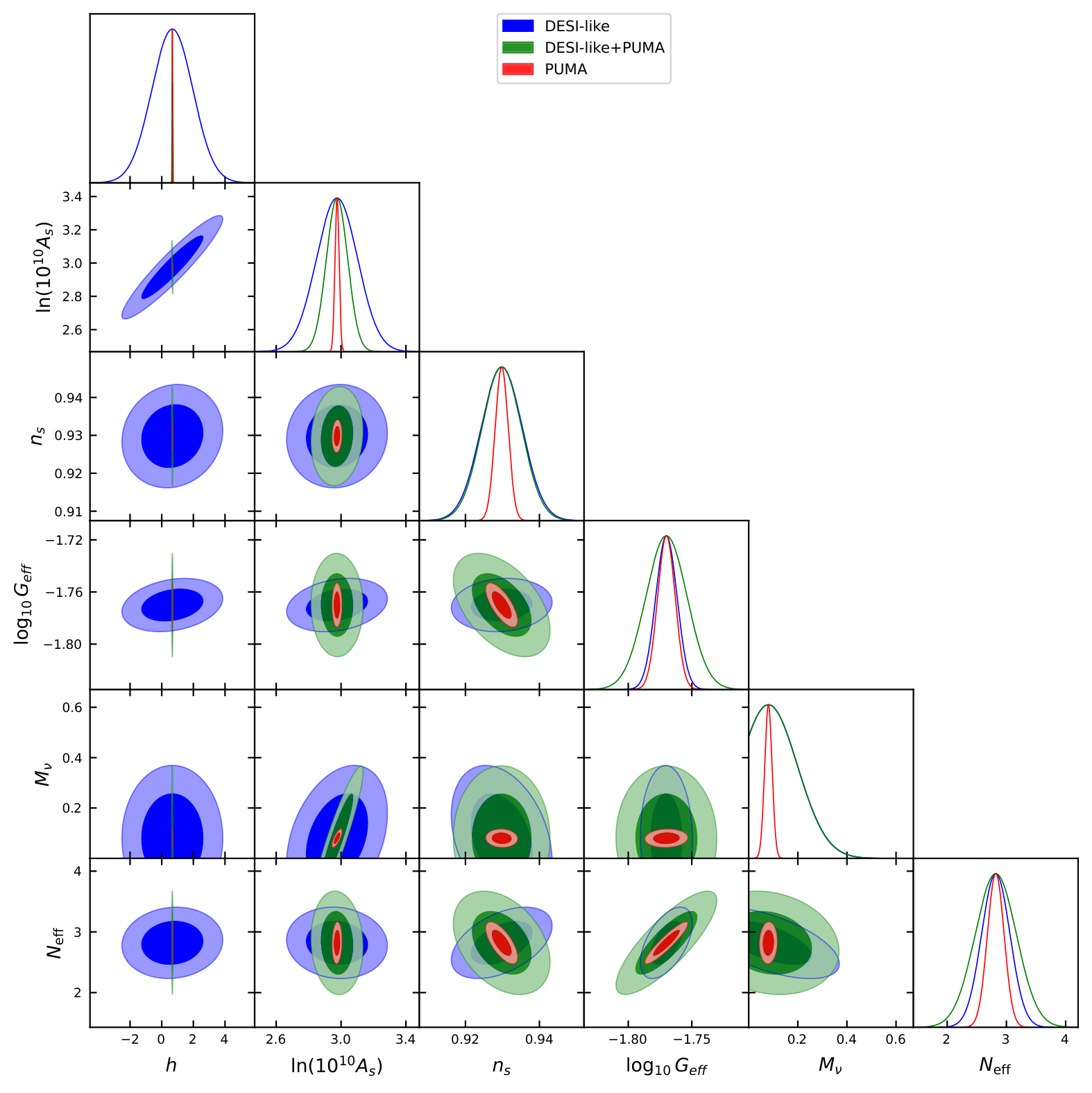}}
    \caption[Marginalized $1\sigma$ and $2\sigma$ Fisher contours in the SI$_\nu$ regime for the parameter set of interest at the fiducial $\log_{10}(G_{\rm eff}/{\rm MeV}^{-2}) = -1.77$]{\it Marginalized $1\sigma$ and $2\sigma$ Fisher contours in the SI$_\nu$ regime for the parameter set $\{h,\,\ln(10^{10}A_s),\,n_s,\,\log_{10}G_{\rm eff},\,M_\nu,\,N_{\rm eff}\}$ at the fiducial $\log_{10}(G_{\rm eff}/{\rm MeV}^{-2}) = -1.77$, from Lyman-$\alpha$ auto (blue), 21-cm auto (red) and Lyman-$\alpha$-21-cm cross spectrum (green) without CMB priors. The \textit{left panel} combines the \textbf{DESI-like} Lyman-$\alpha$ auto-spectrum with the \textbf{SKA1-Mid} 21-cm auto- and cross-spectra; the \textit{right panel} replaces \textbf{SKA1-Mid} with \textbf{PUMA}. The joint \textbf{DESI-like+SKA1-Mid} and \textbf{DESI-like+PUMA} analyses partially break the parameter degeneracies between $A_s$, $n_s$, and $G_{\mathrm{eff}}$, the marginalized error bars remain quite large. Notably, the Lyman-$\alpha$ auto-spectrum is quite insensitive to the Hubble parameter $h$, requiring cross-correlation with the 21-cm signal to constrain the expansion rate effectively.}
    \label{fig:SI_LSS_contours}
\end{figure}

\begin{figure}[ht!]
    \centering
    \subfloat{\includegraphics[width=0.48\textwidth]{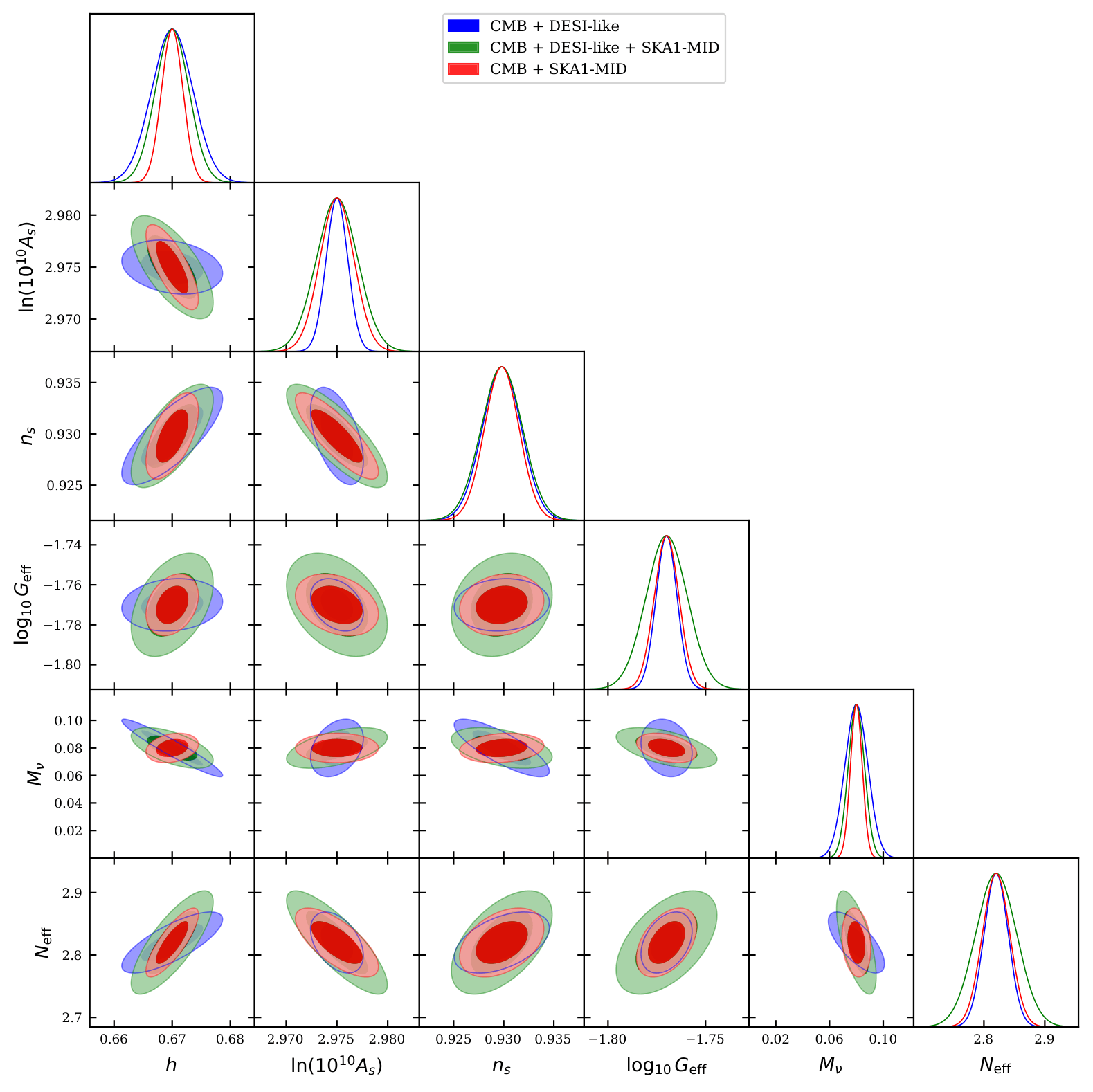}}
    \subfloat{\includegraphics[width=0.48\textwidth]{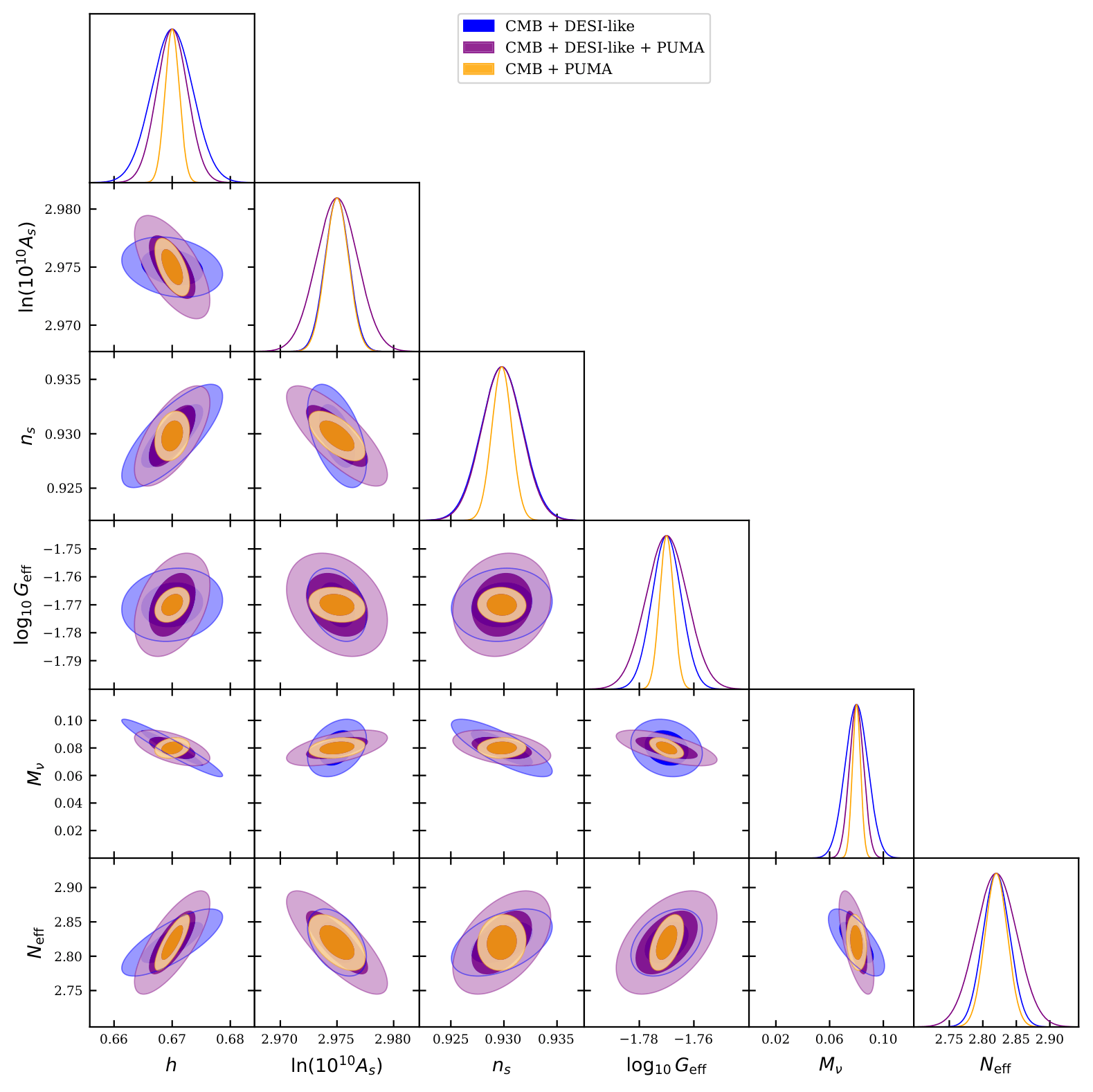}}
    \caption[Marginalized 1$\sigma$ and 2$\sigma$ Fisher contours in the SI$_\nu$ regime (at the fiducial $\log_{10}(G_{\rm eff}/{\rm MeV}^{-2}) = -1.77$) after incorporating CMB baseline priors]{\it Marginalized 1$\sigma$ and 2$\sigma$ Fisher contours in the SI$_\nu$ regime (at the fiducial $\log_{10}(G_{\rm eff}/{\rm MeV}^{-2}) = -1.77$) after incorporating CMB baseline priors. Contours represent constraints from the \textbf{DESI-like} Lyman-$\alpha$ auto-spectrum (blue), the 21-cm auto-spectrum (red), and the Lyman-$\alpha$--21-cm cross-spectrum (green), evaluated using \textbf{SKA1-Mid} (\textit{left}) and \textbf{PUMA} (\textit{right}) instrumental specifications in combination with CMB. \textbf{CMB-S4+PUMA} achieves $\sigma(\log_{10}G_{\rm eff}) = 0.0026$, compared to $0.0063$ for \textbf{CMB-S4+SKA1-Mid}, while the neutrino mass constraint tightens from $\sigma(M_\nu) = 0.0044\,\rm eV$ to $0.0030\,\rm eV$ over the same comparison.}
    \label{fig:SI_CMB_contours}
\end{figure}

\begin{figure}[ht!]
    \centering
    \includegraphics[width=1.0\linewidth]{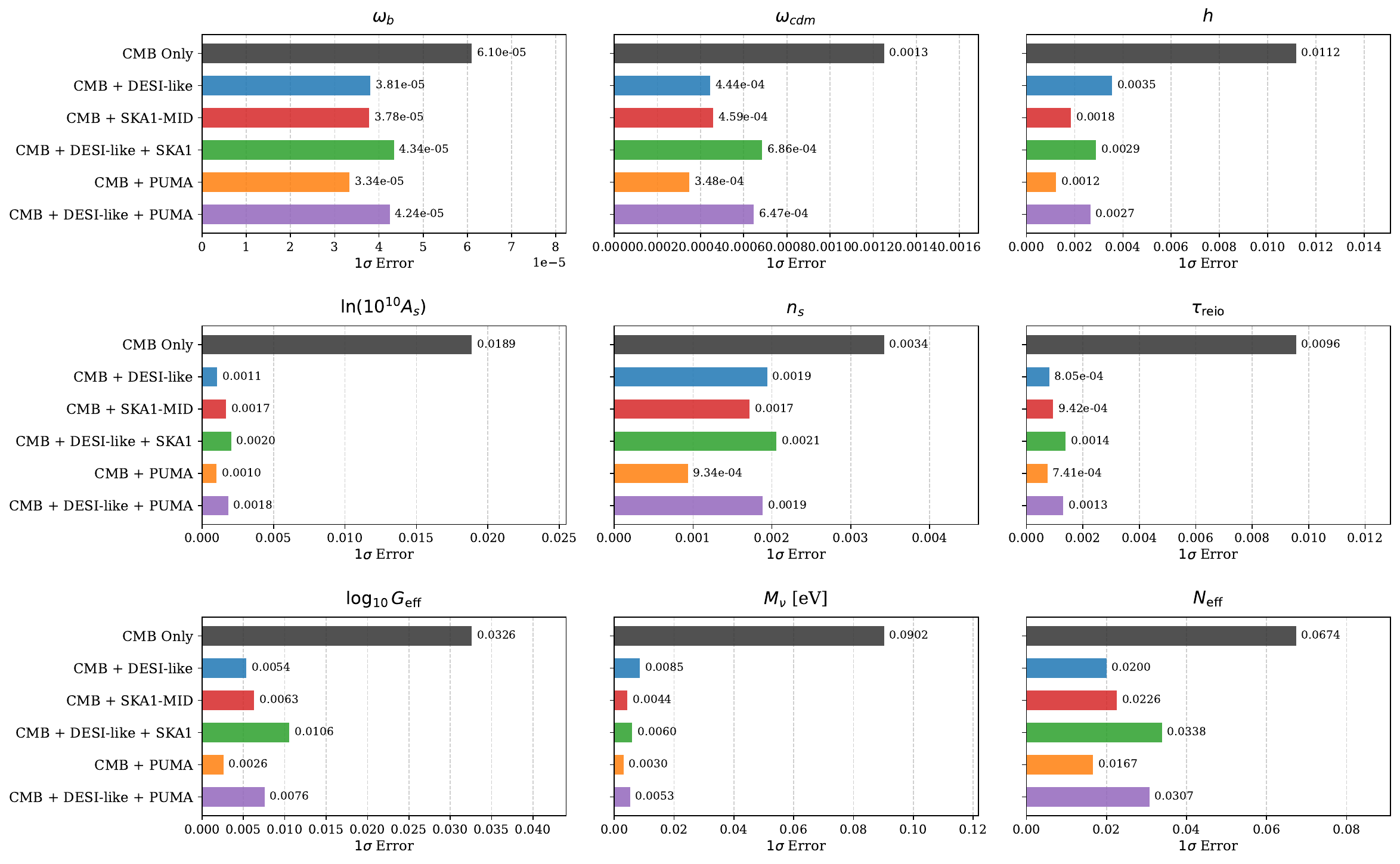}
    \caption[Marginalized $1\sigma$ forecast uncertainties on all parameters in the SI$_\nu$ regime with $\log_{10}G_{\rm eff}=-1.77$.]{\it Marginalized $1\sigma$ forecast uncertainties on all nine parameters in the SI$_\nu$ regime across the six different combinations of observations with $\log_{10}G_
    {\rm eff}=-1.77$. The largest improvements over the CMB-only baseline are pronounced in $\ln(10^{10}A_s)$, $\log_{10}G_{\rm eff}$, and $M_\nu$, with CMB+PUMA providing the tightest individual constraints in each case. The joint \textbf{DESI-like+PUMA} combination does not meaningfully outperform \textbf{PUMA} alone for $\log_{10}G_{\rm eff}$ and $M_\nu$, confirming that the dominant constraining power in the SI$_\nu$ regime resides in the 21-cm rather than the Lyman-$\alpha$ auto-spectrum at the scales where the interaction signal is most pronounced.}
    \label{fig:SI_gantt}
\end{figure}

The Fisher posterior distributions and correlation ellipses for the parameters of interest $\{h, \ln(10^{10} A_s), n_s, \log_{10} G_{\mathrm{eff}}, M_\nu, N_{\mathrm{eff}}\}$ are shown in Fig.~\ref{fig:SI_LSS_contours} for all three observables based on the DESI-like combined with SKA1-Mid or PUMA combinations. For our analysis, we have taken 30 logarithmically equispaced $k$-bins in $k \in [0.01, 2] \, h \,{\mathrm{Mpc}}^{-1}$, and 10 equispaced $\mu$-bins in $\mu \in [0, 1]$. For the redshift distribution, we utilize 10 equispaced $z$-bins in $z \in [2.0, 3.05]$ for SKA1-Mid, and 15 equispaced $z$-bins in $z \in [2.0, 3.5]$ for PUMA. It should be noted that the Fisher contours featuring these specific parameters of interest are shown here, while the full parameter Fisher matrices are presented in the Appendix~\ref{app:chap4_lya_21cm}.

Let us now turn to the discussion of a few important features that immediately become apparent from Fig.~\ref{fig:SI_LSS_contours}. Looking first at the posteriors derived strictly from the Lyman-$\alpha$ and 21-cm observables (without CMB priors), the most striking feature is the shape of the contours in the $\ln(10^{10} A_s)$--$\log_{10} G_{\mathrm{eff}}$ plane. Because both parameters similarly dictate the amplitude of the late-time matter power spectrum, an enhanced interaction strength is easily offset by a reduced primordial amplitude. While introducing 21-cm data physically breaks this degeneracy, this allows the joint DESI-like+SKA1-Mid and DESI-like+PUMA analyses to disentangle $A_s$, $n_s$, and $G_{\mathrm{eff}}$. Nevertheless, without the inclusion of CMB priors, the marginalized error bars for these combined LSS tracers remain quite large.
Notably, the Lyman-$\alpha$ auto-spectrum is quite insensitive to the Hubble parameter $h$, requiring cross-correlation with the 21-cm signal to constrain the expansion rate effectively. However, PUMA already performs significantly better than SKA1-Mid in this regime because, its denser baseline coverage pushes sensitivity into the mildly non-linear scales where the SI$_\nu$ enhancement bump at $k \sim 0.2\text{--}0.5 \, h/\mathrm{Mpc}$ is most distinctive. Although it is important to note that the 21-cm auto spectrum and the cross spectrum  with SKA1-Mid may break the degeneracies between $n_s$ and $G_{\mathrm{eff}}$.
Furthermore, these combined probes demonstrate a strong capacity to constrain the sum of neutrino masses, $M_\nu$, with relatively high accuracy even before future CMB data is introduced.

The picture changes dramatically once the future CMB baseline  priors are included in the analysis, as shown in Fig.~\ref{fig:SI_CMB_contours}. Because the CMB independently pins down $A_s$ and $n_s$ through the temperature and polarization power spectra, the constraints on the parameters are tighter than the post-EoR tracers only analysis. The residual constraining power of the 21-cm and Lyman-$\alpha$ data is then directed almost entirely toward $G_{\mathrm{eff}}$, and the improvement relative to the CMB-only baseline is substantial. For the interaction coupling itself, CMB+PUMA reaches $\sigma(\log_{10} G_{\mathrm{eff}}) = 0.0026$, a factor of roughly 12 improvement over the CMB-only value of 0.033. The CMB+SKA1-Mid framework achieves $\sigma(\log_{10} G_{\mathrm{eff}}) = 0.0063$—better than the CMB alone by a factor of 5, but about 2.4 times weaker than CMB+PUMA. The difference comes down to scale coverage: SKA1-Mid's single-dish noise floor rises steeply at $k \gtrsim 0.3 \, h/\mathrm{Mpc}$, precisely where the SI$_\nu$ signal is largest, while PUMA's interferometric design maintains high sensitivity well into this regime.

A comprehensive overview of the projected uncertainties across the full parameter vector is visualized in the Gantt chart of Fig.~\ref{fig:SI_gantt}. The most dramatic statistical gains over the CMB-only baseline accumulate in $\ln(10^{10} A_s)$, which improves by a factor of 11 to 19 depending on the survey combination, ultimately reaching $\sigma(\ln(10^{10} A_s))=0.0010$ for the joint CMB+PUMA framework. Neutrino mass constraints also tighten drastically, dropping from $\sigma(M_\nu)=0.090$~eV with the CMB alone to $0.0030$~eV with CMB+PUMA and $0.0044$~eV with CMB+SKA1-Mid. These respective improvements by factors of $\sim 30$ and $\sim 20$ provide the statistical power necessary to cleanly distinguish the SI$_\nu$ fiducial mass of $0.08$~eV from the normal hierarchy minimum. Furthermore, CMB+PUMA achieves a tight constraint of $\sigma(N_{\rm eff})=0.0167$. This exceptional precision provides the statistical power necessary to distinguish the altered SI$_\nu$ fiducial value of 2.82 from the standard $\Lambda$CDM expectation of 3.044 at more than 13$\sigma$ significance.

One pattern that stands out in Fig.~\ref{fig:SI_gantt} is that the joint DESI-like+PUMA combination does not improve upon PUMA alone for $\log_{10}G_{\rm eff}$ and $M_\nu$. This implies that the Lyman-$\alpha$ auto-spectrum contributes mainly to constraining the broad-band shape parameters, $\ln(10^{10}A_s)$, and $n_s$, through its sensitivity to large-scale clustering, but its reach at the scales where the SI$_\nu$ interaction bump lives is blinded by aliasing noise and FoG damping at $k \gtrsim 0.3\,h \, {\rm Mpc}^{-1}$. On the other hand, the 21-cm auto- and cross-spectra carry the dominant signal at precisely those scales, so the Lyman-$\alpha$ forest acts more as a complementary anchor on standard cosmological parameters than as an independent probe of $G_{\rm eff}$ in this regime.

%%%%%%%%%%%%%%%%%%%%%%%%%%%%%%%%%%%%%%%%%%%%%%%%%%%
\subsubsection{MI$_\nu$ Mode}
\label{subsubsec:MI_results}
%%%%%%%%%%%%%%%%%%%%%%%%%%%%%%%%%%%%%%%%%%%%%%%%%%%
\begin{figure}[ht!]
    \centering
    \subfloat{\includegraphics[width=0.48\textwidth]{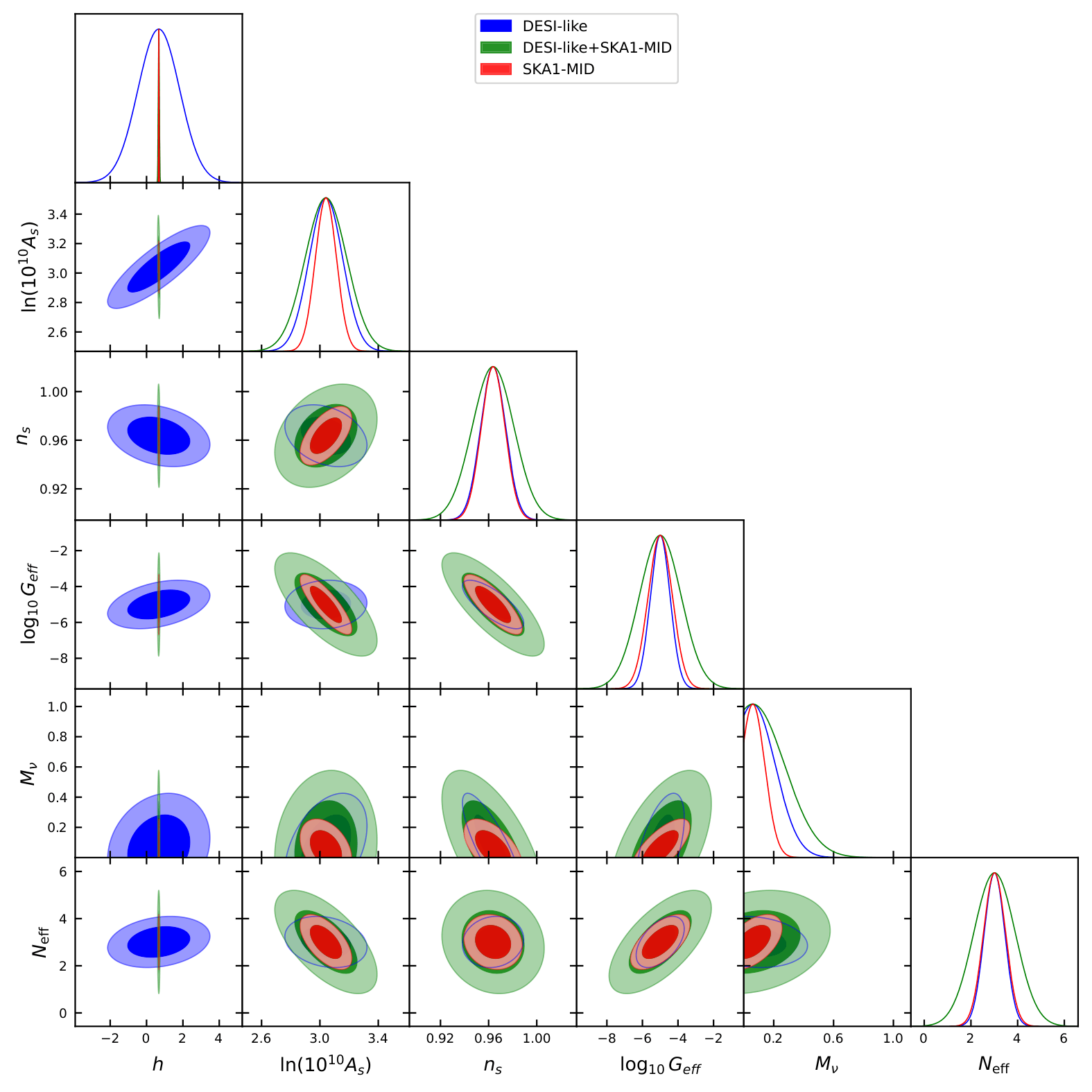}}
    \subfloat{\includegraphics[width=0.48\textwidth]{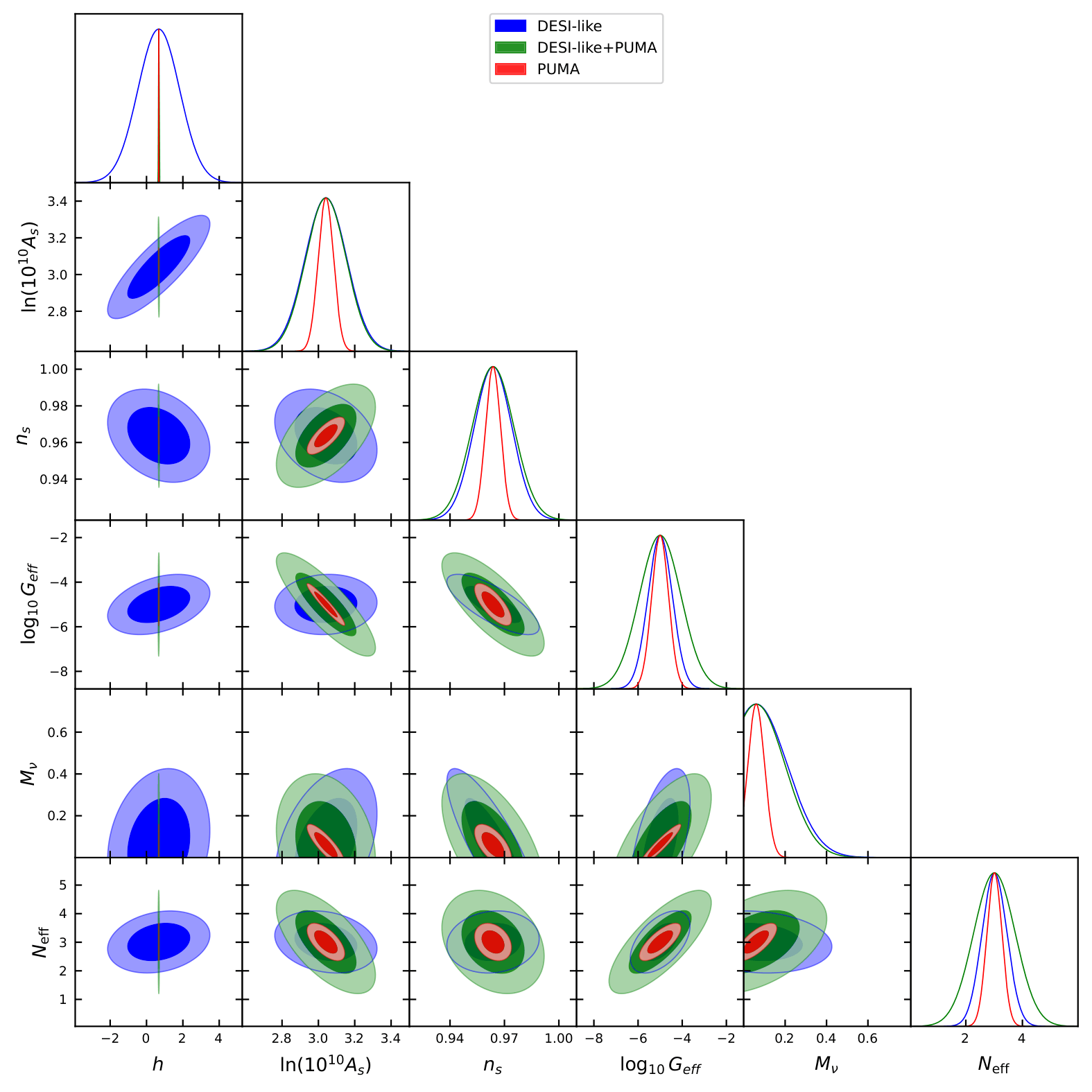}}
    \caption[Marginalized $1\sigma$--$2\sigma$ Fisher contours in the MI$_\nu$ regime for the parameter set of interest at the fiducial $\log_{10}(G_{\rm eff}/{\rm MeV}^{-2}) = -5$]{\it Marginalized $1\sigma$--$2\sigma$ Fisher contours in the MI$_\nu$ regime for the parameter set $\{h,\,\ln(10^{10}A_s),\,n_s,\,\log_{10}G_{\rm eff},\,M_\nu,\,N_{\rm eff}\}$ at the fiducial $\log_{10}(G_{\rm eff}/{\rm MeV}^{-2}) = -5$, from Lyman-$\alpha$ auto (blue), 21-cm auto (red) and Lyman-$\alpha$-21-cm cross spectrum (green) without CMB priors. The \textit{left panel} shows constraints from \textbf{DESI-like}, \textbf{SKA1-Mid}, and their combination; the \textit{right panel} replaces \textbf{SKA1-Mid} with \textbf{PUMA}. The $\log_{10}G_{\rm eff}$ posteriors are vastly broader than in the SI$_\nu$ case, with the \textbf{DESI-like} contours spanning nearly the entire prior range along $\log_{10}G_{\rm eff}$, reflecting weaker signal at these weaker couplings.}
    \label{fig:MI_LSS_contours}
\end{figure}

\begin{figure}[ht!]
    \centering
    \subfloat{\includegraphics[width=0.48\textwidth]{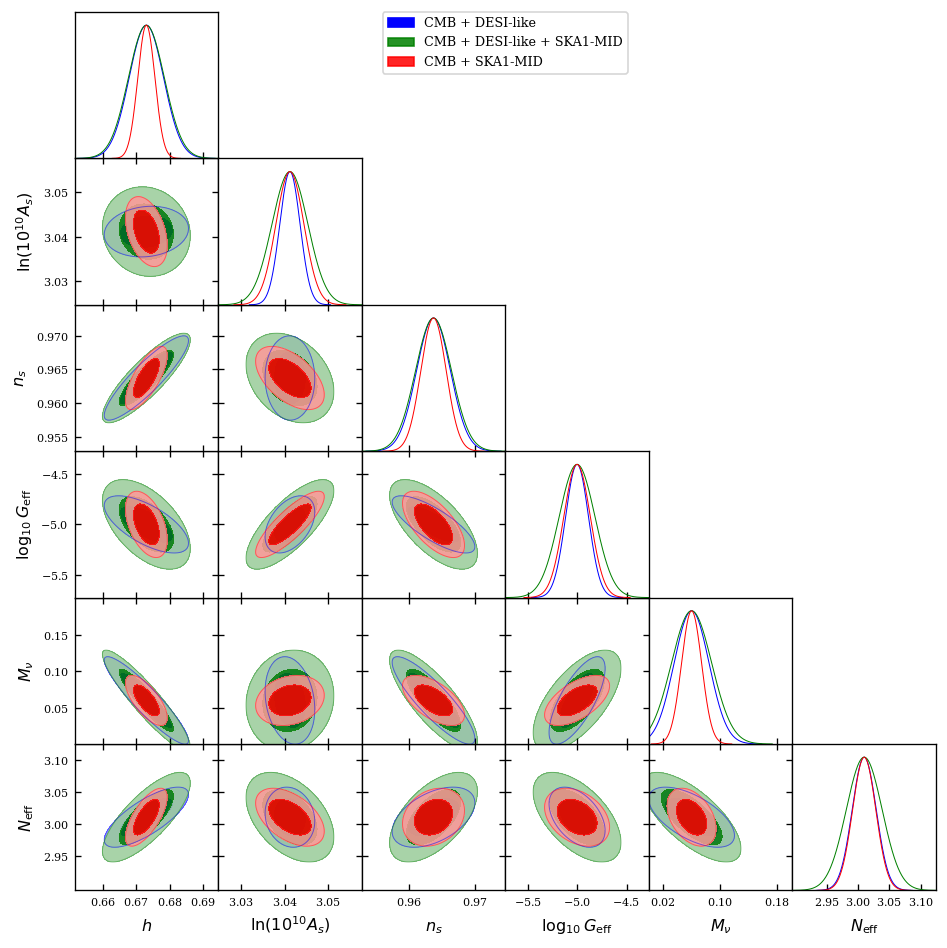}}
    \subfloat{\includegraphics[width=0.48\textwidth]{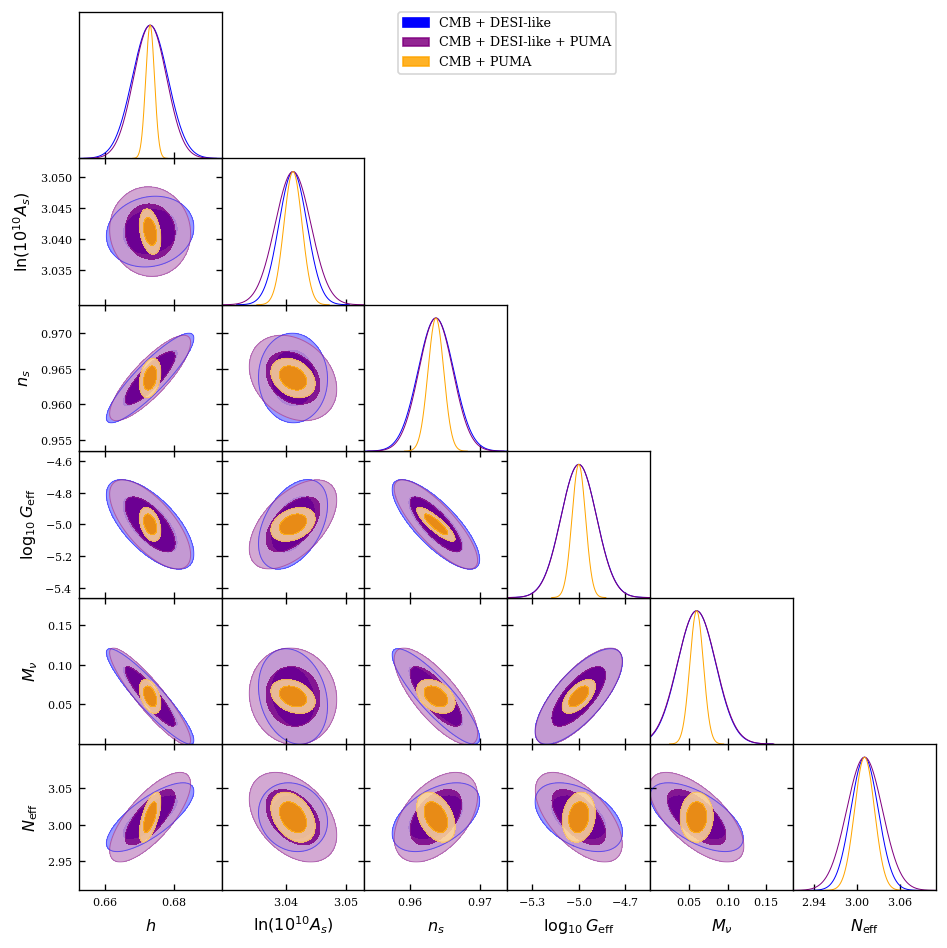}}
    \caption[Marginalized $1\sigma$--$2\sigma$ Fisher contours in the MI$_\nu$ regime after combining CMB baseline with the Lyman-$\alpha$ auto, 21-cm auto and  their cross-correlation, for SKA1-Mid and PUMA]{\it Marginalized $1\sigma$--$2\sigma$ Fisher contours in the MI$_\nu$ regime after combining CMB baseline with the Lyman-$\alpha$ auto, 21-cm auto and  their cross-correlation, for \textbf{SKA1-Mid} (left) and \textbf{PUMA} (right). Unlike the SI$_\nu$ case, adding CMB does not improve all degeneracies equally: the $\log_{10}G_{\rm eff}$--$M_\nu$ plane retains residual correlation even after CMB priors are included, because the MI$_\nu$ signal lives at scales where both parameters independently suppress  small-scale power. The contours for \textbf{CMB-S4+PUMA} are visibly tighter than \textbf{CMB-S4+SKA1-Mid} across all parameters, with the most pronounced improvement along $\log_{10}G_{\rm eff}$ and $M_\nu$.}
    \label{fig:MI_CMB_contours}
\end{figure}
\begin{figure}[ht!]
    \centering
    \includegraphics[width=1.0\textwidth]{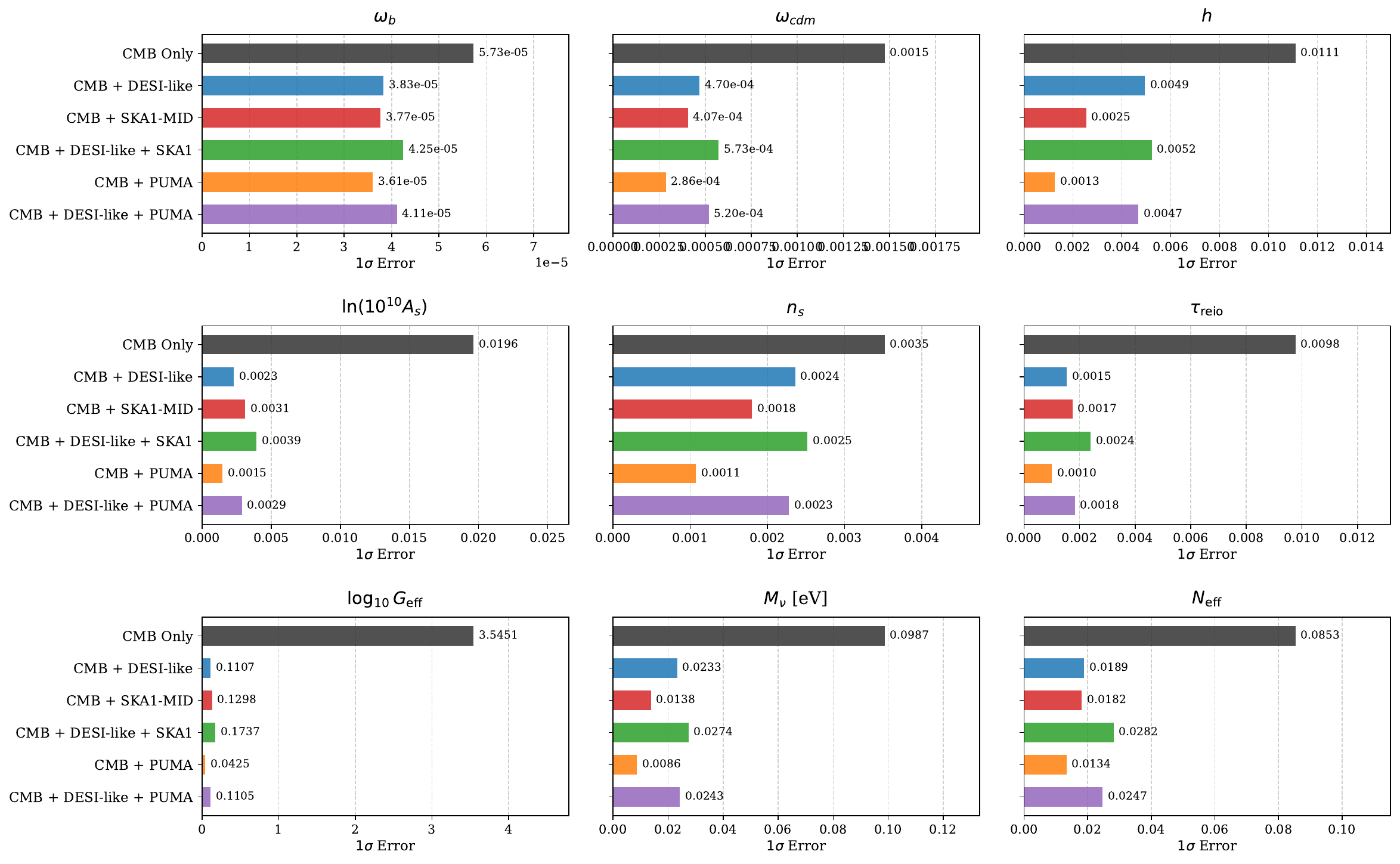}
    \caption[Marginalized $1\sigma$ forecast uncertainties on all nine parameters in the MI$_\nu$ regime across the six different combinations of observations with $\log_{10}G_{\rm eff}=-5$.]{\it Marginalized $1\sigma$ forecast uncertainties on all nine parameters in the MI$_\nu$ regime across the six different combinations of observations with $\log_{10}G_{\rm eff}=-5$. The most striking feature is the CMB-only constraint on $\log_{10}G_{\rm eff}$, which is essentially uninformative at $\sigma(\log_{10}G_{\rm eff}) = 3.55$, since the MI$_\nu$ signal leaves no detectable imprint on CMB scales. The LSS surveys recover this situation dramatically: \textbf{CMB-S4+PUMA} reaches $\sigma(\log_{10}G_{\rm eff}) = 0.043$, while \textbf{CMB-S4+SKA1-Mid} achieves $0.130$. In contrast to the SI$_\nu$ case, the \textbf{DESI-like} survey  alone contributes meaningfully to $\log_{10}G_{\rm eff}$, and the  joint \textbf{DESI-like+PUMA} combination outperforms PUMA alone for $M_\nu$ and $N_{\rm eff}$, reflecting the more complementary roles of the two probes in this regime.}
    \label{fig:MI_gantt}
\end{figure}

The MI$_\nu$ mode presents a parameter forecasting landscape that contrasts sharply with the SI$_\nu$ regime. For the present analysis, the fiducial value of $G_{\rm eff}$ for the MI$_\nu$ mode is fixed to $\log_{10}G_{\rm eff}=-5$. Focusing initially on the large-scale structure (LSS) observables without CMB priors as shown in Fig.~\ref{fig:MI_LSS_contours}, the DESI-like posterior for the interaction coupling $\log_{10}G_{\rm eff}$ is practically unconstrained, flattening out. This behavior arises because the MI$_\nu$ signal manifests primarily as a high-$k$ enhancement (specifically at scales $k \gtrsim 1 \, h/\mathrm{Mpc}$), a region where the Lyman-$\alpha$ forest is heavily damped by aliasing noise and FoG suppression. Because the MI$_\nu$ fiducial model shares the same amplitude of $A_s$ and $n_s$ as the standard cosmological model, there is no corresponding large-scale deviation. Even the degeneracies of these parameters with $\log_{10}G_{\rm eff}$ are not significantly improved. 
However, Even operating independently of CMB data, PUMA yields a tightly bounded $\log_{10}G_{\rm eff}$ posterior that significantly outperforms both the SKA1-Mid and DESI-like configurations, owing to its interferometric design.

Once the future CMB baseline is added, as shown in Fig.~\ref{fig:MI_CMB_contours}, the overall picture tightens considerably, but the pattern of residual degeneracies differs from what we saw in the SI$_\nu$ case. There, CMB broke virtually all parameter correlations by pinning $A_s$. Here, the $\log_{10}G_{\rm eff}$--$M_\nu$ plane retains visible residual correlation even after CMB priors are included, because both parameters independently suppress small-scale matter clustering and the CMB does not directly probe the scales where either effect is dominant. The PUMA contours remain visibly superior to SKA1-Mid across all parameter pairs in Fig.~\ref{fig:MI_CMB_contours}, and the difference is most pronounced along the $\log_{10}G_{\rm eff}$ and $M_\nu$ directions, exactly where the high-$k$ sensitivity matters most. As in the SI$_\nu$ case, the sensitivity of Lyman-$\alpha$ auto spectrum to the Hubble parameter is insignificant, which improves once the 21-cm observables are added.

In Fig.~\ref{fig:MI_gantt}, we outline the errors on all the parameters through a Gantt chart for the MI$_\nu$ mode. The CMB-only error bar for $\log_{10}G_{\rm eff}$ stretches to $3.55$, effectively uninformative constraint, since the MI$_\nu$ signal produces no detectable imprint on CMB temperature or polarization at any multipole accessible to next-generation CMB surveys.  Adding DESI-like reduces this to $0.111$, a factor of $\sim 32$ improvement, but the most significant gain comes from PUMA. CMB+PUMA reaches $\sigma(\log_{10}G_{\rm eff}) = 0.043$, nearly a factor of three better than CMB+SKA1-Mid at $0.130$, and a factor of $\sim 83$ better than CMB alone. This is the single largest relative gain of any parameter combination across both interaction regimes studied in this work, and it underscores how uniquely suited PUMA is to the MI$_\nu$ problem.

The neutrino mass and $N_{\rm eff}$ constraints follow a similar but less extreme pattern. CMB+PUMA achieves $\sigma(M_\nu) = 0.0086\,\rm eV$, compared to $0.0138\,\rm eV$ for CMB+SKA1-Mid and $0.0987\,\rm eV$ for CMB alone -- roughly a factor of 11 improvement over CMB only. For $N_{\rm eff}$, the corresponding numbers are $0.013$ (CMB+PUMA), $0.018$ (CMB+SKA1-Mid), and $0.085$ (CMB only). One feature worth highlighting is that, unlike in the SI$_\nu$ case, the joint DESI-like+PUMA combination does offer a modest improvement over PUMA alone for $M_\nu$ and $N_{\rm eff}$, going from $0.0086$ to $0.0243\,\rm eV$ and from $0.013$ to $0.025$ respectively when DESI-like is included alongside PUMA. This reflects the more genuinely complementary role of the two surveys in the MI$_\nu$ regime. The Lyman-$\alpha$ forest contributes useful information about the broad-band shape of the matter power spectrum at intermediate scales, which helps break the residual $M_\nu$--$N_{\rm eff}$ degeneracy that PUMA alone cannot fully resolve. The interaction coupling itself, however, remains dominated by PUMA, with the joint combination offering no improvement over PUMA alone for $\log_{10}G_{\rm eff}$.

\begin{figure}[ht!]
    \centering
    \includegraphics[width=0.6\linewidth]{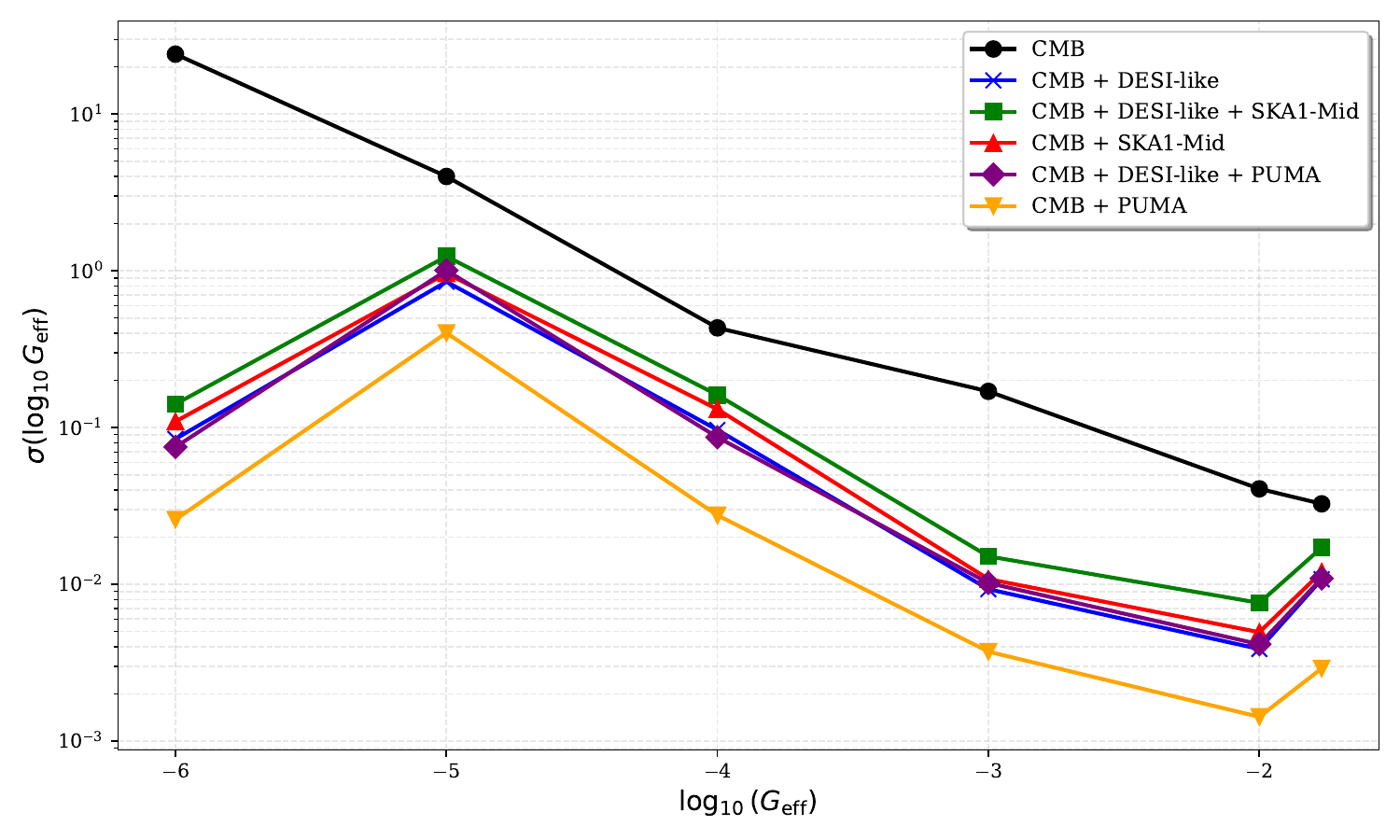}
    \caption[Marginalized $1\sigma$ forecast uncertainty on $\log_{10}G_{\rm eff}$ as a function of the fiducial coupling strength]{\it Marginalized $1\sigma$ forecast uncertainty on $\log_{10}G_{\rm eff}$ as a function of the fiducial coupling strength. The curves contrast the constraining power of six data combinations: CMB alone (black), \textbf{CMB-S4 + DESI-like} Lyman-$\alpha$ auto-spectrum (blue), \textbf{CMB-S4 + SKA1-Mid} cross-spectrum (green), \textbf{CMB-S4 + SKA1-Mid} 21-cm auto-spectrum (red), \textbf{CMB-S4 + PUMA} cross-spectrum (purple), and \textbf{CMB-S4 + PUMA} 21-cm auto-spectrum (orange). All configurations exhibit a broad sensitivity maximum (corresponding to minimum forecast uncertainty) in the SI$_\nu$ regime ($\log_{10}(G_{\rm eff}/{\rm MeV}^{-2}) \approx -3$ to $-1.77$), where the interaction-induced clustering enhancement aligns with the optimal scales of the corresponding survey. Conversely, a pronounced degradation in sensitivity occurs near $\log_{10}G_{\rm eff} \approx -5$ as the signal is mainly amplified near the highly non-linear scales. Notably, the PUMA 21-cm auto-spectrum (orange) provides the most stringent constraints uniformly across the parameter space, uniquely maintaining $\sigma(\log_{10}G_{\rm eff}) \lesssim 0.1$ even at the weakest explored couplings.}
    \label{fig:Geff_sensitivity}
\end{figure}

The results discussed above were each evaluated at fixed fiducial values of $G_{\rm eff}$, and it is worth asking how representative those choices are across the broader parameter space. Fig.~\ref{fig:Geff_sensitivity} represents $\sigma(\log_{10}G_{\rm eff})$ for different values of the fiducial coupling strength from $\log_{10}(G_{\rm eff}/{\rm MeV}^{-2}) = -6$ all the way to $-1.77$, allowing a direct comparison of all six observations across the full MI$_\nu$--SI$_\nu$ range.

In the weak-coupling regime ($\log_{10}G_{\rm eff} = -6$), the forecasted uncertainties across all tracer observables span roughly an order of magnitude. The PUMA 21-cm auto-spectrum provides the most stringent constraints, achieving $\sigma(\log_{10}G_{\rm eff}) \approx 0.025$, whereas combinations involving SKA1-Mid and DESI-like surveys yield uncertainties in the range of $\sigma \approx 0.08 -0.15$. As the coupling strength approaches the moderately interacting fiducial at $\log_{10}G_{\rm eff} = -4$, the constraining power of the PUMA 21-cm observable remains dominant ($\sigma \approx 0.025$), while the cross-spectrum and DESI-like combinations asymptote to $\sigma \approx 0.08-0.13$. 
% In the strongly interacting (SI$\nu$) regime ($\log_{10}G_{\mathrm{eff}} \in [-2, -1.77]$), the uncertainties for all observables converge to their global minima. 
The PUMA 21-cm auto-spectrum achieves an optimal sensitivity of $\sigma \approx 0.001$, and even the least sensitive combinations reach $\sigma \approx 0.004$--$0.005$ in the strongly interacting regime ($\log_{10}G_{\mathrm{eff}} \in [-2, -1.77]$), consistent with the fixed-fiducial results presented in Section~\ref{subsubsec:SI_results}.

Two more specific features are worth noting. Across the entire coupling range, the PUMA 21-cm auto-spectrum outperforms the PUMA cross-spectrum by a factor of roughly 3--10. Within a Fisher framework this reflects the signal-to-noise advantage of the 21-cm auto at the relevant scales, though in practice the cross-spectrum's immunity to single-tracer systematics and foreground contamination makes it the more robust observable for real data analyses. Separately, the SKA1-Mid cross and SKA1-Mid 21-cm auto error bars closely follow each other  across the full coupling range, as do DESI-like and SKA1-Mid cross at weak couplings, suggesting that at moderate interaction strengths the constraining power is roughly equal across the Lyman-$\alpha$ and 21-cm.
Overall, the figure confirms that the qualitative conclusions drawn from the two fixed-fiducial analyses, PUMA's dominance across all regimes and the broad accessibility of the SI$_\nu$ regime, hold uniformly across the full range of coupling strengths explored in this work.
%%%%%%%%%%%%%%%%%%%%%%%%%%%%%%%%%%%%%%%%%%%%%%%%%%%
\section{Chapter Summary and Outlook}
\label{sec:summary}
%%%%%%%%%%%%%%%%%%%%%%%%%%%%%%%%%%%%%%%%%%%%%%%%%%%
In this chapter we have investigated the signatures of early-universe neutrino self-interactions on post-reionization large-scale structure tracers and forecast the precision with which upcoming surveys can constrain the effective coupling $G_{\rm eff}$. Our analysis is primarily focused on two qualitatively distinct interaction regimes, the strongly interacting SI$_\nu$ mode near $\log_{10}(G_{\rm eff}/{\rm MeV}^{-2}) = -1.77$ and the moderately interacting MI$_\nu$ mode near $\log_{10}(G_{\rm eff}/{\rm MeV}^{-2})=-5$. 
We present a combined Fisher matrix forecast analysis for the Lyman-$\alpha$ auto spectrum, 21-cm auto spectrum, and their cross-correlation, considering future surveys such as a DESI-like instrument, SKA1-Mid, and PUMA, followed by a joint analysis incorporating CMB-S4 priors.
% The theoretical framework rests on the effective four-fermion parameterization of neutrino self-interactions, implemented through a modified Boltzmann hierarchy solved with a custom version of \texttt{CLASS}, and the observable power spectra are modeled as biased tracers of the underlying matter field in the mildly non-linear regime including Kaiser redshift-space distortions and FoG damping.

Our forecast analysis outline a consistent and physically transparent scenario. For the ${\rm SI}_\nu$ mode, Lyman-$\alpha$ data alone exhibit a slight degeneracy between $\ln(10^{10}A_s)$ and $\log_{10}G_{\rm eff}$, since both parameters pull on the overall normalization of the matter power spectrum in nearly identical ways. However, combining this with 21-cm intensity mapping data decisively breaks this degeneracy. The 21-cm data independently pin down $A_s$ through the linear-scale regime of the power spectra, after which the residual LSS constraining power is directed almost entirely toward $G_{\rm eff}$. It is important to note that in a CMB-only analysis, this parameter degeneracy persists. However, when combining these multi-tracer LSS constraints with future CMB data, the improvement in overall parameter precision is substantial. The resulting constraints are striking: CMB-S4+PUMA reaches $\sigma(\log_{10}G_{\rm eff}) = 0.0026$, a factor of $\sim 12$ improvement over CMB-S4 alone, and $\sigma(M_\nu) = 0.003\,\rm eV$, sufficient to distinguish the SI$_\nu$ fiducial neutrino mass from the normal hierarchy minimum with high significance. CMB-S4+SKA1-MID achieves comparable but weaker constraints, at $\sigma(\log_{10}G_{\rm eff}) = 0.0063$ and $\sigma(M_\nu) = 0.0044\,\rm eV$, reflecting SKA1-Mid's steeper single-dish noise floor at the scales where the SI$_\nu$ signal is most pronounced.

The MI$_\nu$ mode presents a more challenging but ultimately more rigorous picture. The CMB-only constraint on $\log_{10}G_{\rm eff}$ is effectively uninformative at $\sigma = 3.55$, since the MI$_\nu$ signal leaves no detectable imprint at any CMB multipole accessible to next-generation CMB surveys. Adding a DESI-like Lyman-$\alpha$ survey recovers a factor of $\sim 32$ improvement to $\sigma = 0.111$, but the MI$_\nu$ enhancement at $k \gtrsim 1\,h \, {\rm Mpc}^{-1}$ lies beyond the reach of optical spectroscopy alone, which is severely damped by aliasing noise and Finger-of-God suppression at these scales. PUMA resolves this directly: CMB+PUMA achieves $\sigma(\log_{10}G_{\rm eff}) = 0.043$, nearly two orders of magnitude improvement over CMB alone and nearly a factor of three better than CMB+SKA1-Mid.
This represents the single largest relative gain of any parameter combination across both interaction regimes studied here, and underscores that PUMA is the only realistic path to a meaningful MI$_\nu$ constraint with near-future instrumentation. Unlike in the SI$_\nu$ case, the $\log_{10}G_{\rm eff}$--$M_\nu$ degeneracy persists in a more pronounced way, even after CMB priors are applied, because none of the parameter affects CMB scales directly in this regime, and breaking it requires the joint DESI-like+PUMA combination which improves the neutrino mass constraint to $\sigma(M_\nu) = 0.0086\,\rm eV$.

% The broader implication of our results is clear. 
% In summary, the combination of post-reionization 21-cm intensity mapping and the Lyman-$\alpha$ forest, anchored by future CMB priors, provides a powerful and complementary window into BSM neutrino physics that is qualitatively different from what either probe can achieve alone. For the SI$_\nu$ mode, the cross-correlation breaks the degeneracies that have limited CMB-based analyses and delivers precision constraints on both $G_{\rm eff}$ and $M_\nu$. For the MI$_\nu$ mode, PUMA offers the first realistic prospect of a detection. As SKA1-Mid, PUMA move towards their design sensitivities over the coming decade, the observational program outlined here will be directly testable, and the combination of these datasets with representative future CMB mission like CMB-S4 has the potential to either establish or rule out neutrino self-interactions in the early-universe.

As demonstrated in Chapters~\ref{chap:neutrino_interactions} and~\ref{chap:lya_21cm}, the two-point statistics of the matter field—specifically the power spectrum and its observational tracers via galaxy redshift surveys, the Lyman-$\alpha$ forest, and 21-cm intensity mapping—provide rich, complementary insights into the neutrino sector. However, the power spectrum is limited to capturing only the Gaussian variance of the density field. As the universe evolves, gravitational instability inevitably introduces non-Gaussianity, producing higher-order correlations that remain inaccessible through two-point statistics alone. 
% Relying solely on the power spectrum becomes a real bottleneck when we try to jointly constrain neutrino mass, structure growth, and modifications to General Relativity, since their effects on the power spectrum are highly degenerate. Breaking these degeneracies requires higher-order statistics, and the most obvious tool here is the bispectrum (the Fourier transform of the three-point correlation function). It specifically isolates the non-Gaussian signals driven by non-linear gravitational evolution~\cite{Scoccimarro:1999ed, Verde:1998zr, Gil-Marin:2014sta, Nandi:2024cib}.
Bispectrum is the lowest order statistic sensitive to non-gaussian feature of the underlying matter density field in both real space and redshift space.
% Rather than a mere perturbative correction to the power spectrum, the bispectrum represents a qualitatively distinct observable.
The sensitivity of redshift-space bispectrum multipoles to different triangle configurations allows it to effectively break degeneracies between standard cosmological parameters, RSD parameters, and scale-dependent bias. While observationally successful, $\Lambda$CDM suffers from the fine-tuning and coincidence problems of the cosmological constant~\cite{Weinberg:1988cp, SolaPeracaula:2022hpd}, motivating scalar-tensor alternatives like $f(R)$ gravity that generate cosmic acceleration without finely tuned vacuum energy~\cite{Koyama:2015vza, Sotiriou:2008rp, Linder:2010py}. The evolution of cosmic structure is subject to distinct modifications from massive neutrinos and $f(R)$ gravity; specifically, neutrino free-streaming dampens small-scale clustering~\cite{Lesgourgues:2006nd, Dolgov:2002wy}, whereas $f(R)$ gravity amplifies intermediate-scale clustering through a fifth force, which remains restricted by non-linear chameleon screening~\cite{Khoury:2003aq, Li:2011qda}. Disentangling these competing scale- and time-dependent effects in next-generation survey data is a major challenge. The bispectrum multipole hierarchy offers the critical discriminatory power needed to solve this problem, forming the primary focus of the subsequent chapters.

\part{Higher-Order Statistics as Probes of Massive Neutrinos and Modified Gravity}\label{part:higher-order}
%%%%%%%%%%%%%%%%%%%%%%%%%%%%%%%%%%%%%%%%%%%%%%%%%%%%%%%%%
%% CHAPTER 5: NEUTRINOS AND MODIFIED GRAVITY IN GALAXY BISPECTRUM MULTIPOLES
%%%%%%%%%%%%%%%%%%%%%%%%%%%%%%%%%%%%%%%%%%%%%%%%%%%%%%%%%
\begin{savequote}[8cm]
  What we observe is not nature itself, but nature exposed to our method of questioning.
  \qauthor{--- Werner Heisenberg}
\end{savequote}

% --- Optional Thesis Preamble Additions ---
% \usepackage{amsmath, amssymb, amsthm, graphicx, slashed}
% \usepackage{tabularx}
% \usepackage{booktabs}
% \usepackage{colortbl}
% \usepackage{bm}
% \usepackage{xcolor}
% \usepackage{microtype}
% \usepackage{ragged2e}
% \newcommand{\tc}[1]{\textcolor{red}{#1}}
% \newcommand{\ptext}[1]{\textcolor{blue}{#1}}
% \newcommand{\blue}[1]{\textcolor{blue}{#1}}
% ------------------------------------------

\chapter{Neutrinos and Modified Gravity in Galaxy Bispectrum Multipoles}
\label{chap:bispectrum_multipoles}
\minitoc

\section{Introduction }
\label{sec:ch5_introduction}

In the preceding chapters, we established the framework for coupled perturbations of cold dark matter and massive neutrinos, exploring how their standard free-streaming and beyond-standard-model interactions leave distinct scale-dependent suppression signatures on the linear and mildly non-linear matter power spectrum. While the power spectrum captures the Gaussian variance of the density field and has been widely studied to constrain the logarithmic growth rate $f$ \cite{Peacock:2001gs,Hawkins:2002sg,Guzzo:2008ac,2011ApJ...726....5O,Okumura:2023pxv}, neutrino mass \cite{Upadhye:2017hdl,DESI:2025ejh,Verdiani:2025znc} and, modified gravity~\cite{Linder:2007nu,delaTorre:2016rxm,Rodriguez-Meza:2023rga,Valogiannis:2019nfz}, gravitational instability naturally drives the late-time universe away from Gaussianity. 

This makes higher-order statistics, particularly the bispectrum (the Fourier transform of the three-point correlation function), a powerful and necessary tool. The bispectrum encodes additional information about non-linear gravitational evolution and galaxy bias, making it capable of breaking degeneracies between cosmological parameters \cite{Scoccimarro:1999ed,Verde:1998zr,Gil-Marin:2014sta,Gil-Marin:2016wya,Nandi:2024cib}. This is particularly crucial when testing the foundational pillars of the concordance $\Lambda$CDM model. Despite its empirical success, $\Lambda$CDM suffers from severe theoretical challenges, most notably the fine-tuning and coincidence problems associated with the cosmological constant~\cite{Weinberg:1988cp,Zlatev:1998tr,Sahni:2002kh,Velten:2014nra,SolaPeracaula:2022hpd}. These shortcomings motivate the exploration of alternative explanations, including scalar--tensor extensions such as $f(R)$ gravity, which offer self-consistent models in which cosmic acceleration arises without a finely tuned vacuum~\cite{Koyama:2015vza,Berti:2015itd,deRham:2023byw,Bloomfield:2012ff,Gubitosi:2012hu,Horndeski:1974wa,Crisostomi:2016tcp,Langlois:2015skt,Crisostomi:2016czh,Sotiriou:2008rp,Lobo:2014ara,Linder:2010py,Turner:2007qg}. 

A central challenge is identifying observational signatures that can distinguish these modified gravity (MG) scenarios from General Relativity while robustly isolating the known, degenerate effects of massive neutrinos. Both massive neutrinos and $f(R)$ gravity imprint characteristic, scale- and time-dependent modifications on the growth of structure. While neutrinos suppress small-scale clustering due to free-streaming \cite{Lesgourgues:2006nd,Dolgov:2002wy,Bashinsky:2003tk,lesgourgues_mangano_miele_pastor_2013}, $f(R)$ gravity mediates a fifth force that enhances structure formation on intermediate scales, subject to nonlinear screening mechanisms like the chameleon effect~\cite{Khoury:2003aq,Li:2011qda,Li:2011vk}.

Large-scale galaxy redshift surveys serve as one of the primary arena for testing these phenomena. However, the observed positions of galaxies are affected by their peculiar velocities along the line-of-sight. This effect, known as redshift-space distortion, introduces severe anisotropies. On large scales, the Kaiser effect \cite{Kaiser:1987qv} enhances clustering, while on small scales, random motions suppress clustering, creating the Finger-of-God effect \cite{Jackson:1971sky}. The bispectrum, by virtue of its distinct dependence on triangle configurations and multipoles, provides vital leverage to disentangle these RSD and bias effects from fundamental physics~\cite{Hashimoto:2017klo,Nan:2017oaq,Yankelevich:2018uaz,Philcox:2022frc,Philcox:2022lbx}.

We extend the spherical harmonic decomposition framework introduced in \cite{Bharadwaj:2020wkc,Mazumdar:2020bkm,Mazumdar:2022ynd} to account for the impact of massive neutrinos and the Hu--Sawicki (HS) $f(R)$ gravity model \cite{Hu:2007nk,Sotiriou:2008rp,DeFelice:2010aj,Koyama:2009me} on redshift-space bispectrum anisotropies. Moving beyond earlier analyses that primarily considered lower order multipoles \cite{Scoccimarro:1999ed,Ruggeri:2017dda,Hahn:2019zob,Hahn:2020lou}, we compute the full set of modified bispectrum multipoles $B_L^m(k_1, \mu, t)$ up to all non-zero $L$ and $m$. By highlighting which triangle configurations are most sensitive to deviations from standard $\Lambda$CDM, and evaluating their Signal-to-Noise Ratio for the forthcoming {Euclid} galaxy survey~\cite{Amendola:2016saw,Euclid:2021icp,Euclid:2024vss,Euclid:2024yrr,Euclid:2021qvm,Rhodes:2017nxl,Euclid:2014lvu,Vogt:2024pws,Euclid:2023tog}, we demonstrate the power of the bispectrum multipole hierarchy as a precise, complementary probe for next-generation cosmology.

The chapter is organized as follows. In Sec.~\ref{sec:ch5_bispectrum_formalism}, we establish the mathematical formalism for the redshift-space galaxy bispectrum, outlining standard perturbation theory and the expansion into anisotropic multipoles. Sec.~\ref{sec:ch5_neutrino_modifications} introduces the effects of massive neutrinos into this framework, examining the modified perturbation kernels and the resulting real- and redshift-space multipole signatures. In Sec.~\ref{sec:ch5_fR_modifications}, we detail the impact of Hu--Sawicki $f(R)$ gravity, exploring the modified gravitational dynamics, perturbation kernels, and their multipole signatures alongside the effects of  galaxy bias and velocity dispersion. Sec.~\ref{sec:ch5_formalism_snr} presents Fisher matrix forecasts to evaluate SNR for detecting both massive neutrino and $f(R)$ gravity signatures with future {Euclid}-like surveys. Finally, we summarize our main findings and discuss their implications in Sec.~\ref{sec:ch5_discussions}.
% ------------------------------------------------------------------
%%%%%%%%%%%%%%%%%%%%%%%%%%%%%%%%%%%%%%%%%%%%%%%%%%%%%%%%%%%%%%%%%%%%%%%%%%%%%
\section{The Redshift-Space Galaxy Bispectrum}
\label{sec:ch5_bispectrum_formalism}
%%%%%%%%%%%%%%%%%%%%%%%%%%%%%%%%%%%%%%%%%%%%%%%%%%%%%%%%%%%%%%%%%%%%%%%%%%%%%
%%%%%%%%%%%%%%%%%%%%%%%%%%%%%%%%%%%%%%%%%%%%%%%%%%%%%%%%%%%%%%%%%%%%%%%%%%%%%
\subsection{Standard Perturbation Theory and the Induced Bispectrum}
\label{subsec:ch5_spt}
%%%%%%%%%%%%%%%%%%%%%%%%%%%%%%%%%%%%%%%%%%%%%%%%%%%%%%%%%%%%%%%%%%%%%%%%%%%%%
The large-scale distribution of matter in the Universe can be understood through the lens of cosmological perturbation theory. The matter density field is written as a sum of a homogeneous component and a perturbation: $\rho(\mathbf{x},\eta) = \bar{\rho}(\eta)\left[1 + \delta(\mathbf{x},\eta)\right]$, where $\bar{\rho}(\eta)$ scales as $\eta^{-2}$ during the matter-dominated epoch (MDE). Within the Einstein-de Sitter approximation, valid deep in the MDE, time and scale dependence decouple, allowing the density contrast to be expressed as a perturbative series \cite{Bernardeau:2001qr,Fasiello:2022lff}:
\begin{equation}
    \delta(\mathbf{k},\eta) = \sum_{n=1}^{\infty} \delta_n(\mathbf{k},\eta).
\end{equation}
Each $\delta_n$ is a convolution over $n$ linear fields ($\delta_1$), weighted by symmetrized kernels $F_n$, which encapsulate mode couplings in the mildly non-linear regime:
\begin{align}
    \delta_n(\mathbf{k},\eta) &= \int \prod_{i=1}^n \frac{d^3\mathbf{k}_i}{(2\pi)^3} \delta^{(3)}_{\mathrm{D}} F_n(\mathbf{k}_1,\ldots,\mathbf{k}_n) \times  \nonumber \prod_{i=1}^n \delta_1(\mathbf{k}_i).
\end{align}
Similarly, the velocity divergence field $\theta(\mathbf{k},\eta)$ admits an analogous expansion with kernels $G_n$ \cite{Scoccimarro:1995if,Scoccimarro:1999ed}. If one assumes a Gaussian initial condition, the three-point correlation function (3PCF) of the linear density field vanishes by Wick's theorem~\cite{Wick:1950ee,Desjacques:2010jw}. However, gravitational evolution induces non-Gaussianities, rendering the bispectrum non-zero at tree level.

At second order, the kernels $F_2$ and $G_2$ take the following form in the standard EdS universe~\cite{Bernardeau:2001qr,Scoccimarro:1995if}:
\begin{equation}
F_2(\mathbf{k}_1,\mathbf{k}_2) = \frac{5}{7} + \frac{\mathbf{k}_1 \cdot \mathbf{k}_2}{2}\left(\frac{1}{k_1^2} + \frac{1}{k_2^2}\right) + \frac{2}{7} \frac{(\mathbf{k}_1 \cdot \mathbf{k}_2)^2}{k_1^2 k_2^2},
\label{eq:ch5_F2_kernel}
\end{equation}
\begin{equation}
G_2(\mathbf{k}_1,\mathbf{k}_2) = \frac{3}{7} + \frac{\mathbf{k}_1 \cdot \mathbf{k}_2}{2}\left(\frac{1}{k_1^2} + \frac{1}{k_2^2}\right) + \frac{4}{7} \frac{(\mathbf{k}_1 \cdot \mathbf{k}_2)^2}{k_1^2 k_2^2}.
\label{eq:ch5_G2_kernel}
\end{equation}

The tree-level matter bispectrum is given by:
\begin{equation}
    B(\mathbf{k}_1,\mathbf{k}_2,\mathbf{k}_3) = V^{-1}\, \langle \delta_2(\mathbf{k}_1) \delta_1(\mathbf{k}_2) \delta_1(\mathbf{k}_3) + \text{cyc...} \rangle,
    \label{eq:ch5_B_def}
\end{equation}
where ``${\rm cyc}...$'' represent cyclic permutations. The bispectrum is non-zero whenever any of the density field is of $2^{\rm nd}$ order and the condition for a closed triangle in Fourier space (\textit{i.e.} $\mathbf{k_1}+\mathbf{k_2}+\mathbf{k_3}= \mathbf{0}$) holds. 

 In order to parametrize any triangle in $k$ space, one needs total nine parameters that describe the coordinates of each vertex of the triangle. Translational invariance reduces the number of parameters to six, and rotational invariance about the line-of-sight further reduces the total number to five. In real space
\footnote{Real space refers to the true distribution of matter
in the universe, unaffected by distortions due to peculiar velocities, 
in contrast to redshift-space where observed positions are altered by these velocities along the line-of-sight. The real space is used in the context of  both $\mathbf{x}$ and 
its Fourier conjugate $\mathbf{k}$. We indicate real and redshift-space by superscripts `$r$'
and `$s$' respectively.}, the bispectrum $B^r(\mathbf{k_1},\mathbf{k_2},\mathbf{k_3})$ depends on the shape and size of the triangle and is independent of the orientation of the triangle. Therefore, the bispectrum can be described either by the length of the three $\mathbf{k}$ sides of the triangle, or by lengths of any of those two sides and the angle between them. Throughout the chapter, we parametrize the size of the triangle by $k_1$ with $k_1 = |{\mathbf{k_1}}|$ and the shape dependency is parametrized by $t=k_2/k_1$ and $\mu = \cos{\theta}=-(\mathbf{k_1}\cdot\mathbf{k_2})/ (k_1 k_2)$, where $\theta$ is the angle between  $\mathbf{k_1}$ and $-\mathbf{k_2}$. We also introduce another ratio, $s=k_3/k_1 =\sqrt{1-2\mu t +t^2}$  in order to simplify analytic expressions. We further impose a condition $k_1 \geq k_2 \geq k_3$ to identify only the unique triangles. This sets limits on $\mu$ and $t$, and for a fixed $k_1$, $\mu$ and $t$ vary within
\begin{eqnarray}
0.5 \le t, \, \mu \le 1 \, \, {\rm and}\, \,2 \, \mu \, t \ge 1   \, .  
\end{eqnarray}
The configuration space spanned by $(\mu, t)$ encodes distinct triangle shapes: $(\mu \to 1, t \to 1)$ represents squeezed triangles, $(\mu \to 1, t \to 1/2)$ marks stretched configurations, and along $\mu = 1$, all vectors are aligned, forming linear triangles \cite{Bharadwaj:2020wkc}. See Sec.~\ref{sec:bispectrum} for more details on the triangular configuration in the $(\mu,t)$ space.
%%%%%%%%%%%%%%%%%%%%%%%%%%%%%%%%%%%%%%%%%%%%%%%%%%%%%%%%%%%%%%%%%%%%%%%%%%%%%
\subsection{Anisotropic Bispectrum Multipoles in Redshift Space}
\label{subsec:ch5_anisotropic_multipoles}
%%%%%%%%%%%%%%%%%%%%%%%%%%%%%%%%%%%%%%%%%%%%%%%%%%%%%%%%%%%%%%%%%%%%%%%%%%%%%
In redshift-space, peculiar velocities introduce anisotropy in the apparent galaxy distribution called redshift-space distortion. Due to this anisotropy, the bispectrum depends not only on the shape and size of the triangle  but also on the orientation of the triangle with respect to the line-of-sight. This orientation can be specified by the cosines of the angles between $\mathbf{k_1}, \mathbf{k_2}, \mathbf{k_3}$ and LoS direction $\hat{\mathbf{n}}$. Let us define $\mu_i= (\mathbf{k_i}\cdot\hat{n})/k_i $ where $i=1,2$ and $3$. In order to fully quantify the anisotropy of the bispectrum in redshift-space, it is necessary to consider triangles of all possible orientations. We follow the prescription outlined in Sec.~\ref{sec:bispectrum} and choose a reference triangle in the $x-z$ plane such that,
\begin{eqnarray}
    \mathbf{k_1} = k_1 \hat{z}\,,\\
    \mathbf{k_2} = k_1 t \left[ -\mu\hat{z} + \sqrt{1-\mu^2}\hat{x} \right]\,
\end{eqnarray}
and $\mathbf{k_3}=-(\mathbf{k_1}+\mathbf{k_2})$. This reference triangle can be rotated to obtain all possible orientations and the rotations can be parametrized using the Euler angles ($\alpha,\beta,\gamma$) which refer to successive rotations along the $z,y$ and $x$ axes respectively \cite{Bharadwaj:2020wkc,Mazumdar:2020bkm,Mazumdar:2022ynd}. Therefore, the bispectrum in redshift-space, denoted by $B^s$, is a function of six variables: $(k_1,\mu,t,\alpha,\beta,\gamma)$. Note here that, $\mu_i$'s are independent of $\alpha$, as the rotation along the $z$ axis coincides with $\hat{\mathbf{n}}$ ($=\hat{\mathbf{z}}$). So, we have the following coordinate to describe the orientation of the triangle after the Euler rotation,
\begin{eqnarray}\label{eq:coordinate}
\mu_1 &=& p_z \nonumber \\
\mu_2 &=&-\mu p_z - \sqrt{1-\mu^2} p_x  \\
\mu_3 &=& -(\mu_1 k_1+\mu_2 k_2)/k_3=-s^{-1} [(1-t \mu) p_z + t \sqrt{1-\mu^2} p_x] \nonumber\, ,
\end{eqnarray}
where $p_z =\cos{\beta}$ and $p_x =-\sin{\beta}\cos{\gamma}$ are components of a unit vector $\hat{\mathbf{p}}$.

As mentioned previously, we are interested in the galaxy bispectrum in the presence of redshift-space anisotropies. Galaxies serve as tracers of the underlying matter density field; however, what we observe in redshift-space is the galaxy over-density, not just the matter over-density. The galaxy density contrast is related to the matter density contrast through bias parameters, which encapsulate the complex physics of galaxy formation. These bias models can range from simple linear relations to more intricate non-linear ones, depending on the details of the formation processes. Following~\cite{Desjacques:2016bnm}, the galaxy density contrast can be modelled as,
\begin{eqnarray}
    \delta_{\rm g}(k,\eta)=b_1 \delta_{\rm m}(k,\eta)+b_2 (\delta_{\rm m}^2(k,\eta)-\langle \delta(k,\eta)^2 \rangle)+b_{\rm t} S_{\rm m}+... ,
    \label{eq:galaxy_bias}
\end{eqnarray}
where $\delta_{\rm m}$ and $\delta_{\rm g}$ are underlying matter density and galaxy density contrast respectively, $b_1$ is the linear bias and $b_2$ is the non-linear bias parameter. $b_{\rm t}$\footnote{Following \cite{Gil-Marin:2014sta}, the kernel that generates the tidal bias is simply a rescaling of $F_2(k_1,\mu,t)\rightarrow F_2(k_1,\mu,t)+\frac{2 b_{\rm t}}{3 b_1}\mathcal{L}_2(\mu)$, where $\mathcal{L}_2$ is the Legendre polynomial of order 2. Also following \cite{2009JCAP...08..020M,Chan:2012jj,Baldauf:2011bh}, the tidal bias can be written in terms of the linear bias, $b_{\rm t} = - \frac{2}{7}(b_1-1)$. We verified that including a tidal bias of up to $b_t = -0.4$ results in a negligible change to the SNR; thus, we safely neglect it in our main analysis.} 
is tidal bias corresponding to the matter tidal tensor $S_{\rm m}$. In general, all these bias parameters are scale- and time-dependent.
Adopting the above-mentioned bias modelling and keeping terms up to $b_2$, the bispectrum in redshift-space can be expressed in terms of $\mu_i$'s \cite{Scoccimarro:1999ed,Slepian:2016weg,Gil-Marin:2014sta} as follows,
\begin{eqnarray}\label{eq:bispectrum_eq1}
B^s(\mathbf{k_1},\mathbf{k_2},\mathbf{k_3}) &=& 2  b_1^{-1}(1+\beta_1 \mu_1^2)(1+\beta_1 \mu_2^2)\Big\{ F_2(\mathbf{k_1},\mathbf{k_2})+{\gamma_2 \over 2}
+ \mu_3^2\beta_1 G_2(\mathbf{k_1},\mathbf{k_2})
\nonumber \\ &-&\frac{b_1 \beta_1 \mu_3 k_3}{2} \Big[ {\mu_1\over k_1}(1+\beta_1 \mu_2^2) 
+ {\mu_2\over k_2}(1+\beta_1 \mu_1^2)\Big]\Big\} P(k_1) P(k_2) + 
{\rm cyc ...} ,
\end{eqnarray}
where $\mu_i$'s are defined in Eq.~\ref{eq:coordinate} and $\beta_1$ is related to the 
logarithmic growth rate through $\beta_1=f/b_1$ and $\gamma_2 \equiv b_2/b_1$. 
We adopt the approach outlined in \cite{Scoccimarro:1999ed} and \cite{Mazumdar:2020bkm}
and quantify the redshift-space anisotropy of the bispectrum by expanding it in spherical harmonics with respect to $\hat{\mathbf{p}}$,
\begin{eqnarray}
{B}^{m}_{L}(k_1,\mu,t) =\sqrt{\frac{(2 L +1)}{4 \pi}} \int [Y^m_{L}(\mathbf{\hat{p}})]^* B^s(k_1,\mu,t,\mathbf{\hat{p}}) \, d\Omega_{\mathbf{\hat{p}}} \, ,
\label{eq:bispectrum_sh}
\end{eqnarray}
where $Y_{L}^{m}(\mathbf{\hat{p}})$ are the spherical harmonics covering the $4 \pi$ steradians of the sky $(\beta \in [0, \pi]$, $\gamma \in [0, 2\pi])$. Considering flat-sky approximation \cite{Hamilton:1997zq}, it is possible to show that only the even $L$'s are non-vanishing.
Further, the multipoles are real, obeying the property $B_{L}^{-m} = (-1)^m B_{L} ^{m}$,
and have non-zero values for $0 \leq L \leq 8$ and $0 \leq m \leq 6$. 
The framework described above can now be straightforwardly extended beyond the standard $\Lambda$CDM model to extract cosmological information regarding massive neutrinos and alternative theories of gravity.
% ------------------------------------------------------------------
%%%%%%%%%%%%%%%%%%%%%%%%%%%%%%%%%%%%%%%%%%%%%%%%%%%%%%%%%%%%%%%%%%%%%%%%%%%%%
\section{Massive Neutrinos in the Bispectrum}
\label{sec:ch5_neutrino_modifications}
%%%%%%%%%%%%%%%%%%%%%%%%%%%%%%%%%%%%%%%%%%%%%%%%%%%%%%%%%%%%%%%%%%%%%%%%%%%%%
%%%%%%%%%%%%%%%%%%%%%%%%%%%%%%%%%%%%%%%%%%%%%%%%%%%%%%%%%%%%%%%%%%%%%%%%%%%%%
\subsection{Neutrino-Corrected Perturbation Kernels}
\label{subsec:ch5_neutrino_kernels}
%%%%%%%%%%%%%%%%%%%%%%%%%%%%%%%%%%%%%%%%%%%%%%%%%%%%%%%%%%%%%%%%%%%%%%%%%%%%%
Massive neutrinos become non-relativistic well inside the matter-dominated epoch. The fraction of total neutrino mass over the total matter is $f_\nu =\Omega_{\nu}/\Omega_{{\rm m}}$. In the fluid approximation, the effective sound speed of neutrinos $c_s(\eta)$ is approximated by their thermal velocity dispersion $\sigma_v(\eta)$ \cite{Shoji:2010hm,Levi2016tlf}. This introduces a comoving free-streaming scale:
\begin{eqnarray}
k_{\mathrm{FS}}(\eta) &\equiv & \sqrt{\frac{3}{2}} \, \frac{\mathcal{H}(\eta)}{c_s(\eta)} 
\simeq \frac{3 \sqrt{a(\eta)\, \Omega_m}}{2} \left( \frac{m_\nu}{\mathrm{eV}} \right) h \, \mathrm{Mpc}^{-1}\, .
\label{eq:ch5_kfs}
\end{eqnarray}
For modes with $k \gg k_{\rm FS}$, the free-streaming motion suppresses the formation of structures. Analytical studies show that the matter bispectrum experiences a suppression of $\sim (1-13 f_\nu)$ \cite{Fuhrer:2014zka,Blas:2014hya,Levi2016tlf}. 

Considering neutrinos and CDM in a two-fluid framework, modifications to the growth factor $D(k,\eta)^{f_\nu \neq 0} = (1-\frac{3}{5}f_\nu)D(k,\eta)^{f_\nu=0}$ lead to modified PT kernels \cite{Wong:2008ws}. We denote the modified density and velocity kernels by $\Tilde{F}$ and $\Tilde{G}$:
\begin{eqnarray}
\label{eq:ch5_nu_modified_kernel_F}
\Tilde{{F}}_2(\mathbf{k}_1,\mathbf{k}_2) &= \frac{15A_1 + 2A_4}{21} \mathcal{L}_0(\mathbf{\hat{k}_1}\cdot \mathbf{\hat{k}_2}) + \frac{1}{2}\left( A_2\frac{k_1}{k_2}+ A_3\frac{k_2}{k_1}\right)   \times \mathcal{L}_1(\mathbf{\hat{k}_1}\cdot \mathbf{\hat{k}_2}) \nonumber \\&+ \frac{4A_4 }{21}\mathcal{L}_2(\mathbf{\hat{k}_1}\cdot \mathbf{\hat{k}_2}),
\end{eqnarray}
\begin{eqnarray}
\label{eq:ch5_nu_modified_kernel_G}
\Tilde{G}_2(\mathbf{k}_1,\mathbf{k}_2) &= \frac{12C_1 + 4C_4}{21} \mathcal{L}_0(\mathbf{\hat{k}_1}\cdot \mathbf{\hat{k}_2}) 
+ \frac{1}{2}\left( C_2\frac{k_1}{k_2}+C_3\frac{k_2}{k_1}\right)  \mathcal{L}_1(\mathbf{\hat{k}_1}\cdot \mathbf{\hat{k}_2}) \nonumber \\&+ \frac{8C_4 }{21}\mathcal{L}_2(\mathbf{\hat{k}_1}\cdot \mathbf{\hat{k}_2}).
\end{eqnarray}
where $\mathcal{L}_{L}$ are Legendre polynomials of order $L$, and the $A$ and $C$ coefficients are defined via the logarithmic growth rate $f(k_i)$ and the linear kernel matrix $\sigma^{(2)}(k_1,k_2)$ \cite{Wong:2008ws}:
\begin{eqnarray}
\label{eq:ch5_nu_corrected_matrix}
&\sigma^{(2)}(k_1,k_2)=\frac{1}{\mathcal{N}^{(2)}}
    \begin{bmatrix}
                2\omega^{(2)}+1 &2\\
                3(1-f_{\nu})&2\omega^{(2)}
    \end{bmatrix},\\
    &\omega^{(2)}(k_1,k_2)=f(k_1)+f(k_2),\nonumber\\
    &\mathcal{N}^{(2)}=(2\omega^{(2)}+3)(\omega^{(2)}-1)+3f_{\nu}. \nonumber
\end{eqnarray}

Using the modified growth factor, $\Tilde{F_2}$ can be explicitly written up to first order in $f_\nu$ as:
\begin{eqnarray}
\Tilde{F}_{12}(\mu,t) &=& \frac{1}{14} \left(4 \mu ^2-7 \mu  t-\frac{7 \mu }{t}+10\right)-\frac{6 f_\nu}{245} (-1+\mu^2)\, ,\nonumber\\
\Tilde{F}_{23}(\mu,t)&=&\frac{7 \mu +\left(3-10 \mu ^2\right) t}{14 t s^2}-\frac{6f_\nu}{245 s^2} (-1+(\mu-t)^2/s^2)\, ,\nonumber \\
\Tilde{F}_{31}(\mu,t)&=&\frac{t^2 \left(-10 \mu ^2+7 \mu  t+3\right)}{14 s^2}-\frac{6f_\nu}{245 s^2} (-1+(\mu t-1)^2/s^2) \nonumber \,.
\label{eq:ch5_modified_kernelF2_nu}
\end{eqnarray}
Similarly, the modified $G_2$ kernels are:
\begin{eqnarray}
\Tilde{G}_{12}(\mu,t) &=& \frac{1}{14} \left(8 \mu ^2-7 \mu  t-\frac{7 \mu }{t}+6\right) + f_\nu \frac{3}{490}\left(-34+49(t+1/t)\mu-64 \mu^2 \right) \, ,\nonumber \\
\Tilde{G}_{23}(\mu,t)&=&-\frac{ 6 \mu ^2 t+t-7 \mu}{14 s^2 t}-f_\nu \frac{3}{490 s^2 t}(-49\mu+t(15+34\mu^2)) \, , \nonumber \\
\Tilde{G}_{31}(\mu,t)&=&\frac{t^2 \left(-6 \mu ^2+7 \mu  t-1\right)}{14 s^2} +f_\nu \frac{3 t^2}{490 s^2}(15-49 \mu t+34\mu^2) \nonumber \, .
\label{eq:ch5_modified_kernelG2_nu}
\end{eqnarray}
Here $\Tilde{F}_{ij}=\Tilde{F}(\mathbf{k}_i,\mathbf{k}_j)$ and $\Tilde{G}_{ij}$ is defined similarly.
As previously pointed out by \cite{Kamalinejad:2020izi}, the density kernels have corrections in the coefficients of Legendre polynomial $\mathcal{L}_0$ and $\mathcal{L}_2$. However, this is not generically true for $\Tilde{F}_{23}$ and $\Tilde{F}_{31}$ terms, where there are corrections to $\mathcal{L}_1$ also. In each $\Tilde{G}_{ij}$ terms, all the Legendre polynomials are affected by the neutrino mass. 
%%%%%%%%%%%%%%%%%%%%%%%%%%%%%%%%%%%%%%%%%%%%%%%%%%%%%%%%%%%%%%%%%%%%%%%%%%%%%
\subsection{Real Space Corrections}
\label{subsec:ch5_real_space_nu}
%%%%%%%%%%%%%%%%%%%%%%%%%%%%%%%%%%%%%%%%%%%%%%%%%%%%%%%%%%%%%%%%%%%%%%%%%%%%%
We define the reduced bispectrum in real space as \cite{Bharadwaj:2020wkc}:
\begin{eqnarray}
    Q^r(k_1,\mu,t)= {b_1 \, B^r(k_1,\mu,t)\over 3 [P^{r}(k_1)]^2}\, . 
\label{eq:ch5_real_Q_nu}
\end{eqnarray}
\begin{figure}
    \centering
    \includegraphics[width=0.5\linewidth]{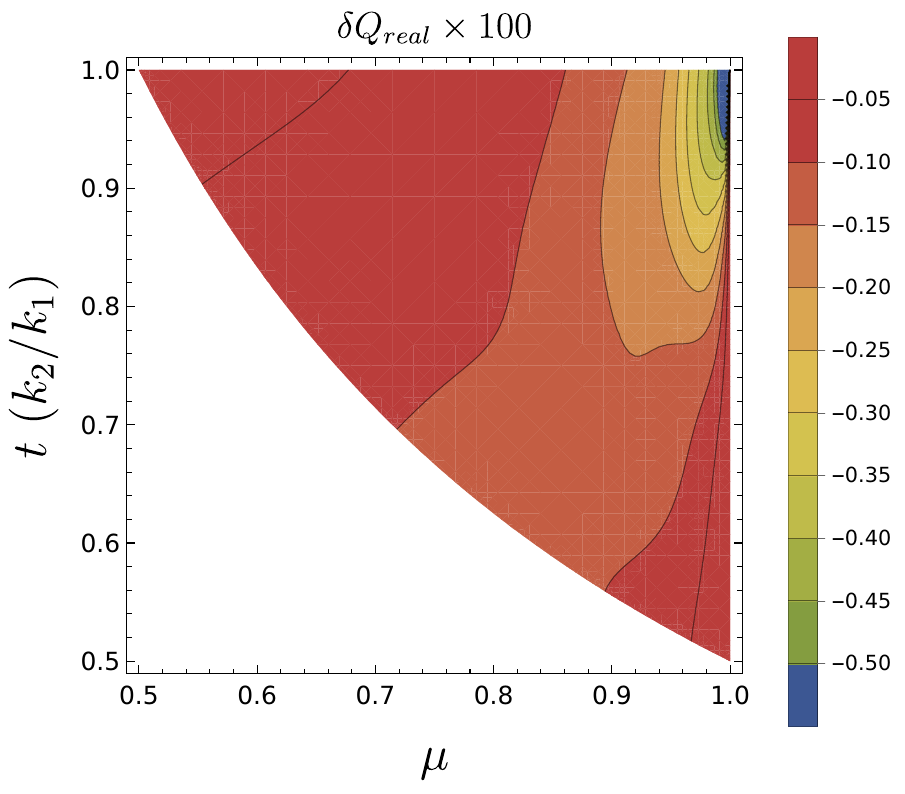}
    \caption[Difference in the real-space reduced bispectrum induced by massive neutrinos with total mass $\sum m_\nu =0.12 \, {\rm eV}$]{\it Difference in the real-space reduced bispectrum, $\delta Q_{\rm real}=Q_{\rm real}^{f_{\nu}= 0}-Q_{\rm real}^{f_{\nu}\neq 0}$, induced by massive neutrinos with total mass $\sum m_\nu =0.12 \, {\rm eV}$. We fix $k_1 =0.2\, {\rm Mpc}^{-1}$, linear bias $b_1=1.18$, and non-linear bias $\gamma_2=-0.9$ at $z = 0.7$. The correction remains small across all configurations, typically below $0.1\%$.}
    \label{fig:nu_real_space_B_correction}
\end{figure}

In Fig.~\ref{fig:nu_real_space_B_correction}, we present the difference in $Q^r$ coming from the modification of the PT kernels only. For an equilateral configuration, $Q^r$ in the presence of massive neutrinos is:
\begin{eqnarray}
Q^{ r}(1/2,1)=\left(\frac{4}{7}+\frac{9}{245} f_\nu +\gamma_2 \right) \, ,
\label{eq:ch5_equilateral_limit_nu}
\end{eqnarray}
The neutrino-induced corrections are degenerate with the non-linear bias parameter $\gamma_2$. Considering $\gamma_2=0$, the correction is very small ($\Delta Q \approx -0.06 \%$). However, assuming a negative non-linear bias $\gamma_2=-0.9$, the correction increases to $\sim 0.1 \%$ for $f_\nu=0.01$. The small percentage difference motivates exploring the redshift-space bispectrum, where RSD amplifies these effects.
%%%%%%%%%%%%%%%%%%%%%%%%%%%%%%%%%%%%%%%%%%%%%%%%%%%%%%%%%%%%%%%%%%%%%%%%%%%%%
\subsection{Redshift-Space Multipole Signatures}
\label{subsec:ch5_redshift_space_nu}
\begin{figure*}
    \centering
    \subfloat{\includegraphics[width=0.3\columnwidth]{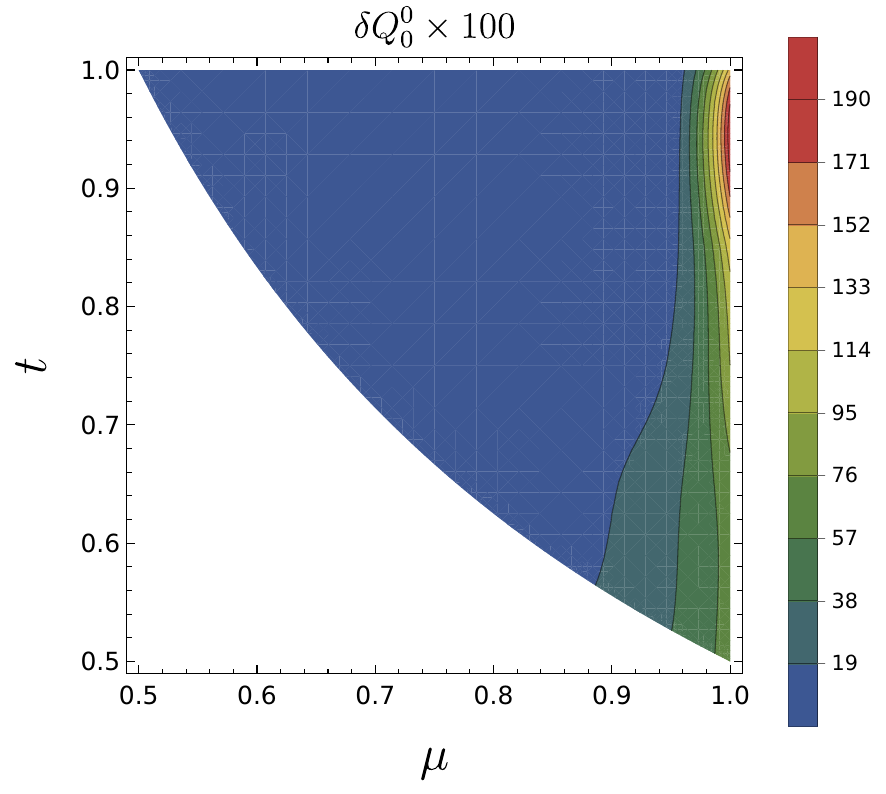}}
    \subfloat{\includegraphics[width=0.3\columnwidth]{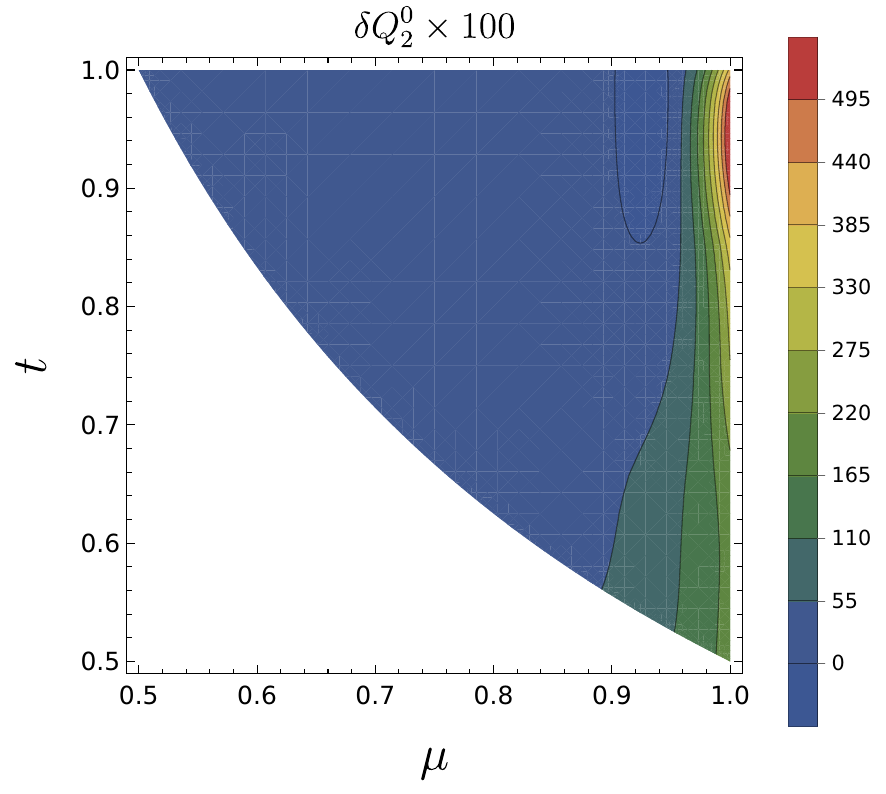}}
    \subfloat{\includegraphics[width=0.3\columnwidth]{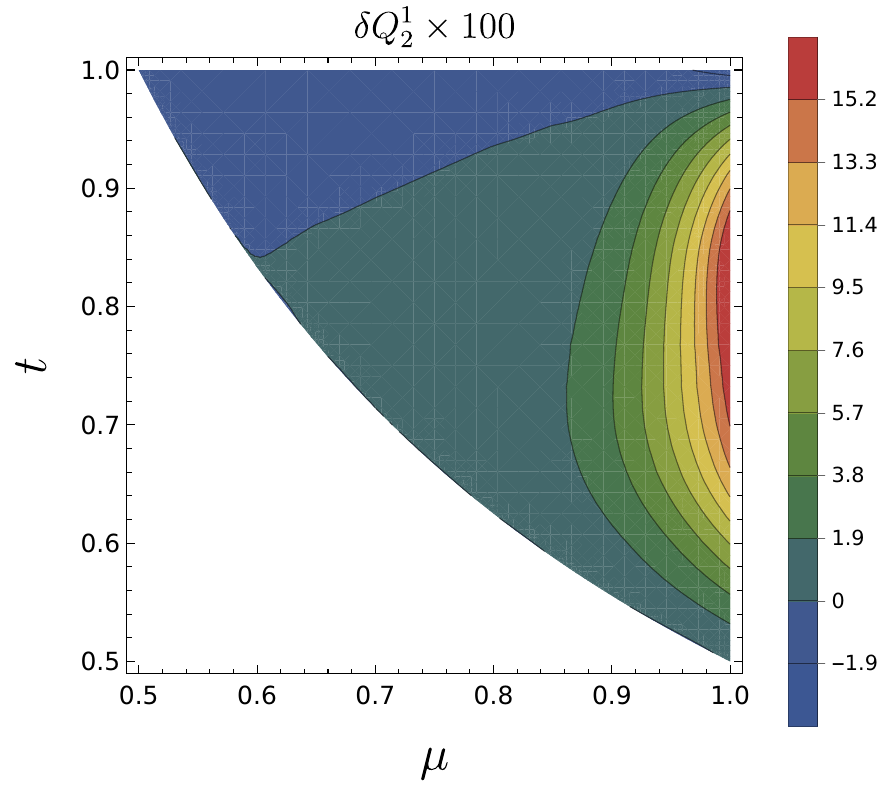}}
    \quad
    \subfloat{\includegraphics[width=0.3\columnwidth]{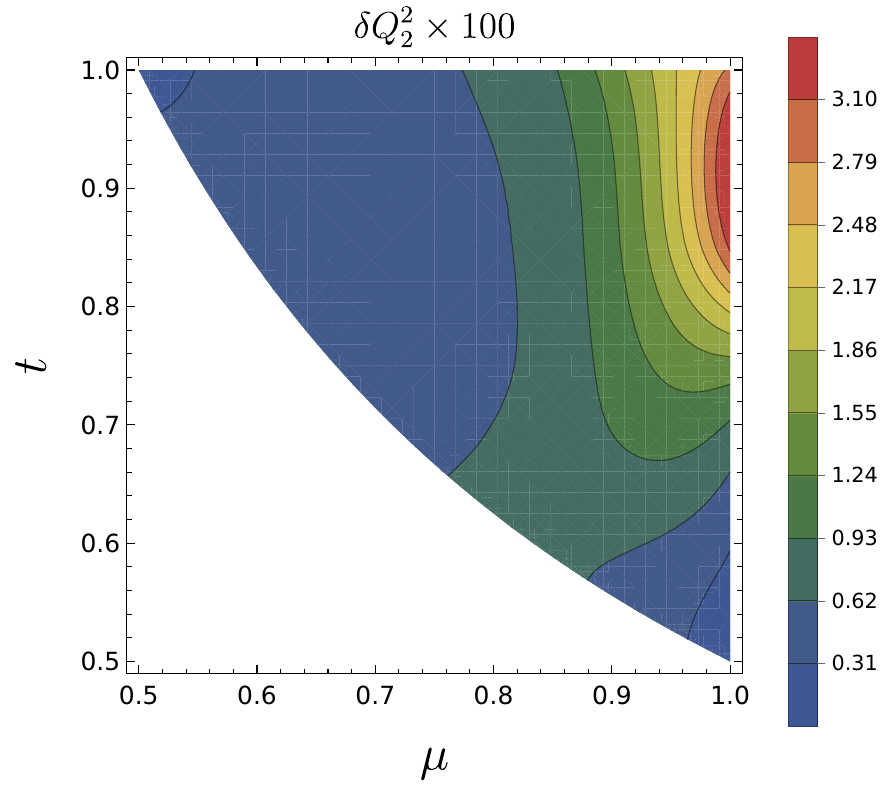}}
    \subfloat{\includegraphics[width=0.3\columnwidth]{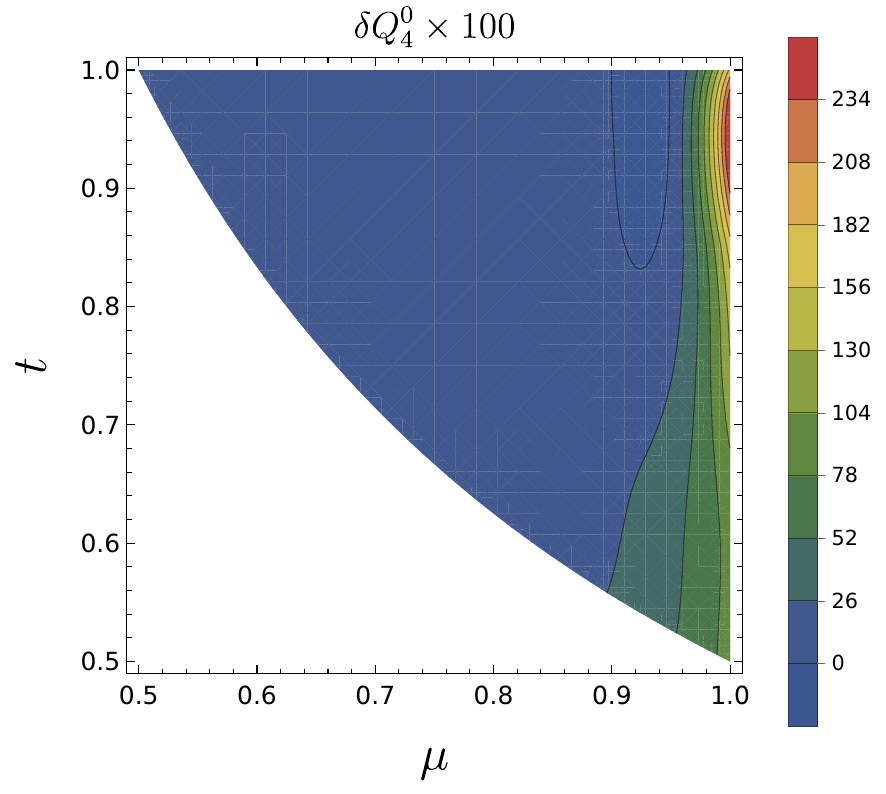}}
    \subfloat{\includegraphics[width=0.3\columnwidth]{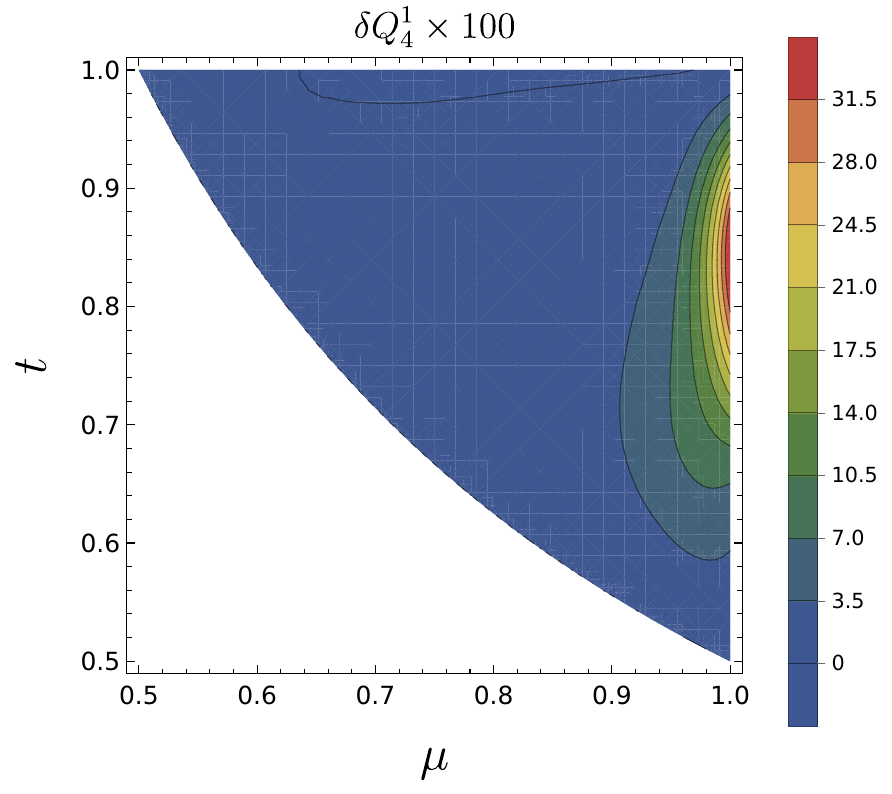}}
    \caption[Fractional difference $\delta Q_L^m$ in the reduced bispectrum multipoles induced by massive neutrinos ($\sum m_\nu = 0.12\,\mathrm{eV}$)]{\it Fractional difference $\delta Q_L^m$ in the reduced bispectrum multipoles induced by massive neutrinos ($\sum m_\nu = 0.12\,\mathrm{eV}$). Compared to real-space, neutrino effects are significantly amplified in redshift-space. The largest deviations occur near linear triangle configurations ($\mu\rightarrow1$), reaching the percent level.}
    \label{fig:nu_qlm_1}
\end{figure*}

%%%%%%%%%%%%%%%%%%%%%%%%%%%%%%%%%%%%%%%%%%%%%%%%%%%%%%%%%%%%%%%%%%%%%%%%%%%%%
We define the dimensionless reduced bispectrum multipoles in redshift-space as \\ $Q_L^m (k_1,\mu,t)= b_1 B_L^m (k_1,\mu,t) / 3 [P(k_1)]^2$. We evaluate this at $z=0.7$, fixing $b_1 = 1.18$, $\gamma_2 = -0.9$, $\sum m_\nu = 0.12\, {\rm eV}$, and $k_1 = 0.2 \, {\rm Mpc}^{-1}$. Figure~\ref{fig:nu_qlm_1} illustrates the variation $\delta Q_L^m={Q_L^m |}_{f_\nu=0}-{Q_L^m |}_{f_\nu \neq 0}$.

In contrast to real space, redshift-space bispectrum multipoles exhibit substantially larger deviations. Among the non-zero multipoles, $Q_0^0$, $Q_2^0$, and $Q_4^0$ display qualitatively similar structures. In each case, the maximum deviation occurs near $\mu \to 1$ and $t \approx 0.94$, corresponding to $k_1 \approx k_2$ and $k_3 = k_{\rm eq}$, where $k_{\rm eq}$ is the scale at matter-radiation equality. 

In absence of neutrinos, the enhancement of $Q_0^0$ due to RSD anisotropy in the equilateral limit is found to be $\sim 2.8$ times $Q^r$, whereas in the linear configuration $Q_0^0 \approx 4.2 \, Q^r$. We focus on the differences in the multipoles ($\delta Q_L^m$) induced by neutrinos. At ($\mu \to 1, t \approx 0.94$) in $Q_0^0$ multipole, we find a fractional change of approximately $1.1\%$ due to neutrino mass $\sum m_\nu=0.12\, {\rm eV}$. Although the percentage difference, defined as $(\delta Q_L^m \times 100)/{Q_L^m |}_{f_\nu =0}$, peaks in the equilateral limit at ($\mu = 1/2$, $t \to 1$) with a residual of $\sim 2.8 \%$, this corresponds to a region where the absolute value of the bispectrum in standard scenario is itself small and thus harder to observe. It is important to note that the absolute difference, rather than the percentage change, is what matters in our analysis, and we will see that linear triangle configurations are more promising from a signal-to-noise perspective.

The largest anisotropy in $Q_2^0$ in the standard scenario occurs at linear triangles irrespective of the value of $t$ (where $Q_2^0 \approx 2 \, Q_0^0$). The pattern in $Q_4^0$ is almost similar to $Q_2^0$ except that it is subdominant ($Q_4^0 \approx 0.7 \, Q_0^0)$. The maximum difference in $Q_2^0$ in presence of neutrinos as presented in Fig.~\ref{fig:nu_qlm_1} correspond to $\sim 1.41\%$ at ($\mu \to 1$, $t \approx 0.94$). Similarly, the maximum difference in the presence of neutrinos in $Q_4^0$ multipole occurs at the same position with a residual of $1.74\%$. 

In the absence of neutrinos, $Q_2^1$ and $Q_2^2$ multipoles peak in the squeezed limit. At ($\mu \approx 0.9994, t \approx 0.954$), $Q_2^1$ is found to be approximately 0.3 times $Q_0^0$, whereas $Q_2^2$ is more subdominant with $Q_2^2 \approx 0.08 \, Q_0^0$. In the presence of massive neutrinos, deviation in $Q_2^1$ from the standard scenario is found to be $\sim 1.4\%$ at the squeezed limit. For $Q_2^2$, the maximum difference occurs at ($\mu \approx 0.999$, $t \approx 0.97$) with corresponding percentage change $\sim 1.04 \%$. From Fig.~\ref{fig:nu_qlm_1}, we further observe that the $Q_4^1$ multipole exhibits its maximum deviation close to linear triangles. The peak occurs at ($\mu \approx 0.9995$, $t \approx 0.95168$). In standard scenario, $Q_4^1 \approx 0.21 \, Q_0^0$ at this position. Due to the presence of neutrinos, we obtain a residual change in the multipole of $\sim 1.74 \%$. 

From the above analysis, it can be readily found that, across all multipoles considered, the influence of neutrinos is most pronounced in the linear triangle configurations. Interestingly, we find that the relative impact of neutrinos tends to be more significant in higher-order multipoles compared to the lower ones. If future surveys can reliably measure these higher multipoles, it would greatly enhance our ability to detect and constrain neutrino properties. 
% ------------------------------------------------------------------
%%%%%%%%%%%%%%%%%%%%%%%%%%%%%%%%%%%%%%%%%%%%%%%%%%%%%%%%%%%%%%%%%%%%%%%%%%%%%
\section{Signatures of Hu-Sawicki $f(R)$ Gravity in the Bispectrum}
\label{sec:ch5_fR_modifications}
%%%%%%%%%%%%%%%%%%%%%%%%%%%%%%%%%%%%%%%%%%%%%%%%%%%%%%%%%%%%%%%%%%%%%%%%%%%%%
%%%%%%%%%%%%%%%%%%%%%%%%%%%%%%%%%%%%%%%%%%%%%%%%%%%%%%%%%%%%%%%%%%%%%%%%%%%%%
\subsection{The $f(R)$ Gravity Model and Chameleon Screening}
\label{subsec:ch5_fR_model}
%%%%%%%%%%%%%%%%%%%%%%%%%%%%%%%%%%%%%%%%%%%%%%%%%%%%%%%%%%%%%%%%%%%%%%%%%%%%%
General Relativity has been the cornerstone of our understanding of gravity. Despite its success, challenges such as cosmic acceleration and the nature of dark energy have motivated exploration beyond GR \cite{Lobo:2014ara,Linder:2010py,Turner:2007qg}. One well-studied modification is $f(R)$ gravity, in which the Einstein-Hilbert action is generalized by replacing the Ricci scalar $R$ with a nonlinear function $f(R)$~\cite{Hu:2007nk,DeFelice:2010aj}. 
This leads to extended gravitational dynamics while retaining covariance and metric compatibility.
The action for $f(R)$ gravity is given by,
\begin{equation}
S = \frac{1}{2\kappa^2} \int d^4x\, \sqrt{-g}\, f(R) + S_{\rm matter}[g_{\mu\nu}, \Psi],
\label{eq:action}
\end{equation}
where $\kappa^2 = 8\pi G$ with $G$ being the gravitational constant, $g$ is the determinant of the metric $g_{\mu\nu}$, and $S_{\rm matter}$ is the matter action, which depends on the metric and matter fields $\Psi$.

Varying the action $S$ with respect to the metric yields the field equation:
\begin{equation}
f_R R_{\mu\nu} - \frac{1}{2} f g_{\mu\nu} + \left( g_{\mu\nu} \Box - \nabla_\mu \nabla_\nu \right) f_R = \kappa^2 T_{\mu\nu},
\label{eq:eom}
\end{equation}
where $f_R \equiv \dfrac{df}{dR}$ and $T_{\mu\nu}$ is the energy–momentum tensor of matter,
$\nabla_{\mu}$ the Levi-Civita covariant derivative, and $\Box\equiv g^{\alpha\beta}\nabla_{\alpha}\nabla_{\beta}$ the d’Alembertian.

Because $f_{R}$ contains second derivatives of the metric, Eq.~\ref{eq:eom} is fourth-order in $g_{\mu\nu}$ and thus propagates an extra scalar degree of freedom~\cite{Horndeski:1974wa,Sotiriou:2006hs,Zumalacarregui:2016pph,Kobayashi:2019hrl,Ji:2024gdc,Aviles:2020wme,Aviles:2018saf}.
Introducing the scalaron $\phi \equiv f_{R}$, one can recast the theory as a scalar–tensor model whose Einstein-frame potential is
\begin{equation}
V(\phi) = \frac{1}{2\kappa^2} \left( R f_R - f \right).
\end{equation}
Under a conformal transformation $g_{\mu\nu}\!\to\!\tilde g_{\mu\nu}=e^{2\omega}g_{\mu\nu}$ with $e^{2\omega}=f_{R}$, the action becomes that of GR plus a canonical scalar field $\phi$ that mediates an additional (``fifth-’’) force.  Local tests of gravity therefore impose stringent bounds on how strongly $\phi$ can couple to matter ~\cite{Chiba:2006jp,Capozziello:2007eu}. These models offer a potential explanation for cosmic acceleration without invoking a cosmological constant. Among the $f(R)$ family, a widely used form that satisfies cosmological and local constraints is
the Hu–Sawicki $f(R)$ model~\cite{DeFelice:2010aj,Hu:2007nk} with, 
\begin{equation}
f(R) = -m^2 \frac{c_1 \left( \dfrac{R}{m^2} \right)^n}{c_2 \left( \dfrac{R}{m^2} \right)^n + 1}\,.
\label{eq:func_fR}
\end{equation}
Here, $m^2 = H_0^2 \, \Omega_{m0}$, where $H_0$ is the Hubble parameter today and $\Omega_{m0}$ is the present-day matter density fraction. The parameters $c_1$, $c_2$, and $n$ control the deviation from GR. Requiring that the background expansion mimics that of $\Lambda$CDM at high curvature (\textit{i.e.}, $R \gg m^2$) imposes a relation among the parameters and allows the model to be re-parametrized in terms of the present-day value of the scalar field derivative:
\begin{equation}
f_{R0} \equiv \left. \frac{df}{dR} \right|_{R=R0} = -\frac{n c_1}{c_2^2} \left[ \frac{\Omega_{m0}}{3(\Omega_{m0} + \Omega_{\Lambda0})} \right]^{n+1}.
\end{equation}
This parameter $f_{R0}$ sets the strength of deviations from GR, with the GR limit recovered as $f_{R0} \to 0$ or $n \to \infty$.
Throughout our analysis, we apply $n=1$ specific case of HS-$f(R)$ model to all our results and the constants satisfy $c_1/c_2 = 6\Omega_\Lambda/\Omega_m$ to reproduce the cosmological constant at late times.

Thus, in the high-curvature limit ($R \gg M^2$), this model can be approximated by:
\begin{equation}
f(R) \approx -6 H_0^2 \Omega_\Lambda + |f_{R0}| \left(\frac{R_0^2}{R^2}\right),
\end{equation}
where $f_{R0}$ is the present-day value of the scalar field, and $R_0 = 3H_0^2(\Omega_{m,0} + 4\Omega_{\Lambda,0})$ is the current background Ricci scalar.
One of the appealing features of the HS model is its natural realization of the chameleon screening mechanism~\cite{Khoury:2003aq,Li:2011qda}. In regions of high matter density, the scalar degree of freedom acquires a large effective mass, thereby suppressing the fifth force and ensuring compatibility with Solar System tests.
In this work, we focus on the HS-$f(R)$ gravity with chameleon screening mechanism in the context of galaxy bispectrum multipoles. 
\begin{figure*}
    \centering   
    \subfloat{\includegraphics[width=0.5\columnwidth]{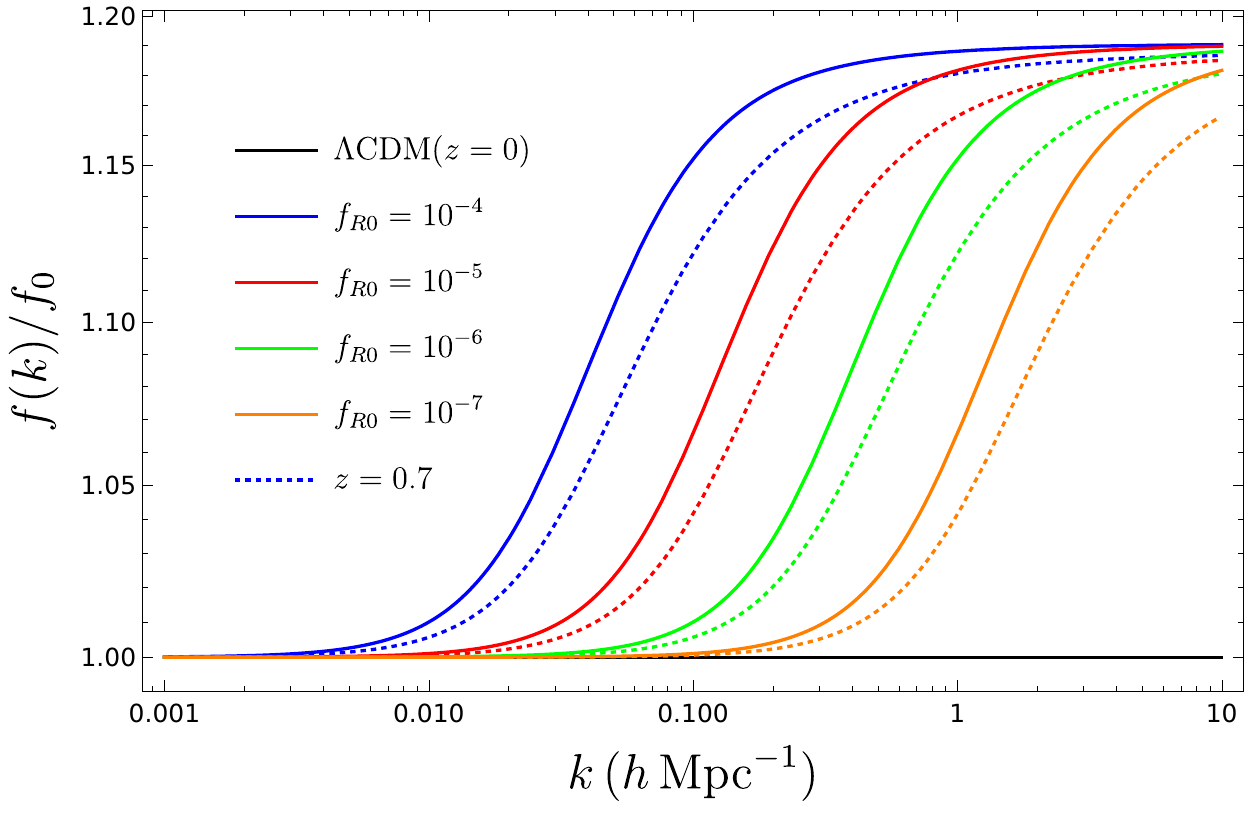}}
    \subfloat{\includegraphics[width=0.5\columnwidth]{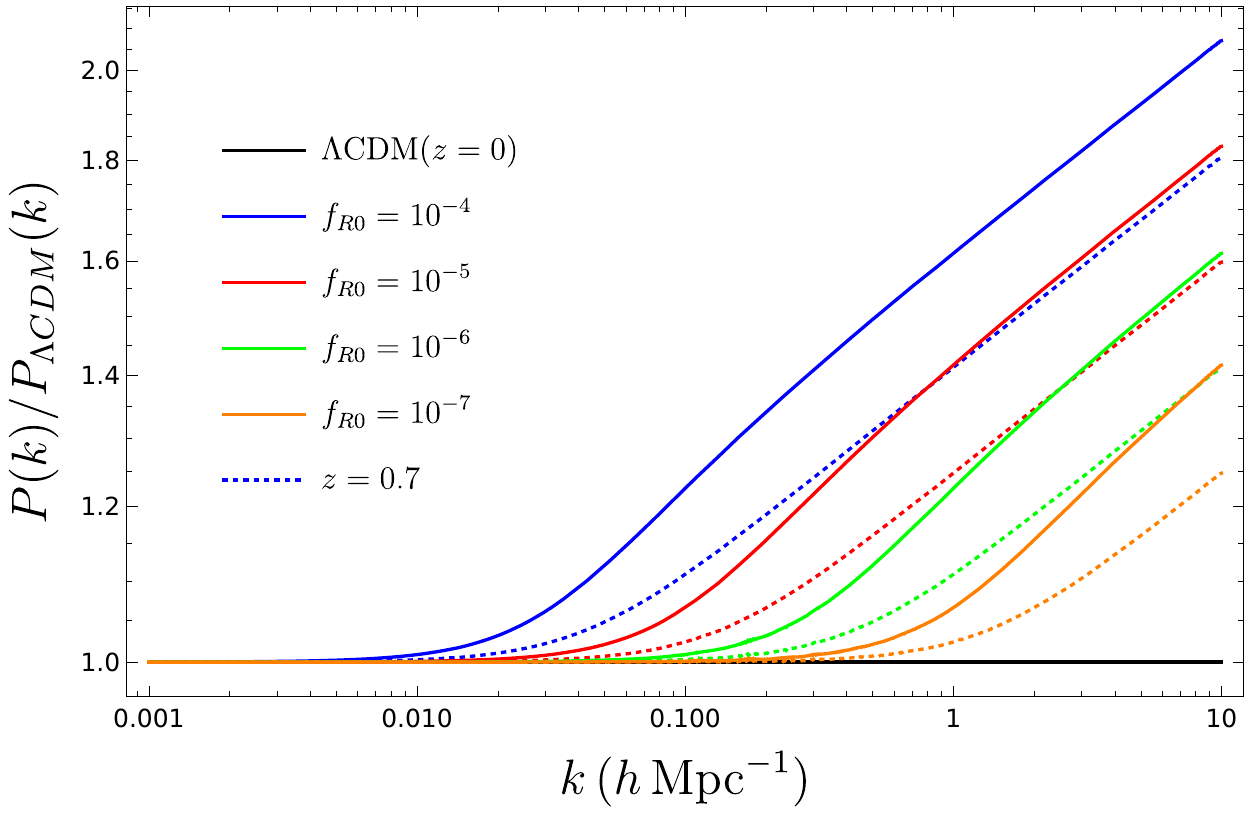}}
     \caption[Scale-dependent logarithmic growth rate $f(k)$ in the Hu–Sawicki $f(R)$ model for different values of $f_{R0}$]{\it In the \textbf{left panel}, we show the scale-dependent logarithmic growth rate $f(k)$ in the Hu–Sawicki $f(R)$ model for different values of $f_{R0}$, normalized by its large-scale value $f_0 = f(k=10^{-4}\,h\,{\rm Mpc}^{-1})$, which coincides with $\Lambda$CDM. The solid and dotted curves correspond to redshifts $z=0$ and $z=0.7$, respectively. The black line denotes the $\Lambda$CDM prediction. In the \textbf{right panel}, we show the ratio of the linear matter power spectrum in the $f(R)$ model to that in $\Lambda$CDM for the same redshifts and model parameters. Both panels illustrate that deviations grow with increasing $k$, while reaching the level of 10--20~$\%$ for $f(k)$ at $z=0$ for $f_{R0}\in[10^{-7},10^{-4}]$.}
    \label{fig:fR_fk_pk}
\end{figure*}
\vspace{-0.3cm}
\subsection{$f(R)$ Perturbation Kernels}
\label{subsec:ch5_fR_kernels}
The perturbative dynamics of this model can be captured by a scalar–tensor formulation in the Newtonian gauge with an associated scalar perturbation $\delta f_R = f_R - f_{R0}$, sourced by matter density fluctuations $\delta\rho = \bar{\rho} \, \delta$. Here $\bar{\rho}$ and $R_0$ incorporates background density and curvature respectively. The modified Poisson equation in Fourier space can be written as,
\begin{equation}
    -\frac{k^2}{a^2} \Phi = 4\pi G\, \bar{\rho}\, \delta \, \mu(k,a)+\mathcal{S}(k)
\end{equation}
where
\begin{align}
\mu(k,a) = 1 + \frac{1}{3} \frac{k^2}{k^2 + a^2 m^2(a)}, 
\mathcal{S}(k)= -\frac{1}{6} \frac{k^2}{k^2 + a^2 m^2(a)} \delta I.
\end{align}
This enhances gravity by up to $4/3$ at small scales ($k \gg am$), but returns to GR at large scales ($k \ll am$). Here $\delta I$ encodes nonlinear self-interactions in the scalar field sector, which can be defined in a perturbative series expansion following Refs.~\cite{Aviles:2023fqx,Rodriguez-Meza:2023rga},
\begin{align}
\delta I(\delta f_R) &= \frac{1}{2} \int_{k_1 + k_2 = k} M_2(k_1, k_2)\, \delta f_R(k_1)\delta f_R(k_2) \nonumber \\
& + \frac{1}{6} \int_{\sum k_i = k} M_3(k_1, k_2, k_3) \delta f_R(k_1)\delta f_R(k_2)\delta f_R(k_3)
+ \cdots,
\end{align}
with $M_n = \left. \frac{d^n R}{df_R^n} \right|_{f_{R0}}$ where $R$ can be re-expressed in terms of $f_R$ following Eq.~\ref{eq:func_fR}. For the HS model with $n = 1$, these functions depend only on time through the background quantities,
\begin{align}
M_1(a) &= \frac{3}{2} H_0^2 \frac{(\Omega_{m,0} a^{-3} + 4 \Omega_{\Lambda,0})^3}{|f_{R0}|(\Omega_{m,0} + 4 \Omega_{\Lambda,0})^2}, \\
M_2(a) &= \frac{9}{4} H_0^2 \frac{(\Omega_{m,0} a^{-3} + 4 \Omega_{\Lambda,0})^5}{|f_{R0}|^2(\Omega_{m,0} + 4 \Omega_{\Lambda,0})^4},\label{eq:M2}
\end{align}
% \begin{figure*}
%     \centering   
%     \subfloat{\includegraphics[width=0.9\columnwidth]{analysis_fig/fk.pdf}}
%     \subfloat{\includegraphics[width=0.9\columnwidth]{analysis_fig/pk.pdf}}
%      \caption[]{\justifying In the \textbf{left panel}, we show the scale-dependent logarithmic growth rate $f(k)$ in the Hu–Sawicki $f(R)$ model for different values of $f_{R0}$, normalized by its large-scale value $f_0 = f(k=10^{-4}\,h\,{\rm Mpc}^{-1})$, which coincides with $\Lambda$CDM. The solid and dotted curves correspond to redshifts $z=0$ and $z=0.7$, respectively. The black line denotes the $\Lambda$CDM prediction. In the \textbf{right panel}, we show the ratio of the linear matter power spectrum in the $f(R)$ model to that in $\Lambda$CDM for the same redshifts and model parameters. Both panels illustrate that deviations grow with increasing $k$, while reaching the level of $10–20\%$ for $f(k)$ at $z=0$ for $f_{R0}\in[10^{-7},10^{-4}]$.
%     }
%     \label{fig:fk_pk}
% \end{figure*}
These interaction terms generate a scale-dependent fifth force, which is Yukawa-like at linear order. The Compton wavelength $\lambda_C \sim m^{-1}(a) \propto |f_{R0}|^{1/2}$ determines the range of this fifth force: smaller $|f_{R0}|$ values lead to weaker deviations from GR.
These modifications to the evolution of the gravitational potential results in a different growth of perturbation modes. These modifications can be encapsulated by generalizing the linear evolution equation for the matter overdensity, $\delta^{(1)}(\mathbf{k},a)$, which now evolves under a scale-dependent gravitational strength. Specifically, the linear growth factor $D_+(k,a)$ satisfies
\begin{equation}
\left[\mathcal{T} - A(k,a)\right] D_+(k,a) = 0,
\label{eq:Dplus_evolution}
\end{equation}
where the differential operator $\mathcal{T} = \partial_t^2 + 2H\partial_t$ governs the standard background evolution, and the source term $A(k,a)$ encodes the modified gravitational response:
\begin{equation}
A(k,a) = \frac{3}{2} \Omega_m H^2 \left(1 + \frac{2\beta^2 k^2}{k^2 + m^2 a^2}\right).
\label{eq:A_def}
\end{equation}
Here, $\beta(a)$ denotes its universal coupling to matter (However, $\beta^2=1/3$ in HS-$f(R)$ gravity model).
For computational consistency and comparison across models, it is useful to normalize $D_+$ by the EdS solution at an early epoch $t_{\rm ini}$, where MG effects are negligible and $D_+(k,t_{\rm ini}) \propto a(t_{\rm ini})$. The evolved linear power spectrum in a given MG theory then reads
\begin{equation}
P_{\rm lin}(k,t) = \left[\frac{D_+(k,t)}{D_+^{\Lambda \mathrm{CDM}}(k,t_0)}\right]^2 P_{\rm lin}^{\Lambda \mathrm{CDM}}(k,t_0),
\label{eq:PL_mg}
\end{equation}
where $t_0$ is a reference time, typically today.

While $D_+$ captures linear growth, understanding non-linear structure formation requires higher-order perturbative corrections. At second order in the density contrast and velocity divergence, the non-linear evolution is governed by scale and time dependent kernels,
\begin{align}
F^{\rm HS}_2(\mathbf{k}_1,\mathbf{k}_2,t) &= \frac{1}{2} + \frac{3}{14} \mathcal{A}(\mathbf{k}_1,\mathbf{k}_2,t) + \frac{\hat{\mathbf{k}}_1 \cdot \hat{\mathbf{k}}_2}{2}\left(\frac{k_1}{k_2} + \frac{k_2}{k_1}\right) \nonumber \\& + (\hat{\mathbf{k}}_1 \cdot \hat{\mathbf{k}}_2)^2\left[\frac{1}{2} - \frac{3}{14} \mathcal{B}(\mathbf{k}_1,\mathbf{k}_2,t) \right]. \label{eq:F2_HS}\\
G^{\rm HS}_2(\mathbf{k}_1,\mathbf{k}_2,t) &= \frac{3 \left[f(k_1) + f(k_2)\right]\mathcal{A}+3 \dot{\mathcal{A}}/H}{14 f_0}   + \frac{\hat{\mathbf{k}}_1 \cdot \hat{\mathbf{k}}_2}{2} \left[ \frac{f(k_2)}{f_0} \frac{k_2}{k_1} + \frac{f(k_1)}{f_0} \frac{k_1}{k_2} \right] \nonumber \\
&\quad + \left( \hat{\mathbf{k}}_1 \cdot \hat{\mathbf{k}}_2 \right)^2 \Big[ \frac{f(k_1) + f(k_2)}{2 f_0}   - \frac{3 \left[f(k_1) + f(k_2)\right] \mathcal{B} + 3 \dot{\mathcal{B}}/H}{14 f_0}.
\label{eq:G2_HS}
\end{align}
The functions $\mathcal{A}$ and $\mathcal{B}$ are defined by
\begin{align}
\mathcal{A} &= \frac{7 D^{(2)}_{\mathcal{A}}(\mathbf{k}_1,\mathbf{k}_2)}{3 D_+(k_1) D_+(k_2)}, \quad
\mathcal{B} = \frac{7 D^{(2)}_{\mathcal{B}}(\mathbf{k}_1,\mathbf{k}_2)}{3 D_+(k_1) D_+(k_2)},
\end{align}
and they capture corrections beyond EdS evolution. In $\Lambda$CDM, $\mathcal{A}, \mathcal{B} \simeq 1$ today.

The functions $D^{(2)}_{\mathcal{A}}, D^{(2)}_{\mathcal{B}}$ solve Green's-type equations sourced by the modified gravitational dynamics:
\begin{align}
D^{(2)}_{\mathcal{A}} &= \left(\mathcal{T} - A(k)\right)^{-1} \Big[ A(k) + (A(k) - A(k_1)) \frac{\mathbf{k}_1\cdot\mathbf{k}_2}{k_2^2} \nonumber \\
&\quad + (A(k) - A(k_2)) \frac{\mathbf{k}_1\cdot\mathbf{k}_2}{k_1^2} - S_2(\mathbf{k}_1,\mathbf{k}_2) \Big] D_+(k_1) D_+(k_2),
\label{eq:DA}
\\
D^{(2)}_{\mathcal{B}} &= \left(\mathcal{T} - A(k)\right)^{-1} \left[ A(k_1) + A(k_2) - A(k) \right] D_+(k_1) D_+(k_2).
\label{eq:DB}
\end{align}
The source term $S_2$ captures non-linear modifications due to scalar interactions and plays a central role in screening mechanisms. For HS-$f(R)$ model, it takes the form

\begin{equation}
S_2 = \frac{36 \Omega_m^2 H^4 \beta^6 a^4 M_2(\mathbf{k}_1,\mathbf{k}_2)k^2}{(k^2 + m^2 a^2)(k_1^2 + m^2 a^2)(k_2^2 + m^2 a^2)},
\label{eq:S2_fR}
\end{equation}
where $M_2$ is the model-dependent non-linear coupling defined in Eq.~\ref{eq:M2}. Note that to compute the kernels up to second order, we only need source term corrected by $M_2$.
% However, to compute higher order correction to the power spectrum or bicpectrum, one need to consider higher order terms as well.
As mentioned in Sec.~\ref{subsec:ch5_anisotropic_multipoles}, these second-order corrections culminate in the tree-level matter bispectrum, which encapsulates non-Gaussianity induced by gravitational evolution. The same equation as Eq.~\ref{eq:bispectrum_eq1} emerges with $F^{\rm HS}_2$ and $G^{\rm HS}_2$ given by Eqs.~\ref{eq:F2_HS} and \ref{eq:G2_HS}. 
For detail calcultaions of the second and higher order kernels, one can refer to Refs.~\cite{Aviles:2017aor,Aviles:2018qot,Aviles:2018saf,Aviles:2020cax,Aviles:2020wme,Aviles:2023fqx,Rodriguez-Meza:2023rga}.

In an EdS universe, where $\Omega_{\rm m} = f^2$, the second-order perturbation theory kernels $F_2$ and $G_2$ have well-known analytical, time-independent solutions~\cite{Bernardeau:2001qr}. However, in a $\Lambda{\rm CDM}$ universe, the kernels become both scale- and time-dependent, necessitating a numerical approach~\cite{Fasiello:2022lff}. The situation is further complicated in the HS-$f(R)$ gravity model, where these kernels exhibit even stronger scale and time dependence due to modified gravitational dynamics. In this case, the evolution of the second-order density perturbation is governed by the kernel $F^{\rm HS}_2(\mathbf{k}_1, \mathbf{k}_2, t)$, given in Eq.~\ref{eq:F2_HS}.

The velocity divergence kernel $G^{\rm HS}_2(\mathbf{k}_1, \mathbf{k}_2, t)$, as in Eq.~\ref{eq:G2_HS}, also receives significant modifications in HS-$f(R)$ gravity model. These arise from both scale-dependent linear growth functions and additional time-dependent terms. 
As highlighted in Ref.~\cite{Aviles:2021que}, the expression of the velocity divergence kernel $G_2(\mathbf{k}_1, \mathbf{k}_2, t)$ introduces two main departures from the EdS approximation. The first arises from the scale dependence of the linear growth rate $f(k)$, which notably impacts the dipole term (proportional to $\mu$) and is associated with the non-local advection of the velocity field. The second source of deviation is the time dependence of the functions $\mathcal{A}(t)$ and $\mathcal{B}(t)$, which reflect departures from the relation $\Omega_{\rm m} = f^2$. In $f(R)$ gravity, these functions encode effects such as screening and other nonlinear features that do not arise in GR.

Interestingly, the dominant modifications to the kernel structure stem from the scale-dependent growth factor $f(k)$, while the time-dependent contributions from $\mathcal{A}$ and $\mathcal{B}$ tend to be subdominant. For instance, in the HS model, deviations due to $\mathcal{A}$ and $\mathcal{B}$ are typically at the level of $1-2\%$, as demonstrated in Ref.~\cite{Aviles:2017aor}. This is consistent with the observation that EdS-based kernels often provide sufficient accuracy even in $\Lambda$CDM analyses.

In contrast, the effect of the scale-dependent $f(k)$ can be much more significant. As shown in Fig.~\ref{fig:fR_fk_pk}, the ratio $f(k)/f_0$ begins to depart from its $\Lambda$CDM value around $k \sim 0.01 \, h\,{\rm Mpc}^{-1}$. Here $f_0$ is the value of the growth rate at sufficiently large scale (in our case, we consider $k=10^{-4}\, h \, {\rm Mpc}^{-1}$) coinciding with the $\Lambda$CDM results.
The deviation can reach $10-20\%$ over the range $k \in [0.01, 10]\, h\,{\rm Mpc}^{-1}$ at redshift $z = 0$ for values of $f_{R0} \in [10^{-7}, 10^{-4}]$. The ratio of the power spectrum in the HS model to that of $\Lambda$CDM has been presented in the right panel of Fig.~\ref{fig:fR_fk_pk}. Since the logarithmic growth rate $f(k)$ is the main factor, that modifies the power spectrum in HS model as evident from Eq.~\ref{eq:PL_mg}. As a result, that reflects in the power spectrum as well, as noted from the right panel of the figure. In both the plots, the solid curves are generated at redshift $z=0$, while the dotted lines are at $z=0.7$.

\subsection{Redshift-Space Multipole Signatures in $f(R)$}
\label{subsec:ch5_fR_multipoles}
%%%%%%%%%%%%%%%%%%%%%%%%%%%%%%%%%%%%%%%%%%%%%%%%%%%%%%%%%%%%%%%%%%%%%%%%%%%%%
We define the dimensionless reduced bispectrum in redshift space as:
\begin{eqnarray}
    Q_L^m (k_1,\mu,t)|_{\rm HS}= {b_1  B_L^m (k_1,\mu,t)|_{\rm HS}\over 3 [P(k_1)|_{\rm HS}]^2}\, . 
\label{eq:ch5_fR_rsd_Q}
\end{eqnarray}
We use the publicly available code \texttt{fkpt} to compute the growth rate and power spectra in the HS $f(R)$ model. We fix $f_{R0}=10^{-5}$ and present our results at redshift $z=0.7$. At redshift $z=0.7$, we use $b_1 =1.18,\, b_2 = -0.76$ in absence of FoG effect. When incorporating FoG effect, we choose $\sigma_{\rm p}=4.81\, h\, {\rm Mpc}$.

\begin{figure*}
    \centering   
    \subfloat{\includegraphics[width=0.30\columnwidth]{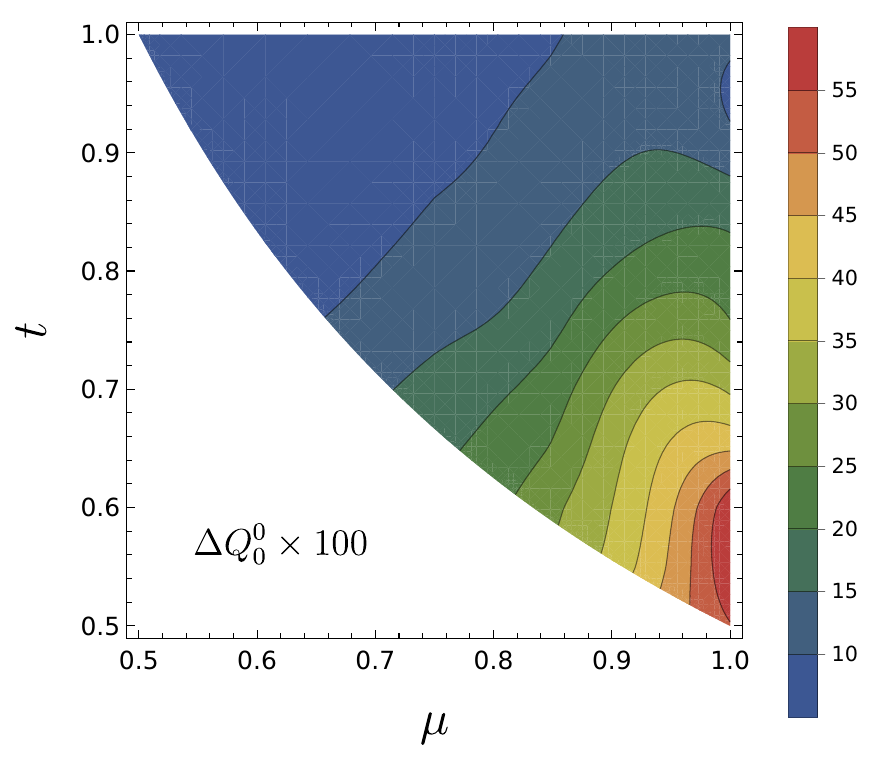}}
    \subfloat{\includegraphics[width=0.30\columnwidth]{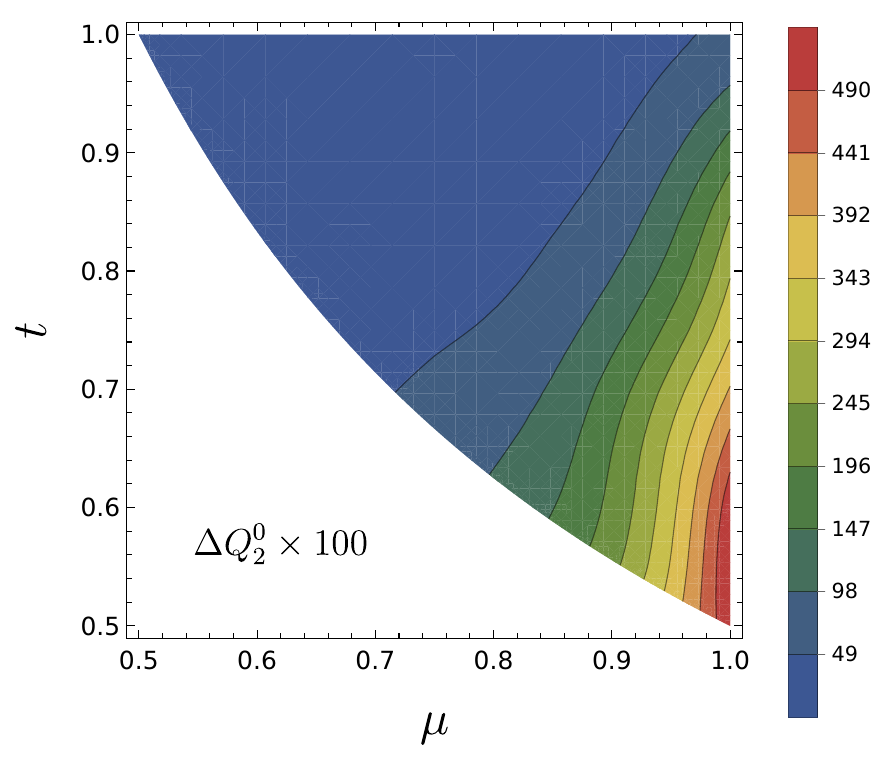}}
    \subfloat{\includegraphics[width=0.30\columnwidth]{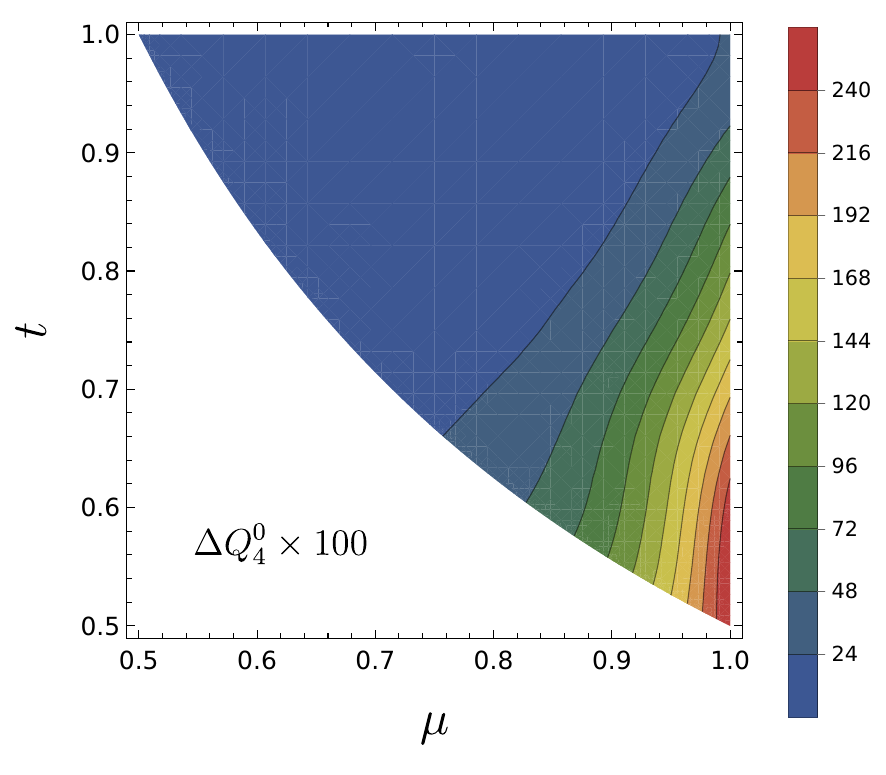}}
    \quad
    \subfloat{\includegraphics[width=0.30\columnwidth]{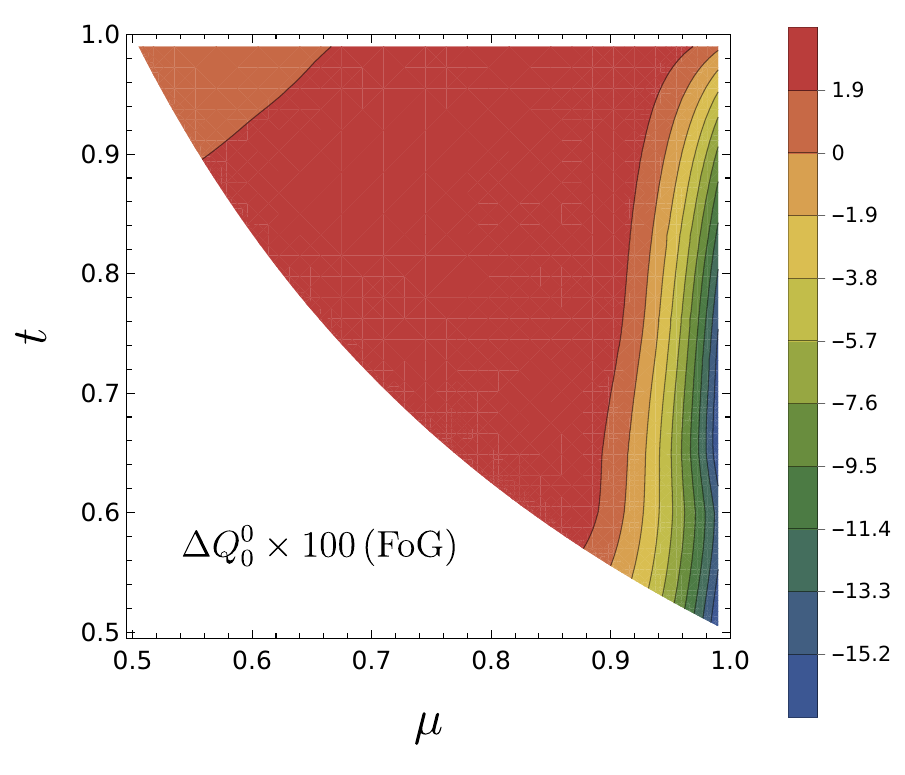}}
    \subfloat{\includegraphics[width=0.30\columnwidth]{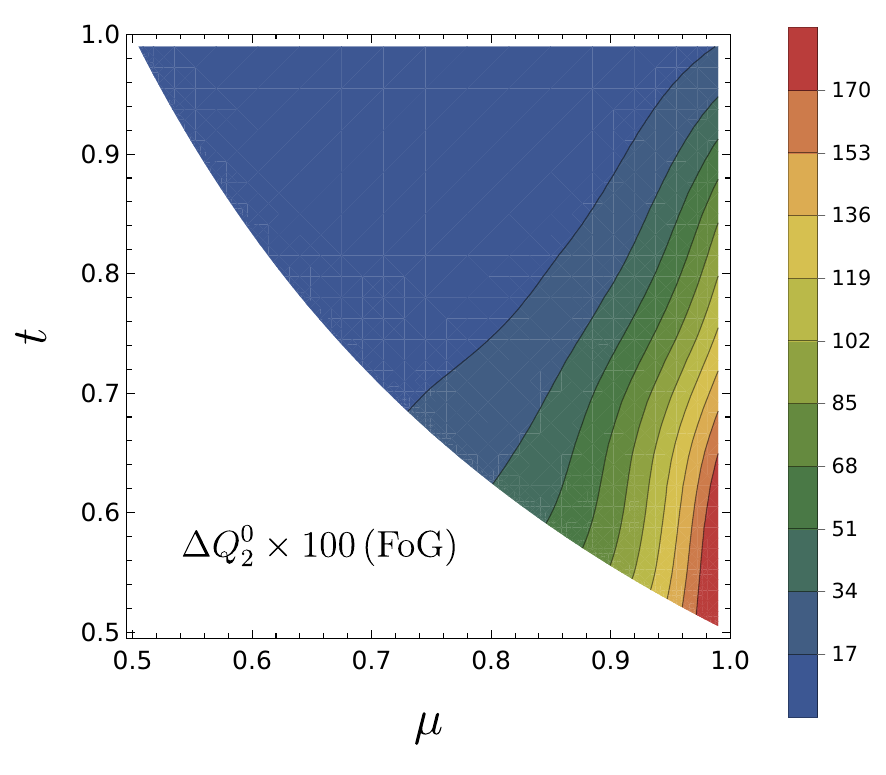}}
    \subfloat{\includegraphics[width=0.30\columnwidth]{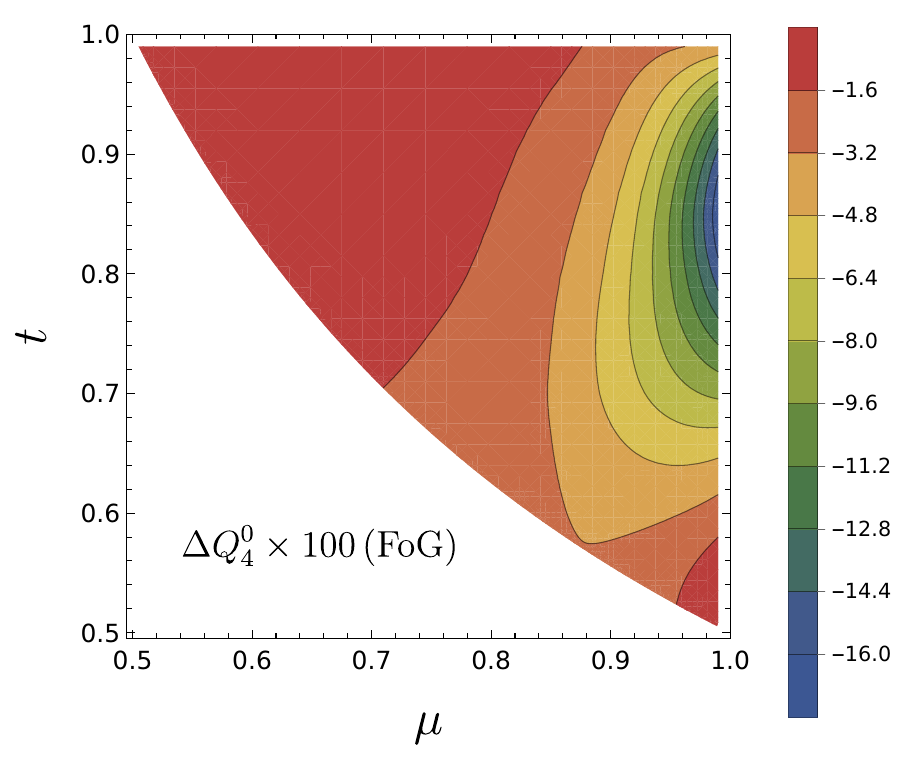}}
    \caption[Heatmaps of the signed difference]{ \it Heatmaps of the signed difference $\Delta Q_L^m = Q_L^m|_{\rm HS} - Q_L^m|_{\Lambda{\rm CDM}} \times 100$ for  $Q_L^0$ with $L=0,2,4$. Results are shown for the HS-$f(R)$ model with $f_{R0}=10^{-5}$ at redshift $z=0.7$ and $k_1=0.3\,h\,{\rm Mpc}^{-1}$. Without FoG, the monopole shows maximum percentage deviations of $\sim2\%$, whereas the quadrupole reaches $\sim8\%$, both peaking near stretched configurations. With FoG, the quadrupole retains a similar shape but is suppressed by a factor of $\sim3$, while the monopole undergoes a qualitative change: the largest deviations become negative along linear triangles, with a minimum at $(\mu, t)=(0.74,0.625)$, reaching $\sim2.8\%$. For $Q_4^0$, the maximum percentage deviation without FoG damping occurs near the stretched configuration ($\mu\simeq1, t\simeq0.55$), reaching $\sim13\%$ compared to $\Lambda$CDM. With FoG, the pattern changes qualitatively: the deviations become negative, with the peak shifting to $\mu\simeq1, t\simeq0.85$.}
    \label{fig:fR_QLm_1}
\end{figure*}

\begin{figure*}
    \centering   
    \subfloat{\includegraphics[width=0.30\columnwidth]{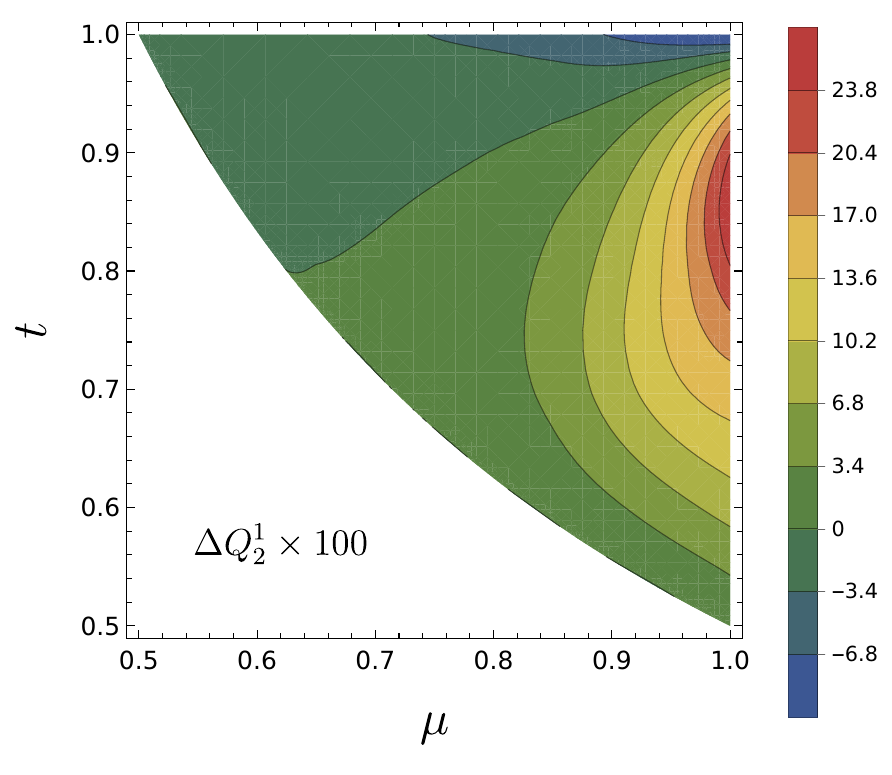}}
    \subfloat{\includegraphics[width=0.30\columnwidth]{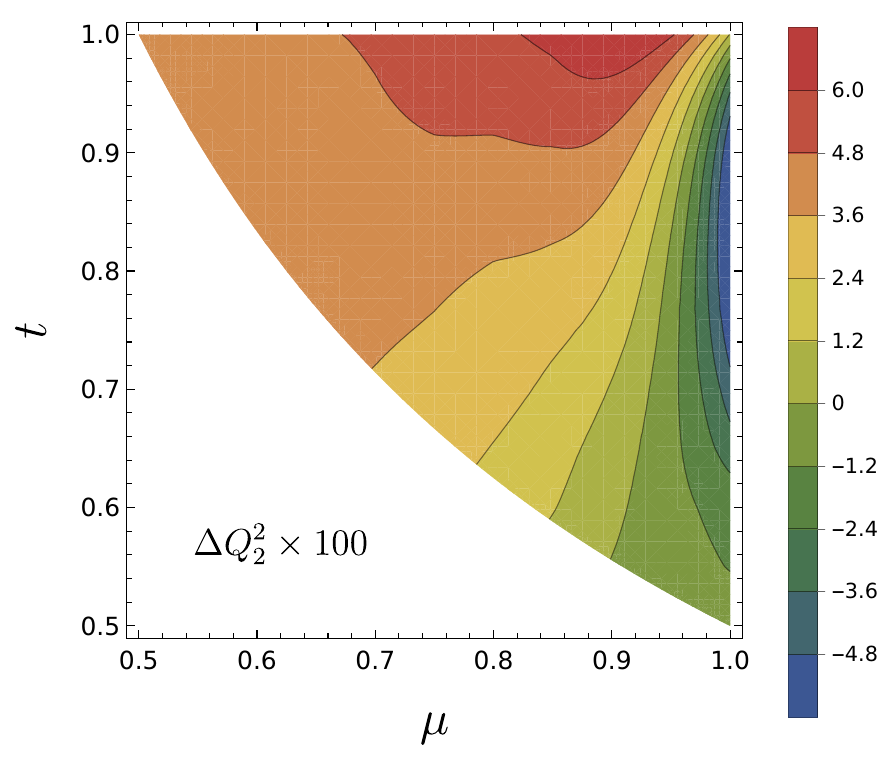}}
    \subfloat{\includegraphics[width=0.30\columnwidth]{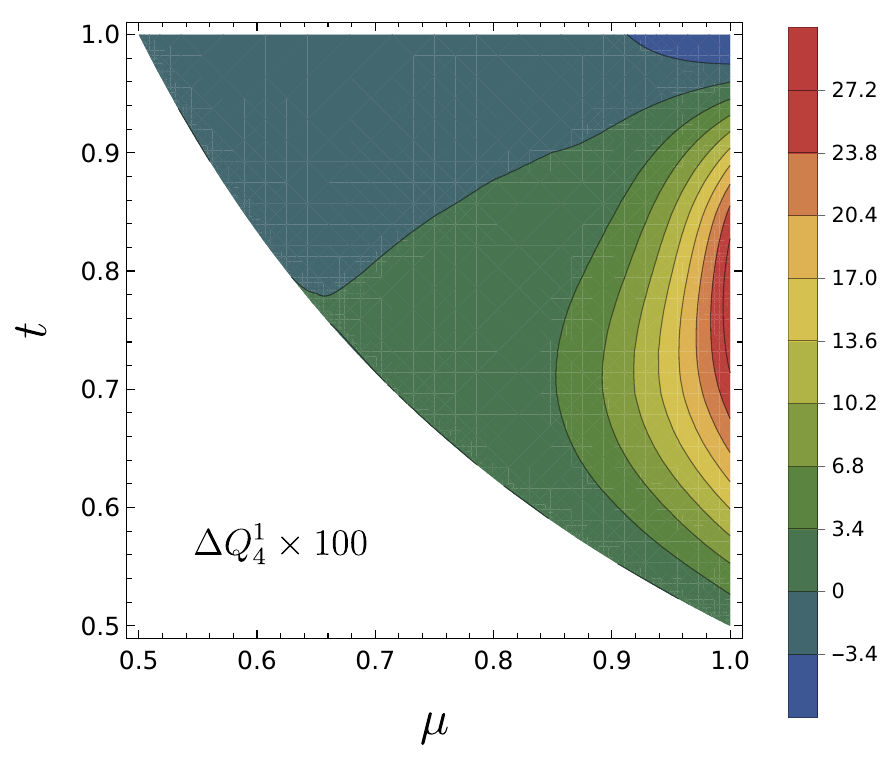}}
    \quad
    \subfloat{\includegraphics[width=0.30\columnwidth]{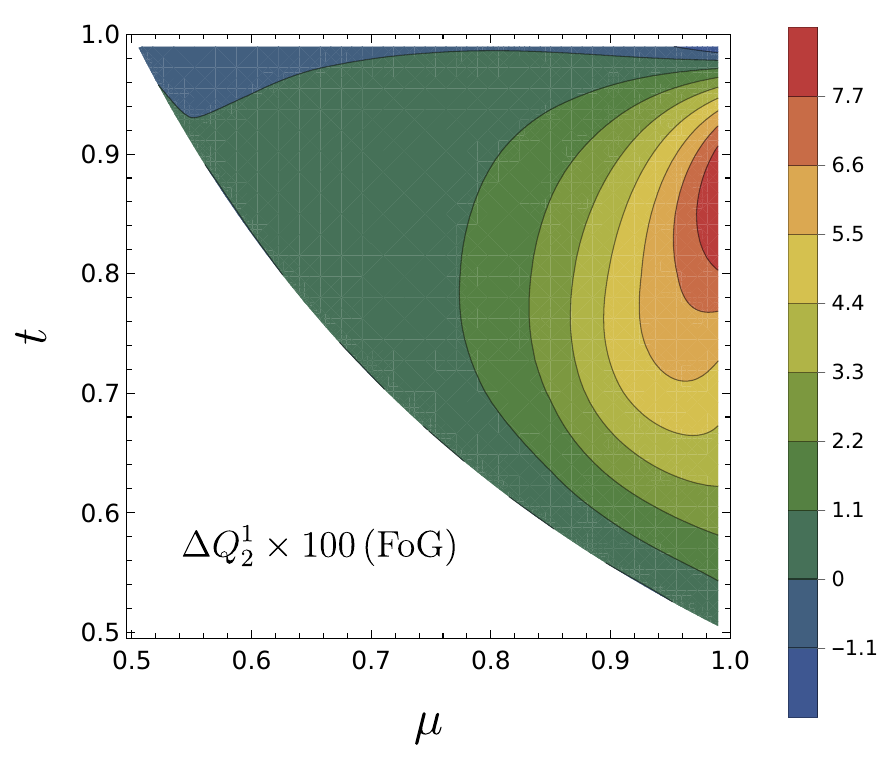}}
    \subfloat{\includegraphics[width=0.30\columnwidth]{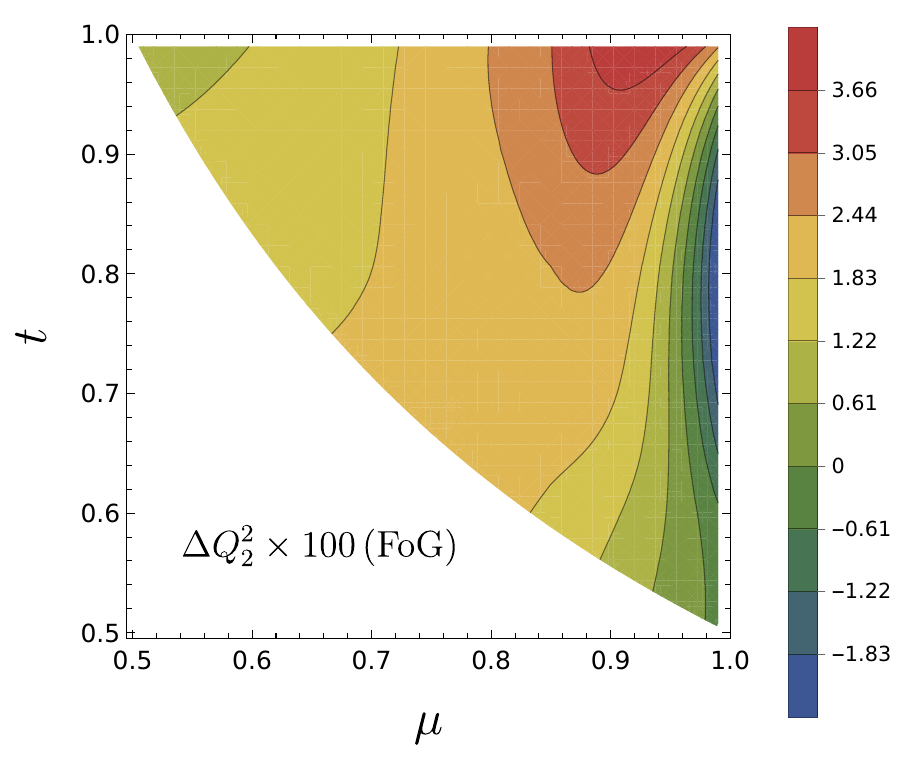}}
    \subfloat{\includegraphics[width=0.30\columnwidth]{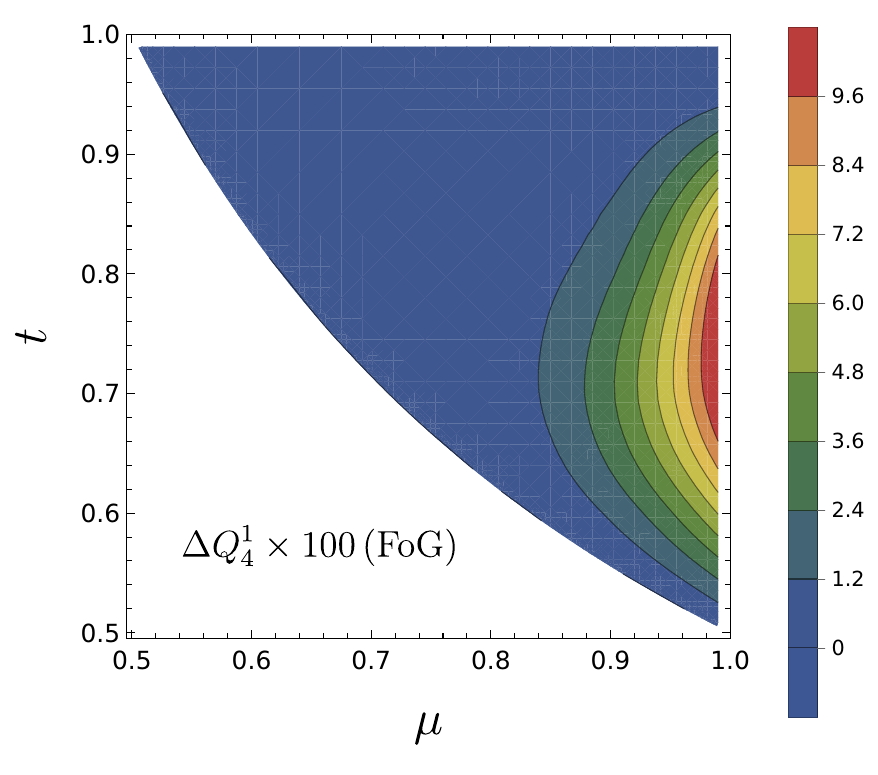}}
    \caption[Heatmaps of the signed difference]{ \it Heatmaps of the signed difference $\Delta Q_L^m = Q_L^m|_{\rm HS} - Q_L^m|_{\Lambda{\rm CDM}} \times 100$ for $Q_L6m$ with $L=(2,4)$ and $m=(1,2)$. Results are shown for the HS-$f(R)$ model with $f_{R0}=10^{-5}$ at redshift $z=0.7$ and $k_1=0.3\,h\,{\rm Mpc}^{-1}$. For $Q_2^1$, the peak deviation occurs near the linear triangle ($\mu\simeq1, t\simeq0.8$), with $\sim2.7\%$ difference without FoG damping and $\sim1.6\%$ with FoG. For $Q_2^2$, the maximum deviation ($\sim7.5\%$) arises near the L-isosceles configuration ($\mu\simeq0.8, t\simeq1$), shifting slightly toward higher $\mu$ when FoG is included. For $Q_4^1$, the contours with and without FoG look similar, with the largest deviation ($\sim7\%$) near $\mu\simeq1, t\simeq0.75$ in the absence of FoG. Including FoG reduces the amplitude by a factor of $\sim3$ and yields negative differences for many configurations with $\mu<0.85$.}
    \label{fig:fR_QLm_2}
\end{figure*}

% \begin{figure*}
%     \centering   
%     \subfloat{\includegraphics[width=0.40\columnwidth]{Figures_chapter5/qlm_figure/delta_Q00_z07_no_fog.pdf}}
%     \subfloat{\includegraphics[width=0.40\columnwidth]{Figures_chapter5/qlm_figure/delta_Q00_z07_with_fog.pdf}}
%     \quad
%     \subfloat{\includegraphics[width=0.40\columnwidth]{Figures_chapter5/qlm_figure/delta_Q20_z07_no_fog.pdf}}
%     \subfloat{\includegraphics[width=0.40\columnwidth]{Figures_chapter5/qlm_figure/delta_Q20_z07_with_fog.pdf}}
%     \caption[Heatmaps of the signed difference]{ \it Heatmaps of the signed difference $\Delta Q_L^m = Q_L^m|_{\rm HS} - Q_L^m|_{\Lambda{\rm CDM}} \times 100$ for the monopole $(0,0)$ and quadrupole $(2,0)$. Results are shown for the HS-$f(R)$ model with $f_{R0}=10^{-5}$ at redshift $z=0.7$ and $k_1=0.3\,h\,{\rm Mpc}^{-1}$. Without FoG (left), the monopole shows maximum percentage deviations of $\sim2\%$, whereas the quadrupole reaches $\sim8\%$, both peaking near stretched configurations. With FoG, the quadrupole retains a similar shape but is suppressed by a factor of $\sim3$, while the monopole undergoes a qualitative change: the largest deviations become negative along linear triangles, with a minimum at $(\mu, t)=(0.74,0.625)$, reaching $\sim2.8\%$.}
%     \label{fig:fR_QLm_00_20}
% \end{figure*}

Fig~\ref{fig:fR_QLm_1} shows heatmaps of the signed difference between HS-$f(R)$ and $\Lambda$CDM for the monopole ($Q_0^0$) and quadrupole ($Q_2^0$). Without FoG, the difference is almost an order of magnitude smaller for the monopole as compared to the quadrupole. For both multipoles, maximum difference occurs near the stretched triangles ($\mu\approx1, t\approx0.5$). The percentage difference compared to $\Lambda$CDM is about $\sim 2\%$ for $Q^0_0$, and $\sim 8\%$ for $Q^0_2$. The contours qualitatively look similar for both. Along the linear triangles ($\mu\approx1$), starting from stretched to the squeezed limit ($\mu\approx1, t\approx1$), the difference gradually decreases. 

With FoG, we see that the $Q^0_2$ contours look similar to the one without FoG, only the difference is reduced by a factor of $\sim3$. However, the maximum percentage difference now is $\sim19\%$, relative to $\Lambda$CDM. For $Q^0_0$, we see a visible change in the contours. The highest difference is now negative and occurs along the linear triangles ($\mu\approx1$), specifically at $\mu = 0.74, t = 0.625$. This suggests that the FoG causes so much suppression in the monopole for the HS model that it takes it below the amplitude in $\Lambda$CDM. The maximum percentage difference is now $\sim2.8\%$ as compared to $\Lambda$CDM. Considering $Q^0_{4}$, we see that the difference without FoG is maximal around the stretched limit ($\mu \approx 1, t \approx 0.55$), where the peak is $13\%$ relative to $\Lambda$CDM. With FoG, we see a change in patterns. The difference becomes negative, and the maximal difference now occur around $\mu\approx1, t\approx0.85$. The FoG effect suppresses $Q^0_{4}$ stronger in $f(R)$ model than in $\Lambda$CDM, ultimately making the multipole smaller than in $\Lambda$CDM.

Fig~\ref{fig:fR_QLm_2} displays the difference $\Delta Q^m_{L}$ for $L=(2,4)$ and $m= (1,2)$. For $Q^1_{2}$, we find that the maximal deviations occur near the linear triangle configuration, with a peak near ($\mu \approx 1, t \approx 0.8$), for both without and with FoG. The peak percentage difference without FoG is $\sim2.7\%$ with respect to $\Lambda$CDM, while it is suppressed to $\sim1.6\%$ with FoG. For $Q^2_{2}$, the largest deviation without FoG occurs near the L-isosceles configuration ($\mu \approx 0.8, t \approx 1$). With FoG, the percentage peak difference with respect to $\Lambda$CDM is $\sim7.5\%$. The patterns of $\Delta Q^m_{2}$ for these two multipoles are non-degenerate with the effects of massive neutrinos found earlier. In $Q^1_{4}$, we see that the contours with and without FoG overall looks similar with the maximal difference occur around $\mu\approx1, t\approx0.75$. The maximum difference without FoG is $\sim 7\%$ relative to $\Lambda$CDM. With FoG, we see the difference is decreased by a factor of $\sim3$, with more triangles below $\mu<0.85$ exhibit negative values.

% Fig.~\ref{fig:fR_QLm_2} shows the results for $Q^0_{4}$ (top row) and $Q^1_{4}$ (bottom row). 

%%%%%%%%%%%%%%%%%%%%%%%%%%%%%%%%%%%%%%%%%%%%%%%%%%%%%%%%%%%%%%%%%%%%%%%%%%%%%
\subsection{Parameter Degeneracies: Bias and Velocity Dispersion}
\label{subsec:ch5_fR_bias}
%%%%%%%%%%%%%%%%%%%%%%%%%%%%%%%%%%%%%%%%%%%%%%%%%%%%%%%%%%%%%%%%%%%%%%%%%%%%%
\begin{figure*}
    \centering   
    \subfloat{\includegraphics[width=0.30\columnwidth]{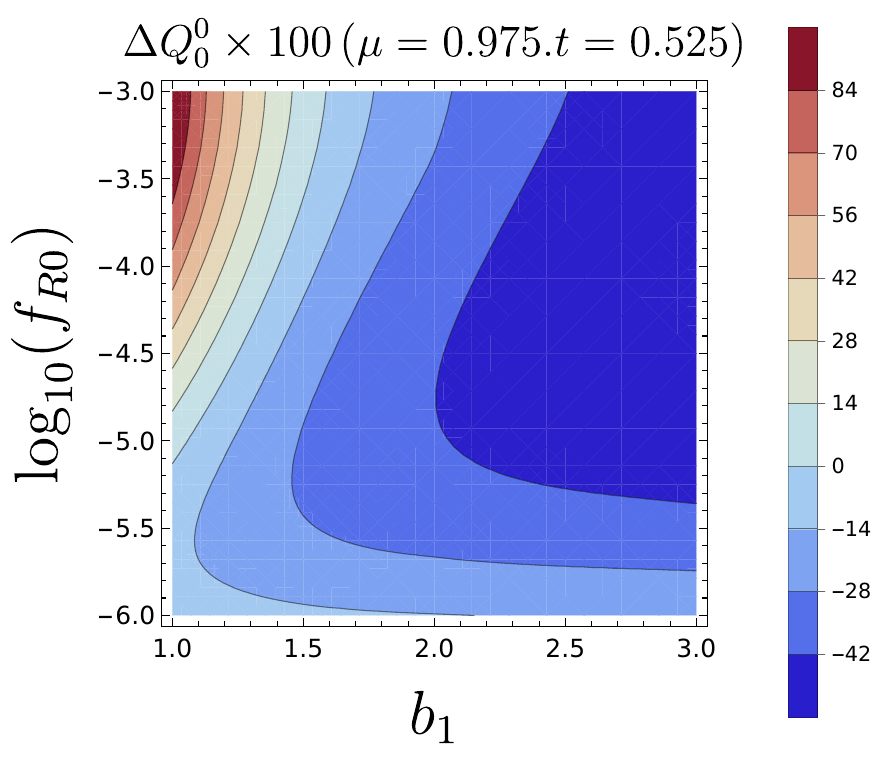}}
    \subfloat{\includegraphics[width=0.30\columnwidth]{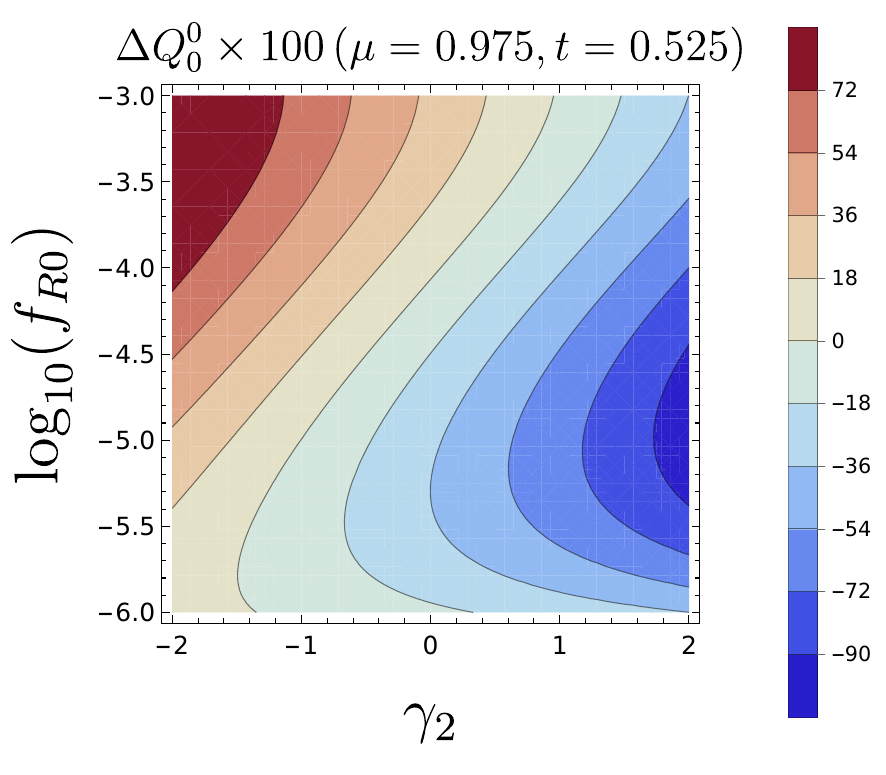}}   
    \subfloat{\includegraphics[width=0.30\columnwidth]{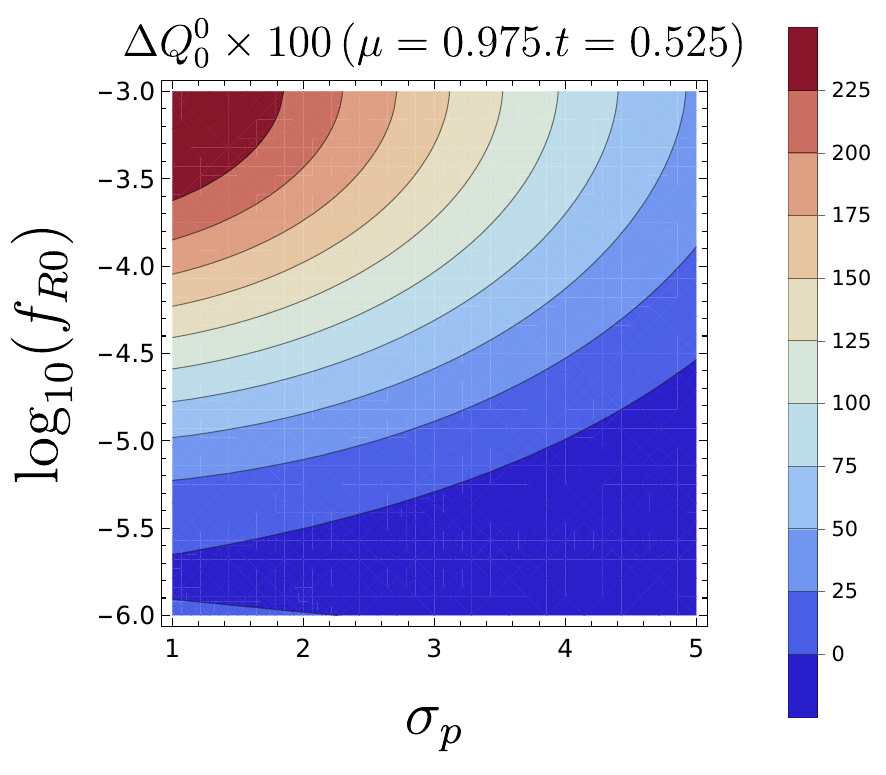}}
    \caption[]{\it Variation of the monopole difference $\Delta Q_0^0$ as a function of the MG parameter $f_{R0}$ and nuisance parameters ($b_1, \gamma_2, \sigma_p$), for $k_1=0.3\,h\,{\rm Mpc}^{-1}$, $z=0.7$, and a stretched triangle configuration ($\mu=0.975,t=0.525$). For low $b_1$, $\Delta Q_0^0$ grows with increasing $f_{R0}$, but at high $b_1$ the difference eventually becomes negative. The $\gamma_2$ dependence is largely diagonal. In the $f_{R0}$--$\sigma_p$ plane, large $\sigma_p$ suppresses the signal and makes HS-$f(R)$ nearly indistinguishable from $\Lambda$CDM.}
    \label{fig:fR_bias_fR}
\end{figure*}

\begin{figure*}
    \centering   
    \subfloat{\includegraphics[width=0.30\columnwidth]{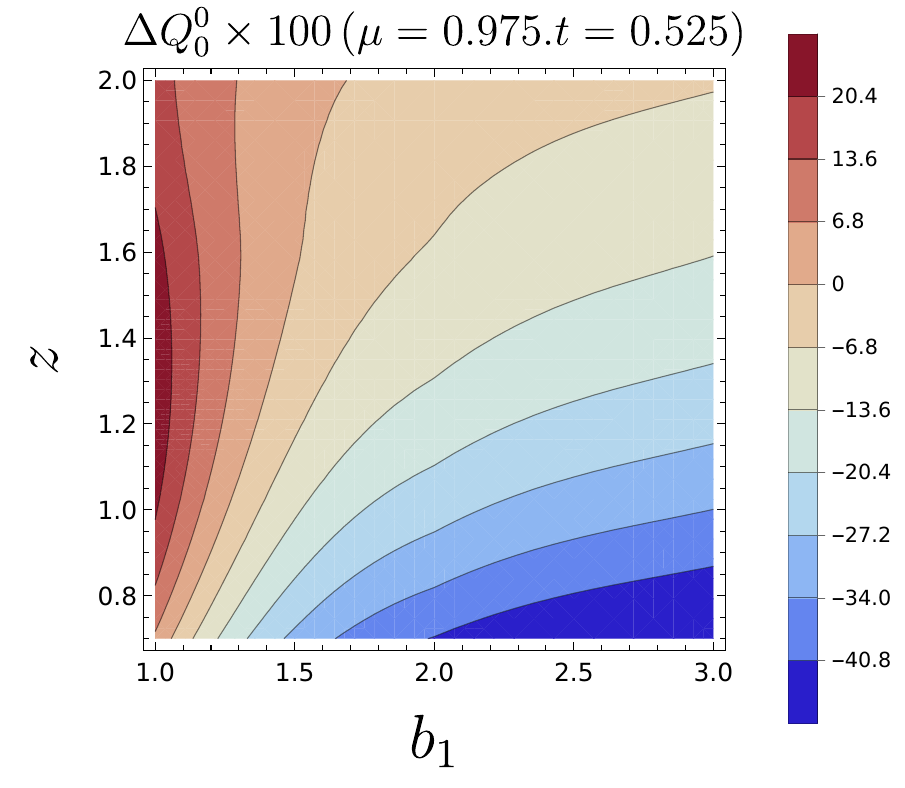}}
    \subfloat{\includegraphics[width=0.30\columnwidth]{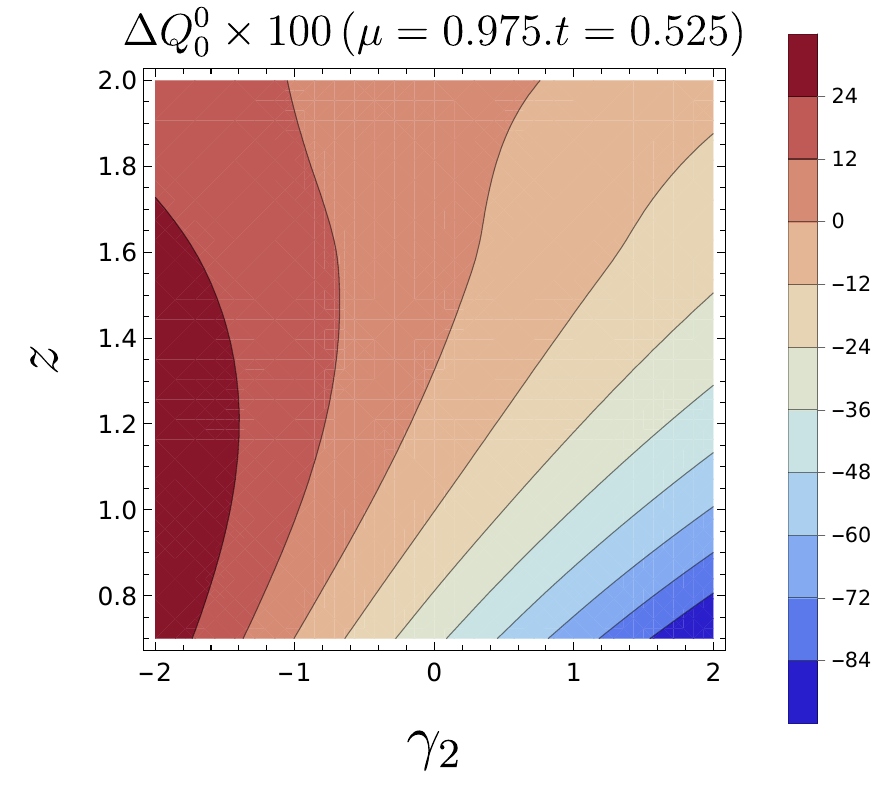}}   
    \subfloat{\includegraphics[width=0.30\columnwidth]{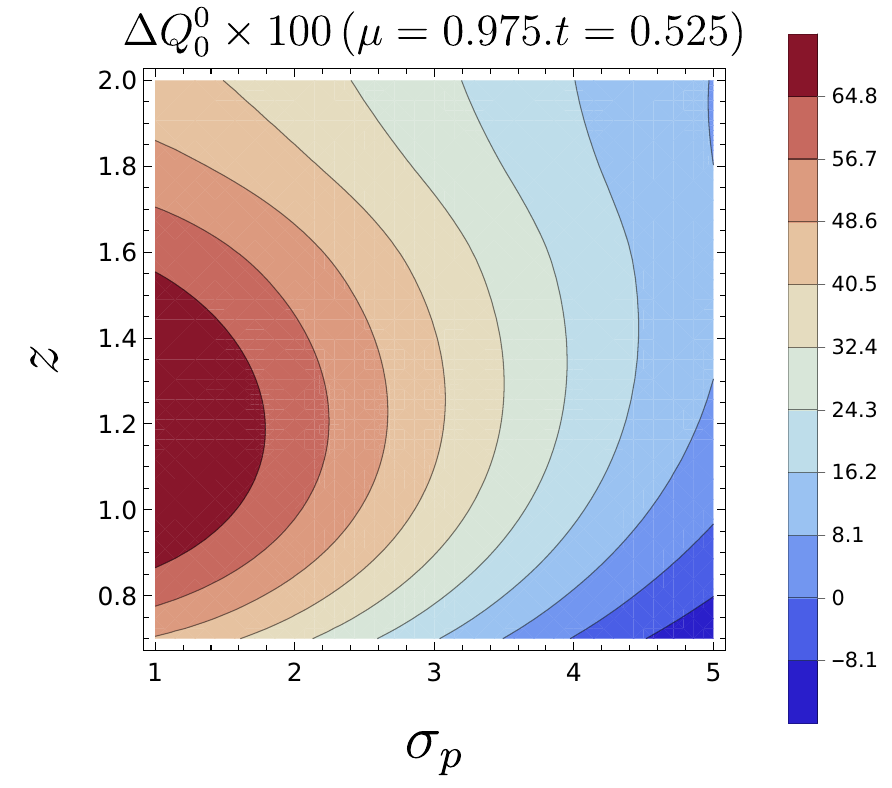}}
    \caption[]{\it Redshift evolution of the monopole difference $\Delta Q_0^0$ against nuisance parameters $b_1$ (left), $\gamma_2=b_2/b_1$ (middle), and $\sigma_p$ (right), for fixed $f_{R0}=10^{-5}$ and a stretched triangle configuration. In the $b_1$--$z$ plane, $\Delta Q_0^0$ is positive for $b_1\simeq1$ and peaks near $z\simeq1.4$. In the $\sigma_p$--$z$ plane, small velocity dispersions yield large positive deviations peaking around $z\simeq1.2$, whereas large $\sigma_p$ suppresses the MG signal.}
    \label{fig:fR_bias_z}
\end{figure*}

The bispectrum multipoles depend non-trivially on bias quantities, and their signatures can be degenerate with that of the modified gravity parameter $f_{R0}$. This degeneracy is particularly relevant as the uncertainties in the nuisance parameters like the biases and $\sigma_p$ can modulate or obscure the MG signal. To robustly isolate the impact of $f_{R0}$, it is therefore important to study the response of the bispectrum multipoles to changes in each of these parameters. 

Fig.~\ref{fig:fR_bias_fR} summarizes the variation of $\Delta Q^0_{0}$ as a function of $f_{R0}$ and three nuisance parameters: $b_1$ (left panel), $\gamma_2$ (middle), and $\sigma_p$ (right). For these tests, we fix $\mu=0.975$ and $t=0.525$ (a stretched configuration). The left panel shows that $\Delta Q^0_{0}$ is positive for $b_1 \lesssim 1.5$ and $f_{R0} \gtrsim 10^{-5}$ and it peaks at the smallest value of $b_1$ and at the highest value of  $f_{R0}$. Beyond this range, $\Delta Q^0_{0}$ gradually decreases with $b_1$ for a fixed $f_{R0}$ and eventually becomes negative. This suggests that for high bias galaxies, the difference between GR and MG increases where the later shows lower amplitude. In the middle panel, we see that the contours are almost diagonal, meaning increasing both $\gamma_2$ and $f_{R0}$ keeps $\Delta Q^0_{0}$ almost the same. $\Delta Q^0_{0}$ is positive for $\gamma_2<0$ and negative for $\gamma_2>0$. The right panel shows that the $\Delta Q^0_{0}$ contours in the $f_{R0}-\sigma_p$ plane are almost elliptical. For a fixed $f_{R0}$, $\Delta Q^0_{0}$ decreases with increasing $\sigma_p$, and at the maximum value of $\sigma_p$, MG effect in $Q^0_{0}$ is almost indistinguishable from GR. For $f_{R0}<10^{-5.5}$, there is little or no difference between MG and GR for any value of $\sigma_p$ considered here.

Fig.~\ref{fig:fR_bias_z} illustrates the difference $\Delta Q_0^0$ as a function of redshift $z$ and the model parameters: $b_1$, $\gamma_2$ and $\sigma_p$. Here we use $f_{R0}=10^{-5}$ for all the panels and consider a stretched triangle ($\mu=0.975, t=0.525$). The left panel shows that the $b_1-z$ contours are almost linear. The values are always positive for $b_1\sim1$, and the peak positive value occurs near $z\sim1.4$. Fixing this peak redshift, if we increase $b_1$, $\Delta Q_0^0$ gradually becomes zero and then attains a negative value. The middle panel shows that for negative $\gamma_2$, the deviation $\Delta Q_0^0$ stays positive and substantial out to high $z$, whereas for large positive $\gamma_2$ it becomes negative at low $z$. The right panel shows that a small $\sigma_p$ yields a large positive deviation which peaks around $z\sim1.2$. For large $\sigma_p$, we see almost no difference between MG and GR, suggesting that large velocity dispersions effectively wash out the coherent infall signals enhanced in modified gravity scenarios. Consequently, marginalizing over such parameters or jointly constraining them from data becomes essential to isolate genuine signatures of modified gravity in bispectrum analyses.

% ------------------------------------------------------------------
%%%%%%%%%%%%%%%%%%%%%%%%%%%%%%%%%%%%%%%%%%%%%%%%%%%%%%%%%%%%%%%%%%%%%%%%%%%%%
\section{Fisher Matrix Forecasts for Future Surveys} 
\label{sec:ch5_formalism_snr}
%%%%%%%%%%%%%%%%%%%%%%%%%%%%%%%%%%%%%%%%%%%%%%%%%%%%%%%%%%%%%%%%%%%%%%%%%%%%%
%%%%%%%%%%%%%%%%%%%%%%%%%%%%%%%%%%%%%%%%%%%%%%%%%%%%%%%%%%%%%%%%%%%%%%%%%%%%%
\subsection{Bispectrum Covariance, FoG, and Shot Noise}
\label{subsec:ch5_covariance}
%%%%%%%%%%%%%%%%%%%%%%%%%%%%%%%%%%%%%%%%%%%%%%%%%%%%%%%%%%%%%%%%%%%%%%%%%%%%%

We now assess the detectability of the massive neutrinos and $f(R)$ signatures described above by computing the signal-to-noise ratio for the bispectrum multipoles in a realistic survey setting. Our analysis is set in the context of the Euclid spectroscopic galaxy survey \cite{2010arXiv1001.0061R,Amendola:2016saw,Euclid:2024yvv,Euclid:2024sqd,Euclid:2024yrr,Mazumdar:2022ynd}, which will map approximately $10^8$ galaxies over $15{,}000$ deg$^2$ up to redshift $z \sim 2$. In any finite-volume redshift survey, the number of accessible Fourier modes is discrete and limited. The fundamental volume leads to a finite sampling of $k$-space triangles, which in turn limits how well one can measure the bispectrum at each configuration. 

Following the multipole-based bispectrum estimation methodology developed in \cite{Mazumdar:2022ynd}, we briefly outline the estimator and its covariance properties below.

The bispectrum multipole estimator is defined as a weighted sum over all $n$ triangle triplets $(\mathbf{k}_1, \mathbf{k}_2, \mathbf{k}_3)$ that close to form a triangle within the bin $(k_1, \mu, t)$:
\begin{eqnarray}
\hat{B}_L^m (k_1,\mu, t) = \sum_{\textrm{triplets}\;n} \frac{w_L^m(\mathbf{\hat{p}}_n)}{2 V}  [\delta^s({\mathbf{k}}_n) \delta^s(\bar{\mathbf{k}}_n)
\delta^s(\tilde{\mathbf{k}}_n) + \mathrm{c.c.} ] ,
\label{eq:bispec_est}
\end{eqnarray}
where $\delta^s(\mathbf{k})$ is the redshift-space overdensity field, ``c.c.'' denotes complex conjugation, and $w_L^m(\mathbf{\hat{p}}_n)$ is a harmonic weight determined by the triangle orientation $\mathbf{\hat{p}}_n$ with respect to the line of sight{\footnote{While a direct summation is computationally expensive for the full volume of future surveys such as {Euclid}, the estimator can be optimized using FFT-based expansions of the anisotropic weights $w_{L}^m(\hat{\mathbf{p}})$, analogous to the techniques commonly employed for power spectrum multipoles~\cite{Scoccimarro:2015bla}. For the purposes of the Fisher matrix forecasts presented in this work, the direct estimator provides sufficient precision to reliably assess the information content of specific triangle configurations.
}. It is defined as:
\begin{eqnarray}
w_L^m(\mathbf{\hat{p}}_n) = {\rm Re} \left[ \sqrt{\frac{2L+1}{4\pi}} \, \frac{Y_L^m(\mathbf{\hat{p}}_n)}{ \sum_{n_1} |Y_L^m(\mathbf{\hat{p}}_{n_1})|^2 } \right] \, .
\label{eq:weight}
\end{eqnarray}

The total number of triangles in a bin centered on $(k_1, \mu, t)$ with bin widths $(\Delta \ln k_1, \Delta \mu, \Delta t)$ is given by:
\begin{eqnarray}
N_{\rm tr} = \frac{(V k_1^3)^2}{8 \pi^4} \, t^2 \left[ \Delta \ln k_1 \, (t \Delta \ln k_1 + \Delta t) \, \Delta \mu \right]\, .
\label{eq:no_triangle}
\end{eqnarray}
The closure relation sets the normalization for the weights:
\begin{eqnarray}
\sum_{n_1} |Y_L^m(\mathbf{\hat{p}}_{n_1})|^2 = \frac{N_{\rm tr}}{4\pi} \, .
\end{eqnarray}
% We adopt bin widths of $\Delta \ln k_1 = 0.1$, $\Delta \mu = 0.05$, and $\Delta t = 0.05$, with $k_1 = 0.3\,h \, {\rm Mpc}^{-1}$ for comparison with $\Lambda$CDM.

The error covariance for the estimator defined in Eq.~\ref{eq:bispec_est} is given by:
\begin{eqnarray}
C_{L L'}^{m m'} = \langle \Delta \hat{B}_L^m \, \Delta \hat{B}_{L'}^{m'} \rangle\, ,
\label{eq:cov}
\end{eqnarray}
where $\Delta \hat{B}_L^m = \hat{B}_L^m - \bar{B}_L^m$, and $\bar{B}_L^m$ is the ensemble average over realizations.

The analytic covariance can be explicitly written as~\cite{Gualdi:2018pyw},
\begin{eqnarray}
C_{L L'}^{m m'}(k_1,\mu,t) &=& \frac{ \sqrt{(2L+1)(2L'+1)}}{N_{\rm tr}} 
\int d \Omega_{\mathbf{\hat{p}}} \, \text{Re}[Y_{L}^m(\mathbf{\hat{p}})] \, \text{Re}[Y_{L'}^{m'}(\mathbf{\hat{p}})] \times  \\ &&  \,\Big[ 3 \left(B^s(k_1,\mu,t,\mathbf{\hat{p}})\right)^2  
 \nonumber+ V P^s(k_1,\mu_1) P^s(k_2,\mu_2) P^s(k_3,\mu_3) \Big].
\label{eq:cov_def2}
\end{eqnarray}

In our forecasts, we adopt $\sigma_p \simeq 4.81\, h\, {\rm Mpc}$, consistent with {Euclid} predictions \cite{Yankelevich:2018uaz}. 

Additionally, galaxies are discrete tracers, and shot noise arises due to Poisson sampling of the underlying continuous density field. The observed spectra are corrected as:
\begin{eqnarray}
P_{\rm obs}^s(k) &=& P^s(k) + P_{\rm shot}, \\
B_{\rm obs}^s(\mathbf{k}_1,\mathbf{k}_2,\mathbf{k}_3) &=& B^s + P_{\rm shot}' \sum_i P^s(k_i) + B_{\rm shot}', \\
\text{with} \quad \quad \quad P_{\rm shot}' &=& n_g^{-1}, \quad B_{\rm shot}' = n_g^{-2} \, ,
\end{eqnarray}
where $n_g$ is the galaxy number density. The corresponding correction to the covariance is given by \cite{Mazumdar:2022ynd}:
\begin{eqnarray}
[C_{L L'}^{m m'}]_{\rm shot} - C_{L L'}^{m m'} &\approx& V^{-1} \left[ n_g^{-5} + n_g^{-4} P^s + n_g^{-3} B^s \right]  + n_g^{-2} (P^s)^2 + n_g^{-1} P^s B^s \, .
\label{eq:covg}
\end{eqnarray}
For a {Euclid}-like survey at $z=0.7$, assuming $n_g \sim 10^{-3}\,h^3{\rm Mpc}^{-3}$, $P^s \sim 10^4\,h^{-3}{\rm Mpc}^3$, $V \sim 10^9\,h^{-3}{\rm Mpc}^3$, we find that the dominant term in Eq.~\ref{eq:cov_def2} scales as $C_{L L'}^{mm'} \sim  10^{21}\,\,\,\,h^{-12}{\rm Mpc}^{12}$, while the largest shot noise contribution scales as $n_g^{-1} P^s B^s \,\,\,\, \sim 10^{15}\,h^{-12}{\rm Mpc}^{12}$, which is negligible in comparison.
We, however, include all the terms in our signal-to-noise forecasts. The exact values used in the forecast analysis is taken from Table 1 of~\cite{Yankelevich:2018uaz} (e.g. at redshift $z=0.7$, $V=2.82\, h^{-3}\, {\rm Gpc}^3$, $n_g = 2.76 \times 10^{-3}\, h^{3}\,{\rm Mpc}^{-3} $ and $\sigma_p=4.81\, h^{-1}\, {\rm Mpc}$ ). 

Given the covariance including FoG and shot noise, the signal-to-noise ratio for detecting deviations from $\Lambda$CDM in a given bispectrum multipole reads:
\begin{eqnarray}
    [{\rm SNR}]_L^m = \frac{\left|\left({B_L^m|}_{\text{Baseline}}-{B_L^m|}_{\text{Modified}} \right)\right|}{\sqrt{{C_{L L}^{m m}|}_{\text{Baseline}}}}\, .
    \label{eq:ch5_snr}
\end{eqnarray}
For the Neutrino analysis, Baseline is $f_\nu=0$ and Modified is $f_\nu \neq 0$. For the $f(R)$ analysis, Baseline is $\Lambda$CDM and Modified is HS-$f(R)$.

\subsection{Neutrino SNR Forecasts}
\label{subsec:ch5_nu_snr_prediction}

We adopt conservative values for {Euclid} survey specifications at $z=0.7$ \cite{Yankelevich:2018uaz}: $b_1 =1.18, \, b_2 = -0.76, \, V = 9.04\, {\rm Gpc}^3$, $\sigma_p = 7.09 \, {\rm Mpc}$, and $n_g = 8.6 \times 10^{-4}$. We adopt bin widths of $\Delta \ln k_1 =0.1, \, \Delta \mu =0.05, \, \Delta t =0.05$. We consider the signal to be statistically significant whenever ${\rm SNR} \geq 1$. 

\begin{figure*}
    \centering
    \subfloat{\includegraphics[width=0.30\columnwidth]{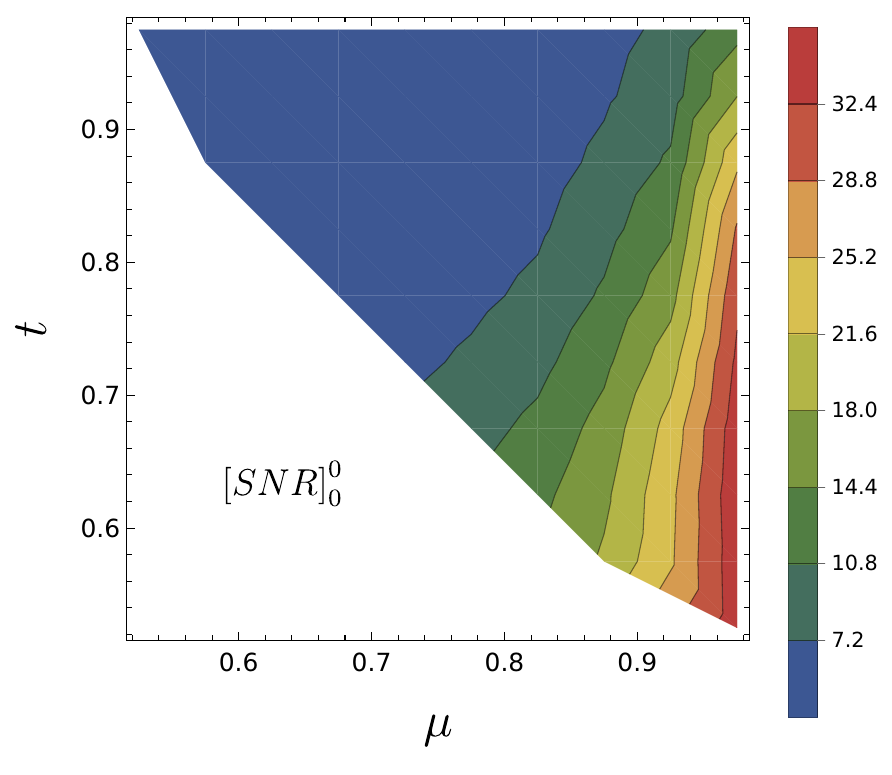}}
    \subfloat{\includegraphics[width=0.30\columnwidth]{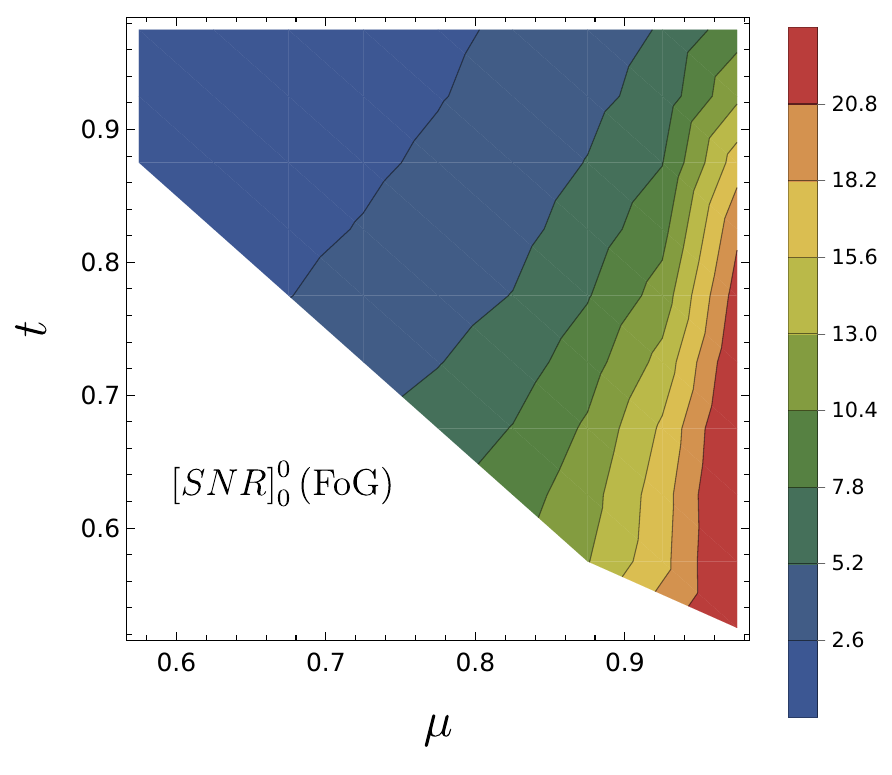}}
    \subfloat{\includegraphics[width=0.30\columnwidth]{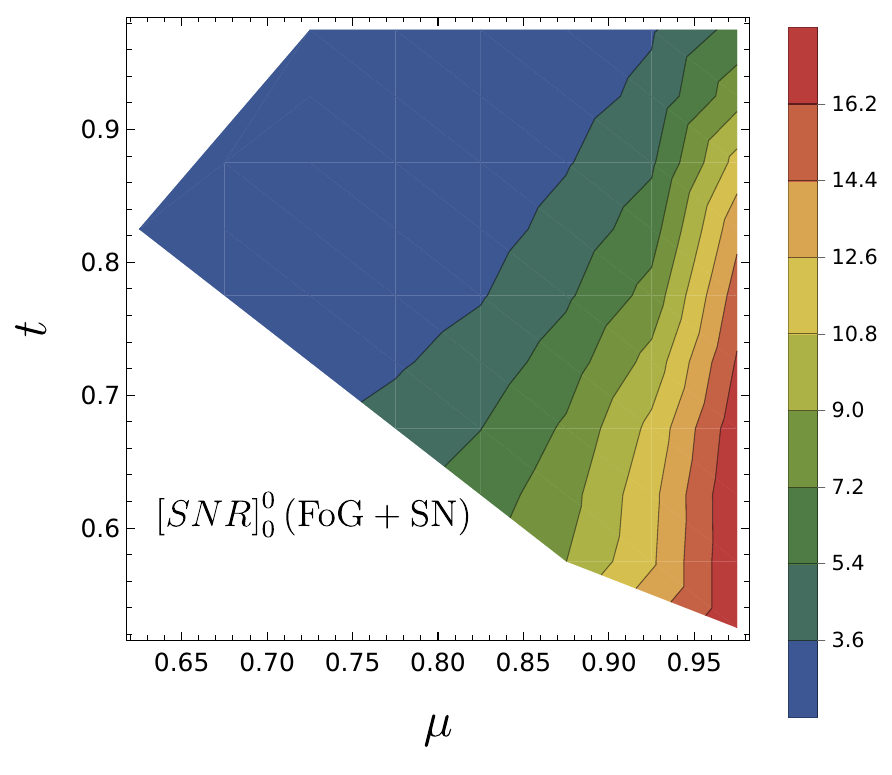}}
    \quad
    \subfloat{\includegraphics[width=0.30\columnwidth]{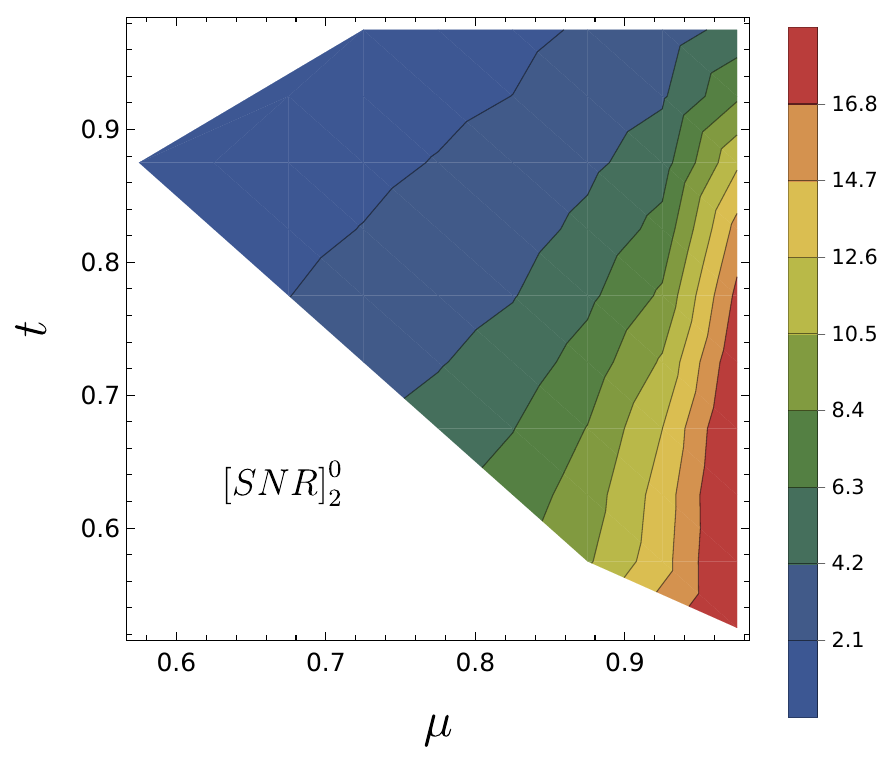}}
    \subfloat{\includegraphics[width=0.30\columnwidth]{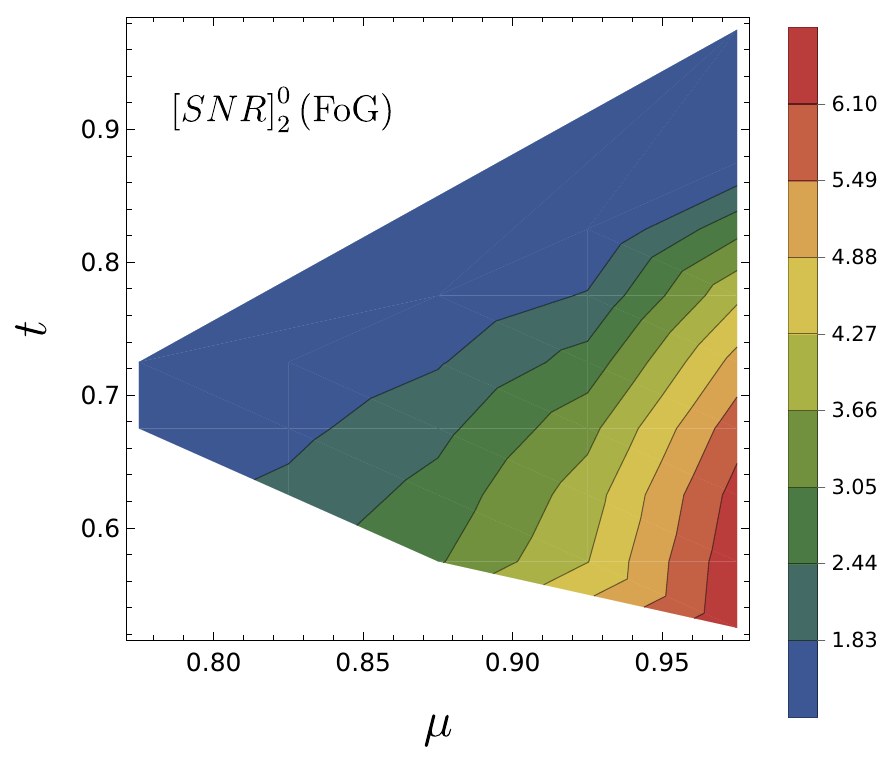}}
    \subfloat{\includegraphics[width=0.30\columnwidth]{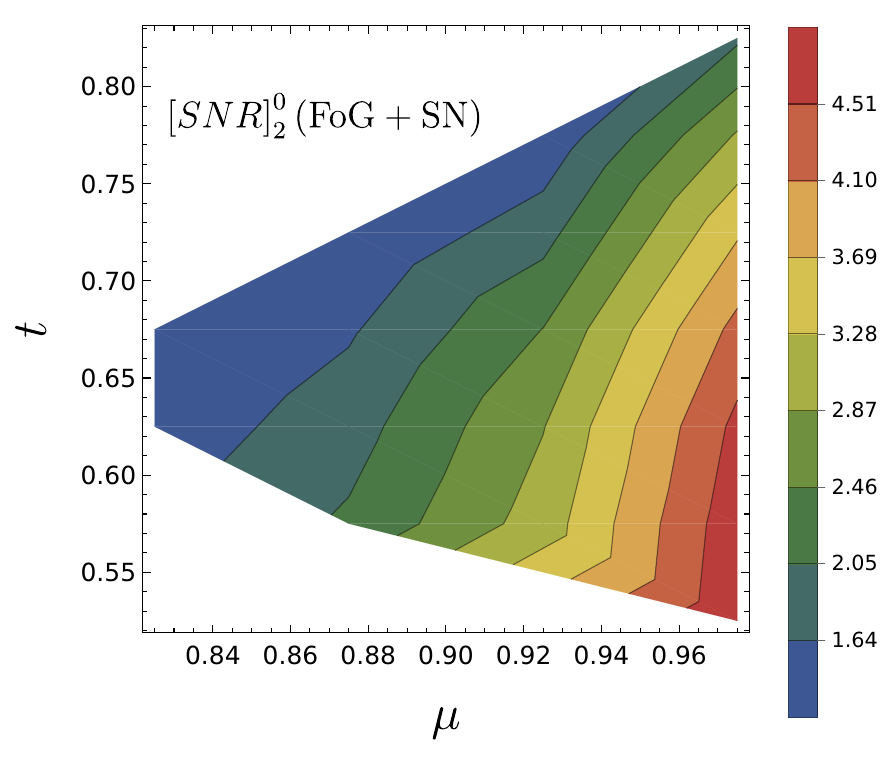}}
    \caption[Signal-to-noise ratio maps for neutrino-modified bispectrum multipoles $B_0^0$ and $B_2^0$ at $k_1 = 0.2\,\mathrm{Mpc}^{-1}$ and $z = 0.7$]{\it Signal-to-noise ratio maps for neutrino-modified bispectrum multipoles $B_0^0$ and $B_2^0$ at $k_1 = 0.2\,\mathrm{Mpc}^{-1}$ and $z = 0.7$, shown under three scenarios: no FoG damping or shot noise (\textbf{left}), FoG only (\textbf{middle}), and FoG + shot noise (\textbf{right}). Colorbars indicate SNR $\geq 1$. Both multipoles are robustly detectable in linear triangle configurations, but shot noise significantly reduces the SNR, particularly for squeezed shapes.}
    \label{fig:nu_snr_1}
\end{figure*}

The top and bottom panels of Fig.~\ref{fig:nu_snr_1} present the SNR predictions for $B_0^0$ and $B_2^0$, respectively. In each case, the left panels show predictions without the FoG effect, the middle panels include FoG, and the right panels incorporate both FoG and shot noise. Across all panels, we observe that the SNR is highest for linear triangles ($\mu \approx 1$), increasing further as we approach the limit ($\mu \rightarrow 1, t \rightarrow 0.5$). 
For both multipoles, the SNR is maximized in the left panels, where neither FoG damping nor shot noise is included. In particular, the maximum SNR in $B_0^0$ and $B_2^0$ without incorporating any effects is approximately $34$ and $20$ at ($\mu \to 1,t \approx 0.525$).
Introducing the FoG effect leads to a significant reduction in SNR - by approximately a factor of 1.6 for $B_0^0$ and a factor of 2.8 for $B_2^0$. The SNR decreases further, though more moderately (1.9 times and 4 times), when both FoG and shot noise are considered. These results are consistent with previous studies, where only the monopole is analyzed \cite{Hahn:2020lou}. Overall, for both multipoles, the SNR for equilateral triangles remains \( \lesssim 1 \), suggesting that these configurations are not optimal for probing neutrino mass. However, we find a large number of triangles with $\mu>t$ to have ${\rm SNR}>5$ and can be crucial for detecting massive neutrinos.

\begin{figure*}
    \centering  
    \subfloat{\includegraphics[width=0.30\columnwidth]{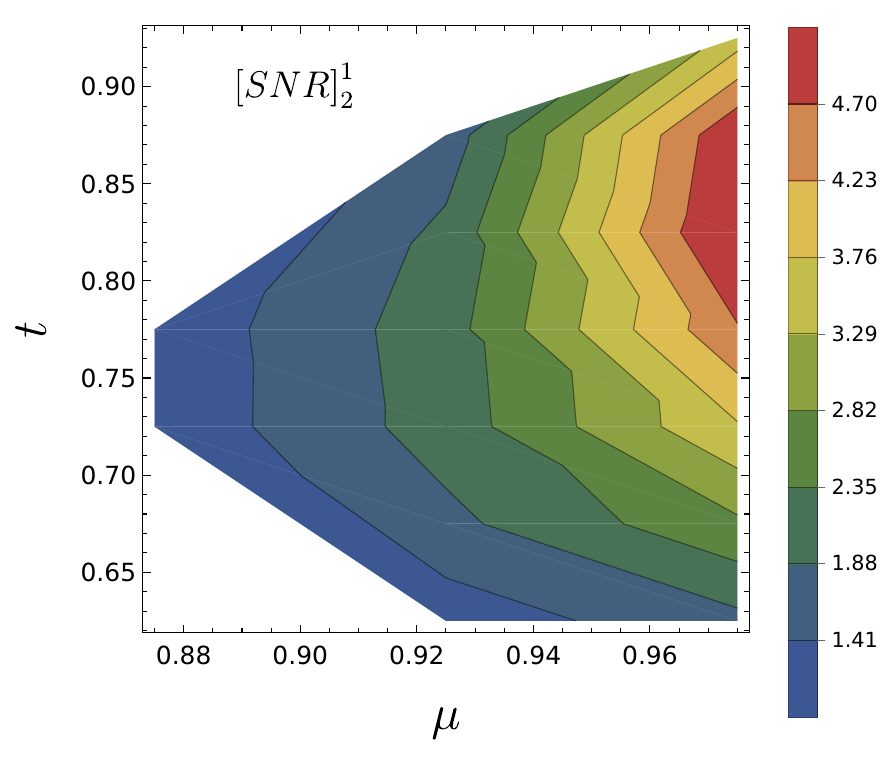}}
    \subfloat{\includegraphics[width=0.30\columnwidth]{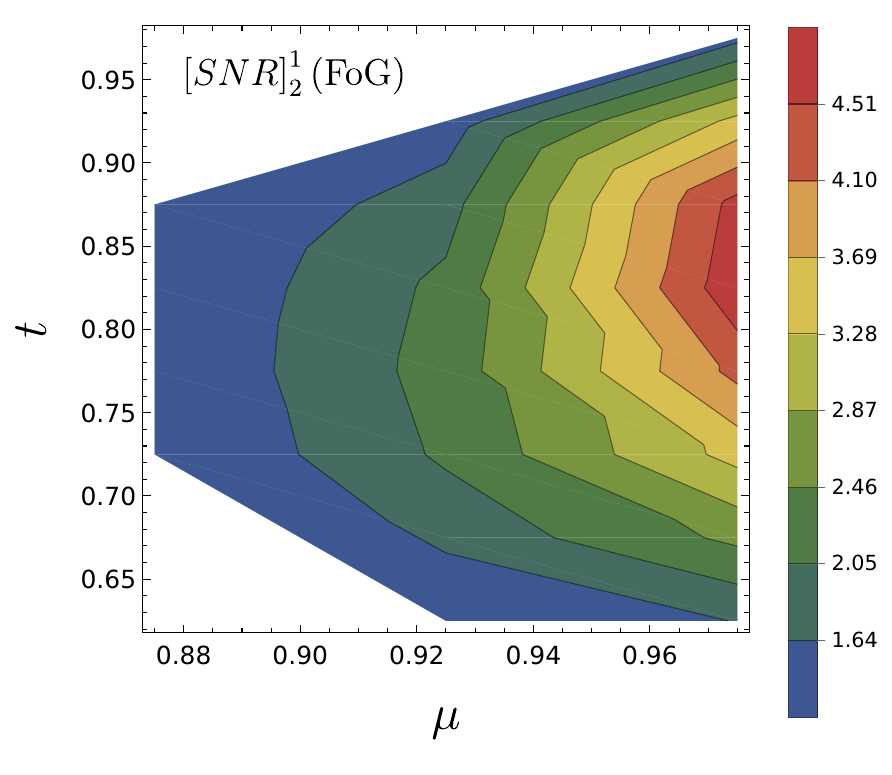}}
    \subfloat{\includegraphics[width=0.30\columnwidth]{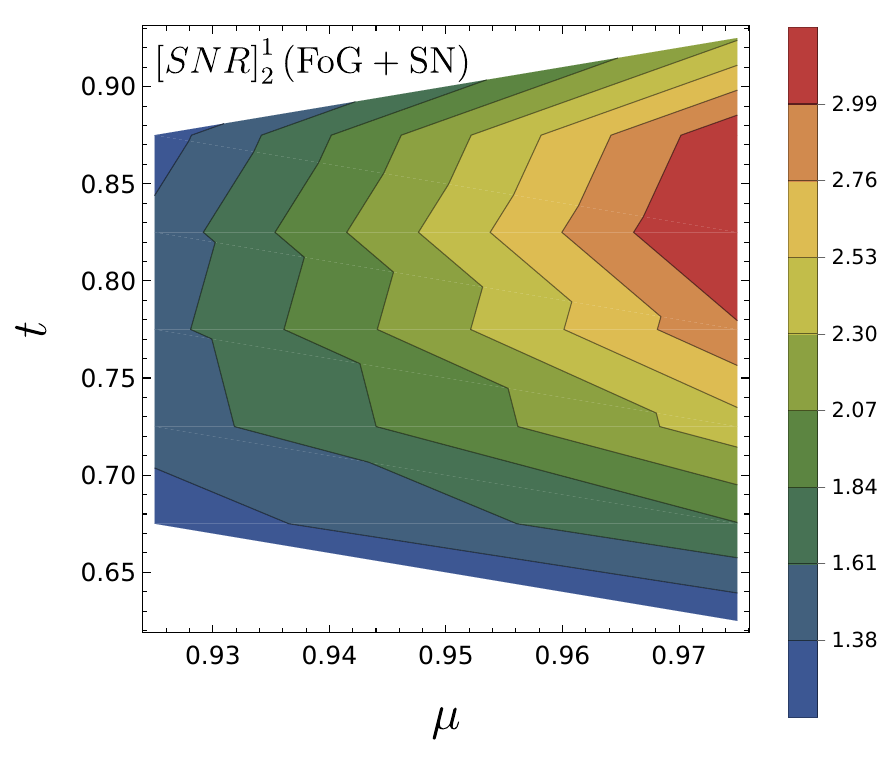}}
    \quad
    \subfloat{\includegraphics[width=0.30\columnwidth]{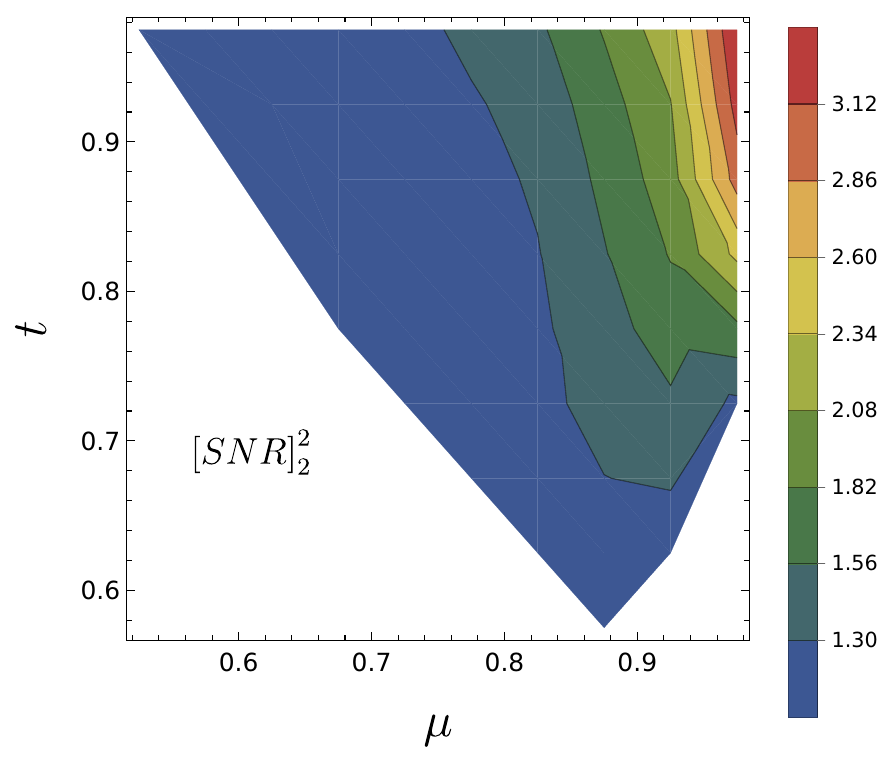}}
    \subfloat{\includegraphics[width=0.30\columnwidth]{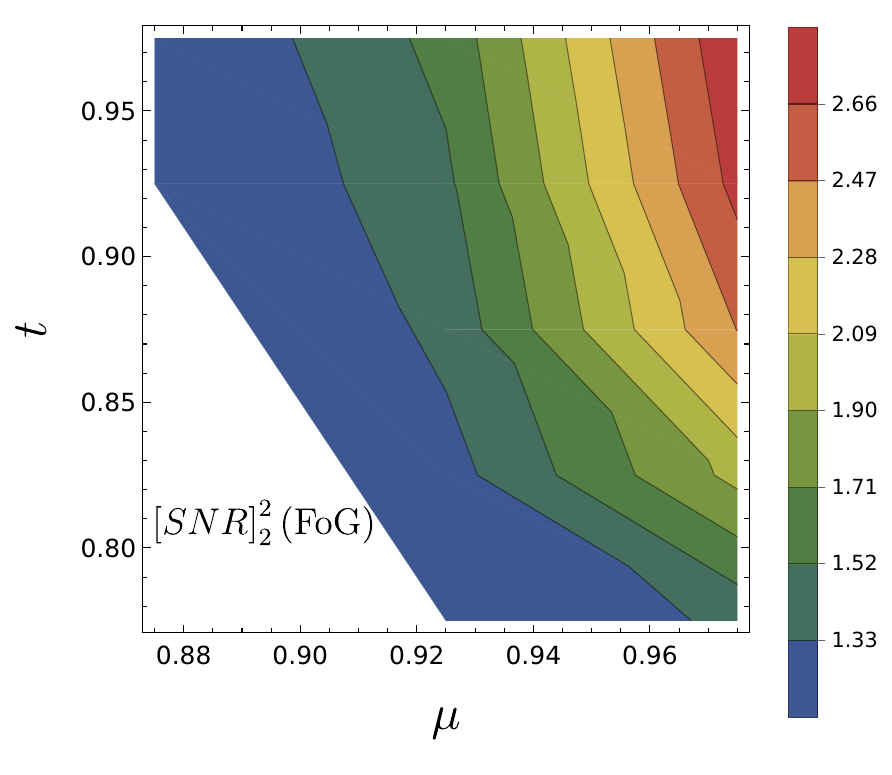}}
    \subfloat{\includegraphics[width=0.30\columnwidth]{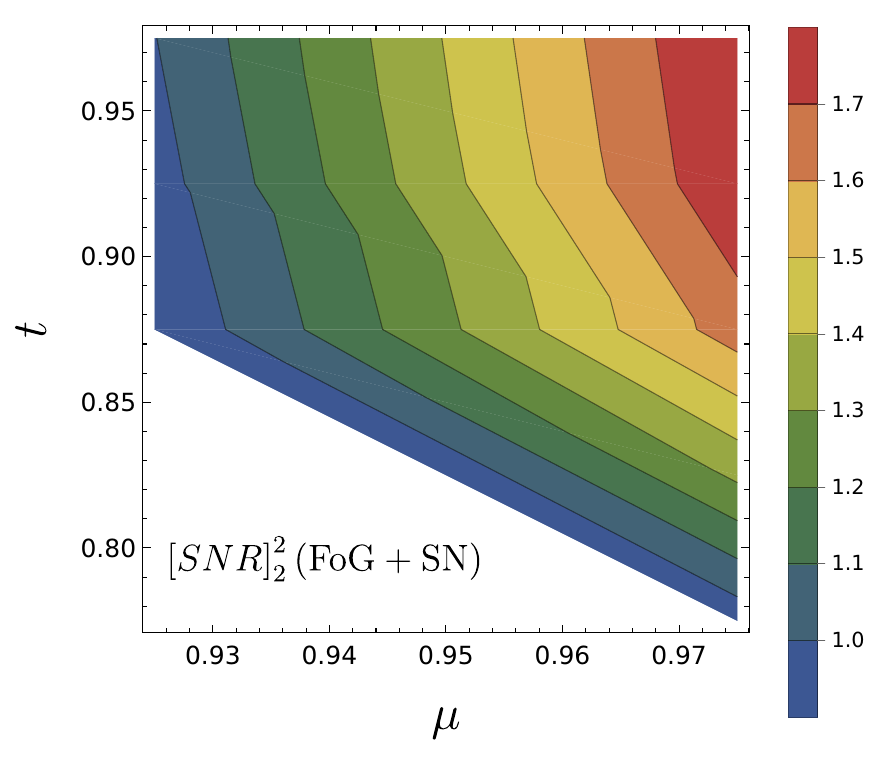}}
    \caption[Signal-to-noise ratio maps for neutrino-modified bispectrum multipoles $B_2^1$ and $B_2^2$  at $k_1 = 0.2\,\mathrm{Mpc}^{-1}$ and $z = 0.7$]{\it Signal-to-noise ratio maps for higher multipoles $B_2^1$ and $B_2^2$ under the same setups as Fig.~\ref{fig:nu_snr_1}. Although the overall SNR values are lower compared to $B_0^0$ and $B_2^0$, significant detections ( $\mathrm{SNR} > 2$) persist for squeezed and stretched triangle configurations. Detection prospects for $B_2^1$ are stronger than those for $B_2^2$.}
    \label{fig:nu_snr_2}
\end{figure*}

The top and bottom panels of Fig.~\ref{fig:nu_snr_2} show the SNR predictions for $B^1_2$ and $B^2_2$, respectively. We observe that the SNR is again highest for linear triangle configurations ($\mu \approx 1$), where the SNR for $B^1_2$ peaks around $t\approx0.8$, and for $B^2_2$ it peaks near the squeezed limit $t\approx1$. The maximum SNR ($\approx 7 $ for both $B^1_2$ and $B^2_2$ ) is achieved in the absence of FoG and shot noise. Including FoG introduces a very small reduction in SNR, by a factor of $\approx1.04$, for $B^1_2$, while the reduction is moderate, by a factor of $\approx1.5$ for $B^2_2$. The addition of shot noise causes a further reduction in SNR, by a factor of $\approx1.5$, for both the multipoles. Compared to Fig.~\ref{fig:nu_snr_1}, the overall SNR values for $B^1_2$ and $B^2_2$ are lower, indicating that these multipoles are less sensitive than $B_0^0$ and $B_2^0$ for neutrino mass detection. However, considering $B^1_2$, a lot of triangles can still be found with ${\rm SNR}>3$, which may provide significant information regarding the neutrino mass. Considering $B^2_2$, a number of triangles near the squeezed limit exhibit ${\rm SNR}>2$. These results highlight that while $L=2$ multipoles can contribute additional information, their constraining power on neutrino mass is more limited compared to $L=0$ multipoles.

\begin{figure*}
    \centering   
    \subfloat{\includegraphics[width=0.30\columnwidth]{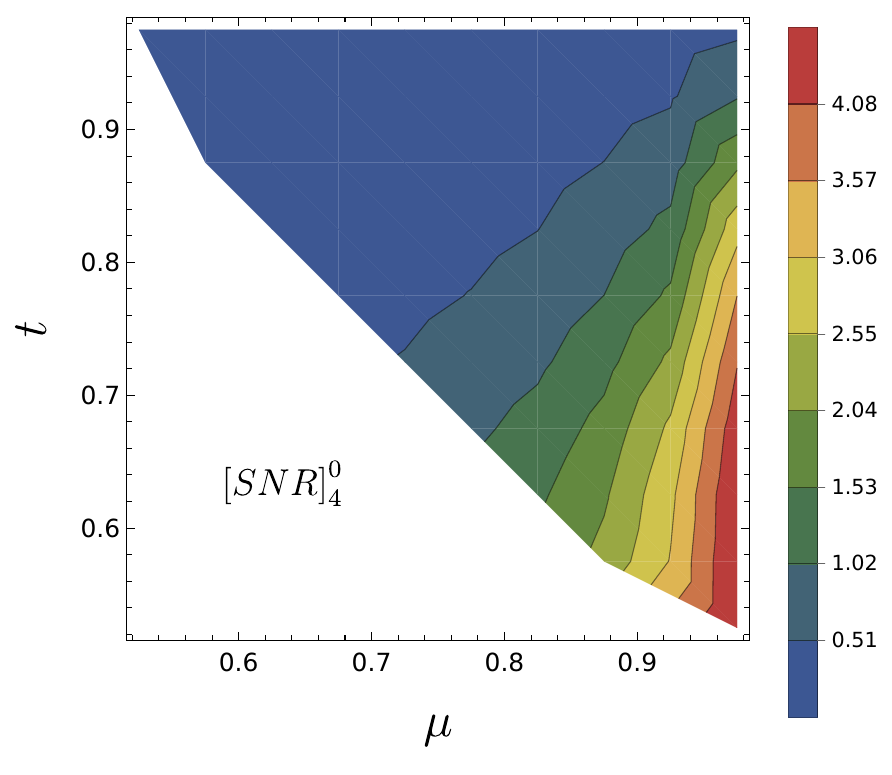}}
    \subfloat{\includegraphics[width=0.30\columnwidth]{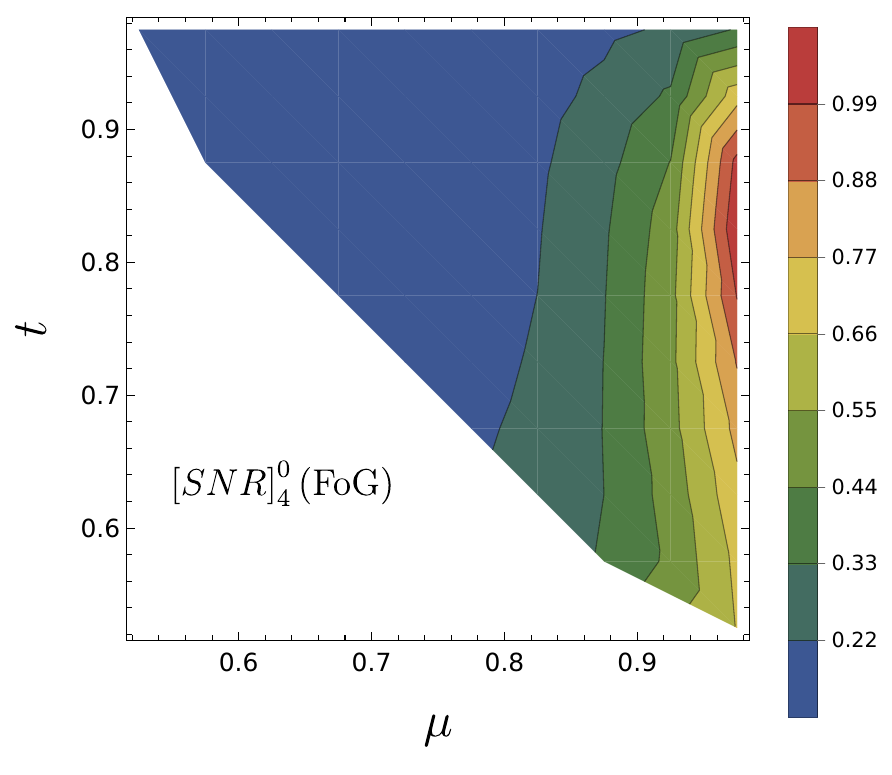}}
    \subfloat{\includegraphics[width=0.30\columnwidth]{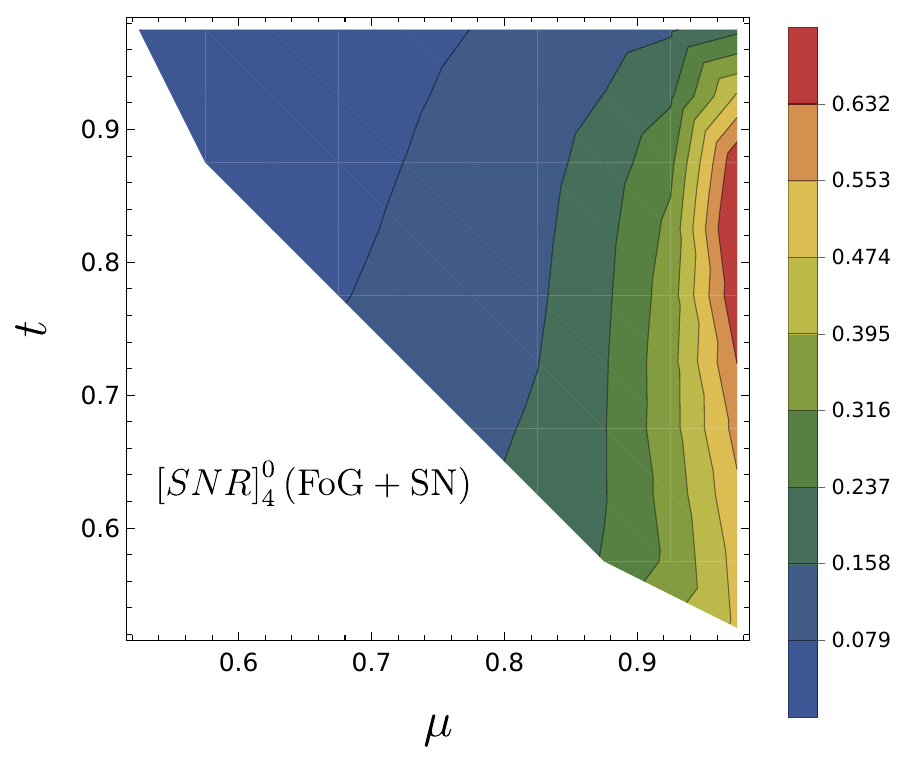}}
    \quad
    \subfloat{\includegraphics[width=0.30\columnwidth]{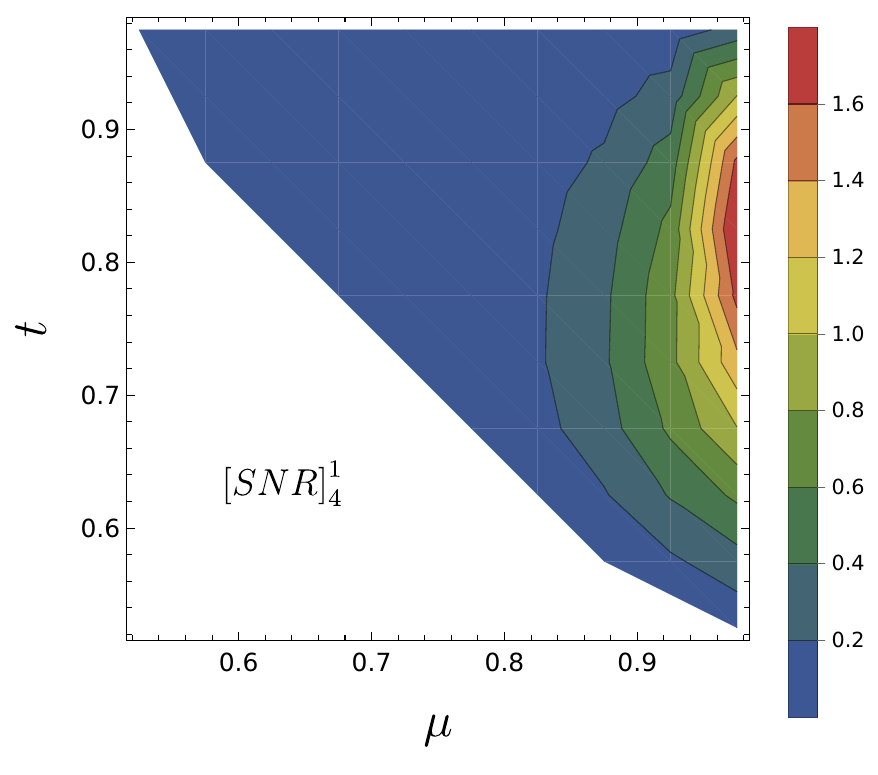}}
    \subfloat{\includegraphics[width=0.30\columnwidth]{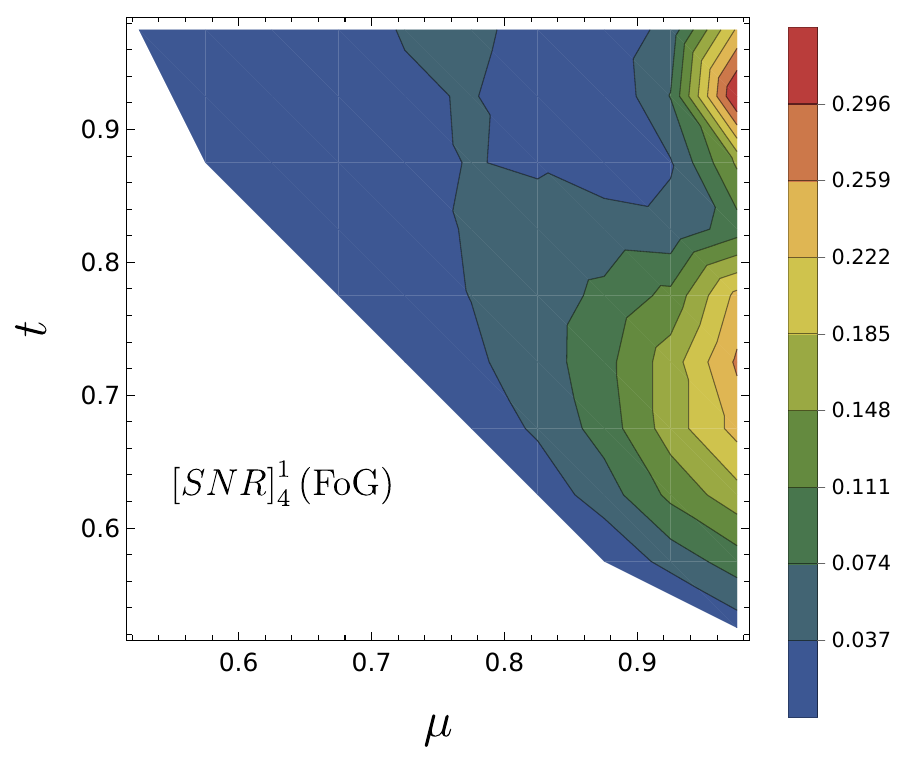}}
    \subfloat{\includegraphics[width=0.30\columnwidth]{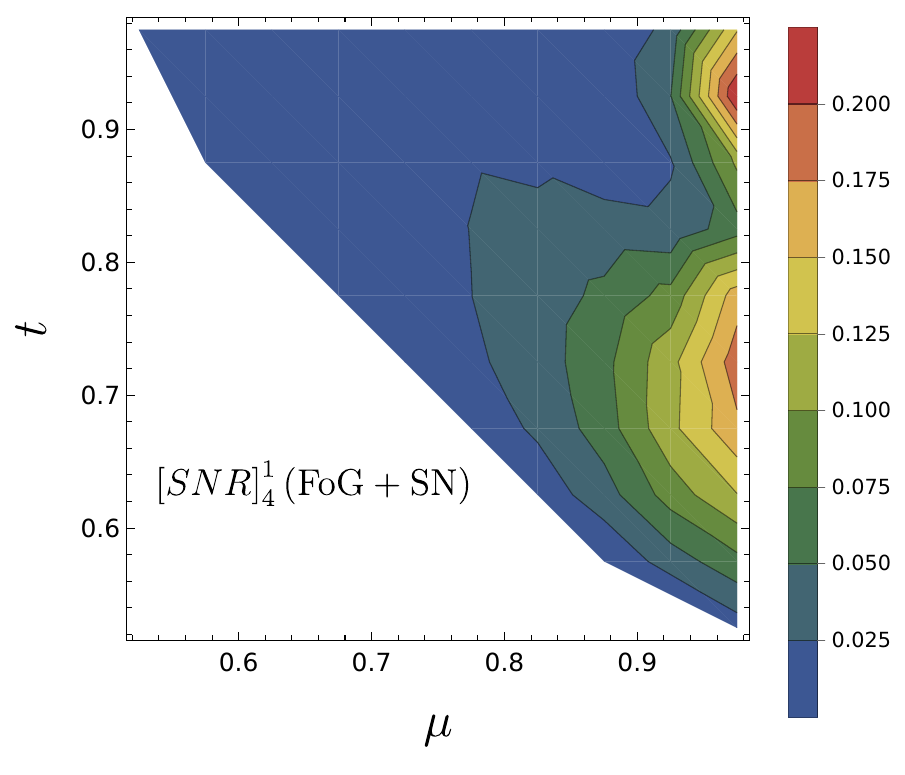}}
    \caption[SNR maps for higher-order multipoles $B_4^0$ and $B_4^1$ at $k_1 = 0.2\,\mathrm{Mpc}^{-1}$ and $z = 0.7$]{\it SNR maps for higher-order multipoles $B_4^0$ and $B_4^1$ at $k_1 = 0.2\,\mathrm{Mpc}^{-1}$ and $z = 0.7$, shown with: no FoG damping (\textbf{left}), FoG only (\textbf{middle}), and both FoG and shot noise (\textbf{right}). Without shot noise, $\mathrm{SNR} > 1$ is achieved for linear triangle configurations. However, with realistic shot noise and FoG damping, the SNR drops below unity across most of the $(\mu, t)$ plane, indicating difficulty in detecting higher-order multipoles.}
    \label{fig:nu_snr_3}
\end{figure*}

The top and bottom panels of Fig.~\ref{fig:nu_snr_3} show the SNR predictions for the multipoles $B^0_4$ and $B^1_4$, respectively. For both, the SNR is maximum along the linear triangles in all scenarios. Considering $B^0_4$, the SNR is maximum without FoG and shot noise and peaks at ($\mu\approx1, t\approx0.5$) where the value is $\approx5$. When FoG and shot noise are introduced, the overall SNR reduces significantly. The maximum is shifted close to ($\mu\approx1, t\approx0.8$) and the value goes below unity. The same is true for $B^1_4$, only the maximum occurs at different locations. Also, the SNR, even without FoG and shot noise, is $<2$ for this multipole, and this goes well below unity when FoG and shot noise are considered. These results suggest that the hexadecapole moments carry relatively little constraining power for neutrino mass detection compared to the lower-order multipoles.

Fig.~\ref{fig:nu_case_study} shows the impact of binning choices on the SNR for the multipoles  $B_2^2$, $B_4^0$, and $B_4^1$ in the squeezed limit ($\mu\rightarrow1, t=0.975$).
In these panels, we vary the bin widths $\Delta t$ and $\Delta \mu$ and plot the resulting SNR for each multipole. In our previous setup, higher-order multipoles exhibit significantly lower SNR, motivating us to investigate whether optimizing the binning could enhance the effective SNR and thus allow more information about neutrino mass to be extracted from these components. Across all three panels, we find that the SNR systematically increases as the bin widths $\Delta t$ and $\Delta \mu$ are enlarged. This behavior is expected: wider bins group together more triangle configurations, effectively summing their signals and increasing the total SNR, even though finer details in the shape dependence are lost. In particular, we observe that increasing $\Delta \mu$ has a stronger impact on the SNR than increasing $\Delta t$. This suggests that the SNR in these multipoles is especially sensitive to the binning along the $\mu$ direction. The improvement is especially important for $B_4^0$ and $B_4^1$, where the initial SNR was very low (close to or below unity for narrow bins). By adopting moderate bin sizes (e.g., $\Delta \mu, \Delta t \sim 0.1$), the SNR for these higher-order multipoles can be increased by factors of $2\text{--}3$, partially recovering the lost statistical power. However, this comes with a trade-off: while coarser binning boosts detectability, it reduces our ability to resolve detailed shape dependencies, which could affect the interpretation of neutrino mass constraints if the signal varies strongly with triangle configuration. Overall, these results suggest that careful optimization of binning strategies is crucial when attempting to include higher multipole moments in cosmological analyses targeting neutrino mass.

\begin{figure*}
    \centering
    % \subfloat{\includegraphics[width=0.30\columnwidth]{Figures_chapter5/snr_plots/snr_b1_b2.pdf}}
    % \subfloat{\includegraphics[width=0.30\columnwidth]{Figures_chapter5/snr_plots/snr_b2_sigmap.pdf}}
    % \subfloat{\includegraphics[width=0.30\columnwidth]{Figures_chapter5/snr_plots/snr_deltamu_deltat_B21.pdf}}
    % \quad
    \subfloat{\includegraphics[width=0.30\columnwidth]{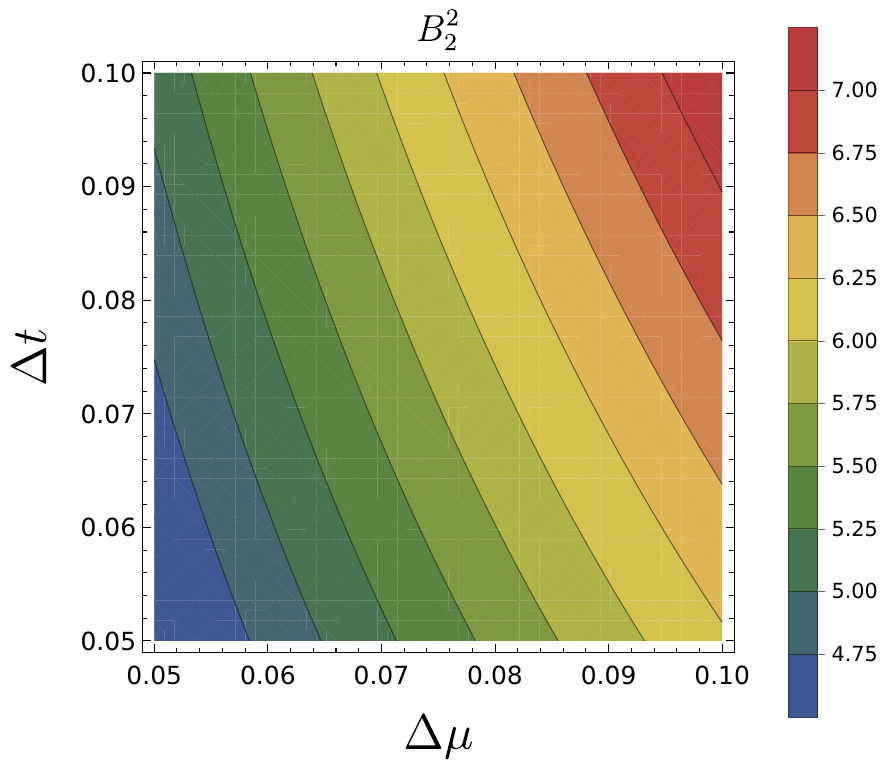}}
    \subfloat{\includegraphics[width=0.30\columnwidth]{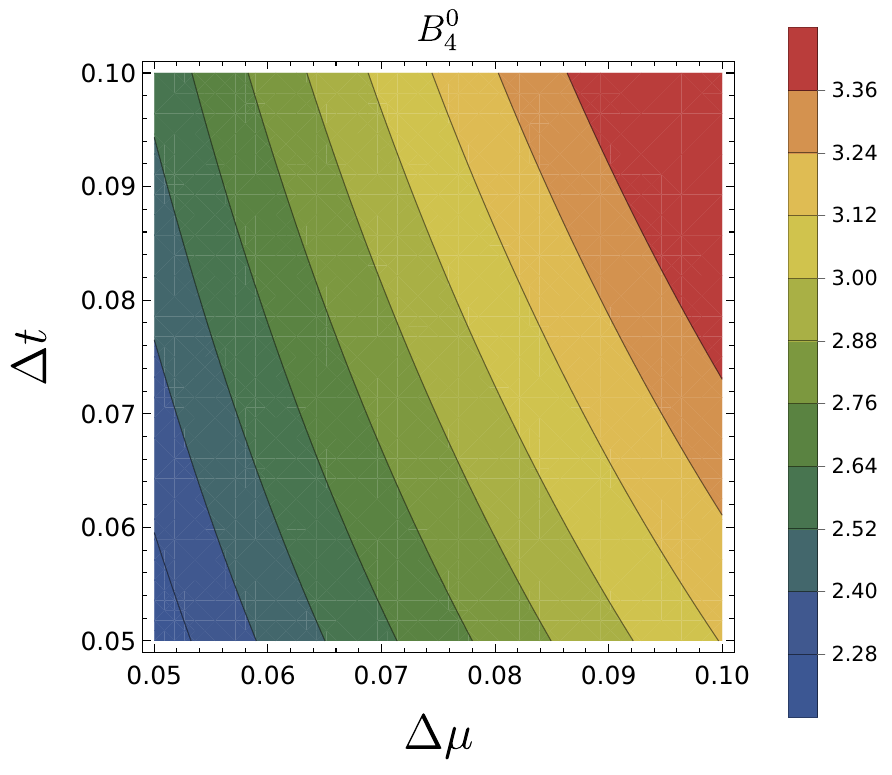}}
    \subfloat{\includegraphics[width=0.30\columnwidth]{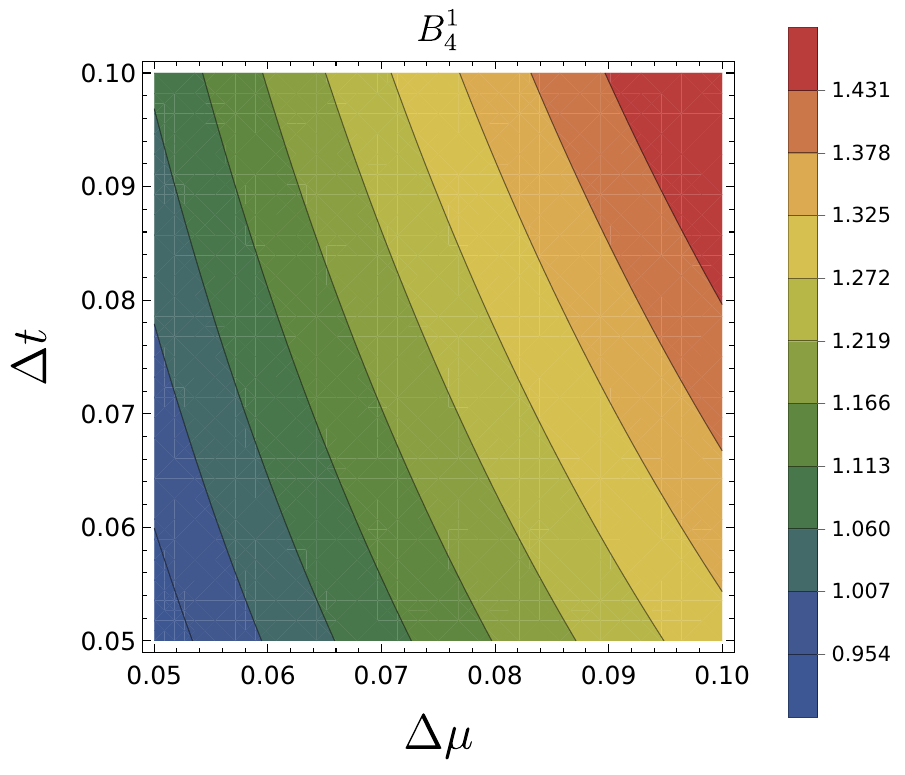}}
    \caption[SNR dependence on binning for higher multipoles]{\it From left to right, we show the binning dependence of SNR for multipoles $B_2^2$, $B_4^0$ and $B_4^1$ respectively. We fix $k_1=0.2 \, {\rm Mpc}^{-1}$ and redshift $z=0.7$ for all the plots. The SNR dependency is shown for the squeezed triangular configuration ($\mu \to 1$, $t \approx 0.975$).}
    \label{fig:nu_case_study}
\end{figure*}

\begin{figure*}
    \centering
    \subfloat{\includegraphics[width= 0.8 \columnwidth]{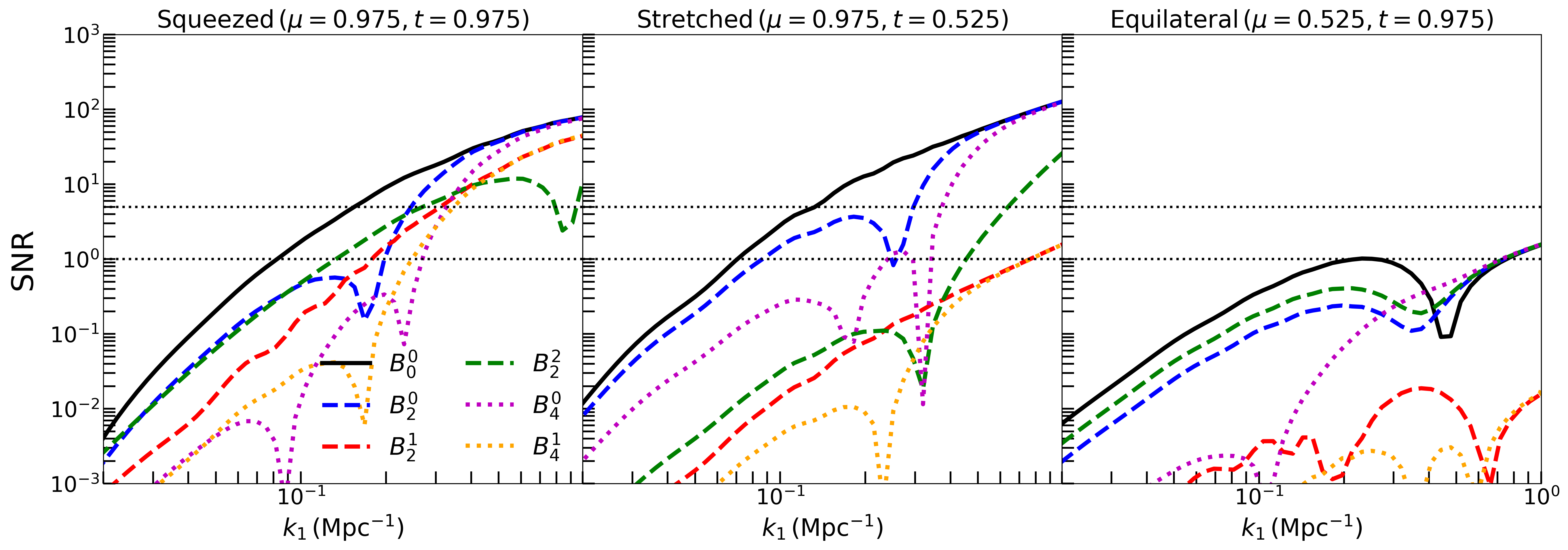}}
    % \subfloat{\includegraphics[width=0.38 \columnwidth]{Figures_chapter5/snr_plots/squeezed_z.pdf}}
    \caption[$k_1$ dependence of SNR for $B_0^0$, $B_2^0$, $B_2^1$, $B_2^2$, $B_4^0$, and $B_4^1$ multipoles at fixed redshift $z=0.7$]{\it $k_1$ dependence of SNR for $B_0^0$, $B_2^0$, $B_2^1$, $B_2^2$, $B_4^0$, and $B_4^1$ multipoles at fixed redshift $z=0.7$. We present results for specific triangle shapes: \textbf{squeezed} (left panel), \textbf{stretched} (central panel) and \textbf{equilateral} (right panel).}
    \label{fig:nu_snr_k1}
\end{figure*}

Fig.~\ref{fig:nu_snr_k1} shows the variation of SNR as a function of $k_1$ at a fixed redshift $z = 0.7$ for three different triangle configurations: squeezed, stretched, and equilateral. The SNR is plotted for six different multipoles: $B_0^0$, $B_2^0$, $B_2^1$, $B_2^2$, $B_4^0$, and $B_4^1$. The horizontal dotted lines indicate the $1\sigma$ and $5\sigma$ significance thresholds. All results include the effects of Finger-of-God damping.

In the squeezed triangle configuration ($\mu = 0.975, t = 0.975$), the SNR increases steadily with increasing $k_1$ for all multipoles. The $B_0^0$ multipole reaches the highest SNR values across the $k_1$ range. Some multipoles, especially $B_2^0$, $B_4^0$ and $B_4^1$, show visible dips around $k_1 \sim 0.2\text{--}0.3\,{\rm Mpc}^{-1}$, associated with zero crossings in the bispectrum signal. Although small at small $k_1$, $B_4^0$ and $B_4^1$ achieve large SNR values, around 60 and 35, respectively at $k_1 \sim 0.8\,{\rm Mpc}^{-1}$. The squeezed configuration is particularly promising for probing neutrino mass signatures at $k_1 > 0.1\,{\rm Mpc}^{-1}$ in almost all the multipoles.
In the stretched triangle configuration ($\mu = 0.975, t = 0.525$), a similar trend of increasing SNR with $k_1$ is observed. SNR is higher for the $B_0^0$, $B_2^0$, and $B_4^0$ multipoles. Sharp dips around $k_1 \sim 0.3\text{--}0.4\,{\rm Mpc}^{-1}$ are again visible. Considering $L=2$, $B_2^2$ has significantly more SNR compared to $B_2^1$ at $k_1 > 0.3\,{\rm Mpc}^{-1}$.
In the equilateral triangle configuration ($\mu = 0.525, t = 0.975$), the SNR values are generally lower across all multipoles compared to the other two configurations. Although the SNR increases with $k_1$, only $B_0^0$ crosses the $5\sigma$ threshold at high $k_1$, while the other multipoles remain significantly below this level. The difference between the neutrino-corrected and standard bispectrum appears too small to achieve detection in equilateral configurations, and increasing the bin width does not substantially enhance the SNR.

Overall, we find that SNR improves with $k_1$ across all triangle configurations, but the growth rate and dominant multipoles depend sensitively on the triangle shape. Squeezed triangles are most promising for detecting neutrino signatures, followed by the stretched triangles. The behavior of SNR with $k_1$ plays a critical role in recovering neutrino information, especially from higher-order multipoles.

\begin{figure*}
    \centering
    \subfloat{\includegraphics[width=0.65 \columnwidth]{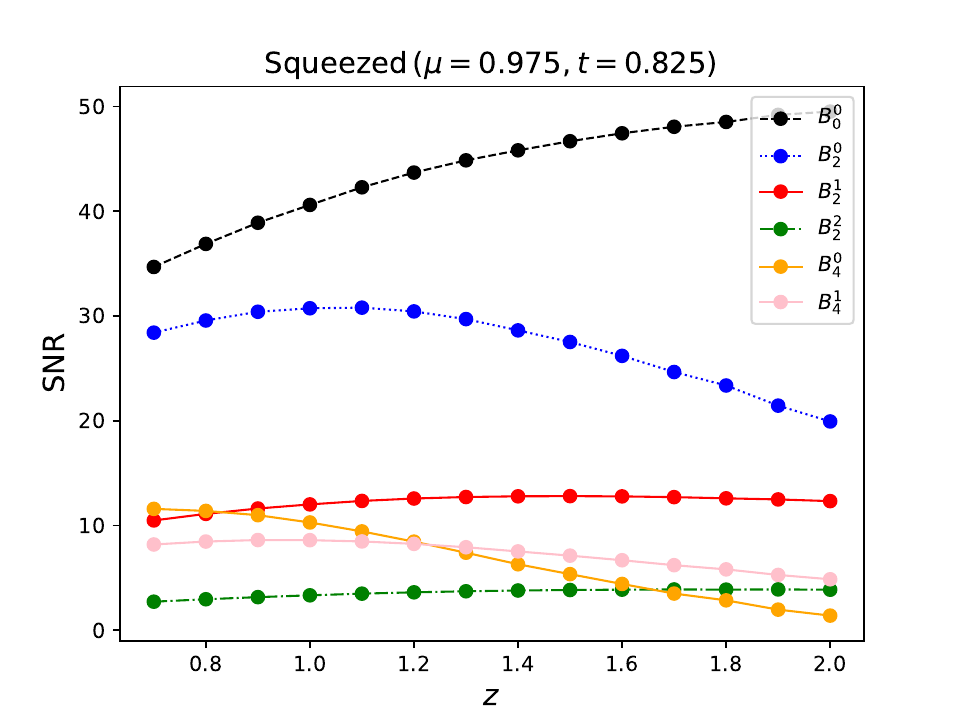}}
    \caption[Redshift dependence of SNR for $B_0^0$, $B_2^0$, $B_2^1$, $B_2^2$, $B_4^0$, and $B_4^1$ multipoles]{\it  Redshift dependence of SNR for $B_0^0$, $B_2^0$, $B_2^1$, $B_2^2$, $B_4^0$, and $B_4^1$ multipoles. We show results for \textbf{squeezed} triangle ($\mu=0.975, t =825$) at a fixed $k_1 = 0.4\, {\rm Mpc}^{-1}$. Filled circles represent redshift ($z$) bins adopted from \cite{Yankelevich:2018uaz}.}
    \label{fig:nu_snr_z}
\end{figure*}

In Fig.~\ref{fig:nu_snr_z}, we show the dependency of SNR on redshift for different multipoles, considering a squeezed triangle configuration with $\mu = 0.975$ and $t = 0.825$ at fixed $k_1 = 0.4\,{\rm Mpc}^{-1}$. Different parameters, including $b_1$, $b_2$, $\sigma_p$, $n_g$ and volume $V$, at each redshift are taken following the choices in Table~1 of \cite{Yankelevich:2018uaz}. The matter power spectra with and without neutrinos at each redshift are obtained from \texttt{CLASS}.

As seen in the figure, the SNR in the $B_0^0$ multipole increases steadily with redshift. The $B_2^0$ and $B_4^0$ multipoles show a different behavior: their SNR initially increases slightly, peaks around $z\sim1.0$, and then decreases at higher redshifts. In contrast, the $B_2^1$ and $B_2^2$ multipoles show a mild but consistent increase of SNR with redshift, even though their overall values remain smaller compared to $B_0^0$ and $B_2^0$. The $B_4^1$ multipole also displays a peak at intermediate redshift and a decline at higher $z$, similar to $B_4^0$. Overall, the behavior of SNR with redshift varies significantly across different multipoles. The $B_0^0$ multipole becomes progressively stronger at higher redshifts, making it a robust probe, while for higher-order multipoles such as $B_2^0$ and $B_4^0$, the SNR peaks around $z\sim1$ and then declines. Interestingly, the $B_2^1$ and $B_2^2$ multipoles show a steady, albeit slower, growth with redshift, suggesting that certain higher-order terms might become relatively more important at later times.
%%%%%%%%%%%%%%%%%%%%%%%%%%%%%%%%%%%%%%%%%%%%%%%%%%%%%%%%%%%%%%%%%%%%%%%%%%%%%
\subsection{$f(R)$ Gravity SNR Forecasts}
\label{subsec:ch5_fR_snr_prediction}
%%%%%%%%%%%%%%%%%%%%%%%%%%%%%%%%%%%%%%%%%%%%%%%%%%%%%%%%%%%%%%%%%%%%%%%%%%%%%
We perform a similar forecast analysis for detecting $f(R)$ gravity signals under the fiducial HS model with $f_{R0}=10^{-5}$. The exact values used in the forecast analysis is taken from Table 1 of~\cite{Yankelevich:2018uaz} (e.g. at redshift $z=0.7$, $V=2.82\, h^{-3}\, {\rm Gpc}^3$, $n_g = 2.76 \times 10^{-3}\, h^{3}\,{\rm Mpc}^{-3} $ and $\sigma_p=4.81\, h^{-1}\, {\rm Mpc}$ ). 

\begin{figure*}
    \centering   
    \subfloat{\includegraphics[width=0.30\columnwidth]{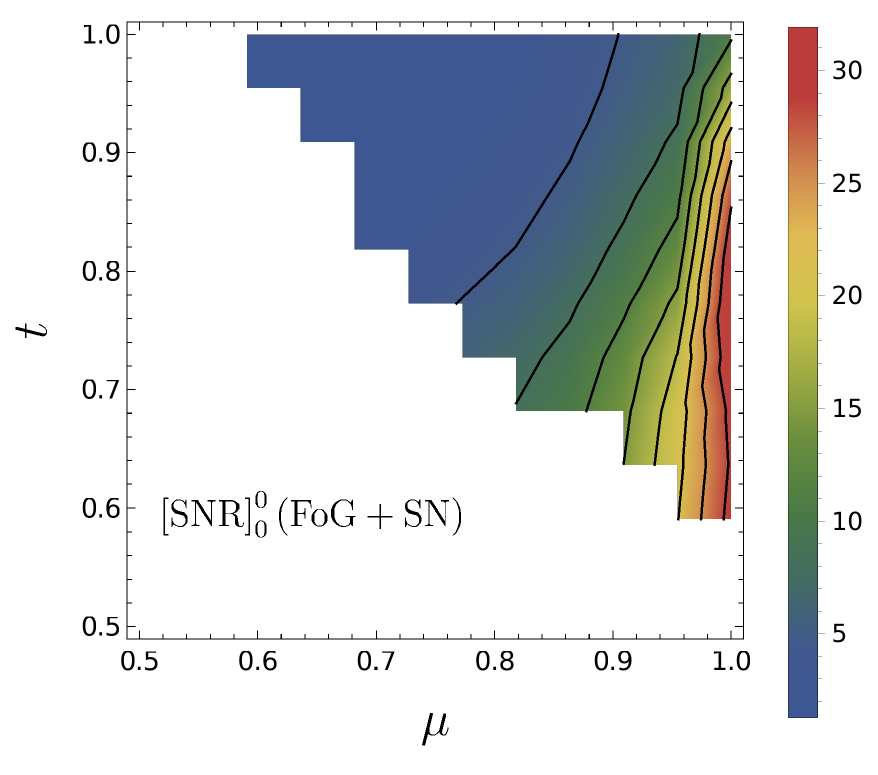}}
    \subfloat{\includegraphics[width=0.30\columnwidth]{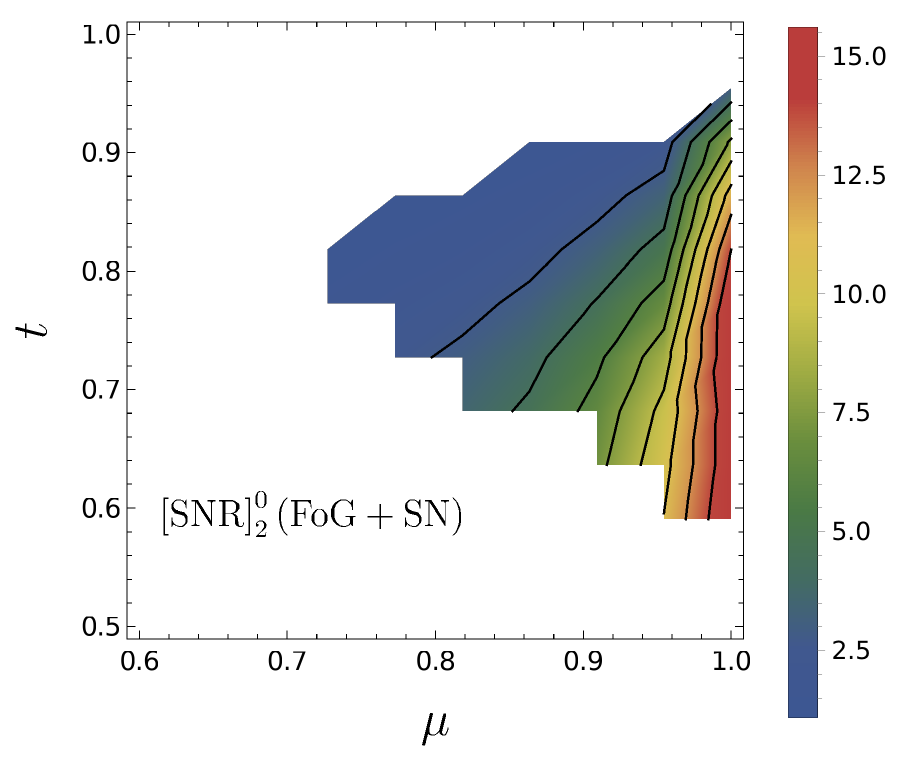}}
    \subfloat{\includegraphics[width=0.30\columnwidth]{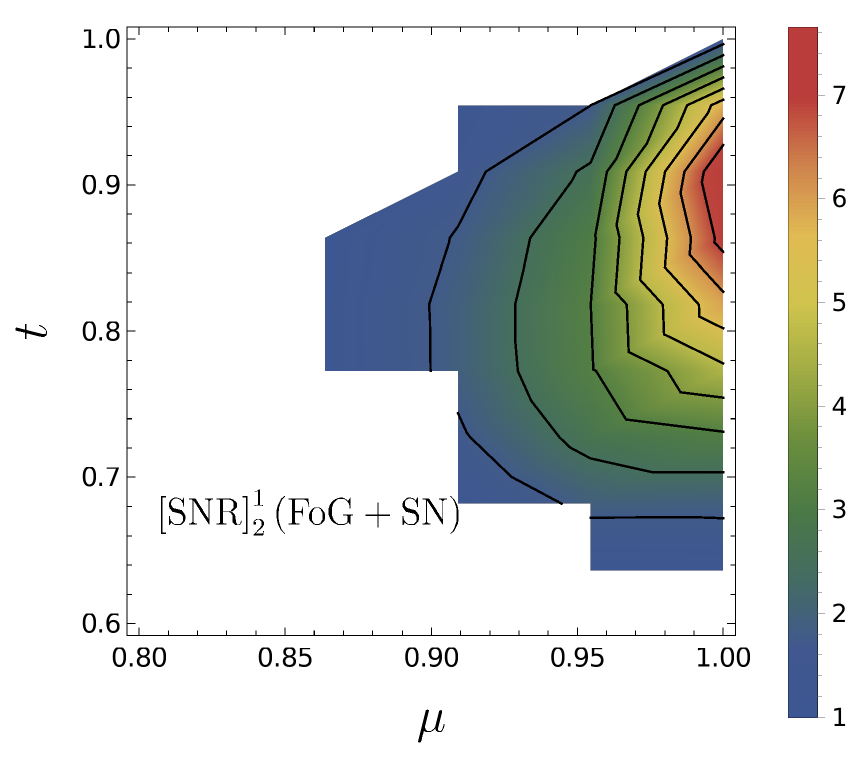}}
    \quad
    \subfloat{\includegraphics[width=0.30\columnwidth]{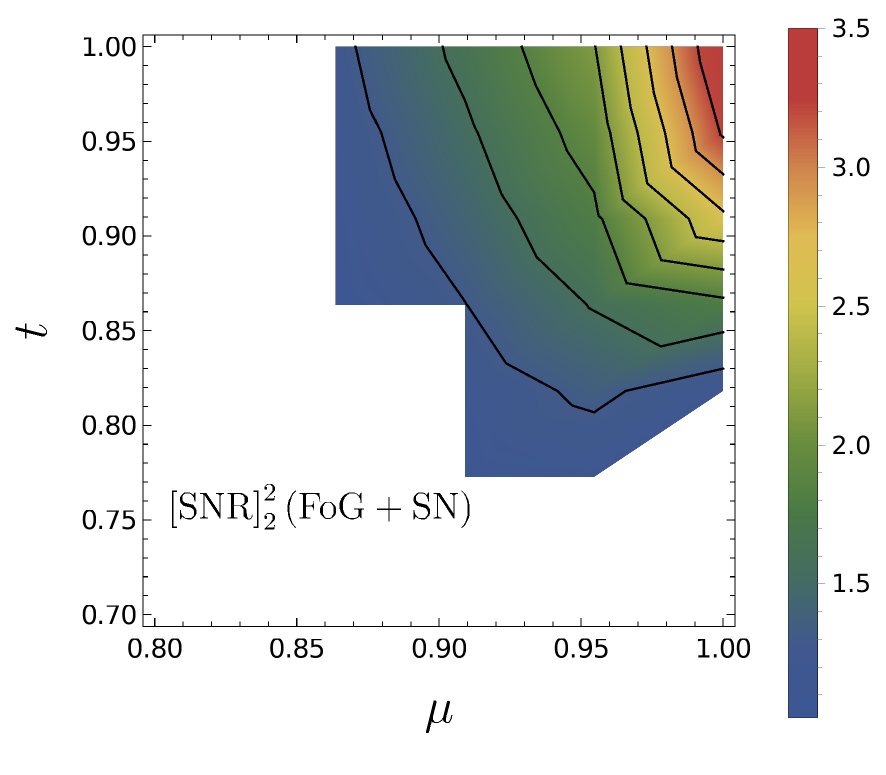}}
    \subfloat{\includegraphics[width=0.30\columnwidth]{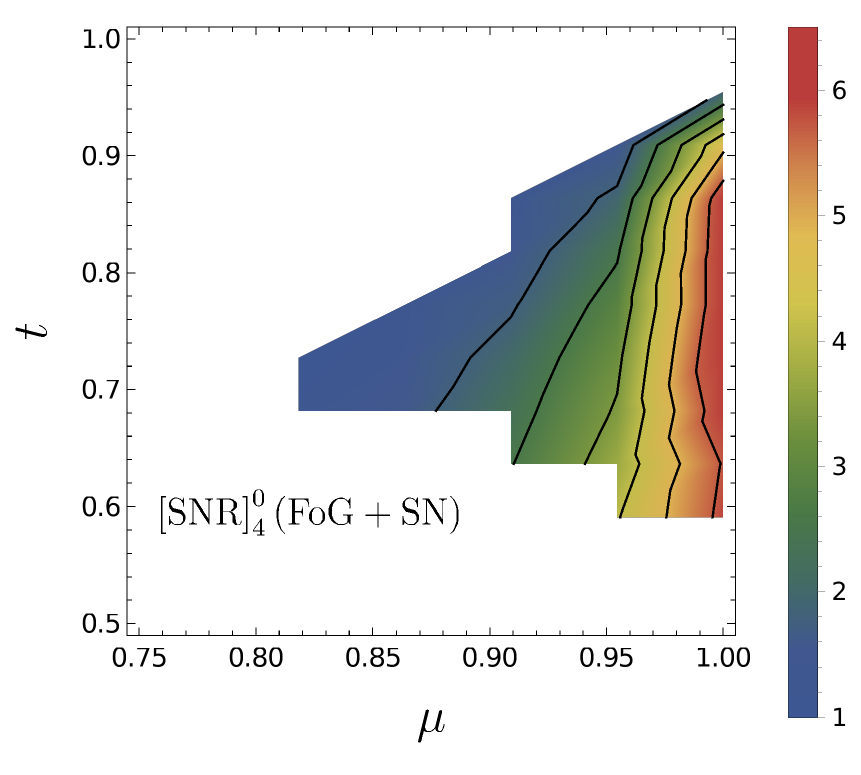}}
    \subfloat{\includegraphics[width=0.30\columnwidth]{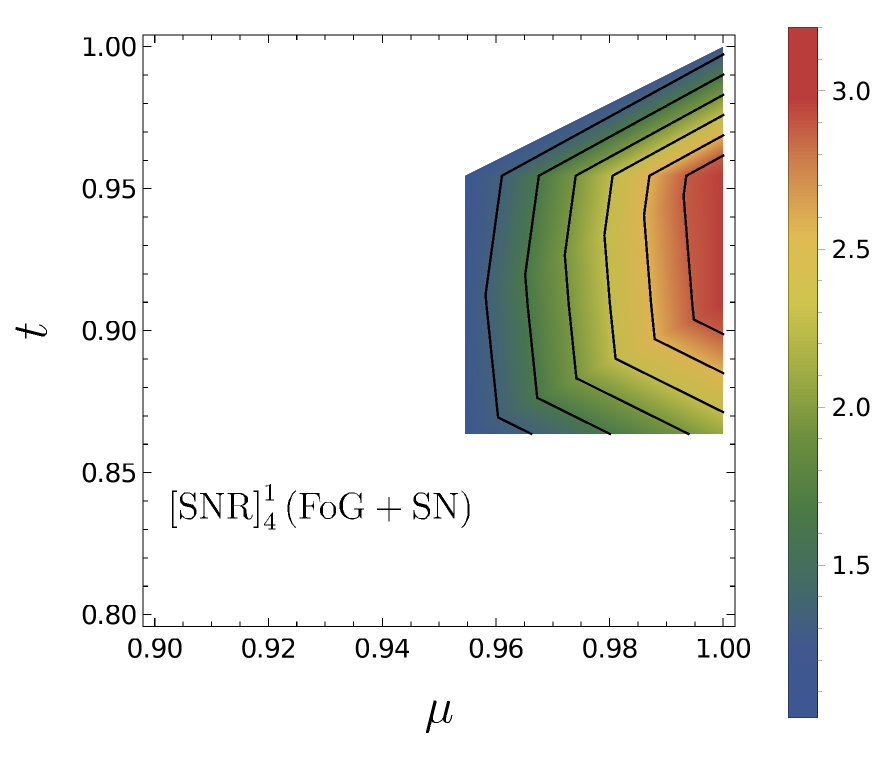}}
    \caption[Signal-to-noise ratio maps for the bispectrum multipoles with $(L,m)=(0,0)$ through $(4,1)$ in the HS $f(R)$ model, for $f_{R0}=10^{-5}$]{\it Signal-to-noise ratio maps for the bispectrum multipoles with $(L,m)=(0,0)$ through $(4,1)$ in the HS $f(R)$ model, for $f_{R0}=10^{-5}$. The SNR is shown in the $\mu$--$t$ plane at redshift $z=0.7$, including the effects of both FoG damping and shot noise (SN). For $L\leq2$, we consider $k_1=0.3\,h\,{\rm Mpc}^{-1}$, while for the hexadecapole multipoles $(4,0)$ and $(4,1)$ we use $k_1=0.4\,h\,{\rm Mpc}^{-1}$ due to their weaker overall signal. Only regions with ${\rm SNR}\gtrsim1$ are displayed. The figure highlights which multipoles and triangle configurations provide the strongest detectability of modified gravity signatures in a {Euclid}-like survey. In particular, the monopole $(0,0)$ and quadrupole $(2,0)$ yield the largest SNR values, while higher multipoles are suppressed but still contribute complementary, configuration-dependent information.}
    \label{fig:fR_snr_1}
\end{figure*}

Figure~\ref{fig:fR_snr_1} shows the $f(R)$ SNR as a function of triangle shape in the $\mu$–$t$ plane for each multipole, including the effects of FoG damping and shot noise, under the fiducial HS model with $f_{R0}=10^{-5}$. For multipoles with $L \leq 2$, we fix $k_1=0.3\,h\,{\rm Mpc}^{-1}$ at redshift $z=0.7$, while for the hexadecapole modes $(L,m)=(4,0)$ and $(4,1)$ we adopt $k_1=0.4\,h\,{\rm Mpc}^{-1}$ due to their lower signal strength. The galaxy bias parameters $b_1$ and $b_2$, as well as the velocity dispersion $\sigma_p$ governing FoG suppression, are taken from Ref.~\cite{Yankelevich:2018uaz} at the corresponding redshift. This figure highlights which multipoles and triangle orientations provide the largest SNR, and are therefore most sensitive to modified gravity effects.

The monopole $B_0^0$ has the highest overall signal-to-noise. The maximum SNR is found along the linear triangles ($\mu\sim1$), where the peak value is $\approx30$ for configurations with $\mu \gtrsim 0.95$ and $0.6 \lesssim t \lesssim 0.9$. We find that without FoG and shot noise, this peak SNR exceeds $\sim100$. The small-scale velocity dispersion suppresses the signal most in the linear ($\mu\sim1$) configuration, whereas in the equilateral configuration, this effect is less pronounced. The MG effect is also maximum for the linear triangles. Therefore, a good estimate of the FoG is required in order to maximize the utility of the linear triangles.

The quadrupoles, $B_2^0$, $B_2^1$, and $B_2^2$, exhibit progressively lower peak SNR values. Not only that, the number of triangles (area in the $\mu-t$ plane) for which ${\rm SNR}>1$ also decreases progressively with increasing $m$. Considering $B_2^0$, the peak SNR is $\sim 15$, which increases to $\sim57$ in the absence of FoG and SN. The highest values lie at $\mu\approx1$ and within $0.6\lesssim t \lesssim 0.85$. For $B_2^1$, the maximum values occur for $\mu>0.95$, and between $0.8\lesssim t \lesssim0.9$. The peak value is $\sim8$, which becomes $\sim15$ without FoG and SN. For $B_2^2$, the SNR peaks around the squeezed limit, with the peak value $\sim3.5$. These $L=2$ multipoles are sensitive to redshift-space anisotropies and scale-dependent growth, and provide complementary information for constraining modified gravity when combined with the monopole. 

Considering hexadecapole, $B_4^0$ retains modest significance, where peak SNR $\sim 6$ with FoG and SN (down from $\sim 10$ without). $B_4^1$ is similar to $B_2^1$ reaching maximum of about $\sim5$ SNR with no FoG and SN, dropping to $\sim3$ with those. Note that the number of triangles where ${\rm SNR}>1$ is even limited for the hexadecapole. We did not plot hexadecapole with $m>2$ as they do not exhibit ${\rm SNR}>1$ for any triangles.

From these results, it is clear that $B_0^0$ is by far the strongest contributor to SNR, followed by $B_2^0$. Including $B_2^1$, $B_2^2$, $B_4^0$, $B_4^1$ adds some complementarity, but each is at most a $\sim$few sigma effect. When combined, however, they can boost total SNR. Across all multipoles ranges, we observe a consistent pattern. The signal-to-noise is high for the linear triangles ($\mu\approx1$), for some multipoles it peaks in the squeezed limit ($\mu\approx1$, $t \approx1$). These configurations are most sensitive to scale-dependent modifications in gravity, especially in models like HS-$f(R)$, where the fifth force is enhanced on quasi-linear scales. Hence, these are most suitable for detecting the signature of MG. These triangles, however, are mostly affected by FoG and shot noise, which reduces the detectability.

\begin{figure*}
    \centering   
    \subfloat{\includegraphics[width=0.30\columnwidth]{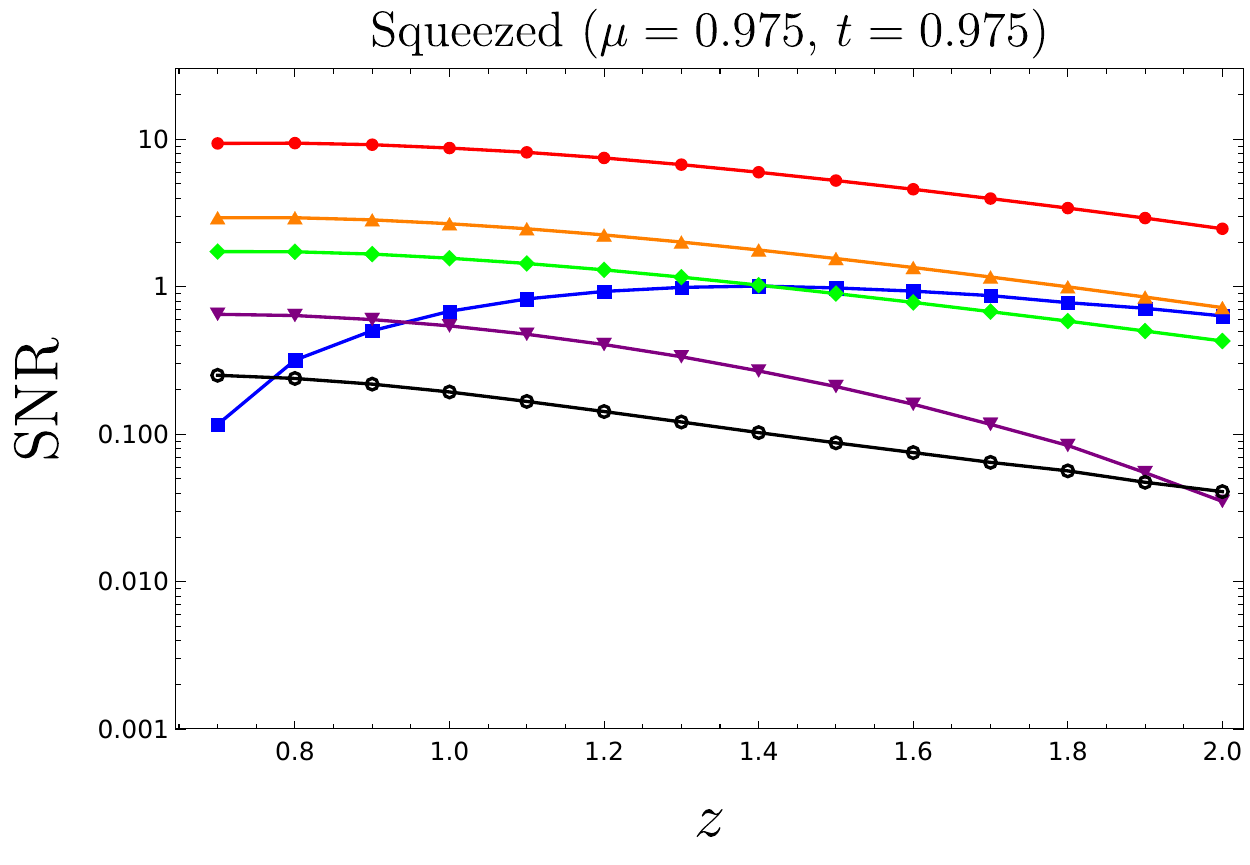}}
    \subfloat{\includegraphics[width=0.30\columnwidth]{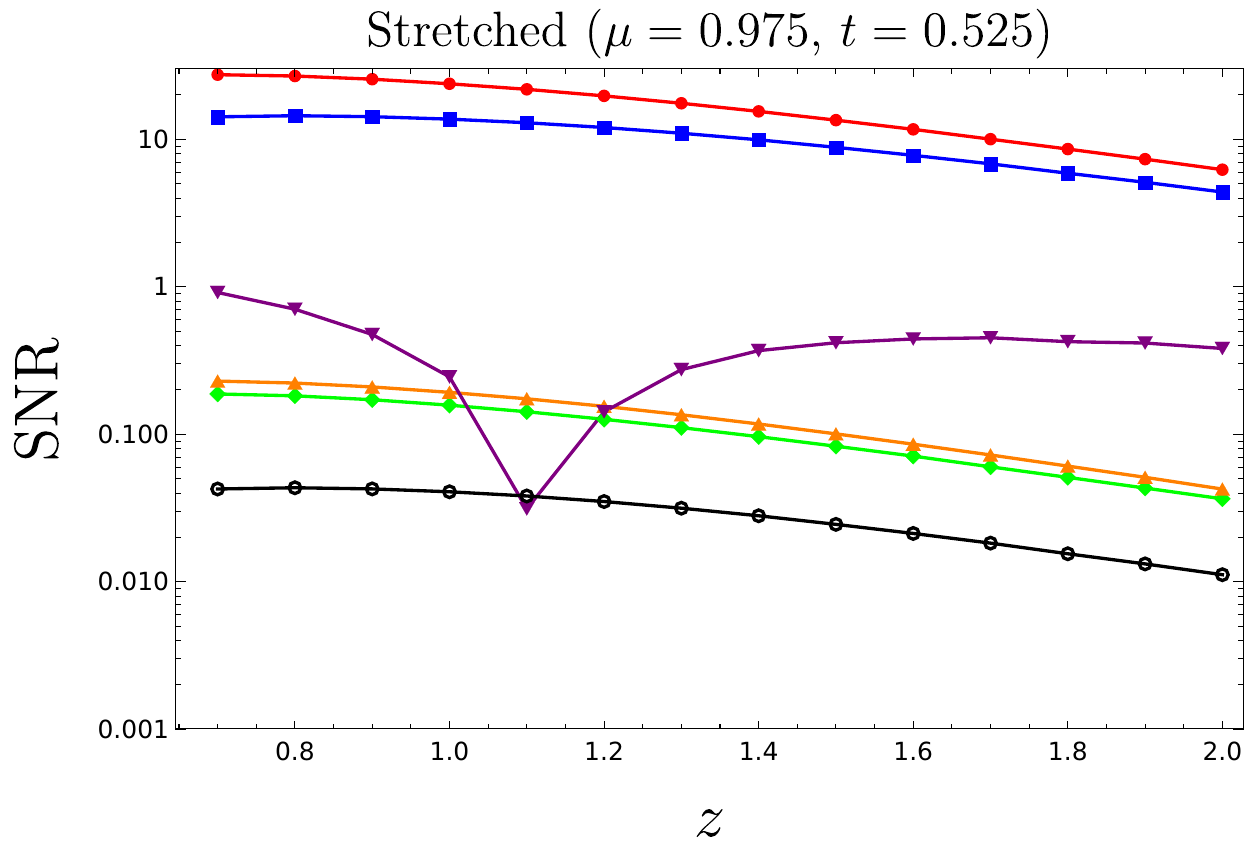}}
    \subfloat{\includegraphics[width=0.33\columnwidth]{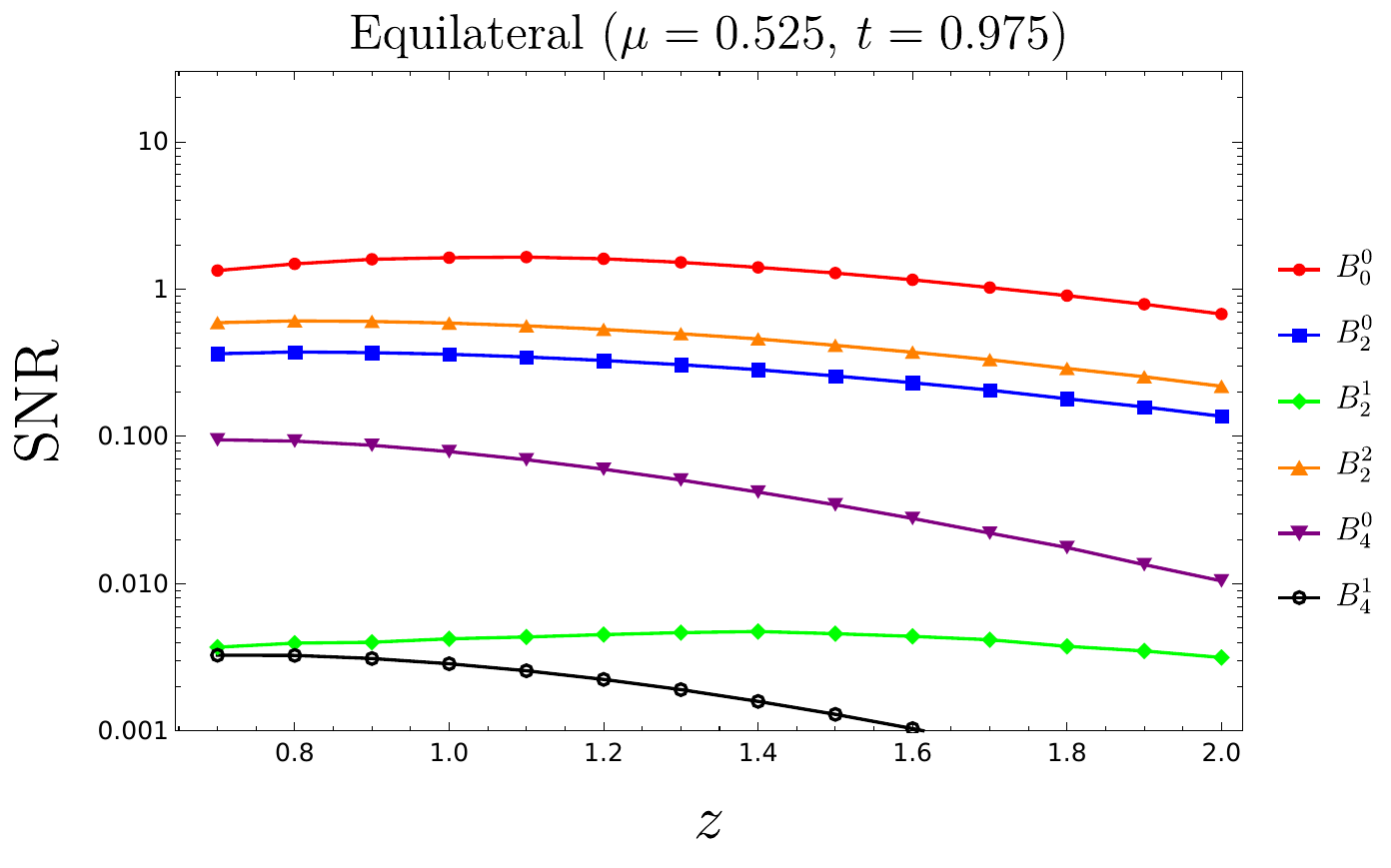}}
    \quad
    \subfloat{\includegraphics[width=0.30\columnwidth]{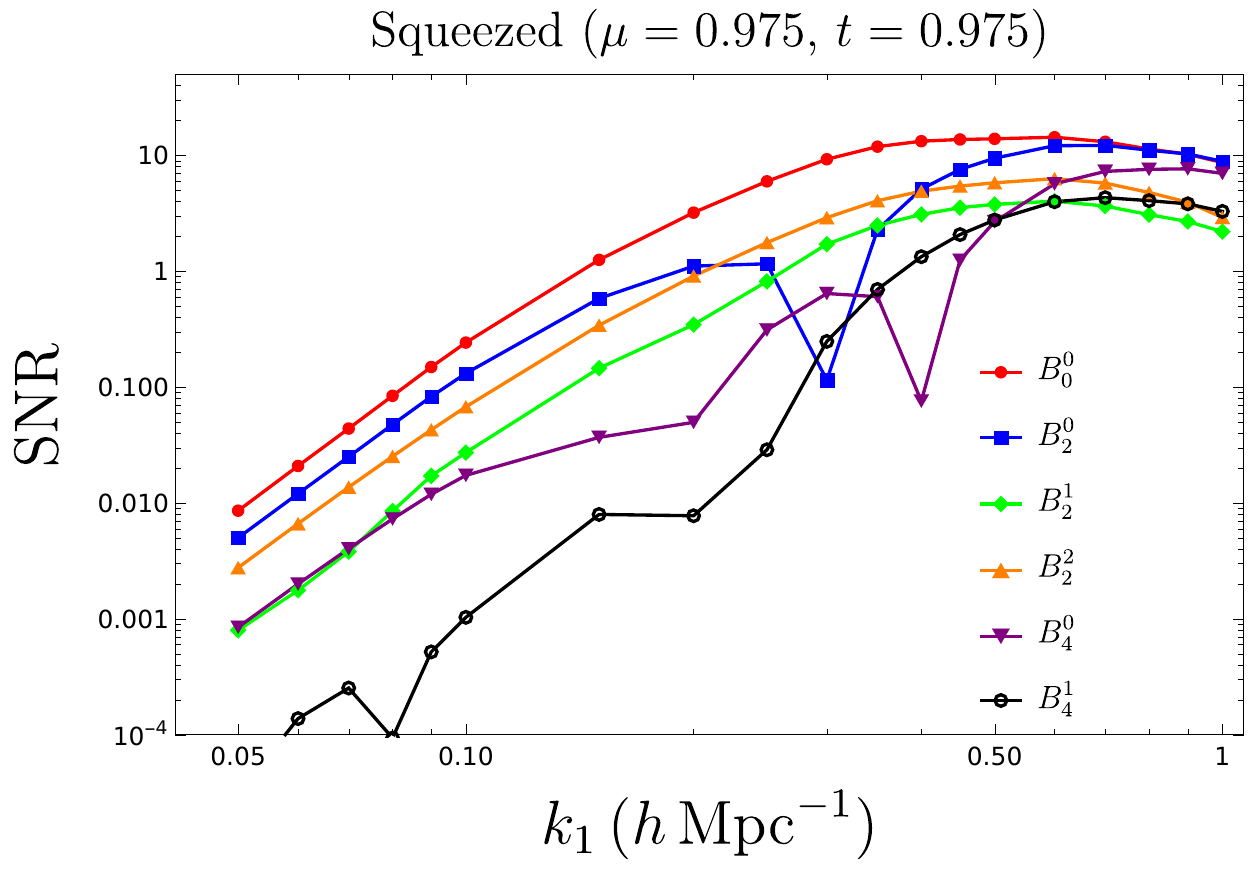}}
    \subfloat{\includegraphics[width=0.30\columnwidth]{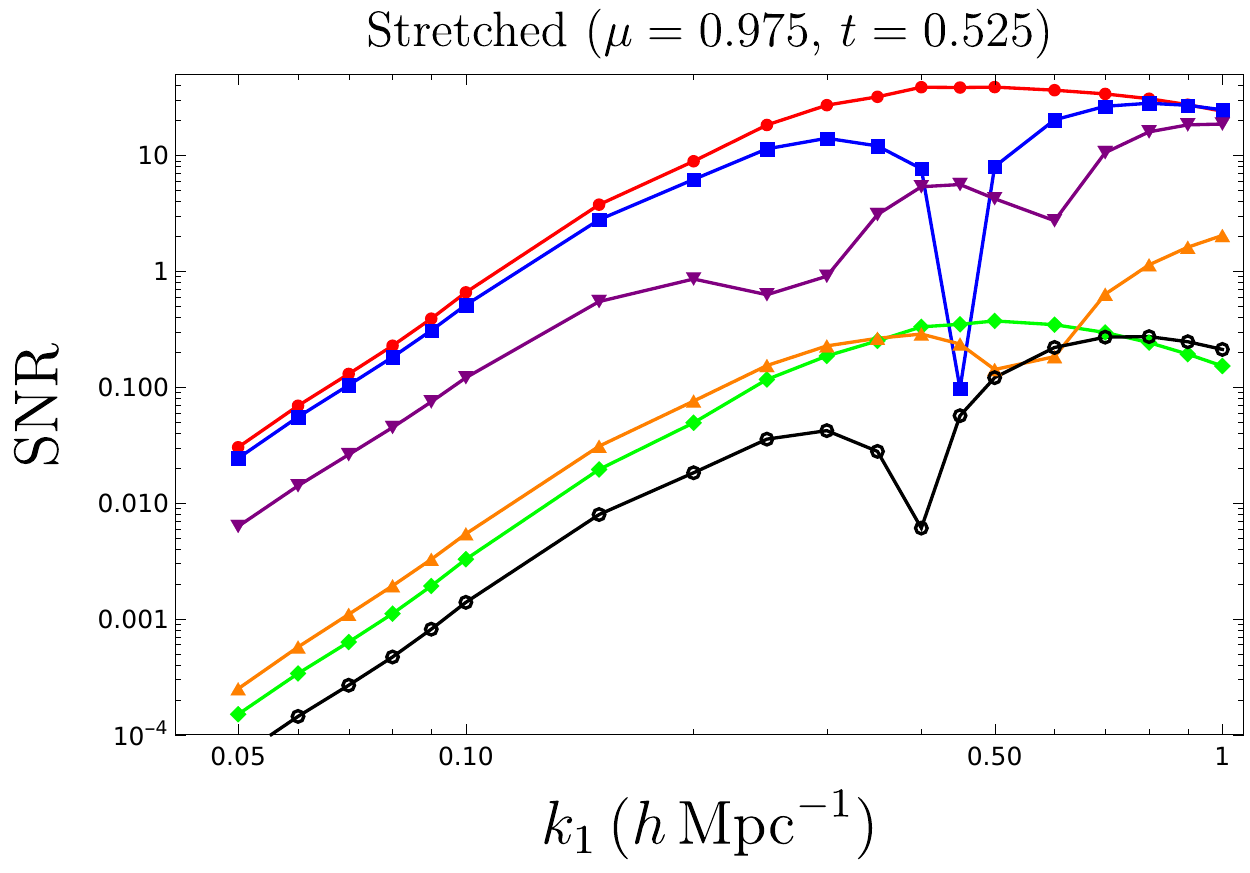}}
    \subfloat{\includegraphics[width=0.30\columnwidth]{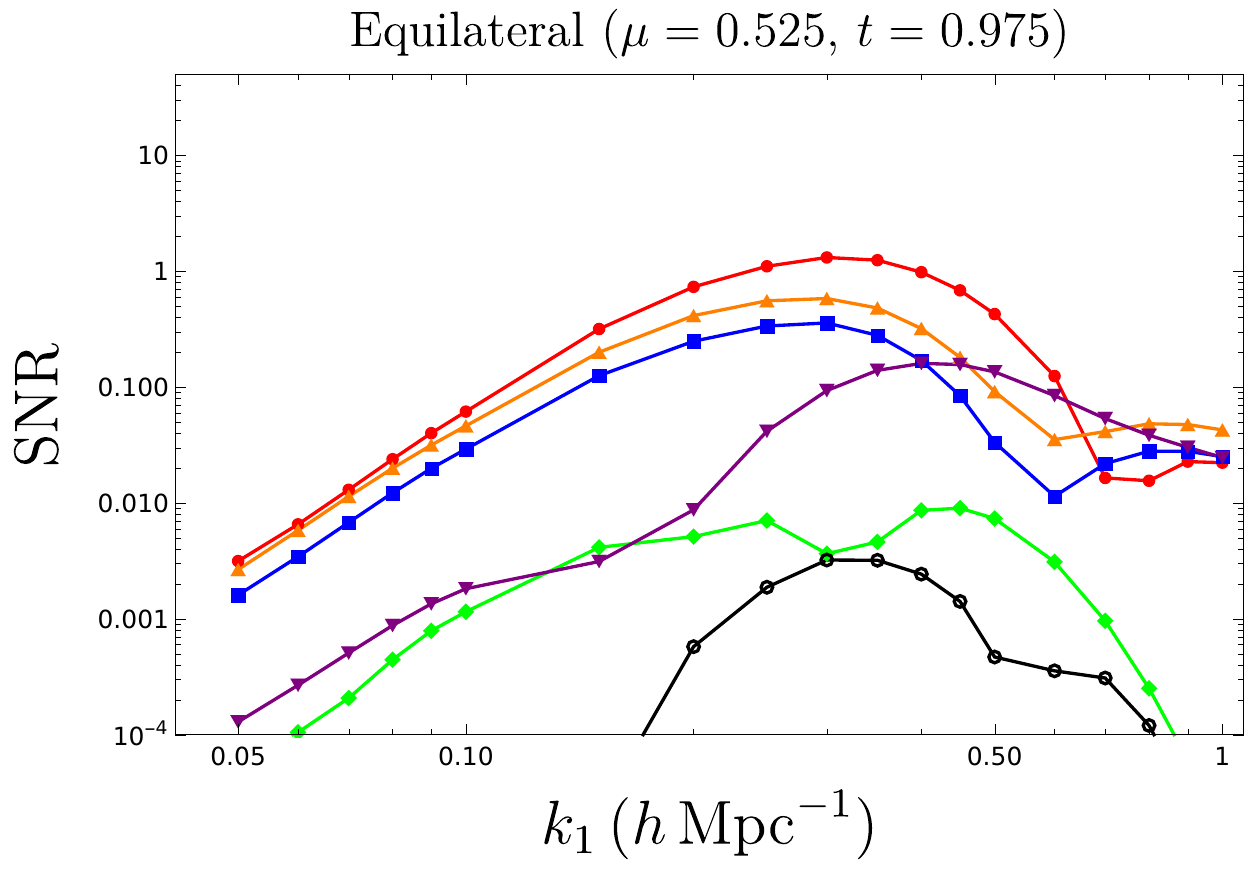}}
    \caption[SNR of bispectrum multipoles up to $(L,m)=(4,1)$ as a function of redshift $z$ and $k_1$]{\it SNR of bispectrum multipoles up to $(L,m)=(4,1)$ as a function of redshift $z$ (\textbf{upper panels}) and largest triangle side $k_1$ (\textbf{lower panels}), for three representative configurations: squeezed (left, $\mu=0.975, t=0.975$), stretched (middle, $\mu=0.975, t=0.525$), and equilateral (right, $\mu=0.525, t=0.975$). The SNR is computed for a {Euclid}-like survey including FoG damping and shot noise, with redshift-dependent bias parameters taken from \cite{Yankelevich:2018uaz}. For fixed $k_1=0.3\,h\,{\rm Mpc}^{-1}$ (upper row), the SNR of most multipoles increases toward lower redshift, reflecting accumulated nonlinear growth and fifth-force effects, with $B_0^0$ and $B_2^0$ dominating. In contrast, the equilateral configuration shows very low SNR, rarely exceeding unity. For fixed $z=0.7$ (lower row), the SNR generally increases with $k_1$ up to $k_1\simeq0.5\,h\,{\rm Mpc}^{-1}$ before saturating, though some multipoles show non-monotonic dips where FoG damping suppresses the MG signal, making it indistinguishable from GR. These results confirm that squeezed and stretched triangles provide the highest SNR, while equilateral triangles are suboptimal for detecting $f(R)$ signatures.}
    \label{fig:fR_snr_z}
\end{figure*}

In the top row of Fig.~\ref{fig:fR_snr_z}, we show how the $f(R)$ SNR for different multipoles varies with redshift. The three panels display SNR for the various multipoles for three triangle configurations: squeezed ($\mu=0.975, t=0.975$), stretched ($\mu=0.975, t=0.525$) and equilateral ($\mu=0.525, t=0.975$). Note that the biases, $b_1$ and $b_2$, are in general redshift dependent and the values of these at respective redshifts are taken from~\cite{Yankelevich:2018uaz}. We consider fixed $k_1=0.3\, h\,{\rm Mpc}^{-1}$ to demonstrate the results. The effects of FoG and SN are included. For the squeezed configuration, all multipoles show a monotonically increasing trend in SNR toward lower redshift, barring $B_2^0$, which decreases with decreasing $z$ below $z\sim1.5$. The results overall reflect the accumulation of nonlinear growth and fifth-force effects in the late Universe. The monopole $B_0^0$ dominates over all redshifts, followed by the quadrupole $B_2^0$, with higher multipoles suppressed by almost an order of magnitude. For the stretched triangles, $B_0^0$ and $B_2^0$ show the highest SNR across redshifts. All other multipoles have almost an order of magnitude or more lower SNR, which mostly increases as $z$ decreases. $B_4^0$ shows a distinct dip near $z\sim1.1$.  
For the equilateral triangles, $B_0^0$ and $B_2^2$ shows SNR close to or slightly above $\sim 1$ across redshifts. For $B_2^0$, SNR stays close to $\sim0.5$, whereas for other multipoles the SNR is extremely small. This overall underscores the limited utility of equilateral configuration for detecting signatures of MG.

The bottom row of Fig.~\ref{fig:fR_snr_z} shows how the SNR for different multipoles varies with the largest wave vector $k_1$, or in other words, varies with the size of the triangles. We keep the redshift fixed at $z=0.7$. The three panels show results for the same three triangle configurations as in the top row. Considering squeezed and stretched triangles, we overall see that the SNR for multipoles, from the smallest $k_1$, first grows with $k_1$ and beyond $k_1\sim0.5 \, h \, {\rm Mpc}^{-1}$ SNR almost saturates. SNR is maximum for $B_0^0$ and $B_2^0$ throughout $k_1$. Some multipoles, like $B_2^0$ and $B_4^0$ for squeezed, and $B_2^0$, $B_2^2$ and $B_4^1$ for stretched triangles, show a non-monotonic behavior, where the SNR values show a sudden dip at particular $k_1$ values. These dips correspond to transitions through zero. The FoG damping suppresses the effect of MG, and around these dips, the multipoles in the MG model match those predicted by GR. Considering the equilateral triangles, we see that the SNR for most of the multipoles is well below $1$ through the entire $k_1$ range, barring $B_0^0$ which exhibits SNR$\gtrsim 1$ around $k_1\sim0.4 \, h \, {\rm Mpc}^{-1}$. The SNR for all the multipoles shows a non-monotonic behavior, where it increases with $k_1$, attains a plateau, and finally dips sharply with $k_1$. These results also confirm that equilateral configurations are suboptimal for probing modified gravity signals in the bispectrum.

\begin{figure*}
    \centering   
    \subfloat{\includegraphics[width=0.30\columnwidth]{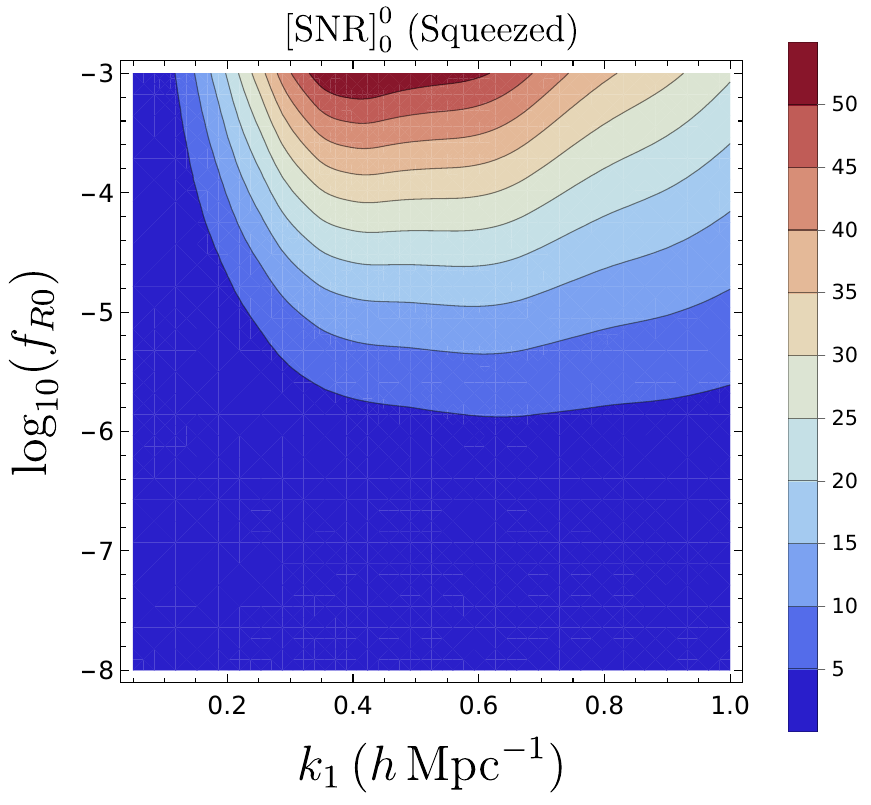}}
    \subfloat{\includegraphics[width=0.30\columnwidth]{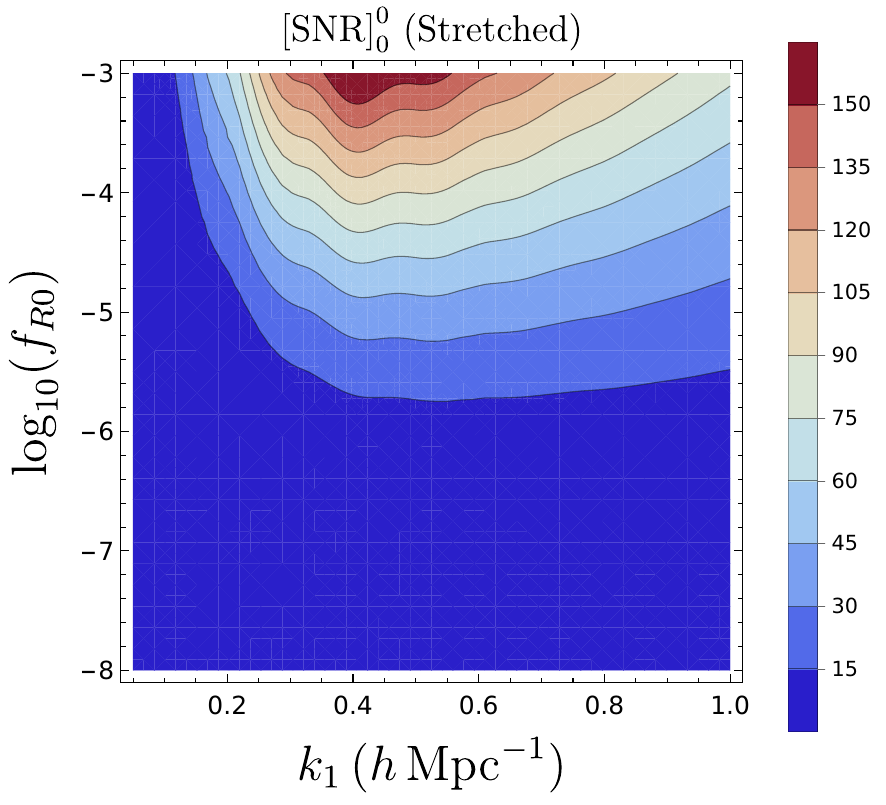}}
    \subfloat{\includegraphics[width=0.30\columnwidth]{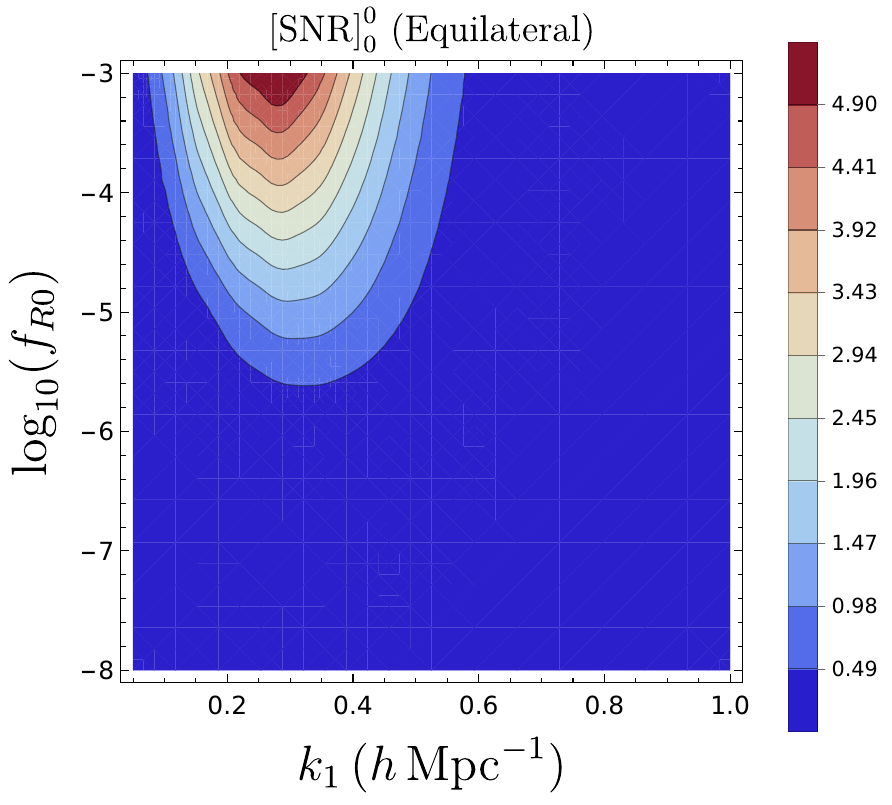}}
    \caption[SNR of the monopole $B_0^0$ in the $(\log_{10}f_{R0}$--$k_1)$ plane at redshift $z=0.7$]{ \it The SNR of the monopole $B_0^0$ in the $(\log_{10}f_{R0}$--$k_1)$ plane at redshift $z=0.7$. Results are presented for squeezed (left), stretched (middle), and equilateral (right) triangle configurations, with all other parameters fixed. The SNR increases with $f_{R0}$, remaining $\lesssim5$ for $f_{R0}<10^{-7}$ where HS-$f(R)$ predictions approach GR. The maximum SNR occurs around $k_1\simeq0.3$--$0.6\,h\,{\rm Mpc}^{-1}$ for squeezed and stretched triangles, and $k_1\simeq0.2$--$0.4\,h\,{\rm Mpc}^{-1}$ for equilateral triangles. Beyond these scales, the SNR decreases as $k_1$ grows or shrinks away from the peak range. Among the three shapes, stretched triangles yield the largest and broadest SNR contours, followed by squeezed, while equilateral configurations remain subdominant. These trends underscore that stretched and squeezed configurations provide the most favorable windows for detecting $f(R)$ signatures in bispectrum monopoles.}
    \label{fig:fR_snr_k1}
\end{figure*}

Finally, Fig.~\ref{fig:fR_snr_k1} shows the SNR maps of the monopole $B_0^0$ in $(\log_{10}|\!f_{R0}|,\,k_1)$ plane for the same three three triangle types as in Fig.~\ref{fig:fR_snr_z}. The parameter values used in this plot are also the same as in Fig.~\ref{fig:fR_snr_z}. We overall see that the SNR increases with increasing $f_{R0}$, which is expected. SNR is $\lesssim 5$ for $f_{R0}<10^{-7}$, when the MG predictions are close to the GR. 
The SNR is maximum around $k_1\sim0.3-0.6 \, h \, {\rm Mpc}^{-1}$ for squeezed and stretched triangles, and $k_1\sim0.2-0.4{\rm Mpc}^{-1}$ for equilateral triangles. The SNR decreases as we move on either side of this $k_1$ range. The stretched triangles show maximum SNR, followed by squeezed and equilateral. The equal SNR contours are broader for stretched and squeezed triangles in comparison to the equilateral triangles. 

% ------------------------------------------------------------------
%%%%%%%%%%%%%%%%%%%%%%%%%%%%%%%%%%%%%%%%%%%%%%%%%%%%%%%%%%%%%%%%%%%%%%%%%%%%%
\section{Chapter Summary and Outlook}
\label{sec:ch5_discussions}

In this chapter, we have developed a detailed theoretical framework to model the impact of massive neutrinos and Hu--Sawicki $f(R)$ modified gravity on the redshift-space galaxy bispectrum, utilizing a spherical-harmonic multipole expansion. Unlike real-space analyses, where these effects remain at the sub-percent level, we find that redshift-space distortions substantially amplify the signatures, making them potentially detectable with large-volume galaxy surveys such as {Euclid}.

Our results indicate that different multipoles are affected to varying degrees. For massive neutrinos, the multipoles $Q_0^0$, $Q_2^0$, and $Q_4^0$ exhibit the strongest sensitivity, particularly in linear triangle configurations near the squeezed limit. The maximum effect reaches up to $\sim 1.4\%$ for lower multipoles and exceeds $2\%$ in higher multipoles for a total neutrino mass of $\sum m_\nu = 0.12 \, {\rm eV}$. Similarly, for $f(R)$ gravity, the monopole ($B_0^0$) and quadrupole ($B_2^0$) carry the clearest signatures of the fifth force, with deviations reaching $\sim 2\%$ and $\sim 8\%$ respectively at $z=0.7$ for $|f_{R0}|=10^{-5}$. These estimates account for changes in anisotropy due to neutrino- and MG-induced modifications of the growth rate and perturbation theory kernels under EdS approximation. Furthermore, we demonstrated that these effects are highly sensitive to the non-linear bias parameter $\gamma_2$ and the Fingers-of-God effect where, the latter suppresses clustering across all multipoles.

To quantify the detectability of these signatures, we evaluated the signal-to-noise ratio. The monopole ($B_0^0$) yields the highest SNR, followed closely by the quadrupole ($B_2^0$). 
% \sout{For massive neutrinos, these multipoles can achieve a $>5\sigma$ detection significance.}
\sou{For massive neutrinos with $\sum m_\nu = 0.12$~eV, these multipoles can achieve a $>5\sigma$ detection significance of the neutrino-induced signal.}
For $f(R)$ gravity, the monopole achieves an SNR of approximately 30, and the quadrupole around 15. Higher-order multipoles, while possessing lower intrinsic SNRs, are still predicted to be detectable at a few-$\sigma$ level. Crucially, they provide complementary signatures that enrich the parameter space coverage and help break degeneracies with galaxy bias and FoG velocity dispersion.

Exploring the scale and redshift dependence, we found that the SNR grows systematically with increasing wavenumber $k_1$, reflecting the larger number of available modes. For squeezed triangle configurations, the $B_4^0$ and $B_4^1$ multipoles, despite being suppressed on large scales, achieve remarkably high SNRs on highly non-linear scales. In terms of redshift evolution, $f(R)$ detectability increases toward lower redshifts as screening becomes less efficient, whereas neutrino-induced suppression accumulates differently across the various multipoles.

The primary significance of this work lies in demonstrating that the full multipole structure of the redshift-space bispectrum provides a powerful, complementary avenue for probing fundamental physics. Our analysis is grounded in a tree-level model, which represents a conservative lower bound on the actual signal; the tree-level contribution remains robust even at scales where loop corrections become significant ($k \gtrsim 0.1\,h\,\mathrm{Mpc}^{-1}$ at $z=0.7$). While strictly valid in the linear and mildly non-linear regimes, we extended our SNR forecasts to $k_1 = 0.3\,h\,\mathrm{Mpc}^{-1}$ (and $0.4\,h\,\mathrm{Mpc}^{-1}$ for the hexadecapole) to establish a theoretical benchmark for the discriminatory power of the $m$-modes where the MG signal is most prominent. Future inclusions of one-loop corrections or Effective Field Theory treatments will be essential for rigorous parameter constraints from real survey data, representing a natural extension of this framework.

Ultimately, our findings confirm that upcoming optical galaxy surveys like {Euclid} are exceptionally well-equipped to detect these higher-order signatures in the late Universe. However, the reach of traditional discrete galaxy surveys is fundamentally limited at higher redshifts by shot noise and declining target number densities. To capture the full evolutionary history of these modified gravity signatures across much larger, higher-redshift cosmic volumes, we must look beyond discrete optical tracers. This requirement naturally motivates the exploration of 21-cm intensity mapping in the post-reionization epoch, which serves as the primary focus of the following chapter.

\begin{savequote}[8cm]
  The history of astronomy is a history of receding horizons.
  \qauthor{--- Edwin Hubble}
\end{savequote}

% ------------------------------------------------------------------------------------
% ------------------------------------------------------------------------------------
%%%%%%%%%%%%%%%%%%%%%%%%%%%%%%%%%%%%%%%%%%%%%%%%%%%%%%%%%%%%%%%%%%%%%%%
\chapter{Bispectrum Multipoles in the Post-reionization Epoch}
\label{chap:21cm_bispectrum_gravity}
\minitoc
%%%%%%%%%%%%%%%%%%%%%%%%%%%%%%%%%%%%%%%%%%%%%%%%%%%%%%%%%%%%%%%%%%%%%%%
\section{Introduction}
\label{sec:ch6_introduction}
%%%%%%%%%%%%%%%%%%%%%%%%%%%%%%%%%%%%%%%%%%%%%%%%%%%%%%%%%%%%%%%%%%%%%%%
In the previous chapters, we established the utility of the redshift-space galaxy bispectrum as a powerful probe for disentangling the effects of massive neutrinos and modified gravity. We now extend this framework to another promising observational window namely the post-reionization Universe probed via 21-cm intensity mapping.

The redshifted 21-cm hyperfine transition of neutral hydrogen provides a three-dimensional map of large-scale structure over a wide span of cosmic time~\cite{Bharadwaj:2000av,Pritchard:2008da,pritchard201221,Furlanetto:2009qk,Liu:2012xy,Munoz:2020itp,Furlanetto:2006jb}. In the post-reionization era ($z \lesssim 6$), most of the intergalactic medium is ionized \cite{SDSS:2001tew,Fan:2006dp,Fan:2005es} and the remaining HI is hosted predominantly in dense, self-shielded systems (e.g. galaxies and damped Lyman-$\alpha$ absorbers)~\cite{ Storrie-Lombardi:2000uit, Santos:2007dn,Villaescusa-Navarro:2014cma,Nunhokee:2025jbn,CHIME:2025cee}. 21-cm intensity mapping (IM) targets the aggregate, unresolved HI emission, yielding a continuous brightness-temperature field that efficiently maps extremely large comoving volumes without resolving individual galaxies~\cite{battye2012bingo,Bull:2014rha,Camera:2015yqa,Liu:2019jiy}. This ``large-volume, low-resolution'' advantage is particularly compelling for precision cosmology: it enables higher order statistics measurements of clustering over wide redshift ranges that are difficult to access with traditional galaxy surveys~\cite{Bharadwaj:2000av, Wyithe:2008mv, Wyithe:2007rq}.

The IM programme has now entered a stage where end-to-end analyses on real data are becoming increasingly important. Recent constraints on the post-Epoch of Reionization (post-EoR) HI power spectrum~\cite{Paul:2023yrr,CHIME:2025cee} and its cross-correlations~\cite{Masui:2012zc, Anderson:2017ert, eBOSS:2021ebm, Cunnington:2022uzo, CHIME:2023til} establish the viability of IM pipelines. Furthermore, they emphasize the critical need for robust foreground mitigation, calibration, and systematics control~\cite{Liu:2019awk,CHIME:2022kvg,MeerKLASS:2024ypg}. Looking ahead, {SKA1-Mid} is poised to be a transformative facility for post-EoR 21-cm cosmology~\cite{CosmicVisions21cm:2018rfq,SKA:2018ckk,Weltman:2018zrl}. Its large collecting area, wide sky coverage, and sensitivity over the intermediate-redshift window ($z \sim 0.3$--$3.05$) make it uniquely suited to push beyond first detections toward precision measurements of linear and non-linear clustering statistics.

The cosmological information in 21-cm maps has so far been proposed to extract primarily through two-point statistics, or equivalently the power spectrum~\cite{Wyithe:2008mv,Sarkar:2016lvb,Padmanabhan:2016fgy,Obuljen:2017jiy,Sarkar:2018gcb,Sarkar:2019nak,Berti:2022ilk,Kamran:2024xob,Foreman:2024kzw}. Power-spectrum measurements enable baryon acoustic oscillation studies~\cite{Rhook:2008gh,Ostergaard:2024brd}, growth-rate constraints, and inference of key astrophysical parameters such as the HI\ bias~\cite{Padmanabhan:2014zma,Padmanabhan:2015wja,Sarkar:2018gcb,Sinigaglia:2020mut}. However, non-linear gravitational evolution and non-linear biasing generate phase correlations in the matter and HI density fields that are invisible to two-point statistics~\cite{Bernardeau:2001qr,Sefusatti:2006pa}. These higher-order correlations are strictly non-negligible: they encode both the non-linear mode coupling of gravity and the astrophysics of the HI distribution, becoming increasingly relevant on the quasi-linear scales that dominate the statistical power of next-generation surveys.

As established in Chapter~\ref{chap:bispectrum_multipoles}, the bispectrum---the Fourier transform of the three-point correlation function---is the lowest-order statistic sensitive to these non-Gaussian correlations~\cite{Scoccimarro:1997st,Matarrese:1997sk,Scoccimarro:2000sn,Scoccimarro:2004tg,Sefusatti:2006pa,Gil-Marin:2014pva,Shaw:2021pgy,Mazumdar:2022ynd,Nandi:2024cib}. Its dependence on triangle configurations directly probes distinct mode-coupling modes and bias contributions, providing shape information that can break degeneracies that persist in power-spectrum analyses~\cite{Sarkar:2019ojl,Karagiannis:2020dpq,Ivanov:2021kcd,Ivanov:2023qzb,Gualdi:2020ymf,Gualdi:2021yvq}. This makes the bispectrum a highly compelling observable for {SKA1-Mid}: the survey volume and sensitivity that enable high signal-to-noise power-spectrum measurements on quasi-linear scales, also permit statistically significant three-point measurements~\cite{Karagiannis:2020dpq,Sarkar:2019ojl,Raste:2023zra}.

In redshift space, the line-of-sight peculiar velocities of the dark matter halos hosting HI induce characteristic anisotropies in the observed density field, manifesting as large-scale Kaiser enhancements~\cite{Kaiser:1987qv,Hamilton:1997zq} and small-scale FOG damping~\cite{Jackson:1971sky,Scoccimarro:2004tg,Sarkar:2019nak}. To rigorously quantify these effects within the bispectrum, an optimal, information-preserving methodology is to decompose the signal into spherical harmonic multipoles defined relative to the line of sight~\cite{Scoccimarro:1999ed,Sugiyama:2018yzo,Durrer:2020orn}. The resulting redshift-space bispectrum multipoles, $B_L^m$, effectively isolate the isotropic monopole ($L=0$) from the anisotropic higher-order angular dependencies~\cite{Gualdi:2020ymf}. 
% As demonstrated in Chapter~\ref{chap:bispectrum_multipoles} for galaxy surveys. 
The dominant contribution of redshift-space information is concentrated in the lowest-order multipoles, whereas the higher-$L$ moments
% , which encode fine-grained angular correlations, 
become progressively signal-to-noise limited at a given instrumental sensitivity~\cite{Nan:2017oaq,Mazumdar:2022ynd}.

Beyond their role in HI astrophysics, higher-order statistics offer a powerful route to fundamental-physics tests, including constraints on the laws of gravity on cosmological scales~\cite{Koyama:2015vza,Alam:2020jdv}. The Hu--Sawicki $f(R)$ model~\cite{Hu:2007nk}, as discussed before, is a well-studied example in which the effective gravitational strength is enhanced below the Compton wavelength of the scalar degree of freedom~\cite{DeFelice:2010aj,Sotiriou:2008rp}, leading to scale-dependent linear growth and modified higher-order perturbation kernels~\cite{Koyama:2009me,Taruya:2014faa,Bose:2016qun,Aviles:2017aor,Aviles:2018saf,Rodriguez-Meza:2023rga}. These effects imprint distinctive, configuration-dependent signatures in the bispectrum multipoles~\cite{Yamauchi:2017ibz,Hirano:2018uar,Bose:2018zpk}.

In this chapter, we develop a tree-level perturbation-theory framework for the post-reionization 21-cm bispectrum in redshift space, incorporating local Eulerian bias up to second order, large-scale Kaiser distortions, and a phenomenological description of FoG suppression. We apply the same modeling pipeline to both a fiducial $\Lambda$CDM cosmology and the Hu--Sawicki $f(R)$ MG model, consistently utilizing the scale-dependent linear growth and modified second-order mode-coupling kernels established in Chapter~\ref{chap:bispectrum_multipoles}. We then assess the prospects for measuring bispectrum multipoles with an {SKA1-Mid}-like IM survey~\cite{schediwy2019mid,MeerKLASS:2017vgf}. By incorporating instrumental noise, survey volume, and mode counting into the full bispectrum covariance, we forecast the signal-to-noise of the anisotropic multipoles and of MG-induced deviations relative to General Relativity. Our analysis is designed to clarify (i) which multipoles dominate the observable information, (ii) which triangle configurations maximize sensitivity, and (iii) where, in scale and redshift, {SKA1-Mid} is most capable of exploiting non-linear information beyond the power spectrum.

The remainder of this chapter is organized as follows. In Sec.~\ref{sec:ch6_bispectrum_formalism}, we introduce the theoretical framework for the 21-cm bispectrum, combining the real-space HI\ bias model with redshift-space distortions to define the bispectrum multipoles. Sec.~\ref{sec:ch6_beyond_GR} extends this formalism to the Hu--Sawicki $f(R)$ modified gravity model, applying the appropriate scale-dependent kernels to the 21-cm field. In Sec.~\ref{sec:ch6_multipole_behaviors}, we analyze the configuration dependence of these multipoles, comparing the standard $\Lambda$CDM baseline directly against the $f(R)$ departures. Sec.~\ref{sec:ch6_snr} details our observational forecasting methodology for an {SKA1-Mid}-like survey, including thermal-noise modeling and the covariance matrix formulation. We present the resulting signal-to-noise ratio detectability forecasts in Sec.~\ref{sec:ch6_snr_results}. Finally, we summarize our findings and discuss their broader observational implications in Sec.~\ref{sec:ch6_conclusion}. 
% Additional details regarding the behavior of higher-order multipoles in $\Lambda$CDM are provided in Appendix~\ref{sec:ch6_app_higher_multipoles}.

% ------------------------------------------------------------------
%%%%%%%%%%%%%%%%%%%%%%%%%%%%%%%%%%%%%%%%%%%%%%%%%%%%%%%%%%%%%%%%%%%%%%%
\section{Modeling the 21-cm Bispectrum}
\label{sec:ch6_bispectrum_formalism}
%%%%%%%%%%%%%%%%%%%%%%%%%%%%%%%%%%%%%%%%%%%%%%%%%%%%%%%%%%%%%%%%%%%%%%%
\subsection{Real-Space 21-cm Field and Bias Model}
\label{subsec:ch6_real_space_formalism}
%%%%%%%%%%%%%%%%%%%%%%%%%%%%%%%%%%%%%%%%%%%%%%%%%%%%%%%%%%%%%%%%%%%%%%%
The 21-cm differential brightness temperature at redshift $z$ can be written as a sum of a mean component and fluctuations:
\begin{equation}
    T_b(\mathbf{x},z) = \overline{T}_b(z)\,\big[1 + \delta_{\text{H}\text{I}}(\mathbf{x},z)\big]~,
    \label{eq:ch6_Tb}
\end{equation}
where $\delta_{\text{H}\text{I}} = (\rho_{\text{H}\text{I}}-\overline{\rho}_{\text{H}\text{I}})/\overline{\rho}_{\text{H}\text{I}}$ is the HI\ density contrast. The mean brightness temperature $\overline{T}_b$ is given by~\cite{Camera:2015yqa,Padmanabhan:2023hfr,Padmanabhan:2014zma,Castorina:2016bfm,Berti:2022ilk}:
\begin{equation}
    \overline{T}_b(z) \approx 0.566\,h \frac{H_0}{H(z)} \left(\frac{\Omega_{\text{H}\text{I}}(z)}{0.003}\right) (1+z)^2~{\rm mK},
    \label{eq:ch6_Tb_mean}
\end{equation}
where $H_0$ is the Hubble constant, $H(z)$ is the Hubble parameter at redshift $z$, and $\Omega_{\text{H}\text{I}}(z)$ is the HI\ density fraction relative to the present critical density. Observations and simulations~\cite{Padmanabhan:2023hfr,Castorina:2016bfm,Villaescusa-Navarro:2014cma} indicate that $\Omega_{\text{H}\text{I}}(z)$ remains roughly constant for $0 \lesssim z \lesssim 6$ at a value $\Omega_{\text{H}\text{I}} \sim 4.7\times10^{-4}$.

On large scales in the post-reionization era, HI\ can be treated as a biased tracer of the underlying matter density field. We adopt a local Eulerian bias expansion up to second order~\cite{Desjacques:2016bnm}:
\begin{equation}
    \delta_{\text{H}\text{I}}(\mathbf{x},z) = b_1(z)\,\delta_m(\mathbf{x},z) + \frac{b_2(z)}{2}\,\delta_m^2(\mathbf{x},z) + \cdots~,
    \label{eq:ch6_bias}
\end{equation}
where $\delta_m$ is the matter overdensity, and $b_1$, $b_2$ are the linear and quadratic HI\ bias parameters, respectively. We use redshift-dependent bias values fitted from simulations of the real-space HI\ bispectrum~\cite{Sarkar:2019ojl}:
\begin{eqnarray}
    b_1(z) &=& 0.653 + 0.252\,z + 0.0196\,z^2~, \label{eq:ch6_b1z}\\
    b_2(z) &=& -0.365 + 0.0121\,z^2 + 0.00217\,z^4~. \label{eq:ch6_b2z}
\end{eqnarray}
At $z= 2$, for example, these give $b_1 \sim 1.23$ and $b_2 \sim -0.28$. The linear HI\ power spectrum is related to the matter power spectrum $P_m(k,z)$ by $P^r_{\text{H}\text{I}}(k,z) = b_1^2(z)\,P_m(k,z)$ (in units of $h^{-3}\,{\rm Mpc}^3$). Correspondingly, the 21-cm brightness-temperature power spectrum is $P_{21}(k,z) = \overline{T}_b^2(z)\,P^r_{\text{H}\text{I}}(k,z)$ (with units mK$^2\, h^{-3}\,{\rm Mpc}^3$). Here $k\equiv|\mathbf{k}|$ denotes the magnitude of the Fourier wavevector $\mathbf{k}$.

At tree level in perturbation theory, the real-space bispectrum of the HI\ density field (ignoring redshift-space effects) is given by the sum of contributions from non-linear mode coupling and non-linear bias~\cite{Sarkar:2019nak}:
\begin{align}\label{eq:ch6_B_real}
B_{\text{H}\text{I}}(\mathbf{k}_1,\mathbf{k}_2,\mathbf{k}_3,z) &= \frac{1}{b_1(z)} \Big[ 2F_2(\mathbf{k}_1,\mathbf{k}_2)P^r_{\text{H}\text{I}}(k_1,z)P^r_{\text{H}\text{I}}(k_2,z)  + \text{cyc...} \Big] \nonumber  \\& + \frac{b_2(z)}{{b_1}^2(z)} \Big[ P^r_{\text{H}\text{I}}(k_1,z)P^r_{\text{H}\text{I}}(k_2,z) + \text{cyc...} \Big],
\end{align}
where $(k_1,k_2,k_3)$ form a closed triangle ($\mathbf{k}_1+\mathbf{k}_2+\mathbf{k}_3=0$) and ``cyc...'' denotes cyclic permutations of $(k_1,k_2,k_3)$. The first term in Eq.~\ref{eq:ch6_B_real} arises from non-linear gravitational clustering, governed by the standard second-order density perturbation kernel $F_2(\mathbf{k}_1,\mathbf{k}_2)$. As detailed extensively in Chapter~\ref{chap:bispectrum_multipoles} (see Sec.~\ref{subsec:ch5_spt}), we adopt the EdS approximation for the standard perturbation theory kernels, which is accurate to within a few percent at $1\leq z \leq 6$. The distinct functional dependence of the two terms in Eq.~\ref{eq:ch6_B_real}---the $F_2$ term depends on triangle shape while the $b_2$ term depends only on magnitudes---allows in principle for simultaneous determination of $b_1$ and $b_2$ from bispectrum measurements, complementing the power spectrum.
%%%%%%%%%%%%%%%%%%%%%%%%%%%%%%%%%%%%%%%%%%%%%%%%%%%%%%%%%%%%%%%%%%%%%%%
\subsection{Redshift-Space Distortions and Bispectrum Multipoles}
\label{subsec:ch6_HI_bispectrum_rsd}
%%%%%%%%%%%%%%%%%%%%%%%%%%%%%%%%%%%%%%%%%%%%%%%%%%%%%%%%%%%%%%%%%%%%%%%
The observed 21-cm signal is affected by redshift-space distortions because peculiar velocities cause the apparent position (in redshift space) of each HI emitter to shift along the line of sight. In linear theory, this is encapsulated by the Kaiser formula~\cite{Kaiser:1984sw}: in Fourier space, the HI overdensity in redshift space is $\delta^s_{\text{H}\text{I}}(\mathbf{k}_i) = (b_1 + f\mu_i^2)\,\delta_m(\mathbf{k}_i)$, where $f(z) \equiv d\ln D/d\ln a$ is the linear growth rate and $\mu_i \equiv \cos\theta_i$ is the cosine of the angle between $\mathbf{k}_i$ and the line-of-sight direction. The factor $(b_1 + f\mu_i^2)$, often denoted $Z_1(\mathbf{k}_i)$, enhances clustering for modes with a line-of-sight component. 

On small scales, the random virial motions of HI\ inside halos lead to FoG damping of the power spectrum. We assume a Gaussian form for the FoG suppression~\cite{Peebles:1980yev,Hikage:2015wfa,BaleatoLizancos:2025wdg}: 
\begin{equation}
    \mathcal{D}^{P}_{\rm FoG}(k_i,\mu_i) = \exp\left[-\frac{1}{2}(k_i\,\mu_i\,\sigma_p)^2\right]~, \label{eq:ch6_FoG_power}
\end{equation}
where $\sigma_p$ is the one-dimensional velocity dispersion of HI\ (in $h^{-1}{\rm Mpc}$). Combining the Kaiser enhancement and FoG suppression, the redshift space HI\ power spectrum is given by:
\begin{equation}
P_{\text{H}\text{I}}^s(k, z) = \bar{T_b}^2(z) \, \mathcal{D}_{\rm FOG}^P(k, z) \, Z_1^2(k, z) \, P_{\text{H}\text{I}}^r(k, z),
\end{equation}

Including these RSD effects, the tree-level redshift-space HI\ bispectrum can be written in the plane-parallel approximation as:
\begin{align}\label{eq:ch6_B_rsd}
    B^{s}_{\text{H}\text{I}}(\mathbf{k_1},\mathbf{k_2},\mathbf{k_3}; z) &= \overline{T}_b^3(z)\,\mathcal{D}^{B}_{\rm FoG}(k_1,k_2,k_3,\{\mu_i\}) \Big[2\,Z_1(\mathbf{k}_1) \nonumber \\& \hspace{-3.0em} \times  Z_1(\mathbf{k}_2)Z_2(\mathbf{k}_1,\mathbf{k}_2)\,P^{r}_{\text{H}\text{I}}(k_1)P^{r}_{\text{H}\text{I}}(k_2) + \text{2 perm.}\Big]~, 
\end{align}
where $P^r_{\text{H}\text{I}}$ is the real-space HI\ power spectrum, and $Z_2(\mathbf{k}_i,\mathbf{k}_j)$ is the second-order redshift-space kernel:
\begin{align}
    Z_2(\mathbf{k}_i,\mathbf{k}_j) &= b_1\,F_2(\mathbf{k}_i,\mathbf{k}_j) + f\,\mu_{ij}^2\,G_2(\mathbf{k}_i,\mathbf{k}_j) + \frac{b_2}{2}  + \frac{f\,\mu_{ij}}{2}\Big[\mu_i \frac{k_i}{k_j} Z_1(\mathbf{k}_j) + \mu_j \frac{k_j}{k_i} Z_1(\mathbf{k}_i)\Big]. 
    \label{eq:ch6_Z2kernel}
\end{align}
Here $\mu_{ij}$ denotes the cosine of the angle between $\mathbf{k}_i + \mathbf{k}_j$ and the line of sight. The factor $\mathcal{D}^B_{\rm FoG}$ represents FoG damping of the bispectrum, which we take as the natural generalization of Eq.~\ref{eq:ch6_FoG_power} to three-wavevector configurations:
\begin{equation}
    \mathcal{D}^{B}_{\rm FoG}(k_1,k_2,k_3,\{\mu_i\}) = \exp\left[-\frac{1}{2}\sigma_p^2 (k_1^2\mu_1^2 + k_2^2\mu_2^2 + k_3^2\mu_3^2)\right].
    \label{eq:ch6_FoG_bispec}
\end{equation}
In this work, we adopt $\sigma_p(z)$ from Table~1 of~\cite{Sarkar:2018gcb}. We apply the same dispersion $\sigma_p$ in both the power spectrum and bispectrum FoG factors.

As established in Sec.~\ref{subsec:ch5_anisotropic_multipoles}, we parameterize the closed triangle using invariants $(k_1,\mu,t)$ and utilize Euler angles to orient the triangle in redshift space. The redshift-space HI bispectrum can be expanded in spherical harmonics with respect to $\hat{\mathbf{p}}$ (the directional vector characterizing the orientation) as:
\begin{equation}
B_{\text{H}\text{I}}^s(k_1, \mu, t, \hat{\mathbf{p}}) = \sum_{L=0}^{\infty} \sum_{m=-L}^{L} B_{L}^m(k_1, \mu,t ) \, Y_{L}^m(\hat{\mathbf{p}}),
\end{equation}
where $B_{L}^m(k_1, \mu,t)$ are the bispectrum multipoles, capturing the anisotropic structure induced by redshift-space distortions. The multipoles are obtained via the standard projection:
\begin{equation}\label{eq:ch6_blm}
B_{L}^m(k_1, \mu,t) = \int d\Omega_{\hat{\mathbf{p}}} \, B_{\text{H}\text{I}}^s(k_1, \mu,t,\hat{p}) \, {[Y_{L }^{m}(\hat{\mathbf{p}})]}^*.
\end{equation}

% ------------------------------------------------------------------
%%%%%%%%%%%%%%%%%%%%%%%%%%%%%%%%%%%%%%%%%%%%%%%%%%%%%%%%%%%%%%%%%%%%%%%
\section{Hu--Sawicki $f(R)$ Model in 21-cm Cosmology}
\label{sec:ch6_beyond_GR}
%%%%%%%%%%%%%%%%%%%%%%%%%%%%%%%%%%%%%%%%%%%%%%%%%%%%%%%%%%%%%%%%%%%%%%%
% \begin{figure*}
% \centering
% \subfloat[]{\includegraphics[width=0.45\textwidth]{Figures_chapter6/fk.pdf}}
% \subfloat[]{\includegraphics[width=0.45\textwidth]{Figures_chapter6/pk.pdf}}
% \caption[Scale dependence of linear growth in Hu--Sawicki $f(R)$ gravity]{\it Scale dependence of linear growth in Hu--Sawicki $f(R)$ gravity. {Left:} the logarithmic growth rate $f(k)$ normalized by its large-scale value $f_0\equiv f(k=10^{-4}\,h\,\mathrm{Mpc}^{-1})$, shown for several $|f_{R0}|$ values. \textit{Right:} the ratio of the linear matter power spectrum in $f(R)$ to that in $\Lambda$CDM for the same parameters. In both panels, solid and dotted curves correspond to $z=0$ and $z=2$, respectively. Deviations from $\Lambda$CDM increase toward smaller scales (larger $k$), while they are reduced at higher redshift. These trends reflect the Yukawa-like enhancement of gravity below the Compton wavelength in HS-$f(R)$ and motivate searching for modified-gravity signatures in quasi-linear and small-scale clustering statistics.}
% \label{fig:ch6_fk_pk}
% \end{figure*}
The results presented so far are true for GR. In order to investigate the beyond GR effects in the post-reionization 21-cm bispectrum, we consider the Hu-Sawicki $f(R)$ gravity model~\cite{Hu:2007nk,DeFelice:2010aj}. 

In Chapter~\ref{chap:bispectrum_multipoles}, we extensively detailed the scalar-tensor formulation of the HS $f(R)$ model, including the resulting non-linear self-interactions of the scalar field via the chameleon screening mechanism \cite{Khoury:2003aq,Li:2011qda}. At linear order, the modification corresponds to a Yukawa-like fifth force with range set by the Compton wavelength, $\lambda_C \sim m^{-1}(a) \propto |f_{R0}|^{1/2}$; smaller values of $|f_{R0}|$ therefore correspond to weaker deviations from GR. These changes in the evolution of the gravitational potential lead to a scale-dependent growth of matter perturbations. 

Rather than re-deriving the scalar-tensor perturbation equations, we directly apply the scale- and time-dependent modified kernels, $F_2^{\rm HS}(\mathbf{k}_1,\mathbf{k}_2,t)$ and $G_2^{\rm HS}(\mathbf{k}_1,\mathbf{k}_2,t)$, which were explicitly derived in Sec.~\ref{subsec:ch5_fR_kernels} (Eqs.~\ref{eq:F2_HS} and \ref{eq:G2_HS}), to the 21-cm field. These modified kernels encode deviations beyond EdS evolution by solving Green's-type equations sourced by the modified gravitational dynamics and the nonlinear screening interactions. 
% As discussed in Sec.~\ref{subsec:ch5_fR_model}, the HS model enhances clustering on sufficiently small scales while recovering the $\Lambda$CDM behavior on large scales. Fig.~\ref{fig:ch6_fk_pk} illustrates this scale dependence through the logarithmic growth rate and the linear matter power spectrum\footnote{The linear power spectrum for the HS-$f(R)$ model (for the corresponding value of $f_{R0}$) is generated using the public code \texttt{fkpt}: \href{https://github.com/alejandroaviles/fkpt}{https://github.com/alejandroaviles/fkpt}.} relevant for our 21-cm analysis. In the left panel we show the scale-dependent growth rate $f(k)$, normalized by its large-scale value $f_0=f(k=10^{-4}\,h\,{\rm Mpc}^{-1})$, which matches $\Lambda$CDM. Solid (dotted) lines correspond to $z=0$ ($z=2$), and the black curve denotes $\Lambda$CDM. The right panel shows the ratio of the linear matter power spectrum in $f(R)$ gravity to that in $\Lambda$CDM for the same redshifts and model parameters. At $z=0$, deviations increase with $k$ and reach the level of $\sim 10$--$20\%$ in $f(k)$ for $f_{R0}\in[10^{-7},10^{-4}]$, while at $z=2$ the deviation starts at higher $k$ and the overall enhancement is reduced.

We compute the tree-level redshift-space HI\ bispectrum in the HS-$f(R)$ model using the same base expression as in $\Lambda$CDM (Eq.~\ref{eq:ch6_B_rsd}), but with the modified second-order density and velocity kernels ($F_2^{\rm HS}$, $G_2^{\rm HS}$) substituting for their standard counterparts. 
% ------------------------------------------------------------------
%%%%%%%%%%%%%%%%%%%%%%%%%%%%%%%%%%%%%%%%%%%%%%%%%%%%%%%%%%%%%%%%%%%%%%%
% \section{Bispectrum Multipoles: \texorpdfstring{$\Lambda$}{L}CDM and \texorpdfstring{$f(R)$}{f(R)} Gravity}
% section{21-cm Bispectrum Multipoles in Redshift Space}
\label{sec:ch6_multipole_behaviors}
%%%%%%%%%%%%%%%%%%%%%%%%%%%%%%%%%%%%%%%%%%%%%%%%%%%%%%%%%%%%%%%%%%%%%%%
%%%%%%%%%%%%%%%%%%%%%%%%%%%%%%%%%%%%%%%%%%%%%%%%%%%%%%%%%%%%%%%%%%%%%%%
\subsection{Multipoles of the 21-cm Bispectrum in $\Lambda$CDM}
\label{subsec:ch6_multipoles_lcdm}
%%%%%%%%%%%%%%%%%%%%%%%%%%%%%%%%%%%%%%%%%%%%%%%%%%%%%%%%%%%%%%%%%%%%%%%
\begin{figure*}
\centering
\subfloat[]{\includegraphics[width=0.32\textwidth]{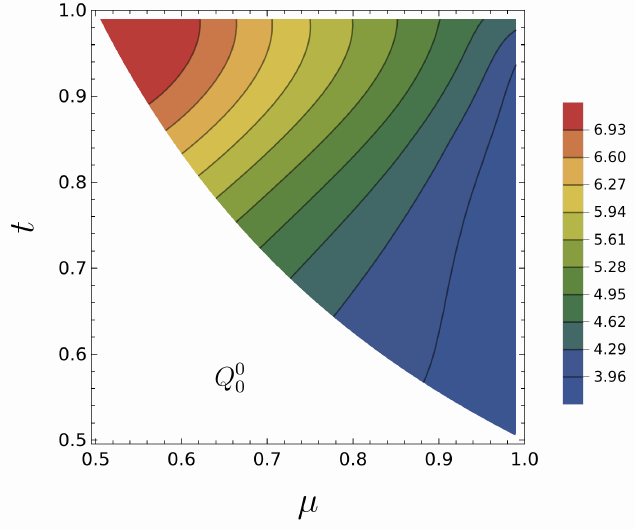}}
\subfloat[]{\includegraphics[width=0.32\textwidth]{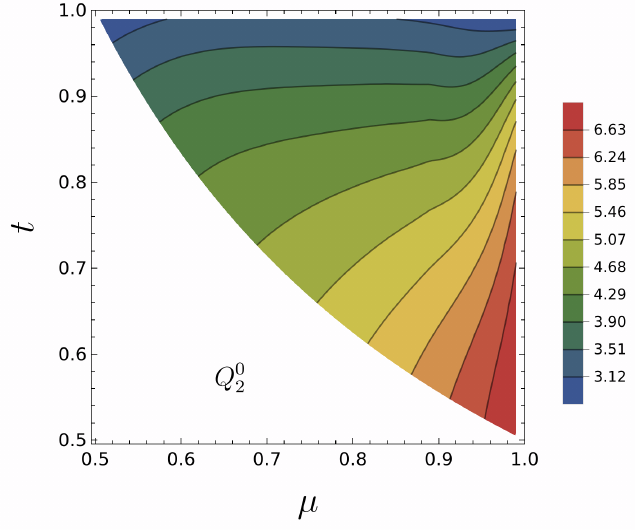}}
\subfloat[]{\includegraphics[width=0.32\textwidth]{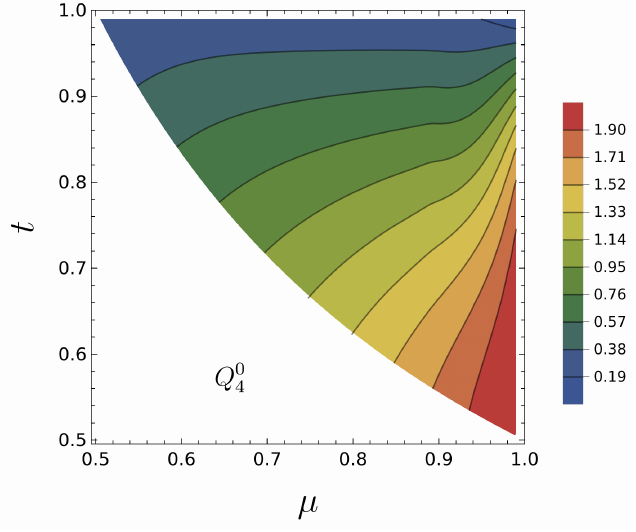}}\\
\subfloat[]{\includegraphics[width=0.32\textwidth]{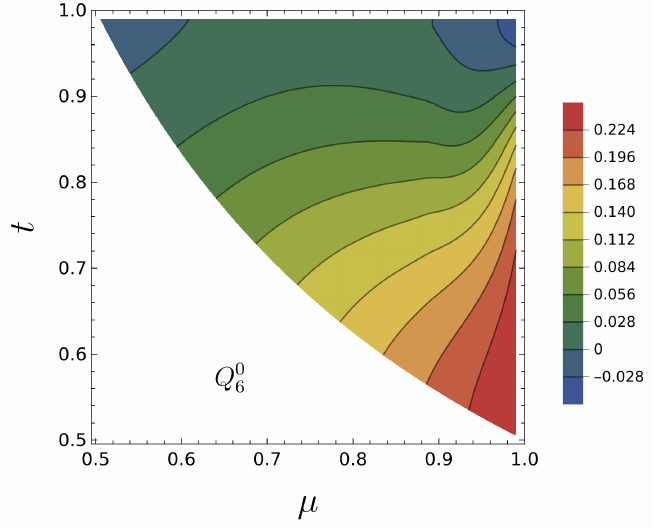}}
\subfloat[]{\includegraphics[width=0.32\textwidth]{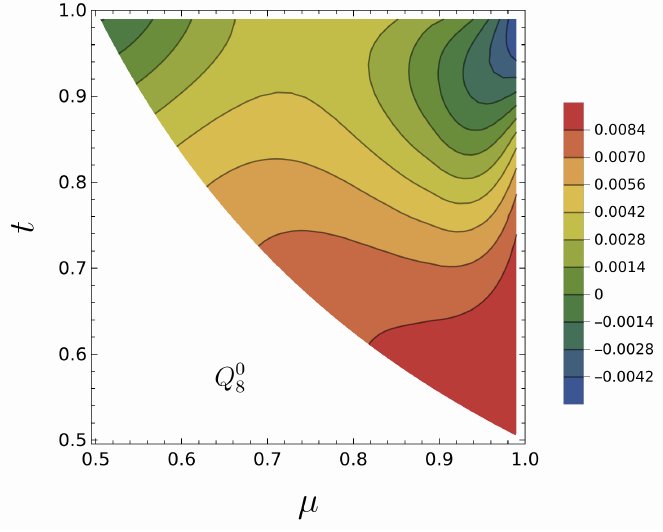}}
\caption[Reduced redshift-space HI bispectrum multipoles $Q_L^0(\mu,t)$ in the $(\mu,t)$ plane at $k_1=0.1\,h\,\mathrm{Mpc}^{-1}$ and $z=2$]{\it Reduced redshift-space HI\ bispectrum multipoles $Q_L^0(\mu,t)$ in the $(\mu,t)$ plane for a fiducial $\Lambda$CDM cosmology, evaluated at $k_1=0.1\,h\,\mathrm{Mpc}^{-1}$ and $z=2$. The reduced multipoles are defined as $Q_L^m \equiv B_L^m/B_{\text{H}\text{I}}^{\rm r}$, where $B_L^m$ are the spherical-harmonic multipoles of the redshift-space bispectrum (including Kaiser RSD and FoG damping), and $B_{\text{H}\text{I}}^{\rm r}$ is the real-space bispectrum. The monopole $Q_0^0$ shows a strong overall enhancement relative to real space across most of the allowed triangle domain, while the quadrupole $Q_2^0$ captures the leading anisotropic response and is largest toward nearly linear configurations ($\mu\to 1$), particularly for stretched triangles ($t\lesssim 0.8$). Higher-order multipoles ($L\ge 4$) are progressively suppressed and exhibit oscillatory structure across the $(\mu,t)$ plane, indicating that the dominant RSD-induced information is concentrated in the lowest multipoles.}
\label{fig:ch6_Qm0_multipoles}
\end{figure*}
In this section, we quantify how redshift-space distortions reshape the HI\ bispectrum by comparing its redshift-space multipoles to the corresponding real-space bispectrum. We work with the reduced multipoles
\begin{equation}
Q_L^m(k_1,\mu,t)\equiv \frac{B_L^m(k_1,\mu,t)}{B_{\text{H}\text{I}}^{\rm r}(k_1,\mu,t)}\,,
\end{equation}
which isolate anisotropic RSD effects while factoring out the overall real-space configuration dependence. Here $B_{\text{H}\text{I}}^{\rm r}$ is the real-space HI\ bispectrum defined in Eq.~\ref{eq:ch6_B_real}, while $B_L^m$ are the spherical-harmonic multipoles of the tree-level redshift-space HI bispectrum defined in Eq.~\ref{eq:ch6_B_rsd}. We compute the linear matter power spectrum using \texttt{CLASS} \cite{Lesgourgues:2011re,Blas:2011rf}, fixing the cosmological parameters to $\omega_{\rm cdm}=0.1201$, $\omega_{\rm b}=0.02238$, $h=0.6781$, $A_s=2.1\times 10^{-9}$, $n_s=0.9660$, and $\tau_{\rm reio}=0.0543$.
In general we find non-zero contributions up to $L\le 8$ and $m\le 6$ and we focus on $m=0,1,2$.
% In general we find non-zero contributions up to $L\le 8$ and $m\le 6$; in the main text we focus on $m=0,1,2$ 
% and defer higher-$m$ results to the Appendix~\ref{app:chap6_appendix}. 
Unless stated otherwise, we present results at a fiducial redshift $z=2$, which lies well within the SKA1-Mid frequency coverage for the redshifted 21-cm line.

Figs.~\ref{fig:ch6_Qm0_multipoles} and \ref{fig:ch6_Qm1m2_multipoles} show $Q_L^m$ in the $(\mu,t)$ plane at $k_1=0.1\,h\,{\rm Mpc}^{-1}$ and $z=2$, illustrating how RSD imprint configuration-dependent anisotropies across the full allowed triangle space. 
%%%%%%%%%%%%%%%%%%%%%%%%%%%%%%%%%%%%%%%%%%%%%%%%%%%%%%%%%%%%%%%%
\subsubsection{Isotropic family ($m=0$)}
%%%%%%%%%%%%%%%%%%%%%%%%%%%%%%%%%%%%%%%%%%%%%%%%%%%%%%%%%%%%%%%%
The monopole $(L=0,m=0)$ captures the orientation-averaged redshift-space enhancement. As shown in the left panel of the top row of Fig.~\ref{fig:ch6_Qm0_multipoles}, the monopole is strongly enhanced over most of the $(\mu,t)$ plane, with $Q_0^0>1$ nearly everywhere. The enhancement is most pronounced near the equilateral configuration $(\mu\to 0.5,\,t\to 1)$, where $B_0^0\simeq 7\times B_{\text{H}\text{I}}^{\rm r}$. Toward the linear-triangle limit the amplification decreases, while stretched and squeezed configurations typically show an enhancement of $\sim 4$ times relative to real space. The monopole also exhibits appreciable redshift dependence. For example, at $z=1$ the location of the maximum enhancement shifts toward stretched configurations, and equilateral triangles become highly suppressed. Overall, this behavior reflects the sensitivity of $Q_0^0$ to coherent line-of-sight motions that boost the bispectrum amplitude in redshift space.

The quadrupole $(L=2)$ encodes the leading anisotropic response to RSD. The $m=0$ mode is largest toward $\mu\to 1$, particularly for stretched configurations with $t\lesssim 0.8$, and gradually weakens toward the L-isosceles and equilateral limits. In contrast to the monopole, the shape of the $L=2$ pattern shows relatively mild redshift evolution, aside from an overall change in amplitude. The $L=4$ contribution remains non-negligible in parts of configuration space: stretched triangles reach $\sim 2\times B_{\text{H}\text{I}}^{\rm r}$, whereas in the equilateral and L-isosceles limits the signal is suppressed to $\sim 0.1\times B_{\text{H}\text{I}}^{\rm r}$. Finally, the $L=6$ and $L=8$ isotropic components are strongly suppressed and display alternating regions of enhancement and suppression across the $(\mu,t)$ plane, reflecting the oscillatory nature of higher-order angular projections. Taken together, these results indicate that the dominant RSD-induced information is concentrated in the lowest multipoles, with higher $L$ providing subdominant but structured corrections.
\begin{figure*}
\centering
\subfloat[]{\includegraphics[width=0.25\textwidth]{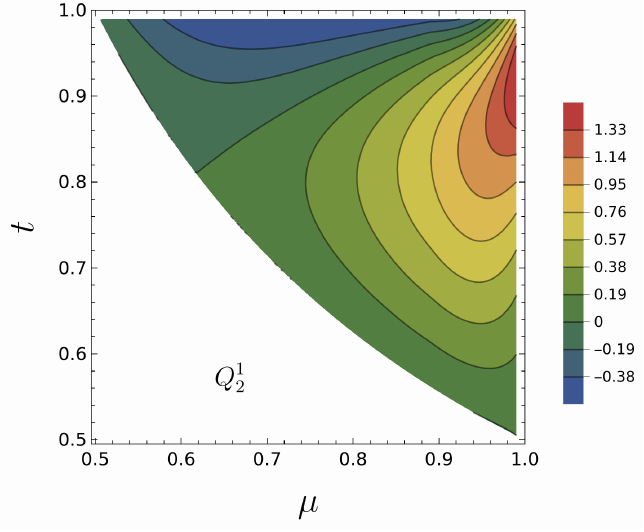}}
\subfloat[]{\includegraphics[width=0.25\textwidth]{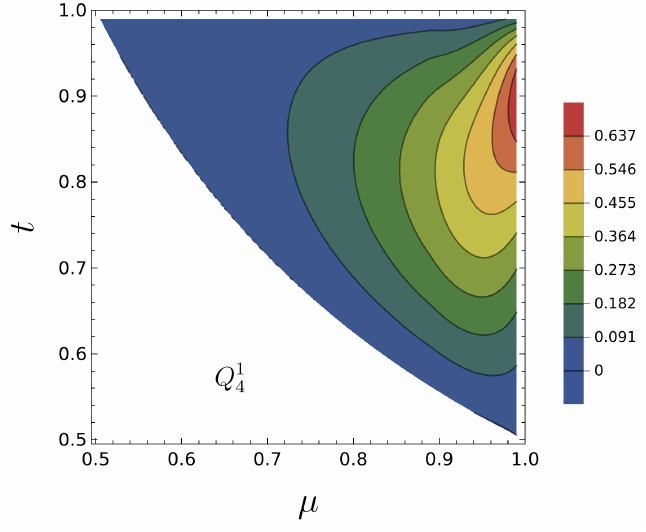}}
\subfloat[]{\includegraphics[width=0.25\textwidth]{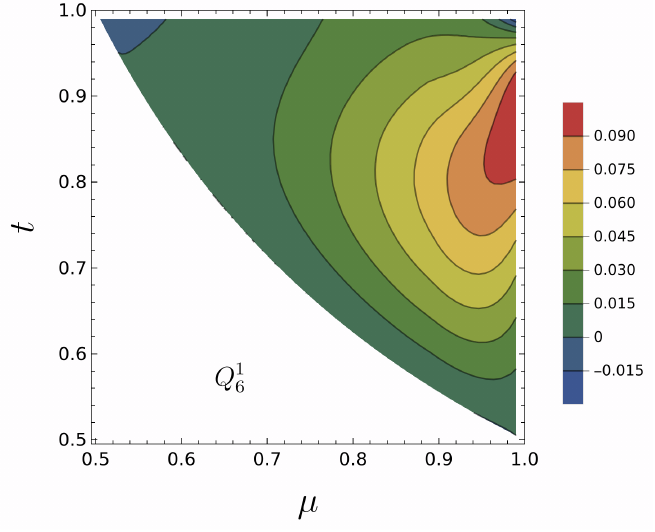}}
\subfloat[]{\includegraphics[width=0.25\textwidth]{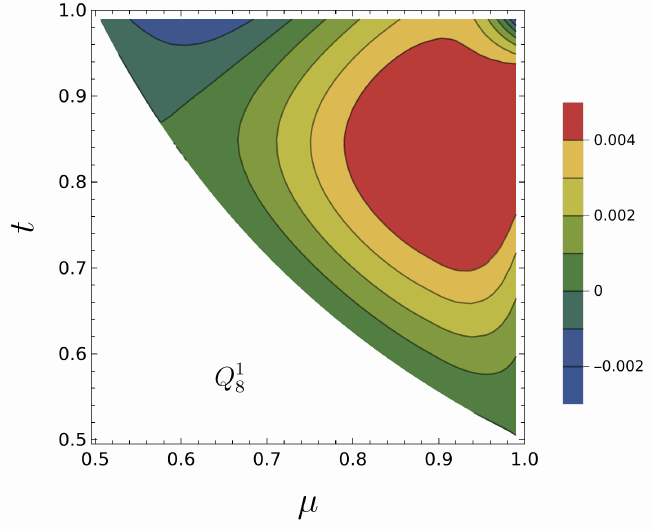}}\\
\subfloat[]{\includegraphics[width=0.25\textwidth]{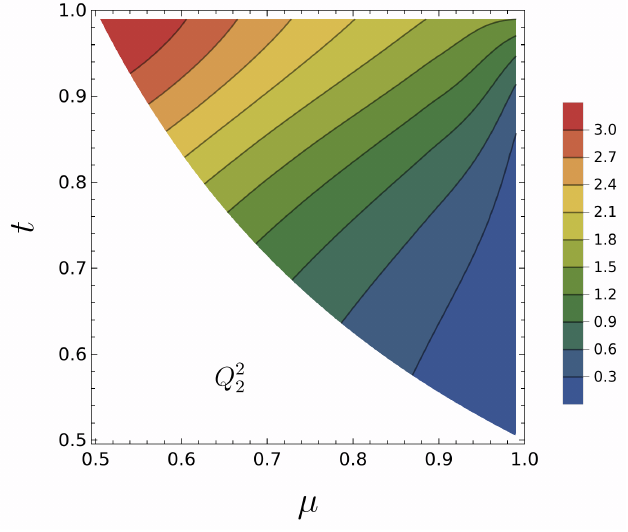}}
\subfloat[]{\includegraphics[width=0.25\textwidth]{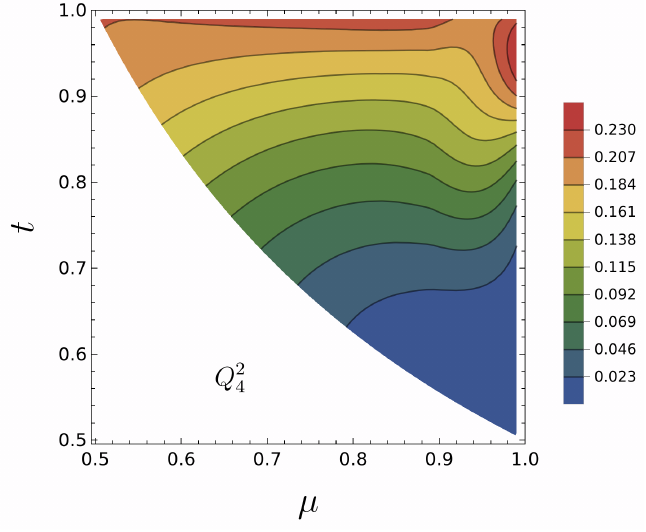}}
\subfloat[]{\includegraphics[width=0.25\textwidth]{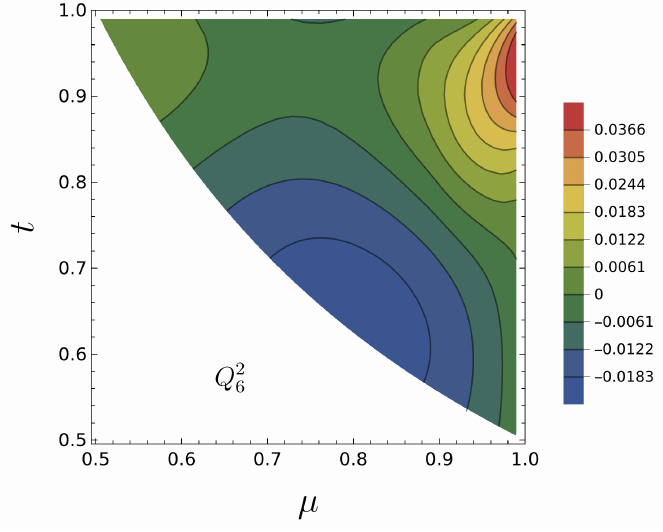}}
\subfloat[]{\includegraphics[width=0.25\textwidth]{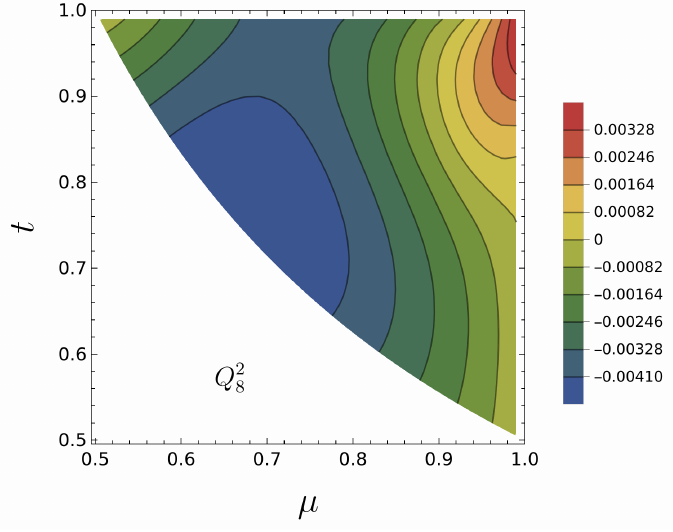}}
\caption[Reduced redshift-space HI bispectrum multipoles $Q_L^m(\mu,t)$ for azimuthal modes $m=1$ and $m=2$ at $k_1=0.1\,h\,\mathrm{Mpc}^{-1}$ and $z=2$]{\it Reduced redshift-space HI\ bispectrum multipoles $Q_L^m(\mu,t)$ in $\Lambda$CDM at $k_1=0.1\,h\,\mathrm{Mpc}^{-1}$ and $z=2$, shown for azimuthal modes $m=1$ (top row) and $m=2$ (bottom row) and for $L=2,4,6,8$ (left to right). For $m=1$, the dominant contribution is $Q_2^1$, with its largest amplitude localized near the squeezed/near-linear boundary of configuration space. For $m=2$, the leading signal arises from $Q_2^2$, with $L\ge 4$ multipoles exhibiting weaker, more oscillatory patterns and substantially smaller amplitudes.}
\label{fig:ch6_Qm1m2_multipoles}
\end{figure*}
%%%%%%%%%%%%%%%%%%%%%%%%%%%%%%%%%%%%%%%%%%%%%%%%%%%%%%%%%%%%%%%%
\subsubsection{Azimuthal modes ($m=1,2$)}
%%%%%%%%%%%%%%%%%%%%%%%%%%%%%%%%%%%%%%%%%%%%%%%%%%%%%%%%%%%%%%%%
Fig.~\ref{fig:ch6_Qm1m2_multipoles} shows the leading azimuthal dependence of $Q_L^m$ for $m=1$ (top) and $m=2$ (bottom), for $L=2,4,6,8$. For $m=1$, the dominant contribution is $Q_2^1$, whose amplitude ranges approximately from $-0.4$ to $1.3$, with a maximum localized near the squeezed boundary, with $(\mu,t)\approx(1,0.9)$. This reflects the fact that $m=1$ isolates a dipolar line-of-sight coupling that is strongest when two sides of the triangle are closely aligned. The next multipole, $Q_4^1$, shows a qualitatively similar but more localized pattern with a reduced amplitude of order $\sim 0.6$, consistent with stronger angular cancellations at higher $L$. The higher modes $Q_6^1$ and $Q_8^1$ are further suppressed by two to three orders of magnitude and exhibit alternating positive and negative regions across configuration space.

For $m=2$, the dominant signal arises from $Q_2^2$, which reaches values from $\sim 0.3$ up to nearly $3$. At $z=2$, its configuration dependence closely resembles that of the monopole, although it remains redshift sensitive; in particular, the enhancement can become most prominent near stretched configurations at different redshifts. The $L=4$ mode, $Q_4^2$ shows its largest relative enhancement in squeezed and L-isosceles configurations, but with a comparatively small amplitude. In the region $t\ge 0.8$ and $0.5\le \mu \le 1$ it is only $\sim 0.2\times B_{\text{H}\text{I}}^{\rm r}$, while stretched configurations are suppressed by about two orders of magnitude relative to squeezed triangles. As in the $m=1$ case, the $L=6$ and $L=8$ modes follow a similar qualitative pattern (squeezed configurations positive and stretched negative) but are strongly suppressed, at the level of $10^{-2}$--$10^{-3}$.

Across all $m=0,1,2$ modes shown here, the monopole and quadrupole provide the largest and most robust contributions, while higher multipoles are increasingly diminished by angular cancellations and by non-linear velocity effects such as FoG damping. Motivated by this hierarchy, we restrict the observational analysis in later sections to the lowest-order modes, focusing in particular on multipoles up to $Q_4^1$.
%%%%%%%%%%%%%%%%%%%%%%%%%%%%%%%%%%%%%%%%%%%%%%%%%%%%%%%%%%%%%%%%%%%%%%%
\subsection{Multipoles of the 21-cm Bispectrum in  $f(R)$ Gravity}
\label{subsec:ch6_multipoles_fR}
%%%%%%%%%%%%%%%%%%%%%%%%%%%%%%%%%%%%%%%%%%%%%%%%%%%%%%%%%%%%%%%%%%%%%%%
To quantify departures from $\Lambda$CDM at the level of individual multipoles for the 21-cm signal, we define the ratio:
\begin{equation}
R_L^m(k_1,\mu,t)\;\equiv\;\frac{B_L^m(k_1,\mu,t)\big|_{\rm HS}}{B_L^m(k_1,\mu,t)\big|_{\Lambda{\rm CDM}}}\,.
\end{equation}
Fig.~\ref{fig:ch6_ratio_multipoles_HS} shows $R_L^m$ at $k_1=0.1\,h\,{\rm Mpc}^{-1}$ and $z=2$ across the allowed $(\mu,t)$ plane, for $f_{R0}=10^{-5}$.

For the monopole, $R_0^0$ exhibits a percent-level enhancement, ranging from $\sim 1.1\%$ to $2.0\%$, with the largest deviations occurring toward nearly linear configurations. The $(L=2,m=0)$ multipole shows a similar overall pattern but with a slightly larger and more anisotropic response, reaching deviations up to $\sim 3.2\%$ in parts of configuration space. In contrast, the $(L=2,m=1)$ multipole displays both enhancement and suppression at the level of $\sim 4$--$5\%$, indicating that azimuthal structure can be more sensitive to the interplay between the modified kernels and redshift-space anisotropies.

The lower panels of Fig.~\ref{fig:ch6_ratio_multipoles_HS} show that the configuration dependence becomes more distinctive for $m\neq 0$ and for higher $L$. The $(L=2,m=2)$ ratio reaches deviations of order a few percent, with enhancements at the level of $\sim 2\%$--$3\%$ in the equilateral configuration and a smaller enhancement of $\sim 1.4\%$ in stretched triangles. The most pronounced departure among the multipoles shown appears in the $(L=4,m=0)$ mode: regions near the squeezed limit reach nearly an $8\%$ enhancement, and most of the $(\mu,t)$ plane deviates at the level of $\gtrsim 3\%$. The $(L=4,m=1)$ mode exhibits a pronounced sign-asymmetric response: for $\mu>t$ the ratio is mildly enhanced but remains small ($\sim 0.5\%$), whereas for $\mu<t$ the multipole is suppressed, with the maximum suppression occurring near the L-isosceles configuration at the level of $\sim 10\%$.

Overall, Fig.~\ref{fig:ch6_ratio_multipoles_HS} shows that HS-$f(R)$ effects manifest as coherent percent-level shifts in the lowest multipoles, together with more localized (and sometimes larger) deviations in higher-order multipoles. In the next section, we assess the observational impact of these signatures for an {SKA1-Mid}-like survey.
\begin{figure*}
\centering
\subfloat[]{\includegraphics[width=0.32\textwidth]{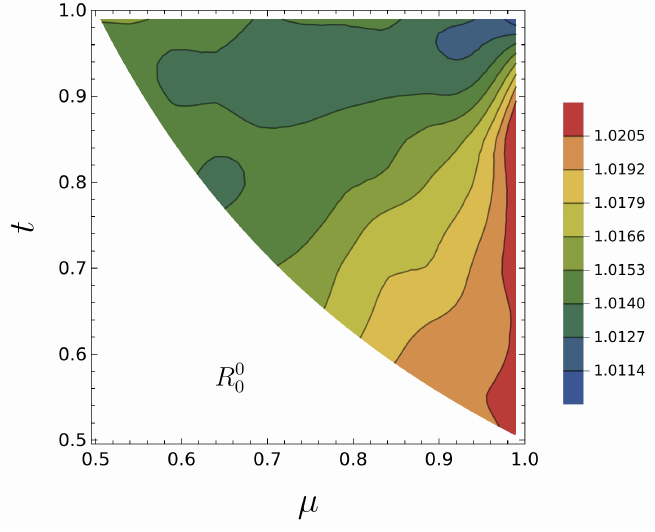}}
\subfloat[]{\includegraphics[width=0.32\textwidth]{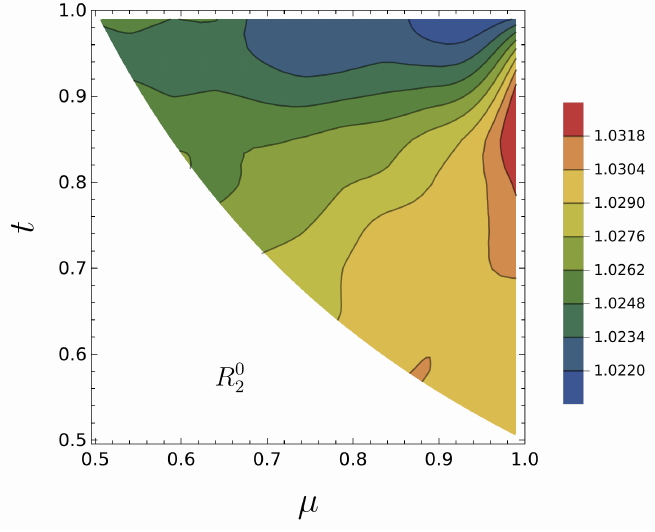}}
\subfloat[]{\includegraphics[width=0.32\textwidth]{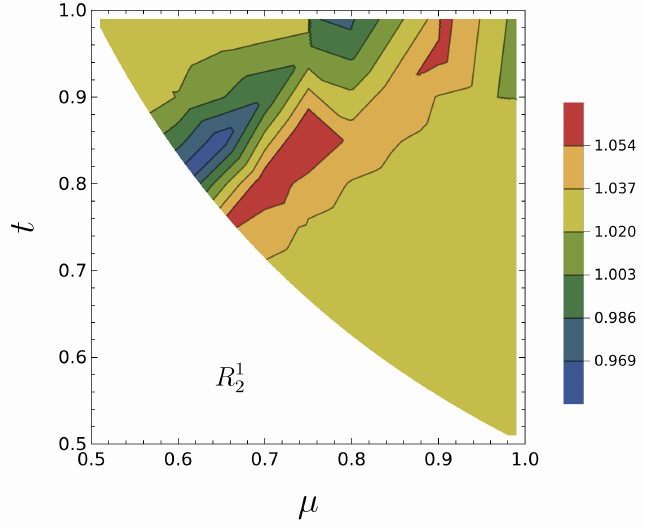}}\\
\subfloat[]{\includegraphics[width=0.32\textwidth]{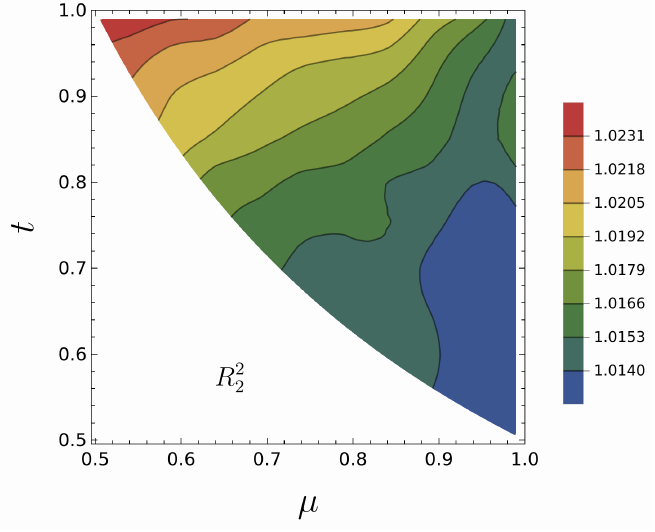}}
\subfloat[]{\includegraphics[width=0.32\textwidth]{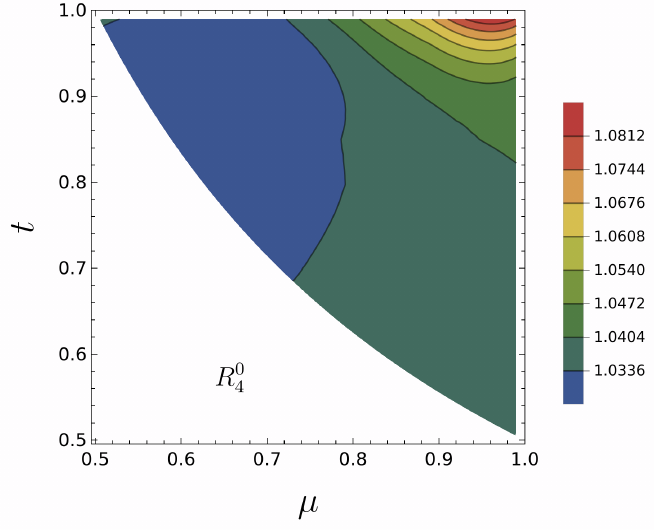}}
\subfloat[]{\includegraphics[width=0.32\textwidth]{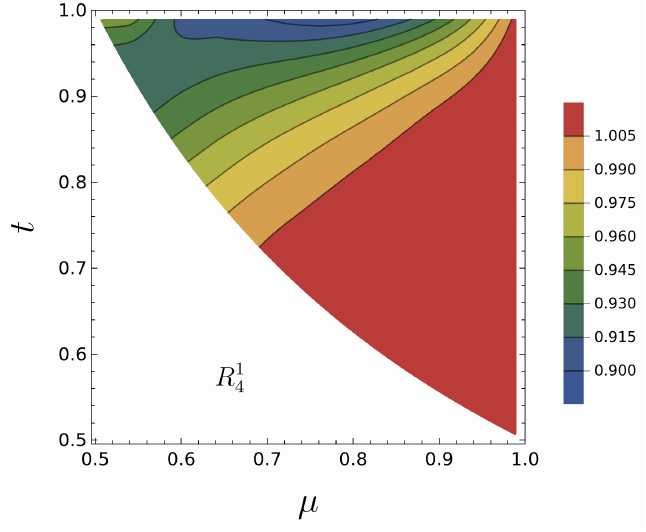}}
\caption[Ratios of redshift-space HI bispectrum multipoles in Hu--Sawicki $f(R)$ gravity relative to $\Lambda$CDM for $|f_{R0}|=10^{-5}$ at $k_1=0.1\,h\,\mathrm{Mpc}^{-1}$ and $z=2$]{\it Ratios of redshift-space HI\ bispectrum multipoles in Hu--Sawicki $f(R)$ gravity relative to $\Lambda$CDM, evaluated at $z=2$ and $k_1=0.1\,h\,\mathrm{Mpc}^{-1}$ for $|f_{R0}|=10^{-5}$. Each heatmap shows
$R_L^m(k_1,\mu,t)\equiv B_L^m|_{\rm HS}/B_L^m|_{\Lambda{\rm CDM}}$
across the allowed $(\mu,t)$ triangle domain. The lowest multipoles exhibit coherent percent-level departures, with the monopole and quadrupole ratios enhanced most strongly toward nearly linear configurations. Higher-order multipoles display more distinctive configuration dependence: in particular, the $L=4$ modes show localized regions of larger fractional deviations, including both enhancement and suppression depending on $(\mu,t)$.}
\label{fig:ch6_ratio_multipoles_HS}
\end{figure*}
% ------------------------------------------------------------------
%%%%%%%%%%%%%%%%%%%%%%%%%%%%%%%%%%%%%%%%%%%%%%%%%%%%%%%%%%%%%%%%%%%%%%%
\section{SNR Forecasts for \texttt{SKA1-Mid}}
\label{sec:ch6_snr}
%%%%%%%%%%%%%%%%%%%%%%%%%%%%%%%%%%%%%%%%%%%%%%%%%%%%%%%%%%%%%%%%%%%%%%%
In practice, HI\ intensity mapping observations are affected by instrumental and thermal noise, which must be incorporated in the covariance of the bispectrum estimator. In what follows, we model the noise properties of {SKA1-Mid} by closely following the treatments in Refs.~\cite{CosmicVisions21cm:2018rfq,Dash:2024jfi,Yadav:2024kzh,Dash:2023scq,Weltman:2018zrl}. The instrumental contribution enters through the thermal-noise power spectrum, $P_N$, while the sampling of Fourier configurations is captured by the number of independent triangles, $N_{\rm tr}$, within the survey volume.
%%%%%%%%%%%%%%%%%%%%%%%%%%%%%%%%%%%%%%%%%%%%%%%%%%%%%%%%%%%%%%%%%%%%%%%
\subsection{Thermal-Noise Power Spectrum}
\label{subsec:ch6_thermal_noise}
%%%%%%%%%%%%%%%%%%%%%%%%%%%%%%%%%%%%%%%%%%%%%%%%%%%%%%%%%%%%%%%%%%%%%%%
The dominant instrumental contribution for a 21-cm interferometric survey arises from the thermal noise of the receiver system. We consider an array of $N_{\rm ant}=197$ identical dishes of diameter $D_{\rm dish}=15\,{\rm m}$ and aperture efficiency $\eta=0.7$, for which the effective collecting area per antenna is
\begin{equation}
A_e=\eta\,\frac{\pi D_{\rm dish}^2}{4}\simeq 123.7\,{\rm m}^2.
\end{equation}
For a Fourier mode with transverse component $k_\perp=k\sqrt{1-(\hat{\mathbf{k}}\cdot \hat{\mathbf{n}})^2}$, the corresponding interferometer baseline length is
\begin{equation}
b=\frac{\lambda\,k_\perp\,r(z)}{2\pi},
\end{equation}
where $\lambda=0.21(1+z)\,{\rm m}$ is the observed wavelength of the redshifted 21-cm line, and $r(z)$ is the comoving distance to redshift $z$.

We approximate the baseline distribution as $\rho(b)\propto 1/b^2$ between a minimum and maximum baseline set by the dish diameter and the array size (here $\approx1\,{\rm km}^2$), respectively. The distribution is normalized such that the total number of visibility pairs is correctly accounted for. Under these assumptions, the effective integration time for a mode is
\begin{equation}
t_k=\frac{T_{\rm obs}\,N_{\rm ant}(N_{\rm ant}-1)\,A_e\,\rho(b)}{2\lambda^2},
\end{equation}
where we take $T_{\rm obs}=400\,{\rm hrs}$ per pointing (with multiple pointings used for wide-area coverage) and a bandwidth $B=32\,{\rm MHz}$ corresponding to observations around $z=2$. We assume that the system temperature is dominated by the sky contribution and adopt $T_{\rm sys}=60\,{\rm K}$ at $z=2$.

\begin{figure*}
\centering
\subfloat[]{\includegraphics[width=0.32\textwidth]{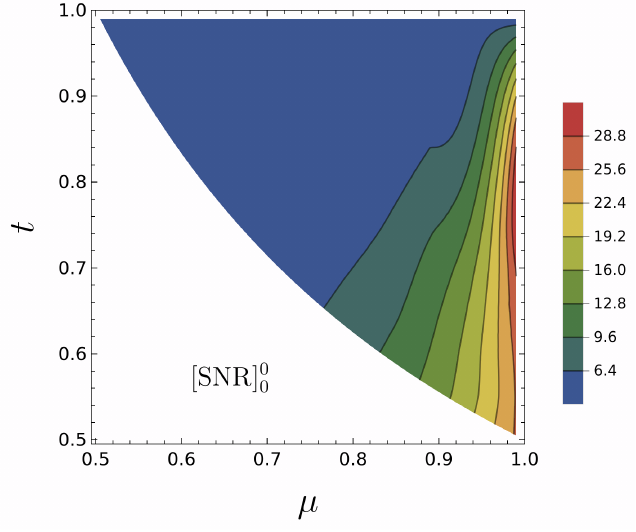}}
\subfloat[]{\includegraphics[width=0.32\textwidth]{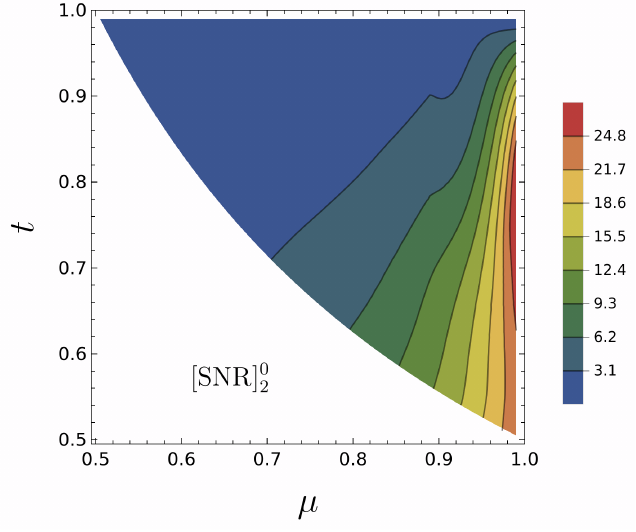}}
\subfloat[]{\includegraphics[width=0.32\textwidth]{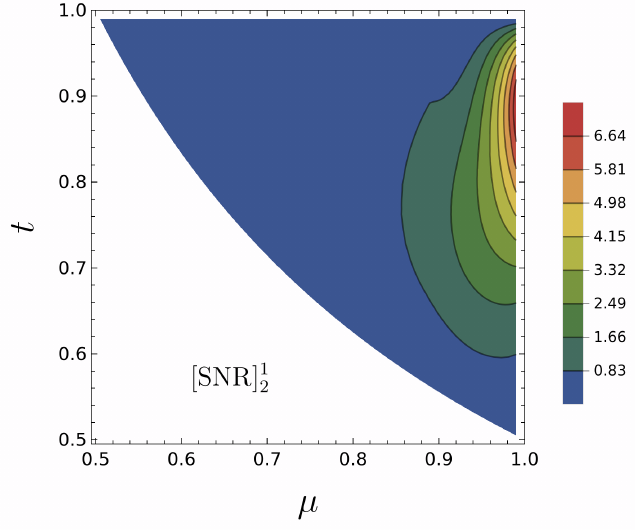}}\\
\subfloat[]{\includegraphics[width=0.32\textwidth]{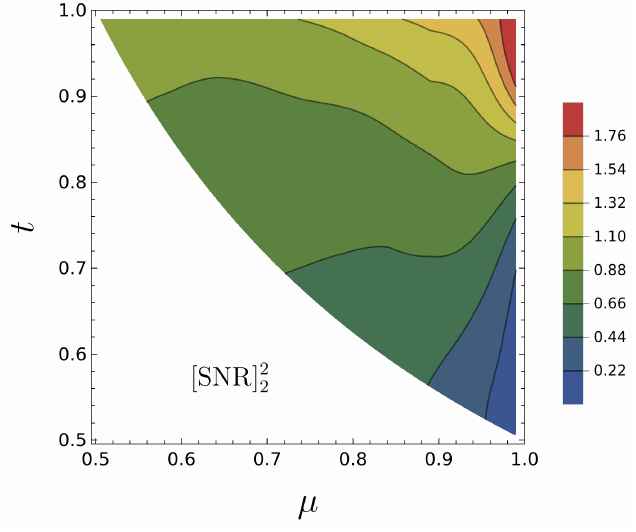}}
\subfloat[]{\includegraphics[width=0.32\textwidth]{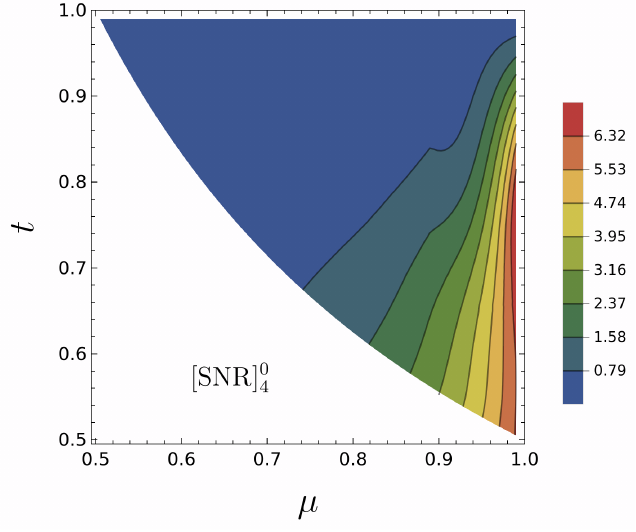}}
\subfloat[]{\includegraphics[width=0.32\textwidth]{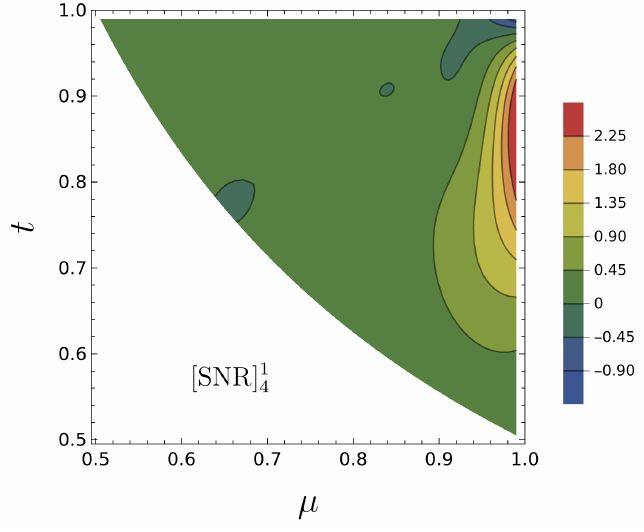}}
\caption[Signal-to-noise ratio maps of modified-gravity signatures in redshift-space HI bispectrum multipoles for $|f_{R0}|=10^{-5}$ at $k_1=0.1\,h\,\mathrm{Mpc}^{-1}$ and $z=2$]{\it Signal-to-noise ratio maps for modified-gravity signatures in redshift-space HI\ bispectrum multipoles for an \textbf{SKA1-Mid}-like intensity-mapping survey, shown in the $(\mu,t)$ plane at $z=2$ and $k_1=0.1\,h\,\mathrm{Mpc}^{-1}$ for HS-$f(R)$ with $|f_{R0}|=10^{-5}$. The detectability is concentrated toward nearly linear configurations ($\mu\to 1$), with stretched and squeezed triangles providing the highest SNR, while equilateral and L-isosceles configurations are strongly suppressed. The overall SNR is dominated by the $m=0$ multipoles, with azimuthal modes ($m=1,2$) contributing significantly only in localized regions near the high-$\mu$ boundary.}
\label{fig:ch6_snr_multipoles}
\end{figure*}

The thermal-noise power spectrum per mode can then be written as
\begin{equation}
P_N(k,\mu)=\frac{\lambda^2\,T_{\rm sys}^2\,r^2(z)}{A_e\,t_k}\,\frac{dr}{d\nu},
\end{equation}
where $dr/d\nu$ converts frequency intervals into comoving radial distance. We also define the $\mu$-averaged noise power spectrum,
\begin{equation}
P_N(k)=\langle P_N(k,\mu)\rangle_\mu,
\end{equation}
which is used when an orientation-averaged noise model is required.
%%%%%%%%%%%%%%%%%%%%%%%%%%%%%%%%%%%%%%%%%%%%%%%%%%%%%%%%%%%%%%%%%%%%%%%
\subsection{Bispectrum Multipole Estimator and Covariance}
\label{subsec:ch6_bispec_estimator_snr}
%%%%%%%%%%%%%%%%%%%%%%%%%%%%%%%%%%%%%%%%%%%%%%%%%%%%%%%%%%%%%%%%%%%%%%%
Following the multipole-based bispectrum estimation methodology developed previously in Chapter~\ref{chap:bispectrum_multipoles}, we apply the same formalism to the redshift-space HI bispectrum. The estimator for the bispectrum multipoles $\hat{B}_{L}^m(k_1,\mu,t)$ is defined as a weighted sum over all triangle triplets closed within the bin $(k_1,\mu,t)$ (see Eq.~\ref{eq:bispec_est}). 

Rather than defining the radial depth through the instrumental bandwidth, we adopt fixed redshift bins of width $\Delta z=0.1$ to provide a uniform treatment across redshift and to simplify comparisons between different epochs. For a bin centered at $z$, the survey volume is
\begin{equation}
V(z)=\frac{4\pi}{3}\,f_{\rm sky}\left[\chi^3(z_{\rm max})-\chi^3(z_{\rm min})\right],
\label{eq:ch6_Vsurvey_21cm}
\end{equation}
where $\chi(z)$ is the comoving radial distance and $z_{\rm max}=z+\Delta z/2$, $z_{\rm min}=z-\Delta z/2$. We fix the sky fraction to $f_{\rm sky}=0.48$, consistent with a wide-area \texttt{SKA1-Mid}-like post-EoR intensity-mapping survey.\footnote{Detailed {SKA} configuration specifications are available at \href{https://www.skao.int/en/science-users/118/ska-telescope-specifications}{https://www.skao.int/en/science-users/118/ska-telescope-specifications}.}

The total number of independent triangles contributing to a bin centered at $(k_1,\mu,t)$ is denoted $N_{\rm tr}$. The dependence on $V$ directly controls the sampling variance by setting the number of available triangle configurations (See Sec.~\ref{subsec:ch5_covariance} for more details). The covariance matrix of the bispectrum multipole estimator includes contributions from cosmic variance and from thermal noise. The covariance element $C_{LL'}^{mm'}(k_1,\mu,t)$ can be written as
\begin{align}
C_{L L'}^{m m'}(k_1,\mu,t)
&=
\frac{\sqrt{(2L+1)(2L'+1)}}{N_{\rm tr}}
\int d\Omega_{\hat{\mathbf{p}}}
\mathrm{Re}[Y_{L}^m]
\mathrm{Re}[Y_{L'}^{m'}]
\nonumber\\
&\hspace{-6.6em}\times
\Big[
\underbrace{3\left(B_{\rm HI}^s(k_1,\mu,t,\hat{\mathbf{p}})\right)^2
+V\,\prod_{i=1}^{3}P_{\mathrm{HI}}^s(k_i,\mu_i)}_{\text{cosmic variance}}
+
\underbrace{V\,\prod_{i=1}^{3}P_N(k_i,\mu_i)}_{\text{thermal noise}}
\Big].
\label{eq:ch6_cov}
\end{align}
The first term inside the brackets arises from the cosmic variance of the bispectrum, while the second term includes contributions from the instrumental thermal noise through $P_N$.
% ------------------------------------------------------------------
%%%%%%%%%%%%%%%%%%%%%%%%%%%%%%%%%%%%%%%%%%%%%%%%%%%%%%%%%%%%%%%%%%%%%%%
\section{Detectability Results for \texttt{SKA1-Mid}}
\label{sec:ch6_snr_results}
%%%%%%%%%%%%%%%%%%%%%%%%%%%%%%%%%%%%%%%%%%%%%%%%%%%%%%%%%%%%%%%%%%%%%%%
In this section, we present signal-to-noise ratio forecasts for the redshift-space HI\ bispectrum multipoles, including the full bispectrum covariance and {SKA1-Mid} thermal noise. We focus on the dominant modes up to $(L,m)=(4,1)$.

Beyond establishing the configuration-space hierarchy of detectable multipoles, it is essential to identify where in scale and redshift the MG-induced signal is maximized relative to the total covariance. Our baseline predictions are obtained in the fiducial $\Lambda$CDM cosmology, and we quantify MG signatures by considering the difference between the HS-$f(R)$ model and $\Lambda$CDM. For a given triangle bin $(k_1,\mu,t)$, we define the MG-induced bispectrum difference
\begin{equation}
\Delta B_L^m(k_1,\mu,t)\equiv 
B_L^m(k_1,\mu,t)\big|_{\rm HS}
-
B_L^m(k_1,\mu,t)\big|_{\Lambda{\rm CDM}}\,,
\end{equation}
and evaluate the corresponding (configuration-dependent) SNR as
\begin{equation}
\left[{\rm SNR}\right]_L^m(k_1,\mu,t)=
\frac{\Delta B_L^m(k_1,\mu,t)}
{\sqrt{C_{LL}^{mm}(k_1,\mu,t)}}\,,
\label{eq:ch6_snr_def}
\end{equation}
where $C_{LL}^{mm}$ is computed from Eq.~\ref{eq:ch6_cov}. Unless stated otherwise, we adopt $|f_{R0}|=10^{-5}$ and fix all other cosmological parameters to the fiducial values used in the previous sections.
\begin{figure*}
\centering
\subfloat[]{\includegraphics[width=0.33\textwidth]{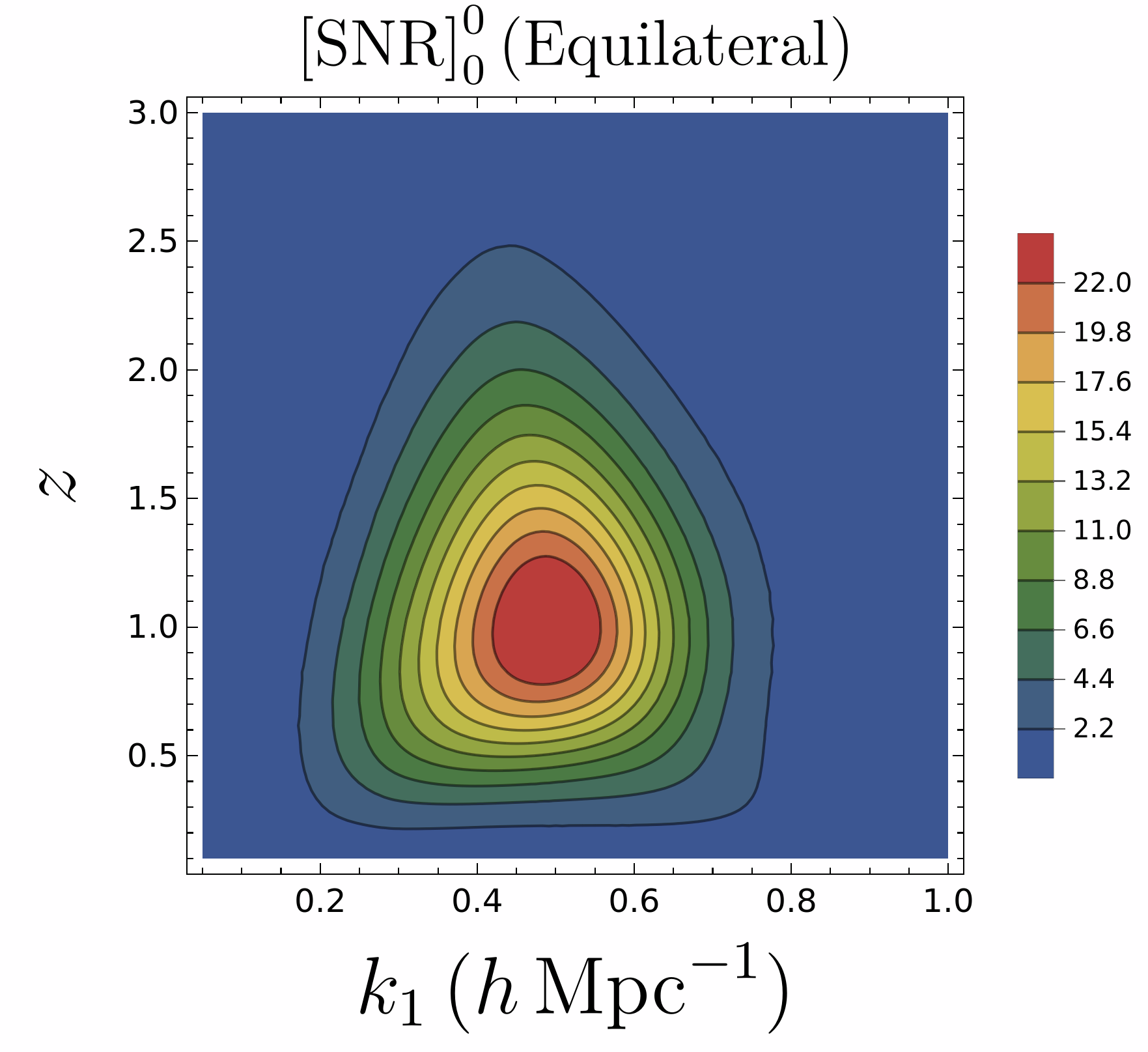}}
\subfloat[]{\includegraphics[width=0.33\textwidth]{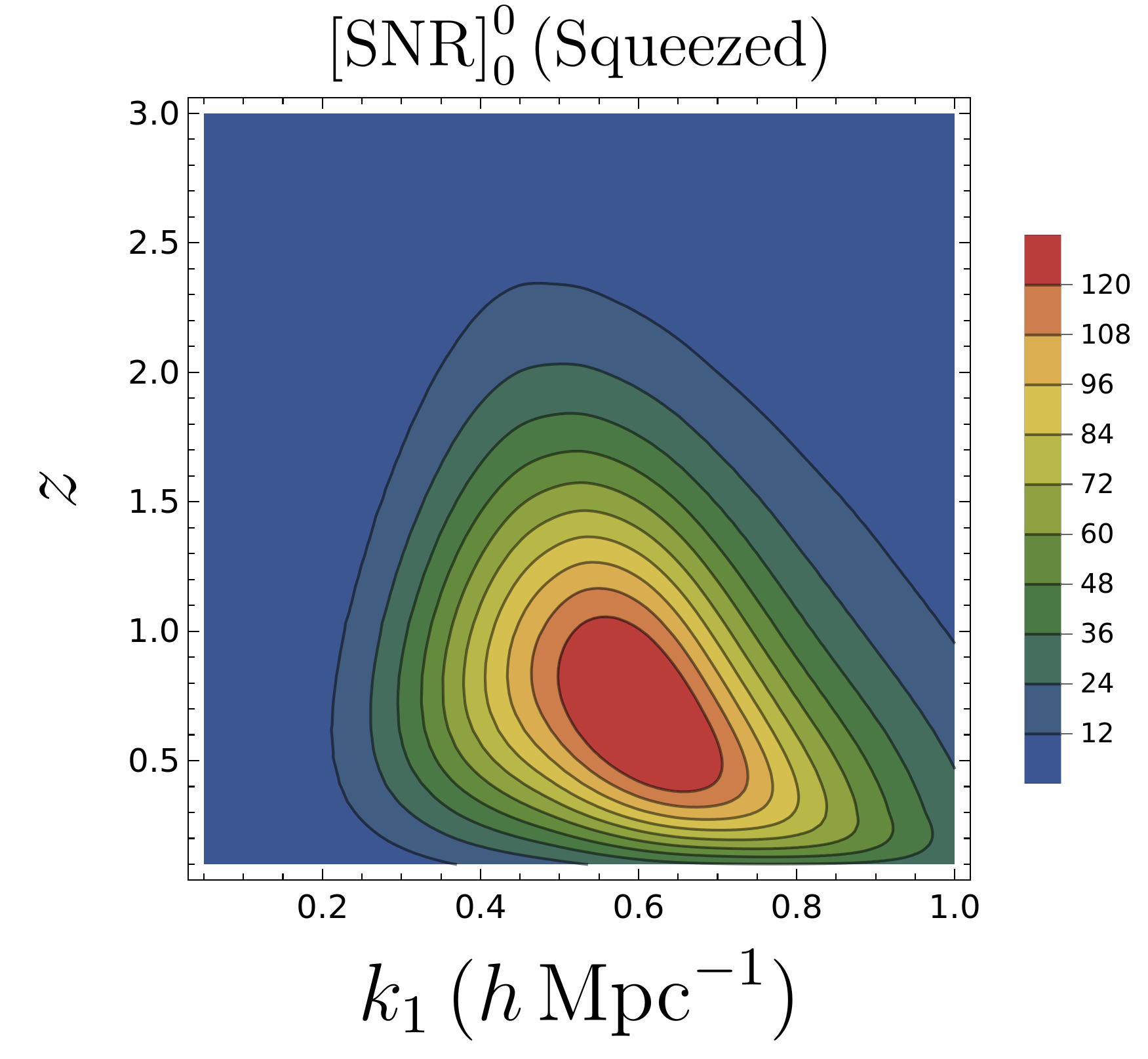}}
\subfloat[]{\includegraphics[width=0.33\textwidth]{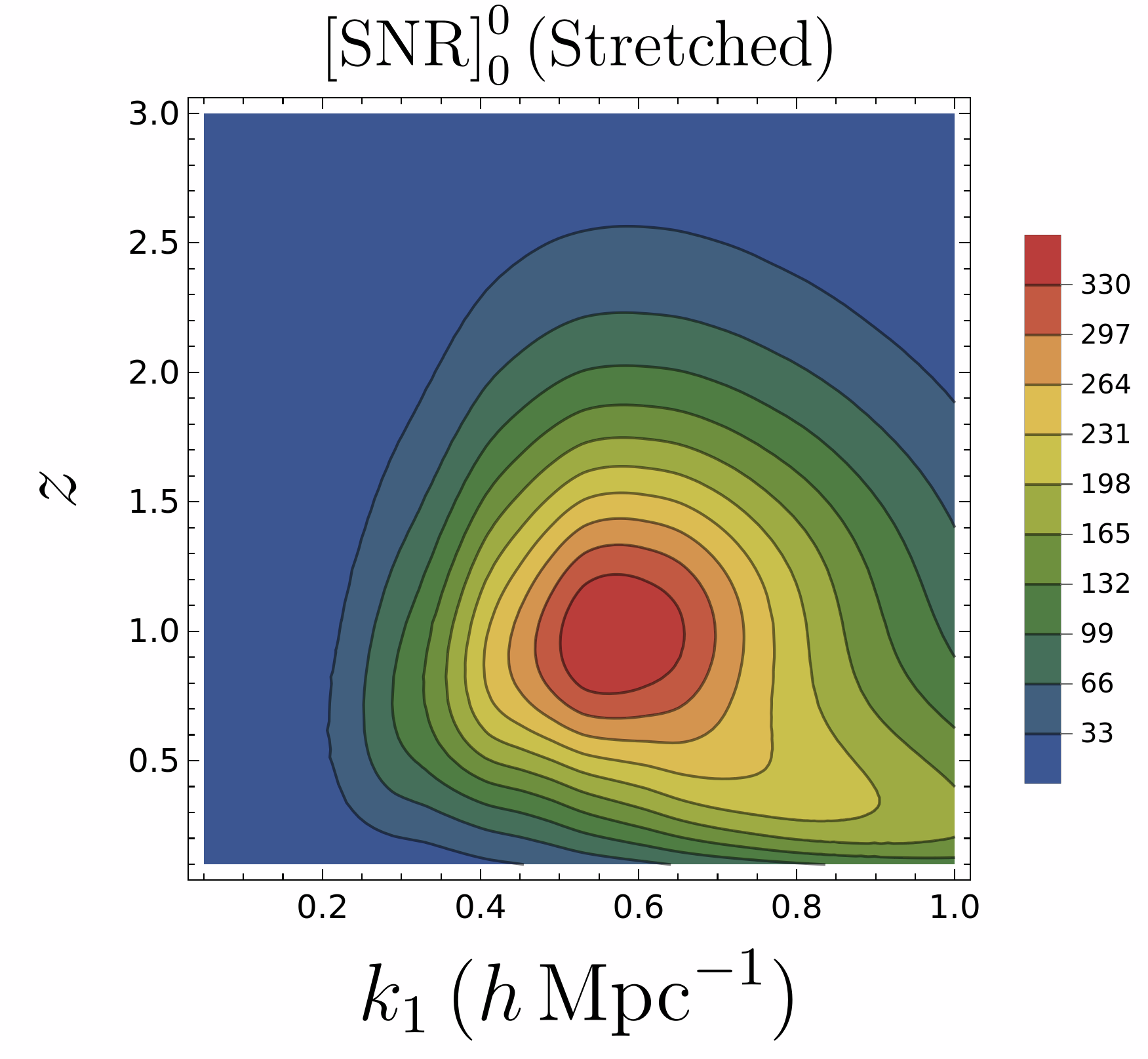}}\\
\subfloat[]{\includegraphics[width=0.33\textwidth]{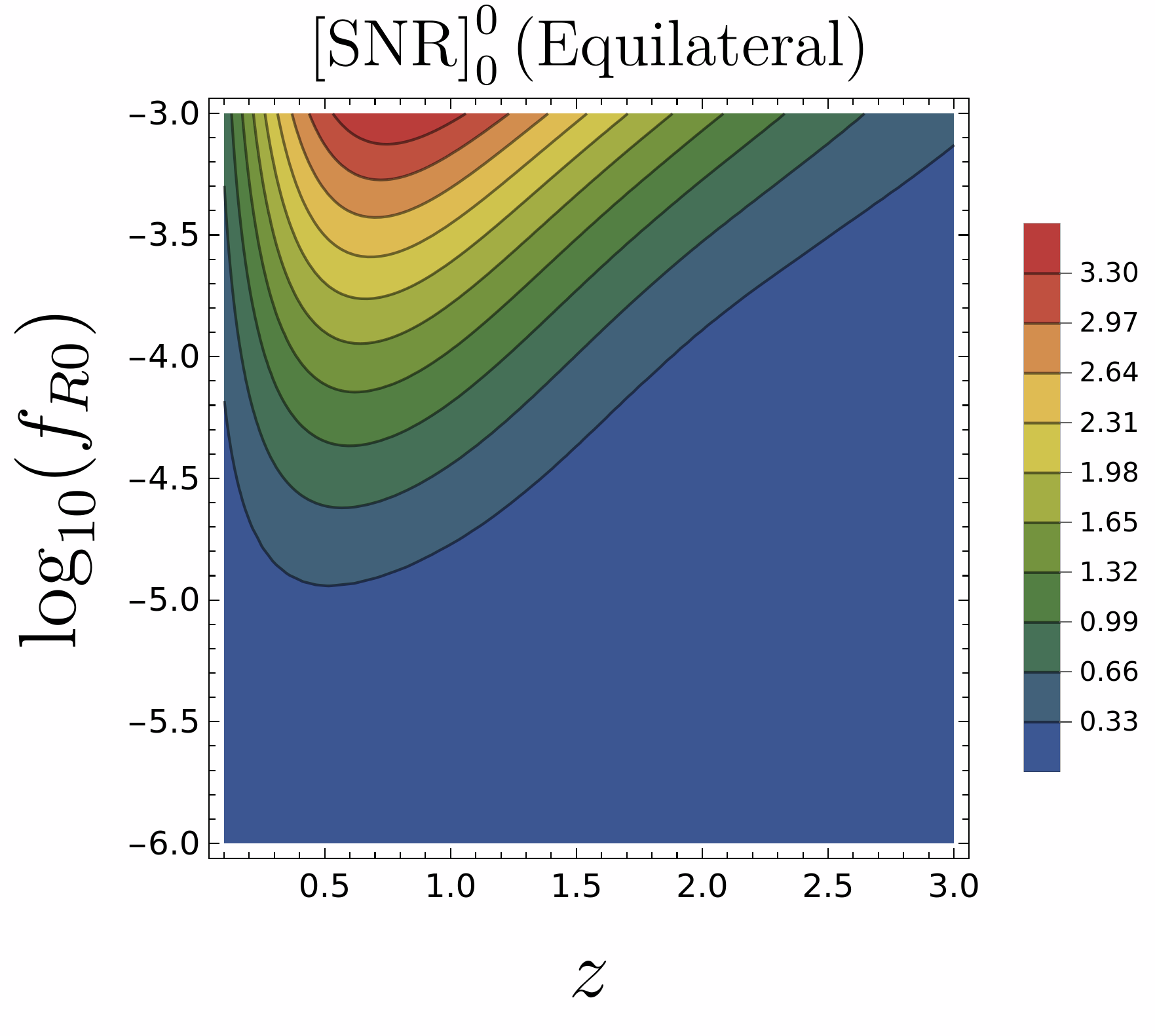}}
\subfloat[]{\includegraphics[width=0.33\textwidth]{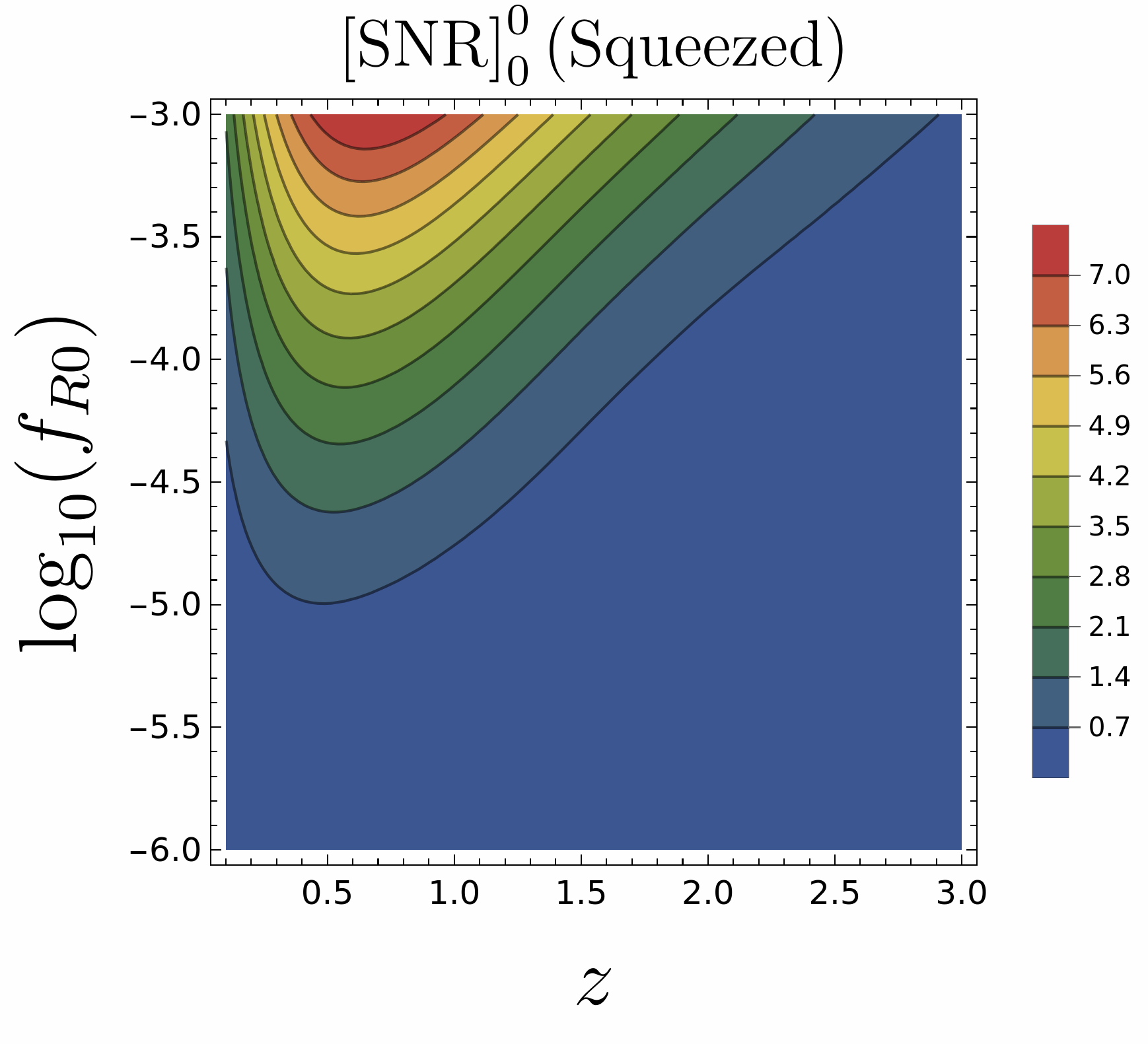}}
\subfloat[]{\includegraphics[width=0.33\textwidth]{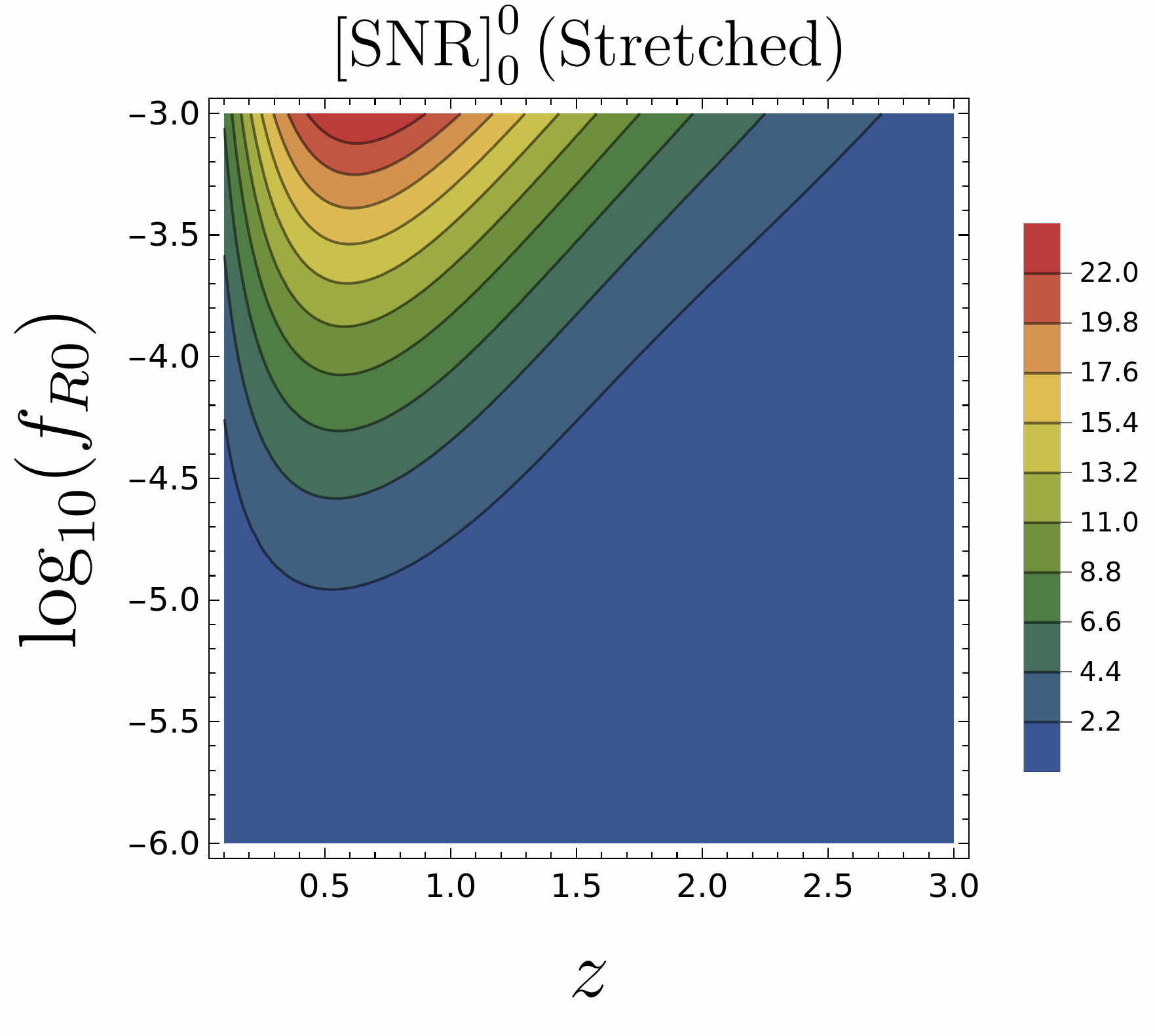}}
\caption[Redshift and scale dependence of the SNR for the modified-gravity induced HI bispectrum monopole in HS-$f(R)$ gravity]{\it Redshift and scale dependence of the SNR of the modified-gravity induced HI\ bispectrum monopole in HS-$f(R)$ gravity for an \textbf{SKA1-Mid}-like survey. \textit{Top row:} SNR in the $(k_1,z)$ plane at fixed $|f_{R0}|=10^{-5}$, illustrating a maximum at intermediate quasi-linear scales where modified-gravity effects are sizable while cosmic variance and thermal noise/FoG suppression are subdominant. \textit{Bottom row:} SNR in the $(z,\log_{10}|f_{R0}|)$ plane at fixed $k_1=0.1\,h\,\mathrm{Mpc}^{-1}$, showing the monotonic increase of detectability with $|f_{R0}|$ and the decline at higher redshift driven by the rising thermal noise at the corresponding observing frequencies.}
\label{fig:ch6_snr_k1_z_multipoles}
\end{figure*}

As a first diagnostic, we fix $z=2$ and $k_1=0.1\,h\,{\rm Mpc}^{-1}$ and map the SNR over the full triangle configuration space. 
Fig.~\ref{fig:ch6_snr_multipoles} shows SNR maps in the $(\mu,t)$ plane for multipoles with $L=0,2,4$ and $m=0,1,2$. Across all panels, the SNR is strongly concentrated near nearly linear triangle configurations ($\mu\to 1$), where redshift-space anisotropies maximize the contrast between MG and GR predictions. By contrast, equilateral and L-isosceles configurations yield significantly lower SNR, consistent with stronger FoG damping and isotropic velocity-dispersion effects in these regions of configuration space.

The monopole $\left[{\rm SNR}\right]_0^0$ provides the dominant contribution, reaching peak values of $\sim 25$--$30$ in the region $t\simeq 0.55$--$0.95$ at $\mu\to 1$. Configurations with $\mu>t$ are particularly sensitive, reflecting the enhanced response of stretched triangles to the scale-dependent growth characteristic of HS-$f(R)$ gravity. $\left[{\rm SNR}\right]_2^0$ follows a similar trend but with slightly reduced amplitude, reaching $\sim 20$--$25$ in the same region. $\left[{\rm SNR}\right]_4^0$ is only marginally detectable, with peak values of $\sim 5$--$6$, again confined to $\mu\to1$.

The azimuthal modes are generally subdominant. The multipoles $\left[{\rm SNR}\right]_2^1$ and $\left[{\rm SNR}\right]_2^2$ reach typical maxima of order $\sim 4$--$7$ and $\sim 1$--$2$, respectively, and are detectable only in localized regions near the high-$\mu$, high-$t$ boundary. Higher-order azimuthal multipoles such as $\left[{\rm SNR}\right]_4^1$ remain below unity across almost the entire $(\mu,t)$ plane except a small patch near the linear configuration, indicating that their MG imprint is subdominant compared to the combined effect of cosmic variance and instrumental noise.

To identify the optimal observational window for MG detection, we now examine how the SNR varies with scale and redshift.
Fig.~\ref{fig:ch6_snr_k1_z_multipoles} summarizes the redshift and scale dependence of the monopole SNR for three representative triangle shapes (equilateral, squeezed, and stretched). The top row shows the SNR in the $(k_1,z)$ plane at fixed $|f_{R0}|=10^{-5}$. For equilateral configurations, the SNR peaks at intermediate scales, $k_1\simeq 0.4$--$0.6\,h\,{\rm Mpc}^{-1}$, and around $z\simeq 1$, where the MG-induced signal is large compared to the total variance. Squeezed triangles exhibit substantially higher SNR, reaching values up to $\sim 120$, reflecting the enhanced mode coupling in the squeezed limit and its sensitivity to scale-dependent growth. Stretched triangles provide the largest SNR, with peak values approaching $\sim 300$, with the maximum shifting toward slightly higher wavenumbers ($k_1\simeq 0.6$--$1.0\,h\,{\rm Mpc}^{-1}$) and lower redshifts. For all shapes, the SNR decreases at low $k_1$ due to cosmic variance and at high $k_1$ due to the increasing impact of thermal noise and velocity-dispersion effects.

The bottom row of Fig.~\ref{fig:ch6_snr_k1_z_multipoles} shows the SNR in the $(z,\log_{10}|f_{R0}|)$ plane at fixed $k_1=0.1\,h\,{\rm Mpc}^{-1}$. In all configurations, the SNR increases monotonically with $|f_{R0}|$. Equilateral triangles provide the weakest sensitivity, with a peak SNR of $\sim 3$--$3.5$ near $z\simeq 0.8$. Squeezed configurations reach $\sim 7$ near $z\simeq 0.5$, while stretched configurations yield the strongest constraints, with SNR values of order $\sim 20$ for the same scale. At $z\gtrsim 2$, the SNR drops rapidly for all shapes, driven by the increase in {SKA1-Mid} thermal noise at the corresponding observing frequencies.
\begin{figure*}
\centering
\subfloat[]{\includegraphics[width=0.33\textwidth]{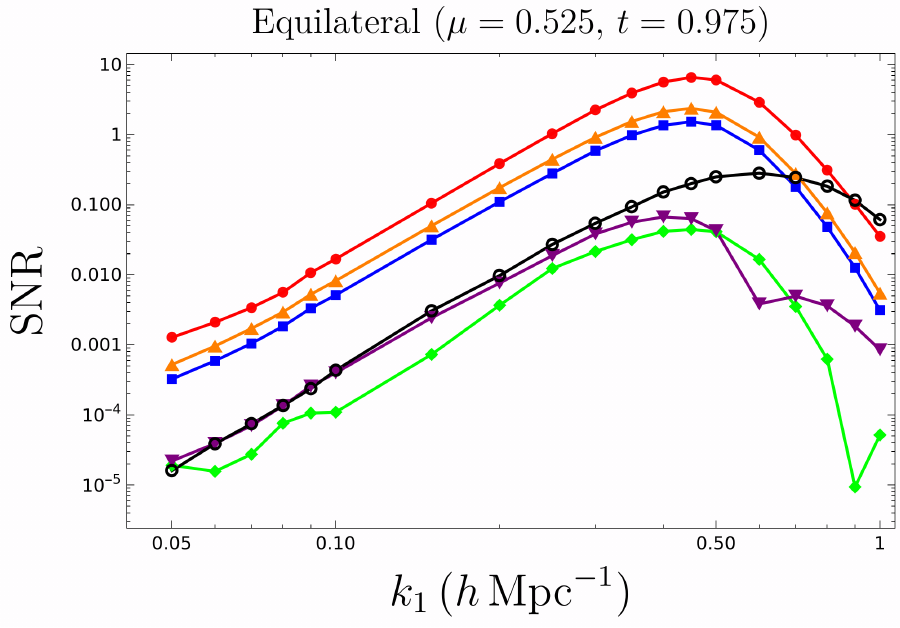}}
\subfloat[]{\includegraphics[width=0.33\textwidth]{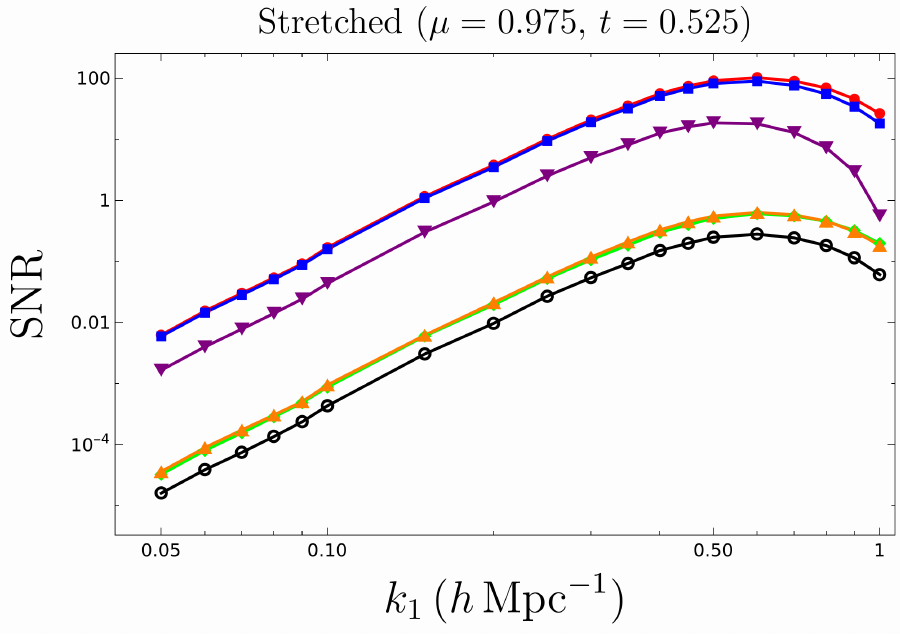}}
\subfloat[]{\includegraphics[width=0.33\textwidth]{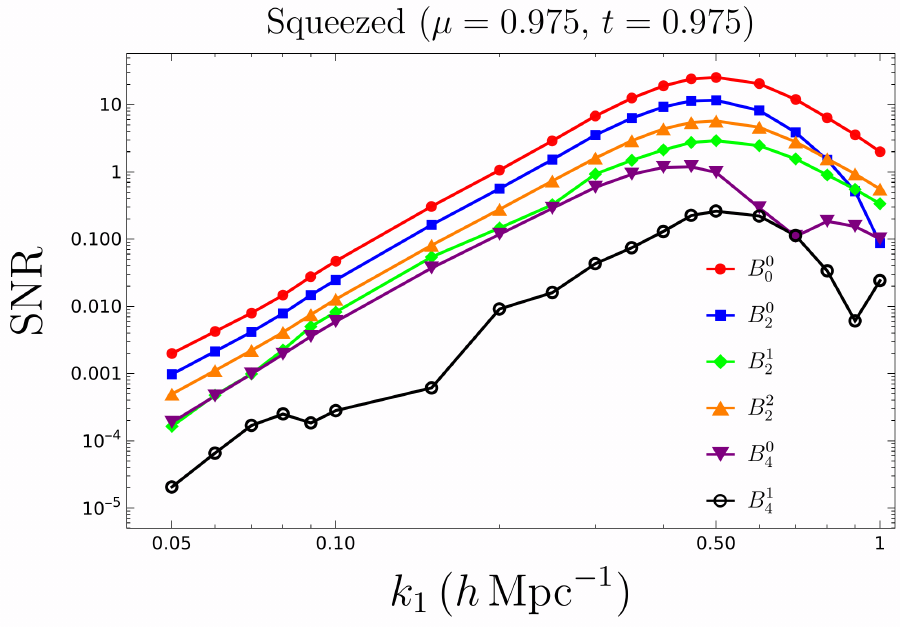}}
\caption[Scale dependence of the SNR of redshift-space HI bispectrum multipoles for $|f_{R0}|=10^{-5}$ at $z=2$]{\it Scale dependence of the SNR of individual redshift-space HI\ bispectrum multipoles as a function of the largest triangle side $k_1$, evaluated at fixed redshift $z=2$ for HS-$f(R)$ with $|f_{R0}|=10^{-5}$. In all cases, the detectable signal is dominated by the lowest multipoles, with higher-order modes increasingly noise-dominated. The SNR turns over at high $k_1$ once thermal noise and FoG suppression become significant.}
\label{fig:ch6_snr_k1_multipoles}
\end{figure*}
Fig.~\ref{fig:ch6_snr_k1_multipoles} complements this picture by illustrating, at fixed $z=2$, the scale dependence of the SNR for individual multipoles up to $L=4$ (with $m\le 1$) for equilateral, stretched, and squeezed configurations. In the equilateral case, the SNR is dominated by the lowest-order multipoles, with the monopole $B_0^0$ and the quadrupole $B_2^2$ providing the largest contributions and peaking at $k_1\simeq 0.4$--$0.6\,h\,{\rm Mpc}^{-1}$. In the stretched case, the SNR is enhanced across multipoles by nearly an order of magnitude; the quadrupole becomes comparable to the monopole, and even $B_4^0$ attains appreciable SNR at larger $k_1$. For squeezed triangles, the SNR of all multipoles increases with $k_1$ up to $k_1\simeq 0.7$--$0.8\,h\,{\rm Mpc}^{-1}$, beyond which thermal noise dominates.

% Taken together, these results show that the most detectable HS-$f(R)$ signatures in the post-reionization 21-cm bispectrum are carried by the lowest multipoles (primarily $L=0,2$ with $m=0$), and by triangle configurations close to the squeezed or stretched limits. The highest sensitivity is achieved at intermediate scales, $k_1\simeq 0.4$--$0.8\,h\,{\rm Mpc}^{-1}$, and at redshifts $z\simeq 1$--$2$, where the MG-induced signal is large while thermal noise remains subdominant. Higher-order multipoles are increasingly noise dominated, and equilateral configurations contribute comparatively little, reflecting the combined effects of \texttt{SKA1-Mid} thermal noise, redshift-space anisotropies, and the scale-dependent growth characteristic of $f(R)$ gravity.

% ------------------------------------------------------------------
%%%%%%%%%%%%%%%%%%%%%%%%%%%%%%%%%%%%%%%%%%%%%%%%%%%%%%%%%%%%%%%%%%%%%%%
\section{Chapter Summary and Outlook}
\label{sec:ch6_conclusion}
%%%%%%%%%%%%%%%%%%%%%%%%%%%%%%%%%%%%%%%%%%%%%%%%%%%%%%%%%%%%%%%%%%%%%%%
We have presented a detailed analysis of the redshift-space HI bispectrum multipoles in the post-reionization era, with the  goal of (i) characterizing the anisotropic, non-linear HI\ clustering signal in redshift space, and (ii) assessing its potential as a probe of departures from General Relativity. Within a tree-level perturbative framework, we modeled the HI\ bispectrum in $\Lambda$CDM including local quadratic bias, Kaiser redshift-space distortions, and a phenomenological Fingers-of-God (FoG) damping. We then extended the same formalism to Hu--Sawicki $f(R)$ gravity by consistently utilizing the scale-dependent linear growth and the modified second-order perturbation kernels from the previous chapters. To connect theory with observations, we quantified detectability using a full bispectrum covariance model that includes both cosmic variance and thermal noise appropriate for a {SKA1-Mid}-like survey.

Our $\Lambda$CDM results show that redshift-space distortions substantially enhance the bispectrum relative to real space and imprint a rich angular dependence that is efficiently captured by a spherical-harmonic multipole decomposition. The signal is dominated by the lowest-order multipoles, particularly the monopole and quadrupole, which retain large amplitudes across a broad region of triangle configuration space. These modes are most prominent for nearly linear, stretched, and squeezed configurations, where coherent line-of-sight velocities maximize the anisotropic mode-coupling. Higher-order multipoles exhibit increasingly intricate angular patterns, but their amplitudes are strongly suppressed and their covariance increases rapidly, rendering them subdominant for practical detection with {SKA1-Mid}-level sensitivity.

In Hu--Sawicki $f(R)$ gravity, we find coherent, configuration-dependent departures from $\Lambda$CDM in the bispectrum multipoles at the percent level. The most robust signatures appear in the monopole and quadrupole components, with the largest leverage coming from squeezed and stretched configurations that preferentially couple long- and short-wavelength modes. Although some higher-order multipoles can show larger \emph{fractional} deviations, their larger variance prevents these deviations from translating into comparable observational significance once the full covariance is taken into account.

A key outcome of our signal-to-noise forecasts is that the modified-gravity sensitivity peaks on intermediate to small (quasi-linear) scales, \(k_{1}\sim 0.4\)–\(0.8\,h\,\mathrm{Mpc}^{-1}\), and at redshifts \(z\sim 1\)–\(2\). This behavior is physically expected from the competition between cosmic variance at low \(k\), thermal noise and FoG suppression at high \(k\), and the fact that modified-gravity effects are imprinted most strongly through scale-dependent growth and non-linear mode coupling. Importantly, this scale preference also strengthens the observational relevance of bispectrum-based tests: the largest-scale (small-\(k\)) modes are notoriously difficult to recover in 21-cm analyses because foreground mitigation and instrumental systematics preferentially contaminate or remove low-\(k_{\parallel}\) and ultra-large-scale modes. In contrast, recent progress with current-generation instruments indicates that quasi-linear scales are increasingly accessible, making the regime where our bispectrum multipoles have the highest forecast SNR particularly timely for near-future surveys.

\begin{savequote}[8cm]
  I do not know what I may appear to the world, but to myself I seem to have been only like a boy playing on the sea-shore... whilst the great ocean of truth lay all undiscovered before me.
  \qauthor{--- Isaac Newton}
\end{savequote}

\chapter{Conclusions and Future Perspectives} \label{chap:conclusions}
\minitoc

This thesis has investigated the imprints of neutrino physics and modifications to gravity on the large-scale structure of the Universe, employing a complementary suite of observational probes --- from analytic two-fluid perturbation theory to higher-order statistics such as the bispectrum in both galaxy redshift surveys and 21-cm intensity maps. 

To do this, the research focused on a few key questions:
\textcolor{black!70}{\textbf{\textit{How do massive neutrinos drive the evolution of matter density and velocity perturbations across dynamical dark energy backgrounds?}}}
\textcolor{black!80}{\textbf{\textit{What are the morphological imprints of delayed neutrino free-streaming on large scale structure observables, particularly arising from beyond Standard Model interactions in the early universe?}}}
\textcolor{black!90}{\textbf{\textit{How robust are post-reionization observables, particularly 21-cm intensity mapping and the Lyman-$\alpha$ forest, to probe these interactions against instrumental systematic?}}}
\textcolor{black!100}{\textbf{\textit{And finally, whether anisotropic bispectrum in redshift space can be used to disentangle the effects of neutrino mass and modified gravity?}}}
% How do massive neutrinos drive the evolution of matter density and velocity perturbations across dynamical dark energy backgrounds? What are the morphological imprints of delayed neutrino free-streaming on large scale structure observables, particularly arising from beyond Standard Model interactions in the early universe? How robust are post-reionization observables, particularly 21-cm intensity mapping and the Lyman-$\alpha$ forest, to probe these interactions against instrumental systematic?   
% And finally, whether anisotropic bispectrum in redshift space can be used to disentangle the effects of neutrino mass and modified gravity?

Taken together, these answers provide a comprehensive and physically rigorous understanding of the neutrino and gravity sectors, as revealed by the large-scale structure of the Universe.

%%%%%%%%%%%%%%%%%%%%%%%%%%%%%%%%%%%%%%%%%%%%%%%%%%%%%%%%%%%%%%%%%%%%%%%%%%%%%%%%%%%%%%%%
\section{ Summary of Main Results}
%%%%%%%%%%%%%%%%%%%%%%%%%%%%%%%%%%%%%%%%%%%%%%%%%%%%%%%%%%%%%%%%%%%%%%%%%%%%%%%%%%%%%%%%
%%%%%%%%%%%%%%%%%%%%%%%%%%%%%%%%%%%%%%%%%%%%%%%%%%%%%%%%%%%%%%%%%%%%%%%%%%%%%%%%%%%%%%%%
\subsection{ Analytic Fluid Formulations with Massive Neutrinos}
%%%%%%%%%%%%%%%%%%%%%%%%%%%%%%%%%%%%%%%%%%%%%%%%%%%%%%%%%%%%%%%%%%%%%%%%%%%%%%%%%%%%%%%%
Chapter~\ref{chap:two_fluid_neutrinos} established a rigorous two-fluid perturbation theory framework for coupled cold dark matter and massive neutrinos, treating the neutrino mass fraction $f_\nu$ as a small expansion parameter. For that, we use a physically realistic, time-dependent free-streaming scale $k_{\text{FS}}(z)$ for the non-relativistic neutrino fluid. 
Two complementary solution methods were provided: an exact numerical approach ({Method 1}) and a fully closed-form analytical scheme ({Method 2}). Both were validated to better than $95\%$ accuracy against the full Boltzmann solver \texttt{CLASS} across a wide range of neutrino masses. A key result of this analysis is that the neutrino-mediated suppression of the matter power spectrum saturates at the well-known level of $\sim 8f_\nu$ for $k \gg k_{\text{FS}} \sim 0.05 \, h \, \text{Mpc}^{-1}$, but the analytic framework developed here provides the explicit perturbative kernels needed for systematic extensions to mildly non-linear scales.

The analysis was further extended beyond the standard $\Lambda$CDM background to a broad class of dynamical dark energy parametrizations, including the constant-equation-of-state $w$CDM model and the widely used CPL and JBP parametrizations. One can similarly obtain the analytic expressions for the density and velocity perturbations of neutrinos in different background cosmology. An important finding of our analysis is that, for the {Planck+BAO} upper bound of $\Sigma m_\nu = 0.12 \text{ eV}$, the neutrino-induced suppression of the matter power spectrum differs between $\Lambda$CDM and all considered DE backgrounds only at the sub-percent level. These differences lie well within the $1\sigma$ uncertainty of a joint Planck and BOSS-like survey analysis. These results demonstrate that the two-fluid framework provides a reliable and practical tool for modeling the neutrino sector, even when exploring beyond-$\Lambda$CDM cosmologies. As a result, the linear-theory kernels derived in this chapter are validated for future use in mildly non-linear perturbation theory.

%%%%%%%%%%%%%%%%%%%%%%%%%%%%%%%%%%%%%%%%%%%%%%%%%%%%%%%%%%%%%%%%%%%%%%%%%%%%%%%%%%%%%%%%
\subsection{Non-Standard Interactions from Galaxy Surveys}
%%%%%%%%%%%%%%%%%%%%%%%%%%%%%%%%%%%%%%%%%%%%%%%%%%%%%%%%%%%%%%%%%%%%%%%%%%%%%%%%%%%%%%%%
Chapter~\ref{chap:neutrino_interactions} moved beyond the free-streaming paradigm to investigate early-universe neutrino interactions, in which delayed decoupling modifies the suppression of the matter power spectrum in a characteristic, scale-dependent manner. Using a generic parametrization of the interaction rate through a power-law index $n_{\text{int}}$ and an interaction redshift $z_{\text{int}}$, and leveraging the 1-loop EFT of LSS to model galaxy power spectrum multipoles in mildly non-linear regime, constraints on the interaction parameter space were derived using the combination of {Planck TT,TE,EE + BAO} and the {BOSS DR12} full-shape galaxy power spectrum datasets.

The inclusion of full shape data substantially tightened the lower bounds on the free-streaming onset: $z_{\text{int}} > 7.93\times 10^3$, $1.28\times 10^5$, and $1.7\times 10^5$ for $n_{\text{int}} = 3$, $4$, and $5$, respectively, at $95\%$ C.L. --- improvements of roughly an order of magnitude over {Planck+BAO} alone for the higher interaction indices. Crucially, the galaxy full shape data also revealed that the moderately interacting (MI$_\nu$) mode with $n_{\text{int}} = 5$ lacks concordance when galaxy and CMB datasets are analysed jointly, excluding this scenario at high confidence and pointing toward an early onset of free-streaming even for this model.

Looking ahead, a combined Fisher matrix forecast and MCMC analysis demonstrated that {Euclid} galaxy clustering, jointly with {Planck} and {CMB-S4}, will constrain the free-streaming redshift up to $z_{\text{int}} \sim 10^6$
% --- probing interaction epochs deep into the radiation-dominated era 
--- while simultaneously reducing the uncertainty on the total neutrino mass to $\sigma(\Sigma m_\nu) \approx 0.02 \text{ eV}$. This represents a factor of several improvement over {Planck+CMB-S4} alone, and is sufficient to break the persistent $n_{\text{int}} = 3$ parameter degeneracy that remains in the current dataset.

%%%%%%%%%%%%%%%%%%%%%%%%%%%%%%%%%%%%%%%%%%%%%%%%%%%%%%%%%%%%%%%%%%%%%%%%%%%%%%%%%%%%%%%%
\subsection{ Multi-Tracer Probe of Neutrino Self-Interactions}
%%%%%%%%%%%%%%%%%%%%%%%%%%%%%%%%%%%%%%%%%%%%%%%%%%%%%%%%%%%%%%%%%%%%%%%%%%%%%%%%%%%%%%%%
Chapter~\ref{chap:lya_21cm} addresses the limitations of traditional galaxy redshift surveys to probe these neutrino interactions. The perturbative effective field theory expansion even breaks down at mildly non-linear scales ($k_{\text{max}} \approx 0.4 \, h\text{Mpc}^{-1}$) at redshift $z=0$. That necessitates to utilize alternative small-scale tracers at high redshifts, specifically, the Lyman-$\alpha$ forest and 21-cm intensity mapping in probing these BSM neutrino interactions. These complementary observables probe the matter power spectrum across scales of $k \sim 0.1 \text{--} 10 \, h\text{Mpc}^{-1}$ and redshifts of $z \sim 2 \text{--} 6$.
% successfully isolating the regime where the cosmological signatures of neutrino interactions are most pronounced. 
Furthermore, cross-correlating these probes naturally mitigates dominant systematic errors, as the two signals are measured by independent instruments via entirely different physical mechanisms.

To evaluate this, we performed a combined Fisher matrix forecast for the Lyman-$\alpha$ auto-spectrum, 21-cm auto-spectrum, and their cross-correlation in presence of neutrino self-interactions in the early universe. The analysis assumed specifications for a {DESI-like} instrument, {SKA1-Mid}, and {PUMA}, and explored two distinct interaction regimes. The first is the SI$_\nu$ mode around $\log_{10}(G_{\text{eff}}/\text{MeV}^{-2}) = -1.77$, where we show that cross-spectra can break the $A_s$--$G_{\text{eff}}$ degeneracy. The second is a MI$_\nu$ mode near $\log_{10}(G_{\text{eff}}/\text{MeV}^{-2}) = -5$.

The forecasts demonstrate significant improvements over CMB only analyses. In the SI$_\nu$ regime, the combination of {CMB-S4} and {PUMA} achieves $\sigma(\log_{10} G_{\text{eff}}) = 0.0026$ and $\sigma(M_{\nu}) = 0.003 \text{ eV}$. This represents roughly a factor of 12 improvement over using {CMB-S4} alone, more than enough to distinguish the neutrino mass in SI$_\nu$ mode from the normal hierarchy minimum. The MI$_\nu$ mode on the other hand, yields even more compelling results. {PUMA} stands out as a particularly promising near-future instrument, capable of constraining $\log_{10} G_{\text{eff}}$ to a precision of $\sigma=0.043$--roughly $83$-times improvement over {CMB-S4} analysis alone. These results establish that combining post-reionization 21-cm intensity mapping with the Lyman-$\alpha$ forest provides a highly sensitive, and CMB-independent diagnostic window into beyond-Standard-Model neutrino physics.

\sou{It should be stressed that these numbers are Fisher-matrix forecasts and therefore represent the best achievable (Cram\'er--Rao) uncertainties under a set of idealised assumptions: (i)~a Gaussian likelihood expanded around a specific fiducial model (Table~\ref{tab:fiducial_params}), so that the quoted errors depend on the assumed fiducial values of $G_{\rm eff}$, $M_\nu$, $A_s$ and $n_s$; (ii)~an optimistic, foreground-free treatment of the 21-cm signal with purely Gaussian (thermal, shot and aliasing) noise and no residual instrumental systematics; (iii)~tracer bias and nuisance parameters of the Lyman-$\alpha$ forest and the 21-cm field held fixed at their fiducial values rather than marginalised over; (iv)~Gaussian, diagonal covariances and statistical independence of the CMB and post-reionization data sets; and (v)~a theoretical model
of the power spectra that is assumed to be exact up to the maximum wavenumber used. Relaxing any of these---in particular marginalising over astrophysical nuisance parameters, removing foreground-contaminated modes, or adopting a more conservative $k_{\max}$---will degrade the constraints. The values $\sigma(\log_{10}G_{\rm eff})=0.0026$ and $\sigma(M_\nu)=0.003$~eV should therefore be read as optimistic lower bounds that indicate the potential of the multi-tracer approach, rather than as predictions of the precision of a real analysis.}
%%%%%%%%%%%%%%%%%%%%%%%%%%%%%%%%%%%%%%%%%%%%%%%%%%%%%%%%%%%%%%%%%%%%%%%%%%%%%%%%%%%%%%%%
\subsection{ Bispectrum Multipoles in Redshift Space}
%%%%%%%%%%%%%%%%%%%%%%%%%%%%%%%%%%%%%%%%%%%%%%%%%%%%%%%%%%%%%%%%%%%%%%%%%%%%%%%%%%%%%%%%
In Chapter~\ref{chap:bispectrum_multipoles}, we show how redshift-space distortions significantly enhance the bispectrum signatures of both massive neutrinos and $f(R)$ gravity making  them detectable by Stage-IV surveys, even at tree level. Assuming a baseline total neutrino mass of $\Sigma m_\nu = 0.12\,\mathrm{eV}$, the $Q_0^0$, $Q_2^0$, and $Q_4^0$ multipoles turn out to be the most sensitive. In the lower multipoles, we obtain deviations of about $1.4\%$ and over $2\%$ in the higher ones---especially for linear triangle configurations near the squeezed limit, compared to the $\Lambda\mathrm{CDM}$ model

On the other hand, in  $f(R)$ gravity model with $|f_{R0}| = 10^{-5}$, the monopole ($B_0^0$) and quadrupole ($B_2^0$) carry the clearest signals. At $z = 0.7$, these deviations  from standard models reach  to roughly $2\%$ and $8\%$, respectively, while higher multipoles can deviate over $10\%$ for certain triangle shapes. 
% \sout{Fisher matrix forecasts based on {Euclid}'s sensitivity suggest that the monopole alone can detect neutrino masses with a significance of over $5\sigma$.}
\sou{Signal-to-noise forecasts based on Euclid's sensitivity suggest that the monopole alone can detect the effect of a non-zero sum of neutrino masses, $\sum m_\nu = 0.12$~eV, relative to the massless case, with a significance of over $5\sigma$.}
For the same $|f_{R0}| = 10^{-5}$ value in $f(R)$ gravity, the monopole and quadrupole predict high signal-to-noise ratios of about $30$ and $15$.

Building on this, Chapter~\ref{chap:21cm_bispectrum_gravity} applies this framework to 21-cm intensity mapping during the post-reionization era. By taking advantage of the massive cosmological volumes covered by {SKA1-Mid} between redshift $z \sim 0.3\text{--}3.05$, we found that sensitivity to modified gravity is strongest on quasi-linear scales ($k_1 \sim 0.4\text{--}0.8 \, h\,\mathrm{Mpc}^{-1}$) around $z \sim 1\text{--}2$. Conveniently, this regime is also much less affected by foreground contamination than larger scales.

Ultimately, these two chapters highlight how bispectrum multipole decomposition is an effective tool for studying neutrino masses and modified gravity. More importantly, it offers a realistic way to finally break the parameter degeneracy between the two as well.

%%%%%%%%%%%%%%%%%%%%%%%%%%%%%%%%%%%%%%%%%%%%%%%%%%%%%%%%%%%%%%%%%%%%%%%%%%%%%%%%%%%%%%%%
\section{ Future Directions}
%%%%%%%%%%%%%%%%%%%%%%%%%%%%%%%%%%%%%%%%%%%%%%%%%%%%%%%%%%%%%%%%%%%%%%%%%%%%%%%%%%%%%%%%
The work presented here lays the groundwork for a few exciting follow-up projects. The first step is to push our theoretical models into the deeply non-linear regime using N-body simulations. The second is to start leveraging the cross-bispectra between different observational tracers. And third, we can bring in modern machine learning and simulation-based inference (SBI) to tackle the non-Gaussian covariance matrices that inevitably show up when working with higher-order statistics. We can generalize these bispectrum frameworks to encompass the broader Effective Field Theory of Dark Energy (EFT of DE). \sou{Finally, cosmological probes of the neutrino sector are complementary to the laboratory programme: cosmology measures $\sum m_\nu$ and the free-streaming history, whereas oscillation experiments (JUNO, DUNE, Hyper-Kamiokande) determine the mass ordering and mixing parameters, and $\beta$-decay and neutrinoless double-beta-decay experiments probe the effective masses $m_\beta$ and $m_{\beta\beta}$. A joint interpretation of these data sets, including possible non-standard interactions that relax the cosmological mass bound, is an important direction for future work.}

%%%%%%%%%%%%%%%%%%%%%%%%%%%%%%%%%%%%%%%%%%%%%%%%%%%%%%%%%%%%%%%%%%%%%%%%%%%%%%%%%%%%%%%%
\subsection{N-body Simulations}
%%%%%%%%%%%%%%%%%%%%%%%%%%%%%%%%%%%%%%%%%%%%%%%%%%%%%%%%%%%%%%%%%%%%%%%%%%%%%%%%%%%%%%%%
The analyses in this thesis have primarily focused on the linear and mildly non-linear regimes, where perturbation theory and EFT expansions remain largely reliable.

% While this approach is well-suited for current data, the incredible sensitivity of upcoming surveys
% % ---such as Euclid's photometric channel, DESI, and the Square Kilometre Array (SKA)---
% will soon push precision cosmology deep into the non-linear regime. To keep up with this data, the tree-level and one-loop frameworks utilized here will need to be expanded.

% For the work presented in Chapters~\ref{chap:two_fluid_neutrinos}, \ref{chap:neutrino_interactions} and \ref{chap:lya_21cm}, a natural next step is to incorporate the linear kernels from the two-fluid framework into a systematic one-loop or EFT expansion. Because the two-fluid linear solutions derived in Chapter 2 match CLASS to better than 95\% accuracy, they are ideal analytic inputs for this task. Moving forward, $N$-body simulations featuring massive neutrinos can be used to validate these perturbation theory predictions at smaller scales and to calibrate the necessary EFT parameters.
On the modified gravity sector, a systematic one-loop study of the Hu--Sawicki $f(R)$ bispectrum in redshift space is still missing. Chapter~\ref{chap:bispectrum_multipoles} laid the groundwork at tree level and highlighted the power of higher multipoles, but extending this to a full one-loop treatment would be a major leap forward. By cross-validating these new calculations against existing $N$-body simulations (like the \texttt{ELEPHANT}~\cite{Bose:2016wms}, \texttt{ECOSMOG}~\cite{Li:2011vk} or \texttt{MG-GLAM}~\cite{Hernandez-Aguayo:2021kuh} suites), we could extract robust constraints from real data. A key priority here will be building a complete EFT model that properly captures the scale-dependent screening mechanism.

Finally, there is room to refine the HI bias model used in Chapters~\ref{chap:lya_21cm} and \ref{chap:21cm_bispectrum_gravity}. Because it was calibrated against hydrodynamical simulations at $z \leq 6$, it might underestimate the contributions of low-mass halos at earlier times. Running dedicated hydrodynamical simulations (using codes like \texttt{GADGET-4}~\cite{Springel:2020plp}, \texttt{SIMBA}~\cite{Dong:2025viq}, or \texttt{IllustrisTNG}~\cite{Nelson:2018uso}) with including neutrino self-interactions and modified gravity would provide the exact calibration data needed. This would allow us to push our bispectrum forecasts into the deeply non-linear regime across {SKA-Mid}'s entire redshift range.

%%%%%%%%%%%%%%%%%%%%%%%%%%%%%%%%%%%%%%%%%%%%%%%%%%%%%%%%%%%%%%%%%%%%%%%%%%%%%%%%%%%%%%%%
\subsection{EFT of DE in Galaxy Bispectrum Multipoles}
%%%%%%%%%%%%%%%%%%%%%%%%%%%%%%%%%%%%%%%%%%%%%%%%%%%%%%%%%%%%%%%%%%%%%%%%%%%%%%%%%%%%%%%%
While Chapters~\ref{chap:bispectrum_multipoles} and \ref{chap:21cm_bispectrum_gravity} established a bispectrum formalism for the specific case of Hu--Sawicki $f(R)$ gravity, a compelling extension is to generalize this framework to the broader Effective Field Theory of Dark Energy (EFT of DE)~\cite{Cusin:2017wjg,Cusin:2017mzw}. In the EFT of DE, modifications to gravity are parameterized via time-dependent functions (e.g., $\alpha_{M}$, $\alpha_{B}$) and characteristic mass scales. However, computing large-scale structure kernels within this general framework is notoriously challenging. Because the linear growth function and scalar-field effective mass introduce distinct length scales, the second-order perturbative kernels ($F_{2}$ and $G_{2}$) become explicitly scale-dependent, rendering exact computations within standard MCMC inference pipelines computationally prohibitive.

% To overcome this, a major future objective is to formulate a fast, theoretically consistent framework for the redshift-space galaxy bispectrum by extending the \textit{fk}-Perturbation Theory (fkPT) approximation~\cite{Aviles:2023fqx,Rodriguez-Meza:2023rga} to the three-point level. This hybrid approach retains the exact scale-dependent linear physics while approximating the complex, time-dependent non-linear coupling functions by their large-scale limits. Crucially, this requires a systematic extension of standard RSD modeling to incorporate EFT-induced modifications to the velocity field, alongside a consistent treatment of Eulerian galaxy bias ($b_{1}$, $b_{2}$, $b_{s^{2}}$).

The derived kernels can be incorporated into an optimized numerical module and validated against exact analytical solutions within well-established subclasses, including Horndeski theory~\cite{Frusciante:2019xia,Gubitosi:2012hu} and EFT-based $N$-body frameworks such as \texttt{COLA}~\cite{Bartlett:2024cra}. This validation step is essential before carrying out a systematic multipole analysis of the bispectrum monopole, quadrupole, and hexadecapole ($B_0$, $B_2$, $B_4$) in redshift space --- the very observables targeted by upcoming Stage-IV spectroscopic surveys like {DESI} and {Euclid}. Beyond mere validation, this framework offers a controlled theoretical setting in which the distinctive signatures of generalized dark energy operators can be systematically isolated from standard $\Lambda$CDM contributions. 

% Ultimately, implementing these derived kernels into an optimized module---and validating them against exact solutions for subclasses like Horndeski theory~\cite{Frusciante:2019xia,Gubitosi:2012hu} and EFT $N$-body simulations such as COLA~\cite{Bartlett:2024cra}---will enable rigorous multipole analysis ($B_{0}$, $B_{2}$, $B_{4}$) for upcoming Stage-IV surveys like {DESI} and {Euclid}. This pipeline will be instrumental in disentangling the complex kinematic effects of generalized dark energy operators from standard $\Lambda$CDM dynamics, providing the necessary leverage to break the persistent cosmological degeneracies between massive neutrinos and modified gravity.

%%%%%%%%%%%%%%%%%%%%%%%%%%%%%%%%%%%%%%%%%%%%%%%%%%%%%%%%%%%%%%%%%%%%%%%%%%%%%%%%%%%%%%%%
\subsection{Cross-Spectra Analysis with LIM and Galaxy Surveys}
%%%%%%%%%%%%%%%%%%%%%%%%%%%%%%%%%%%%%%%%%%%%%%%%%%%%%%%%%%%%%%%%%%%%%%%%%%%%%%%%%%%%%%%%
Multi-tracer analysis is one of the most promising observational strategies for the coming decade, as it naturally cancels cosmic variance and breaks parameter degeneracies. While its power at the two-point level is well-established, the extension to the three-point level---specifically, cross-bispectra between intensity maps and discrete galaxy catalogs---remains largely unexplored.

% The cross-bispectrum encodes fundamentally different physical information than auto-statistics. For massive neutrinos, the mixed second-order bias kernels help break the persistent degeneracy between the neutrino mass fraction $f_\nu$ and large-scale bias parameters. For modified gravity, the cross-bispectrum offers a direct, cosmic-variance-free test of scale-dependent growth. 

A compelling next step will be to compute the cross-bispectrum multipoles between {Euclid}'s spectroscopic survey and {SKA-Mid} 21-cm intensity maps. Given their large expected sky overlap in the $z \sim 0.7\text{--}2$ window, this joint analysis would provide an unprecedented test of both modified gravity and neutrino masses. Additionally, extending the post-reionization 21-cm and Lyman-$\alpha$ cross-correlation to the bispectrum level would provide advantage on neutrino self-interactions, exploiting distinct triangle configurations to isolate the moderately interacting mode at small scales.

%%%%%%%%%%%%%%%%%%%%%%%%%%%%%%%%%%%%%%%%%%%%%%%%%%%%%%%%%%%%%%%%%%%%%%%%%%%%%%%%%%%%%%%%
\subsection{ML Approach and Simulation-Based Inference}
%%%%%%%%%%%%%%%%%%%%%%%%%%%%%%%%%%%%%%%%%%%%%%%%%%%%%%%%%%%%%%%%%%%%%%%%%%%%%%%%%%%%%%%%
A key limitation of standard Fisher and MCMC forecasts is the assumption of a Gaussian covariance matrix for the bispectrum. In reality, bispectrum covariance is intrinsically non-Gaussian, depending on the trispectrum at quasi-linear scales.
% Approximating it as Gaussian can underestimate the true errors by up to $50\%$, which directly impacts parameter constraints.

Simulation-based inference (SBI)---or likelihood-free inference---offers a principled way around this. By training a neural network on a large ensemble of simulations, we can learn the direct mapping from our data vector (the bispectrum multipoles) to the cosmological posterior, completely bypassing the need for an explicit covariance matrix. A high-impact application would be to train an SBI network on a suite of $N$-body simulations that simultaneously varies the neutrino mass ($\Sigma m_\nu$), the interaction coupling ($G_{\text{eff}}$), and the $f(R)$ gravity parameter ($f_{R0}$). By capturing the characteristic scale-dependent features of each effect alongside realistic survey systematics, this network could generate a robust joint posterior directly from the observed multipoles.

Looking even further ahead, field-level inference offers the ultimate route to extracting cosmological information. Instead of relying on summary statistics, these methods use a differentiable forward model to compare the entire three-dimensional density field directly to the data. The analytic two-fluid kernels and tree-level bispectrum frameworks developed here are exactly the kind of robust theoretical inputs that future field-level inference pipelines will require.
 
%% APPENDICES %% 
\startappendices
\appendix
\begin{appendices}
%%%%%%%%%%%%%%%%%%%%%%%%%%%%%%%%%%%%%%%%%%%%%%%%%%%%%%%%%
%% APPENDIX FOR CHAPTER 3
%%%%%%%%%%%%%%%%%%%%%%%%%%%%%%%%%%%%%%%%%%%%%%%%%%%%%%%%%

% \chapter{Appendix for Chapter \ref{chap:neutrino_interactions}}
\chapter{Full Posterior Distributions for Interacting Neutrinos}
\label{app:chap3_neutrino_interactions}

%%%%%%%%%%%%%%%%%%%%%%%%%%%%%%%%%%%%%%%%%%%%%%%%%%%%%%%%%%%%%%%%%%%%%%%%%
% \begin{subappendices}
%%%%%%%%%%%%%%%%%%%%%%%%%%%%%%%%%%%%%%%%%%%%%%%%%%%%%%%%%%%%%%%%%%%%%%%%%

\section{Posterior distributions for all parameters: full shape galaxy spectra}
\label{sec:ch3_appendix_a}

Building upon the analysis established in Chapter~\ref{chap:neutrino_interactions}, this appendix provides the comprehensive posterior probability distributions for all the cosmological and model parameters. While Sec.~\ref{sec:ch3_results_analysis} primarily highlighted the constraints on the interaction redshift ($z_{\rm int}$) and the sum of neutrino masses ($\sum m_\nu$), the following figures reveal the correlations in the multi-dimensional parameter space. 

Specifically, Figs.~\ref{fig:2d_posterior_nint3}, \ref{fig:2d_posterior_nint4}, and \ref{fig:2d_posterior_nint5} illustrate the 1D and 2D marginalized posteriors for the interaction scenarios $n_{\rm int}=3,\, 4,$ and $5$, respectively. In each plot, the blue contours represent the constraints derived from the baseline {Planck+BAO} datasets, while the red contours demonstrate the impact of incorporating the {BOSS DR12} FS  galaxy power spectra. As it is evident in these contours, the inclusion of FS data systematically tightens the lower bounds on $z_{\rm int}$ across all interaction models, while simultaneously inducing relaxation in the constraints on the total neutrino mass. Furthermore, the 2D contour plots clearly depict the model-specific parameter degeneracies, most notably the pronounced correlations between $A_s$, $n_s$, and $z_{\rm int}$ observed in the $n_{\rm int}=3$ scenario (Fig.~\ref{fig:2d_posterior_nint3}).

\begin{figure}[hbt!]
    \centering
    \includegraphics[width=\textwidth]{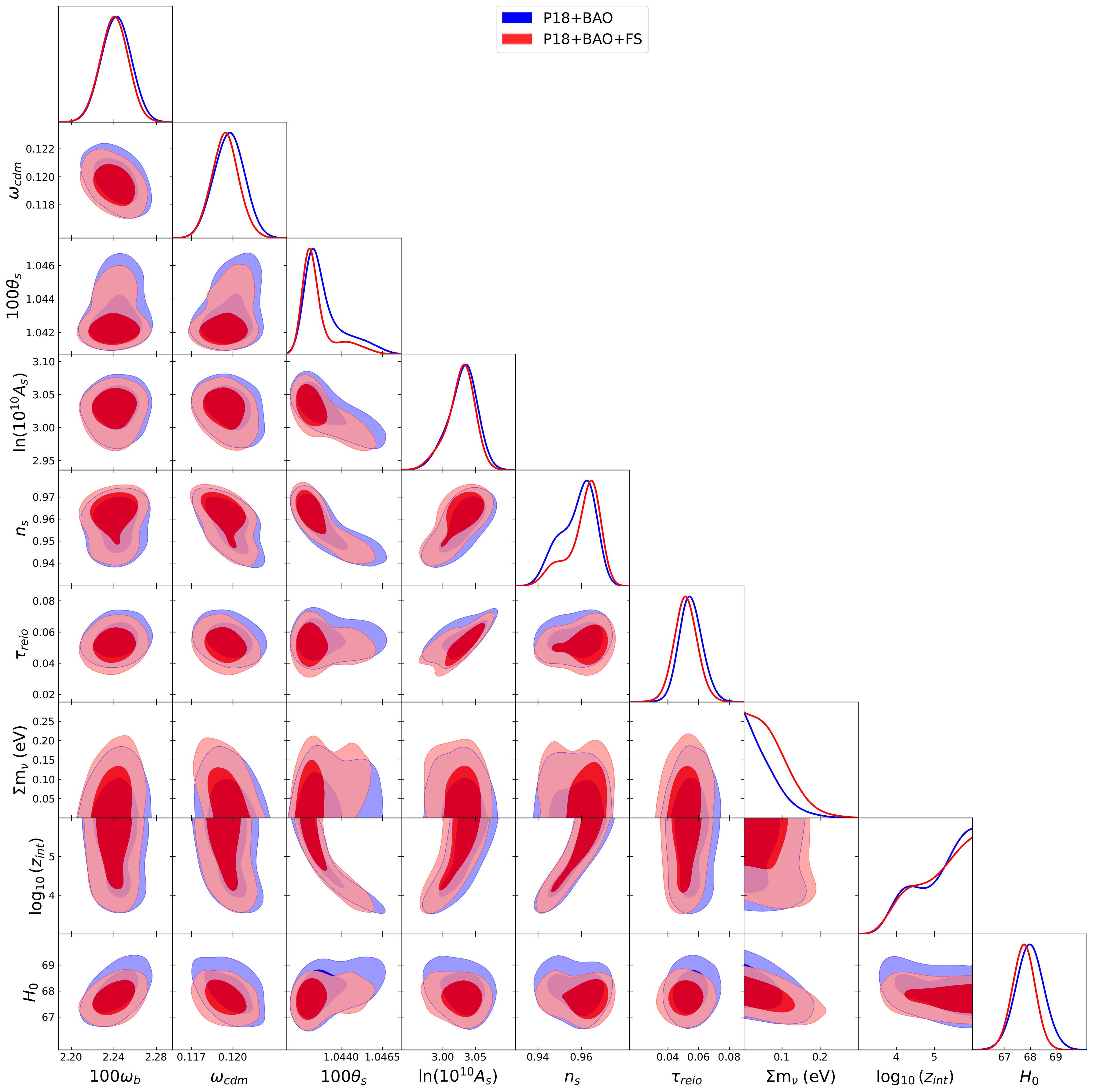}
    \caption[Full posterior distribution for the $n_{\rm int}=3$ model using Planck, BAO and FS datasets]{\it Full 1D and 2D marginalized posterior distributions for the baseline $\Lambda$CDM + $\sum m_\nu$ + $z_{\rm int}$ parameters, assuming a neutrino interaction model with $n_{\rm int}=3$. The contours illustrate the constraining power of the \textbf{Planck+BAO} dataset (blue) compared to the combined \textbf{Planck+BAO+FS} datasets (red). Contours denote the \textbf{68\% and 95\% C.L.}}
    \label{fig:2d_posterior_nint3}
\end{figure}
% \FloatBarrier

\begin{figure}[hbt!]
    \centering
    \includegraphics[width=\textwidth]{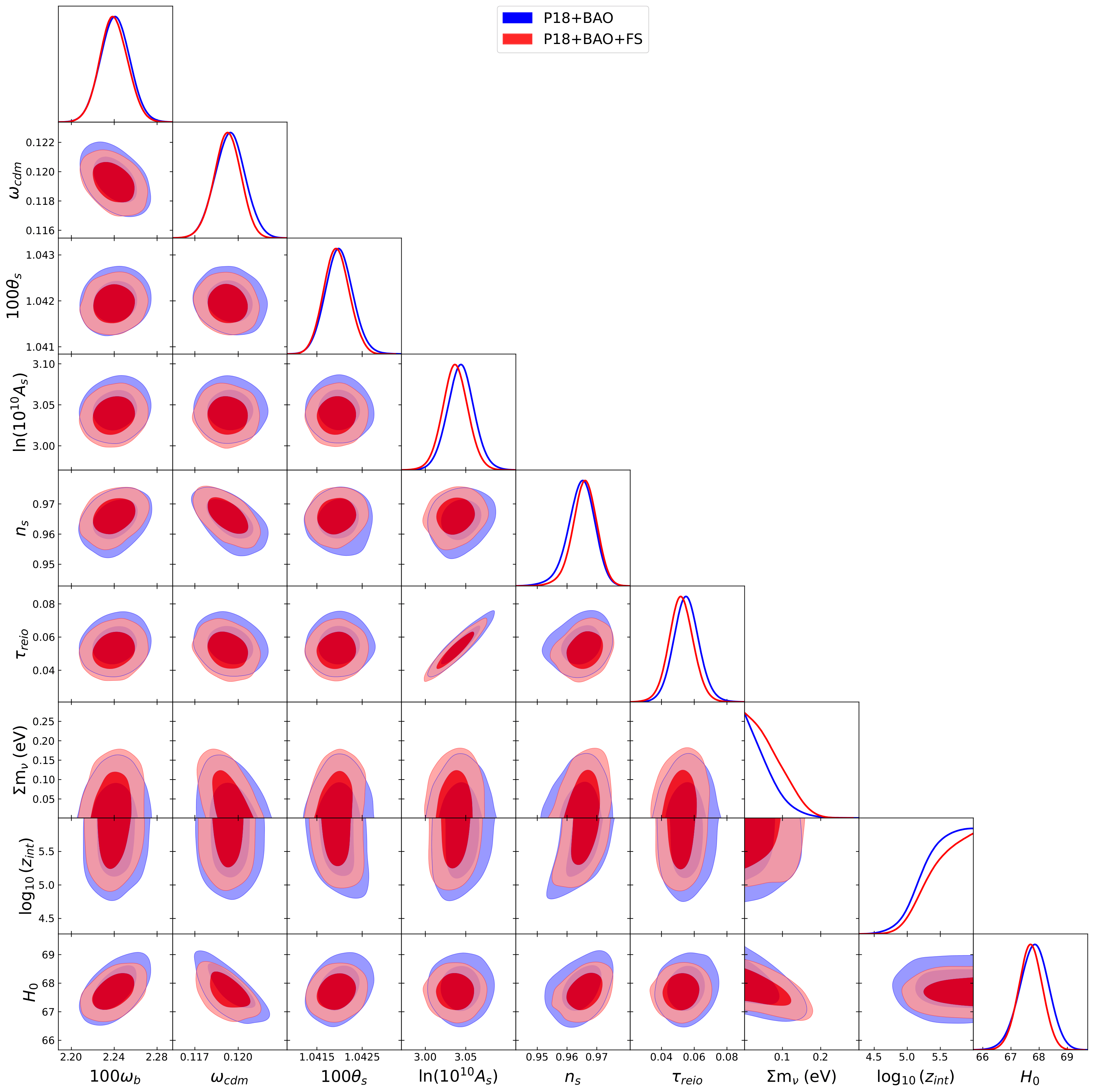}
    \caption[Full posterior distribution for the $n_{\rm int}=4$ model using Planck, BAO and FS datasets]{\it Full 1D and 2D marginalized posterior distributions for the baseline $\Lambda$CDM + $\sum m_\nu$ + $z_{\rm int}$ parameters, assuming a neutrino interaction model with $n_{\rm int}=4$. The contours illustrate the constraining power of the \textbf{Planck+BAO} dataset (blue) compared to the combined \textbf{Planck+BAO+FS} datasets (red). Contours denote the \textbf{68\% and 95\% C.L.}}
    \label{fig:2d_posterior_nint4}
\end{figure}
% \FloatBarrier

\begin{figure}[hbt!]
    \centering
    \includegraphics[width=\textwidth]{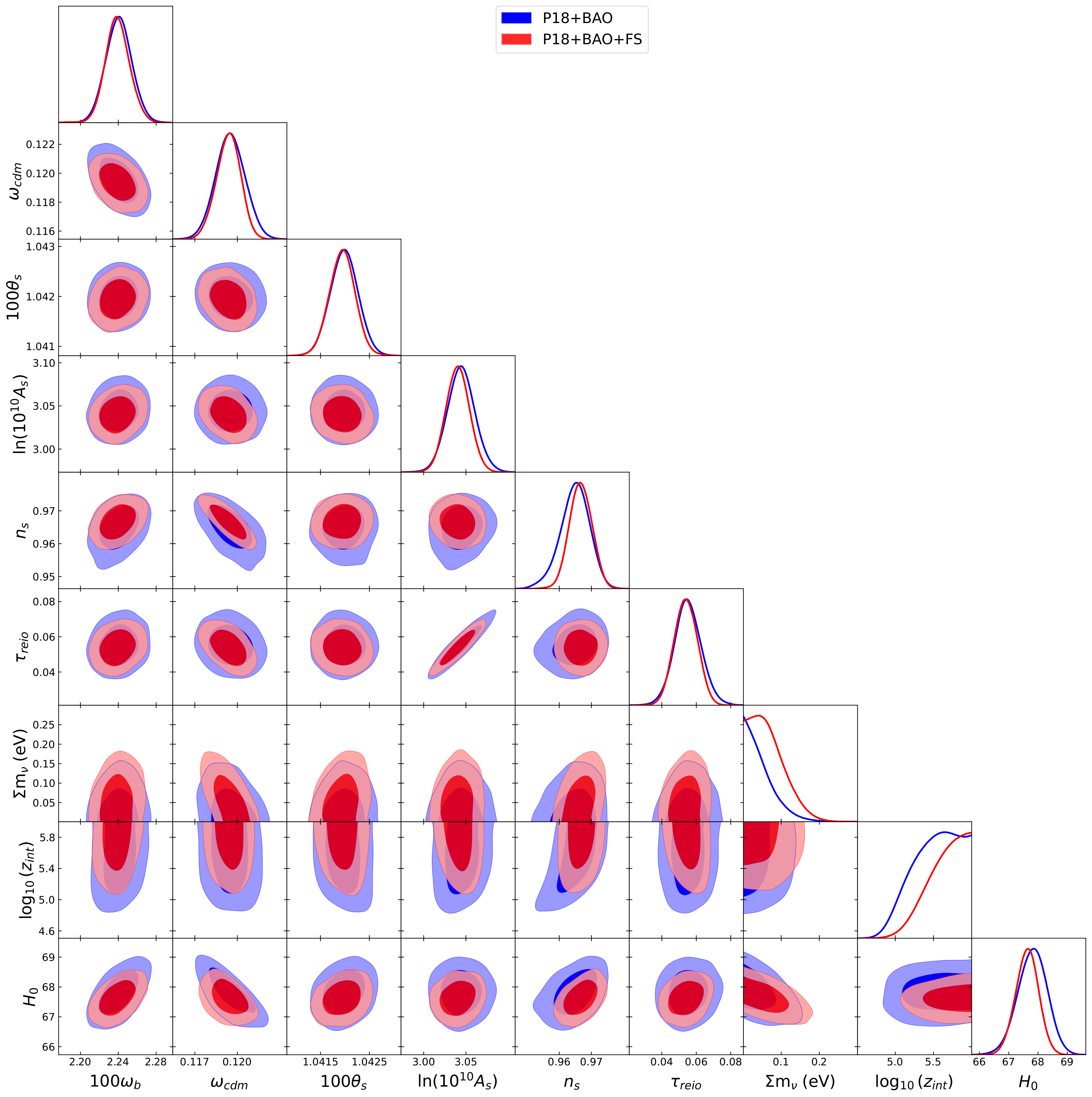}
    \caption[Full posterior distribution for the $n_{\rm int}=5$ model using Planck, BAO and FS datasets]{\it Full 1D and 2D marginalized posterior distributions for the baseline $\Lambda$CDM + $\sum m_\nu$ + $z_{\rm int}$ parameters, assuming a neutrino interaction model with $n_{\rm int}=5$. The contours illustrate the constraining power of the \textbf{Planck+BAO} dataset (blue) compared to the combined \textbf{Planck+BAO+FS} datasets (red). Contours denote the \textbf{68\% and 95\% C.L.}}
    \label{fig:2d_posterior_nint5}
\end{figure}
% \FloatBarrier

% ------------------------------------------------------------------
% ------------------------------------------------------------------

\section{Posterior distributions for all parameters: Forecast Analysis}
\label{sec:ch3_appendix_b}

Complementing the forecast methodology detailed in Sec.~\ref{sec:ch3_forecast}, we present the full posterior probability distributions demonstrating the anticipated sensitivity of combined future CMB and LSS missions. 

For the forecast analysis, the mock datasets are generated with a fiducial cosmology based on the standard six $\Lambda$CDM parameters ($\omega_b, \, \omega_{\rm cdm},\, 100 \theta_{s}, \ln(10^{10}A_s),\, n_{s},\, \tau_{\rm reio}$) along with $\sum m_\nu$. Specifically, the fiducial parameter values are taken to be: $\omega_b=0.022377$, $\omega_{\rm cdm}=0.1201$, $100 \theta_{s}=1.0411$, $\ln(10^{10}A_s)=3.0447$, $n_{s}=0.9659$, $\tau_{\rm reio}=0.543$, and $\sum m_{\nu}=0.06 \;{\rm eV}$. Additionally, to model the non-linear cutoff scale today, we consider $k_{\rm NL}(0) = 0.2 \, h/{\rm Mpc}$ for the Euclid specifications.

Fig.~\ref{fig:ch3_forecast_euclid} depicts the 1D and 2D marginalized posterior contours derived from the {Planck+CMB-S4+Euclid} dataset framework. The plot shows the expected constraints for all three neutrino interaction models: $n_{\rm int}=3$ (blue), $n_{\rm int}=4$ (green), and $n_{\rm int}=5$ (red). 
% The contours underscore the statistical power of these upcoming surveys, showcasing tight constraints for the standard $\Lambda$CDM parameters alongside stringent lower bounds on $z_{\rm int}$ (pushing the decoupling epoch towards $z \sim 10^6$). The comparative overlaps between the colored contours also highlight how the specific temperature dependence of the interaction rate ($n_{\rm int}$) shifts the required cosmological parameter space to maintain consistency with forecasted high-precision LSS observables.

\begin{figure}[hbt!]
    \centering
    \includegraphics[width=\textwidth]{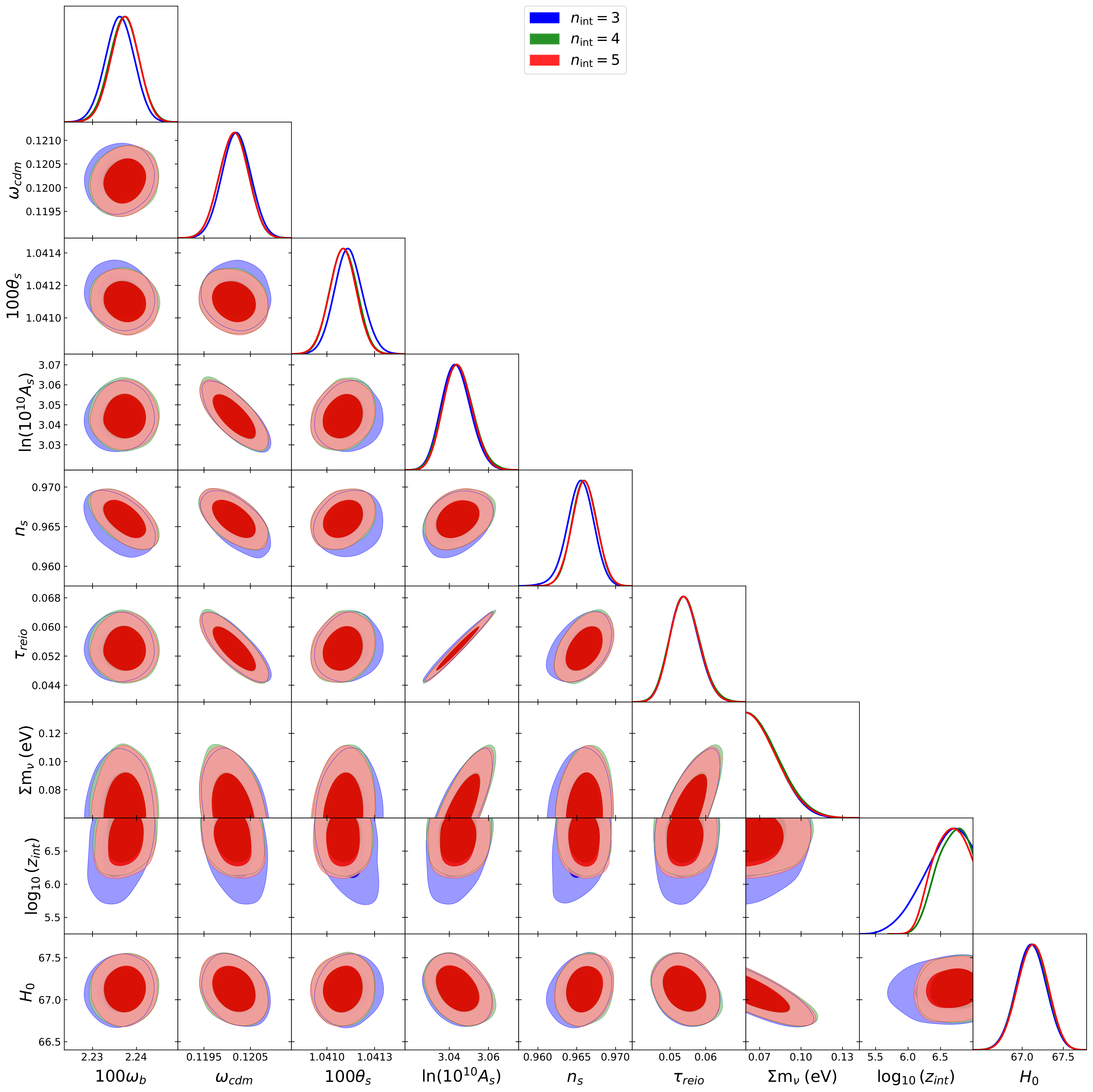}
    \caption[Full forecasted posterior distribution for interacting neutrino models with Planck, CMB-S4 and Euclid]{\it Forecasted 1D and 2D marginalized posterior distributions for the simulated \textbf{Planck+CMB-S4+Euclid} datasets. The contours demonstrate the anticipated parameter sensitivity across three distinct interaction scenarios: $n_{\rm int}=3$ (blue), $n_{\rm int}=4$ (green), and $n_{\rm int}=5$ (red). Contours represent the \textbf{68\% and 95\% C.L.}}
    \label{fig:ch3_forecast_euclid}
\end{figure}
% \FloatBarrier

%%%%%%%%%%%%%%%%%%%%%%%%%%%%%%%%%%%%%%%%%%%%%%%%%%%%%%%%%%%%%%%%%%%%%%%%%
% \end{subappendices}
%%%%%%%%%%%%%%%%%%%%%%%%%%%%%%%%%%%%%%%%%%%%%%%%%%%%%%%%%%%%%%%%%%%%%%%%%

% \chapter{Appendix for Chapter \ref{chap:lya_21cm}}
\chapter{Extended Fisher Analysis with Post-EoR observables}
\label{app:chap4_lya_21cm}

In this appendix, we provide the comprehensive results obtained from our joint Fisher analysis, expanding the parameter space to the full nine-parameter cosmological model. Empowered by the observational synergy between next-generation CMB surveys and LSS experiments, this extended analysis enables us to assess the constraining power of {CMB-S4}, {DESI-like}, and radio telescope configurations ({SKA1-Mid} and {PUMA}) across all parameters simultaneously.

To illustrate the sensitivity of these future surveys to varying interaction strengths, we perform this full analysis for two distinct interaction regimes: SI$_\nu$ mode with coupling strength $\log_{10}G_{\rm eff} = -1.77$ and MI$_\nu$ mode with a fiducial coupling of $\log_{10}G_{\rm eff} = -5$. Fiducial values of other cosmological parameters are fixed as mentioned in Table.~\ref{tab:fiducial_params}. 

\begin{figure}[ht!]
\centering
\includegraphics[width=1.0\textwidth]{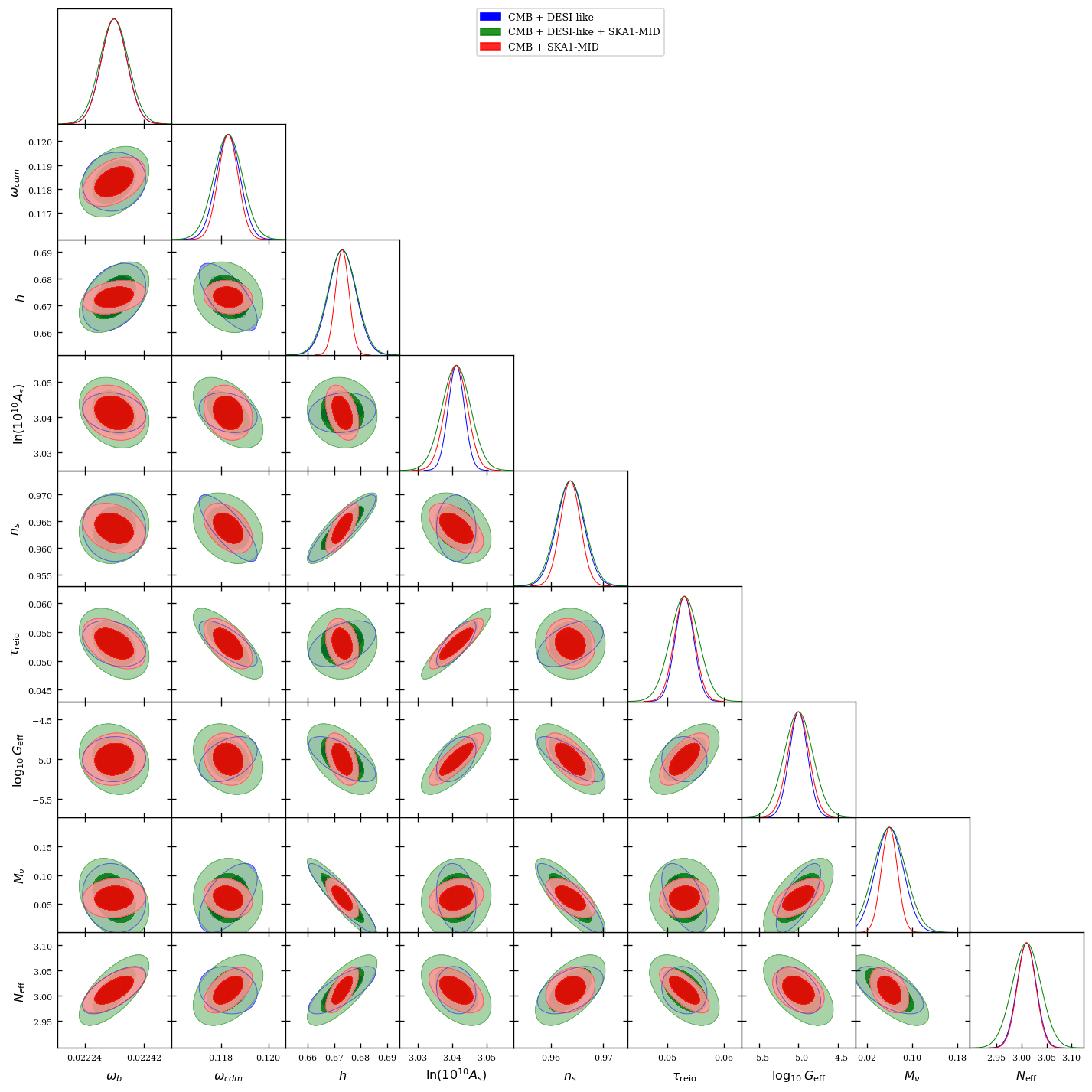}
\caption[Marginalized nine-parameter Fisher contours in the MI$_\nu$ regime ($\log_{10}G_{\rm eff} = -5$) for CMB-S4 combined with DESI-like and SKA1-Mid]{\it Full nine-parameter marginalized $1\sigma$--$2\sigma$ Fisher contours in the MI$_\nu$ regime ($\log_{10}G_{\rm eff} = -5$) for \textbf{CMB-S4} combined with \textbf{DESI-like} (blue), \textbf{SKA1-Mid} (red), and their joint combination (green). The $\log_{10}G_{\rm eff}$--$M_\nu$ degeneracy visible in the six-parameter analysis persists here, and extending to the full parameter space introduces additional correlations with $\tau_{\rm reio}$ and $\omega_{\rm cdm}$.}
\label{fig:9params_MI_SKA}
\end{figure}

\begin{figure}[ht!]
\centering
\includegraphics[width=1.0\textwidth]{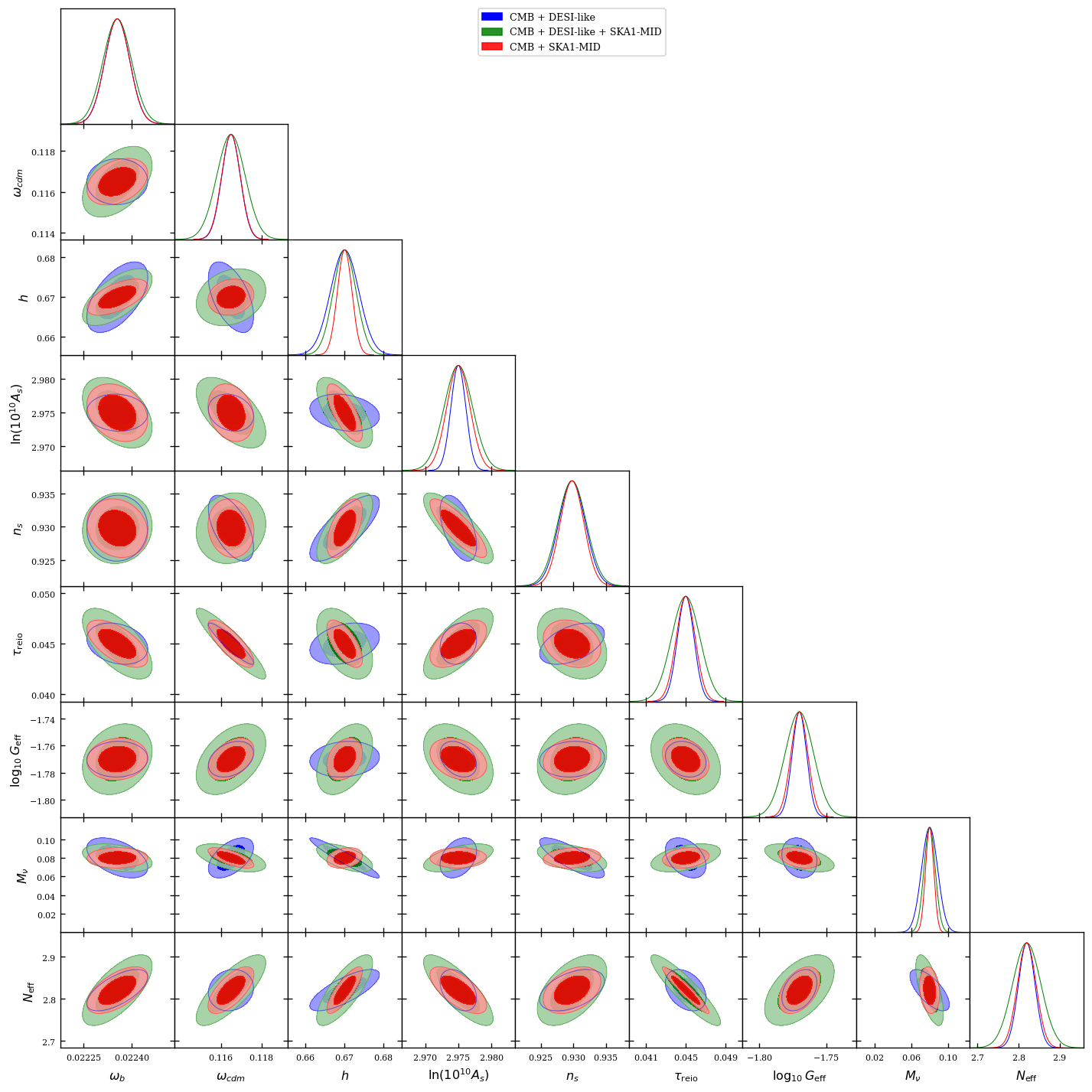}
\caption[Marginalized nine-parameter Fisher contours in the SI$_\nu$ regime ($\log_{10}G_{\rm eff} = -1.77$) for CMB-S4 combined with DESI-like and SKA1-Mid]{\it Full nine-parameter marginalized $1\sigma$--$2\sigma$ Fisher contours in the SI$_\nu$ regime ($\log_{10}G_{\rm eff} = -1.77$) for \textbf{CMB-S4} combined with \textbf{DESI-like} (blue), \textbf{SKA1-Mid} (red), and their joint combination (green). The contours are substantially tighter than the MI$_\nu$ counterpart across all parameters, consistent with the stronger signal amplitude in this regime.}
\label{fig:9params_SI_SKA}
\end{figure}

\begin{figure}[ht!]
\centering
\includegraphics[width=1.0\textwidth]{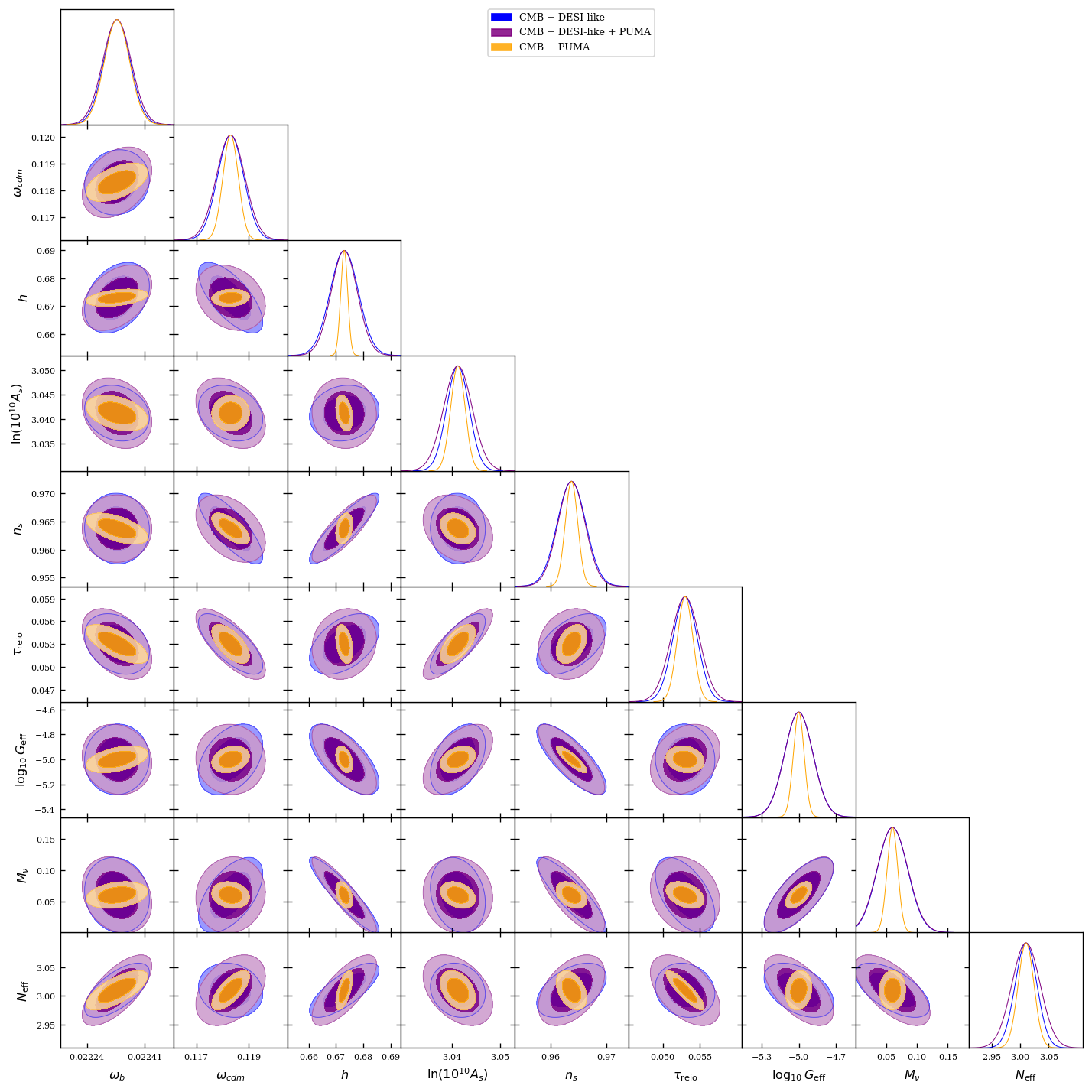}
\caption[Marginalized nine-parameter Fisher contours in the MI$_\nu$ regime ($\log_{10}G_{\rm eff} = -5$) for CMB-S4 combined with DESI-like and PUMA]{\it Full nine-parameter marginalized $1\sigma$--$2\sigma$ Fisher contours in the MI$_\nu$ regime ($\log_{10}G_{\rm eff} = -5$) for \textbf{CMB-S4} combined with \textbf{DESI-like} (blue), \textbf{PUMA} (orange), and their joint combination (purple). The improvement over \textbf{SKA1-Mid} is most pronounced along $\log_{10}G_{\rm eff}$ and $h$, while the correlations involving $\omega_b$ and $\tau_{\rm reio}$ remain largely unchanged between the two radio configurations.}
\label{fig:9params_MI_PUMA}
\end{figure}

\begin{figure}[ht!]
\centering
\includegraphics[width=1.0\textwidth]{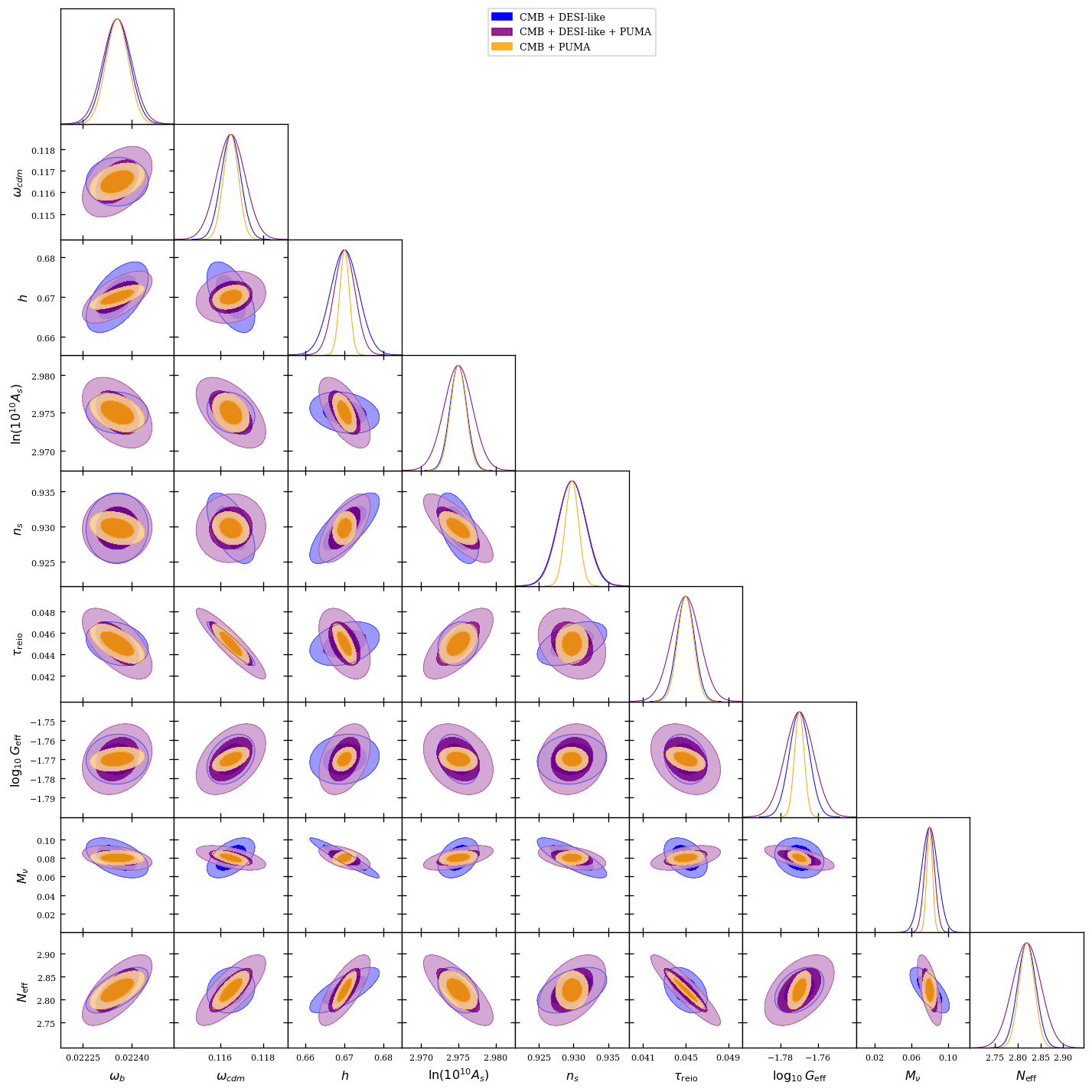}
\caption[Marginalized nine-parameter Fisher contours in the SI$_\nu$ regime ($\log_{10}G_{\rm eff} = -1.77$) for CMB-S4 combined with DESI-like and PUMA]{\it Full nine-parameter marginalized $1\sigma$--$2\sigma$ Fisher contours in the SI$_\nu$ regime ($\log_{10}G_{\rm eff} = -1.77$) for \textbf{CMB-S4} combined with \textbf{DESI-like} (blue), \textbf{PUMA} (orange), and their joint combination (purple). \textbf{PUMA} delivers the tightest posteriors across all nine parameters in the SI$_\nu$ regime, with particularly improved contours in the $\log_{10}G_{\rm eff}$--$M_\nu$ and $\ln(10^{10}A_s)$--$n_s$ planes.}
\label{fig:9params_SI_PUMA}
\end{figure}

\end{appendices}

%%%%% REFERENCES
\renewcommand{\chapterheadstartvskip}{\vspace*{40pt}}
\renewcommand{\chapterheadendvskip}{\vspace{20pt}}
\setlength{\baselineskip}{0pt} % JEM: Single-space References

\renewcommand*{\bibfont}{\footnotesize}

{\renewcommand*\MakeUppercase[1]{#1}%
\printbibliography[heading=bibintoc,title={References}]}

%%%%% LIST OF CORRECTIONS (after the last page of the thesis)
\clearpage
\setlength{\baselineskip}{\textbaselineskip}  % undo the single-spacing set for References
\renewcommand{\chapterheadstartvskip}{\vspace*{-60pt}}
\renewcommand{\chapterheadendvskip}{\vspace{10pt}}
\end{document}